\documentclass[runningheads]{llncs}

\usepackage[T1]{fontenc}
\usepackage{lmodern}
\DeclareFontFamily{T1}{lmtt}{\hyphenchar\font=-1}
\DeclareFontShape{T1}{lmtt}{m}{n}{<-> ec-lmtt10}{}
\DeclareFontShape{T1}{lmtt}{bx}{n}{<-> ec-lmtt10}{}
\DeclareFontShape{T1}{lmtt}{m}{it}{<-> ec-lmtti10}{}
\usepackage{amsmath,amssymb,mathtools}
\usepackage{booktabs,multirow,array}
\usepackage{xcolor}
\usepackage{graphicx}
\usepackage{tikz}
\usetikzlibrary{arrows.meta,positioning,calc}
\usepackage{hyperref}

\hypersetup{
  colorlinks=true,
  linkcolor=blue!55!black,
  citecolor=green!45!black,
  urlcolor=blue!65!black,
  pdftitle={Meet-in-the-Middle Preimage and Key-Recovery Attacks on AES},
  pdfauthor={Lingyue Qin, Xiaoyang Dong}
}

\definecolor{cBlue}{RGB}{44,123,229}
\definecolor{cRed}{RGB}{224,49,49}
\definecolor{cGreen}{RGB}{47,158,68}
\definecolor{cGray}{RGB}{134,142,150}
\definecolor{cGrid}{RGB}{73,80,87}
\definecolor{cInk}{RGB}{33,37,41}
\definecolor{cDeepBlue}{RGB}{24,58,122}
\definecolor{cGold}{RGB}{217,119,6}
\definecolor{cMatchRed}{RGB}{185,28,28}
\definecolor{cPurple}{RGB}{121,80,242}
\definecolor{cLockBdr}{RGB}{180,83,9}

\newcounter{alg}
\newcommand{\algtitle}[2]{\refstepcounter{alg}\label{#1}\noindent\textbf{Algorithm~\thealg: #2}}

\newcommand{\F}{\ensuremath{\mathbb{F}}}
\newcommand{\xor}{\ensuremath{\oplus}}
\newcommand{\AES}{\textsf{AES}}
\newcommand{\AESa}{\textsf{AES-128}}
\newcommand{\AESb}{\textsf{AES-192}}
\newcommand{\AESc}{\textsf{AES-256}}
\newcommand{\DM}{\textsf{DM}}
\newcommand{\MMO}{\textsf{MMO}}
\newcommand{\MP}{\textsf{MP}}
\newcommand{\PGV}{\textsf{PGV}}
\newcommand{\SB}{\ensuremath{\mathsf{SB}}}
\newcommand{\ISB}{\ensuremath{\mathsf{SB}^{-1}}}
\newcommand{\SR}{\ensuremath{\mathsf{SR}}}
\newcommand{\ISR}{\ensuremath{\mathsf{SR}^{-1}}}
\newcommand{\MC}{\ensuremath{\mathsf{MC}}}
\newcommand{\IMC}{\ensuremath{\mathsf{MC}^{-1}}}
\newcommand{\AK}{\ensuremath{\mathsf{AK}}}
\newcommand{\RK}{\ensuremath{\mathsf{RK}}}
\newcommand{\SW}{\ensuremath{\mathsf{SubWord}}}
\newcommand{\RW}{\ensuremath{\mathsf{RotWord}}}
\newcommand{\hex}[1]{\texttt{#1}}
\newcommand{\bl}[1]{{\color{blue!75!black}#1}}
\newcommand{\gr}[1]{{\color{green!45!black}#1}}
\newcommand{\gy}[1]{{\color{black!55}#1}}
\newcommand{\rd}[1]{{\color{red!75!black}#1}}
\newcommand{\lk}[1]{{\color{cLockBdr}#1}}

\begin{document}

\title{Meet-in-the-Middle Preimage and Key-Recovery Attacks on \AES{}}
\titlerunning{MITM Preimage and Key-Recovery Attacks on \AES{}}
\author{Lingyue Qin \and Xiaoyang Dong}
\authorrunning{Lingyue Qin, Xiaoyang Dong}
\institute{Tsinghua University \\ \email{qinly@tsinghua.edu.cn}, \email{xiaoyangdong@tsinghua.edu.cn}}

\maketitle

\begin{abstract}
We present meet-in-the-middle preimage and single-key key-recovery attacks on \AES{} and \textsf{Rijndael-256-256}.
The constructions combine multi-round bijective initial structures, nonlinear Red relations, zero-Blue or equal-input cancellations, and explicit guess-and-determine enumerations.
For \AES{} hashing, we reach full $12$-round \AESb{} ($2^{120.4}$), full $14$-round \AESc{} ($2^{120.6}$ in \DM{}/\MMO{} with a $2^{72}$-entry auxiliary table), and $9$-round \AESa{} ($2^{120.4}$), alongside lower-complexity attacks on $11$- and $10$-round \AESc{} ($2^{112.5}$ at $2^{96}$ memory, $2^{113.3}$ at $2^{80}$, and $2^{104.8}$ at $2^{88}$) and $10$-round \AESb{} ($2^{112.5}$).
For \AES{} single-key recovery, we attack $13$-round \AESc{} ($2^{251.7}$ CC, $2^{251.8}$ KP, $2^{205.6}$ blocks), $12$-round \AESc{} ($2^{249.3}$), and $10$-round \AESb{} ($2^{186.1}$), alongside lower-round trade-offs.
For \textsf{Rijndael-256-256}, we attack $11$-round ($2^{249.2}$, $2^{64}$ entries) and $10$-round ($2^{241.3}$, $2^{112}$ entries) hashing in Davies--Meyer, Matyas--Meyer--Oseas, and Miyaguchi--Preneel modes.
\end{abstract}


\section{Introduction}
\label{sec:intro}

Evaluating the security of \AES{}~\cite{NIST:FIPS197} in Preneel--Govaerts--Vandewalle (\PGV{}) hashing modes~\cite{C:PreGovVan93} and in the single-key block-cipher model is a central benchmark in symmetric-key cryptanalysis.
In Davies--Meyer (\DM{}, $H = E_K(P) \xor P$), Matyas--Meyer--Oseas (\MMO{}, $H = E_{g(H_{i-1})}(M) \xor M$, with $g = \mathrm{id}$ when $N_k = N_b$), and Miyaguchi--Preneel (\MP{}, $H = E_K(P) \xor P \xor K$) hashing, finding a pseudo-preimage for a $128$-bit target $H$ requires $2^{128}$ generic evaluations.
For \DM{}, \MP{}, and \AESa{}-\MMO{}, a pseudo-preimage attack converts via the standard multi-block meet-in-the-middle method~\cite{MVO96,EC:BaoDGLSWW21} into an unpadded two-block fixed-IV preimage attack.
For \AESb{} and \AESc{}, where $N_k > N_b$, our \MMO{} attacks apply to the free-key compression function $F(K, M) = E_K(M) \xor M$ without a $128$-bit chaining restriction $K \in \mathrm{Im}(g)$.
In the single-key model for \AESa{} ($10$ rounds), \AESb{} ($12$ rounds), and \AESc{} ($14$ rounds), an adversary observes known, chosen-plaintext, or chosen-ciphertext pairs under a secret key $K^*$ and recovers $K^*$ faster than exhaustive search.

Classical meet-in-the-middle (MITM) preimage attacks on \AES{} hashing began with Sasaki's $7$-round fixed-key attack~\cite{FSE:Sasaki11} and long-message extensions~\cite{FSE:WuFDGDZ12}.
Subsequent work exploited key-schedule freedom~\cite{ToSC:BaoDGWZ19}, automated MILP search~\cite{EC:BaoDGLSWW21,C:DongHSLWH21}, and superposition states~\cite{C:BaoGuoShiTu22}.
More recent advances introduced distributed initial structures with S-box linearizations~\cite{EC:ChenGLSZ24}, triangulating MITM~\cite{C:ZhaHouQinDon25}, improved matching trade-offs~\cite{AC:ChenGLSZ25,CiC:DegDerSch26}, and single-color initial structures~\cite{AC:ChenGNST26}.
Prior to this work, classical \PGV{} preimage attacks reached $8/10$ rounds of \AESa{} ($T_1 = 2^{120}, M = 2^{56}$ in \DM{}/\MMO{}~\cite{AC:ChenGLSZ25} and \MP{}~\cite{C:ZhaHouQinDon25}), $10/12$ rounds of \AESb{} ($T_1 = 2^{120}, M = 2^{96}$~\cite{C:ZhaHouQinDon25} and $T_1 = 2^{121.6}, M = 2^{80}$~\cite{AC:ChenGLSZ25}), and $10/14$ rounds of \AESc{} ($T_1 = 2^{120}, M = 2^8$~\cite{C:ZhaHouQinDon25}).
In the single-key block-cipher setting, biclique cryptanalysis~\cite{AC:BogKhoRec11} covers full \AESa{}, \AESb{}, and \AESc{} in $2^{126.1}$, $2^{189.7}$, and $2^{254.4}$ full-space evaluations, refined to $2^{126.01}$, $2^{189.91}$, and $2^{254.27}$~\cite{ACISP:TaoWu15}.
Demirci--Sel{\c{c}}uk MITM (DS-MITM) attacks~\cite{FSE:DemSel08,AC:DunKelSha10,EC:DerFouJea13,FSE:LiJiaWan14} reached $9/12$-round \AESb{}~\cite{FSE:LiJiaWan14}, $9/14$-round \AESc{} over all keys~\cite{EC:DerFouJea13}, and $10/14$-round \AESc{} via single-key decomposition~\cite{DCC:LiJin16,DCC:LuZho24}.
In the ultra-low-data known-plaintext regime, MITM attacks reached $5$-round \AESa{} ($1$ KP)~\cite{AC:ChenGLSZ25,C:ZhaHouQinDon25}, $7$-round \AESb{} ($2$ KP), and $8$-round \AESc{} ($2$ KP)~\cite{AC:ChenGLSZ25}.
For \textsf{Rijndael-256-256}~\cite{DR:Rijndael99,DR:AESBook}, prior MITM preimage analyses reached $9/14$ rounds in fixed-key \MMO{}/\MP{}~\cite{EC:BaoDGLSWW21} and $10/14$ rounds in \DM{}/\MMO{}~\cite{ACNS:Zhang23}.

This report collects our meet-in-the-middle preimage and single-key key-recovery attacks on \AES{} and \textsf{Rijndael-256-256} (Tables~\ref{tab:sota}--\ref{tab:sota-r256}):
\begin{enumerate}
  \item \textbf{\AES{} Preimage Attacks (Sects.~\ref{sec:aes192}--\ref{sec:mr-10r192dm}):}
  Multi-round bijective initial structures, nonlinear Red relations, zero-Blue or equal-input cancellations, and adaptive multi-byte matching reach full $12$-round \AESb{}-\DM{}/\MMO{}, full $14$-round \AESc{}-\DM{}/\MMO{} ($M = 2^{120} + 2^{72}$, or $M = 2^{112}$ without auxiliary tables), and $9$-round \AESa{} in \DM{}/\MMO{}/\MP{}, alongside lower-round attacks on $13$-, $11$-, and $10$-round \AESc{} and $10$-round \AESb{}.
  \item \textbf{\AES{} Single-Key Key-Recovery Attacks (Sects.~\ref{sec:aes256-13r-skkr}--\ref{sec:aes-2kp-skkr}):}
  Decoupled matching reaches $13$-round \AESc{} (CC and KP, via a Blue-first list), $12$-round \AESc{} (CP and KP), $10$-round \AESb{} (CC and KP), and lower-round trade-offs down to $2$-KP $7$-round \AESb{} and $1$-KP $5$-round \AESa{}.
  \item \textbf{\textsf{Rijndael-256-256} Preimage Attacks (Sect.~\ref{sec:r256-preimage}):}
  Equal-input cancellations and adaptive two-byte matching reach $11/14$ and $10/14$ rounds in \DM{}, \MMO{}, and \MP{} modes.
\end{enumerate}

\paragraph{Organization.}
Sect.~\ref{sec:prelim} sets notation, attack models, and cost conventions shared across all attacks.
Sects.~\ref{sec:aes192}--\ref{sec:mr-10r192dm} cover \AES{} hashing, Sects.~\ref{sec:aes256-13r-skkr}--\ref{sec:aes-2kp-skkr} cover \AES{} key recovery, Sect.~\ref{sec:r256-preimage} covers \textsf{Rijndael-256-256} hashing, and Sect.~\ref{sec:conclusion} concludes.

\begin{table}[p]
\centering
\caption{MITM preimage attacks on \AESa{}, \AESb{}, and \AESc{} ($128$-bit digest, $\approx 63.2\%$ success). $T_1$ is pseudo-preimage time, $T_2$ is unpadded two-block fixed-IV preimage time (\DM{} only for \AESb{}/\AESc{}), and $M$ is peak table entries.}
\label{tab:sota}
\footnotesize
\setlength{\tabcolsep}{3.0pt}
\renewcommand{\arraystretch}{1.05}
\begin{tabular}{@{}lcccccc@{}}
\toprule
Cipher & Rounds & Mode & $T_1$ & $T_2$ & $M$ & Reference \\
\midrule
\AESa{} & $7/10$  & \DM{}/\MMO{} & $2^{120}$   & $2^{125}$   & $2^{8}$   & \cite{FSE:Sasaki11} \\
\AESa{} & $7/10$  & \DM{}/\MMO{}$^a$ & $2^{104}$ & $2^{117}$ & $2^{24}$  & \cite{ToSC:BaoDGWZ19} \\
\AESa{} & $8/10$  & \DM{}/\MMO{} & $2^{120}$   & $2^{125}$   & $2^{64}$  & \cite{C:BaoGuoShiTu22,C:ZhaHouQinDon25} \\
\AESa{} & $8/10$  & \DM{}/\MMO{} & $2^{120}$   & $2^{125}$   & $2^{56}$  & \cite{AC:ChenGLSZ25} \\
\AESa{} & $8/10$  & \MP{}        & $2^{120}$   & $2^{125}$   & $2^{56}$  & \cite{C:ZhaHouQinDon25} \\
\textbf{\AESa{}} & \textbf{9/10} & \textbf{\DM{}/\MMO{}} & $\mathbf{2^{120.4}}$ & $\mathbf{2^{125.2}}$ & $\mathbf{2^{104}}$ & \textbf{Sect.~\ref{sec:aes128-dm}} \\
\textbf{\AESa{}} & \textbf{9/10} & \textbf{\MP{}}        & $\mathbf{2^{120.4}}$ & $\mathbf{2^{125.2}}$ & $\mathbf{2^{104}}$ & \textbf{Sect.~\ref{sec:aes128-mp}} \\
\end{tabular}
\end{table}

\begin{table}[p]
\centering
\caption{Single-key key-recovery attacks on \AESa{}, \AESb{}, and \AESc{}. Time $T$ is in $R$-round encryptions under large-table accounting (Sect.~\ref{sec:notation}), targeting $\approx 63.2\%$ success (full space for bicliques). Memory $M$ is in $128$-bit state blocks.}
\label{tab:sota-skkr}
\footnotesize
\setlength{\tabcolsep}{0pt}
\renewcommand{\arraystretch}{0.76}
\begin{tabular*}{\textwidth}{@{\extracolsep{\fill}}lccccr@{}}
\toprule
Cipher & Rounds & Data $D$ & Time $T$ & Memory $M$ & Reference \\
\midrule
\AESa{} & $5/10$ & $1$ KP & $2^{120}$ & $2^{40}$$^a$ & \cite{AC:ChenGLSZ25,C:ZhaHouQinDon25} \\
\textbf{\AESa{}} & \textbf{5/10} & $\mathbf{1}$ \textbf{KP} & $\mathbf{2^{121.7}}$ & $\mathbf{2^{28.0}}$$^a$ & \textbf{Sect.~\ref{sec:aes128-5r-2kp}} \\
\AESa{} & $7/10$ & $2^{116}$ CP & $2^{116}$ & $2^{116}$ & \cite{AC:DunKelSha10} \\
\AESa{} & $7/10$ & $2^{97}$ CP  & $2^{99}$  & $2^{98}$  & \cite{EC:DerFouJea13} \\
\AESa{} & $10/10$$^b$ & $2^{88}$ CP & $2^{126.1}$ & $2^{8}$ & \cite{AC:BogKhoRec11} \\
\AESa{} & $10/10$$^b$ & $2^{72}$ CP & $2^{126.01}$ & --- & \cite{ACISP:TaoWu15} \\
\midrule
\AESb{} & $7/12$ & $2$ KP & $2^{184}$ & $2^{72}$$^a$ & \cite{AC:ChenGLSZ25} \\
\bottomrule
\end{tabular*}\par\vspace{2pt}
\noindent\parbox{\textwidth}{\scriptsize $^a$Refs.~\cite{AC:ChenGLSZ25,C:ZhaHouQinDon25} report stored entries; ours store $2^{32}$ (\AESa{}, $1$-KP: $\approx 1$ extra key unless confirmed; similar result at \url{https://crypto.sg/aes}) and $2^{64}$ (\AESb{}) one-byte entries (in blocks). $^b$Biclique ($100\%$ time; memory omitted in~\cite{ACISP:TaoWu15}). $^c$Ref.~\cite{FSE:DemSel08} omits $2^{208}$ precomp.; \cite{DCC:LiJin16,DCC:LuZho24} cover all keys (bytes to blocks). $^d$Peak root plus online tables.}
\end{table}

\begin{table}[t]
\centering
\caption{MITM preimage attacks on \textsf{Rijndael-256-256}~\cite{DR:Rijndael99,DR:AESBook} ($256$-bit digest, $\approx 63.2\%$ success). $M$ counts stored table entries. Our rows use large-table-access accounting (Sect.~\ref{sec:notation}) and prior rows use S-box counting.}
\label{tab:sota-r256}
\footnotesize
\setlength{\tabcolsep}{4.5pt}
\renewcommand{\arraystretch}{1.12}
\begin{tabular}{@{}lccccc@{}}
\toprule
Rounds & Mode & $T_1$ & $T_2$ & $M$ & Reference \\
\midrule
$9/14$  & \MMO{}/\MP{}$^a$ & $2^{248}$ & --- & $2^{16}$ & \cite{EC:BaoDGLSWW21} \\
$10/14$ & \DM{}/\MMO{}$^b$ & $2^{248}$ & $2^{253}$ & --- & \cite{ACNS:Zhang23} \\
\midrule
\textbf{10/14} & \textbf{\DM{}/\MMO{}/\MP{}} & $\mathbf{2^{241.3}}$ & $\mathbf{2^{249.6}}$ & $\mathbf{2^{112}}$ & \textbf{Sect.~\ref{sec:r256-10r}} \\
\textbf{11/14} & \textbf{\DM{}/\MMO{}/\MP{}} & $\mathbf{2^{249.2}}$ & $\mathbf{2^{253.6}}$ & $\mathbf{2^{64}}$  & \textbf{Sect.~\ref{sec:r256-11r}} \\
\textbf{11/14} & \textbf{\DM{}/\MMO{}}$^c$    & $\mathbf{2^{248.3}}$ & $\mathbf{2^{253.2}}$ & $\mathbf{2^{144}}$ & \textbf{Sect.~\ref{sec:r256-11r}} \\
\textbf{11/14} & \textbf{\MP{}}$^c$           & $\mathbf{2^{248.3}}$ & $\mathbf{2^{253.1}}$ & $\mathbf{2^{160}}$ & \textbf{Sect.~\ref{sec:r256-11r}} \\
\bottomrule
\multicolumn{6}{@{}p{0.98\textwidth}@{}}{\scriptsize $^a$Fixed-key single-block \MMO{}/\MP{} preimage attack. $^b$Only time complexity is reported in~\cite{ACNS:Zhang23}. $^c$Remark variant ($2$-byte-match trade-off) in Sect.~\ref{sec:r256-11r}, without separate trail/table.}
\end{tabular}
\end{table}
\clearpage

\section{Preliminaries}
\label{sec:prelim}

\subsection{Specification and Attack Models}
\label{sec:notation}

We follow NIST FIPS-197~\cite{NIST:FIPS197} over $\F_{2^8} \cong \F_2[x]/(x^8+x^4+x^3+x+1)$ (\hex{0x11b}), with bitwise XOR denoted by $\xor$ and integer ranges written compactly as $a..b := \{a,\dots,b\}$.
Each $4 \times 4$ byte state ($128$ bits) is indexed in column-major order by $4c + r' \in \{0..15\}$ for column $c \in \{0..3\}$ and row $r' \in \{0..3\}$.
Full \AESa{} ($N_k = 4$) has $10$ rounds, full \AESb{} ($N_k = 6$) has $12$ rounds, and full \AESc{} ($N_k = 8$) has $14$ rounds.

For an $R$-round encryption $C = E_K(P)$ omitting final-round \MC{}, initial whitening gives $X_0 = P \xor \RK_0$, followed by $R-1$ full rounds
\[
  X_r \xrightarrow{\SB} Y_r \xrightarrow{\SR} Z_r \xrightarrow{\MC} V_r \xrightarrow{\xor\,\RK_{r+1}} X_{r+1} \qquad (r = 0, \dots, R-2),
\]
and the final round $X_{R-1} \xrightarrow{\SB} Y_{R-1} \xrightarrow{\SR} Z_{R-1} \xrightarrow{\xor\,\RK_R} C$.
Here $\SB$ applies the \AES{} S-box $S$ bytewise, $\SR$ shifts row $r'$ left by $r'$ columns (so $Z_r[4c+r'] = Y_r[4((c+r')\bmod 4)+r']$), and $\MC_j, \IMC_j$ (or $\MC_{i..j}, \IMC_{i..j}$) select rows of $\MC = \mathrm{circ}(\hex{02},\hex{03},\hex{01},\hex{01})$ and $\IMC = \mathrm{circ}(\hex{0e},\hex{0b},\hex{0d},\hex{09})$.
Superscripts $+$ and $-$ distinguish forward and backward quantities at a matching boundary.
Counting both state and key-schedule S-boxes, $5$- and $9$-round \AESa{} evaluate $100$ and $180$ S-boxes, and $7$-, $8$-, $9$-, $10$-, and full $12$-round \AESb{} evaluate $132$, $148$, $168$, $188$, and $224$ S-boxes.
For \AESc{}, $9$, $10$, $11$, $12$, $13$, and full $14$ rounds evaluate $176$, $196$, $216$, $236$, $256$, and $276$ S-boxes, respectively.

The key schedule expands the $4N_k$-byte master key $W_0,\dots,W_{N_k-1}$ into $4(R+1)$ four-byte words $W_0,\dots,W_{4R+3}$ via, for $j = N_k, \dots, 4R+3$,
{\scriptsize
\[
W_j[r'] =
\begin{cases}
W_{j-N_k}[r'] \xor S(W_{j-1}[(r'{+}1)\bmod 4]) \xor \delta_{r',0}rc_{j/N_k}, & j \equiv 0 \pmod{N_k},\\
W_{j-N_k}[r'] \xor S(W_{j-1}[r']), & N_k{=}8,\, j \equiv 4 \pmod 8,\\
W_{j-N_k}[r'] \xor W_{j-1}[r'], & \text{otherwise},
\end{cases}
\]
}
where $rc_i = x^{i-1} \bmod (x^8+x^4+x^3+x+1)$ in $\F_{2^8}$ ($rc_1 = \hex{01}, rc_2 = \hex{02}, \dots, rc_9 = \hex{1b}$).
Throughout all attacks, we write every key byte in round-key indexing $\RK_r[4c+r'] := W_{4r+c}[r']$ (for $r \in \{0..R\}$, $c \in \{0..3\}$), and denote the $c$-th column of $\RK_r$ by $\RK_r^{(c)} := \RK_r[4c..4c+3]$.
Any $N_k$ consecutive round-key columns determine $\RK_0..\RK_R$ bidirectionally.

In both \DM{} and free-key \MMO{} compression functions, a pseudo-preimage attack finds $(P, K) \in \F_{2^8}^{16} \times \F_{2^8}^{4N_k}$ satisfying
\begin{equation}
  E_K(P) \xor P \;=\; H \quad\Longleftrightarrow\quad Z_{R-1} \xor X_0 \xor \RK_{\mathrm{FF}} \;=\; H,
  \label{eq:ff-dm}
\end{equation}
where $\RK_{\mathrm{FF}} := \RK_0 \xor \RK_R$ denotes the feed-forward round-key sum.
In \MP{} hashing for \AESa{} ($K = \RK_0$), the key feed-forward cancels $\RK_0$ directly because $P \xor K = X_0$, giving
\begin{equation}
  E_K(P) \xor P \xor K \;=\; H \quad\Longleftrightarrow\quad Z_{R-1} \xor \RK_R \xor X_0 \;=\; H.
  \label{eq:ff-mp}
\end{equation}
For \DM{} and \MP{} (as well as \AESa{}-\MMO{}, where $N_k = 4$), a pseudo-preimage attack with expected time $T_1 = c \cdot 2^{120}$ and memory $M$ yields an unpadded two-block fixed-IV preimage attack in expected time $T_2 = \sqrt{c} \cdot 2^{125}$ and memory $\max(M, 2^{(128 - \log_2 T_1)/2})$~\cite{MVO96,EC:BaoDGLSWW21} (equal to $M$ for every attack reporting $M$ in Table~\ref{tab:sota}).
Because $N_k > 4$ for \AESb{} and \AESc{}, their \MMO{} results apply to the free-key compression function $F(K, M) = E_K(M) \xor M$ without a $128$-bit chaining restriction~\cite{ToSC:BaoDGWZ19}.

In the single-key key-recovery model (Sects.~\ref{sec:aes256-13r-skkr}--\ref{sec:aes-2kp-skkr}), a hidden secret key $K^* \in \F_{2^8}^{4N_k}$ ($128$, $192$, or $256$ bits) is chosen uniformly at random.
The adversary observes passive known plaintext--ciphertext pairs (KP) or queries an encryption (CP) or decryption (CC) oracle under $K^*$, with no related-key control, and recovers $K^*$.
All attacks cover the full key space without weak-key restrictions, S-box linearization, or modified cipher components.
Individual sections state only their attack-specific fixed bytes and data subspaces.
Cipher work is measured in $R$-round encryption equivalents via $N_S$, data $D$ counts distinct known or queried pairs, and memory $M$ is reported in stored entries (for hashing) or $128$-bit state blocks (for key recovery).
Consistent with classic MITM analyses, we count stored table entries directly (leaving standard collision handling and table resets between outer slices implicit), and ignore linear XOR and $\MC$ work relative to S-box evaluations.
Two cost conventions are used:
\begin{itemize}
  \item \textbf{S-box counting} (Sects.~\ref{sec:aes192}--\ref{sec:aes256-11r}, and prior preimage baselines): counts state and key-schedule S-box evaluations divided by $N_S$. This preserves direct comparability with earlier \AES{} preimage literature. Table~\ref{tab:sota}$^d$ also lists the large-table-accounted figure for Sect.~\ref{sec:aes256-14r}.
  \item \textbf{Large-table-access accounting} (Sects.~\ref{sec:mr-11r256dm}--\ref{sec:r256-preimage}): charges every random insertion or lookup in a table of size $\ge 2^{32}$ entries ($\mathcal{L}$, $\mathcal{H}_R$, $\mathcal{T}$, $\mathcal{T}_{\mathrm{data}}$, $\mathcal{R}_M$, $\mathcal{M}$, $\mathcal{B}$) as $1.000$ full $R$-round encryption. Small per-slice tables of size $\le 2^{24}$ entries cost $1/N_S$ encryption per access. In Sect.~\ref{sec:aes256-13r-skkr}, sequentially reading a list $\mathcal{M}[\widehat{\tau}]$ is charged by its expected length in $128$-bit state blocks.
\end{itemize}
Table~\ref{tab:sota} marks large-table-accounted preimage rows with $^c$, and Sect.~\ref{sec:aes256-14r} uses $\mathcal{T}$ for its $2^{72}$-entry universal table under S-box counting.

For \textsf{Rijndael-256-256}~\cite{DR:Rijndael99,DR:AESBook} ($N_b = 8$, $N_k = 8$, full $14$ rounds, omitting final \MC{}), each $4 \times 8$ state ($256$ bits) is indexed column-major by $4c + r' \in \{0..31\}$ for $c \in \{0..7\}$ and $r' \in \{0..3\}$.
Here $\SR$ shifts rows $0,1,2,3$ left by $0,1,3,4$ columns, while $\SB$ and $\MC$ match \AES{}.
The key schedule expands $W_0,\dots,W_7$ into $W_0,\dots,W_{8R+7}$ using the same $N_k = 8$ recurrence with round keys $\RK_r[4c+r'] := W_{8r+c}[r']$.
Counting state and key-schedule S-boxes gives $N_S = 400$ for $10$ rounds, $N_S = 440$ for $11$ rounds, and $N_S = 560$ for full $14$ rounds.
Because $N_k = N_b = 8$, two-block fixed-IV conversion applies to \DM{}, \MP{}, and \MMO{} alike via $T_2 = 2^{1 + (256 + \log_2 T_1)/2}$ and memory $\max(M, 2^{(256 - \log_2 T_1)/2})$.

\subsection{Meet-in-the-Middle Framework}
\label{sec:bucketing}

We adopt the five-color MITM convention~\cite{C:BaoGuoShiTu22,C:ZhaHouQinDon25}: Blue depends only on Blue variables, Red only on Red variables, and Green on both.
Gray cells denote constants, and White cells mark unseparated mixing or unused and dropped outputs.
Endpoint coloring for $P$ and $C$ follows each attack model, using Gray for known, fixed, or feed-forward-linked endpoints and Green or White for derived endpoints.
Constrained S-box inputs in $U_B$ (the Green subset of the matching-relevant Red-active S-boxes $U$) retain their Green fill with deep-blue (\textsf{e} fixed / \textsf{i} indexing), \textsf{c} (curve-constrained or constant-derived), or dashed-gold borders so every linear layer obeys exact five-color propagation.
Across $\SB$, Red-active S-box outputs ($\widehat{W} = 0$ in~\eqref{eq:hat-split}) are colored Red in all sections except Sect.~\ref{sec:aes192-7r-2kp} (and the $11$ Red-active key-schedule S-boxes in Sect.~\ref{sec:r256-11r}), which use reference-point splitting $S(\widehat{a})$ and $S(\widehat{a} \xor \widetilde{a}) \xor S(\widehat{a})$.
Zero-Blue locks ($F_0, F_{\mathrm{tbl}}$, marked \textsf{0} or \textsf{0*}) are colored Red to signify $\widehat{W} = 0$, distinct from full-byte zero on Gray cells.
Exact additive cancellations appear as $G \oplus G \to B/R/K$ or $G \oplus B \to R$, while crimson borders mark matching bytes.
Equal-input cancellations enforce equality between two S-box inputs (or one input and one output) so their nonlinear outputs cancel identically.
To keep Blue and Red deductions disjoint across all attacks, every non-White byte $W$ splits additively as
\begin{equation}
  W \;=\; \widehat{W} \;\xor\; \widetilde{W},
  \label{eq:hat-split}
\end{equation}
where the Blue part $\widehat{W}$ is computed by setting all Red starting bytes and all Red-active S-box outputs to zero, and the Red part $\widetilde{W}$ carries all Red-active S-box outputs $S(\widehat{a} \xor \widetilde{a})$ or $S^{-1}(\widehat{a} \xor \widetilde{a})$.
Each affine constant ($rc_i$ and target byte $H[j]$) is assigned to a single side (Blue by default, unless absorbed into Red as noted in Sects.~\ref{sec:aes128-mp} and~\ref{sec:aes256-11r} or kept explicit as $H[3]$ in Sect.~\ref{sec:aes256-14r}).
When a White cell equals a Blue byte plus dropped Red-active S-box outputs (as in Sect.~\ref{sec:aes192}), its formal Blue part $\widehat{W}$ coincides with that Blue byte.
A $d_M$-byte linear matching relation $\boldsymbol{\sigma} = 0$ (or matching against $H[j]$ or ciphertext/internal bytes in Sects.~\ref{sec:aes256-13r-skkr}--\ref{sec:aes-2kp-skkr}) thus separates additively as $\widehat{\boldsymbol{\sigma}} = \widetilde{\boldsymbol{\sigma}}$ (or $\widehat{\sigma} = \widetilde{\sigma} \xor H[j]$).

We summarize the degree-of-freedom tuple by $(d_R, d_B, d_M)$, where $d_R \ge 1$ is the number of independent Red bytes varied per bucket, $d_B = g - m$ is the number of residual Blue bytes per bucket, and $d_M \ge 1$ is the number of matched bytes.
Fixing the outer parameters $f$ (including zero-Blue locks $F_0 \subseteq f$ set to $\widehat{W} = 0$, alongside free outer fixed bytes $f_{\mathrm{free}} = f \setminus F_0$, sometimes split as $f_{\mathrm{free}} = (f_{\mathrm{glob}}, f_{\mathrm{vary}})$) defines an outer slice.
Within each outer slice, the Blue phase enumerates $g$ guessed Blue bytes $\mathbf{b} \in \F_{2^8}^g$ without evaluating any Red-active S-box, deriving the Blue starting vector $\mathbf{x} \in \F_{2^8}^{I_B}$ and indexing it by $(\widehat{\tau}, \widehat{\boldsymbol{\sigma}})$ with bucket index $\widehat{\tau} \in \F_{2^8}^m$ ($m \le g - 1$).
Suppose all Blue inputs $\widehat{a}$ to $U$ are uniquely determined from $(H, f, \widehat{\tau})$ independently of $\mathbf{b}$, with $d_M \ge d_R$.
Storing the smaller side ($\mathcal{L}$ of size $2^{8g}$ when $g \le m + d_R$, or $\mathcal{H}_R$ of size $2^{8(m+d_R)}$ otherwise) tests $2^{8(g+d_R)}$ distinct inputs in $M = 2^{8\min(g,\,m+d_R)}$ stored entries (plus any auxiliary table such as $\mathcal{T}$ in Sect.~\ref{sec:aes256-14r}).
For \AES{} hashing, repeating over $2^{128 - 8(g+d_R)}$ outer slices tests $2^{128}$ distinct inputs in expected time $T_1 \approx c \cdot 2^{128 - 8d_R}$ under standard MITM independence assumptions (and for \textsf{Rijndael-256-256}, $2^{256 - 8(g+d_R)}$ slices give $T_1 \approx c \cdot 2^{256 - 8d_R}$).
In single-key key recovery (Sects.~\ref{sec:aes256-13r-skkr}--\ref{sec:aes-2kp-skkr}), the same bucket separation isolates all known-pair lookups and oracle queries on the Red side.
Building $\mathcal{H}_R$ first caps peak memory while the Blue phase enumerates without storing Blue states, and multiple passes are indexed by $c_{\mathrm{pass}}$.
Sect.~\ref{sec:aes256-13r-skkr} reverses the roles via a \emph{Blue-first} construction storing compact Blue triples in $\mathcal{M}[\widehat{\tau}]$ and seeds in $\mathcal{B}[\widehat{\tau}]$.

Table~\ref{tab:gd-notation} collects the global text-color conventions shared by all derivation tables in Sects.~\ref{sec:aes192}--\ref{sec:r256-preimage} (where $R_1$/$R_2$ denote Red input recovery and Red evaluation, Parts~A--D label Red-table blocks, and $X_r[j] \leftrightarrow Y_r[j]$ applies $S$ or $S^{-1}$ implicitly on pure Blue/Gray bytes).

\begin{table}[t]
\centering
\caption{Global notation and display conventions for derivation tables in Sects.~\ref{sec:aes192}--\ref{sec:r256-preimage}. Text colors denote derivation roles, distinct from cell colors in trail figures.}
\label{tab:gd-notation}
\footnotesize
\setlength{\tabcolsep}{4.5pt}
\renewcommand{\arraystretch}{1.15}
\begin{tabular}{@{}l>{\raggedright\arraybackslash}p{0.66\textwidth}@{}}
\toprule
\textbf{Symbol / Style} & \textbf{Meaning in the Derivation} \\
\midrule
$W = \widehat{W} \xor \widetilde{W}$ & Additive split of any non-White byte $W$ into its Blue part $\widehat{W}$ and Red part $\widetilde{W}$. \\
Unhatted symbol & Pure Blue or Gray byte ($\widetilde{W} = 0$, no Red activity), e.g., $X_r[j]$, $Y_r[j]$, $\RK_r[j]$. \\
Hatted symbol $\widehat{W}$ & Blue part of a Red-active or mixed byte derived in Blue-only deduction, e.g., $\widehat{V}_r[j]$, $\widehat{\RK}_r[j]$. \\
\lk{Amber text} ($\lk{\widehat{W}}$) & Zero-Blue cancellation conditions $F_0 \subseteq f$ (outer) and $F_{\mathrm{tbl}}$ (table-enforced) fixed to $\widehat{W} = 0$. \\
\gy{Gray text} ($\gy{W}$, $\gy{\widehat{W}}$) & Fixed outer bytes ($f_{\mathrm{free}}$, plus globally fixed bytes $F_P, F_C, F_S$ in Sects.~\ref{sec:aes256-13r-skkr}--\ref{sec:aes-2kp-skkr}). \\
\gr{Green text} ($\gr{W}$, $\gr{\widehat{W}}$) & Guessed Blue bytes $\mathbf{b} = (b_0,\dots,b_{g-1})$ and their direct pure-Blue S-box peers. \\
\bl{\textbf{Bold blue text}} & Newly deduced bytes of the Blue starting vector $\mathbf{x} \in \F_{2^8}^{I_B}$. \\
\rd{Red text} ($\rd{\widehat{W}}$) & Indexing bytes in $\widehat{\tau}$ passed from the Blue phase to the Red phase. \\
\textsf{e} / \textsf{i} / \textsf{c} / \textsf{0} / \textsf{0*} & Trail badges: fixed (\textsf{e}), bucket-indexing (\textsf{i}), curve/constant-constrained (\textsf{c}), and zero-Blue locks (\textsf{0}, \textsf{0*}). \\
$\widehat{W} = 0$ (dropped) & Red starting bytes and Red-active S-box outputs dropped from Blue linear equations. \\
$\widehat{\tau}$, $\widehat{\sigma}$, $\widetilde{\sigma}$ & Bucket index $\widehat{\tau}$, Blue matching value $\widehat{\sigma}$, and Red matching value $\widetilde{\sigma}$. \\
\bottomrule
\end{tabular}
\end{table}

\section{Preimage Attack on Full 12-Round \AESb{}}
\label{sec:aes192}

This section presents a classical MITM preimage attack on full $12$-round \AESb{}-\DM{} and \AESb{}-\MMO{}.

\subsection{MITM Characteristic}
\label{sec:aes192-trail}

\begin{figure}[p]
\centering
\resizebox{!}{0.80\textheight}{%
\includegraphics{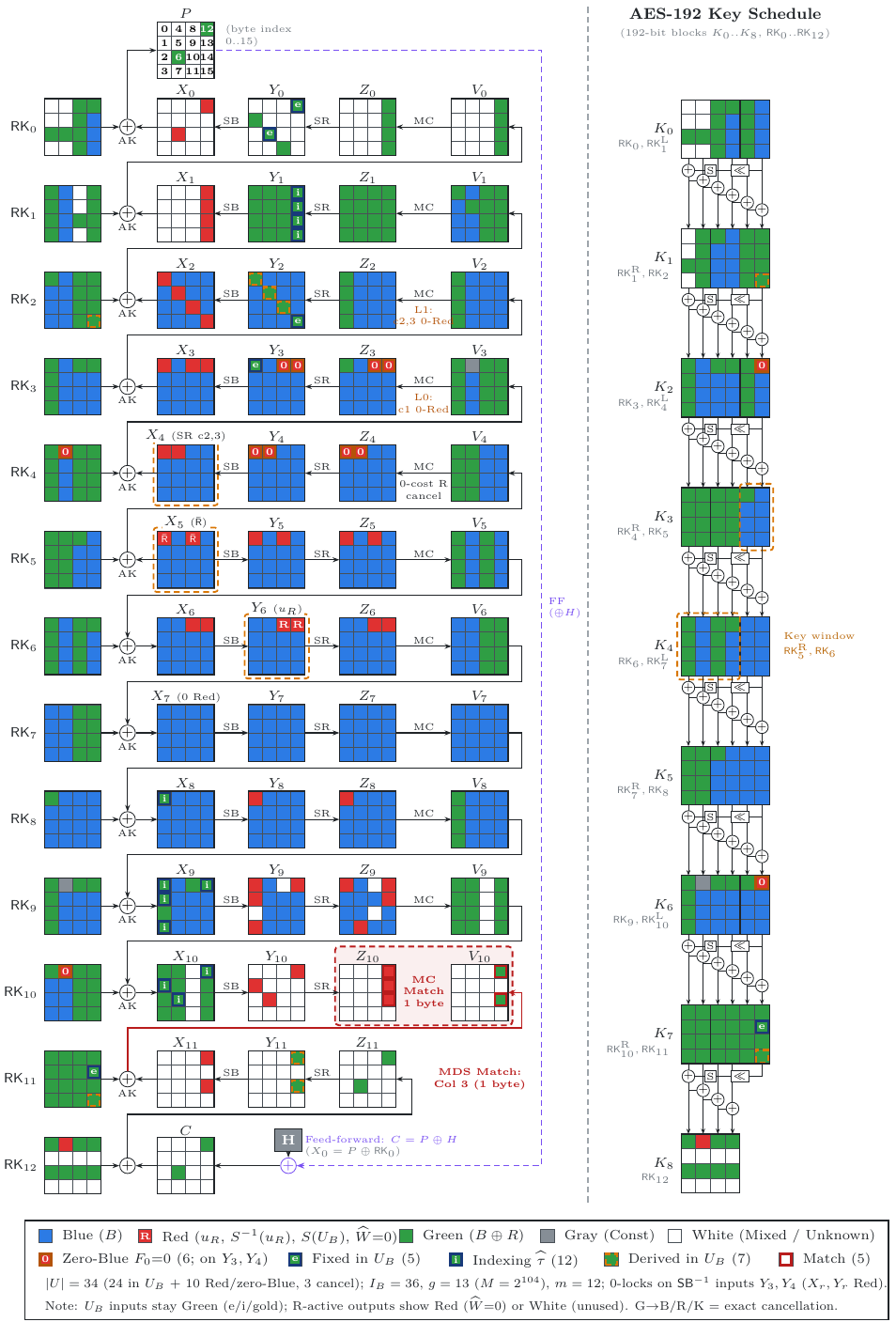}%
}
\caption{MITM characteristic for full $12$-round \AESb{}-\DM{}/\MMO{} starting from $(X_4[\text{cols }2,3\text{ of }\SR], X_5, Y_6)$ with Round-$10$ Column-$3$ matching.}
\label{fig:trail12r}
\end{figure}

Fig.~\ref{fig:trail12r} depicts our full $12$-round characteristic starting from the $2.5$-round bijective initial structure spanning Rounds~$4$--$6$:
\[
  \bigl(X_4[\text{cols } 2, 3 \text{ of }\SR],\; X_5[0..15],\; Y_6[0..15]\bigr) \;\in\; \F_{2^8}^{40},
\]
where the eight Round-$4$ starting bytes are $X_4[8,13,2,7]$ (Column~$2$ after $\SR$) and $X_4[12,1,6,11]$ (Column~$3$ after $\SR$).
Evaluating forward from this initial structure uniquely determines $\RK_5[8..15] = V_4[8..15] \xor X_5[8..15]$ and $\RK_6[0..15] = V_5 \xor \ISB(Y_6)$.
These six consecutive key columns $(\RK_5^{(2)},\RK_5^{(3)},\RK_6^{(0..3)})$ expand bidirectionally to all round keys $\RK_0..\RK_{12}$ (recovering $K = (\RK_0, \RK_1^{(0)}, \RK_1^{(1)})$).
Decrypting backward from $X_5$ then yields $P = X_0 \xor \RK_0$ independently of $H$.

Across Rounds~$5$ and~$6$, we constrain four starting bytes to a one-byte nonlinear Red relation with zero Blue part:
\begin{equation}
  X_5[0] = X_5[8] = S^{-1}(u_R), \qquad Y_6[8] = Y_6[12] = u_R, \qquad u_R \in \F_{2^8},
  \label{eq:curve12r}
\end{equation}
leaving $I_B = 40 - 4 = 36$ free Blue starting bytes $\mathbf{x} \in \F_{2^8}^{36}$.
Write $\Delta_A = S^{-1}(u_R) \xor \hex{52}$ and $v(u_R) = (\hex{02}\,u_R, u_R, u_R, \hex{03}\,u_R)^\top$.
The nonlinear relation~\eqref{eq:curve12r} together with six outer-slice zero-Blue conditions produces four exact cancellations:
\begin{enumerate}
  \item \textbf{Complete Round-7 cancellation.}
  Since $X_4[\text{cols }2,3]$ carry no Red bytes, $\Delta \RK_5^{(2)} = (\Delta_A, 0, 0, 0)^\top$ and $\Delta \RK_5^{(3)} = 0$.
  In Round~$5$, $\Delta Y_5[0,8] = u_R$ and $\Delta X_6[8,12] = \Delta_A$ yield $\Delta \RK_6^{(0)} = v(u_R)$ and $\Delta \RK_6^{(1)} = 0$.
  The remaining two columns satisfy $\Delta \RK_6^{(2)} = v(u_R) \xor (\Delta_A,0,0,0)^\top$ and $\Delta \RK_6^{(3)} = (\Delta_A,0,0,0)^\top$.
  Expanding forward gives $\Delta \RK_7^{(0)} = \Delta \RK_7^{(1)} = 0$ (bypassing $\SW$ at $\RK_7^{(2)}$) and $\Delta \RK_7^{(2)} = \Delta \RK_7^{(3)} = v(u_R)$, canceling $\Delta V_6[8..15] = (v(u_R), v(u_R))$ identically.
  All $16$ bytes of Round~$7$ become pure Blue ($\Delta X_7 = \Delta Y_7 = \Delta Z_7 = \Delta V_7 = 0$).
  Moreover, $\Delta \RK_8^{(1..3)} = 0$ bypasses $\SW$ at $\RK_9^{(0)}$, so forward Red activity enters Round~$8$ solely at $X_8[0]$ ($\Delta X_8[0] = \Delta_A$).

  \item \textbf{Round-4 $\IMC$ collapse and first-layer zero-Blue conditions.}
  Expanding backward gives $\Delta \RK_5^{(1)} = v(u_R)$ and $\Delta \RK_5^{(0)} = v(u_R) \xor (\Delta_A,0,0,0)^\top$.
  Adding $\Delta X_5$ leaves $\Delta V_4[0..7] = (v(u_R), v(u_R))$ and $\Delta V_4[8..15] = 0$, collapsing under $\ISR \circ \IMC$ to $\Delta Y_4[0] = \Delta Y_4[4] = u_R$.
  Meanwhile, $\Delta \RK_4^{(1)} = (\Delta_A, 0, 0, 0)^\top$ and $\Delta \RK_{10}^{(1)} = (\Delta_A, 0, 0, 0)^\top$ are the first active key-schedule S-box inputs in both directions.
  Fixing four first-layer Blue parts to zero in the outer slice,
  \[
    \lk{\widehat{Y}_4[0]} = 0, \qquad \lk{\widehat{Y}_4[4]} = 0, \qquad \lk{\widehat{\RK}_4[4]} = 0, \qquad \lk{\widehat{\RK}_{10}[4]} = 0,
  \]
  gives $X_4[0] = X_4[4] = S^{-1}(u_R)$ and $\RK_4[4] = \RK_{10}[4] = S^{-1}(u_R)$ under~\eqref{eq:hat-split}.
  In Column~$0$, $X_4[0] = S^{-1}(u_R)$ cancels the $S^{-1}(u_R)$ term in $\widetilde{\RK}_4[0]$, leaving $\widetilde{V}_3^{(0)} = v(u_R)$ which collapses under $\IMC$ to the single active byte $Y_3[0]$.
  In Column~$1$, the nonlinear S-box cancels identically to zero:
  \begin{equation}
    V_3[4] \;=\; X_4[4] \xor \RK_4[4] \;=\; 0.
    \label{eq:l0-cancel}
  \end{equation}
  Column~$1$ of $V_3$ becomes Red-inactive, leaving only $Y_3[0]$, $Y_3[8]$, and $Y_3[12]$ active in Round~$3$ and turning the other $13$ S-boxes of Round~$3$ into pure-Blue S-boxes.
  In addition, $\RK_9[4] = \lk{\widehat{\RK}_{10}[4]} \xor \lk{\widehat{\RK}_4[4]} = 0$.

  \item \textbf{Second-layer zero-Blue conditions.}
  In Round~$3$, $\Delta \RK_4^{(2..3)}$ yields $\Delta V_3[8..15] = (v(u_R), v(u_R))$, which collapses under $\ISR \circ \IMC$ to two pure-Red inputs $\Delta Y_3[8] = \Delta Y_3[12] = u_R$.
  Fixing two second-layer Blue parts to zero,
  \[
    \lk{\widehat{Y}_3[8]} = 0, \qquad \lk{\widehat{Y}_3[12]} = 0,
  \]
  sets $X_3[8] = X_3[12] = S^{-1}(u_R)$, canceling $\widetilde{\RK}_3[8] = \widetilde{\RK}_3[12] = S^{-1}(u_R)$ identically in both $V_2[8]$ and $V_2[12]$.
  Columns~$1$, $2$, and~$3$ of $V_2$ become Red-inactive (restoring $12$ pure-Blue S-boxes in Round~$2$), leaving only Column~$0$ active in Round~$2$ ($Y_2[0,5,10,15]$), four matching-relevant active bytes in Round~$1$ ($Y_1[12..15]$), and two matching-relevant paths through Round~$0$ ($Y_0[6,12]$), the feed-forward $C = P \xor H$, and Round~$11$ ($Y_{11}[12,14]$).

  \item \textbf{Round-10 Column-3 matching.}
  Forward from $X_8[0]$ and backward from $Y_{11}[12,14]$ meet across Round-$10$ \MC{} on Column~$3$, where $Z_{10}[12,13,14] = (Y_{10}[12], Y_{10}[1], Y_{10}[6])$ and $V_{10}[12,14]$ carry no unconstrained mixed bytes.
  Taking $\hex{03}\,\MC_0 \xor \MC_2$ eliminates $Z_{10}[15]$, $V_{10}[13]$, and $V_{10}[15]$ simultaneously:
  \begin{equation}
    \sigma_{192} \;=\; \hex{07}\,Y_{10}[12] \xor \hex{04}\,Y_{10}[1] \xor Y_{10}[6] \xor \hex{03}\,V_{10}[12] \xor V_{10}[14] \;=\; 0.
    \label{eq:match192}
  \end{equation}
\end{enumerate}

Collecting all Red-active S-boxes affecting~\eqref{eq:match192} yields $|U| = 34$ S-boxes: $10$ pure-Red or zero-Blue S-boxes ($X_5[0,8]$, $Y_6[8,12]$, $\RK_{10}[4]$, $\RK_4[4]$, $Y_4[0,4]$, $Y_3[8,12]$, of which $Y_4[4], Y_3[8,12]$ cancel analytically via the zero-Blue conditions) and $24$ Blue-dependent S-boxes in $U_B$:
\begin{align*}
  U_B = \bigl\{&\RK_{11}[13,15],\, \RK_2[15],\, X_8[0],\, X_9[0,1,3,12],\, X_{10}[1,6,12], \\
               &Y_3[0],\, Y_2[0,5,10,15],\, Y_1[12..15],\, Y_0[6,12],\, Y_{11}[12,14]\bigr\}.
\end{align*}

\subsection{Guess-and-Determine Enumeration}
\label{sec:aes192-solver}

Following the notation of Table~\ref{tab:gd-notation}, we partition the $36$-byte Blue coordinate basis into $F_0 = 0$, $17$ free outer fixed positions $f_{\mathrm{free}}$, and $g = 13$ guessed Blue positions $\mathbf{b} \in \F_{2^8}^{13}$ ($M = 2^{104}$).
The bucket index $\widehat{\tau} \in \F_{2^8}^{12}$ has $m = 12$ bytes:
\begin{align}
  F_0 &= \bigl\{\lk{\widehat{\RK}_{10}[4]},\, \lk{\widehat{\RK}_4[4]},\, \lk{\widehat{Y}_4[0]},\, \lk{\widehat{Y}_4[4]},\, \lk{\widehat{Y}_3[8]},\, \lk{\widehat{Y}_3[12]}\bigr\}, \nonumber\\
  f_{\mathrm{free}} &= \bigl\{\gy{\widehat{V}_{10}[15]},\, \gy{\RK_8[7]},\, \gy{\widehat{\RK}_{11}[13]},\, \gy{\widehat{V}_2[0..2]},\, \gy{\widehat{Y}_0[6,12]},\, \gy{\widehat{Y}_3[0]}, \nonumber\\
                    &\qquad \gy{\widehat{Y}_2[15]},\, \gy{X_4[1,6,11,12]},\, \gy{X_5[13,15]},\, \gy{\widehat{V}_3[11]}\bigr\}, \nonumber\\
  \mathbf{b} &= \bigl(\gr{X_5[7]},\, \gr{X_5[4]},\, \gr{\RK_4[7]},\, \gr{\RK_{10}[6]},\, \gr{X_2[6]},\, \gr{Y_3[11]},\, \gr{\widehat{V}_3[2]}, \nonumber\\
             &\qquad \gr{\widehat{Y}_0[7]},\, \gr{\widehat{\RK}_3[2]},\, \gr{\widehat{V}_3[1]},\, \gr{\widehat{\RK}_9[12]},\, \gr{V_2[5]},\, \gr{\RK_3[4]}\bigr), \label{eq:aes192-seeds}\\
  \widehat{\tau} &= \bigl(\rd{\widehat{X}_8[0]},\, \rd{\widehat{X}_9[0,1,3,12]},\, \rd{\widehat{X}_{10}[1,6,12]},\, \rd{\widehat{Y}_1[12..15]}\bigr). \nonumber
\end{align}
Because $17$ bytes of $f_{\mathrm{free}}$ remain free, the constrained subspace contains $2^{136}$ disjoint outer slices ($2^{248}$ distinct $(P, K)$ inputs), far exceeding the $2^{16}$ slices needed to test $2^{128}$ pairs.

\begin{figure}[p]
\centering
\resizebox{\textwidth}{!}{%
\includegraphics{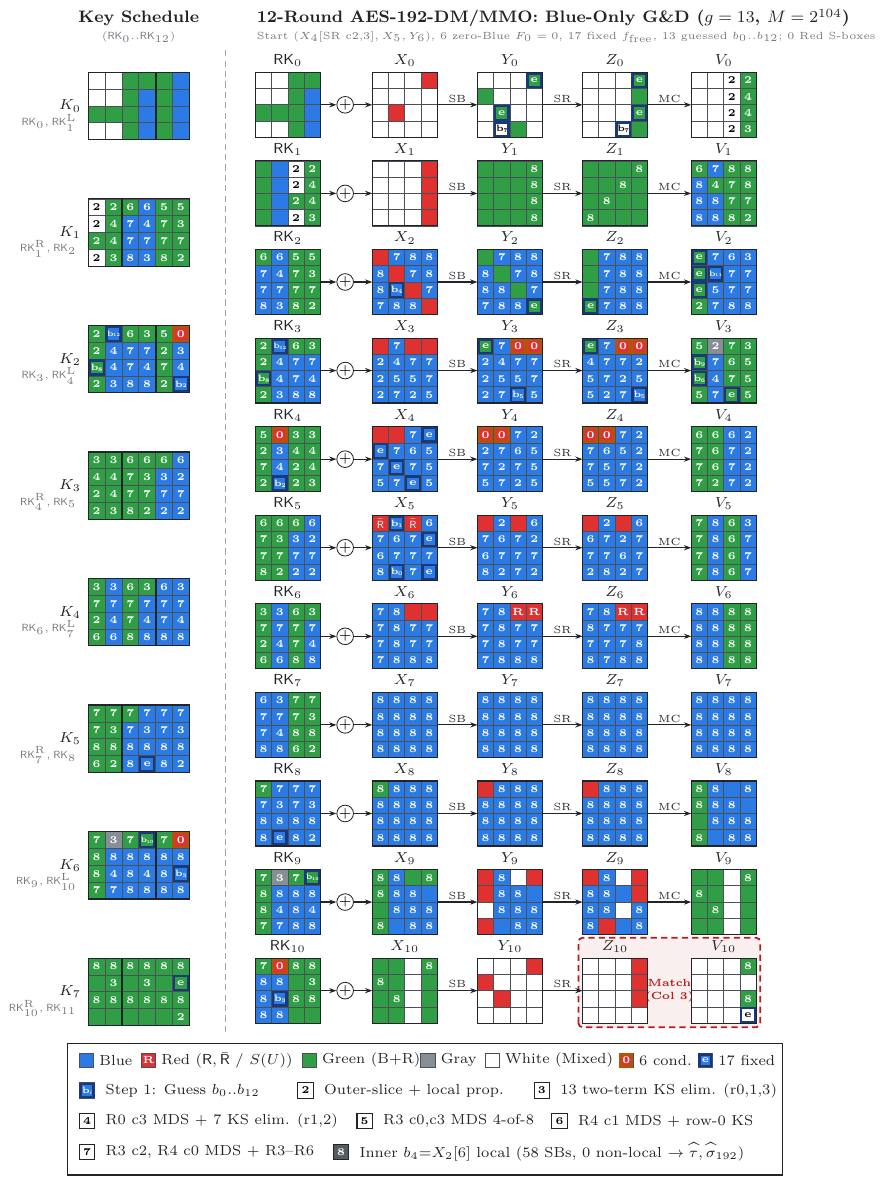}%
}
\caption{Blue-only guess-and-determine enumeration (Steps~1--8) for full $12$-round \AESb{}-\DM{}/\MMO{} (Tables~\ref{tab:blue-eqs}--\ref{tab:blue-eqs-b}).}
\label{fig:solver12r}
\end{figure}

\paragraph{Blue-Only Deduction.}
Fig.~\ref{fig:solver12r} displays the complete 8-step Blue-only guess-and-determine enumeration from $(F_0 = 0, f_{\mathrm{free}}, \mathbf{b})$, whose explicit byte-level equations are listed in Tables~\ref{tab:blue-eqs}--\ref{tab:blue-eqs-b}.
Because $X_{10}[1,6,12]$ and $Y_{11}[12,14]$ are all Red-active, their Blue S-box outputs satisfy $\widehat{Y}_{10}[1,6,12] = \widehat{X}_{11}[12,14] = 0$.
Hence $H$ never enters the Blue phase, and~\eqref{eq:match192} simplifies on the Blue side to
\begin{equation}
  \widehat{\sigma}_{192} \;=\; \hex{03}\,\widehat{\RK}_{11}[12] \xor \widehat{\RK}_{11}[14].
  \label{eq:sighat12r}
\end{equation}
Step~1 assigns $\mathbf{b}$ in~\eqref{eq:aes192-seeds}.
Steps~2--7 depend only on the $12$ outer guessed bytes $\mathbf{b} \setminus \{b_4\}$ (excluding $b_4 = X_2[6]$) and carry all $29$ cross-round $\F_{2^8}$-linear eliminations.
Specifically, Step~3 resolves $13$ two-term key-schedule eliminations, Step~4 solves a Round-$0$ Column-$3$ MDS inversion and $7$ two-term key-schedule eliminations, and Steps~5--7 solve $8$ four-term MDS $4$-of-$8$ inversions across Rounds~$3$--$4$.
Evaluating Steps~2--7 once per $256$ inner states amortizes their cost to $56/256 \approx 0.22$ S-boxes per Blue state.
Step~8 varies $b_4 = X_2[6] \in \F_{2^8}$ in the innermost loop using purely local propagation ($58$ pure-Blue S-boxes and \emph{zero} non-local eliminations).
This recovers all remaining Blue starting bytes, $\widehat{\tau}$, and $\widehat{\sigma}_{192}$ at an amortized cost of $58.22 / 224 \approx 0.2599$ full encryptions.

\paragraph{Red-Phase Evaluation.}
Of the $24$ bytes in $U_B$, $12$ form $\widehat{\tau}$ directly.
As listed in Table~\ref{tab:red-eqs} (Part~A), all $12$ remaining bytes of $U_B$ are determined solely from $(H, F_0 = 0, f_{\mathrm{free}})$ using $7$ S-boxes, independently of $\widehat{\tau}$ and $\mathbf{b}$.
In particular, $H$ enters the attack solely through two cross-round identities:
\begin{align}
  \widehat{Y}_{11}[12] &= H[12] \xor S(\RK_5[13]) \xor \hex{88}, \nonumber \\
  \widehat{Y}_{11}[14] &= H[6] \xor S(\RK_8[15]) \xor S(\RK_5[15]).
  \label{eq:y11-ident}
\end{align}
Per-bucket recovery therefore requires no evaluations.
Moreover, $15$ of the $31$ evaluated S-boxes (excluding the $3$ analytically canceled zero-Blue S-boxes) depend only on $(H, f_{\mathrm{free}}, u_R)$ and are precomputed once per outer slice for all $256$ values of $u_R$ ($3{,}840$ S-boxes total).
Each Red evaluation $\widetilde{\sigma}_{192}(\widehat{\tau}, u_R)$ (Table~\ref{tab:red-eqs}, Part~C) then requires only $16$ S-boxes ($8$ forward and $8$ backward), costing $16/224 \approx 0.0714$ full encryptions.

\begin{table}[!htbp]
\centering
\caption{Blue-only guess-and-determine equations for Steps~1--4 of full $12$-round \AESb{}-\DM{}/\MMO{} (Fig.~\ref{fig:solver12r}, independent of $H$).}
\label{tab:blue-eqs}
\footnotesize
\setlength{\tabcolsep}{4pt}
\renewcommand{\arraystretch}{1.15}
\begin{tabular}{|>{\raggedleft\arraybackslash}p{1.6em}|>{\raggedright\arraybackslash}p{\dimexpr\textwidth-1.6em-4\tabcolsep-1.2pt\relax}|}
\hline
1. & Fix $F_0 = (\lk{\widehat{\RK}_{10}[4]}, \lk{\widehat{\RK}_4[4]}, \lk{\widehat{Y}_4[0]}, \lk{\widehat{Y}_4[4]}, \lk{\widehat{Y}_3[8]}, \lk{\widehat{Y}_3[12]}) = 0^6$, $f_{\mathrm{free}} \in \F_{2^8}^{17}$, and guess $\mathbf{b} \in \F_{2^8}^{13}$ of~\eqref{eq:aes192-seeds}. \\ \hline
2. & \textbf{Outer-slice precomputation (10 SBs) + direct local propagation (7 SBs):} \\
   & $Y_4[12,1,6,11] = \SB(\gy{X_4[12,1,6,11]})$, \quad $V_4[12..15] = \MC(Y_4[12,1,6,11])$ \\
   & $Y_5[13,15] = \SB(\gy{X_5[13,15]})$, \quad $\RK_5[13,15] = \gy{X_5[13,15]} \xor V_4[13,15]$ \\
   & $\widehat{\RK}_4[11] = \gy{X_4[11]} \xor \gy{\widehat{V}_3[11]}$, \quad $V_3[4] = \lk{\widehat{\RK}_4[4]}$, \quad $\widehat{\RK}_3[0] = \gy{\widehat{V}_2[0]}$ \\
   & $\widehat{\RK}_{11}[15] = \gy{\widehat{V}_{10}[15]}$, \quad $\widehat{\RK}_3[3] = \widehat{\RK}_4[11]$, \quad $\widehat{\RK}_1[8] = \widehat{\RK}_3[0] \xor \hex{02}$ \\
   & $\widehat{V}_2[3] = \hex{5d}\,\gy{\widehat{V}_2[0]} \xor \hex{35}\,\gy{\widehat{V}_2[1]} \xor \hex{8c}\,\gy{\widehat{V}_2[2]} \xor \hex{e5}\,\gy{\widehat{Y}_2[15]}$ \\
   & $\widehat{\RK}_1[11] = \widehat{\RK}_3[3]$, \quad $\widehat{V}_0[8,11] = \widehat{\RK}_1[8,11]$, \quad $X_3[3] = \widehat{\RK}_3[3] \xor \widehat{V}_2[3]$ \\
\hline
\end{tabular}
\end{table}

\begin{table}[!htbp]
\centering
\caption{Blue-only guess-and-determine equations for Steps~5--8 of full $12$-round \AESb{}-\DM{}/\MMO{} (cont.).}
\label{tab:blue-eqs-b}
\footnotesize
\setlength{\tabcolsep}{4pt}
\renewcommand{\arraystretch}{1.15}
\begin{tabular}{|>{\raggedleft\arraybackslash}p{1.6em}|>{\raggedright\arraybackslash}p{\dimexpr\textwidth-1.6em-4\tabcolsep-1.2pt\relax}|}
\hline
5. & \textbf{Round-3 Col-0 and Col-3 MDS 4-of-8 inversions:} \\
   & $\widehat{\RK}_4[0] = \hex{d1}\,\gr{\widehat{V}_3[1]} \xor \hex{b9}\,\gr{\widehat{V}_3[2]} \xor \hex{6a}\,\gy{\widehat{Y}_3[0]} \xor \hex{03}\,Y_3[5]$ \\
   & Local $\to \widehat{\RK}_2[12,8]$, $\widehat{V}_3[0,3]$, $Y_3[10,15]$, $X_4[3]$, $Y_4[3]$ \\
   & $\widehat{V}_3[13] = \hex{03}\,\widehat{V}_3[12] \xor \hex{07}\,\lk{\widehat{Y}_3[12]} \xor \hex{07}\,Y_3[1] \xor \hex{02}\,\gr{Y_3[11]} \to \bl{\mathbf{X_4[13]}}$, $Y_4[13]$ \\
   & $\widehat{V}_3[14] = \hex{8e}\,\widehat{V}_3[12] \xor \hex{8d}\,\widehat{V}_3[13] \xor \hex{8b}\,\lk{\widehat{Y}_3[12]} \xor \hex{89}\,Y_3[1]$ \\
   & Local $\to X_4[14,15]$, $\widehat{V}_3[15]$, $Y_3[6]$, $Y_4[14,15]$, $V_2[6]$ \\ \hline
6. & \textbf{Round-4 Col-1 MDS 4-of-8 inversions + row-0 key-schedule completion:} \\
   & $\widehat{V}_4[4] = \hex{03}\,\widehat{V}_4[7] \xor \hex{07}\,\lk{\widehat{Y}_4[4]} \xor \hex{02}\,Y_4[14] \xor \hex{07}\,Y_4[3]$ \\
\hline
\end{tabular}
\end{table}

\begin{table}[!htbp]
\centering
\caption{Red-phase evaluation for full $12$-round \AESb{}-\DM{}/\MMO{}: recovery $R_1$, outer-slice precomputation, and $R_2(\widehat{\tau}, u_R)$.}
\label{tab:red-eqs}
\footnotesize
\setlength{\tabcolsep}{3.8pt}
\renewcommand{\arraystretch}{1.06}
\begin{tabular}{|>{\raggedright\arraybackslash}p{2.0cm}|>{\raggedright\arraybackslash}p{\dimexpr\textwidth-2.0cm-4\tabcolsep-1.2pt\relax}|}
\hline
\multicolumn{2}{|>{\raggedright\arraybackslash}p{\dimexpr\textwidth-2\tabcolsep-0.8pt\relax}|}{\textbf{Part A --- Outer-Slice Recovery $R_1$ (7 SBs, none per bucket):}} \\ \hline
R1.1--8 & $Y_4[12,1,6,11] = \SB(\gy{X_4[12,1,6,11]})$, \quad $\RK_5[13,15] = \gy{X_5[13,15]} \xor V_4[13,15]$ \\
        & $V_4[13] = Y_4[12] \xor \hex{02}\,Y_4[1] \xor \hex{03}\,Y_4[6] \xor Y_4[11]$ \\
        & $V_4[15] = \hex{03}\,Y_4[12] \xor Y_4[1] \xor Y_4[6] \xor \hex{02}\,Y_4[11]$ \\ \hline
R1.9--15 & $\widehat{V}_2[3] = \hex{5d}\,\gy{\widehat{V}_2[0]} \xor \hex{35}\,\gy{\widehat{V}_2[1]} \xor \hex{8c}\,\gy{\widehat{V}_2[2]} \xor \hex{e5}\,\gy{\widehat{Y}_2[15]}$ \\
         & $\widehat{\RK}_{11}[15] = \gy{\widehat{V}_{10}[15]}$, \quad compute $S(\RK_5[13])$, $S(\RK_5[15])$ \\
         & $\widehat{Y}_2[0,5,10] = \IMC_{0,1,2}(\gy{\widehat{V}_2[0..2]}, \widehat{V}_2[3])$ \\ \hline
R1.16--24 & $\widehat{\RK}_7[15] = \RK_5[15] \xor \widehat{\RK}_{11}[15]$, \quad $\RK_8[15] = \RK_5[15] \xor \gy{\RK_8[7]}$, \quad $S(\RK_8[15])$ \\
\hline
\end{tabular}
\end{table}

\subsection{Attack Procedure and Complexity}
\label{sec:aes192-comp}

Algorithm~\ref{algnum:full12r} (Fig.~\ref{alg:full12r}) specifies the online procedure for full $12$-round \AESb{}-\DM{}/\MMO{}, and Table~\ref{tab:cost192} gives the S-box count per outer slice ($2^{112}$ tested $(P, K)$ inputs).
With $0.2599$ encryptions for Blue enumeration, $0$ for per-bucket Red recovery, $0.0714$ for Red evaluation, and at most $1.0000$ for candidate verification, each outer slice takes $\approx 1.3313 \cdot 2^{104}$ encryptions and memory $M = 2^{104}$.
Sweeping $2^{16}$ outer values of $f_{\mathrm{free}}$ tests $2^{128}$ distinct inputs in expected time $T_1 \approx 1.3313 \cdot 2^{120} \approx 2^{120.4}$ ($T_2 \approx 2^{125.2}$ for unpadded two-block \DM{}).

\begin{figure}[t]
\hrule
\vspace{3pt}
\algtitle{algnum:full12r}{Full 12-Round \AESb{}-\DM{} / \MMO{} Pseudo-Preimage Attack}
\vspace{2pt}
\hrule
\vspace{3pt}
\begin{footnotesize}
\noindent\textbf{Input:} Target digest $H \in \F_{2^8}^{16}$. \quad \textbf{Output:} Pair $(P, K)$ with $E_K(P) \xor P = H$.
\begin{enumerate}
  \item \textbf{for} $2^{16}$ distinct outer values $f_{\mathrm{free}} \in \F_{2^8}^{17}$ (with $F_0 = 0^6$) \textbf{do}
  \item \quad Run outer-slice Blue equations, $R_1$, and the $256$-entry precomputed Red table (Tables~\ref{tab:blue-eqs}--\ref{tab:red-eqs}), and clear $\mathcal{L}$.
  \item \quad \textbf{for each} outer $12$-byte assignment $\mathbf{b} \setminus \{b_4\} \in \F_{2^8}^{12}$ \textbf{do}
  \item \quad\quad Execute Steps~2--7 of Tables~\ref{tab:blue-eqs}--\ref{tab:blue-eqs-b} ($56$ S-boxes).
  \item \quad\quad \textbf{for each} $b_4 = X_2[6] \in \F_{2^8}$ \textbf{do}
  \item \quad\quad\quad Execute Step~8 of Table~\ref{tab:blue-eqs-b} ($58$ S-boxes) to obtain $(\mathbf{x}, \widehat{\tau}, \widehat{\sigma}_{192})$ and append $\mathbf{x}$ to $\mathcal{L}[\widehat{\tau}, \widehat{\sigma}_{192}]$.
  \item \quad \textbf{for each} nonempty bucket index $\widehat{\tau}$ in $\mathcal{L}$ \textbf{and each} $u_R \in \F_{2^8}$ \textbf{do}
  \item \quad\quad Evaluate $\widetilde{\sigma}_{192}(\widehat{\tau}, u_R)$ via Table~\ref{tab:red-eqs}, Part~C ($16$ S-boxes).
  \item \quad\quad \textbf{for each} $\mathbf{x} \in \mathcal{L}[\widehat{\tau}, \widetilde{\sigma}_{192}]$ \textbf{do}
  \item \quad\quad\quad Set the Red starting bytes~\eqref{eq:curve12r}, expand $(X_4[\text{cols }2,3\text{ of }\SR], X_5, Y_6)$ bidirectionally to $(P, C, K)$ (checking $C \xor P = H$ as a secondary filter), and return $(P, K)$ if $C \xor P = H$.
\end{enumerate}
\end{footnotesize}
\vspace{1pt}
\hrule
\caption{Pseudo-preimage attack procedure for full $12$-round \AESb{}-\DM{}/\MMO{}.}
\label{alg:full12r}
\end{figure}

\begin{table}[t]
\centering
\caption{Operation counts per outer slice for full $12$-round \AESb{}-\DM{}/\MMO{} ($2^{112}$ pairs, $M = 2^{104}$).}
\label{tab:cost192}
\footnotesize
\setlength{\tabcolsep}{3.5pt}
\renewcommand{\arraystretch}{1.12}
\begin{tabular}{@{}lcccc@{}}
\toprule
Phase & S-Boxes & Unit Cost & Count / Slice & Total ($T_1$) \\
\midrule
Full $12$-round \AESb{} enc.          & $224$     & $1.0000$    & ---           & Reference unit \\
\midrule
Outer-slice precomp.\ ($B, R_1, R_2$) & $3{,}857$ & $17.2188$   & $1$           & $\approx 0.0000$ \\
Outer Blue loop (Steps~2--7)          & $56$      & $0.2500$    & $2^{96}$      & $0.0010$ \\
Inner Blue loop (Step~8, $b_4$)       & $58$      & $0.2589$    & $2^{104}$     & $0.2589$ \\
Per-bucket recovery ($R_1$)           & $0$       & $0.0000$    & $\le 2^{96}$  & $0.0000$ \\
Red evaluation ($R_2$)                & $16$      & $0.0714$    & $\le 2^{104}$ & $\le 0.0714$ \\
Candidate expand and check            & $\le 224$ & $\le 1.0000$& $2^{104}$     & $\le 1.0000$ \\
\midrule
\multicolumn{4}{@{}l}{\textbf{Total / slice ($2^{112}$ pairs, $T_1 \approx 2^{120.4}$)}} & \textbf{$\approx 1.3313$} \\
\bottomrule
\multicolumn{5}{@{}p{0.96\textwidth}@{}}{\scriptsize Costs follow Sect.~\ref{sec:notation} (S-box counting; linear operations omitted).} \\
\end{tabular}
\end{table}

\section{Preimage Attack on Full 14-Round \AESc{}}
\label{sec:aes256-14r}

This section presents a classical MITM preimage attack on full $14$-round \AESc{}-\DM{} and \AESc{}-\MMO{}.

\subsection{MITM Characteristic}
\label{sec:aes256-14r-trail}

\begin{figure}[p]
\centering
\resizebox{!}{0.76\textheight}{%
\includegraphics{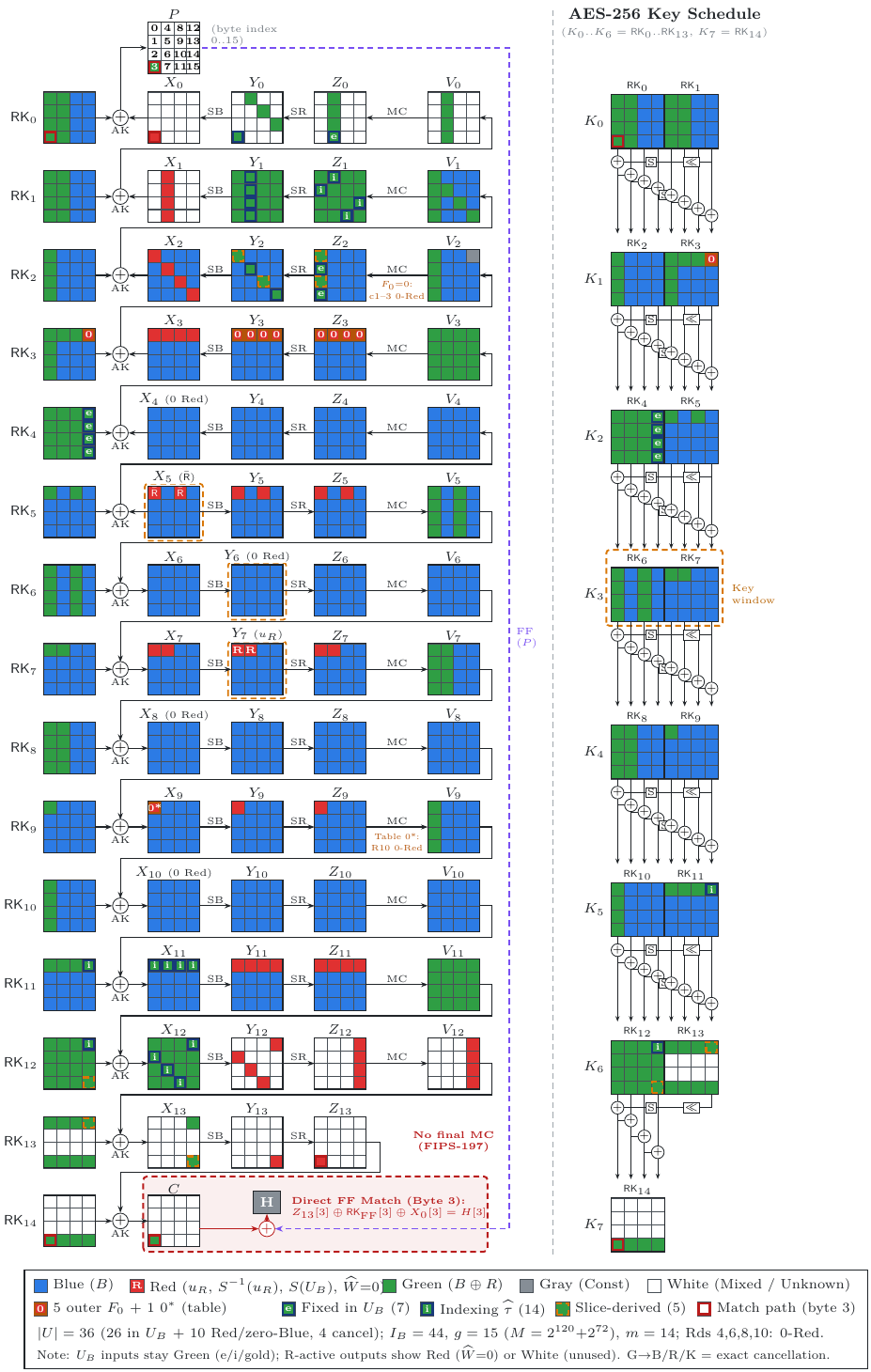}%
}
\caption{MITM characteristic for full $14$-round \AESc{}-\DM{}/\MMO{} starting from $(X_5, Y_6, Y_7)$ with direct feed-forward matching at byte~$3$.}
\label{fig:trail14r}
\end{figure}

Fig.~\ref{fig:trail14r} depicts our full $14$-round characteristic starting from the three-round bijective initial structure $(X_5, Y_6, Y_7) \in \F_{2^8}^{48}$.
Evaluating forward recovers $(\RK_6, \RK_7)$ via
\begin{align}
  \RK_6 &= \MC(\SR(\SB(X_5))) \xor \ISB(Y_6), \label{eq:dis3-14r-rk6}\\
  \RK_7 &= \MC(\SR(Y_6)) \xor \ISB(Y_7), \label{eq:dis3-14r-rk7}
\end{align}
expands $(\RK_6, \RK_7)$ bidirectionally to all $15$ round keys $\RK_0..\RK_{14}$ (recovering $K = (\RK_0, \RK_1)$), and decrypts backward from $X_5$ to $P = X_0 \xor \RK_0$ independently of $H$.

Across Rounds~$5$ and~$7$, we constrain four starting bytes to a one-byte nonlinear Red relation with zero Blue part:
\begin{equation}
  X_5[0] = X_5[8] = S^{-1}(u_R), \qquad Y_7[0] = Y_7[4] = u_R, \qquad u_R \in \F_{2^8},
  \label{eq:curve14r}
\end{equation}
leaving $I_B = 48 - 4 = 44$ free Blue starting bytes $\mathbf{x} \in \F_{2^8}^{44}$.
Write $\Delta_A = S^{-1}(u_R) \xor \hex{52}$ and $v(u_R) = (\hex{02}\,u_R, u_R, u_R, \hex{03}\,u_R)^\top$.
Together with six zero-Blue conditions,~\eqref{eq:curve14r} cancels Rounds~$4$, $6$, $8$, and~$10$ completely to zero Red activity and confines both feed-forward endpoints to byte~$3$:
\begin{enumerate}
  \item \textbf{Complete cancellation of Rounds~$6$, $8$, and~$4$.}
  Because $Y_6$ carries zero Red bytes, Round~$6$ is completely Red-inactive ($\Delta X_6 = \Delta Y_6 = \Delta Z_6 = \Delta V_6 = 0$).
  From~\eqref{eq:dis3-14r-rk6}--\eqref{eq:dis3-14r-rk7}, $\Delta \RK_6^{(0)} = \Delta \RK_6^{(2)} = v(u_R)$ and $\Delta \RK_7^{(0)} = \Delta \RK_7^{(1)} = (\Delta_A, 0, 0, 0)^\top$.
  Expanding forward gives $\Delta \RK_8^{(0)} = \Delta \RK_8^{(1)} = v(u_R) = \Delta V_7[0..7]$, canceling Round~$8$ completely ($\Delta X_8 = \dots = \Delta V_8 = 0$).
  Expanding backward gives $\Delta \RK_5^{(0)} = \Delta \RK_5^{(2)} = (\Delta_A, 0, 0, 0)^\top = \Delta X_5$, canceling Round~$4$ completely ($\Delta X_4 = \dots = \Delta V_4 = 0$).

  \item \textbf{Forward table-enforced condition canceling Round~$10$.}
  Because $\Delta \RK_8^{(3)} = 0$ bypasses $\SW$ at $\RK_9^{(0)}$, forward Red differences enter Round~$9$ solely at $X_9[0]$ ($\widetilde{X}_9[0] = \widetilde{\RK}_9[0] = S^{-1}(u_R)$).
  Enforcing $\lk{\widehat{X}_9[0]} = 0$ sets $X_9[0] = S^{-1}(u_R)$ and $Y_9[0] = u_R$.
  This cancels $\widetilde{V}_9^{(0)} = \widetilde{\RK}_{10}^{(0)} = v(u_R)$, rendering Round~$10$ completely Red-inactive ($\Delta X_{10} = \dots = \Delta V_{10} = 0$).
  This table-enforced condition is marked $\mathsf{0}^*$ in Fig.~\ref{fig:trail14r}.
  Consequently, Round~$11$ is active only in row~$0$ ($X_{11}[0,4,8,12]$).
  Forward from Round~$11$, computing the single output byte $Z_{13}[3] = Y_{13}[15] = S(X_{13}[15])$ requires only $X_{13}[15]$, Column~$3$ of $Z_{12}$ ($X_{12}[1,6,11,12]$), and the four row-$0$ bytes $X_{11}[0,4,8,12]$ (plus four forward key-schedule S-boxes $\RK_{11}[12], \RK_{12}[12,15], \RK_{13}[12]$).

  \item \textbf{Five backward zero-Blue conditions collapsing Round~$2$ to one column.}
  Backward from Round~$4$, $\Delta V_3 = \Delta \RK_4$ collapses under $\IMC$ to row~$0$ of $Z_3$ ($Z_3[0,4,8,12]$).
  Fixing all five outer zero-Blue conditions
  \begin{equation}
    F_0 \;=\; \bigl\{\lk{\widehat{Z}_3[0]},\, \lk{\widehat{Z}_3[4]},\, \lk{\widehat{Z}_3[8]},\, \lk{\widehat{Z}_3[12]},\, \lk{\widehat{\RK}_3[12]}\bigr\} \;=\; 0^5
    \label{eq:f5-14r}
  \end{equation}
  renders all four Round-$3$ active S-boxes pure Red and cancels Columns~$1$, $2$, and~$3$ of $V_2$ identically ($\Delta V_2[4..15] = 0$).
  Because $\lk{\widehat{Z}_3[12]} = \lk{\widehat{\RK}_3[12]} = 0$, the byte $V_2[12] = X_3[12] \xor \RK_3[12] = 0$ is constant (Gray in Fig.~\ref{fig:trail14r}).
  Hence Round~$2$ has only four active S-boxes ($Z_2[0..3]$, i.e., $Y_2[0,5,10,15]$).
  Backward to $X_0[3] = S^{-1}(Z_0[7])$, only $Z_0[7]$, four Round-$1$ S-boxes ($Z_1[1,4,11,14]$), and four Round-$2$ S-boxes ($Z_2[0..3]$) enter the matching path (plus four backward key-schedule S-boxes $\RK_4[12..15]$).

  \item \textbf{Direct feed-forward matching at byte~$3$.}
  Forward $Z_{13}[3] = Y_{13}[15]$, key sum $\RK_{\mathrm{FF}}[3] = \RK_0[3] \xor \RK_{14}[3]$, and backward $X_0[3]$ meet directly across the feed-forward relation~\eqref{eq:ff-dm} at byte~$3$:
  \begin{equation}
    \sigma_{256}^{(14)} \;=\; Z_{13}[3] \xor \RK_{\mathrm{FF}}[3] \xor X_0[3] \;=\; H[3].
    \label{eq:match256-14r}
  \end{equation}
  Because both $Z_{13}[3] = S(X_{13}[15])$ and $X_0[3] = S^{-1}(Z_0[7])$ are outputs of Red-active S-boxes ($\widehat{Z}_{13}[3] = \widehat{X}_0[3] = 0$),~\eqref{eq:match256-14r} separates into a single-byte Blue quantity and a Red quantity:
  \begin{align}
    \widehat{\sigma}_{256}^{(14)} &= \widehat{\RK}_{\mathrm{FF}}[3] = \widehat{\RK}_0[3] \xor \widehat{\RK}_{14}[3], \nonumber\\
    \widetilde{\sigma}_{256}^{(14)} &= \widetilde{Y}_{13}[15] \xor \widetilde{\RK}_0[3] \xor \widetilde{\RK}_{14}[3] \xor \widetilde{X}_0[3],
    \label{eq:sep14r}
  \end{align}
  with matching condition $\widehat{\sigma}_{256}^{(14)} = \widetilde{\sigma}_{256}^{(14)} \xor H[3]$.
\end{enumerate}

In total, $|U| = 36$ Red-active S-boxes enter~\eqref{eq:sep14r}: $10$ pure-Red or zero-Blue S-boxes ($X_5[0,8]$, $Y_7[0,4]$, $\RK_3[12]$, $Z_3[0,4,8,12]$, $X_9[0]$, of which $Z_3[4,8,12]$ and $X_9[0]$ cancel analytically via the zero-Blue conditions, leaving $32$ evaluated S-boxes) and $26$ Blue-dependent S-boxes in $U_B$:
\begin{align*}
  U_B = \bigl\{&\RK_4[12..15],\, \RK_{11}[12],\, \RK_{12}[12,15],\, \RK_{13}[12],\, X_{11}[0,4,8,12], \\
               &X_{12}[1,6,11,12],\, X_{13}[15],\, Z_2[0..3],\, Z_1[1,4,11,14],\, Z_0[7]\bigr\}.
\end{align*}
There is no circular dependency among the six zero-Blue conditions: no S-box canceled by these conditions feeds into any of the six constrained bytes.

\subsection{Guess-and-Determine Enumeration}
\label{sec:aes256-14r-solver}

Following Table~\ref{tab:gd-notation}, we partition the $44$-byte Blue basis into $F_0 = 0^5$, $23$ free outer fixed bytes $f_{\mathrm{free}}$, and $15$ guessed Blue bytes $\mathbf{b} \in \F_{2^8}^{15}$.
One remaining Blue byte $x := X_8[0]$ is solved via table lookup to enforce $\lk{\widehat{X}_9[0]} = 0$, and $\widehat{\tau} \in \F_{2^8}^{14}$ has $m = 14$ bytes:
\begin{align}
  F_0 &= \bigl\{\lk{\widehat{Z}_3[0,4,8,12]},\, \lk{\widehat{\RK}_3[12]}\bigr\}, \qquad \text{inner condition: } \lk{\widehat{X}_9[0]} = 0, \nonumber\\
  f_{\mathrm{free}} &= \bigl\{\gy{\widehat{\RK}_4[12..15]},\, \gy{\widehat{Z}_2[1,3]},\, \gy{\widehat{V}_2[3]},\, \gy{\widehat{Z}_0[7]},\, \gy{\widehat{V}_0[8]},\, \gy{\widehat{\RK}_5[8]},\, \gy{\RK_5[1,15]},\, \gy{\RK_7[11]}, \nonumber\\
                    &\qquad \gy{X_5[3,5,12]},\, \gy{Y_5[13]},\, \gy{Y_6[9]},\, \gy{X_7[5]},\, \gy{Z_4[1,15]},\, \gy{X_4[3]},\, \gy{\widehat{V}_3[14]}\bigr\}, \nonumber\\
  \mathbf{b} &= \bigl(\gr{X_6[12]},\, \gr{\widehat{\RK}_6[0]},\, \gr{X_5[6]},\, \gr{Y_7[3]},\, \gr{X_6[11]},\, \gr{\widehat{V}_5[3]},\, \gr{\widehat{\RK}_8[3]},\, \gr{\widehat{V}_5[10]}, \nonumber\\
              &\qquad \gr{X_4[7]},\, \gr{\widehat{\RK}_6[3]},\, \gr{\widehat{\RK}_6[8]},\, \gr{X_5[7]},\, \gr{X_5[10]},\, \gr{Y_7[1]},\, \gr{Y_5[11]}\bigr), \label{eq:aes256-14r-seeds}\\
  \widehat{\tau} &= \bigl(\rd{\widehat{\RK}_{11}[12]},\, \rd{\widehat{\RK}_{12}[12]},\, \rd{\widehat{X}_{11}[0,4,8,12]},\, \rd{\widehat{X}_{12}[1,6,11,12]},\, \rd{\widehat{Z}_1[1,4,11,14]}\bigr). \nonumber
\end{align}
Because $15$ bytes of $\mathbf{b}$ yield $2^{120}$ expected Blue solutions on the constrained subspace, a \emph{single} outer slice ($f_{\mathrm{free}}$ fixed) combined with $2^8$ Red values $u_R$ tests $2^{128}$ distinct $(P, K)$ inputs.
Moreover, $23$ bytes of $f_{\mathrm{free}}$ remain free to sample additional slices if desired.

\paragraph{Cross-Round Linear Eliminations.}
Before solving for $x = X_8[0]$, local propagation stalls on Columns~$1$ and~$2$ of Rounds~$3$--$6$ because $Y_5[9] = Z_5[5]$ depends on $x$.
Using the \AESc{} key-schedule identities $\widehat{\RK}_4^{(1)} \xor \RK_6^{(1)} = \widehat{\RK}_6^{(0)}$ and $\widehat{\RK}_4^{(1)} \xor \widehat{\RK}_4^{(2)} = \widehat{\RK}_6^{(0)} \xor \widehat{\RK}_6^{(2)}$ eliminates $\widehat{\RK}_4^{(1)}, \widehat{\RK}_4^{(2)}, \RK_6^{(1)}$ directly in the Blue part:
\begin{align}
  \MC\bigl(\widehat{Z}_3^{(1)} \xor Z_5^{(1)}\bigr) &= X_4^{(1)} \xor X_6^{(1)} \xor \widehat{\RK}_6^{(0)}, \label{eq:d35-c1}\\
  \MC\bigl(\widehat{Z}_3^{(1)} \xor \widehat{Z}_3^{(2)}\bigr) &= X_4^{(1)} \xor X_4^{(2)} \xor \widehat{\RK}_6^{(0)} \xor \widehat{\RK}_6^{(2)}. \label{eq:d33-c12}
\end{align}
Because $Z_3[5] \xor Y_5[9]$ enters~\eqref{eq:d35-c1} as a single combined unknown, eliminating it together with $\widehat{V}_3^{(0)}$ resolves $S(\RK_5[14])$, $X_6[6]$, $Z_3[1]$, $Z_3[6]$, and $X_6[7]$ completely independently of $x = X_8[0]$ (Steps~6--7).

\paragraph{Precomputed Root Table.}
Once Steps~2--7 determine all $x$-independent bytes from $(F_0 = 0, f_{\mathrm{free}}, \mathbf{b})$, tracing $x := X_8[0]$ forward to $\widehat{X}_9[0] = V_8[0] \xor \widehat{\RK}_9[0]$ crosses \emph{exactly nine} pure-Blue S-boxes:
{\small
\begin{align}
  e_1 &= S(x) = Y_8[0], &
  e_2 &= S^{-1}(x \xor c_2) = \RK_7[13], \nonumber\\
  e_3 &= S(e_2 \xor c_3) = Y_5[9], &
  e_4 &= S(e_2 \xor c_4) = Y_7[13], \nonumber\\
  e_5 &= S(e_3 \xor c_5) = Y_8[15], &
  e_6 &= S(e_3 \xor e_4 \xor c_6) = Y_8[10], \nonumber\\
  e_7 &= S(x \xor \hex{03}\,e_3 \xor c_7) = S(\RK_8[12]), &
  e_8 &= S(e_2 \xor c_8) = Y_7[9], \nonumber\\
  e_9 &= S(\hex{02}\,e_3 \xor \hex{02}\,e_8 \xor c_9) = Y_8[5]. & & \label{eq:9sb-chain}
\end{align}
}
The sixth zero-Blue condition $\widehat{X}_9[0](x) = 0$ reduces to the exact univariate identity
\begin{equation}
  \widehat{X}_9[0](x) \;=\; c_0 \xor \hex{02}\,e_1 \xor e_5 \xor e_6 \xor e_7 \xor \hex{03}\,e_9 \;=\; 0,
  \label{eq:9byte-x9}
\end{equation}
whose nine byte parameters $(c_2, \dots, c_9, c_0) \in \F_{2^8}^9$ are direct $x$-free linear combinations of bytes deduced in Steps~2--7 (zero extra S-boxes and zero dependence on $H$):
{\footnotesize
\begin{align}
  c_2 &= \widehat{V}_7[0] \xor \gr{\widehat{\RK}_6[0]} \xor \hex{08}, \qquad c_3 = \RK_5[13] \xor \RK_7[5] \xor V_4[9], \qquad c_4 = V_6[13], \nonumber\\
  c_5 &= V_7[15] \xor \RK_6[15] \xor \widehat{\RK}_6[11] \xor \gr{\widehat{\RK}_8[3]} \xor X_6[7] \xor \hex{03}\,Y_5[4] \xor Y_5[14] \xor \hex{02}\,Y_5[3], \nonumber\\
  c_6 &= Y_7[8] \xor \hex{02}\,Y_7[2] \xor \hex{03}\,Y_7[7] \xor \widehat{\RK}_6[10] \xor \widehat{\RK}_8[2] \nonumber\\
      &\qquad \xor X_6[6] \xor Y_5[4] \xor \hex{02}\,Y_5[14] \xor \hex{03}\,Y_5[3], \nonumber\\
  c_7 &= \RK_6[12] \xor \gr{\widehat{\RK}_6[8]} \xor \widehat{V}_7[0] \xor X_6[4] \xor \hex{02}\,Y_5[4] \xor Y_5[14] \xor Y_5[3], \nonumber\\
  c_8 &= V_6[9] \xor \RK_5[13], \qquad c_0 = \widehat{\RK}_7[0], \nonumber\\
  c_9 &= \hex{03}\,Y_7[14] \xor \gr{Y_7[3]} \xor \widehat{\RK}_8[1] \xor X_6[5] \xor Y_5[4] \xor \hex{03}\,Y_5[14] \xor Y_5[3].
  \label{eq:9params}
\end{align}
}
Precomputing once (offline, independently of $H$ and $f_{\mathrm{free}}$) a table $\mathcal{T}$ storing all roots $x \in \F_{2^8}$ of~\eqref{eq:9byte-x9} for every $(c_2,\dots,c_9,c_0) \in \F_{2^8}^9$ requires $2^{72}$ entries ($2^{-48} M \ll M = 2^{120}$).
Here $\mathcal{T}$ stores all valid roots per key under standard Poisson multiplicity (omitting multi-root list overhead per Sect.~\ref{sec:notation}).
Because $c_0$ enters~\eqref{eq:9byte-x9} linearly, sweeping only $(c_2,\dots,c_9, x) \in \F_{2^8}^9$ populates $\mathcal{T}$ in $9 \times 2^{72} / 276 \approx 2^{67.1}$ encryption equivalents.
For each $\mathbf{b}$, querying $\mathcal{T}[c_2,\dots,c_9,c_0]$ returns all valid roots $x = X_8[0]$ in one table access with Poisson($1$) multiplicity (mean $1.00$ root per $\mathbf{b}$).
Every subsequent step from $x = X_8[0]$ to $(\mathbf{x}, \widehat{\tau}, \widehat{\sigma}_{256}^{(14)})$ is purely local ($91$ S-boxes, zero non-local eliminations).

\begin{figure}[p]
\centering
\resizebox{!}{0.80\textheight}{%
\includegraphics{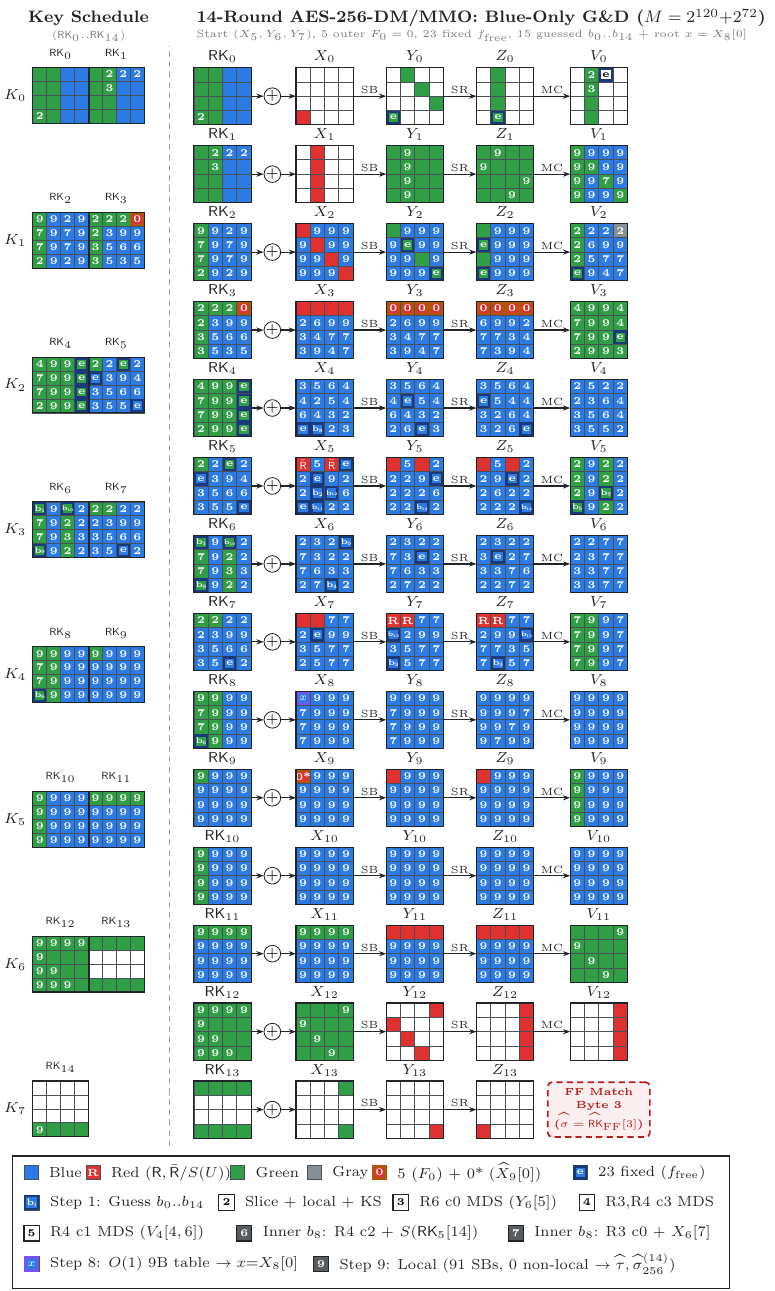}%
}
\caption{Blue-only guess-and-determine enumeration (Steps~1--9) for full $14$-round \AESc{}-\DM{}/\MMO{} (Table~\ref{tab:blue-eqs-14r}).}
\label{fig:solver14r}
\end{figure}

\paragraph{Red-Phase Evaluation.}
Fig.~\ref{fig:solver14r} shows the complete 9-step Blue-only deduction, and Table~\ref{tab:blue-eqs-14r} lists all explicit byte-level equations.
Ordering $b_8 = X_4[7]$ innermost moves Steps~2--5 outside the innermost loop ($45/256 \approx 0.18$ S-boxes amortized), leaving $24$ S-boxes before the table lookup (Steps~6--7) and $91$ S-boxes after it (Step~9), totaling $115$ S-boxes ($115/276 \approx 0.4167$ full $14$-round encryptions).
As shown in Table~\ref{tab:red-eqs-14r}, all $12$ non-$\widehat{\tau}$ bytes in $U_B$ depend only on $f_{\mathrm{free}}$.
Red recovery $R_1$ runs once per outer slice ($0$ S-boxes) and requires \emph{zero} per-bucket evaluations.
Dynamic Red evaluation $R_2(\widehat{\tau}, u_R)$ requires only $18$ S-boxes ($18/276 \approx 0.0652$ encryptions).

\begin{table}[!htbp]
\centering
\caption{Blue-only guess-and-determine equations for Steps~1--9 of full $14$-round \AESc{}-\DM{}/\MMO{} (Fig.~\ref{fig:solver14r}).}
\label{tab:blue-eqs-14r}
\footnotesize
\setlength{\tabcolsep}{4pt}
\renewcommand{\arraystretch}{1.18}
\begin{tabular}{|>{\raggedleft\arraybackslash}p{1.6em}|>{\raggedright\arraybackslash}p{\dimexpr\textwidth-1.6em-4\tabcolsep-1.2pt\relax}|}
\hline
1. & Fix $F_0 = (\lk{\widehat{Z}_3[0,4,8,12]}, \lk{\widehat{\RK}_3[12]}) = 0^5$, $f_{\mathrm{free}} \in \F_{2^8}^{23}$, and guess $\mathbf{b} \in \F_{2^8}^{15}$ of~\eqref{eq:aes256-14r-seeds} ($x = X_8[0]$ left for Step~8). \\ \hline
2. & \textbf{Outer-slice precomputation (14 SBs) + direct local propagation (21 SBs) + 2 KS identities:} \\
   & $\RK_1[8] = \gy{\widehat{V}_0[8]}$, \quad $\widehat{\RK}_5[0] = \gy{\widehat{\RK}_5[8]} \xor \RK_1[8]$, \quad $\widehat{V}_2[0] = \widehat{\RK}_3[0] = \widehat{\RK}_5[0]$ \\
   & $\widehat{V}_2[1] = \hex{04}\,\widehat{V}_2[0] \xor \hex{07}\,\gy{\widehat{V}_2[3]} \xor \hex{09}\,\gy{\widehat{Z}_2[1]} \xor \hex{0b}\,\gy{\widehat{Z}_2[3]}$ \\
   & $\RK_2[8] = \gr{\widehat{\RK}_6[0]} \xor \gr{\widehat{\RK}_6[8]}$, \quad $\RK_2[11] = \gr{\widehat{\RK}_6[3]} \xor \widehat{\RK}_6[11]$ \\
   & Direct local propagation: $\bl{\mathbf{X_5[1,2,11,13,15]}}$, $\bl{\mathbf{Y_6[0,3,8,11..13,15]}}$, $\bl{\mathbf{Y_7[5]}}$, $\widehat{V}_2[2]$, $Z_3[13]$, $X_3[1]$. \\ \hline
3. & $Y_6[5] = Y_6[0] \xor \hex{b9}\,Y_6[15] \xor \hex{68}\,V_6[0] \xor \hex{d1}\,V_6[1]$ \\
   & Local (11 SBs) $\to \bl{\mathbf{Y_6[4,5,10,14]}}$, $\bl{\mathbf{Y_7[2]}}$, $V_6[2,3]$, $X_6[4,5,10,14]$, $\RK_7[2,3]$, $\RK_3[11] = \RK_7[3] \xor \gy{\RK_7[11]}$, $X_3[2]$, $Z_3[10]$. \\
\hline
\end{tabular}
\end{table}

\begin{table}[!htbp]
\centering
\caption{Red-phase evaluation for full $14$-round \AESc{}-\DM{}/\MMO{}: recovery $R_1$, outer-slice precomputation, and $R_2(\widehat{\tau}, u_R)$.}
\label{tab:red-eqs-14r}
\footnotesize
\setlength{\tabcolsep}{4pt}
\renewcommand{\arraystretch}{1.18}
\begin{tabular}{|>{\raggedright\arraybackslash}p{2.0cm}|>{\raggedright\arraybackslash}p{\dimexpr\textwidth-2.0cm-4\tabcolsep-1.2pt\relax}|}
\hline
\multicolumn{2}{|>{\raggedright\arraybackslash}p{\dimexpr\textwidth-2\tabcolsep-0.8pt\relax}|}{\textbf{Part A --- Red Input Recovery $R_1$ (0 SBs in slice, none per bucket):}} \\ \hline
Slice & $\RK_1[8] = \gy{\widehat{V}_0[8]}$, \quad $\widehat{\RK}_5[0] = \gy{\widehat{\RK}_5[8]} \xor \RK_1[8]$, \quad $\widehat{V}_2[0] = \widehat{\RK}_3[0] = \widehat{\RK}_5[0]$ \\
      & $\widehat{\RK}_{12}[15] = \gy{\widehat{\RK}_4[15]}$, \quad $\widehat{\RK}_{13}[12] = \gy{\widehat{\RK}_5[8]} \xor \lk{\widehat{\RK}_3[12]}$ \\
      & $\widehat{X}_{13}[15] = \widehat{\RK}_{13}[15] = \gy{\RK_5[15]}$ (since $\widehat{V}_{12}[15] = 0$) \\
      & $\widehat{V}_2[1] = \hex{04}\,\widehat{V}_2[0] \xor \hex{07}\,\gy{\widehat{V}_2[3]} \xor \hex{09}\,\gy{\widehat{Z}_2[1]} \xor \hex{0b}\,\gy{\widehat{Z}_2[3]}$ \\
      & $\widehat{V}_2[2] = \hex{c0}\,\gy{\widehat{Z}_2[1]} \xor \hex{9a}\,\widehat{V}_2[0] \xor \hex{ec}\,\widehat{V}_2[1] \xor \hex{b7}\,\gy{\widehat{V}_2[3]}$ \\
      & $\widehat{Z}_2[0,2] = \IMC_{0,2}(\widehat{V}_2[0..2], \gy{\widehat{V}_2[3]})$ \\ \hline
Bucket & None. All remaining $14$ bytes of $U_B$ are directly given by $\widehat{\tau}$. \\
\hline
\end{tabular}
\end{table}

\subsection{Attack Procedure and Complexity}
\label{sec:aes256-14r-comp}

Algorithm~\ref{algnum:14r256} (Fig.~\ref{alg:14r256}) specifies the online attack on full $14$-round \AESc{}-\DM{}/\MMO{}, and Table~\ref{tab:cost14r} details the S-box count for a single outer slice ($2^{128}$ tested $(P, K)$ inputs).
Blue enumeration takes $0.4173$ encryptions ($24 + 91 = 115$ inner S-boxes plus $0.18$ amortized), per-bucket $R_1$ costs $0$, Red evaluation $R_2$ takes $0.0652$ encryptions ($18$ S-boxes), and candidate verification takes at most $1.0000$ encryption.
Testing $2^{128}$ distinct inputs in one slice costs $T_1 \approx 1.4825 \cdot 2^{120} \approx 2^{120.6}$ ($1 - e^{-1}$ success probability, giving $T_2 \approx 2^{125.3}$ for unpadded two-block \DM{}).
Peak memory is $M = 2^{120}$ entries plus the one-time $2^{72}$-entry precomputed table.

\begin{figure}[t]
\hrule
\vspace{3pt}
\algtitle{algnum:14r256}{Full 14-Round \AESc{}-\DM{} / \MMO{} Pseudo-Preimage Attack}
\vspace{2pt}
\hrule
\vspace{3pt}
\begin{footnotesize}
\noindent\textbf{Offline (once, independent of $H$):} Build the $2^{72}$-entry precomputed table $\mathcal{T}[c_2,\dots,c_9,c_0]$ of~\eqref{eq:9byte-x9}.\par
\noindent\textbf{Input:} Target digest $H \in \F_{2^8}^{16}$. \quad \textbf{Output:} Pair $(P, K)$ with $E_K(P) \xor P = H$.
\begin{enumerate}
  \item \textbf{for} fresh outer slices $f_{\mathrm{free}} \in \F_{2^8}^{23}$ (with $F_0 = 0^5$, $1$ slice covers $2^{128}$ pairs) \textbf{do}
  \item \quad Run outer-slice Blue, $R_1$, and the $256$-entry precomputed Red table (Tables~\ref{tab:blue-eqs-14r}--\ref{tab:red-eqs-14r}), and clear $\mathcal{L}$.
  \item \quad \textbf{for each} outer $14$-byte assignment $\mathbf{b} \setminus \{b_8\} \in \F_{2^8}^{14}$ \textbf{do}
  \item \quad\quad Execute Steps~2--5 of Table~\ref{tab:blue-eqs-14r} ($45$ S-boxes).
  \item \quad\quad \textbf{for each} $b_8 = X_4[7] \in \F_{2^8}$ \textbf{do}
  \item \quad\quad\quad Execute Steps~6--7 ($24$ S-boxes) and form $(c_2,\dots,c_9,c_0)$ via~\eqref{eq:9params} (reusing Steps~2--7 intermediates).
  \item \quad\quad\quad \textbf{for each} root $x = X_8[0] \in \mathcal{T}[c_2,\dots,c_9,c_0]$ (expected $1$ root) \textbf{do}
  \item \quad\quad\quad\quad Execute Step~9 ($91$ S-boxes) to obtain $(\mathbf{x}, \widehat{\tau}, \widehat{\sigma}_{256}^{(14)})$ and append $\mathbf{x}$ to $\mathcal{L}[\widehat{\tau}, \widehat{\sigma}_{256}^{(14)}]$.
  \item \quad \textbf{for each} nonempty bucket index $\widehat{\tau}$ in $\mathcal{L}$ ($\le 2^{112}$ buckets) \textbf{and each} $u_R \in \F_{2^8}$ \textbf{do}
  \item \quad\quad Evaluate $\widetilde{\sigma}_{256}^{(14)}(\widehat{\tau}, u_R)$ via Table~\ref{tab:red-eqs-14r} Part~C ($18$ S-boxes).
  \item \quad\quad \textbf{for each} $\mathbf{x} \in \mathcal{L}[\widehat{\tau}, \widetilde{\sigma}_{256}^{(14)} \xor H[3]]$ \textbf{do}
  \item \quad\quad\quad Set the Red starting bytes~\eqref{eq:curve14r}, expand $(X_5, Y_6, Y_7)$ bidirectionally to $(P, C, K)$ (checking $C \xor P = H$ as a secondary filter), and return $(P, K)$ if $C \xor P = H$.
\end{enumerate}
\end{footnotesize}
\vspace{1pt}
\hrule
\caption{Pseudo-preimage attack procedure for full $14$-round \AESc{}-\DM{}/\MMO{}.}
\label{alg:14r256}
\end{figure}

\begin{table}[t]
\centering
\caption{Operation counts per outer slice for full $14$-round \AESc{}-\DM{}/\MMO{} ($2^{128}$ pairs, $M = 2^{120}$).}
\label{tab:cost14r}
\footnotesize
\setlength{\tabcolsep}{3.0pt}
\renewcommand{\arraystretch}{1.12}
\begin{tabular}{@{}lcccc@{}}
\toprule
Phase & S-Boxes & Unit Cost & Count / Slice & Total ($T_1$) \\
\midrule
Full $14$-round \AESc{} enc.            & $276$     & $1.0000$    & ---           & Reference unit \\
\midrule
Offline table $\mathcal{T}$             & $9$       & $0.0326$    & $2^{72}$      & $2^{67.1}$ (once) \\
Outer-slice precomp.\ ($B, R_1, R_2$)   & $3{,}598$ & $13.0362$   & $1$           & $\approx 0.0000$ \\
Outer $\mathbf{b}\!\setminus\!\{b_8\}$ (Steps~2--5) & $45$ & $0.1630$ & $2^{112}$  & $0.0006$ \\
Inner $b_8$ pre-table +~\eqref{eq:9params} & $24$   & $0.0870$    & $2^{120}$     & $0.0870$ \\
Inner post-table (Step~9)               & $91$      & $0.3297$    & $2^{120}$     & $0.3297$ \\
Per-bucket recovery ($R_1$)             & $0$       & $0.0000$    & $\le 2^{112}$ & $0.0000$ \\
Red evaluation ($R_2$)                  & $18$      & $0.0652$    & $\le 2^{120}$ & $\le 0.0652$ \\
Candidate expand and check              & $\le 276$ & $\le 1.0000$& $2^{120}$     & $\le 1.0000$ \\
\midrule
\multicolumn{4}{@{}l}{\textbf{Total / slice ($2^{128}$ pairs, $T_1 \approx 2^{120.6}$)}} & \textbf{$\approx 1.4825$} \\
\bottomrule
\multicolumn{5}{@{}p{0.96\textwidth}@{}}{\scriptsize Costs follow Sect.~\ref{sec:notation} (S-box counting; linear operations omitted).} \\
\end{tabular}
\end{table}

\begin{remark}[Low-Memory Variants]
Two immediate variants reuse the same $14$-round characteristic (Fig.~\ref{fig:trail14r}), six zero-Blue conditions, nonlinear relation~\eqref{eq:curve14r}, and byte-$3$ matching~\eqref{eq:match256-14r} without any offline lookup table.
First, scanning~\eqref{eq:9byte-x9} directly over all $256$ values of $x = X_8[0]$ eliminates $\mathcal{T}$ at $9 \times 256 / 276 \approx 8.348$ extra encryptions per $\mathbf{b}$.
This gives $T_1 \approx 9.83 \cdot 2^{120} \approx 2^{123.3}$ ($T_2 \approx 2^{126.6}$) and $M = 2^{120}$.
Second, moving $\widehat{\RK}_{12}[12]$ out of $\widehat{\tau}$ into the outer-slice fixed basis shrinks the bucket index from $m = 14$ to $m = 13$ bytes and cuts peak memory by $2^8$ to $M = 2^{112}$.
Concretely, we choose the $24$ free outer bytes $f_{\mathrm{free}}$ as $\gy{\widehat{\RK}_4[12..14]}$, $\gy{\widehat{\RK}_5[0]}$, $\gy{\widehat{\RK}_{12}[15]}$, $\gy{\widehat{V}_2[1,2]}$, $\gy{\widehat{Z}_2[2]}$, $\gy{\widehat{V}_0[6,11]}$, $\gy{\widehat{Z}_0[7]}$, $\gy{\RK_5[12,15]}$, $\gy{\RK_6[14]}$, $\gy{\RK_{11}[13]}$, $\gy{X_4[7,14]}$, $\gy{Z_4[3,5]}$, $\gy{X_5[6,12]}$, $\gy{V_5[15]}$, $\gy{V_6[0]}$, and $\gy{X_7[5]}$.
This fixes $\widehat{\RK}_{12}[12] = \gy{\widehat{\RK}_4[12]} \xor S(\gy{\RK_{11}[13]}) \xor \hex{20}$ once per outer slice.
We enumerate the remaining $14$ guessed Blue bytes $\mathbf{b}$ ($\gr{\RK_3[5]}$, $\gr{X_4[5]}$, $\gr{Z_4[14]}$, $\gr{X_5[4,13]}$, $\gr{Y_5[2,7,14]}$, $\gr{X_6[0,11,12]}$, $\gr{\RK_7[3]}$, $\gr{Y_7[2]}$, $\gr{\widehat{Z}_0[13]}$), running $29$ inner pre-scan S-boxes.
Enforcing $\lk{\widehat{X}_9[0]} = 0$ online then uses a closed-form $16$-S-box scan over $x = Y_7[13] \in \F_{2^8}$ ($4{,}096/276 = 14.841$ encryptions), followed by purely local $88$-S-box completion (zero non-local eliminations) and $16$-S-box per-bucket Red evaluation $R_2$.
Repeating across $2^8$ outer slices tests $2^{128}$ distinct inputs in expected time $T_1 \approx 16.322 \cdot 2^{120} \approx 2^{124.0}$ ($T_2 \approx 2^{127.0}$) and memory $M = 2^{112}$ entries, without auxiliary lookup tables.
\end{remark}

\section{Preimage Attacks on 9-Round \AESa{}}
\label{sec:aes128-9r}

This section presents classical MITM preimage attacks on $9$-round \AESa{} in \DM{}/\MMO{} (Sect.~\ref{sec:aes128-dm}) and \MP{} (Sect.~\ref{sec:aes128-mp}).
Both attacks start from the two-round bijective initial structure $(X_4, Y_5) \in \F_{2^8}^{32}$, which recovers $\RK_5$ via
\begin{equation}
  \RK_5 \;=\; \MC(\SR(\SB(X_4))) \xor \ISB(Y_5),
  \label{eq:dis2-128-rk5}
\end{equation}
expands $\RK_5$ bidirectionally to $\RK_0..\RK_9$ ($K = \RK_0$), and decrypts backward from $X_4$ to $P = X_0 \xor \RK_0$ independently of $H$.

\subsection{9-Round \AESa{}-\DM{} and \AESa{}-\MMO{}}
\label{sec:aes128-dm}

\begin{figure}[p]
\centering
\resizebox{!}{0.80\textheight}{%
\includegraphics{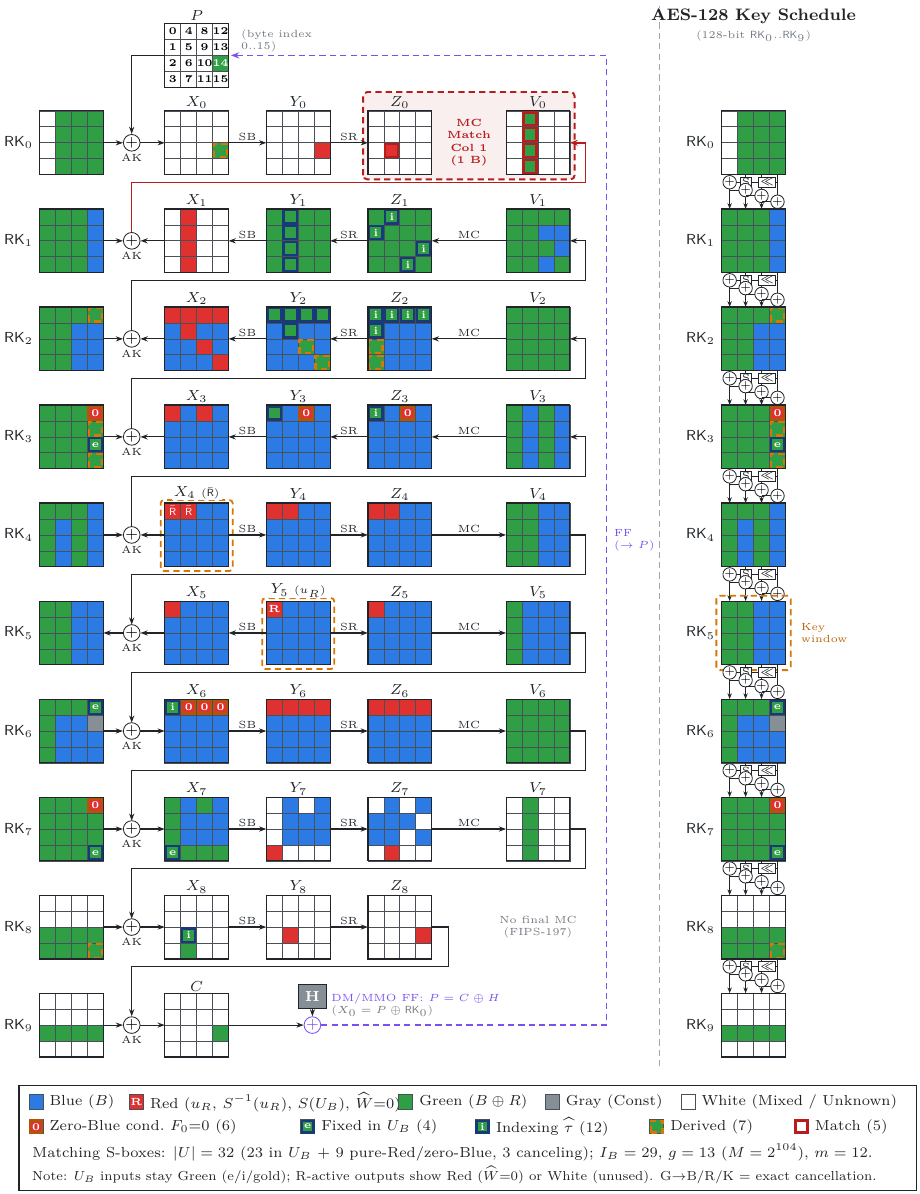}%
}
\caption{MITM characteristic for $9$-round \AESa{}-\DM{}/\MMO{} starting from $(X_4, Y_5)$ with Round-$0$ Column-$1$ matching.}
\label{fig:trail128dm}
\end{figure}

\paragraph{MITM Characteristic.}
Fig.~\ref{fig:trail128dm} shows our $9$-round \AESa{}-\DM{}/\MMO{} characteristic with the three-byte nonlinear Red relation
\begin{equation}
  X_4[0] = X_4[4] = S^{-1}(u_R), \qquad Y_5[0] = u_R, \qquad u_R \in \F_{2^8},
  \label{eq:curve128dm}
\end{equation}
leaving $I_B = 32 - 3 = 29$ free Blue starting bytes $\mathbf{x} \in \F_{2^8}^{29}$.
With $\Delta_A = S^{-1}(u_R) \xor \hex{52}$ and $v(u_R) = (\hex{02}\,u_R, u_R, u_R, \hex{03}\,u_R)^\top$, the nonlinear relation~\eqref{eq:curve128dm} and six zero-Blue conditions
\begin{equation}
  F_0^{\mathrm{DM}} \;=\; \bigl\{\lk{\widehat{Z}_3[8]},\, \lk{\widehat{X}_6[4,8,12]},\, \lk{\widehat{\RK}_3[12]},\, \lk{\widehat{\RK}_7[12]}\bigr\} \;=\; 0^6
  \label{eq:flock-128dm}
\end{equation}
govern both directions:
\begin{enumerate}
  \item \textbf{Forward cancellation through Rounds~$5$--$8$ to $Z_0[6]$.}
  From~\eqref{eq:dis2-128-rk5}, $\Delta \RK_5^{(0)} = v(u_R) \xor (\Delta_A,0,0,0)^\top$ and $\Delta \RK_5^{(1)} = v(u_R)$, while $\Delta V_5^{(0)} = v(u_R)$ leaves only row~$0$ active in Round~$6$ ($\Delta X_6[0,4,8,12]$).
  Fixing $\lk{\widehat{X}_6[4,8,12]} = 0$ cancels three bytes of Round~$6$ into pure Red (restricting Round~$7$ to eight active bytes $X_7[0..3,7,8,11,15]$), while $\lk{\widehat{\RK}_7[12]} = 0$ keeps $S(\RK_7[12])$ pure Red in the Round-$8$ key schedule.
  Forward across $P = C \xor H$ and $X_0 = P \xor \RK_0$, computing the single match byte $Z_0[6] = Y_0[14] = S(X_0[14])$ depends only on $X_0[14]$, $X_8[6]$, $X_7[3]$, and $X_6[0]$ (plus key-schedule S-boxes $\RK_6[12], \RK_7[12,15], \RK_8[15]$).

  \item \textbf{Backward cancellation to $V_0[4..7]$.}
  Backward from $X_4$, $\Delta \RK_4$ leaves only two active bytes in Round~$3$ ($Z_3[0,8]$).
  Fixing $\lk{\widehat{Z}_3[8]} = 0$ and $\lk{\widehat{\RK}_3[12]} = 0$ collapses Round~$2$ to seven active S-boxes ($Z_2[0..4,8,12]$) and Round~$1$ backward into $V_0[4..7]$ to four S-boxes ($Z_1[1,4,11,14]$).
  Together, $\lk{\widehat{\RK}_3[12]} = \lk{\widehat{\RK}_7[12]} = 0$ force $\RK_6[13] = S^{-1}(\hex{40}) = \hex{72}$ to be constant Gray.

  \item \textbf{Round-0 Column-1 matching.}
  Forward $Z_0[6]$ and backward $V_0[4..7]$ meet via row~$2$ of $\IMC$ on Column~$1$:
  \begin{equation}
    \sigma_{128}^{\mathrm{DM}} \;=\; Z_0[6] \xor \hex{0d}\,V_0[4] \xor \hex{09}\,V_0[5] \xor \hex{0e}\,V_0[6] \xor \hex{0b}\,V_0[7] \;=\; 0.
    \label{eq:match128dm}
  \end{equation}
  Because $Z_0[6] = S(X_0[14])$ and $X_1[4..7]$ are all Red-active S-box outputs ($\widehat{Z}_0[6] = \widehat{X}_1[4..7] = 0$),~\eqref{eq:match128dm} separates cleanly as
  \begin{align}
    \widehat{\sigma}_{128}^{\mathrm{DM}} &= \hex{0d}\,\widehat{\RK}_1[4] \xor \hex{09}\,\widehat{\RK}_1[5] \xor \hex{0e}\,\widehat{\RK}_1[6] \xor \hex{0b}\,\widehat{\RK}_1[7], \nonumber\\
    \widetilde{\sigma}_{128}^{\mathrm{DM}} &= \widetilde{Z}_0[6] \xor \hex{0d}\,\widetilde{V}_0[4] \xor \hex{09}\,\widetilde{V}_0[5] \xor \hex{0e}\,\widetilde{V}_0[6] \xor \hex{0b}\,\widetilde{V}_0[7].
    \label{eq:sep128dm}
  \end{align}
\end{enumerate}
In total, $|U| = 32$: $9$ pure-Red or zero-Blue S-boxes ($X_4[0,4]$, $Y_5[0]$, $\RK_3[12]$, $\RK_7[12]$, $Z_3[8]$, $X_6[4,8,12]$, of which $X_6[4,8,12]$ cancel analytically, leaving $29$ evaluated S-boxes) and $23$ Blue-dependent S-boxes in $U_B$:
\begin{align*}
  U_B = \bigl\{&\RK_2[12],\, \RK_3[13..15],\, \RK_6[12],\, \RK_7[15],\, \RK_8[15],\, X_6[0],\, X_7[3],\, X_8[6], \\
               &X_0[14],\, Z_3[0],\, Z_2[0..4,8,12],\, Z_1[1,4,11,14]\bigr\}.
\end{align*}

\begin{figure}[p]
\centering
\resizebox{!}{0.78\textheight}{%
\includegraphics{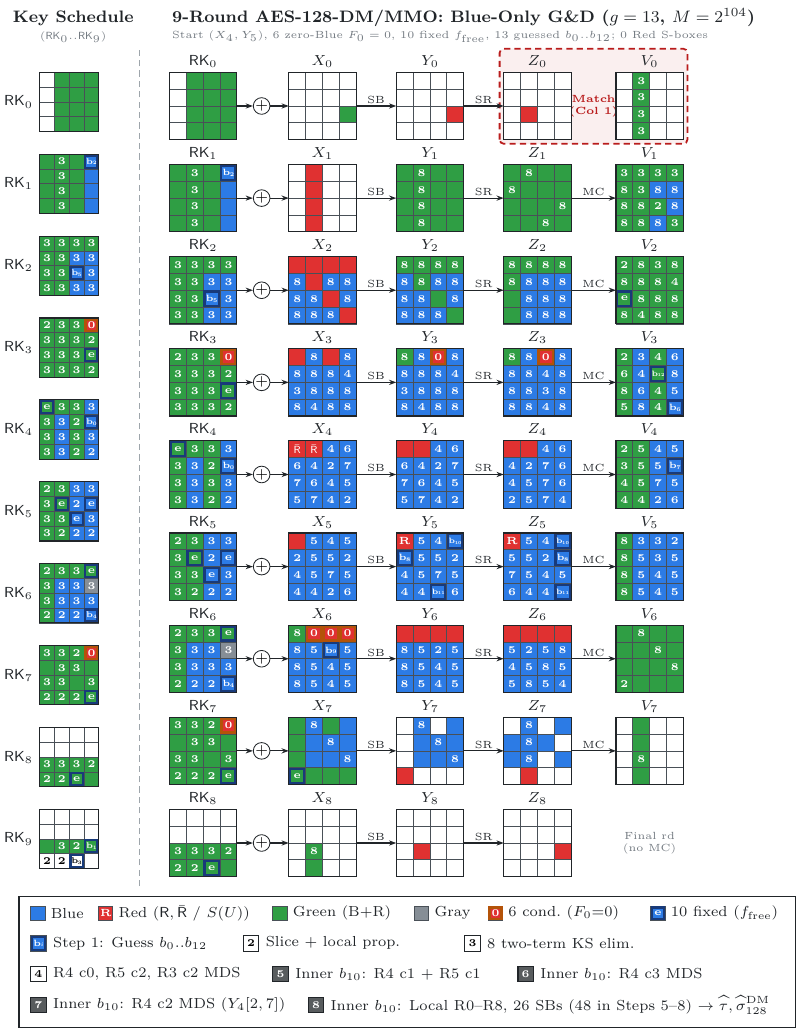}%
}
\caption{Blue-only guess-and-determine enumeration (Steps~1--8) for $9$-round \AESa{}-\DM{}/\MMO{} (Table~\ref{tab:blue-eqs-128dm}).}
\label{fig:solver128dm}
\end{figure}

\paragraph{Guess-and-Determine Enumeration.}
We partition the $29$-byte Blue basis into $6$ zero-Blue conditions $F_0^{\mathrm{DM}} = 0^6$, $10$ free outer fixed bytes $f_{\mathrm{free}}$, and $g = 13$ guessed Blue bytes $\mathbf{b} \in \F_{2^8}^{13}$ ($M = 2^{104}$).
The bucket index $\widehat{\tau} \in \F_{2^8}^{12}$ has $m = 12$ bytes:
\begin{align}
  f_{\mathrm{free}} &= \bigl\{\gy{\widehat{\RK}_5[5]},\, \gy{\RK_5[10,13]},\, \gy{\widehat{\RK}_6[12]},\, \gy{\widehat{\RK}_7[15]},\, \gy{\widehat{\RK}_8[11]}, \nonumber\\
                    &\qquad \gy{\widehat{\RK}_4[0]},\, \gy{\widehat{\RK}_3[14]},\, \gy{\widehat{X}_7[3]},\, \gy{\widehat{V}_2[2]}\bigr\}, \nonumber\\
  \mathbf{b} &= \bigl(\gr{\RK_4[13]},\, \gr{\widehat{\RK}_9[14]},\, \gr{\RK_1[12]},\, \gr{\widehat{\RK}_9[11]},\, \gr{\RK_6[15]},\, \gr{\RK_2[10]}, \nonumber\\
             &\qquad \gr{V_3[15]},\, \gr{V_4[13]},\, \gr{Y_5[1]},\, \gr{X_6[9]},\, \gr{Y_5[12]},\, \gr{Y_5[11]},\, \gr{\widehat{V}_3[9]}\bigr), \label{eq:aes128-dm-seeds}\\
  \widehat{\tau} &= \bigl(\rd{\widehat{Z}_3[0]},\, \rd{\widehat{Z}_2[0,1,4,8,12]},\, \rd{\widehat{Z}_1[1,4,11,14]},\, \rd{\widehat{X}_6[0]},\, \rd{\widehat{X}_8[6]}\bigr). \nonumber
\end{align}
Fig.~\ref{fig:solver128dm} shows the resulting 8-step Blue-only deduction, and Tables~\ref{tab:blue-eqs-128dm}--\ref{tab:red-eqs-128dm} list all explicit Blue and Red equations.
Ordering $b_{10} = Y_5[12]$ innermost moves Steps~2--4 outside the innermost loop ($32/256 \approx 0.13$ S-boxes amortized), leaving $48$ S-boxes in Steps~5--8 ($48/180 \approx 0.2667$ encryptions).
In the Red phase, $R_1$ resolves $5$ bytes in the outer slice (including $\widehat{X}_0[14] = H[14] \xor \gy{\RK_5[10]}$) and uses $0$ S-boxes per bucket, while $R_2(\widehat{\tau}, u_R)$ uses $16$ S-boxes ($16/180 \approx 0.0889$ encryptions).

\paragraph{Attack Procedure and Complexity.}
Algorithm~\ref{algnum:128dm} (Fig.~\ref{alg:128dm}) and Table~\ref{tab:cost128dm} summarize the online attack over $2^{16}$ outer slices, achieving $T_1 \approx 1.3563 \cdot 2^{120} \approx 2^{120.4}$, $T_2 \approx 2^{125.2}$, and $M = 2^{104}$ entries.

\begin{table}[!htbp]
\centering
\caption{Blue-only guess-and-determine equations for Steps~1--8 of $9$-round \AESa{}-\DM{}/\MMO{} (Fig.~\ref{fig:solver128dm}).}
\label{tab:blue-eqs-128dm}
\footnotesize
\setlength{\tabcolsep}{4pt}
\renewcommand{\arraystretch}{1.18}
\begin{tabular}{|>{\raggedleft\arraybackslash}p{1.6em}|>{\raggedright\arraybackslash}p{\dimexpr\textwidth-1.6em-4\tabcolsep-1.2pt\relax}|}
\hline
1. & Fix $F_0^{\mathrm{DM}} = (\lk{\widehat{Z}_3[8]}, \lk{\widehat{X}_6[4,8,12]}, \lk{\widehat{\RK}_3[12]}, \lk{\widehat{\RK}_7[12]}) = 0^6$, $f_{\mathrm{free}} \in \F_{2^8}^{10}$, and guess $\mathbf{b} \in \F_{2^8}^{13}$ of~\eqref{eq:aes128-dm-seeds}. \\ \hline
2. & \textbf{Outer-slice precomputation (1 SB) + direct local propagation (8 SBs):} \\
   & $\widehat{\RK}_9[10] = \gy{\RK_5[10]}$, \quad direct local propagation solves $\bl{\mathbf{X_4[9,15]}}$, $\bl{\mathbf{Y_5[13]}}$, $\widehat{V}_4[0]$. \\ \hline
3. & \textbf{Eight two-term KS eliminations (12 SBs):} \\
   & $\RK_5[14] = \gr{\widehat{\RK}_9[14]}$, \quad $\widehat{\RK}_7[6] = \widehat{\RK}_5[6] \xor S(\gr{\RK_6[15]})$, \quad $\widehat{\RK}_9[6] = \widehat{\RK}_7[6]$ \\
   & $\widehat{\RK}_4[2] = \widehat{\RK}_4[10] \xor \gr{\RK_2[10]}$, \quad $\widehat{\RK}_7[5] = \gy{\widehat{\RK}_5[5]} \xor S(\RK_6[14])$ \\
   & $\widehat{\RK}_3[5] = \gy{\widehat{\RK}_5[5]} \xor S(\RK_4[14])$, \quad $\widehat{\RK}_3[4] = \lk{\widehat{\RK}_3[12]} \xor \gr{\RK_1[12]}$ \\
   & $\RK_5[12] = \widehat{\RK}_5[4] \xor \lk{\widehat{\RK}_3[12]} \xrightarrow{\text{local}}$ $\RK_2..\RK_8$ columns and $\widehat{V}_4[1], V_5[8,9]$ anchors. \\
\hline
\end{tabular}
\end{table}

\begin{table}[!htbp]
\centering
\caption{Red-phase evaluation for $9$-round \AESa{}-\DM{}/\MMO{}: recovery $R_1$, outer-slice precomputation, and $R_2(\widehat{\tau}, u_R)$.}
\label{tab:red-eqs-128dm}
\footnotesize
\setlength{\tabcolsep}{4pt}
\renewcommand{\arraystretch}{1.18}
\begin{tabular}{|>{\raggedright\arraybackslash}p{2.0cm}|>{\raggedright\arraybackslash}p{\dimexpr\textwidth-2.0cm-4\tabcolsep-1.2pt\relax}|}
\hline
\multicolumn{2}{|>{\raggedright\arraybackslash}p{\dimexpr\textwidth-2\tabcolsep-0.8pt\relax}|}{\textbf{Part A --- Red Recovery $R_1$ (1 SB in slice, 0 SBs per bucket):}} \\ \hline
Slice & $\widehat{\RK}_8[15] = \gy{\widehat{\RK}_7[15]} \xor \gy{\widehat{\RK}_8[11]}$, \quad $\widehat{V}_2[0] = \widehat{\RK}_3[0] = \gy{\widehat{\RK}_4[0]} \xor \hex{08}$ \\
      & $\widehat{\RK}_4[11] = \gy{\widehat{\RK}_8[11]}$, \quad $\RK_4[15] = \widehat{\RK}_8[15]$, \quad $\widehat{\RK}_3[15] = \RK_4[15] \xor \widehat{\RK}_4[11]$ \\
      & $\widehat{\RK}_3[13] = \gy{\widehat{\RK}_5[5]} \xor \gy{\RK_5[13]}$, \quad $\widehat{\RK}_2[12] = S(\gy{\RK_5[13]}) \xor \gy{\widehat{\RK}_6[12]} \xor \hex{20}$ \\
      & $\widehat{X}_0[14] = H[14] \xor \gy{\RK_5[10]}$ \\ \hline
Bucket & $\widehat{V}_2[1] = \hex{07}\,\widehat{V}_2[0] \xor \hex{02}\,\gy{\widehat{V}_2[2]} \xor \hex{0d}\,\rd{\widehat{Z}_2[0]} \xor \hex{09}\,\rd{\widehat{Z}_2[1]}$ \\
       & $\widehat{V}_2[3] = \hex{4f}\,\rd{\widehat{Z}_2[0]} \xor \hex{f7}\,\widehat{V}_2[0] \xor \hex{9f}\,\widehat{V}_2[1] \xor \hex{26}\,\gy{\widehat{V}_2[2]}$ \\
       & $\widehat{Z}_2[2,3] = \IMC_{2,3}(\widehat{V}_2[0,1], \gy{\widehat{V}_2[2]}, \widehat{V}_2[3])$ \\
\hline
\end{tabular}
\end{table}

\begin{figure}[t]
\hrule
\vspace{3pt}
\algtitle{algnum:128dm}{9-Round \AESa{}-\DM{} / \MMO{} Pseudo-Preimage Attack}
\vspace{2pt}
\hrule
\vspace{3pt}
\begin{footnotesize}
\noindent\textbf{Input:} Target digest $H \in \F_{2^8}^{16}$. \quad \textbf{Output:} Pair $(P, K)$ with $E_K(P) \xor P = H$.
\begin{enumerate}
  \item \textbf{for} $2^{16}$ distinct outer values $f_{\mathrm{free}} \in \F_{2^8}^{10}$ (with $F_0^{\mathrm{DM}} = 0^6$) \textbf{do}
  \item \quad Run outer-slice Blue, $R_1$ slice equations, and the $256$-entry precomputed Red table (Tables~\ref{tab:blue-eqs-128dm}--\ref{tab:red-eqs-128dm}), and clear $\mathcal{L}$.
  \item \quad \textbf{for each} outer $12$-byte assignment $\mathbf{b} \setminus \{b_{10}\} \in \F_{2^8}^{12}$ \textbf{do}
  \item \quad\quad Execute Steps~2--4 of Table~\ref{tab:blue-eqs-128dm} ($32$ S-boxes).
  \item \quad\quad \textbf{for each} $b_{10} = Y_5[12] \in \F_{2^8}$ \textbf{do}
  \item \quad\quad\quad Execute Steps~5--8 ($48$ S-boxes) to obtain $(\mathbf{x}, \widehat{\tau}, \widehat{\sigma}_{128}^{\mathrm{DM}})$ and append $\mathbf{x}$ to $\mathcal{L}[\widehat{\tau}, \widehat{\sigma}_{128}^{\mathrm{DM}}]$.
  \item \quad \textbf{for each} nonempty bucket index $\widehat{\tau}$ in $\mathcal{L}$ ($\le 2^{96}$ buckets) \textbf{do}
  \item \quad\quad Run per-bucket $R_1$ ($0$ S-boxes, Table~\ref{tab:red-eqs-128dm} Part~A).
  \item \quad\quad \textbf{for each} $u_R \in \F_{2^8}$ \textbf{do}
  \item \quad\quad\quad Evaluate $\widetilde{\sigma}_{128}^{\mathrm{DM}}(\widehat{\tau}, u_R)$ via Table~\ref{tab:red-eqs-128dm} Part~C ($16$ S-boxes).
  \item \quad\quad\quad \textbf{for each} $\mathbf{x} \in \mathcal{L}[\widehat{\tau}, \widetilde{\sigma}_{128}^{\mathrm{DM}}]$ \textbf{do}
  \item \quad\quad\quad\quad Set the Red starting bytes~\eqref{eq:curve128dm}, expand $(X_4, Y_5)$ bidirectionally to $(P, C, K)$ (checking $C \xor P = H$ as a secondary filter), and return $(P, K)$ if $C \xor P = H$.
\end{enumerate}
\end{footnotesize}
\vspace{1pt}
\hrule
\caption{Pseudo-preimage attack procedure for $9$-round \AESa{}-\DM{}/\MMO{}.}
\label{alg:128dm}
\end{figure}

\begin{table}[t]
\centering
\caption{Operation counts per outer slice for $9$-round \AESa{}-\DM{}/\MMO{} ($2^{112}$ pairs, $M = 2^{104}$).}
\label{tab:cost128dm}
\footnotesize
\setlength{\tabcolsep}{3.5pt}
\renewcommand{\arraystretch}{1.12}
\begin{tabular}{@{}lcccc@{}}
\toprule
Phase & S-Boxes & Unit Cost & Count / Slice & Total ($T_1$) \\
\midrule
Full $9$-round \AESa{} enc.           & $180$     & $1.0000$    & ---           & Reference unit \\
\midrule
Outer-slice precomp.\ ($B, R_1, R_2$) & $3{,}330$ & $18.5000$   & $1$           & $\approx 0.0000$ \\
Outer Blue loop (Steps~2--4)          & $32$      & $0.1778$    & $2^{96}$      & $0.0007$ \\
Inner Blue loop (Steps~5--8, $b_{10}$)& $48$      & $0.2667$    & $2^{104}$     & $0.2667$ \\
Per-bucket recovery ($R_1$)           & $0$       & $0.0000$    & $\le 2^{96}$  & $0.0000$ \\
Red evaluation ($R_2$)                & $16$      & $0.0889$    & $\le 2^{104}$ & $\le 0.0889$ \\
Candidate expand and check            & $\le 180$ & $\le 1.0000$& $2^{104}$     & $\le 1.0000$ \\
\midrule
\multicolumn{4}{@{}l}{\textbf{Total / slice ($2^{112}$ pairs, $T_1 \approx 2^{120.4}$)}} & \textbf{$\approx 1.3563$} \\
\bottomrule
\multicolumn{5}{@{}p{0.96\textwidth}@{}}{\scriptsize Costs follow Sect.~\ref{sec:notation} (S-box counting; linear operations omitted).} \\
\end{tabular}
\end{table}

\subsection{9-Round \AESa{}-\MP{}}
\label{sec:aes128-mp}

\begin{figure}[p]
\centering
\resizebox{!}{0.80\textheight}{%
\includegraphics{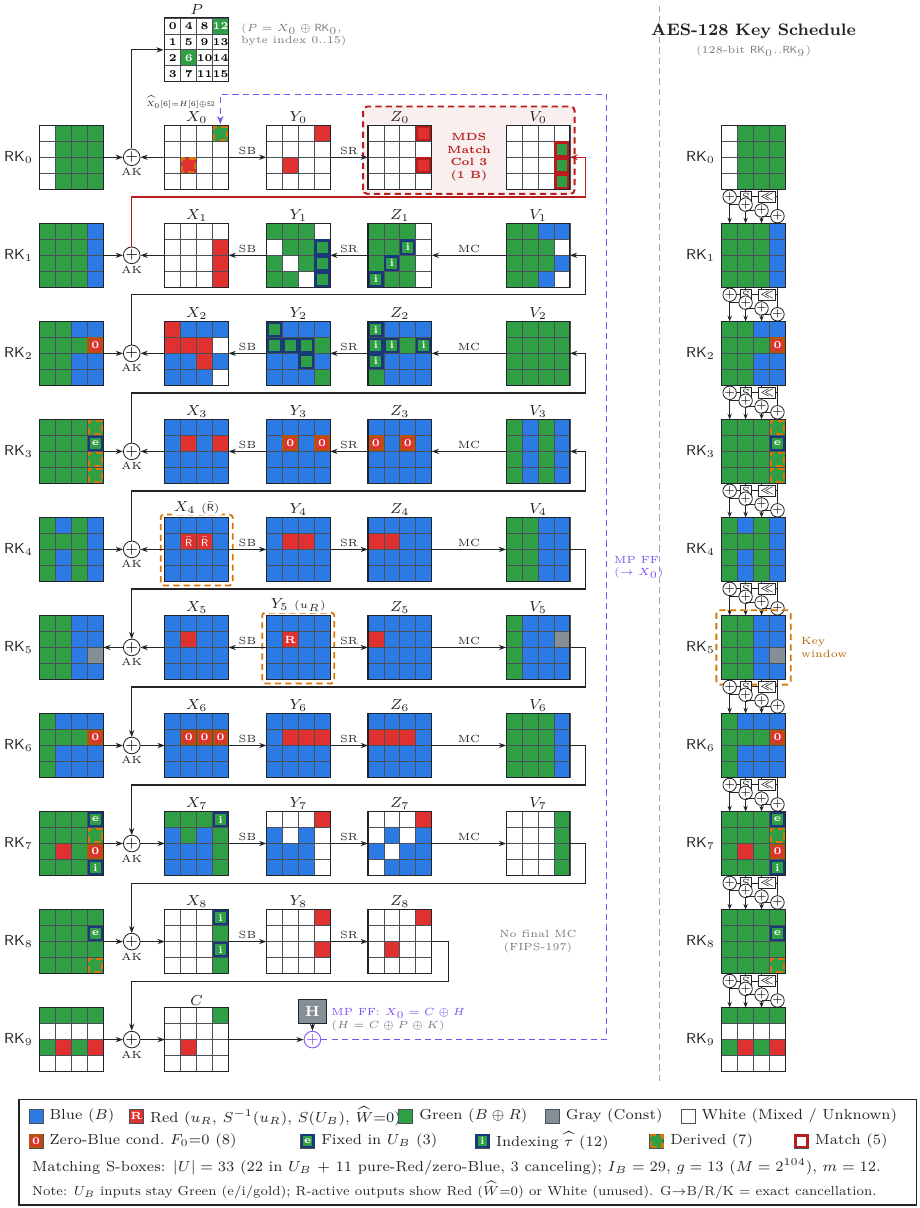}%
}
\caption{MITM characteristic for $9$-round \AESa{}-\MP{} starting from $(X_4, Y_5)$ with Round-$0$ Column-$3$ matching.}
\label{fig:trail128mp}
\end{figure}

\paragraph{MITM Characteristic.}
Because \MP{} feed-forward~\eqref{eq:ff-mp} cancels $\RK_0$ directly ($X_0 = Z_8 \xor \RK_9 \xor H$), shifting the nonlinear Red relation to row~$1$ yields an equally clean $9$-round characteristic (Fig.~\ref{fig:trail128mp}):
\begin{equation}
  X_4[5] = X_4[9] = S^{-1}(u_R), \qquad Y_5[5] = u_R, \qquad u_R \in \F_{2^8},
  \label{eq:curve128mp}
\end{equation}
leaving $I_B = 29$ free Blue starting bytes $\mathbf{x} \in \F_{2^8}^{29}$, coupled with eight zero-Blue conditions:
\begin{equation}
  F_0^{\mathrm{MP}} \;=\; \bigl\{\lk{\widehat{Z}_3[1,9]},\, \lk{\widehat{X}_6[5,9,13]},\, \lk{\widehat{\RK}_2[13]},\, \lk{\widehat{\RK}_6[13]},\, \lk{\widehat{\RK}_7[14]}\bigr\} \;=\; 0^8.
  \label{eq:flock-128mp}
\end{equation}
Forward from $(X_4, Y_5)$, fixing $\lk{\widehat{X}_6[5,9,13]} = 0$, $\lk{\widehat{\RK}_6[13]} = 0$, and $\lk{\widehat{\RK}_7[14]} = 0$ restricts Round~$6$ to three pure-Red bytes.
This leaves only $X_7[12]$, $X_8[12,14]$, and (across $X_0 = C \xor H$) $X_0[6,12]$ on the forward matching path to $Z_0[12,14]$.
Backward from $X_4$, fixing $\lk{\widehat{Z}_3[1,9]} = 0$ and $\lk{\widehat{\RK}_2[13]} = 0$ collapses Round~$3$ to pure Red, leaving five active S-boxes in Round~$2$ ($Z_2[0,1,2,5,13]$) and three in Round~$1$ ($Z_1[3,6,9]$) feeding into $V_0[13..15]$.
Moreover, $\lk{\widehat{\RK}_2[13]} = \lk{\widehat{\RK}_6[13]} = 0$ forces constant Gray $\RK_5[14] = S^{-1}(0) = \hex{52}$, and $\lk{\widehat{X}_6[13]} = \lk{\widehat{\RK}_6[13]} = 0$ forces constant Gray $V_5[13] = 0$.
Combined with $\lk{\widehat{\RK}_7[14]} = 0$, this sets $\RK_7[6]$, $\RK_9[6,14]$, $C[6]$, and $X_0[6]$ to $\hex{52}$ or $H[6] \xor \hex{52}$ in the formal split, fixing their formal Blue parts to constants with zero Blue freedom.

Across Round~$0$ \MC{} on Column~$3$, taking $\hex{d1}\,\MC_1 \xor \hex{b8}\,\MC_2 \xor \MC_3$ eliminates the three mixed bytes $Z_0[13]$, $Z_0[15]$, and $V_0[12]$ simultaneously:
\begin{equation}
  \sigma_{128}^{\mathrm{MP}} \;=\; \hex{6a}\,Z_0[12] \xor \hex{02}\,Z_0[14] \xor \hex{d1}\,V_0[13] \xor \hex{b8}\,V_0[14] \xor V_0[15] \;=\; 0.
  \label{eq:match128mp}
\end{equation}
Because $Z_0[12] = Y_0[12]$, $Z_0[14] = Y_0[6]$, and $X_1[13..15]$ are all Red-active S-box outputs ($\widehat{Z}_0[12] = \widehat{Z}_0[14] = \widehat{X}_1[13..15] = 0$),~\eqref{eq:match128mp} separates as
\begin{align}
  \widehat{\sigma}_{128}^{\mathrm{MP}} &= \hex{d1}\,\RK_1[13] \xor \hex{b8}\,\RK_1[14] \xor \RK_1[15], \nonumber\\
  \widetilde{\sigma}_{128}^{\mathrm{MP}} &= \hex{6a}\,\widetilde{Z}_0[12] \xor \hex{02}\,\widetilde{Z}_0[14] \xor \hex{d1}\,\widetilde{V}_0[13] \xor \hex{b8}\,\widetilde{V}_0[14] \xor \widetilde{V}_0[15].
  \label{eq:sep128mp}
\end{align}
In total, $|U| = 33$: $11$ pure-Red or zero-Blue S-boxes ($X_4[5,9]$, $Y_5[5]$, $\RK_2[13]$, $\RK_6[13]$, $\RK_7[14]$, $Z_3[1,9]$, $X_6[5,9,13]$, of which $X_6[5,9,13]$ cancel analytically via $S(S^{-1}(u_R)) = u_R$, leaving $30$ evaluated S-boxes) and $22$ Blue-dependent S-boxes in $U_B$:
\begin{align*}
  U_B = \bigl\{&\RK_3[12..15],\, \RK_7[12,13,15],\, \RK_8[13,15],\, X_7[12],\, X_8[12,14], \\
               &X_0[6,12],\, Z_2[0,1,2,5,13],\, Z_1[3,6,9]\bigr\}.
\end{align*}

\begin{figure}[p]
\centering
\resizebox{!}{0.78\textheight}{%
\includegraphics{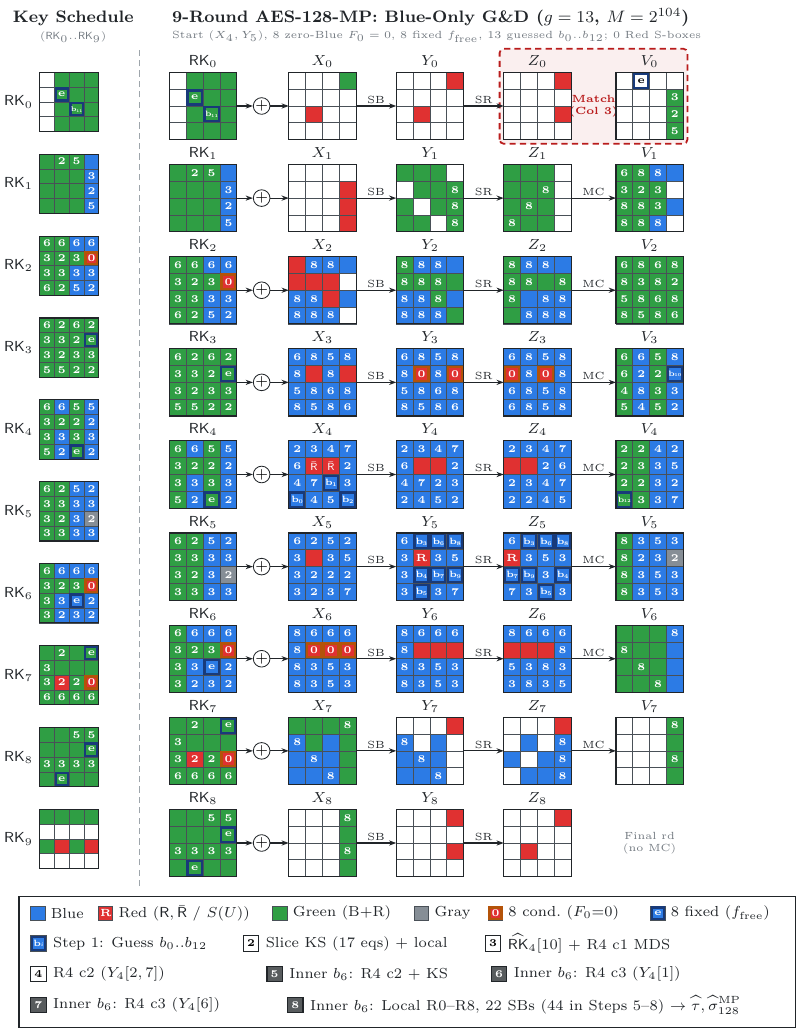}%
}
\caption{Blue-only guess-and-determine enumeration (Steps~1--8) for $9$-round \AESa{}-\MP{} (Table~\ref{tab:blue-eqs-128mp}).}
\label{fig:solver128mp}
\end{figure}

\paragraph{Guess-and-Determine Enumeration.}
We partition the $29$-byte Blue basis into $8$ zero-Blue conditions $F_0^{\mathrm{MP}} = 0^8$, $8$ free outer fixed bytes $f_{\mathrm{free}}$, and $g = 13$ guessed Blue bytes $\mathbf{b} \in \F_{2^8}^{13}$ ($M = 2^{104}$).
The bucket index $\widehat{\tau} \in \F_{2^8}^{12}$ has $m = 12$ bytes:
\begin{align}
  f_{\mathrm{free}} &= \bigl\{\gy{\widehat{V}_0[4]},\, \gy{\widehat{\RK}_8[13]},\, \gy{\widehat{\RK}_3[13]},\, \gy{\widehat{\RK}_7[12]},\, \gy{\widehat{\RK}_4[11]},\, \gy{\widehat{\RK}_8[7]},\, \gy{\widehat{\RK}_0[5]},\, \gy{\RK_6[10]}\bigr\}, \nonumber\\
  \mathbf{b} &= \bigl(\gr{X_4[3,10,15]},\, \gr{Y_5[4,6,7,8,10,12,14]},\, \gr{V_3[13]},\, \gr{\widehat{\RK}_0[10]},\, \gr{\widehat{V}_4[3]}\bigr), \label{eq:aes128-mp-seeds}\\
  \widehat{\tau} &= \bigl(\rd{\widehat{\RK}_7[15]},\, \rd{\widehat{Z}_2[0,1,2,5,13]},\, \rd{\widehat{Z}_1[3,6,9]},\, \rd{\widehat{X}_7[12]},\, \rd{\widehat{X}_8[12,14]}\bigr). \nonumber
\end{align}
Fig.~\ref{fig:solver128mp} shows the 8-step Blue-only deduction, and Tables~\ref{tab:blue-eqs-128mp}--\ref{tab:red-eqs-128mp} list all explicit Blue and Red equations.
Ordering $b_6 = Y_5[8]$ innermost moves Steps~2--4 outside the innermost loop ($29/256 \approx 0.11$ S-boxes amortized), leaving only $44$ S-boxes in Steps~5--8 ($44/180 \approx 0.2444$ encryptions).
In the Red phase, substituting the key-schedule cancellation $\widehat{\RK}_8[15] = \RK_6[15] \xor \gy{\widehat{\RK}_8[7]}$ eliminates $\rd{\widehat{\RK}_7[15]}$ completely from $R_1$.
Hence all $10$ non-$\widehat{\tau}$ bytes of $U_B$ are determined purely in the outer slice ($6$ S-boxes), leaving \emph{zero} per-bucket $R_1$ evaluations and only $14$ dynamic S-boxes in $R_2(\widehat{\tau}, u_R)$ ($14/180 \approx 0.0778$ encryptions).

\paragraph{Attack Procedure and Complexity.}
Algorithm~\ref{algnum:128mp} (Fig.~\ref{alg:128mp}) and Table~\ref{tab:cost128mp} summarize the online attack over $2^{16}$ outer slices, achieving $T_1 \approx 1.3229 \cdot 2^{120} \approx 2^{120.4}$, $T_2 \approx 2^{125.2}$, and $M = 2^{104}$ entries.

\begin{table}[!htbp]
\centering
\caption{Blue-only guess-and-determine equations for Steps~1--8 of $9$-round \AESa{}-\MP{} (Fig.~\ref{fig:solver128mp}).}
\label{tab:blue-eqs-128mp}
\footnotesize
\setlength{\tabcolsep}{4pt}
\renewcommand{\arraystretch}{1.18}
\begin{tabular}{|>{\raggedleft\arraybackslash}p{1.6em}|>{\raggedright\arraybackslash}p{\dimexpr\textwidth-1.6em-4\tabcolsep-1.2pt\relax}|}
\hline
1. & Fix $F_0^{\mathrm{MP}} = (\lk{\widehat{Z}_3[1,9]}, \lk{\widehat{X}_6[5,9,13]}, \lk{\widehat{\RK}_2[13]}, \lk{\widehat{\RK}_6[13]}, \lk{\widehat{\RK}_7[14]}) = 0^8$, $f_{\mathrm{free}} \in \F_{2^8}^8$, and guess $\mathbf{b} \in \F_{2^8}^{13}$ of~\eqref{eq:aes128-mp-seeds}. \\ \hline
2. & \textbf{Outer-slice KS precomp.\ (8 SBs, 17 short KS eqs.) + direct local prop.\ (Steps~2--4: 29 SBs):} \\
   & $\RK_6[7] = \gy{\widehat{\RK}_8[7]}$, \quad $\RK_4[13] = \gy{\widehat{\RK}_8[13]}$, \quad $\widehat{\RK}_3[12] = \gy{\widehat{\RK}_7[12]} \xor \hex{40}$, \quad $\widehat{\RK}_3[4] = \gy{\widehat{V}_0[4]} \xor \hex{04}$ \\
   & $\widehat{\RK}_5[4] = S(\RK_4[13]) \xor \widehat{\RK}_3[4] \xor \hex{10}$, \quad $\widehat{\RK}_7[4] = \widehat{\RK}_5[4] \xor \hex{40}$ \\
   & $\RK_5[12] = \widehat{\RK}_7[4] \xor \gy{\widehat{\RK}_7[12]}$, \quad $\widehat{\RK}_6[5] = \lk{\widehat{\RK}_6[13]} \xor \gy{\widehat{\RK}_8[13]}$ \\
   & $S(\RK_5[14]) = \widehat{\RK}_6[5] \xor \widehat{\RK}_4[5] = 0$ ($\RK_5[14] = \hex{52}$), \quad $\widehat{\RK}_2[5] = \widehat{\RK}_4[5]$ ($\to \widehat{V}_1[5]$) \\
   & $S(\RK_1[14]) = \widehat{\RK}_4[5] \xor \gy{\widehat{\RK}_0[5]}$, \quad $S(\RK_4[15]) = \RK_5[14] \xor \RK_1[14]$ \\
   & $\RK_6[15] = \RK_6[7] \xor \RK_4[15]$, \quad $\widehat{\RK}_5[6] = S(\RK_6[15]) \xor \widehat{\RK}_7[6]$ \\
\hline
\end{tabular}
\end{table}

\begin{table}[!htbp]
\centering
\caption{Red-phase evaluation for $9$-round \AESa{}-\MP{}: recovery $R_1$, outer-slice precomputation, and $R_2(\widehat{\tau}, u_R)$.}
\label{tab:red-eqs-128mp}
\footnotesize
\setlength{\tabcolsep}{4pt}
\renewcommand{\arraystretch}{1.18}
\begin{tabular}{|>{\raggedright\arraybackslash}p{2.0cm}|>{\raggedright\arraybackslash}p{\dimexpr\textwidth-2.0cm-4\tabcolsep-1.2pt\relax}|}
\hline
\multicolumn{2}{|>{\raggedright\arraybackslash}p{\dimexpr\textwidth-2\tabcolsep-0.8pt\relax}|}{\textbf{Part A --- Red Recovery $R_1$ (6 SBs in slice, none per bucket):}} \\ \hline
Slice  & Reuse Step~2 outer-slice KS (Table~\ref{tab:blue-eqs-128mp}) to derive $\widehat{\RK}_3[12,15]$, $\widehat{\RK}_4[9]$, $\RK_4[13,15]$, $\RK_5[14]$, $\RK_6[14,15]$, $\widehat{\RK}_7[4,6]$, $\widehat{\RK}_6[5]$. \\
       & $\widehat{\RK}_9[4] = \widehat{\RK}_7[4] \xor \hex{1b}$, \quad $\widehat{X}_0[6] = H[6] \xor \widehat{\RK}_7[6]$ \\
       & $\widehat{X}_0[12] = H[12] \xor \gy{\widehat{\RK}_7[12]} \xor \widehat{\RK}_9[4]$, \quad $\widehat{\RK}_3[14] = \widehat{\RK}_5[6] \xor \RK_5[14]$ \\
       & $\widehat{\RK}_7[13] = \lk{\widehat{\RK}_6[13]} \xor \widehat{\RK}_6[5] \xor S(\RK_6[14]) \xor \widehat{\RK}_4[9]$ \\
       & $\widehat{\RK}_8[15] = \RK_6[15] \xor \gy{\widehat{\RK}_8[7]}$ \\ \hline
Bucket & None. All remaining $12$ bytes of $U_B$ are directly given by $\widehat{\tau}$. \\ \hline
\multicolumn{2}{|>{\raggedright\arraybackslash}p{\dimexpr\textwidth-2\tabcolsep-0.8pt\relax}|}{\textbf{Part B --- Outer-Slice Red Precomputation (16 SBs $\times$ 256 $u_R \to$ 256-entry table):}} \\
\hline
\end{tabular}
\end{table}

\begin{figure}[t]
\hrule
\vspace{3pt}
\algtitle{algnum:128mp}{9-Round \AESa{}-\MP{} Pseudo-Preimage Attack}
\vspace{2pt}
\hrule
\vspace{3pt}
\begin{footnotesize}
\noindent\textbf{Input:} Target digest $H \in \F_{2^8}^{16}$. \quad \textbf{Output:} Pair $(P, K)$ with $E_K(P) \xor P \xor K = H$.
\begin{enumerate}
  \item \textbf{for} $2^{16}$ distinct outer values $f_{\mathrm{free}} \in \F_{2^8}^8$ (with $F_0^{\mathrm{MP}} = 0^8$) \textbf{do}
  \item \quad Run outer-slice Blue, $R_1$, and the $256$-entry precomputed Red table (Tables~\ref{tab:blue-eqs-128mp}--\ref{tab:red-eqs-128mp}), and clear $\mathcal{L}$.
  \item \quad \textbf{for each} outer $12$-byte assignment $\mathbf{b} \setminus \{b_6\} \in \F_{2^8}^{12}$ \textbf{do}
  \item \quad\quad Execute Steps~2--4 of Table~\ref{tab:blue-eqs-128mp} ($29$ S-boxes).
  \item \quad\quad \textbf{for each} $b_6 = Y_5[8] \in \F_{2^8}$ \textbf{do}
  \item \quad\quad\quad Execute Steps~5--8 ($44$ S-boxes) to obtain $(\mathbf{x}, \widehat{\tau}, \widehat{\sigma}_{128}^{\mathrm{MP}})$ and append $\mathbf{x}$ to $\mathcal{L}[\widehat{\tau}, \widehat{\sigma}_{128}^{\mathrm{MP}}]$.
  \item \quad \textbf{for each} nonempty bucket index $\widehat{\tau}$ in $\mathcal{L}$ ($\le 2^{96}$ buckets) \textbf{do}
  \item \quad\quad \textbf{for each} $u_R \in \F_{2^8}$ \textbf{do}
  \item \quad\quad\quad Evaluate $\widetilde{\sigma}_{128}^{\mathrm{MP}}(\widehat{\tau}, u_R)$ via Table~\ref{tab:red-eqs-128mp} Part~C ($14$ S-boxes).
  \item \quad\quad\quad \textbf{for each} $\mathbf{x} \in \mathcal{L}[\widehat{\tau}, \widetilde{\sigma}_{128}^{\mathrm{MP}}]$ \textbf{do}
  \item \quad\quad\quad\quad Set the Red starting bytes~\eqref{eq:curve128mp}, expand $(X_4, Y_5)$ bidirectionally to $(P, C, K)$ (checking $C \xor P \xor K = H$ as a secondary filter), and return $(P, K)$ if $C \xor P \xor K = H$.
\end{enumerate}
\end{footnotesize}
\vspace{1pt}
\hrule
\caption{Pseudo-preimage attack procedure for $9$-round \AESa{}-\MP{}.}
\label{alg:128mp}
\end{figure}

\begin{table}[t]
\centering
\caption{Operation counts per outer slice for $9$-round \AESa{}-\MP{} ($2^{112}$ pairs, $M = 2^{104}$).}
\label{tab:cost128mp}
\footnotesize
\setlength{\tabcolsep}{3.5pt}
\renewcommand{\arraystretch}{1.12}
\begin{tabular}{@{}lcccc@{}}
\toprule
Phase & S-Boxes & Unit Cost & Count / Slice & Total ($T_1$) \\
\midrule
Full $9$-round \AESa{} enc.           & $180$     & $1.0000$    & ---           & Reference unit \\
\midrule
Outer-slice precomp.\ ($B, R_1, R_2$) & $4{,}110$ & $22.8333$   & $1$           & $\approx 0.0000$ \\
Outer Blue loop (Steps~2--4)          & $29$      & $0.1611$    & $2^{96}$      & $0.0006$ \\
Inner Blue loop (Steps~5--8, $b_6$)   & $44$      & $0.2444$    & $2^{104}$     & $0.2444$ \\
Per-bucket recovery ($R_1$)           & $0$       & $0.0000$    & $\le 2^{96}$  & $0.0000$ \\
Red evaluation ($R_2$)                & $14$      & $0.0778$    & $\le 2^{104}$ & $\le 0.0778$ \\
Candidate expand and check            & $\le 180$ & $\le 1.0000$& $2^{104}$     & $\le 1.0000$ \\
\midrule
\multicolumn{4}{@{}l}{\textbf{Total / slice ($2^{112}$ pairs, $T_1 \approx 2^{120.4}$)}} & \textbf{$\approx 1.3229$} \\
\bottomrule
\multicolumn{5}{@{}p{0.96\textwidth}@{}}{\scriptsize Costs follow Sect.~\ref{sec:notation} (S-box counting; linear operations omitted). Rounded to four decimals; total uses the unrounded sum ($1.322852$).} \\
\end{tabular}
\end{table}

\section{Lower-Memory Preimage Attack on 13-Round \AESc{}}
\label{sec:aes256-13r}

This section presents a lower-memory pseudo-preimage attack on $13$-round \AESc{} in \DM{} and \MMO{} modes.

\subsection{MITM Characteristic}
\label{sec:aes256-13r-trail}

\begin{figure}[p]
\centering
\resizebox{!}{0.80\textheight}{%
\includegraphics{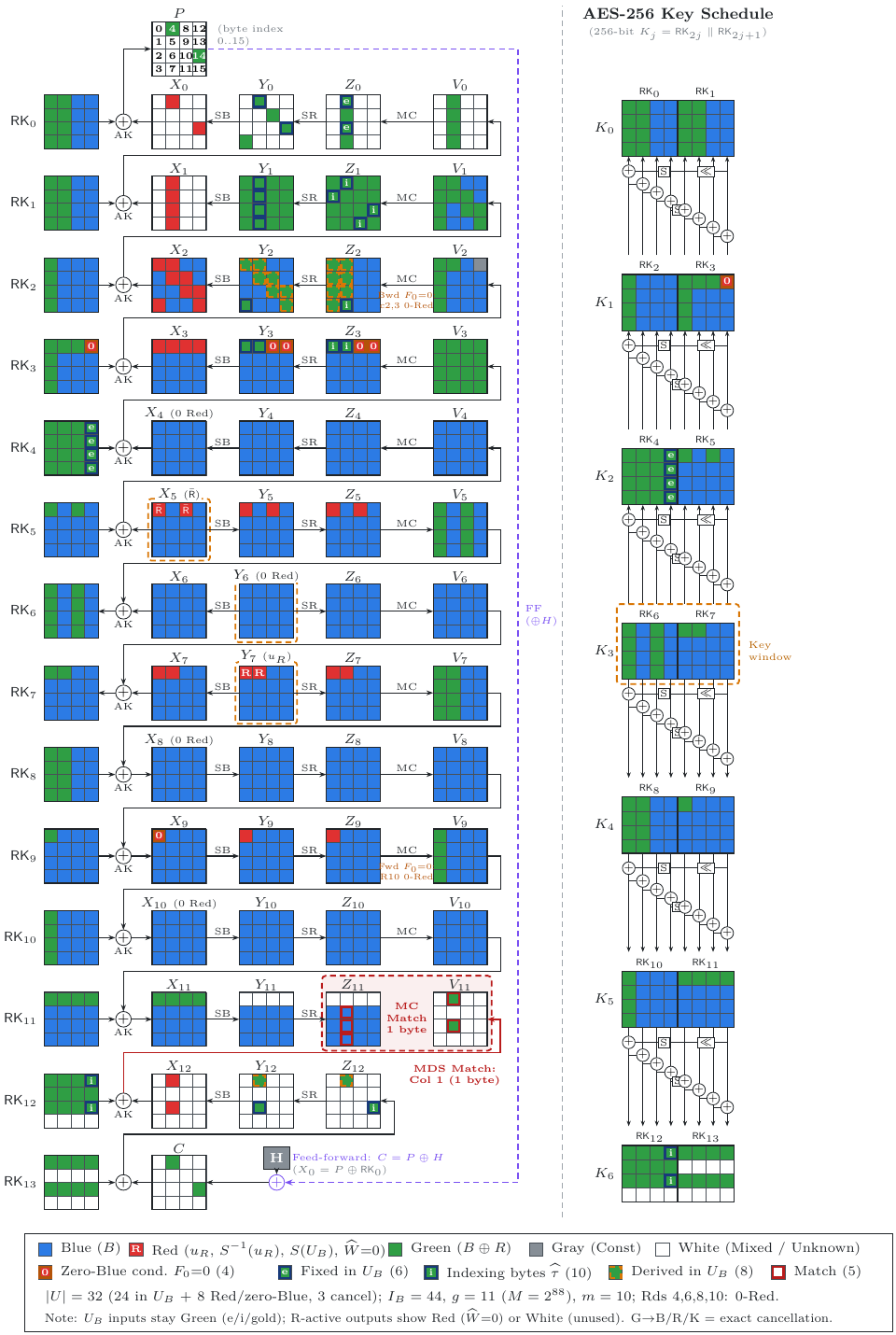}%
}
\caption{MITM characteristic for $13$-round \AESc{}-\DM{}/\MMO{} starting from $(X_5, Y_6, Y_7)$ with Round-$11$ Column-$1$ matching.}
\label{fig:trail13r}
\end{figure}

Fig.~\ref{fig:trail13r} depicts our $13$-round characteristic reusing the three-round bijective initial structure $(X_5, Y_6, Y_7) \in \F_{2^8}^{48}$, which recovers $(\RK_6, \RK_7)$ via
\begin{align}
  \RK_6 &= \MC(\SR(\SB(X_5))) \xor \ISB(Y_6), \label{eq:dis3-13r-rk6}\\
  \RK_7 &= \MC(\SR(Y_6)) \xor \ISB(Y_7), \label{eq:dis3-13r-rk7}
\end{align}
expands $(\RK_6, \RK_7)$ bidirectionally to $\RK_0..\RK_{13}$ (and $K = (\RK_0, \RK_1)$), and decrypts backward from $X_5$ to $P = X_0 \xor \RK_0$ independently of $H$.

Across Rounds~$5$ and~$7$, we constrain the same four starting bytes to the one-byte nonlinear Red relation with zero Blue part:
\begin{equation}
  X_5[0] = X_5[8] = S^{-1}(u_R), \qquad Y_7[0] = Y_7[4] = u_R, \qquad u_R \in \F_{2^8},
  \label{eq:curve13r}
\end{equation}
leaving $I_B = 48 - 4 = 44$ free Blue starting bytes $\mathbf{x} \in \F_{2^8}^{44}$.
Write $\Delta_A = S^{-1}(u_R) \xor \hex{52}$ and $v(u_R) = (\hex{02}\,u_R, u_R, u_R, \hex{03}\,u_R)^\top$.
Together with four outer-slice zero-Blue conditions,~\eqref{eq:curve13r} cancels four entire rounds (Rounds~$4$, $6$, $8$, and~$10$) to zero Red activity:
\begin{enumerate}
  \item \textbf{Complete cancellation of Rounds~$6$, $8$, and~$4$.}
  Because $Y_6$ carries no Red bytes, all $16$ bytes of Round~$6$ are pure Blue ($\Delta X_6 = \Delta Y_6 = \Delta Z_6 = \Delta V_6 = 0$).
  By~\eqref{eq:dis3-13r-rk6}--\eqref{eq:dis3-13r-rk7}, $\Delta \RK_6^{(0)} = \Delta \RK_6^{(2)} = v(u_R)$ and $\Delta \RK_7^{(0)} = \Delta \RK_7^{(1)} = (\Delta_A, 0, 0, 0)^\top$.
  Expanding forward gives $\Delta \RK_8^{(0)} = \Delta \RK_8^{(1)} = v(u_R)$, which cancels $\Delta V_7[0..7] = (v(u_R), v(u_R))$ identically so Round~$8$ is pure Blue ($\Delta X_8 = \dots = \Delta V_8 = 0$).
  Expanding backward gives $\Delta \RK_5^{(0)} = \Delta \RK_5^{(2)} = (\Delta_A, 0, 0, 0)^\top$, canceling $\Delta X_5[0,8] = \Delta_A$ identically so Round~$4$ is pure Blue ($\Delta X_4 = \dots = \Delta V_4 = 0$).

  \item \textbf{Forward zero-Blue condition canceling Round~$10$.}
  Because $\Delta \RK_8^{(3)} = 0$ bypasses $\SW$ at $\RK_9^{(0)}$, forward Red activity enters Round~$9$ solely at $X_9[0]$ ($\widetilde{X}_9[0] = \widetilde{\RK}_9[0] = S^{-1}(u_R)$).
  Fixing $\lk{\widehat{X}_9[0]} = 0$ in the outer slice sets $X_9[0] = S^{-1}(u_R)$ and $Y_9[0] = u_R$.
  This yields $\widetilde{V}_9[0..3] = \widetilde{\RK}_{10}^{(0)} = v(u_R)$, canceling Round~$10$ identically ($\Delta X_{10} = \dots = \Delta V_{10} = 0$).
  Consequently, Round~$11$ receives Red differences solely in row~$0$ ($\Delta X_{11}[0,4,8,12] = \Delta \RK_{11}[0,4,8,12]$), leaving all three forward matching bytes $Z_{11}[5,6,7] = Y_{11}[9,14,3]$ \emph{completely pure Blue}.

  \item \textbf{Backward zero-Blue conditions collapsing Round~$2$.}
  Backward from Round~$4$, $\Delta V_3 = \Delta \RK_4$ collapses under $\IMC$ to four active bytes in row~$0$ ($Z_3[0,4,8,12]$).
  Fixing three backward zero-Blue conditions
  \[
    \lk{\widehat{Z}_3[8]} = 0, \qquad \lk{\widehat{Z}_3[12]} = 0, \qquad \lk{\widehat{\RK}_3[12]} = 0
  \]
  cancels Columns~$2$ and~$3$ of $V_2$ identically ($\Delta V_2[5..15] = 0$), leaving only $V_2[0..4]$ active and restricting Round~$2$ to $8$ active S-boxes ($Z_2[0..7]$).
  Backward matching then involves $4$ S-boxes in Round~$1$ ($Z_1[1,4,11,14]$), $2$ in Round~$0$ ($Z_0[4,6]$), and $2$ in Round~$12$ across $C = P \xor H$ ($Z_{12}[4,14]$).
  Because $\lk{\widehat{Z}_3[12]} = \lk{\widehat{\RK}_3[12]} = 0$, the byte $V_2[12] = X_3[12] \xor \RK_3[12] = 0$ is constant (Gray in Fig.~\ref{fig:trail13r}).

  \item \textbf{Round-11 Column-1 matching.}
  Forward pure-Blue bytes $Z_{11}[5,6,7]$ and backward Green bytes $V_{11}[4,6]$ meet across Round-$11$ \MC{} on Column~$1$.
  Taking $\MC_0 \xor \hex{02}\,\MC_2$ eliminates the three mixed bytes $Z_{11}[4]$, $V_{11}[5]$, and $V_{11}[7]$ simultaneously:
  \begin{equation}
    \sigma_{256}^{(13)} \;=\; Z_{11}[5] \xor \hex{05}\,Z_{11}[6] \xor \hex{07}\,Z_{11}[7] \xor V_{11}[4] \xor \hex{02}\,V_{11}[6] \;=\; 0.
    \label{eq:match256-13r}
  \end{equation}
  Because $Z_{11}[5,6,7] = Y_{11}[9,14,3]$ are pure Blue and $X_{12}[4,6]$ are Red-active ($\widehat{X}_{12}[4,6] = 0$),~\eqref{eq:match256-13r} separates cleanly as
  \begin{align}
    \widehat{\sigma}_{256}^{(13)} &= Y_{11}[9] \xor \hex{05}\,Y_{11}[14] \xor \hex{07}\,Y_{11}[3] \xor \widehat{\RK}_{12}[4] \xor \hex{02}\,\widehat{\RK}_{12}[6], \nonumber\\
    \widetilde{\sigma}_{256}^{(13)} &= \widetilde{V}_{11}[4] \xor \hex{02}\,\widetilde{V}_{11}[6].
    \label{eq:sep13r}
  \end{align}
\end{enumerate}

Except for the zero-Blue byte $X_9[0]$, no forward S-boxes after Round~$7$ enter the matching-relevant set $U$.
In total, $|U| = 32$: $8$ pure-Red or zero-Blue S-boxes ($X_5[0,8]$, $Y_7[0,4]$, $\RK_3[12]$, $Z_3[8,12]$, $X_9[0]$, of which $Z_3[8,12]$ and $X_9[0]$ cancel analytically via the zero-Blue conditions, leaving $29$ evaluated S-boxes) and $24$ Blue-dependent backward and key-schedule S-boxes in $U_B$:
\begin{align*}
  U_B = \bigl\{&\RK_4[12..15],\, \RK_{12}[12,14],\, Z_3[0,4],\, Z_2[0..7], \\
               &Z_1[1,4,11,14],\, Z_0[4,6],\, Z_{12}[4,14]\bigr\}.
\end{align*}

\subsection{Guess-and-Determine Enumeration}
\label{sec:aes256-13r-solver}

Following Table~\ref{tab:gd-notation}, we partition the $44$-byte Blue basis into $F_0 = 0$, $29$ free outer fixed positions $f_{\mathrm{free}}$, and $g = 11$ guessed Blue positions $\mathbf{b} \in \F_{2^8}^{11}$ ($M = 2^{88}$).
The bucket index $\widehat{\tau} \in \F_{2^8}^{10}$ has $m = 10$ bytes:
\begin{align}
  F_0 &= \bigl\{\lk{\widehat{X}_9[0]},\, \lk{\widehat{Z}_3[8]},\, \lk{\widehat{Z}_3[12]},\, \lk{\widehat{\RK}_3[12]}\bigr\}, \nonumber\\
  f_{\mathrm{free}} &= \bigl\{\gy{\widehat{\RK}_4[12..15]},\, \gy{\widehat{Z}_0[4,6]},\, \gy{\widehat{V}_0[4]},\, \gy{\widehat{\RK}_{\mathrm{FF}}[4]},\, \gy{\widehat{\RK}_3[0,3]},\, \gy{\widehat{V}_2[1,2]}, \nonumber\\
                    &\qquad \gy{V_2[6,7]},\, \gy{X_5[9,12,15]},\, \gy{\RK_2[12,15]},\, \gy{\widehat{\RK}_9[0]},\, \gy{Y_6[11]}, \nonumber\\
                    &\qquad \gy{\widehat{V}_3[4,5,7,10]},\, \gy{\RK_8[12]},\, \gy{X_3[11]},\, \gy{\widehat{\RK}_1[7]},\, \gy{V_5[12]}\bigr\}, \nonumber\\
  \mathbf{b} &= \bigl(\gr{\widehat{\RK}_1[1]},\, \gr{V_4[7]},\, \gr{\widehat{V}_3[11]},\, \gr{\RK_6[14]},\, \gr{\RK_2[14]},\, \gr{\widehat{\RK}_6[11]}, \nonumber\\
             &\qquad \gr{X_4[15]},\, \gr{Z_4[7]},\, \gr{X_6[4]},\, \gr{V_7[12]},\, \gr{Z_4[0]}\bigr), \label{eq:aes256-13r-seeds}\\
  \widehat{\tau} &= \bigl(\rd{\widehat{Z}_3[0,4]},\, \rd{\widehat{Z}_2[7]},\, \rd{\widehat{\RK}_{12}[12,14]},\, \rd{\widehat{Z}_1[1,4,11,14]},\, \rd{\widehat{Z}_{12}[14]}\bigr). \nonumber
\end{align}
Because $29$ bytes of $f_{\mathrm{free}}$ remain free, the constrained subspace provides $2^{232}$ disjoint outer slices ($2^{328}$ distinct inputs), far exceeding the $2^{32}$ slices needed for $2^{128}$ pairs.

\paragraph{Cross-Round Linear Eliminations.}
After Steps~2--6 solve Rounds~$3$--$4$ Columns~$0$--$1$ and $\RK_3[13], \RK_7[5]$, local single-column rules stall between Round~$4$ (Columns~$2$--$3$) and Round~$6$ (Column~$2$).
Combining $\RK_7^{(2)} \xor \widehat{\RK}_7^{(1)} = \widehat{\RK}_5^{(2)}$ and $\RK_7^{(3)} \xor \RK_7^{(2)} = \RK_5^{(3)}$ eliminates $\RK_7^{(2)}$ in the Blue part.
Substituting $V_4^{(c)} = X_5^{(c)} \xor \RK_5^{(c)}$ and $V_6^{(2)} = X_7^{(2)} \xor \RK_7^{(2)}$ yields
\begin{align}
  \widehat{D}_{4,6}^{(2)} &:= (0, X_5[9..11])^\top \xor (\widehat{\RK}_7[4], \RK_7[5..7])^\top \nonumber\\
    &\;= \MC\bigl(Z_4[8..11] \xor Z_6[8..11]\bigr) \xor X_7[8..11], \label{eq:d46-c2}\\
  Z_4[12..15] \xor Z_6[8..11]
    &\;= \IMC\bigl(X_5[12..15] \xor X_7[8..11] \xor \RK_7[12..15]\bigr), \label{eq:d46-c3}
\end{align}
where $\widehat{X}_5[8] = 0$.
Because $Z_4[10] \xor Z_6[10]$ enters~\eqref{eq:d46-c2} as a single combined unknown and Step~7 first resolves $X_7[11]$ from Round-$7$ Column-$3$ \MC{} using $b_9 = V_7[12]$, linear elimination on~\eqref{eq:d46-c2}--\eqref{eq:d46-c3} successively solves $X_7[8..10]$, $Z_4[13]$, $\RK_7[14]$, $\RK_3[14]$, and $\RK_7[15]$ (Steps~7--9).

\begin{figure}[p]
\centering
\resizebox{!}{0.78\textheight}{%
\includegraphics{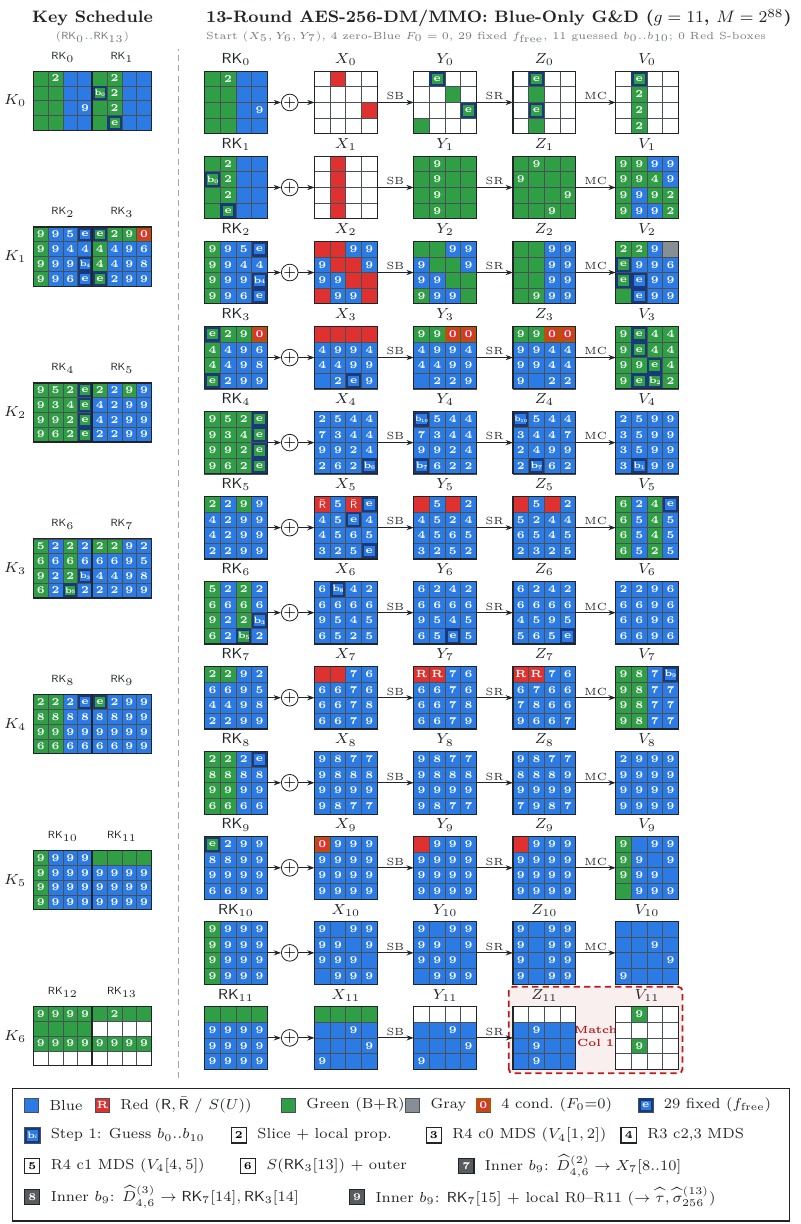}%
}
\caption{Blue-only guess-and-determine enumeration (Steps~1--9) for $13$-round \AESc{}-\DM{}/\MMO{} (Table~\ref{tab:blue-eqs-13r}).}
\label{fig:solver13r}
\end{figure}

\paragraph{Red-Phase Evaluation.}
Fig.~\ref{fig:solver13r} displays the resulting 9-step Blue-only deduction, and Table~\ref{tab:blue-eqs-13r} lists all explicit byte-level equations.
Ordering $b_9 = V_7[12]$ innermost executes Steps~2--6 once per $256$ inner states ($56/256 \approx 0.22$ S-boxes amortized), leaving the innermost $b_9$ loop (Steps~7--9) with $88$ S-boxes ($88.22 / 256 \approx 0.3446$ full $13$-round encryptions).
Table~\ref{tab:red-eqs-13r} lists the Red recovery $R_1$ ($0$ S-boxes in the outer slice and $1$ S-box per bucket, $0$ non-local eliminations) and $20$-S-box dynamic Red evaluation $R_2(\widehat{\tau}, u_R)$ ($20/256 \approx 0.0781$ encryptions).

\begin{table}[p]
\centering
\caption{Blue-only guess-and-determine equations for Steps~1--9 of $13$-round \AESc{}-\DM{}/\MMO{} (Fig.~\ref{fig:solver13r}).}
\label{tab:blue-eqs-13r}
\footnotesize
\setlength{\tabcolsep}{3.0pt}
\renewcommand{\arraystretch}{0.88}
\begin{tabular}{|>{\raggedleft\arraybackslash}p{1.6em}|>{\raggedright\arraybackslash}p{\dimexpr\textwidth-1.6em-4\tabcolsep-1.2pt\relax}|}
\hline
1. & Fix $F_0 = (\lk{\widehat{X}_9[0]}, \lk{\widehat{Z}_3[8]}, \lk{\widehat{Z}_3[12]}, \lk{\widehat{\RK}_3[12]}) = 0^4$, $f_{\mathrm{free}} \in \F_{2^8}^{29}$, and guess $\mathbf{b} \in \F_{2^8}^{11}$ of~\eqref{eq:aes256-13r-seeds}. \\ \hline
2. & \textbf{Outer-slice precomp.\ (10 SBs) + local prop.\ (Steps~2--6 total: 56 SBs):} \\
   & $\widehat{\RK}_1[4] = \gy{\widehat{V}_0[4]}$, $\widehat{V}_0[7] = \gy{\widehat{\RK}_1[7]}$, $\widehat{\RK}_3[4] = \gy{\widehat{\RK}_3[0]} \xor \widehat{\RK}_1[4]$, $\widehat{V}_2[0,4] = (\gy{\widehat{\RK}_3[0]}, \widehat{\RK}_3[4])$ \\
   & $\widehat{Z}_{12}[4] = H[4] \xor \gy{\widehat{\RK}_{\mathrm{FF}}[4]}$, $\RK_5[5] = \widehat{\RK}_1[5] = \hex{b8}\,\gy{\widehat{V}_0[4]} \xor \hex{d1}\,\widehat{V}_0[7] \xor \hex{02}\,\gy{\widehat{Z}_0[4]} \xor \hex{6a}\,\gy{\widehat{Z}_0[6]}$ \\
   & Col-1 R0 $\MC \to \widehat{V}_0[6] = \widehat{\RK}_1[6] = \RK_5[6]$, local KS $\to \RK_9[4] = \widehat{\RK}_{13}[4]$, $\widehat{\RK}_7[4]$, $\RK_7[12] = \widehat{\RK}_7[4] \xor \lk{\widehat{\RK}_3[12]}$ \\
   & Local prop.\ ($f_{\mathrm{free}}$, $\mathbf{b}\setminus\{b_9\}$): $\RK_6[12,15], \widehat{\RK}_6[8,10], \widehat{\RK}_8[0], V_4[0], Z_4[3,15], X_4[11], \bl{\mathbf{X_5[7]}}, \bl{\mathbf{Y_6[4,12]}}$. \\ \hline
3. & $V_4[1] = \hex{f7}\,V_4[0] \xor \hex{f4}\,\gr{Z_4[0]} \xor \hex{f4}\,Z_4[2] \xor \hex{f6}\,Z_4[3]$ \\
   & $V_4[2] = \hex{07}\,V_4[0] \xor \hex{04}\,V_4[1] \xor \hex{0b}\,\gr{Z_4[0]} \xor \hex{09}\,Z_4[2]$ \\
\hline
\end{tabular}
\end{table}

\begin{table}[!htbp]
\centering
\caption{Red-phase evaluation for $13$-round \AESc{}-\DM{}/\MMO{}: recovery $R_1$, outer-slice precomputation, and $R_2(\widehat{\tau}, u_R)$.}
\label{tab:red-eqs-13r}
\footnotesize
\setlength{\tabcolsep}{4pt}
\renewcommand{\arraystretch}{1.18}
\begin{tabular}{|>{\raggedright\arraybackslash}p{2.0cm}|>{\raggedright\arraybackslash}p{\dimexpr\textwidth-2.0cm-4\tabcolsep-1.2pt\relax}|}
\hline
\multicolumn{2}{|>{\raggedright\arraybackslash}p{\dimexpr\textwidth-2\tabcolsep-0.8pt\relax}|}{\textbf{Part A --- Red Recovery $R_1$ (0 SBs in slice, 1 SB per bucket, 0 non-local elim.):}} \\ \hline
Slice   & $\widehat{V}_2[0] = \gy{\widehat{\RK}_3[0]}$, \quad $\widehat{\RK}_1[4] = \gy{\widehat{V}_0[4]}$, \quad $\widehat{\RK}_3[4] = \gy{\widehat{\RK}_3[0]} \xor \widehat{\RK}_1[4]$ \\
        & $\widehat{V}_2[4] = \widehat{\RK}_3[4]$, \quad $\widehat{Z}_{12}[4] = H[4] \xor \gy{\widehat{\RK}_{\mathrm{FF}}[4]}$ \\ \hline
Bucket  & $\widehat{V}_3[6] = \hex{e1}\,\rd{\widehat{Z}_3[4]} \xor \hex{39}\,\gy{\widehat{V}_3[4]} \xor \hex{71}\,\gy{\widehat{V}_3[5]} \xor \hex{a8}\,\gy{\widehat{V}_3[7]}$ \\
        & $Z_3[7] = \IMC_3(\gy{\widehat{V}_3[4,5]}, \widehat{V}_3[6], \gy{\widehat{V}_3[7]})$, \quad $X_3[3] = S^{-1}(Z_3[7])$ \\
        & $\widehat{V}_2[3] = X_3[3] \xor \gy{\widehat{\RK}_3[3]}$, \quad $\widehat{Z}_2[0..3] = \IMC(\widehat{V}_2[0], \gy{\widehat{V}_2[1,2]}, \widehat{V}_2[3])$ \\
        & $V_2[5] = \hex{e1}\,\rd{\widehat{Z}_2[7]} \xor \hex{71}\,\widehat{V}_2[4] \xor \hex{a8}\,\gy{V_2[6]} \xor \hex{39}\,\gy{V_2[7]}$ \\
        & $\widehat{Z}_2[4..6] = \IMC_{0..2}(\widehat{V}_2[4], V_2[5], \gy{V_2[6,7]})$ \\
\hline
\end{tabular}
\end{table}

\subsection{Attack Procedure and Complexity}
\label{sec:aes256-13r-comp}

Algorithm~\ref{algnum:13r256} (Fig.~\ref{alg:13r256}) specifies the online attack for $13$-round \AESc{}-\DM{}/\MMO{}, and Table~\ref{tab:cost13r} gives the S-box count per outer slice ($2^{96}$ tested $(P, K)$ inputs).
With $0.3446$ encryptions for Blue enumeration, $< 10^{-4}$ for per-bucket $R_1$, $0.0781$ for Red evaluation $R_2$, and at most $1.0000$ for candidate verification, each outer slice takes $1.4227 \cdot 2^{88}$ encryptions and memory $M = 2^{88}$.
Sweeping $2^{32}$ outer values of $f_{\mathrm{free}}$ tests $2^{128}$ distinct inputs in expected time $T_1 \approx 1.4227 \cdot 2^{120} \approx 2^{120.5}$ ($T_2 \approx 2^{125.3}$ for unpadded two-block \DM{}).

\begin{figure}[t]
\hrule
\vspace{3pt}
\algtitle{algnum:13r256}{13-Round \AESc{}-\DM{} / \MMO{} Pseudo-Preimage Attack}
\vspace{2pt}
\hrule
\vspace{3pt}
\begin{footnotesize}
\noindent\textbf{Input:} Target digest $H \in \F_{2^8}^{16}$. \quad \textbf{Output:} Pair $(P, K)$ with $E_K(P) \xor P = H$.
\begin{enumerate}
  \item \textbf{for} $2^{32}$ distinct outer values $f_{\mathrm{free}} \in \F_{2^8}^{29}$ (with $F_0 = 0^4$) \textbf{do}
  \item \quad Run outer-slice Blue equations, $R_1$ slice equations, and the $256$-entry precomputed Red table (Tables~\ref{tab:blue-eqs-13r}--\ref{tab:red-eqs-13r}), and clear $\mathcal{L}$.
  \item \quad \textbf{for each} outer $10$-byte assignment $\mathbf{b} \setminus \{b_9\} \in \F_{2^8}^{10}$ \textbf{do}
  \item \quad\quad Execute Steps~2--6 of Table~\ref{tab:blue-eqs-13r} ($56$ S-boxes).
  \item \quad\quad \textbf{for each} $b_9 = V_7[12] \in \F_{2^8}$ \textbf{do}
  \item \quad\quad\quad Execute Steps~7--9 of Table~\ref{tab:blue-eqs-13r} ($88$ S-boxes) to obtain $(\mathbf{x}, \widehat{\tau}, \widehat{\sigma}_{256}^{(13)})$ and append $\mathbf{x}$ to $\mathcal{L}[\widehat{\tau}, \widehat{\sigma}_{256}^{(13)}]$.
  \item \quad \textbf{for each} nonempty bucket index $\widehat{\tau}$ in $\mathcal{L}$ \textbf{do}
  \item \quad\quad Run per-bucket $R_1$ ($1$ S-box, Table~\ref{tab:red-eqs-13r} Part~A).
  \item \quad\quad \textbf{for each} $u_R \in \F_{2^8}$ \textbf{do}
  \item \quad\quad\quad Evaluate $\widetilde{\sigma}_{256}^{(13)}(\widehat{\tau}, u_R)$ via Table~\ref{tab:red-eqs-13r} Part~C ($20$ S-boxes).
  \item \quad\quad\quad \textbf{for each} $\mathbf{x} \in \mathcal{L}[\widehat{\tau}, \widetilde{\sigma}_{256}^{(13)}]$ \textbf{do}
  \item \quad\quad\quad\quad Set the Red starting bytes~\eqref{eq:curve13r}, expand $(X_5, Y_6, Y_7)$ bidirectionally to $(P, C, K)$ (checking $C \xor P = H$ as a secondary filter), and return $(P, K)$ if $C \xor P = H$.
\end{enumerate}
\end{footnotesize}
\vspace{1pt}
\hrule
\caption{Pseudo-preimage attack procedure for $13$-round \AESc{}-\DM{}/\MMO{}.}
\label{alg:13r256}
\end{figure}

\begin{table}[t]
\centering
\caption{Operation counts per outer slice for $13$-round \AESc{}-\DM{}/\MMO{} ($2^{96}$ pairs, $M = 2^{88}$).}
\label{tab:cost13r}
\footnotesize
\setlength{\tabcolsep}{3.5pt}
\renewcommand{\arraystretch}{1.12}
\begin{tabular}{@{}lcccc@{}}
\toprule
Phase & S-Boxes & Unit Cost & Count / Slice & Total ($T_1$) \\
\midrule
Full $13$-round \AESc{} enc.          & $256$     & $1.0000$    & ---           & Reference unit \\
\midrule
Outer-slice precomp.\ ($B, R_1, R_2$) & $2{,}314$ & $9.0391$    & $1$           & $\approx 0.0000$ \\
Outer Blue loop (Steps~2--6)          & $56$      & $0.2188$    & $2^{80}$      & $0.0009$ \\
Inner Blue loop (Steps~7--9, $b_9$)   & $88$      & $0.3438$    & $2^{88}$      & $0.3438$ \\
Per-bucket recovery ($R_1$)           & $1$       & $0.0039$    & $\le 2^{80}$  & $\approx 0.0000$ \\
Red evaluation ($R_2$)                & $20$      & $0.0781$    & $\le 2^{88}$  & $\le 0.0781$ \\
Candidate expand and check            & $\le 256$ & $\le 1.0000$& $2^{88}$      & $\le 1.0000$ \\
\midrule
\multicolumn{4}{@{}l}{\textbf{Total / slice ($2^{96}$ pairs, $T_1 \approx 2^{120.5}$)}} & \textbf{$\approx 1.4227$} \\
\bottomrule
\multicolumn{5}{@{}p{0.96\textwidth}@{}}{\scriptsize Costs follow Sect.~\ref{sec:notation} (S-box counting; linear operations omitted). Rounded to four decimals; total uses the unrounded sum ($1.422745$).} \\
\end{tabular}
\end{table}

\section{Low-Memory Preimage Attack on 11-Round \AESc{}}
\label{sec:aes256-11r}

This section presents a low-memory classical MITM preimage attack on $11$-round \AESc{} in \DM{} and \MMO{} modes.

\subsection{MITM Characteristic}
\label{sec:dof_consumption}

For $R$-round \AESc{} and $s = 3$, the map $(P, K) \mapsto (X_3, Y_4, Y_5)$ is a bijection on $\F_{2^8}^{48}$ whose inverse is independent of $H$, recovering $(\RK_4, \RK_5)$ via
\begin{align}
  \RK_4 &= \MC(\SR(\SB(X_3))) \xor \ISB(Y_4), \label{eq:dis3-rk1}\\
  \RK_5 &= \MC(\SR(Y_4)) \xor \ISB(Y_5), \label{eq:dis3-rk2}
\end{align}
expanding $(\RK_4, \RK_5)$ bidirectionally to $\RK_0..\RK_{11}$ (and $K = (\RK_0, \RK_1)$), and decrypting backward from $X_3$ to $P = X_0 \xor \RK_0$.

\begin{figure}[p]
\centering
\resizebox{!}{0.82\textheight}{%
\includegraphics{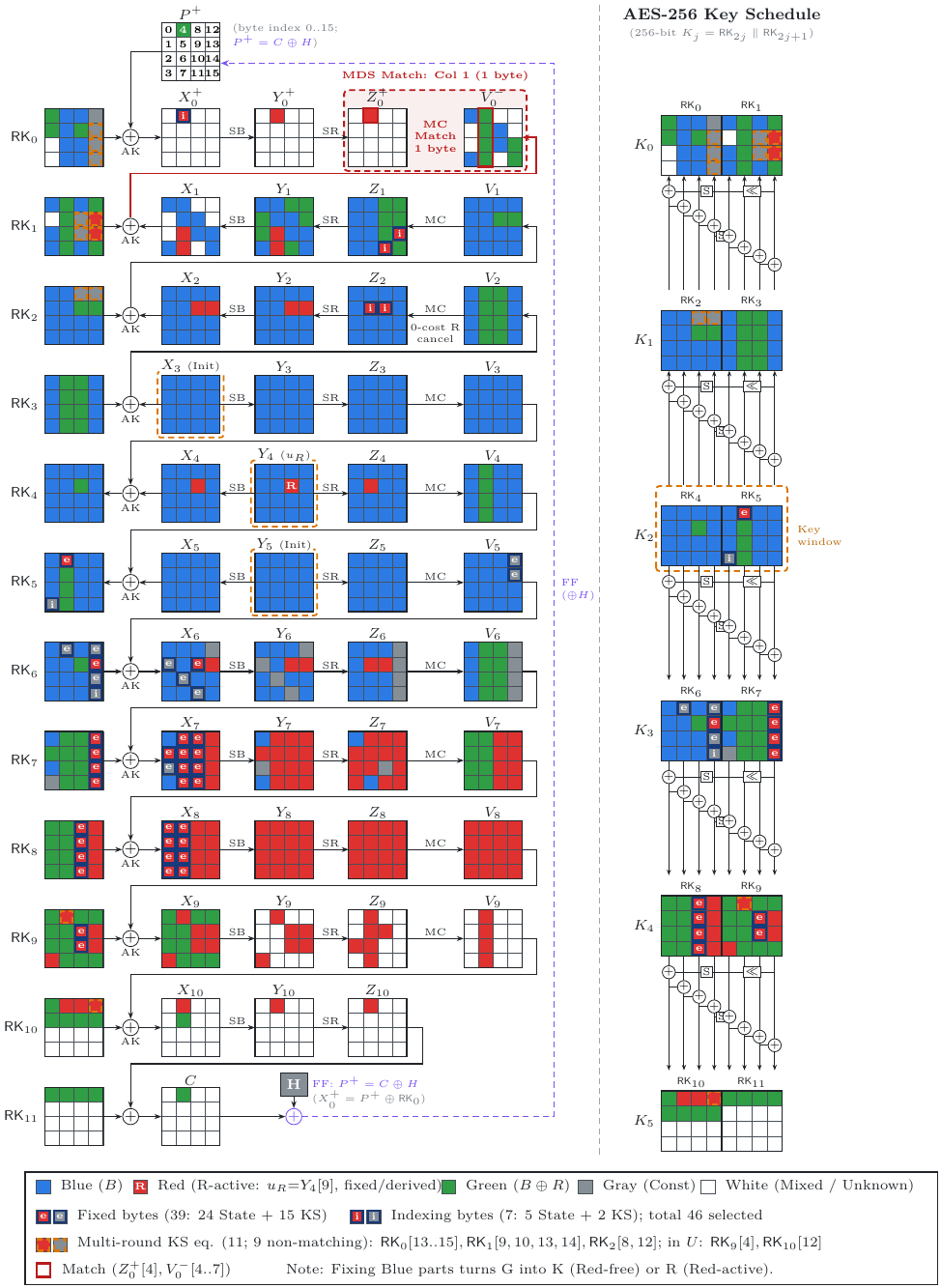}%
}
\caption{MITM characteristic for $11$-round \AESc{}-\DM{}/\MMO{} starting from $(X_3, Y_4, Y_5)$ with Round-$0$ Column-$1$ matching.}
\label{fig:trail-dm}
\end{figure}

Fig.~\ref{fig:trail-dm} depicts the 11-round MITM characteristic starting from $(X_3, Y_4, Y_5)$.
We place the single Red neutral byte at $u_R = Y_4[9] \in \F_{2^8}$ and assign the remaining $I_B = 47$ bytes of $(X_3, Y_4, Y_5)$ to the Blue starting vector $\mathbf{x} \in \F_{2^8}^{47}$.

\paragraph{Forward and Backward Cancellation.}
Because $u_R = Y_4[9]$ sits in the middle state, both outer boundary states $X_3$ and $Y_5$ carry no Red difference.
By~\eqref{eq:dis3-rk1}--\eqref{eq:dis3-rk2}, $\RK_4$ varies only in $\RK_4[9]$ and $\RK_5$ varies only in Column~$1$, with $\Delta \RK_5[4..7] = \MC(0, \Delta Y_4[9], 0, 0)^\top$.
This yields two simultaneous effects:
\begin{itemize}
  \item \emph{Restricted forward propagation:} In the key schedule, $\RK_6[0..7]$ remain completely Red-inactive, while $\RK_6[8..11]$ and $\RK_6[12..15]$ inherit only $\Delta\RK_4[9]$ at $\RK_6[9,13]$. Since $Y_5$ (and hence $V_5$) has no Red difference, Round~$6$ starts with just two Red-active state bytes ($X_6[9,13]$) and one Red-active key-schedule S-box input ($\RK_6[13]$).
  \item \emph{Backward $\IMC$ cancellation:} Stepping backward in the key schedule, Columns~$1$ and~$2$ of $\RK_3$ both inherit $\Delta \RK_5[4..7] = \MC(0, \Delta Y_4[9], 0, 0)^\top$. Because $X_3$ is Red-inactive, $V_2 = X_3 \xor \RK_3$ carries these two $\MC$-image columns directly into Round-$2$ $\IMC$. Applying $\IMC$ cancels the eight active bytes down to just two bytes $Z_2[5,9]$ (corresponding to $Y_2[9,13]$) without additional linear-layer constraints.
\end{itemize}

\paragraph{Round-0 Matching.}
Forward computation continues from $X_6[9,13]$ through Rounds~$6$--$10$ and crosses the feed-forward via $P^+ = C \xor H$ and $X_0^+ = P^+ \xor \RK_0$ to reach $Z_0^+[4] = S(X_0^+[4])$.
Backward computation reaches Round~$0$ with only four active S-boxes relevant to the match ($Y_2[9,13]$ and $Y_1[6,7]$), producing $V_0^-[4..7]$.
Matching uses Row~$0$ of Round-$0$ $\IMC$ on Column~$1$:
\begin{equation}
  \sigma_{256}^{(11)}(\mathbf{x}, u_R) \;=\; Z_0^+[4] \xor \hex{0e}\,V_0^-[4] \xor \hex{0b}\,V_0^-[5] \xor \hex{0d}\,V_0^-[6] \xor \hex{09}\,V_0^-[7] \;=\; 0.
  \label{eq:match256-dm}
\end{equation}
Because $(\hex{0e}, \hex{0b}, \hex{0d}, \hex{09})$ is Row~$0$ of $\IMC$, the linear combination of $V_0^-[4..7]$ equals $Z_0^-[4] = S(X_0^-[4])$, so~\eqref{eq:match256-dm} holds if and only if $(E_K(P^-) \xor P^-)[4] = H[4]$.

Under the additive split~\eqref{eq:hat-split}, $\widehat{Z}_0^+[4] = 0$ because $X_0^+[4]$ is Red-active, while on the backward side $\Delta\RK_1[4..7] = \MC(0, u_R, 0, 0)^\top$ projects to zero under $\IMC_0$ and $\Delta X_1[4,5] = (0,0)$.
Consequently,~\eqref{eq:match256-dm} separates directly as
\begin{align}
  \widehat{\sigma}_{256}^{(11)}(\mathbf{x}) &\;=\; \IMC_0(\widehat{V}_0^-[4..7]), \nonumber\\
  \widetilde{\sigma}_{256}^{(11)}(\widehat{a}, u_R) &\;=\; S(X_0^+[4]) \xor \hex{0d}\,S^{-1}(Y_1[6]) \xor \hex{09}\,S^{-1}(Y_1[7]),
  \label{eq:red-diff}
\end{align}
matching $\widehat{\sigma}_{256}^{(11)}(\mathbf{x}) = \widetilde{\sigma}_{256}^{(11)}(\widehat{a}, u_R)$ and showing why no backward key-schedule S-boxes enter $U$.

Collecting every Red-active S-box affecting~\eqref{eq:match256-dm} yields $|U| = 53$ S-box inputs.
This consists of one pure-Red starting S-box $Y_4[9]$ and $52$ Blue-dependent S-boxes in $U_B = U \setminus \{Y_4[9]\}$:
\begin{itemize}
  \item \emph{Key schedule ($11$):} $\RK_6[13]$, $\RK_7[12..15]$, $\RK_8[12..15]$, $\RK_9[13]$, $\RK_{10}[12]$.
  \item \emph{Forward state ($38$):} $Y_4[9]$, $X_6[9,13]$, $X_7[1,4..15]$, $X_8[0..15]$, $X_9[3,4,9,14]$, $X_{10}[4]$, $X_0^+[4]$.
  \item \emph{Backward state ($4$):} $Y_2[9,13]$, $Y_1[6,7]$.
\end{itemize}

\subsection{Guess-and-Determine Enumeration}
\label{sec:gd_solve}

\paragraph{Constraint Selection.}
\label{sec:constraints}
Although $|U_B| = 52$, cross-round dependencies allow all $53$ inputs in $U$ to be derived from only $46$ selected positions ($29$ state and $17$ key-schedule positions).
Table~\ref{tab:constraints} partitions these into $k = 39$ fixed and $m = 7$ indexing positions, with recovery $R_1$ and Red evaluation $R_2$ in Table~\ref{tab:red-eqs-11r}:
\begin{itemize}
  \item \emph{Multi-round state reuse:} Fixing $V_5[12], \RK_6[12], X_6[1,6,11]$, and $\RK_7[12..15]$ determines Column~$3$ of Round-$6$ \MC{} and hence $X_7[12..15]$. Together with $X_7[1,2,4..11]$, this supplies Columns~$2$ and~$3$ of Round-$7$ \MC{}, giving $X_8[8..15]$ and completing $X_8$, which determines $X_9[3,4,9,14]$ and $X_{10}[4]$ without extra state constraints.
  \item \emph{Multi-round key-schedule reuse:} Selected key-schedule bytes feed multiple rounds simultaneously. In particular, $\RK_6[4]$, $\RK_6[12]$, and $\RK_9[13]$ determine $\RK_{10}[12] = \RK_6[4] \xor \RK_6[12] \xor S(\RK_9[13]) \xor \hex{10}$, yielding both $\RK_{10}[12]$ and $\RK_{10}[4]$ needed for $X_{10}[4]$. Likewise, $\RK_5[4]$ and $\RK_5[3]$ determine $\RK_9[4]$ and $\RK_9[3]$.
\end{itemize}

In Fig.~\ref{fig:trail-dm}, $11$ key-schedule bytes determined by multi-round identities are highlighted: $\RK_9[4]$ and $\RK_{10}[12]$ (Table~\ref{tab:red-eqs-11r}), plus nine bytes in $\RK_0..\RK_2$ not entering matching ($\RK_2[8,12]$, $\RK_1[9,10,13,14]$, $\RK_0[13..15]$).
The remaining constant byte $\RK_0[12] = \RK_2[12] \xor \RK_2[8]$ follows locally from the gold-bordered bytes $\RK_2[8,12]$.
Writing $G := \SW(\RW(\RK_7^{(3)})) \xor (\hex{08},0,0,0)^\top$, backward column recurrences directly express all nine bytes from Table~\ref{tab:constraints}:
{\footnotesize
\begin{align}
  \RK_2^{(3)} &= \RK_6^{(3)} \xor \RK_6^{(1)}, &
  \RK_2^{(2)} &= \RK_8^{(2)} \xor \RK_6^{(1)} \xor G, &
  \RK_0^{(3)} &= \RK_8^{(3)} \xor G, \nonumber\\
  \RK_1^{(3)} &= \RK_7^{(3)} \xor \RK_9^{(2)} \xor S(\RK_8^{(3)}), &
  \RK_1^{(2)} &= \RK_9^{(2)} \xor S(\RK_8^{(3)}) \xor S(\RK_6^{(3)}). \span\span \label{eq:11r-gold-ks}
\end{align}
}

\begin{table}[t]
\centering
\caption{The 46 constraint positions for $11$-round \AESc{}-\DM{}/\MMO{} ($39$ fixed \textsf{e}, $7$ indexing \textsf{i}), determining all $53$ inputs in $U$.}
\label{tab:constraints}
\footnotesize
\setlength{\tabcolsep}{3pt}
\renewcommand{\arraystretch}{1.08}
\begin{tabular}{@{}lcc>{\raggedright\arraybackslash}p{0.40\textwidth}@{}}
\toprule
\textbf{Layer} & \textbf{Role} & \textbf{Count} & \textbf{Byte Positions (Col.-Major)} \\
\midrule
State (Rd~5 $\MC$ / $\AK_6$) & Fixed (\textsf{e}) & $2 + 4$ & $V_5[12,13]$,\; $X_6[1,6,9,11]$ \\
State ($\AK_7$ / $\AK_8$) & Fixed (\textsf{e}) & $10 + 8$ & $X_7[1,2,4..11]$,\; $X_8[0..7]$ \\
Key Sched.\ ($\RK_5..\RK_7$) & Fixed (\textsf{e}) & $1+4+4$ & $\RK_5[4]$,\; $\RK_6[4,12..14]$,\; $\RK_7[12..15]$ \\
Key Sched.\ ($\RK_8, \RK_9$) & Fixed (\textsf{e}) & $4 + 2$ & $\RK_8[8..11]$,\; $\RK_9[9,10]$ \\
\midrule
State (FF $\AK_0$) & Indexing (\textsf{i}) & $1$ & $X_0^+[4]$ \\
State (Bwd Rd~2/1) & Indexing (\textsf{i}) & $2 + 2$ & $Z_2[5,9]$ ($\leftrightarrow Y_2[9,13]$),\; $Z_1[11,14]$ ($\leftrightarrow Y_1[7,6]$) \\
Key Sched.\ ($\RK_5, \RK_6$) & Indexing (\textsf{i}) & $1 + 1$ & $\RK_5[3]$,\; $\RK_6[15]$ \\
\midrule
\textbf{Total} & \textbf{39 \textsf{e} + 7 \textsf{i}} & \textbf{46} & \textbf{29 State ($24\,\textsf{e}{+}5\,\textsf{i}$) + 17 KS ($15\,\textsf{e}{+}2\,\textsf{i}$)} \\
\bottomrule
\end{tabular}
\end{table}

\paragraph{Cross-Round Linear Eliminations.}
Since this characteristic uses no zero-Blue conditions ($F_0 = \emptyset$), fixing the $39$ outer fixed Blue parts $f_{\mathrm{free}} \in \F_{2^8}^{39}$ in Table~\ref{tab:constraints} leaves $g = 8$ Blue degrees of freedom.
Two cross-round $\F_{2^8}$-linear eliminations~\cite{BDF11} break the local Round-$6$ stall:
\begin{enumerate}
  \item \emph{Column-difference elimination in Round~$6$:} Since $(\RK_7[0], \widehat{\RK}_7[1], \RK_7[2,3]) \xor \widehat{\RK}_7[4..7] = \widehat{\RK}_5[4..7]$ and $(X_7[0], \widehat{X}_7[1], X_7[2,3])$, $\widehat{X}_7[4..7]$ are known,
  \begin{equation}
    \begin{aligned}
      \widehat{D}_6 &:= V_6[0..3] \xor \widehat{V}_6[4..7] \\
                    &\;= (X_7[0], \widehat{X}_7[1], X_7[2,3]) \xor \widehat{X}_7[4..7] \xor \widehat{\RK}_5[4..7], \\
      \IMC(\widehat{D}_6) &= \bigl(Y_6[0]\xor Y_6[4],\, Y_6[5],\, Y_6[10]\xor Y_6[14],\, Y_6[15]\xor Y_6[3]\bigr)^\top,
    \end{aligned}
    \label{eq:stage2-delta6}
  \end{equation}
  where Red-active $Y_6[9]$ drops out ($\widehat{Y}_6[9] = 0$).
  Rows~$1$, $2$, $0$, and~$3$ of~\eqref{eq:stage2-delta6} successively supply $Y_6[5]$, $Y_6[10]$, $Y_6[0]$, and $Y_6[15]$ (and $\RK_6[15]$).
  \item \emph{Cross-round key-schedule cancellation:} Combining four key-schedule relations eliminates intermediate unknowns while Red-active $S(\RK_8[13,14])$ drops out:
  \begin{equation}
    \widehat{\RK}_7[9,10] = \widehat{\RK}_5[5,6] \xor \widehat{\RK}_9[9,10],
    \quad
    \widehat{V}_6[9,10] = \widehat{\RK}_7[9,10] \xor \widehat{X}_7[9,10].
    \label{eq:step6-ks}
  \end{equation}
\end{enumerate}

\begin{figure}[t]
\centering
\resizebox{\textwidth}{!}{%
\includegraphics{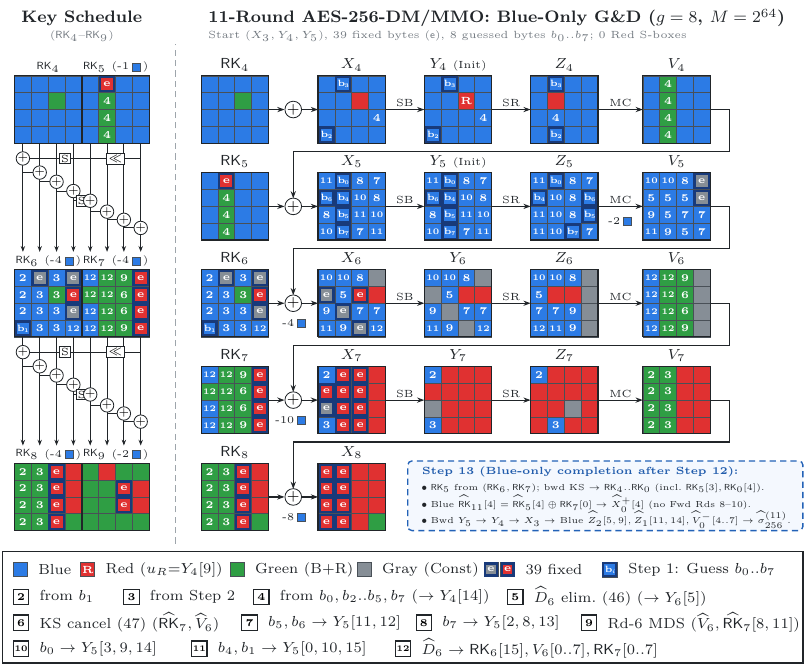}%
}
\caption{Blue-only enumeration (Steps~1--13) for $11$-round \AESc{}-\DM{}/\MMO{} (Table~\ref{tab:gd-11r-aes256}).}
\label{fig:solver-steps}
\end{figure}

Equipped with~\eqref{eq:stage2-delta6}--\eqref{eq:step6-ks}, we enumerate the Blue space by guessing the eight-byte vector
{\small
\begin{equation}
  \mathbf{b} = (b_0,\dots,b_7) = \bigl(\gr{Y_5[4]},\, \gr{\RK_6[3]},\, \gr{Y_4[3]},\, \gr{Y_4[4]},\, \gr{Y_5[5]},\, \gr{Y_5[6]},\, \gr{Y_5[1]},\, \gr{Y_5[7]}\bigr) \in \F_{2^8}^{8}.
  \label{eq:dm-seeds}
\end{equation}
}
Fig.~\ref{fig:solver-steps} summarizes the resulting 13-step Blue-only deduction (showing $\RK_5[3], \RK_6[15], \RK_7[3]$ before bucket fixing and $\RK_8[15], X_8[15]$ as Green relative to Fig.~\ref{fig:trail-dm}), and Table~\ref{tab:gd-11r-aes256} lists all explicit $\F_{2^8}$ equations following Table~\ref{tab:gd-notation}.
Every Red-active S-box output carries $\widehat{W} = 0$ and drops out of all Blue linear equations.
This covers the state bytes $Y_4[9]$, $Y_6[9,13]$, $Y_7[1,4..15]$, $Y_8[0..15]$, $Y_9[3,4,9,14]$, $Z_{10}[4]$, $X_4[9]$, $X_2[9,13]$, and $X_1[6,7]$, together with the key-schedule outputs $S(\RK_6[13])$, $S(\RK_7[12..15])$, $S(\RK_8[12..15])$, $S(\RK_9[13])$, and $S(\RK_{10}[12])$.
The round constants $\hex{08}$ at $\RK_8[0]$ and $\hex{10}$ at $\RK_{10}[0]$ are absorbed into the Red parts $\widetilde{\RK}_8[0]$ and $\widetilde{\RK}_{10}[0]$.
Step~1 assigns $\mathbf{b}$, Steps~2--4 solve Columns~$0$--$1$ of Round~$7$ and Column~$1$ of Round~$4$, and Steps~5--6 apply~\eqref{eq:stage2-delta6}--\eqref{eq:step6-ks}.
Steps~7--12 then complete Rounds~$5$--$6$ and $(\RK_6, \RK_7)$, while Step~13 recovers $(X_3, Y_4)$, backward keys, $\widehat{\sigma}_{256}^{(11)}$, and the seven-byte bucket index
\[
  \widehat{\tau} \;=\; \bigl(\rd{\RK_6[15]},\; \rd{\RK_5[3]},\; \rd{\widehat{X}_0^+[4]},\; \rd{\widehat{Z}_2[5]},\; \rd{\widehat{Z}_2[9]},\; \rd{\widehat{Z}_1[11]},\; \rd{\widehat{Z}_1[14]}\bigr) \;\in\; \F_{2^8}^{7}.
\]

\paragraph{Red-Phase Evaluation.}
Table~\ref{tab:red-eqs-11r} gives the complete Red-phase evaluation ($R_1$, outer-slice Red precomputation, and $R_2$) in the same unified format as Sects.~\ref{sec:aes192}--\ref{sec:aes256-13r}.
Twenty-one of the $24$ non-$\widehat{\tau}$ derived inputs in $U$ (all except $\widehat{\RK}_8[15], \widehat{X}_8[15], \widehat{X}_9[3]$) depend on $f_{\mathrm{free}}$ (computed once per outer slice using $5$ S-boxes), leaving only $1$ S-box for per-bucket $R_1$.
Similarly, $44$ of the $53$ Red-active S-boxes in $U$ depend only on $(f_{\mathrm{free}}, u_R)$ and precompute into a $256$-entry outer-slice Red table, reducing per-bucket Red evaluation $R_2(\widehat{\tau}, u_R)$ to just $9$ S-boxes.

\begin{table}[p]
\centering
\caption{Blue-only guess-and-determine equations for Steps~1--13 of $11$-round \AESc{}-\DM{}/\MMO{} (Fig.~\ref{fig:solver-steps}).}
\label{tab:gd-11r-aes256}
\footnotesize
\setlength{\tabcolsep}{4pt}
\renewcommand{\arraystretch}{1.08}
\begin{tabular}{|>{\raggedleft\arraybackslash}p{1.6em}|>{\raggedright\arraybackslash}p{\dimexpr\textwidth-1.6em-4\tabcolsep-1.2pt\relax}|}
\hline
1. & Assign arbitrary values to $\mathbf{b} = (\gr{\RK_6[3]},\,\gr{Y_4[3,4]},\,\gr{Y_5[1,4..7]}) \in \F_{2^8}^{8}$ of~\eqref{eq:dm-seeds}. \\ \hline
2. & $\widehat{\RK}_8[3] = \gr{\RK_6[3]}$, \quad $\widehat{V}_7[3] = \widehat{\RK}_8[3] \xor \gy{\widehat{X}_8[3]}$, \quad $Y_7[0] = \hex{f6}\,\widehat{V}_7[3]$ \\
   & $\widehat{V}_7[0..2] = (\hex{02}\,Y_7[0],\, Y_7[0],\, Y_7[0])$, \quad $\widehat{\RK}_8[0..2] = \widehat{V}_7[0..2] \xor \gy{\widehat{X}_8[0..2]}$, \quad $\RK_6[0..2] = \widehat{\RK}_8[0..2]$ \\ \hline
3. & $\widehat{\RK}_8[4] = \gy{\RK_6[4]} \xor \widehat{\RK}_8[0]$, \quad $\widehat{V}_7[4] = \widehat{\RK}_8[4] \xor \gy{\widehat{X}_8[4]}$, \quad $Y_7[3] = \widehat{V}_7[4]$ \\
   & $\widehat{V}_7[5..7] = (Y_7[3],\, \hex{03}\,Y_7[3],\, \hex{02}\,Y_7[3])$, \quad $\widehat{\RK}_8[5..7] = \widehat{V}_7[5..7] \xor \gy{\widehat{X}_8[5..7]}$ \\
   & $\RK_6[5..7] = \widehat{\RK}_8[5..7] \xor \widehat{\RK}_8[1..3]$, \quad $(\RK_6[8], \widehat{\RK}_6[9], \RK_6[10,11]) = \gy{\widehat{\RK}_8[8..11]} \xor \widehat{\RK}_8[4..7]$ \\ \hline
4. & $\widehat{V}_4[4] = \gr{X_5[4]} \xor \gy{\widehat{\RK}_5[4]}$, \quad $\bl{\mathbf{Y_4[14]}} = \widehat{V}_4[4] \xor \hex{02}\,\gr{Y_4[4]} \xor \gr{Y_4[3]}$ \\
   & $\widehat{V}_4[5..7] = \MC_{1..3}(\gr{Y_4[4]}, 0, \bl{\mathbf{Y_4[14]}}, \gr{Y_4[3]})$, \quad $\widehat{\RK}_5[5..7] = \widehat{V}_4[5..7] \xor \gr{X_5[5..7]}$ \\
\hline
\end{tabular}
\end{table}

\begin{table}[!htbp]
\centering
\caption{Red-phase evaluation for $11$-round \AESc{}-\DM{}/\MMO{}: recovery $R_1$, outer-slice precomputation, and $R_2(\widehat{\tau}, u_R)$.}
\label{tab:red-eqs-11r}
\footnotesize
\setlength{\tabcolsep}{4pt}
\renewcommand{\arraystretch}{1.18}
\begin{tabular}{|>{\raggedright\arraybackslash}p{2.0cm}|>{\raggedright\arraybackslash}p{\dimexpr\textwidth-2.0cm-4\tabcolsep-1.2pt\relax}|}
\hline
\multicolumn{2}{|>{\raggedright\arraybackslash}p{\dimexpr\textwidth-2\tabcolsep-0.8pt\relax}|}{\textbf{Part A --- Red Recovery $R_1$ (5 SBs in slice, 1 SB per bucket, 0 non-local elim.):}} \\ \hline
Slice  & $X_6[12] = \gy{V_5[12]} \xor \gy{\RK_6[12]}$, \quad $\widehat{X}_6[13] = \gy{V_5[13]} \xor \gy{\widehat{\RK}_6[13]}$ \\
       & $V_6[12..15] = \MC(\SB(X_6[12], \gy{X_6[1]}, \gy{X_6[6]}, \gy{X_6[11]}))$ ($4$ SBs) \\
       & $\widehat{X}_7[12..15] = V_6[12..15] \xor \gy{\widehat{\RK}_7[12..15]}$, \quad $\widehat{\RK}_8[12..14] = (\gy{\RK_6[12]}, \gy{\widehat{\RK}_6[13]}, \gy{\RK_6[14]}) \xor \gy{\widehat{\RK}_8[8..10]}$ \\
       & $\widehat{X}_8[8..11] = \MC(0, 0, S(\gy{X_7[2]}), 0) \xor \gy{\widehat{\RK}_8[8..11]}$ ($1$ SB), \quad $\widehat{X}_8[12..14] = \widehat{\RK}_8[12..14]$ \\
       & $\widehat{X}_9[4] = \gy{\widehat{\RK}_5[4]}$, \quad $\widehat{X}_9[9] = \gy{\widehat{\RK}_9[9]}$, \quad $\widehat{\RK}_9[13] = \gy{\widehat{\RK}_7[13]} \xor \gy{\widehat{\RK}_9[9]}$, \quad $\widehat{X}_9[14] = \gy{\widehat{\RK}_7[14]} \xor \gy{\widehat{\RK}_9[10]}$ \\
       & $\widehat{\RK}_{10}[12] = \gy{\RK_6[12]} \xor \gy{\RK_6[4]}$, \quad $\widehat{\RK}_{10}[8] = \widehat{\RK}_8[12] \xor \widehat{\RK}_{10}[12]$, \quad $\widehat{X}_{10}[4] = \gy{\widehat{\RK}_8[8]} \xor \widehat{\RK}_{10}[8]$ \\ \hline
Bucket & $\widehat{X}_8[15] = \widehat{\RK}_8[15] = \rd{\RK_6[15]} \xor \gy{\widehat{\RK}_8[11]}$, \quad $\widehat{X}_9[3] = \rd{\RK_5[3]} \xor S(\rd{\RK_6[15]})$ ($1$ SB) \\
\hline
\end{tabular}
\end{table}

\subsection{Attack Procedure and Complexity}
\label{sec:dm_alg}

Algorithm~\ref{algnum:attack256} (Fig.~\ref{alg:attack256}) specifies the $11$-round pseudo-preimage attack on \AESc{}-\DM{} and \AESc{}-\MMO{}, and Table~\ref{tab:cost11r-256} accounts for all S-box evaluations per outer slice ($2^{72}$ tested $(P^-, K)$ inputs).
Each outer iteration over $f_{\mathrm{free}} \in \F_{2^8}^{39}$ precomputes $2$ slice-constant Blue S-boxes $S(\RK_6[12,14])$, $5$ $R_1$ S-boxes, and $44 \times 256$ $R_2$ S-boxes.
It then generates $2^{64}$ distinct Blue states (memory $M = 2^{64}$) using $16$ S-boxes in Steps~2--12 and $72$ S-boxes in Step~13 ($88/216 \approx 0.4074$ full $11$-round encryptions).
Across at most $2^{56}$ nonempty buckets $\widehat{\tau}$, per-bucket $R_1$ takes $1$ S-box (amortized $\approx 0$) and $R_2$ takes at most $2^{64}$ evaluations of $9$ S-boxes ($9/216 \approx 0.0417$ encryptions), followed by at most $1.0000$ encryption for candidate verification.
Running $2^{56}$ outer iterations tests $2^{128}$ distinct inputs in expected time $T_1 \approx 2^{120}$ with $M = 2^{64}$ ($T_2 \approx 2^{125}$ for unpadded two-block \DM{}), omitting the constant factor. Retaining that factor yields $1.4491 \cdot 2^{120} = 2^{120.535}$ ($T_2 \approx 2^{125.3}$).

\begin{figure}[t]
\hrule
\vspace{3pt}
\algtitle{algnum:attack256}{11-Round \AESc{}-\DM{} / \MMO{} Pseudo-Preimage Attack}
\vspace{2pt}
\hrule
\vspace{3pt}
\begin{footnotesize}
\noindent\textbf{Input:} Target digest $H \in \F_{2^8}^{16}$. \quad \textbf{Output:} Pair $(P^-, K)$ with $E_K(P^-) \xor P^- = H$.
\begin{enumerate}
  \item \textbf{for} $2^{56}$ distinct assignments of the $39$ outer fixed Blue parts $f_{\mathrm{free}} \in \F_{2^8}^{39}$ \textbf{do}
  \item \quad Run outer-slice $R_1$ and the $256$-entry precomputed Red table (Table~\ref{tab:red-eqs-11r}, Parts~A--B), and clear $\mathcal{L}$.
  \item \quad \textbf{for each} $\mathbf{b} \in \F_{2^8}^{8}$ \textbf{do}
  \item \quad\quad Deduce $(\mathbf{x}, \widehat{\tau}, \widehat{\sigma}_{256}^{(11)})$ from $(H, f_{\mathrm{free}}, \mathbf{b})$ via Table~\ref{tab:gd-11r-aes256} and append $\mathbf{x}$ to $\mathcal{L}[\widehat{\tau}, \widehat{\sigma}_{256}^{(11)}]$.
  \item \quad \textbf{for each} nonempty bucket index $\widehat{\tau}$ in $\mathcal{L}$ \textbf{do}
  \item \quad\quad Run per-bucket $R_1$ ($1$ S-box, Table~\ref{tab:red-eqs-11r}, Part~A).
  \item \quad\quad \textbf{for each} $u_R \in \F_{2^8}$ \textbf{do}
  \item \quad\quad\quad Evaluate $\widetilde{\sigma}_{256}^{(11)}(\widehat{\tau}, u_R)$ via Table~\ref{tab:red-eqs-11r}, Part~C ($9$ S-boxes).
  \item \quad\quad\quad \textbf{for each} $\mathbf{x} \in \mathcal{L}[\widehat{\tau}, \widetilde{\sigma}_{256}^{(11)}]$ \textbf{do}
  \item \quad\quad\quad\quad Set $Y_4[9] \gets u_R$, expand $(X_3, Y_4, Y_5)$ bidirectionally to $(P^-, C, K)$ (checking $C \xor P^- = H$ as a secondary filter), and return $(P^-, K)$ if $C \xor P^- = H$.
\end{enumerate}
\end{footnotesize}
\vspace{1pt}
\hrule
\caption{Pseudo-preimage attack procedure for $11$-round \AESc{}-\DM{}/\MMO{}.}
\label{alg:attack256}
\end{figure}

\begin{table}[t]
\centering
\caption{Operation counts per outer slice for $11$-round \AESc{}-\DM{}/\MMO{} ($2^{72}$ pairs, $M = 2^{64}$).}
\label{tab:cost11r-256}
\footnotesize
\setlength{\tabcolsep}{3.5pt}
\renewcommand{\arraystretch}{1.12}
\begin{tabular}{@{}lcccc@{}}
\toprule
Phase & S-Boxes & Unit Cost & Count / Slice & Total ($T_1$) \\
\midrule
Full $11$-round \AESc{} enc.              & $216$      & $1.0000$    & ---           & Reference unit \\
\midrule
Outer-slice precomp.\ ($B, R_1, R_2$)$^a$ & $11{,}271$ & $52.1806$   & $1$           & $\approx 0.0000$ \\
Blue enumeration (Steps~2--12)            & $16$       & $0.0741$    & $2^{64}$      & $0.0741$ \\
Blue completion (Step~13)$^b$             & $72$       & $0.3333$    & $2^{64}$      & $0.3333$ \\
Per-bucket recovery ($R_1$)               & $1$        & $0.0046$    & $\le 2^{56}$  & $\approx 0.0000$ \\
Red evaluation ($R_2$)                    & $9$        & $0.0417$    & $\le 2^{64}$  & $\le 0.0417$ \\
Candidate expand and check                & $\le 216$  & $\le 1.0000$& $2^{64}$      & $\le 1.0000$ \\
\midrule
\multicolumn{4}{@{}l}{\textbf{Total / slice ($2^{72}$ pairs, $T_1 \approx 2^{120}$)}$^c$} & \textbf{$\approx 1.4491$} \\
\bottomrule
\multicolumn{5}{@{}p{0.96\textwidth}@{}}{\scriptsize Costs follow Sect.~\ref{sec:notation} (S-box counting; linear operations omitted). $^a$Includes $2$ slice-constant Blue S-boxes $S(\RK_6[12,14])$, $5$ $R_1$ slice S-boxes, and $44 \times 256 = 11{,}264$ $R_2$ precomputation S-boxes. $^b$Comprises $13$ key-schedule S-boxes ($S(\RK_6[15])$ and $\RK_5, \RK_4, \RK_3$ final columns) and $59$ backward state S-boxes ($12$ in $Y_5$, $15$ in $Y_4$, $16$ in $Z_3$, $14$ in $Z_2$, and $2$ in $Z_1[1,4]$). $^c$Retaining the factor $1.4491$ yields $T_1 = 2^{120.535}$ ($T_2 = 2^{125.268}$). Headline entries omit this constant factor and report $T_1 \approx 2^{120}$ ($T_2 \approx 2^{125}$).} \\
\end{tabular}
\end{table}

\clearpage
\section{Preimage Attack on 11-Round \AESc{}}
\label{sec:mr-11r256dm}

This section presents a MITM preimage attack on $11$-round \AESc{}-\DM{}/\MMO{} with a two-byte Red neutral vector, two zero-Blue conditions, and two-byte feed-forward matching.
Relative to Sect.~\ref{sec:aes256-11r}, using a two-byte Red neutral vector lowers the time complexity without precomputed lookup tables.

\subsection{MITM Characteristic}
\label{sec:mr-11r256dm-trail}

The three-round map $(P, K) \mapsto (X_3, Y_4, Y_5)$ is a bijection on $\F_{2^8}^{48}$ whose inverse is independent of $H$.
Given $(X_3, Y_4, Y_5)$, it recovers the two consecutive round keys $(\RK_4, \RK_5)$ via
\begin{align}
  \RK_4 &= \MC(\SR(\SB(X_3))) \xor \ISB(Y_4), \label{eq:mr-11r256dm-rk4}\\
  \RK_5 &= \MC(\SR(Y_4)) \xor \ISB(Y_5), \label{eq:mr-11r256dm-rk5}
\end{align}
expands $(\RK_4, \RK_5)$ bidirectionally to $\RK_0..\RK_{11}$ (setting $K = (\RK_0, \RK_1)$), and decrypts backward from $X_3$ to $P = X_0 \xor \RK_0$.

\begin{figure}[p]
\centering
\resizebox{!}{0.80\textheight}{%
\includegraphics{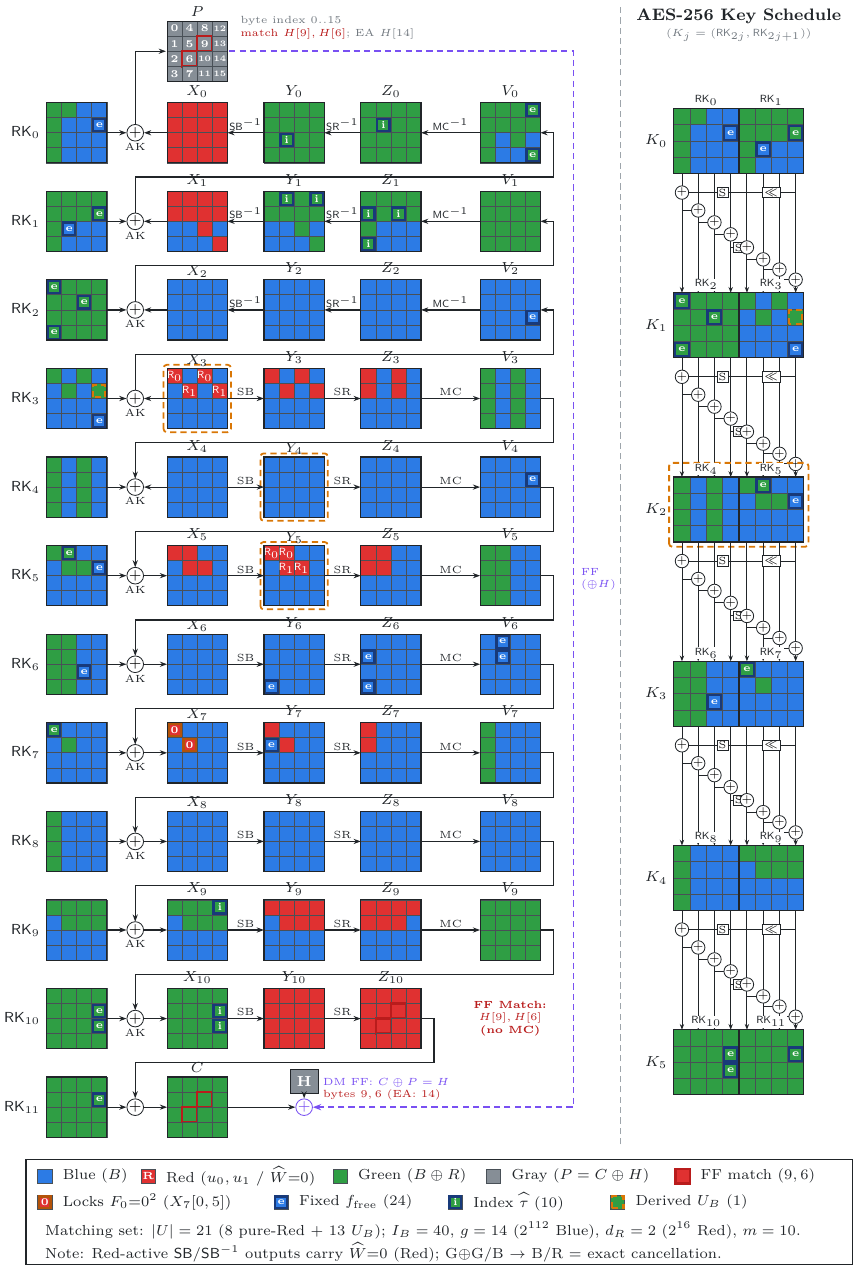}%
}
\caption{MITM characteristic for $11$-round \AESc{}-\DM{} starting from $(X_3, Y_4, Y_5)$ with two-byte feed-forward matching at bytes $9$ and $6$.}
\label{fig:mr-trail-11r256dm}
\end{figure}

Fig.~\ref{fig:mr-trail-11r256dm} illustrates the resulting $11$-round characteristic with parameters $d_R = 2$, $d_B = 4$, and $d_M = 2$.
We introduce two independent Red neutral bytes $(u_0, u_1) \in \F_{2^8}^2$ and constrain eight starting bytes across $X_3$ and $Y_5$ to the nonlinear relation
\begin{equation}
  X_3[0,8] = S^{-1}(u_0), \quad Y_5[0,4] = u_0, \qquad
  X_3[5,13] = S^{-1}(u_1), \quad Y_5[5,9] = u_1,
  \label{eq:mr-11r256dm-red}
\end{equation}
with zero Blue part ($\widehat{X}_3[0,5,8,13] = \widehat{Y}_5[0,4,5,9] = 0$).
The remaining $I_B = 48 - 8 = 40$ starting bytes form the free Blue vector $\mathbf{x} \in \F_{2^8}^{40}$.

\paragraph{Four-Round Cancellation.}
Write $a_0 := S^{-1}(u_0)$, $a_1 := S^{-1}(u_1)$, and $\mathbf{v} = (v_0,v_1,v_2,v_3)^\top := \MC(u_0, u_1, 0, 0)^\top$.
Under the additive split~\eqref{eq:hat-split}, relation~\eqref{eq:mr-11r256dm-red} and two zero-Blue conditions cancel all Red activity across four full rounds (Rounds~$2$, $4$, $6$, and~$8$):
\begin{enumerate}
  \item \emph{Round~$4$:} Because $Y_4$ carries no Red bytes, all $16$ bytes of Round~$4$ ($X_4, Y_4, Z_4, V_4$) have zero Red part ($\widetilde{X}_4 = \widetilde{Y}_4 = \widetilde{Z}_4 = \widetilde{V}_4 = 0$).
  \item \emph{Round~$2$:} By~\eqref{eq:mr-11r256dm-rk4}--\eqref{eq:mr-11r256dm-rk5}, $\widetilde{\RK}_4^{(0)} = \widetilde{\RK}_4^{(2)} = \mathbf{v}$ and $\widetilde{\RK}_4^{(1)} = \widetilde{\RK}_4^{(3)} = 0$, while $\widetilde{\RK}_5^{(0)} = (a_0,0,0,0)^\top$, $\widetilde{\RK}_5^{(1)} = (a_0,a_1,0,0)^\top$, $\widetilde{\RK}_5^{(2)} = (0,a_1,0,0)^\top$, and $\widetilde{\RK}_5^{(3)} = 0$.
  Because $\RK_5^{(3)}$ is pure Blue, $\SW(\RW(\RK_5^{(3)}))$ contributes no Red part, so backward key expansion yields $\widetilde{\RK}_3 = \widetilde{X}_3$.
  Hence $\widetilde{V}_2 = \widetilde{X}_3 \xor \widetilde{\RK}_3 = 0$, leaving all $16$ bytes of Round~$2$ pure Blue.
  \item \emph{Round~$6$:} Forward key expansion gives $\widetilde{\RK}_6^{(0)} = \widetilde{\RK}_6^{(1)} = \mathbf{v}$ and $\widetilde{\RK}_6^{(2)} = \widetilde{\RK}_6^{(3)} = 0$.
  Meanwhile $\SR$ maps $Y_5[0,4,5,9]$ to $Z_5[0,4,1,5]$, so $\widetilde{V}_5^{(0)} = \widetilde{V}_5^{(1)} = \mathbf{v}$ cancels $\widetilde{\RK}_6$ identically and leaves all $16$ bytes of Round~$6$ pure Blue.
  \item \emph{Round~$8$:} Since $\RK_6^{(3)}$ is pure Blue, forward expansion yields $\widetilde{\RK}_7^{(0)} = (a_0,0,0,0)^\top$, $\widetilde{\RK}_7^{(1)} = (0,a_1,0,0)^\top$, and $\widetilde{\RK}_7^{(2)} = \widetilde{\RK}_7^{(3)} = 0$.
  Thus Round~$7$ receives Red input solely at $X_7[0]$ and $X_7[5]$.
  Imposing the two outer zero-Blue conditions
  \begin{equation}
    F_0 \;=\; \bigl\{\lk{\widehat{X}_7[0]},\, \lk{\widehat{X}_7[5]}\bigr\} \;=\; \{0, 0\}
    \label{eq:mr-11r256dm-f0}
  \end{equation}
  forces $X_7[0] = a_0$ and $X_7[5] = a_1$ to be pure Red, so $Y_7[0] = u_0$ and $Y_7[5] = u_1$ yield $\widetilde{V}_7^{(0)} = \mathbf{v}$ and $\widetilde{V}_7^{(1..3)} = 0$.
  Since $\RK_7^{(3)}$ is pure Blue, $\widetilde{\RK}_8^{(0)} = \mathbf{v}$ cancels $\widetilde{V}_7^{(0)}$ identically and makes all $16$ bytes of Round~$8$ pure Blue.
\end{enumerate}

Beyond Round~$8$, $\RK_8^{(3)}$ is pure Blue, so $\widetilde{\RK}_9^{(0)} = (a_0,0,0,0)^\top$ and $\widetilde{\RK}_9^{(1..3)} = (a_0,a_1,0,0)^\top$.
Consequently, Round~$9$ enters with only seven Red-active state bytes, namely $X_9[0,4,5,8,9,12,13]$.
Backward from Round~$2$, $\widetilde{\RK}_2^{(1..3)} = \mathbf{v}$ and $\widetilde{\RK}_2^{(0)} = \mathbf{v} \xor (\widetilde{S(\RK_3[13])}, 0, 0, 0)^\top$ (via $\RW$ into $\RK_2^{(0)}$), so $\IMC(\mathbf{v}) = (u_0, u_1, 0, 0)^\top$ yields
\begin{equation}
  \begin{aligned}
    \widetilde{Z}_1[4,12] &= u_0, & \widetilde{Z}_1[9] &= u_1, \\
    \widetilde{Z}_1[1]    &= u_1 \xor \hex{09}\,S(\RK_3[13]), & \widetilde{Z}_1[3] &= \hex{0b}\,S(\RK_3[13]),
  \end{aligned}
  \label{eq:mr-11r256dm-z1}
\end{equation}
with $\widetilde{Z}_1[1,3]$ carrying the sole backward key-schedule S-box entering the match.

\paragraph{Two-Byte Feed-Forward Matching.}
We match the \DM{} feed-forward relation~\eqref{eq:ff-dm} simultaneously at bytes $j \in \{9, 6\}$, and reserve byte $j = 14$ for a secondary one-byte filter before full verification.
For $j = 9, 6, 14$, the corresponding Round-$10$ bytes $Z_{10}[9,6,14] = Y_{10}[13,14,6]$ and Round-$0$ bytes $X_0[9,6,14] = \ISB(Z_0[5,14,6])$ are all Red-active, so their formal Blue parts vanish ($\widehat{Z}_{10}[9,6,14] = \widehat{X}_0[9,6,14] = 0$).
Furthermore, $\widetilde{\RK}_0[6,9,14] = 0$ because $\widetilde{\RK}_0^{(2)} = \widetilde{\RK}_0^{(3)} = 0$ and $\widetilde{\RK}_0^{(1)} = (\widetilde{S(\RK_3[13])}, 0, 0, 0)^\top$.
Absorbing $H[j]$ into the Red side, the two-byte match splits additively as $\widehat{\sigma}_j = \widetilde{\sigma}_j \xor H[j]$ for $j \in \{9, 6\}$, where
\begin{equation}
  \widehat{\sigma}_j = \widehat{\RK}_{\mathrm{FF}}[j], \qquad
  \widetilde{\sigma}_j = \widetilde{Z}_{10}[j] \xor \widetilde{\RK}_{11}[j] \xor \widetilde{X}_0[j].
  \label{eq:mr-11r256dm-match}
\end{equation}
Note that $\widetilde{\RK}_{10}[13,14] = (v_1, v_2)$, and the Red parts of $S(\RK_9[12,13])$ cancel out of $\widetilde{\RK}_{10}[13,14]$ and $\widetilde{\RK}_{11}[6,9,14]$.
Thus $\widetilde{\RK}_{11}[9] = S(\RK_{10}[13])$ and $\widetilde{\RK}_{11}[6] = \widetilde{\RK}_{11}[14] = S(\RK_{10}[14])$.
Collecting every Red-active S-box affecting~\eqref{eq:mr-11r256dm-match} yields $|U| = 21$ S-box inputs: eight pure-Red starting inputs ($X_3[0,5,8,13]$, $Y_5[0,4,5,9]$) and $13$ Blue-dependent inputs
\[
  U_B \;=\; \bigl\{\RK_3[13],\, \RK_{10}[13,14],\, X_9[12],\, X_{10}[13,14],\, Z_1[1,3,4,9,12],\, Z_0[5,14]\bigr\}.
\]
The secondary filter at byte $j = 14$ depends on $|U_{14}| = 13$ Red-active S-boxes (five starting inputs $X_3[0,5], Y_5[0,5,9]$, two key-schedule inputs $\RK_3[13], \RK_{10}[14]$, and six state inputs $X_9[4,9], X_{10}[6], Z_1[1,4], Z_0[6]$).

\subsection{Guess-and-Determine Enumeration}
\label{sec:mr-11r256dm-solver}

We partition the $40$-byte Blue basis into the two zero-Blue conditions $F_0$ of~\eqref{eq:mr-11r256dm-f0}, $24$ free outer fixed values $f_{\mathrm{free}}$, and $g = 14$ guessed Blue bytes $\mathbf{b} \in \F_{2^8}^{14}$ (leaving $d_B = g - m = 4$ Blue bytes per bucket).
The bucket index $\widehat{\tau} \in \F_{2^8}^{10}$ ($m = 10$) consists directly of the ten state inputs in $U_B$:
\begin{align}
  f_{\mathrm{free}} &= \bigl\{\gy{\RK_{10}[13,14]},\, \gy{\RK_{11}[13]},\, \gy{\RK_7[0]},\, \gy{\RK_5[4]},\, \gy{\RK_6[10]},\, \gy{S(\RK_5[13])}, \nonumber\\
                    &\qquad \gy{\RK_3[15]},\, \gy{\RK_2[0,3,9]},\, \gy{\RK_1[6,13]},\, \gy{\RK_0[13]}, \nonumber\\
                    &\qquad \gy{V_6[4,5]},\, \gy{Y_7[1]},\, \gy{Y_6[3]},\, \gy{Z_6[1,3]},\, \gy{V_4[13]},\, \gy{V_2[14]},\, \gy{V_0[12,15]}\bigr\}, \nonumber\\
  \mathbf{b}        &= \bigl(\gr{\RK_5[8]},\, \gr{\RK_0[6]},\, \gr{\widehat{P}[10]},\, \gr{X_6[4]},\, \gr{V_5[14]},\, \gr{\RK_4[10]},\, \gr{\RK_6[15]}, \nonumber\\
                    &\qquad \gr{\RK_6[9]},\, \gr{Y_4[2]},\, \gr{X_3[10]},\, \gr{V_2[10]},\, \gr{X_4[7]},\, \gr{Y_4[12]},\, \gr{\RK_4[4]}\bigr), \label{eq:mr-11r256dm-seeds}\\
  \widehat{\tau}    &= \bigl(\rd{\widehat{X}_9[12]},\, \rd{\widehat{X}_{10}[13,14]},\, \rd{\widehat{Y}_1[4]},\, \rd{\widehat{Z}_1[1]},\, \rd{\widehat{Y}_1[12]},\, \rd{\widehat{Z}_1[9,3]},\, \rd{\widehat{Y}_0[6]},\, \rd{\widehat{Z}_0[5]}\bigr). \nonumber
\end{align}
Because $Z_1[4] = Y_1[4]$, $Z_1[12] = Y_1[12]$, and $Z_0[14] = Y_0[6]$ under $\SR$, the index $\widehat{\tau}$ supplies all ten state inputs in $U_B$ directly without any per-bucket recovery step.
The remaining three key-schedule inputs in $U_B$ are already determined on each outer slice: $\RK_{10}[13,14] \in f_{\mathrm{free}}$ and $\widehat{\RK}_3[13] = \widehat{\RK}_{11}[13]$ (derived below).

The degree-of-freedom balance is exact: $|F_0| + |f_{\mathrm{free}}| + |\mathbf{b}| = 2 + 24 + 14 = 40 = I_B$.
Neither condition in $F_0$ sits in the key schedule, and $f_{\mathrm{free}}$ supplies $2^{192}$ disjoint outer slices even though a single slice already covers $2^{128}$ distinct $(P, K)$ inputs.
With $F_0 = 0$, the remaining degrees of freedom preserve full $128$-bit plaintext, $128$-bit digest, and $256$-bit key coverage.
The three feed-forward matching equations at bytes $9$, $6$, and $14$ provide $24$ independent bit conditions on the Blue side, while bytes $9$ and $6$ provide $16$ independent bit conditions on the Red side.

\paragraph{Cross-Round Key-Schedule Cancellations.}
Under~\eqref{eq:hat-split}, the formal Blue parts of $S(\RK_1[12,13])$, $S(\RK_3[13])$, $S(\RK_9[12,13])$, and $S(\RK_{10}[12..15])$ all vanish, so the \AESc{} key-schedule recurrence collapses to short identities:
\begin{equation}
  \begin{aligned}
    \widehat{\RK}_3[13]   &= \widehat{\RK}_{11}[13], &
    \widehat{\RK}_{11}[4] &= \RK_7[4], \\
    \widehat{\RK}_{11}[5] &= \widehat{\RK}_7[5], &
    \widehat{\RK}_{11}[15] &= \RK_3[15], \\
    \widehat{\RK}_4[0]    &= \widehat{\RK}_2[0] \xor \hex{02}, &
    \widehat{\RK}_0[0]    &= \widehat{\RK}_2[0] \xor \hex{01}, \\
    \widehat{\RK}_0[3]    &= \widehat{\RK}_2[3], &
    S(\RK_9[14])          &= \widehat{\RK}_{10}[13] \xor \widehat{\RK}_2[13], \\
    \widehat{\RK}_9[6]    &= \RK_5[14] \xor \RK_9[14], &
    \widehat{\RK}_{10}[5] &= \RK_6[13] \xor \widehat{\RK}_{10}[13].
  \end{aligned}
  \label{eq:mr-11r256dm-ks}
\end{equation}
Together with four-of-eight MDS inversions on single columns in Rounds~$3$--$6$, the identities~\eqref{eq:mr-11r256dm-ks} yield a $13$-step Blue-only procedure.

\begin{figure}[p]
\centering
\resizebox{!}{0.80\textheight}{%
\includegraphics{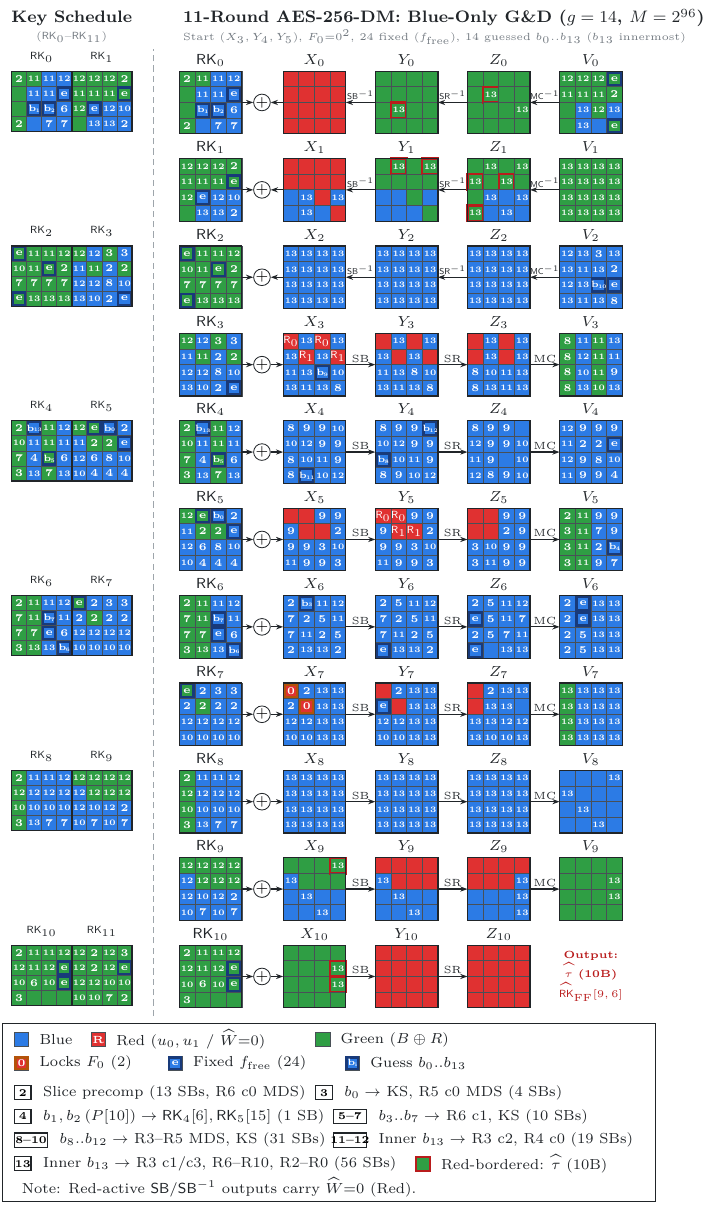}%
}
\caption{Blue-only guess-and-determine enumeration (Steps~1--13) for $11$-round \AESc{}-\DM{} (Tables~\ref{tab:mr-blue-11r256dm}--\ref{tab:mr-blue-11r256dm-cont}).}
\label{fig:mr-solver-11r256dm}
\end{figure}

\paragraph{Inner-Loop Ordering and Red Evaluation.}
Fig.~\ref{fig:mr-solver-11r256dm} shows the step-by-step cell assignment, and Tables~\ref{tab:mr-blue-11r256dm}--\ref{tab:mr-blue-11r256dm-cont} list all $\F_{2^8}$ equations.
Step~2 executes once per outer slice ($13$ pure-Blue S-boxes, $51$ linear steps).
Steps~3--10 iterate over the outer $13$ bytes $b_0..b_{12}$ ($45$ pure-Blue S-boxes, $270$ linear steps).
Ordering $b_{13} = \RK_4[4]$ innermost confines Steps~11--13 to the $2^{112}$ loop, and skipping unused branches ($X_9[2,3,7,10,14,15]$ and $Z_1[7,10,15]$) leaves exactly $75$ pure-Blue S-boxes and $572$ linear steps per Blue state.
The two Blue S-boxes $X_9[3,14]$ needed for the secondary filter at byte $j = 14$ are evaluated only on table hits.

Table~\ref{tab:mr-red-11r256dm} lists the Red evaluation $R_2(\widehat{\tau}, u_0, u_1)$.
Because $f_{\mathrm{free}}$ and $\widehat{\tau}$ already provide all $13$ Blue-dependent inputs of $U_B$ (via $\widehat{\RK}_3[13] = \widehat{\RK}_{11}[13]$), no per-bucket recovery phase is needed.
Direct Red evaluation computes $5$ distinct slice S-boxes ($11$ S-box occurrences in $U$, sharing $a_0$ and $a_1$ across the eight starting positions) plus $10$ bucket S-boxes.
Each $(\widehat{\tau}, u_0, u_1)$ tuple thus costs $21$ S-box occurrences ($15$ distinct evaluations) and $54$ linear steps, with zero slice-local tables.

\begin{table}[p]
\centering
\caption{Blue-only guess-and-determine equations for Steps~1--8 of $11$-round \AESc{}-\DM{}/\MMO{} (Fig.~\ref{fig:mr-solver-11r256dm}).}
\label{tab:mr-blue-11r256dm}
\scriptsize
\setlength{\tabcolsep}{2.5pt}
\renewcommand{\arraystretch}{0.92}
\begin{tabular}{|>{\raggedleft\arraybackslash}p{1.6em}|>{\raggedright\arraybackslash}p{\dimexpr\textwidth-1.6em-4\tabcolsep-1.2pt\relax}|}
\hline
1. & Fix $F_0 = (\lk{\widehat{X}_7[0]}, \lk{\widehat{X}_7[5]}) = 0^2$, $f_{\mathrm{free}} \in \F_{2^8}^{24}$, and guess $\mathbf{b} \in \F_{2^8}^{14}$ of~\eqref{eq:mr-11r256dm-seeds}. \\ \hline
2. & \textbf{Outer-slice precomputation ($1\times$; $13$ S-boxes, $51$ linear steps):} \\
   & $\RK_5[13] = S^{-1}(\gy{S(\RK_5[13])})$, \quad $X_6[5,15,3] = \ISB(\gy{Z_6[1,3]}, \gy{Y_6[3]})$, \quad $X_7[1] = S^{-1}(\gy{Y_7[1]})$ \\
   & $\widehat{\RK}_3[13] = \gy{\widehat{\RK}_{11}[13]}$, \quad $\widehat{\RK}_{11}[15] = \gy{\RK_3[15]}$ \\
   & $\RK_7[4] = \widehat{\RK}_{11}[4] = \gy{\widehat{\RK}_5[4]} \xor \gy{\widehat{\RK}_7[0]}$, \quad $\widehat{\RK}_7[5] = \widehat{\RK}_{11}[5] = \gy{V_6[5]}$ \\
   & $\widehat{\RK}_5[5,9] = (\gy{\widehat{\RK}_1[13]}, \gy{\widehat{\RK}_{11}[13]}) \xor \RK_5[13]$ \\
   & $\RK_7[1,9] = \widehat{\RK}_5[5,9] \xor \widehat{\RK}_7[5]$, \quad $\RK_7[13] = \gy{\widehat{\RK}_{11}[13]} \xor \widehat{\RK}_7[5]$ \\
   & $\RK_3[9] = \gy{\widehat{\RK}_{11}[13]} \xor \gy{\widehat{\RK}_1[13]}$, \quad $\widehat{\RK}_2[13] = \gy{\RK_0[13]} \xor \gy{\widehat{\RK}_2[9]}$, \quad $\widehat{\RK}_1[12] = \gy{\widehat{V}_0[12]}$, \quad $\RK_1[15] = \gy{\widehat{V}_0[15]}$ \\
\hline
\end{tabular}
\end{table}

\begin{table}[p]
\centering
\caption{Blue-only guess-and-determine equations for Steps~9--13 of $11$-round \AESc{}-\DM{}/\MMO{} (continued).}
\label{tab:mr-blue-11r256dm-cont}
\scriptsize
\setlength{\tabcolsep}{2.5pt}
\renewcommand{\arraystretch}{0.92}
\begin{tabular}{|>{\raggedleft\arraybackslash}p{1.6em}|>{\raggedright\arraybackslash}p{\dimexpr\textwidth-1.6em-4\tabcolsep-1.2pt\relax}|}
\hline
9. & \textbf{$\gr{b_{11} = X_4[7]}$ ($13$ S-boxes):} \quad $Y_4[7] = S(\gr{X_4[7]})$ \\
   & Rd-4 c2 MDS ($\gr{Y_4[2]}, Y_4[7], V_4[9,10]$) $\to Y_4[8,13], V_4[8,11] \to X_4[8,13], Y_5[8,11]$ \\
   & Rd-5 c2 MDS ($Y_5[8,13], V_5[9,10]$) $\to Y_5[2,7], V_5[8,11] \to X_5[2,7], V_4[7]$; \quad $V_4[4] = \gy{\widehat{\RK}_5[4]}$ \\
   & Rd-4 c1 MDS ($Y_4[3], V_4[4,5,7]$) $\to Y_4[4,9,14], V_4[6] \to X_4[4,9,14], Y_5[6], V_3[14]$ \\
   & Rd-5 c3 MDS ($Y_5[6,11], \gr{V_5[14]}, V_5[15]$) $\to Y_5[1,12], V_5[12,13] \to X_5[1,12], V_4[12]$. \\ \hline
10. & \textbf{$\gr{b_{12} = Y_4[12]}$ ($12$ S-boxes):} \quad $X_4[12] = S^{-1}(\gr{Y_4[12]})$ \\
    & Rd-4 c3 MDS ($\gr{Y_4[12]}, V_4[12], \gy{V_4[13]}, V_4[15]$) $\to Y_4[1,6,11], V_4[14]$ \\
    & $X_4[1,6,11] = \ISB(Y_4[1,6,11])$, \quad $\RK_4[1] = V_3[1] \xor X_4[1]$ \\
\hline
\end{tabular}
\end{table}

\begin{table}[!htbp]
\centering
\caption{Red-phase evaluation $R_2(\widehat{\tau}, u_0, u_1)$ ($21$ occurrences, $15$ distinct) and byte-$14$ secondary filter for $11$-round \AESc{}-\DM{}/\MMO{}.}
\label{tab:mr-red-11r256dm}
\footnotesize
\setlength{\tabcolsep}{4pt}
\renewcommand{\arraystretch}{1.15}
\begin{tabular}{|>{\raggedright\arraybackslash}p{2.0cm}|>{\raggedright\arraybackslash}p{\dimexpr\textwidth-2.0cm-4\tabcolsep-1.2pt\relax}|}
\hline
\multicolumn{2}{|>{\raggedright\arraybackslash}p{\dimexpr\textwidth-2\tabcolsep-0.8pt\relax}|}{\textbf{Part A --- Slice-Only Red Terms ($11$ S-box occurrences / $5$ distinct S-boxes, $26$ linear steps; no bucket $R_1$ step):}} \\ \hline
Start / $\mathbf{v}$ & $a_0 = S^{-1}(u_0)$, $a_1 = S^{-1}(u_1)$ (shared by $X_3[0,8], Y_5[0,4]$ and $X_3[5,13], Y_5[5,9]$), \quad $(v_0,v_1,v_2,v_3)^\top = \MC(u_0, u_1, 0, 0)^\top$ \\
KS ($3$ S-boxes) & $\widetilde{\RK}_{11}[9] = S(\gy{\widehat{\RK}_{10}[13]} \xor v_1)$, \quad $\widetilde{\RK}_{11}[6] = S(\gy{\widehat{\RK}_{10}[14]} \xor v_2)$, \quad $\widetilde{Z}_1[1] = u_1 \xor \hex{09}\,S(\widehat{\RK}_3[13] \xor a_1)$, \quad $\widetilde{Z}_1[3] = \hex{0b}\,S(\widehat{\RK}_3[13] \xor a_1)$ \\ \hline
\multicolumn{2}{|>{\raggedright\arraybackslash}p{\dimexpr\textwidth-2\tabcolsep-0.8pt\relax}|}{\textbf{Part B --- Per-Bucket Evaluation $R_2(\widehat{\tau}, u_0, u_1)$ ($10$ S-boxes, $28$ linear steps):}} \\ \hline
Fwd ($3$ S-boxes) & $\widetilde{Y}_9[12] = S(\rd{\widehat{X}_9[12]} \xor a_0)$, \quad $\widetilde{Z}_{10}[9] = S(\rd{\widehat{X}_{10}[13]} \xor \widetilde{Y}_9[12] \xor v_1)$, \quad $\widetilde{Z}_{10}[6] = S(\rd{\widehat{X}_{10}[14]} \xor \widetilde{Y}_9[12] \xor v_2)$ \\
Bwd ($7$ S-boxes) & $\widetilde{X}_1[4,5] = \ISB(\rd{\widehat{Y}_1[4]} \xor u_0,\, \rd{\widehat{Z}_1[1]} \xor \widetilde{Z}_1[1])$, \quad $\widetilde{X}_1[12,13,15] = \ISB(\rd{\widehat{Y}_1[12]} \xor u_0,\, \rd{\widehat{Z}_1[9]} \xor u_1,\, \rd{\widehat{Z}_1[3]} \xor \widetilde{Z}_1[3])$ \\
            & $\widetilde{V}_0[4,5,12,13] = \widetilde{X}_1[4,5,12,13] \xor (a_0, a_1, a_0, a_1)$ \\
\hline
\end{tabular}
\end{table}

\subsection{Attack Procedure and Complexity}
\label{sec:mr-11r256dm-comp}

Algorithm~\ref{alg:mr-11r256dm} specifies the pseudo-preimage attack on $11$-round \AESc{}-\DM{}/\MMO{}.
A single outer slice fixes $F_0 = 0^2$ and one arbitrary choice of $f_{\mathrm{free}} \in \F_{2^8}^{24}$.
The Red phase populates the table $\mathcal{H}_R$ over all $2^{80}$ indices $\widehat{\tau} \in \F_{2^8}^{10}$ and all $2^{16}$ pairs $(u_0, u_1) \in \F_{2^8}^2$, storing $(u_0, u_1)$ under the $12$-byte key $(\widehat{\tau}, \widetilde{\sigma}_9 \xor H[9], \widetilde{\sigma}_6 \xor H[6])$.
The Blue phase then enumerates all $2^{112}$ values of $\mathbf{b} \in \F_{2^8}^{14}$ without storing Blue states and probes $\mathcal{H}_R[\widehat{\tau}, \widehat{\sigma}_9, \widehat{\sigma}_6]$.
Each hit undergoes the byte-$14$ secondary filter, and remaining candidates expand to $(P, K)$ for full $11$-round confirmation.

\begin{figure}[t]
\hrule
\vspace{3pt}
\algtitle{alg:mr-11r256dm}{Pseudo-Preimage Attack on 11-Round \AESc{}-\DM{}/\MMO{}}
\vspace{2pt}
\hrule
\vspace{3pt}
\begin{footnotesize}
\noindent\textbf{Input:} Target digest $H \in \F_{2^8}^{16}$. \quad \textbf{Output:} Pair $(P, K)$ with $E_K(P) \xor P = H$.
\begin{enumerate}
  \item Fix $F_0 = 0^2$ and choose one arbitrary assignment of $f_{\mathrm{free}} \in \F_{2^8}^{24}$.
  \item Run Step~2 of Table~\ref{tab:mr-blue-11r256dm} ($13$ S-boxes, $51$ linear steps) to obtain all slice constants including $\widehat{\RK}_3[13]$, and initialize an empty table $\mathcal{H}_R$.
  \item \textbf{for each} $\widehat{\tau} \in \F_{2^8}^{10}$ and $(u_0, u_1) \in \F_{2^8}^2$ \textbf{do}
  \item \quad Compute $(\widetilde{\sigma}_9, \widetilde{\sigma}_6)$ via Table~\ref{tab:mr-red-11r256dm} Parts~A--B, and insert $(u_0, u_1)$ into $\mathcal{H}_R[\widehat{\tau}, \widetilde{\sigma}_9 \xor H[9], \widetilde{\sigma}_6 \xor H[6]]$.
  \item \textbf{for each} outer $13$-byte assignment $(b_0,\dots,b_{12}) \in \F_{2^8}^{13}$ \textbf{do}
  \item \quad Execute Steps~3--10 of Tables~\ref{tab:mr-blue-11r256dm}--\ref{tab:mr-blue-11r256dm-cont} ($45$ S-boxes, $270$ linear steps).
  \item \quad \textbf{for each} innermost byte $b_{13} = \RK_4[4] \in \F_{2^8}$ \textbf{do}
  \item \quad\quad Execute Steps~11--13 of Table~\ref{tab:mr-blue-11r256dm-cont} ($75$ S-boxes, $572$ linear steps) to obtain $(\widehat{\tau}, \widehat{\sigma}_9, \widehat{\sigma}_6)$.
  \item \quad\quad \textbf{for each} $(u_0, u_1) \in \mathcal{H}_R[\widehat{\tau}, \widehat{\sigma}_9, \widehat{\sigma}_6]$ \textbf{do}
  \item \quad\quad\quad Evaluate byte~$14$ via Table~\ref{tab:mr-red-11r256dm} Part~C ($15$ S-boxes). Discard if unequal to $H[14]$.
  \item \quad\quad\quad Reconstruct $(X_3, Y_4, Y_5)$ with~\eqref{eq:mr-11r256dm-red}, expand to $(P, C, K)$, and return $(P, K)$ if $C \xor P = H$.
\end{enumerate}
\end{footnotesize}
\vspace{1pt}
\hrule
\end{figure}

\paragraph{Time and Memory Complexity.}
Table~\ref{tab:mr-cost-11r256dm} summarizes the complexity under the unified cost model of Sect.~\ref{sec:notation}, using the $11$-round \AESc{} reference of $N_S = 216$ S-boxes ($176$ state and $40$ key-schedule S-boxes).
Because a single outer slice pairs $2^{112}$ Blue states with $2^{16}$ Red pairs per bucket, it tests $2^{128}$ distinct $(P, K)$ inputs and succeeds with probability $1 - e^{-1} \approx 63.2\%$ under standard MITM independence.
The Red phase executes $2^{96}$ writes ($\approx 0.00002 \cdot 2^{112}$ enc.) and the Blue phase executes $2^{112}$ probes ($1.0000 \cdot 2^{112}$ enc.) into $\mathcal{H}_R$, with zero slice-local tables.
Each probe matches one entry $(u_0, u_1)$ on average ($2^{96}$ entries under $96$-bit keys), giving $2^{112}$ expected hits.
The byte-$14$ secondary filter rejects a $255/256$ fraction of false hits using $15$ S-boxes ($13$ Red S-box evaluations plus $2$ deferred Blue S-boxes), leaving $2^{104}$ expected full $11$-round verifications.
Summing all phases yields $T_1 = 1.4214 \cdot 2^{112} \approx 2^{112.5}$ encryptions ($2^{112.507}$).

Peak memory is the single table $\mathcal{H}_R$ storing $M = 2^{96}$ entries of $(u_0, u_1)$ (two bytes per entry, totaling $2^{97}$ bytes or $2^{93}$ $128$-bit state blocks).
Applying the unbalanced two-block meet-in-the-middle conversion of Sect.~\ref{sec:notation} yields an unpadded two-block fixed-IV preimage attack on $11$-round \AESc{}-\DM{} in expected time $T_2 = 2^{1 + (128 + \log_2 T_1)/2} \approx 2^{121.3}$ ($2^{121.254}$) and memory $M = 2^{96}$ entries.

\begin{table}[t]
\centering
\caption{Complexity accounting per outer slice ($2^{128}$ pairs, $M = 2^{96}$ entries) for $11$-round \AESc{}-\DM{}/\MMO{}.}
\label{tab:mr-cost-11r256dm}
\footnotesize
\setlength{\tabcolsep}{3.0pt}
\renewcommand{\arraystretch}{1.12}
\begin{tabular}{@{}lcccc@{}}
\toprule
Phase & S-Boxes & Unit Cost & Count & Cost / $2^{112}$ \\
\midrule
Full $11$-round \AESc{} enc.         & $216$ & $1.0000$ & \multicolumn{2}{c}{Reference unit} \\
\midrule
Outer-slice precomp.\ (Step~2)       & $13$  & $0.0602$ & $1$       & $2^{-4.05}$$^\ast$ \\
Outer Blue loop (Steps~3--10)        & $45$  & $0.2083$ & $2^{104}$ & $0.0008$ \\
Inner Blue loop (Steps~11--13)       & $75$  & $0.3472$ & $2^{112}$ & $0.3472$ \\
Red evaluation $R_2$                 & $21^\dagger$ & $0.0972$ & $2^{96}$ & $2^{92.64}$$^\ast$ \\
Large-table writes ($\mathcal{H}_R$) & ---   & $1.0000$ & $2^{96}$  & $2^{96.00}$$^\ast$ \\
Large-table probes ($\mathcal{H}_R$) & ---   & $1.0000$ & $2^{112}$ & $1.0000$ \\
Secondary filter at byte~$14$ (Part~C) & $15$ & $0.0694$ & $2^{112}$ & $0.0694$ \\
Full $11$-round verification         & $216$ & $1.0000$ & $2^{104}$ & $0.0039$ \\
\midrule
\textbf{Total ($2^{128}$ pairs)}     & ---   & ---      & ---       & $\mathbf{1.4214}$ \\
\bottomrule
\multicolumn{5}{@{}p{0.97\textwidth}@{}}{\scriptsize $^\ast$Absolute encryptions (each below $0.0001 \cdot 2^{112}$, exact sum $1.421404 \cdot 2^{112}$). $^\dagger$Circuit count $|U| = 21$ ($15$ distinct evaluations reusing $a_0 = S^{-1}(u_0)$ and $a_1 = S^{-1}(u_1)$ across the eight starting positions). Total pseudo-preimage time: $T_1 = 1.4214 \cdot 2^{112} \approx 2^{112.5}$ ($2^{112.507}$). Two-block fixed-IV \DM{} time: $T_2 \approx 2^{121.3}$ ($2^{121.254}$).}
\end{tabular}
\end{table}

\clearpage
\section{Equal-Input Preimage Attack on 11-Round \AESc{}}
\label{sec:mr-11r256dm-m80}

This section presents a low-memory MITM preimage attack on $11$-round \AESc{}-\DM{}/\MMO{} using a two-byte Red neutral vector, one zero-Blue lock, three equal-input cancellations, and two-byte feed-forward matching across $2^{32}$ outer slices, with no slice-local lookup tables.

\subsection{MITM Characteristic}
\label{sec:mr-11r256dm-m80-trail}

The three-round map $(P, K) \mapsto (X_3, Y_4, X_5)$ is a bijection on $\F_{2^8}^{48}$ whose inverse is independent of $H$.
Given $(X_3, Y_4, X_5)$, it recovers the two consecutive round keys $(\RK_4, \RK_5)$ via
\begin{align}
  \RK_4 &= \MC(\SR(\SB(X_3))) \xor \ISB(Y_4), \label{eq:mr-11r256dm-m80-rk4}\\
  \RK_5 &= \MC(\SR(Y_4)) \xor X_5, \label{eq:mr-11r256dm-m80-rk5}
\end{align}
expands $(\RK_4, \RK_5)$ bidirectionally to $\RK_0..\RK_{11}$ (setting $K = (\RK_0, \RK_1)$), and decrypts backward from $X_3$ to $P = X_0 \xor \RK_0$.

\begin{figure}[p]
\centering
\resizebox{!}{0.80\textheight}{%
\includegraphics{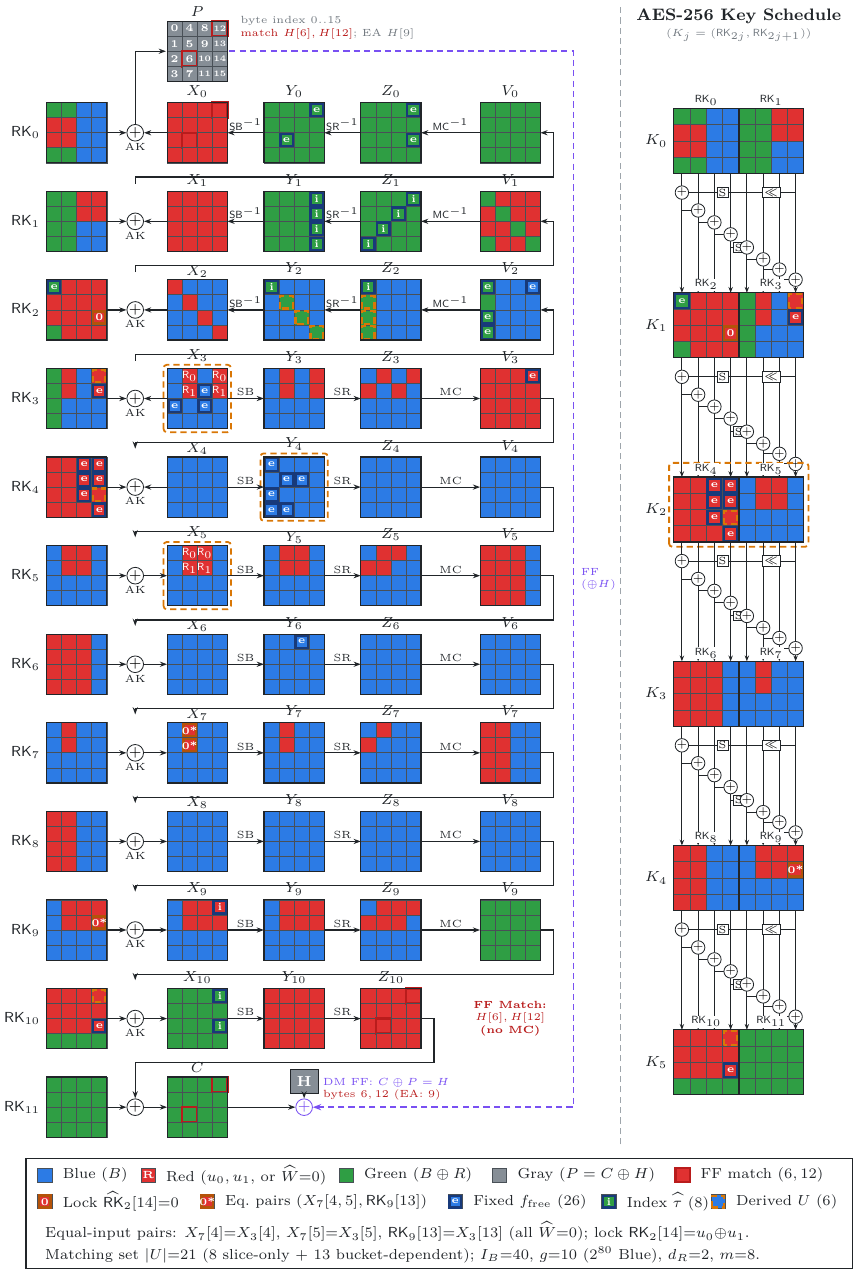}%
}
\caption{MITM characteristic for the low-memory $11$-round \AESc{}-\DM{} attack starting from $(X_3, Y_4, X_5)$ with two-byte feed-forward matching at bytes $6$ and $12$.}
\label{fig:mr-trail-11r256dm-m80}
\end{figure}

Fig.~\ref{fig:mr-trail-11r256dm-m80} displays the resulting $11$-round characteristic with parameters $d_R = 2$, $d_B = 2$, and $d_M = 2$.
Two independent Red neutral bytes $(u_0, u_1) \in \F_{2^8}^2$ constrain eight starting bytes across $X_3$ and $X_5$ via
\begin{equation}
  X_3[4,12] = X_5[4,8] = S^{-1}(u_0), \qquad
  X_3[5,13] = X_5[5,9] = S^{-1}(u_1),
  \label{eq:mr-11r256dm-m80-red}
\end{equation}
with zero Blue part ($\widehat{X}_3[4,5,12,13] = \widehat{X}_5[4,5,8,9] = 0$).
The remaining $I_B = 48 - 8 = 40$ starting bytes form the free Blue vector $\mathbf{x} \in \F_{2^8}^{40}$.

\paragraph{Cancellation and Conditions.}
Write $a_0 := S^{-1}(u_0)$, $a_1 := S^{-1}(u_1)$, and $w := u_0 \xor u_1$.
Define $\mathbf{v}_0 := \MC(u_0,0,0,0)^\top = (\hex{02}u_0, u_0, u_0, \hex{03}u_0)^\top$ and $\mathbf{v}_1 := \MC(0,u_1,0,0)^\top = (\hex{03}u_1, \hex{02}u_1, u_1, u_1)^\top$.
Under the additive split~\eqref{eq:hat-split}, relation~\eqref{eq:mr-11r256dm-m80-red} cancels all Red activity across Rounds~$4$, $6$, and~$8$, while constraining Rounds~$2$, $9$, and~$10$:
\begin{enumerate}
  \item \emph{Round~$4$:} State $Y_4$ carries no Red bytes, so all $16$ bytes of Round~$4$ ($X_4, Y_4, Z_4, V_4$) have zero Red part.
  \item \emph{Round~$6$:} Since $\SR$ maps $X_3[4,12,5,13]$ to $Z_3[4,12,1,9]$, equation~\eqref{eq:mr-11r256dm-m80-rk4} gives $\widetilde{\RK}_4 = (\mathbf{v}_1, \mathbf{v}_0, \mathbf{v}_1, \mathbf{v}_0)$.
  Equation~\eqref{eq:mr-11r256dm-m80-rk5} yields $\widetilde{\RK}_5^{(0)} = \widetilde{\RK}_5^{(3)} = 0$ and $\widetilde{\RK}_5^{(1)} = \widetilde{\RK}_5^{(2)} = (a_0, a_1, 0, 0)^\top$.
  Forward expansion yields $\widetilde{\RK}_6 = (\mathbf{v}_1, \mathbf{v}_0 \xor \mathbf{v}_1, \mathbf{v}_0, 0)$, which equals $\widetilde{V}_5$ identically since $\SR$ maps $X_5[4,8,5,9]$ to $Z_5[4,8,1,5]$.
  Thus all $16$ bytes of Round~$6$ are pure Blue.
  \item \emph{Round~$8$:} Because $\RK_6^{(3)}$ is pure Blue, forward expansion yields $\widetilde{\RK}_7^{(1)} = (a_0, a_1, 0, 0)^\top$ and $\widetilde{\RK}_7^{(0,2,3)} = 0$.
  Round~$7$ therefore receives Red input only at $X_7[4,5]$.
  Imposing the two equal-input cancellations $X_7[4] = X_3[4]$ and $X_7[5] = X_3[5]$ forces $X_7[4,5] = (a_0, a_1)$ and $\widetilde{V}_7 = (\mathbf{v}_1, \mathbf{v}_0, 0, 0)$.
  This matches $\widetilde{\RK}_8 = (\mathbf{v}_1, \mathbf{v}_0, 0, 0)$ identically and leaves all $16$ bytes of Round~$8$ pure Blue.
  \item \emph{Rounds~$9$--$10$:} Forward expansion gives $\widetilde{\RK}_9^{(0)} = 0$ and $\widetilde{\RK}_9^{(1..3)} = (a_0, a_1, 0, 0)^\top$.
  This activates only $X_9[4,5,8,9,12,13]$.
  The third equal-input cancellation $\RK_9[13] = X_3[13]$ fixes $S(\RK_9[13]) = u_1$.
  Consequently, $\widetilde{\RK}_{10}$ is pure Red on rows~$0$--$2$: $(\hex{02}u_1, \hex{02}w, \hex{02}w, \hex{02}w)$ in row~$0$, $(\hex{02}u_1, u_0 \xor \hex{02}u_1, u_0 \xor \hex{02}u_1, u_0 \xor \hex{02}u_1)$ in row~$1$, and $(u_1, w, w, w)$ in row~$2$.
  The sole remaining key-schedule S-box $S(\RK_9[12])$ enters only row~$3$ of $\RK_{10}$.
  \item \emph{Round~$2$ (backward):} Backward expansion gives
  \[\widetilde{\RK}_3 = \bigl(\widetilde{S(\RK_4[12..15])},\, (a_0,a_1,0,0)^\top,\, 0,\, (a_0,a_1,0,0)^\top\bigr).\]
  Hence $\widetilde{V}_2 = (\widetilde{S(\RK_4[12..15])}, 0, 0, 0)$ restricts Red activity in Round~$2$ to the main diagonal $X_2[0,5,10,15]$ (equivalently $Z_2[0..3]$).
  Writing $s_{3,0} := S(\RK_3[12])$ and $s_{3,1} := S(\RK_3[13])$, the next round key satisfies $\widetilde{\RK}_2^{(0)} = \mathbf{v}_1 \xor (s_{3,1}, 0, 0, s_{3,0})^\top$ and $\widetilde{\RK}_2^{(1..3)} = \mathbf{v}_0 \xor \mathbf{v}_1$.
  Imposing the zero-Blue lock $\widehat{\RK}_2[14] = 0$ fixes $\RK_2[14] = w$ as a pure-Red value independent of the Blue vector.
\end{enumerate}

The four outer $F_0$ conditions collect the single zero-Blue lock and the three equal-input cancellations:
\begin{equation}
  F_0 \;=\; \bigl\{\lk{\widehat{\RK}_2[14] = 0},\;
  \lk{X_7[4] = X_3[4]},\;
  \lk{X_7[5] = X_3[5]},\;
  \lk{\RK_9[13] = X_3[13]}\bigr\}.
  \label{eq:mr-11r256dm-m80-f0}
\end{equation}
Backward into Round~$1$, applying $\IMC$ to $\widetilde{\RK}_2$ gives $\IMC(\mathbf{v}_0 \xor \mathbf{v}_1) = (u_0, u_1, 0, 0)^\top$ on columns~$1$--$3$ and $\IMC(\widetilde{\RK}_2^{(0)})$ on column~$0$.
This produces the active key-dependent terms at the eight inputs entering Rounds~$0$--$1$ of the match and secondary filter:
\begin{equation}
  \begin{aligned}
    \widetilde{Z}_1^{\mathrm{rk}}[12] &= u_0, &
    \widetilde{Z}_1^{\mathrm{rk}}[4]  &= u_0, \\
    \widetilde{Z}_1^{\mathrm{rk}}[9]  &= u_1, &
    \widetilde{Z}_1^{\mathrm{rk}}[1]  &= u_1 \xor \hex{0d}\,s_{3,0} \xor \hex{09}\,s_{3,1}, \\
    \widetilde{Z}_1^{\mathrm{rk}}[6]  &= 0, &
    \widetilde{Z}_1^{\mathrm{rk}}[11] &= 0, \\
    \widetilde{Z}_1^{\mathrm{rk}}[3]  &= \hex{0e}\,s_{3,0} \xor \hex{0b}\,s_{3,1}, &
    \widetilde{Z}_1^{\mathrm{rk}}[14] &= 0.
  \end{aligned}
  \label{eq:mr-11r256dm-m80-z1}
\end{equation}
In Round~$1$, $\widetilde{\RK}_1^{(1)} = \widetilde{S(\RK_4[12..15])} \xor (a_0, a_1, 0, 0)^\top$ and $\widetilde{\RK}_1^{(2)} = \widetilde{\RK}_1^{(3)} = (a_0, a_1, 0, 0)^\top$.
The key-schedule S-boxes on $\RK_2[12..15]$ enter only $\RK_1^{(0)}$ and $V_0[0..3]$, disjoint from columns~$1$ and~$3$ of $V_0$.

\paragraph{Two-Byte Feed-Forward Matching.}
The \DM{} feed-forward relation~\eqref{eq:ff-dm} is matched simultaneously at bytes $j \in \{6, 12\}$.
Byte $j = 9$ serves as a secondary filter at $H[9]$ before full verification.
For $j \in \{6, 12, 9\}$, the Round-$10$ outputs $Z_{10}[6,12,9] = Y_{10}[14,12,13]$ and Round-$0$ inputs $X_0[6,12,9] = \ISB(Z_0[14,12,5])$ are all outputs of Red-active S-boxes, so their formal Blue parts vanish.
Moreover, $\widetilde{\RK}_0^{(2)} = \widetilde{\RK}_0^{(3)} = 0$ and $\widetilde{\RK}_0^{(1)} = \mathbf{v}_0 \xor (s_{3,1}, 0, 0, s_{3,0})^\top$, giving $\widetilde{\RK}_0[6] = u_0$ and $\widetilde{\RK}_0[12] = \widetilde{\RK}_0[9] = 0$.
Absorbing $H[j]$ into the Red side yields the additive split $\widehat{\sigma}_j = \widetilde{\sigma}_j \xor H[j]$, where
\begin{equation}
  \widehat{\sigma}_j = \widehat{\RK}_{\mathrm{FF}}[j], \qquad
  \widetilde{\sigma}_j = \widetilde{Z}_{10}[j] \xor \widetilde{\RK}_{11}[j] \xor \widetilde{X}_0[j] \xor \widetilde{\RK}_0[j].
  \label{eq:mr-11r256dm-m80-match}
\end{equation}
The round-key terms simplify to $\widetilde{\RK}_{11}[6] = S(\RK_{10}[14])$, $\widetilde{\RK}_{11}[9] = S(\RK_{10}[13])$, and $\widetilde{\RK}_{11}[12] = S(\RK_{10}[12]) \xor a_0$.
Note that $S(\RK_9[12])$ cancels out of all three bytes because row~$3$ of $\widetilde{\RK}_{10}$ never feeds rows~$0$--$2$ of $\RK_{11}$.
The matching set $U$ for bytes $6$ and $12$ contains exactly $|U| = 21$ distinct Blue-dependent S-box inputs:
\begin{align*}
  U \;=\; \bigl\{&\RK_4[12..15],\, \RK_3[12,13],\, \RK_{10}[12,14],\, X_9[12], \\
                 &X_{10}[12,14],\, Z_2[0..3],\, Z_1[3,6,9,12],\, Z_0[12,14]\bigr\}.
\end{align*}
The secondary filter at $H[9]$ depends on $|U_9| = 18$ distinct Blue-dependent S-box inputs.
Eleven of these are shared with $U$ ($\RK_4[12..15]$, $\RK_3[12,13]$, $X_9[12]$, and $Z_2[0..3]$), while seven are incremental ($\RK_{10}[13]$, $X_{10}[13]$, $Z_1[1,4,11,14]$, and $Z_0[5]$).
All Blue linear combinations needed for byte~$9$ are already available from the Blue phase, so the secondary filter requires zero deferred Blue S-boxes.

\subsection{Guess-and-Determine Enumeration}
\label{sec:mr-11r256dm-m80-solver}

The $40$-byte Blue basis partitions into the four outer conditions $F_0$ of~\eqref{eq:mr-11r256dm-m80-f0}, $26$ free outer fixed values $f_{\mathrm{free}}$, and $g = 10$ guessed Blue bytes $\mathbf{b} \in \F_{2^8}^{10}$.
The bucket index $\widehat{\tau} \in \F_{2^8}^{8}$ ($m = 8$) leaves $d_B = g - m = 2$ Blue bytes per bucket:
\begin{align}
  f_{\mathrm{free}} &= \bigl\{\gy{Z_0[12,14]},\, \gy{\RK_4[8,9,10,12,13,15]},\, \gy{\RK_3[13]},\, \gy{\RK_2[0]},\, \gy{\RK_{10}[14]}, \nonumber\\
                    &\qquad \gy{V_2[0,2,3,12]},\, \gy{V_3[12]},\, \gy{X_3[2,9,10]},\, \gy{Y_4[0,2,3,5,7,9]},\, \gy{Y_6[8]}\bigr\}, \nonumber\\
  \mathbf{b}        &= \bigl(\gr{X_5[2]},\, \gr{Y_4[15]},\, \gr{Y_4[14]},\, \gr{\RK_3[8]},\, \gr{X_5[7]}, \nonumber\\
                    &\qquad \gr{X_5[13]},\, \gr{X_5[14]},\, \gr{V_5[4]},\, \gr{X_6[10]},\, \gr{X_5[15]}\bigr), \label{eq:mr-11r256dm-m80-seeds}\\
  \widehat{\tau}    &= \bigl(\rd{\widehat{X}_{10}[12,14]},\, \rd{\widehat{X}_9[12]},\, \rd{\widehat{Z}_1[12,3,6,9]},\, \rd{\widehat{Z}_2[0]}\bigr). \nonumber
\end{align}
The degree-of-freedom balance is exact: $|F_0| + |f_{\mathrm{free}}| + |\mathbf{b}| = 4 + 26 + 10 = 40 = I_B$.
Condition $\widehat{\RK}_2[14] = 0$ removes $\widehat{\RK}_4[14]$ as an independent byte via $\widehat{\RK}_4[14] = \widehat{\RK}_4[10]$, while $f_{\mathrm{free}}$ supplies $2^{208}$ disjoint outer slices.
Full $128$-bit plaintext, $256$-bit key, and $128$-bit digest coverage are preserved.
The $2^{16}$ Red pairs $(u_0, u_1)$ per bucket balance $d_B = 2$ and $d_M = 2$, so each outer slice tests $2^{80} \cdot 2^{16} = 2^{96}$ pairs.
Iterating over $2^{32}$ outer slices reaches $2^{128}$ total tested pairs while keeping only $M = 2^{80}$ entries in memory at a time.

\paragraph{Cross-Round Key-Schedule Cancellations.}
Because the formal Blue parts of $S(\RK_9[13])$, $S(\RK_{10}[12..15])$, and $\widehat{\RK}_2[14]$ vanish under~\eqref{eq:hat-split}, the \AESc{} key schedule yields short cross-round identities:
\begin{equation}
  \begin{aligned}
    \widehat{\RK}_4[14]        &= \widehat{\RK}_4[10], &
    \widehat{\RK}_{10}[12]     &= \widehat{\RK}_2[12] \xor \hex{10}, \\
    \widehat{\RK}_{11}[12,13]  &= \widehat{\RK}_3[12,13], &
    \widehat{\RK}_{11}[14,15]  &= \RK_3[14,15], \\
    \widehat{\RK}_{11}[9]      &= \widehat{\RK}_3[13], &
    S(\RK_9[15])               &= \widehat{\RK}_{10}[14], \\
    \widehat{\RK}_0[0]         &= \widehat{\RK}_2[0] \xor \hex{01}, &
    \widehat{\RK}_4[0]         &= \widehat{\RK}_2[0] \xor \hex{02}, \\
    \RK_0[8]                   &= \widehat{\RK}_4[8] \xor \widehat{\RK}_4[0], &
    S(\RK_8[13])               &= \widehat{\RK}_1[13], \\
    S(\RK_8[15])               &= \RK_9[15] \xor \RK_1[15], &
    S(\RK_7[12])               &= \widehat{\RK}_8[7] \xor \widehat{\RK}_4[7], \\
    S(\RK_7[14])               &= \widehat{\RK}_8[5] \xor \widehat{\RK}_4[5], &
    \widehat{\RK}_{10}[4]      &= \widehat{\RK}_6[4] \xor \hex{10}, \\
    \widehat{\RK}_{10}[6]      &= \widehat{\RK}_{10}[14] \xor \RK_6[14],
  \end{aligned}
  \label{eq:mr-11r256dm-m80-ks}
\end{equation}
along with $\RK_1[10] = S(\RK_6[14]) \xor \RK_7[14] \xor \RK_1[14]$.
The identity $\RK_{10}[14] \xor \RK_2[14] = S(\RK_9[15])$ holds unconditionally in \AESc{} and simplifies to $S(\RK_9[15]) = \widehat{\RK}_{10}[14]$ under $\widehat{\RK}_2[14] = 0$.
In addition, the two-column recurrence $\RK_r^{(c)} \xor \RK_r^{(c-2)} = \RK_{r-4}^{(c)}$ (equivalently $W_j \xor W_{j-2} = W_{j-16}$ in $32$-bit key words, for $c \in \{2,3\}$ and $r \ge 4$) applies throughout the key schedule.
Combined with four-of-eight single-column MDS inversions in Rounds~$0$, $3$, and~$4$, these identities produce a $13$-step Blue-only deduction.

\begin{figure}[p]
\centering
\resizebox{!}{0.80\textheight}{%
\includegraphics{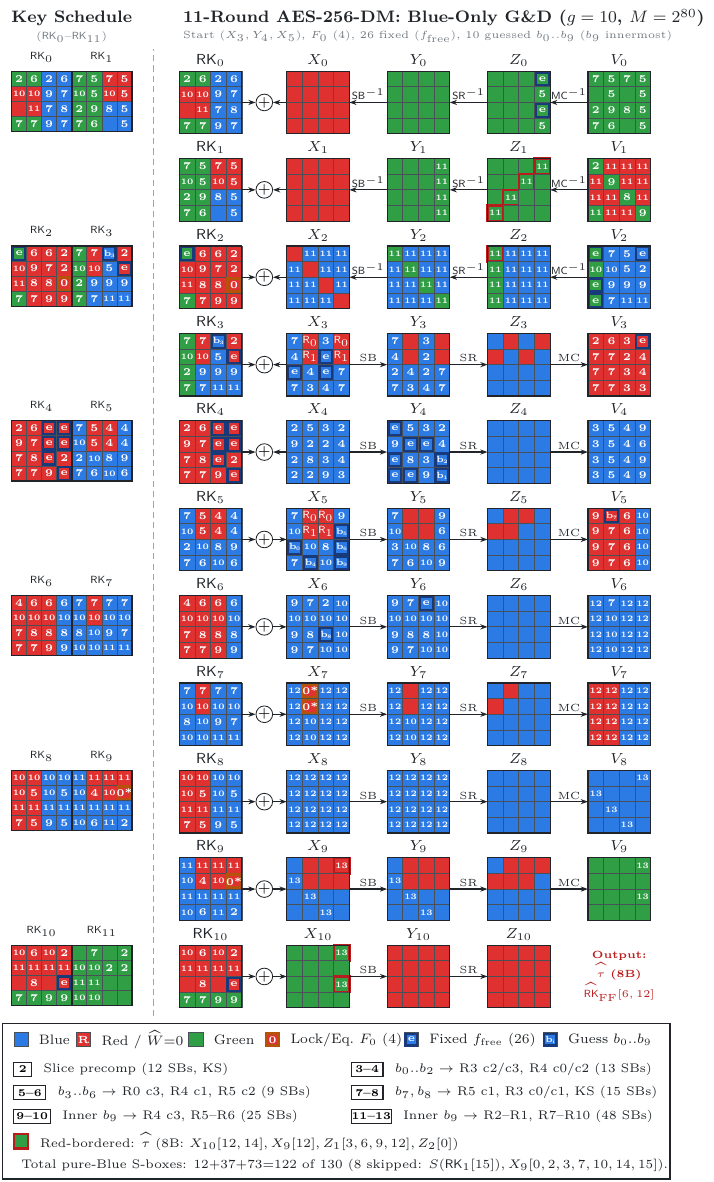}%
}
\caption{Blue-only guess-and-determine enumeration (Steps~1--13) for the low-memory $11$-round \AESc{}-\DM{} attack (Tables~\ref{tab:mr-blue-11r256dm-m80}--\ref{tab:mr-blue-11r256dm-m80-cont}).}
\label{fig:mr-solver-11r256dm-m80}
\end{figure}

\paragraph{Inner-Loop Ordering and Red Evaluation.}
Fig.~\ref{fig:mr-solver-11r256dm-m80} assigns every cell to its derivation step, and Tables~\ref{tab:mr-blue-11r256dm-m80}--\ref{tab:mr-blue-11r256dm-m80-cont} list all $\F_{2^8}$ equations.
Step~2 runs once per outer slice ($12$ pure-Blue S-boxes, $10$ linear steps) and fixes $\widehat{\RK}_3[12] = V_2[12]$, $\widehat{\RK}_{10}[12] = \widehat{\RK}_4[8] \xor \widehat{\RK}_4[12] \xor \hex{10}$, and $\widehat{\RK}_4[14] = \widehat{\RK}_4[10]$.
Steps~3--8 iterate over the nine outer bytes $b_0..b_8$ ($37$ pure-Blue S-boxes, $248$ linear steps).
Ordering $b_9 = X_5[15]$ innermost restricts Steps~9--13 to the $2^{80}$-per-slice inner loop.
Skipping eight unused pure-Blue S-boxes ($S(\RK_1[15])$ and $X_9[0,2,3,7,10,14,15]$) leaves exactly $73$ pure-Blue S-boxes and $482$ linear steps per Blue state ($12 + 37 + 73 = 122$ of the $130$ pure-Blue S-boxes).

Table~\ref{tab:mr-red-11r256dm-m80} gives the Red evaluation $R_2(\widehat{\tau}, u_0, u_1)$ and the secondary filter at $H[9]$.
Of the $21$ distinct S-boxes in $U$, eight depend only on $f_{\mathrm{free}}$ and $(u_0, u_1)$ (Part~A, $41$ linear steps), while $13$ depend on $\widehat{\tau}$ (Part~B, $68$ linear steps).
In Part~B, the three omitted Blue bytes $\widehat{Z}_2[1,2,3]$ are recovered directly from $\widehat{Z}_2[0] \in \widehat{\tau}$ and $V_2[0,2,3] \in f_{\mathrm{free}}$ via a closed-form $3 \times 3$ inverse of rows $\{0,2,3\}$ of $\MC$:
\begin{equation}
  \begin{pmatrix} \widehat{Z}_2[1] \\ \widehat{Z}_2[2] \\ \widehat{Z}_2[3] \end{pmatrix}
  =
  \begin{pmatrix}
    \hex{76} & \hex{5b} & \hex{c0} \\
    \hex{c0} & \hex{76} & \hex{2d} \\
    \hex{5b} & \hex{9b} & \hex{76}
  \end{pmatrix}
  \begin{pmatrix}
    V_2[0] \xor \hex{02}\,\widehat{Z}_2[0] \\
    V_2[2] \xor \widehat{Z}_2[0] \\
    V_2[3] \xor \hex{03}\,\widehat{Z}_2[0]
  \end{pmatrix}.
  \label{eq:mr-11r256dm-m80-z2inv}
\end{equation}
The two starting-curve evaluations $a_0 = S^{-1}(u_0)$ and $a_1 = S^{-1}(u_1)$ are computed once per $(u_0, u_1)$ pair ($2^{16}$ times per slice).
Iterating $(u_0, u_1)$ outside $\widehat{\tau}$ retains the seven Part~A outputs on the fly across all $2^{64}$ buckets, and no slice-local lookup table is needed.

\begin{table}[p]
\centering
\caption{Blue-only equations for Steps~1--6 of low-memory $11$-round \AESc{}-\DM{}/\MMO{} (Fig.~\ref{fig:mr-solver-11r256dm-m80}).}
\label{tab:mr-blue-11r256dm-m80}
\scriptsize
\setlength{\tabcolsep}{2.5pt}
\renewcommand{\arraystretch}{0.92}
\begin{tabular}{|>{\raggedleft\arraybackslash}p{1.6em}|>{\raggedright\arraybackslash}p{\dimexpr\textwidth-1.6em-4\tabcolsep-1.2pt\relax}|}
\hline
1. & Fix $F_0$ of~\eqref{eq:mr-11r256dm-m80-f0}, $f_{\mathrm{free}} \in \F_{2^8}^{26}$, and guess $\mathbf{b} \in \F_{2^8}^{10}$ of~\eqref{eq:mr-11r256dm-m80-seeds}. \\ \hline
2. & \textbf{Outer-slice precomputation ($2^{32}\times$ total; $12$ S-boxes, $10$ linear steps):} \\
   & $\widehat{\RK}_4[14] = \gy{\widehat{\RK}_4[10]}$, \quad $Y_3[2,9,10] = \SB(\gy{X_3[2,9,10]})$, \quad $X_4[0,2,3,5,7,9] = \ISB(\gy{Y_4[0,2,3,5,7,9]})$ \\
   & $X_6[8] = S^{-1}(\gy{Y_6[8]})$, \quad $X_4[12] = \gy{V_3[12]} \xor \gy{\widehat{\RK}_4[12]}$, \quad $Y_4[12] = S(X_4[12])$ \\
   & $V_3[9] = X_4[9] \xor \gy{\widehat{\RK}_4[9]}$, \quad $V_3[0] = X_4[0] \xor \widehat{\RK}_4[0]$ where $\widehat{\RK}_4[0] = \gy{\widehat{\RK}_2[0]} \xor \hex{02}$ \\
   & $\widehat{\RK}_2[12,13] = \gy{\widehat{\RK}_4[8,9]} \xor \gy{\widehat{\RK}_4[12,13]}$, \quad $\widehat{\RK}_0[0] = \gy{\widehat{\RK}_2[0]} \xor \hex{01}$, \quad $\RK_0[8] = \gy{\widehat{\RK}_4[8]} \xor \widehat{\RK}_4[0]$ \\
   & $\widehat{\RK}_3[2] = \gy{X_3[2]} \xor \gy{V_2[2]}$, \quad $\widehat{\RK}_3[12] = \gy{V_2[12]}$, \quad $V_2[13] = \gy{\widehat{\RK}_3[13]}$, \quad $V_1[0] = \gy{\widehat{\RK}_2[0]}$ \\
   & $\RK_5[2] = \widehat{\RK}_1[2] = V_0[2] = \widehat{\RK}_3[2]$, \quad $\widehat{\RK}_{10}[12] = \widehat{\RK}_2[12] \xor \hex{10}$, \quad $\RK_9[15] = S^{-1}(\gy{\widehat{\RK}_{10}[14]})$ \\
\hline
\end{tabular}
\end{table}

\begin{table}[p]
\centering
\caption{Blue-only equations for Steps~7--9 of low-memory $11$-round \AESc{}-\DM{}/\MMO{} (continued).}
\label{tab:mr-blue-11r256dm-m80-mid}
\scriptsize
\setlength{\tabcolsep}{2.5pt}
\renewcommand{\arraystretch}{0.92}
\begin{tabular}{|>{\raggedleft\arraybackslash}p{1.6em}|>{\raggedright\arraybackslash}p{\dimexpr\textwidth-1.6em-4\tabcolsep-1.2pt\relax}|}
\hline
7. & \textbf{$\gr{b_7 = V_5[4]}$ ($10$ S-boxes, $63$ linear steps):} \\
   & $Y_5[3] = Y_5[14] \xor \gr{V_5[4]}$, \quad $(\_, V_5[5], V_5[6], V_5[7])^\top = \MC(0, 0, Y_5[14], Y_5[3])^\top$ \\
   & $X_6[4] = \gr{V_5[4]} \xor \RK_6[4]$, \quad $Y_6[4] = S(X_6[4])$, \quad $X_5[3] = S^{-1}(Y_5[3])$, \quad $\RK_5[3] = V_4[3] \xor X_5[3]$ \\
   & $\RK_3[7] = \RK_5[3] \xor \RK_5[7]$, \quad $\RK_3[3] = \RK_1[3] = V_0[3] = \RK_5[3]$, \quad $X_3[3] = \RK_3[3] \xor \gy{V_2[3]}$, \quad $V_2[7] = X_3[7] \xor \RK_3[7]$ \\
   & $Y_3[3] = S(X_3[3])$, \quad $Y_3[14] = \hex{03}\,Y_3[9] \xor Y_3[3] \xor V_3[4]$, \quad $X_3[14] = S^{-1}(Y_3[14])$ \\
   & $(\_, V_3[5], V_3[6], V_3[7])^\top = \MC(0, Y_3[9], Y_3[14], Y_3[3])^\top$, \quad $\RK_4[5,7] = V_3[5,7] \xor X_4[5,7]$ \\
   & $\RK_2[9] = \RK_4[5] \xor \gy{\RK_4[9]}$, \quad $\RK_0[13] = \widehat{\RK}_2[13] \xor \RK_2[9]$, \quad $\RK_0[7] = \RK_4[7]$ \\
   & $\RK_7[12] = S^{-1}(\RK_8[7] \xor \RK_4[7])$, \quad $\RK_7[8] = \RK_5[12] \xor \RK_7[12]$, \quad $\RK_7[4] = V_6[4] = \RK_5[8] \xor \RK_7[8]$ \\
\hline
\end{tabular}
\end{table}

\begin{table}[p]
\centering
\caption{Blue-only equations for Steps~10--13 of low-memory $11$-round \AESc{}-\DM{}/\MMO{} (continued).}
\label{tab:mr-blue-11r256dm-m80-cont}
\scriptsize
\setlength{\tabcolsep}{2.5pt}
\renewcommand{\arraystretch}{0.92}
\begin{tabular}{|>{\raggedleft\arraybackslash}p{1.6em}|>{\raggedright\arraybackslash}p{\dimexpr\textwidth-1.6em-4\tabcolsep-1.2pt\relax}|}
\hline
10. & \textbf{Round~$5$ c3, Round~$6$ state, and key schedule ($15$ S-boxes, $85$ linear steps):} \\
    & $\RK_6[1] = \RK_4[1] \xor S(\RK_5[14])$, \quad $\RK_6[5,9,13]$ via row-$1$ KS, \quad $\RK_7[3] = \RK_5[3] \xor S(\RK_6[15])$, \quad $\RK_7[7] = \RK_5[7] \xor \RK_7[3]$ \\
    & $\RK_7[6] = \RK_5[10] \xor \RK_7[10]$, \quad $\RK_8[1] = \RK_6[1] \xor \RK_8[5] \xor \RK_4[5]$, \quad $\RK_8[9] = \RK_6[9] \xor \RK_8[5]$ \\
    & $\widehat{\RK}_9[3] = \widehat{\RK}_{11}[3] = \RK_7[3] \xor \RK_9[15] \xor \RK_1[15]$, \quad $\widehat{\RK}_{11}[7] = \RK_9[7] \xor \widehat{\RK}_{11}[3]$, \quad $\RK_5[6] = \RK_5[10] \xor \RK_3[10]$ \\
    & $\RK_2[1] = \RK_4[1] \xor S(\RK_3[14])$, \quad $\RK_0[5] = \RK_2[5] \xor \RK_2[1]$, \quad $\RK_0[1] = \RK_2[1] \xor S(\RK_1[14])$ \\
    & $X_6[1,5,9,11] = V_5[1,5,9,11] \xor \RK_6[1,5,9,11]$, \quad $Y_6[1,5,9,11] = \SB(X_6[1,5,9,11])$, \quad $X_5[6] = V_4[6] \xor \RK_5[6]$, \quad $Y_5[6] = S(X_5[6])$ \\
    & $Y_6[14] = \hex{02}\,Y_6[4] \xor \hex{03}\,Y_6[9] \xor Y_6[3] \xor V_6[4]$, \quad $X_6[14] = S^{-1}(Y_6[14])$, \quad $V_5[14] = \RK_6[14] \xor X_6[14]$ \\
    & $(\_, V_6[5], V_6[6], V_6[7])^\top = \MC(Y_6[4], Y_6[9], Y_6[14], Y_6[3])^\top$, \quad $\RK_7[5] = V_6[5]$, \quad $X_7[6,7] = \RK_7[6,7] \xor V_6[6,7]$, \quad $Y_7[6,7] = \SB(X_7[6,7])$ \\
\hline
\end{tabular}
\end{table}

\begin{table}[!htbp]
\centering
\caption{Red-phase evaluation $R_2(\widehat{\tau}, u_0, u_1)$ ($21$ S-boxes) and $H[9]$ secondary filter for low-memory $11$-round \AESc{}-\DM{}/\MMO{}.}
\label{tab:mr-red-11r256dm-m80}
\scriptsize
\setlength{\tabcolsep}{3.2pt}
\renewcommand{\arraystretch}{1.00}
\begin{tabular}{|>{\raggedright\arraybackslash}p{2.0cm}|>{\raggedright\arraybackslash}p{\dimexpr\textwidth-2.0cm-4\tabcolsep-1.2pt\relax}|}
\hline
\multicolumn{2}{|>{\raggedright\arraybackslash}p{\dimexpr\textwidth-2\tabcolsep-0.8pt\relax}|}{\textbf{Part A --- Slice-Only Red Terms ($8$ S-boxes in $U$; $a_0, a_1$ once per $(u_0, u_1)$; $41$ linear steps):}} \\ \hline
Start / $\mathbf{v}_0$ & $a_0 = S^{-1}(u_0)$, $a_1 = S^{-1}(u_1)$, $w = u_0 \xor u_1$, $\mathbf{v}_0 = (\hex{02}u_0, u_0, u_0, \hex{03}u_0)^\top$ \\
Round~$4$/$2$ ($4$ S-boxes) & $s_4 = \SB((\gy{\widehat{\RK}_4[12,13]}, \widehat{\RK}_4[14], \gy{\widehat{\RK}_4[15]})^\top \xor \mathbf{v}_0)$, \quad $\widetilde{Z}_2^{(0)} = \IMC(s_4)$ \\
KS ($4$ S-boxes) & $s_{3,0} = S(\widehat{\RK}_3[12] \xor a_0)$, \quad $s_{3,1} = S(\gy{\widehat{\RK}_3[13]} \xor a_1)$ \\
             & $\widetilde{\RK}_{11}[6] = S(\gy{\widehat{\RK}_{10}[14]} \xor w)$, \quad $\widetilde{\RK}_{11}[12] = S(\widehat{\RK}_{10}[12] \xor \hex{02}w) \xor a_0$ \\ \hline
\multicolumn{2}{|>{\raggedright\arraybackslash}p{\dimexpr\textwidth-2\tabcolsep-0.8pt\relax}|}{\textbf{Part B --- Per-Bucket Evaluation $R_2(\widehat{\tau}, u_0, u_1)$ ($13$ S-boxes in $U$, $68$ linear steps):}} \\ \hline
Recover $\widehat{Z}_2$ & Compute $\widehat{Z}_2[1,2,3]$ from $(\rd{\widehat{Z}_2[0]}, \gy{V_2[0,2,3]})$ via~\eqref{eq:mr-11r256dm-m80-z2inv} \\
Fwd ($3$ S-boxes) & $\widetilde{Y}_9[12] = S(\rd{\widehat{X}_9[12]} \xor a_0)$ \\
\hline
\end{tabular}
\end{table}

\subsection{Attack Procedure and Complexity}
\label{sec:mr-11r256dm-m80-comp}

Algorithm~\ref{alg:mr-11r256dm-m80} specifies the low-memory pseudo-preimage attack on $11$-round \AESc{}-\DM{}.
The outer loop steps through $2^{32}$ distinct assignments of $f_{\mathrm{free}} \in \F_{2^8}^{26}$.
Within each slice, the Red phase fills a fresh table $\mathcal{H}_R$ of $M = 2^{80}$ entries by iterating over all $2^{16}$ pairs $(u_0, u_1) \in \F_{2^8}^2$ and all $2^{64}$ bucket indices $\widehat{\tau} \in \F_{2^8}^8$, storing $(u_0, u_1)$ under the $10$-byte key $(\widehat{\tau}, \widetilde{\sigma}_6 \xor H[6], \widetilde{\sigma}_{12} \xor H[12])$.
The Blue phase then enumerates all $2^{80}$ assignments of $\mathbf{b} \in \F_{2^8}^{10}$ without storing Blue states and probes $\mathcal{H}_R[\widehat{\tau}, \widehat{\sigma}_6, \widehat{\sigma}_{12}]$.
Each hit undergoes the secondary filter at $H[9]$, and remaining candidates expand to $(P, K)$ for full $11$-round confirmation.

\begin{figure}[t]
\hrule
\vspace{3pt}
\algtitle{alg:mr-11r256dm-m80}{Low-Memory Pseudo-Preimage Attack on 11-Round \AESc{}-\DM{}/\MMO{}}
\vspace{2pt}
\hrule
\vspace{3pt}
\begin{footnotesize}
\noindent\textbf{Input:} Target digest $H \in \F_{2^8}^{16}$. \quad \textbf{Output:} Pair $(P, K)$ with $E_K(P) \xor P = H$.
\begin{enumerate}\raggedright
  \item \textbf{for each} of $2^{32}$ distinct outer-slice assignments of $f_{\mathrm{free}} \in \F_{2^8}^{26}$ (fixing $F_0$ of~\eqref{eq:mr-11r256dm-m80-f0}) \textbf{do}
  \item \quad Run Step~2 of Table~\ref{tab:mr-blue-11r256dm-m80} ($12$ S-boxes, $10$ linear steps) to obtain $\widehat{\RK}_4[14], \widehat{\RK}_3[12], \widehat{\RK}_{10}[12]$, and clear $\mathcal{H}_R$.
  \item \quad \textbf{for each} $(u_0, u_1) \in \F_{2^8}^2$ \textbf{do}
  \item \quad\quad Compute slice-only Red terms via Table~\ref{tab:mr-red-11r256dm-m80} Part~A ($8$ S-boxes in $U$, plus $a_0, a_1$).
  \item \quad\quad \textbf{for each} $\widehat{\tau} \in \F_{2^8}^{8}$ \textbf{do}
  \item \quad\quad\quad Compute $(\widetilde{\sigma}_6, \widetilde{\sigma}_{12})$ via Table~\ref{tab:mr-red-11r256dm-m80} Part~B ($13$ S-boxes), and insert $(u_0, u_1)$ into $\mathcal{H}_R[\widehat{\tau}, \widetilde{\sigma}_6 \xor H[6], \widetilde{\sigma}_{12} \xor H[12]]$.
  \item \quad \textbf{for each} outer $9$-byte assignment $(b_0,\dots,b_8) \in \F_{2^8}^{9}$ \textbf{do}
  \item \quad\quad Execute Steps~3--8 of Table~\ref{tab:mr-blue-11r256dm-m80} ($37$ S-boxes, $248$ linear steps).
  \item \quad\quad \textbf{for each} innermost byte $b_9 = X_5[15] \in \F_{2^8}$ \textbf{do}
  \item \quad\quad\quad Execute Steps~9--13 of Table~\ref{tab:mr-blue-11r256dm-m80-cont} ($73$ S-boxes, $482$ linear steps) to obtain $(\widehat{\tau}, \widehat{\sigma}_6, \widehat{\sigma}_{12}, \widehat{\sigma}_9)$.
  \item \quad\quad\quad \textbf{for each} $(u_0, u_1) \in \mathcal{H}_R[\widehat{\tau}, \widehat{\sigma}_6, \widehat{\sigma}_{12}]$ \textbf{do}
  \item \quad\quad\quad\quad Evaluate the secondary filter at $H[9]$ via Table~\ref{tab:mr-red-11r256dm-m80} Part~C. Discard on mismatch.
  \item \quad\quad\quad\quad Reconstruct $(X_3, Y_4, X_5)$ with~\eqref{eq:mr-11r256dm-m80-red}, expand to $(P, C, K)$, and return $(P, K)$ if $C \xor P = H$.
\end{enumerate}
\end{footnotesize}
\vspace{1pt}
\hrule
\end{figure}

\paragraph{Time and Memory Complexity.}
Table~\ref{tab:mr-cost-11r256dm-m80} reports the complexity under the unified cost model of Sect.~\ref{sec:notation}, using the $11$-round \AESc{} reference of $N_S = 216$ S-boxes ($176$ state and $40$ key-schedule S-boxes).
Each outer slice pairs $2^{80}$ Blue states with $2^{16}$ Red pairs per bucket, testing $2^{96}$ pairs.
Over $2^{32}$ outer slices, the attack tests $2^{128}$ distinct $(P, K)$ inputs and succeeds with probability $1 - e^{-1} \approx 63.2\%$ under standard MITM independence.
Total work across all slices includes $2^{112}$ writes and $2^{112}$ probes into $\mathcal{H}_R$.
Every probe matches one entry $(u_0, u_1)$ on average ($2^{80}$ entries under $80$-bit keys), producing $2^{112}$ expected hits.
The secondary filter at $H[9]$ is charged at $|U_9| = 18$ S-boxes ($0.0833$ encryptions per hit) and rejects a $255/256$ fraction of false hits, leaving $2^{104}$ expected full $11$-round verifications.
Red evaluation $R_2$ is likewise charged at all $|U| = 21$ S-boxes ($0.0972$ encryptions per entry) with zero slice-local tables.
Summing all phases yields $T_1 = 2.5231 \cdot 2^{112} \approx 2^{113.3}$ encryptions ($2^{113.335}$).

Peak memory is the single table $\mathcal{H}_R$ storing $M = 2^{80}$ entries of $(u_0, u_1)$ (two bytes per entry, totaling $2^{81}$ bytes or $2^{77}$ $128$-bit state blocks).
Relative to Sect.~\ref{sec:mr-11r256dm} ($M = 2^{96}$ entries, $T_1 \approx 2^{112.5}$), this construction lowers memory by a factor of $2^{16}$ ($65{,}536\times$) at the cost of $0.8$ bits of pseudo-preimage time.
Applying the unbalanced two-block meet-in-the-middle conversion of Sect.~\ref{sec:notation} yields an unpadded two-block fixed-IV preimage attack on $11$-round \AESc{}-\DM{} in expected time $T_2 = 2^{1 + (128 + \log_2 T_1)/2} \approx 2^{121.7}$ ($2^{121.668}$) and memory $M = 2^{80}$ entries.

\begin{table}[t]
\centering
\caption{Complexity accounting across $2^{32}$ slices ($2^{128}$ pairs, $M = 2^{80}$ entries) for low-memory $11$-round \AESc{}-\DM{}/\MMO{}.}
\label{tab:mr-cost-11r256dm-m80}
\footnotesize
\setlength{\tabcolsep}{3.0pt}
\renewcommand{\arraystretch}{1.12}
\begin{tabular}{@{}lcccc@{}}
\toprule
Phase & S-Boxes & Unit Cost & Count & Cost / $2^{112}$ \\
\midrule
Full $11$-round \AESc{} enc.         & $216$ & $1.0000$ & \multicolumn{2}{c}{Reference unit} \\
\midrule
Outer-slice precomp.\ (Step~2)       & $12$  & $0.0556$ & $2^{32}$  & $2^{27.83}$$^\ast$ \\
Outer Blue loop (Steps~3--8)         & $37$  & $0.1713$ & $2^{104}$ & $0.0007$ \\
Inner Blue loop (Steps~9--13)        & $73$  & $0.3380$ & $2^{112}$ & $0.3380$ \\
Red evaluation $R_2$                 & $21^\dagger$ & $0.0972$ & $2^{112}$ & $0.0972$ \\
Large-table writes ($\mathcal{H}_R$) & ---   & $1.0000$ & $2^{112}$ & $1.0000$ \\
Large-table probes ($\mathcal{H}_R$) & ---   & $1.0000$ & $2^{112}$ & $1.0000$ \\
Secondary filter at $H[9]$ (Part~C)  & $18^\ddagger$ & $0.0833$ & $2^{112}$ & $0.0833$ \\
Full $11$-round verification         & $216$ & $1.0000$ & $2^{104}$ & $0.0039$ \\
\midrule
\textbf{Total ($2^{128}$ pairs)}     & ---   & ---      & ---       & $\mathbf{2.5231}$ \\
\bottomrule
\multicolumn{5}{@{}p{0.97\textwidth}@{}}{\scriptsize $^\ast$Absolute encryptions (below $10^{-24} \cdot 2^{112}$, exact sum $2.523094 \cdot 2^{112}$). $^\dagger$Full $|U| = 21$ distinct Blue-dependent S-boxes ($8$ in Part~A computed once per $(u_0, u_1)$ plus $13$ in Part~B); the two curve inverses $a_0, a_1$ run only $2^{48}$ times total. $^\ddagger$Full $|U_9| = 18$ distinct S-boxes ($11$ shared with $U$ plus $7$ incremental). Total pseudo-preimage time: $T_1 = 2.5231 \cdot 2^{112} \approx 2^{113.3}$ ($2^{113.335}$). Two-block fixed-IV \DM{} time: $T_2 \approx 2^{121.7}$ ($2^{121.668}$).}
\end{tabular}
\end{table}

\clearpage
\section{Preimage Attack on 10-Round \AESc{}}
\label{sec:mr-10r256dm}

This section presents a MITM preimage attack on $10$-round \AESc{}-\DM{}/\MMO{} combining a three-byte Red neutral vector with three-byte cross-column matching and guess-and-determine enumeration.

\subsection{MITM Characteristic}
\label{sec:mr-10r256dm-trail}

\begin{figure}[p]
  \centering
  \resizebox{!}{0.88\textheight}{\includegraphics{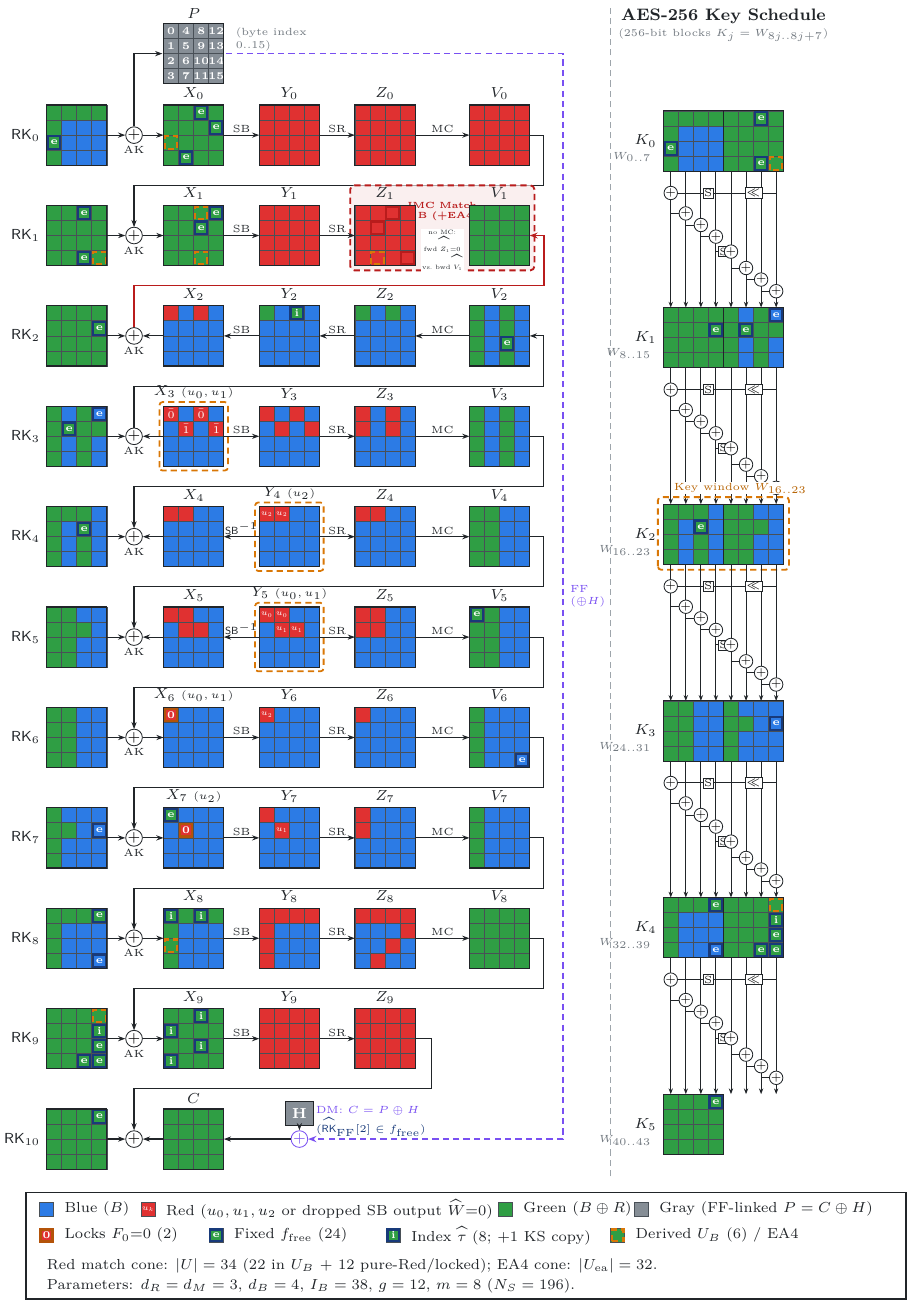}}
  \caption{MITM characteristic for $10$-round \AESc{}-\DM{}/\MMO{} with $(u_0, u_1, u_2)$ and three-byte \IMC{} matching plus a secondary filter.}
  \label{fig:mr-trail-10r256dm}
\end{figure}

The $10$-round \AESc{} characteristic (Fig.~\ref{fig:mr-trail-10r256dm}) embeds a three-byte Red neutral vector $(u_0, u_1, u_2)$ inside a three-round initial structure over Rounds~$3$--$5$.
Blue propagation spans four rounds forward and two rounds backward to match three cross-column bytes in Round~$1$ ($d_R = d_M = 3$), with a fourth byte reserved for a secondary filter.
The $48$-byte starting state $(X_3, Y_4, Y_5)$ splits into $I_B = 38$ free Blue bytes and $10$ Red bytes:
\begin{align*}
  \text{Layer } 0\;(u_0)&:\quad X_3[0] = X_3[8] = S^{-1}(u_0), \qquad Y_5[0] = Y_5[4] = u_0,\\
  \text{Layer } 1\;(u_1)&:\quad X_3[5] = X_3[13] = S^{-1}(u_1), \qquad Y_5[5] = Y_5[9] = u_1,\\
  \text{Layer } 2\;(u_2)&:\quad Y_4[0] = Y_4[4] = u_2.
\end{align*}
Using the additive split~\eqref{eq:hat-split}, all ten Red starting bytes and all Red-active S-box outputs take zero formal Blue part ($\widehat{W} = 0$).

\paragraph{Three-Layer Red Cancellation.}
Layers~$0$ and~$1$ cancel identically across the key schedule and into Round~$6$.
In Layer~$0$, $Z_3[0] = Z_3[8] = u_0$ propagates through $\MC$ to inject $(\hex{02}u_0, u_0, u_0, \hex{03}u_0)$ into $\RK_4^{(0)}$ and $\RK_4^{(2)}$.
In the \AESc{} key schedule, $\RK_6^{(0)} = \RK_4^{(0)} \xor \SW(\RW(\RK_5^{(3)})) \xor (\hex{04},0,0,0)^\top$ and $\RK_6^{(1)} = \RK_4^{(1)} \xor \RK_6^{(0)}$ inherit that vector, while $\RK_6^{(2)} = \RK_4^{(2)} \xor \RK_6^{(1)}$ and $\RK_6^{(3)}$ cancel $u_0$ identically.
Meanwhile, $Z_5[0] = Z_5[4] = u_0$ propagates through $\MC$ into $V_5^{(0)}$ and $V_5^{(1)}$, canceling $\RK_6^{(0)}$ and $\RK_6^{(1)}$ across $X_6[0..7]$.
Backward through $\ISB$, $X_5[0] = X_5[4] = S^{-1}(u_0)$ perturbs $\RK_5[0]$ and $\RK_5[4]$ equally, canceling in $\RK_7[4,8,12]$ and leaving only $X_7[0]$ carrying $u_0$ in Round~$7$.

Layer~$1$ mirrors this cancellation one row and one diagonal away.
After $\SR$, $Z_3[1] = Z_3[9] = u_1$ injects $(\hex{03}u_1, \hex{02}u_1, u_1, u_1)$ into both $\RK_4^{(0)}$ and $\RK_4^{(2)}$ and cancels in $\RK_6^{(2)}, \RK_6^{(3)}$.
In Round~$5$, $Z_5[1] = Z_5[5] = u_1$ cancels $\RK_6^{(0)}$ and $\RK_6^{(1)}$ across $X_6[0..7]$, while $X_5[5] = X_5[9] = S^{-1}(u_1)$ cancels in $\RK_7[9], \RK_7[13]$ and leaves only $X_7[5]$ carrying $u_1$.
The same $u_1$ cancellation reappears at Round~$8$ once $X_7[5]$ is locked to zero.

Layer~$2$ embeds $u_2$ into the middle state $Y_4[0] = Y_4[4] = u_2$ aligned inside Layer~$0$'s active columns.
Backward through $\ISB$, $X_4[0] = X_4[4] = S^{-1}(u_2)$ perturbs $\RK_4[0]$ and $\RK_4[4]$ equally, canceling in $\RK_6[4,8,12]$ and entering Round~$6$ solely at $X_6[0]$.
Forward through $\SR$ and $\MC$, $Z_4[0] = Z_4[4] = u_2$ perturbs $\RK_5^{(0)}$ and $\RK_5^{(1)}$ by $(\hex{02}u_2, u_2, u_2, \hex{03}u_2)$, canceling in $\RK_7^{(1..3)}$ and leaving $\RK_7^{(0)}$ with that vector.
None of $\RK_4^{(3)}, \RK_5^{(3)}, \RK_6^{(3)}, \RK_7^{(3)}$ carries $u_2$, so Layer~$2$ activates zero key-schedule S-boxes throughout $\RK_3..\RK_8^{(0)}$.
Under the single zero-Blue condition $\widehat{X}_6[0] = 0$, the byte satisfies $X_6[0] = S^{-1}(u_2)$, so $Y_6[0] = u_2$ yields $\MC(u_2,0,0,0) = (\hex{02}u_2, u_2, u_2, \hex{03}u_2)$ at $V_6^{(0)}$.
Adding $\RK_7^{(0)}$ cancels $u_2$ identically across $X_7[0..3]$, leaving $X_7[1..3]$ free of Red dependence.
Thus Layer~$2$ reuses the condition at $X_6[0]$, and the full attack uses only two zero-Blue conditions:
\[
  F_0 \;=\; \bigl\{\,\lk{\widehat{X}_6[0]} = 0,\;\lk{\widehat{X}_7[5]} = 0\,\bigr\}.
\]
At $X_7[5]$, setting $\widehat{X}_7[5] = 0$ similarly gives $Y_7[5] = u_1$, so $Z_7[1] = u_1$ cancels $u_1$ from $\RK_8^{(0)}$ across $X_8[0..3]$.
In total, $u_2$ triggers $\RK_9[0] = \RK_7[0] \xor S(\RK_8[12])$ (entering both $\RK_8[12]$ and $\RK_7[0]$) and enters $\RK_2^{(0)}, \RK_{10}^{(0)}$ where Layers~$0$ and~$1$ are already active.

\paragraph{Cross-Column Matching and Secondary Filter.}
Forward propagation from $X_8$ passes through Round~$9$ and the \DM{} feed-forward~\eqref{eq:ff-dm} into Round~$0$ and $Z_1$, while backward propagation from $X_3$ crosses Round~$2$ to $V_1$.
The \AES{} linear layer relates $Z_1$ and $V_1$ by $Z_1 \xor \IMC(V_1) = 0$.
Matching selects three bytes across distinct columns and rows of this relation:
\begin{align}
  \sigma_0 &:= Z_1[5] \xor \hex{09}V_1[4] \xor \hex{0e}V_1[5] \xor \hex{0b}V_1[6] \xor \hex{0d}V_1[7] = 0,\nonumber\\
  \sigma_1 &:= Z_1[8] \xor \hex{0e}V_1[8] \xor \hex{0b}V_1[9] \xor \hex{0d}V_1[10] \xor \hex{09}V_1[11] = 0,\label{eq:mr-match-10r256dm}\\
  \sigma_2 &:= Z_1[15] \xor \hex{0b}V_1[12] \xor \hex{0d}V_1[13] \xor \hex{09}V_1[14] \xor \hex{0e}V_1[15] = 0,\nonumber
\end{align}
where $Z_1[5] = Y_1[9]$, $Z_1[8] = Y_1[8]$, and $Z_1[15] = Y_1[11]$.
Only $34$ of the $84$ Red-active S-boxes influence $(\widetilde{\sigma}_0, \widetilde{\sigma}_1, \widetilde{\sigma}_2)$: the $22$ constrained inputs in $U_B$ plus $12$ pure-Red or locked S-boxes ($X_3[0,5,8,13]$, $Y_4[0,4]$, $Y_5[0,4,5,9]$, $X_6[0]$, and $X_7[5]$).
All remaining $50$ Red-active S-boxes cancel out of~\eqref{eq:mr-match-10r256dm}.
Each pair surviving~\eqref{eq:mr-match-10r256dm} is filtered by the fourth linear equation at column~$1$, row~$3$:
\begin{equation}
  Z_1[7] \xor \hex{0b}V_1[4] \xor \hex{0d}V_1[5] \xor \hex{09}V_1[6] \xor \hex{0e}V_1[7] = 0,
  \label{eq:mr-ea4-10r256dm}
\end{equation}
where $Z_1[7] = Y_1[3]$.
Checking~\eqref{eq:mr-ea4-10r256dm} touches $33$ Red-active S-boxes ($21$ constrained and $12$ pure-Red or locked) and rejects wrong pairs with probability $1 - 2^{-8}$.

\subsection{Guess-and-Determine Enumeration}
\label{sec:mr-10r256dm-solver}

For each outer slice, the $2$ conditions in $F_0$ are pinned to zero and $24$ outer bytes $f_{\mathrm{free}}$ are fixed:
\begin{align*}
  f_{\mathrm{free}} = \bigl(&\widehat{X}_0[7],\,\widehat{X}_0[8],\,\widehat{X}_0[13],\,\widehat{X}_1[9],\,\widehat{X}_1[12],\,\widehat{X}_7[0],\,V_2[10],\,V_5[0],\,V_6[15],\,\widehat{\RK}_{\mathrm{FF}}[2],\\
  &\widehat{\RK}_0[2],\,\widehat{\RK}_1[8],\,\widehat{\RK}_1[11],\,\widehat{\RK}_2[13],\,\widehat{\RK}_3[5],\,\RK_3[12],\,\widehat{\RK}_4[9],\,\RK_7[13],\\
  &\widehat{\RK}_8[12],\,\RK_8[15],\,\widehat{\RK}_9[11],\,\widehat{\RK}_9[14],\,\widehat{\RK}_9[15],\,\widehat{\RK}_{10}[12]\bigr).
\end{align*}
Here $8$ bytes belong to $U_B$ and $4$ bytes ($\RK_3[12], \RK_7[13], \RK_8[15], V_6[15]$) are pure-Blue.
The Blue phase guesses $g = 12$ additional bytes $\mathbf{b} = (b_0,\dots,b_{11})$:
\begin{align*}
  \mathbf{b} = \bigl(&\RK_6[14],\,\RK_5[10],\,V_5[15],\,Y_5[11],\,X_3[10],\,Z_5[2],\\
  &\widehat{\RK}_3[1],\,\widehat{\RK}_2[1],\,S(\RK_3[15]),\,V_4[13],\,\RK_5[14],\,\widehat{\RK}_2[3]\bigr),
\end{align*}
where $Z_5[2] = Y_5[10]$ and $b_8 = S(\RK_3[15])$ determines $\RK_3[15]$ via $S^{-1}$.
Because $|F_0| + |f_{\mathrm{free}}| + g = 2 + 24 + 12 = 38 = I_B$, the Blue phase enumerates all $38$ Blue starting bytes directly.
The bucket index $\widehat{\tau} \in \F_{2^8}^8$ ($m = 8$, leaving $d_B = g - m = 4$ Blue bytes per bucket) passed to the Red phase is
\[
  \widehat{\tau} = \bigl(\widehat{X}_8[0],\,\widehat{X}_8[8],\,\widehat{\RK}_9[13],\,\widehat{Y}_2[8],\,\widehat{X}_9[1],\,\widehat{X}_9[3],\,\widehat{X}_9[8],\,\widehat{X}_9[10]\bigr).
\]

\begin{figure}[p]
  \centering
  \resizebox{\textwidth}{!}{\includegraphics{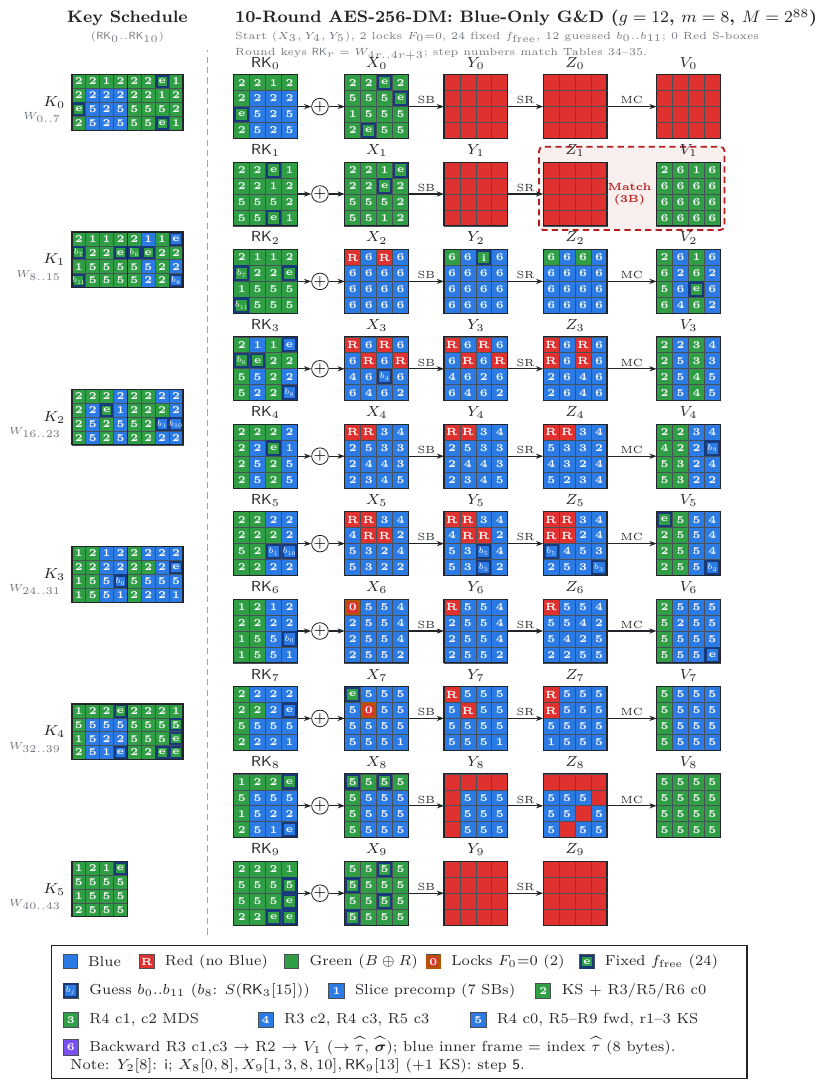}}
  \caption{Blue-only guess-and-determine step progression for $10$-round \AESc{}-\DM{} matching Tables~\ref{tab:blue-10r256dm}--\ref{tab:blue-10r256dm-cont}.}
  \label{fig:mr-solver-10r256dm}
\end{figure}

\paragraph{Blue-Only Derivation.}
Tables~\ref{tab:blue-10r256dm}--\ref{tab:blue-10r256dm-cont} list the six-step deduction matching Fig.~\ref{fig:mr-solver-10r256dm} with \AESc{} round constants $rc_1 = \hex{01}$, $rc_2 = \hex{02}$, $rc_3 = \hex{04}$, $rc_4 = \hex{08}$, and $rc_5 = \hex{10}$.
Every pure-Blue S-box ($112$ out of $196$) is evaluated at most once per guess.
The $7$ S-boxes in Step~$1$ depend only on $f_{\mathrm{free}}$ and move outside the inner loop, leaving $105$ pure-Blue S-boxes per candidate.
In Step~$1$, the key-schedule identity $S(\RK_6[15]) = \RK_9[11] \xor \RK_1[11] \xor S(\RK_8[15])$ cancels $\RK_7[3], \RK_7[7], \RK_7[11], \RK_5[7]$, and $\RK_5[11]$ across $\RK_9[3,7,11]$ and $\RK_3[7], \RK_3[11]$, expressing $\RK_6[15]$ solely from $f_{\mathrm{free}}$.
All remaining steps use only single-byte XORs, S-box evaluations, and $1$- or $2$-byte $\MC{}$/$\IMC{}$ column solves in $\F_{2^8}$, with zero Red-active S-boxes and zero matrix eliminations.

\begin{table}[p]
\centering
\caption{Blue-only guess-and-determine procedure (Steps~1--2) for $10$-round \AESc{}-\DM{}/\MMO{} (Fig.~\ref{fig:mr-solver-10r256dm}; continued in Table~\ref{tab:blue-10r256dm-cont}).}
\label{tab:blue-10r256dm}
\scriptsize
\setlength{\tabcolsep}{2.5pt}
\renewcommand{\arraystretch}{1.04}
\begin{tabular}{|>{\raggedleft\arraybackslash}p{1.6em}|>{\raggedright\arraybackslash}p{\dimexpr\textwidth-1.6em-4\tabcolsep-1.2pt\relax}|}
\hline
1. & \textbf{Outer-slice precomputation ($7$ S-boxes, computed per slice):}
Given $\lk{\widehat{X}_6[0]}{=}\lk{\widehat{X}_7[5]}{=}0$ and $\gy{f_{\mathrm{free}}}$:
compute $S(\gy{\RK_7[13]})$, $S(\gy{\RK_8[15]})$, $S(\gy{\RK_3[12]})$,
$\RK_7[15]{=}\gy{\widehat{\RK}_9[15]}\xor\gy{\widehat{\RK}_9[11]}$ ($\to S(\RK_7[15])$),
$\RK_4[13]{=}\gy{\widehat{\RK}_4[9]}\xor\gy{\widehat{\RK}_2[13]}$ ($\to S(\RK_4[13])$),
$X_7[15]{=}\gy{V_6[15]}\xor \RK_7[15]$ ($\to Y_7[15]$), and
$\RK_6[15]{=}S^{-1}(\gy{\widehat{\RK}_9[11]}\xor\gy{\widehat{\RK}_1[11]}\xor S(\gy{\RK_8[15]}))$.
Then $\RK_8[11]{=}\gy{\RK_8[15]}\xor \RK_6[15]$,
$\widehat{\RK}_{10}[8]{=}\gy{\widehat{\RK}_{10}[12]}\xor\gy{\widehat{\RK}_8[12]}$,
$\widehat{\RK}_6[0]{=}\gy{\widehat{V}_5[0]}$,
$\widehat{\RK}_8[0]{=}\widehat{\RK}_6[0]\xor S(\gy{\RK_7[13]})\xor\hex{08}$,
$\widehat{\RK}_{10}[0]{=}\widehat{\RK}_8[0]\xor\hex{10}$,
$\widehat{\RK}_{10}[2]{=}\widehat{\RK}_8[2]{=}\gy{\widehat{\RK}_{\mathrm{FF}}[2]}\xor\gy{\widehat{\RK}_0[2]}$,
$\widehat{\RK}_6[2]{=}\widehat{\RK}_8[2]\xor S(\RK_7[15])$,
$\widehat{\RK}_6[8]{=}\widehat{\RK}_{10}[8]\xor\widehat{\RK}_{10}[0]$,
$\widehat{\RK}_2[8]{=}\widehat{\RK}_6[8]\xor\widehat{\RK}_6[0]$,
$\widehat{\RK}_0[8]{=}\gy{\widehat{X}_0[8]}\xor H[8]\xor\widehat{\RK}_{10}[8]$,
$\widehat{\RK}_2[4]{=}\widehat{\RK}_2[8]\xor\widehat{\RK}_0[8]$,
$\widehat{\RK}_2[2]{=}\gy{\widehat{\RK}_0[2]}$,
$\widehat{\RK}_1[9]{=}\gy{\widehat{X}_1[9]}$,
$\widehat{\RK}_1[12]{=}\gy{\widehat{X}_1[12]}$,
$\widehat{\RK}_3[8]{=}\widehat{\RK}_1[12]\xor\gy{\RK_3[12]}$,
$\widehat{\RK}_3[4]{=}\gy{\widehat{\RK}_1[8]}\xor\widehat{\RK}_3[8]$,
$\widehat{\RK}_9[12]{=}\widehat{\RK}_1[12]$,
$\widehat{\RK}_1[15]{=}\gy{\widehat{\RK}_9[15]}\xor S(\gy{\RK_8[15]})$,
$\widehat{\RK}_6[3]{=}\gy{\widehat{X}_0[7]}\xor H[7]\xor S(\gy{\RK_3[12]})$,
$\widehat{X}_0[2]{=}H[2]\xor\gy{\widehat{\RK}_{\mathrm{FF}}[2]}$,
$\widehat{X}_1[8]{=}\gy{\widehat{\RK}_1[8]}$,
$\widehat{X}_1[11]{=}\gy{\widehat{\RK}_1[11]}$,
$\widehat{V}_1[8]{=}\widehat{\RK}_2[8]$, and
$\widehat{V}_2[8]{=}\widehat{\RK}_3[8]$. \\
\hline
\end{tabular}
\end{table}

\begin{table}[p]
\centering
\caption{Continuation of Table~\ref{tab:blue-10r256dm} (row-$2$ seed, column-$0$ states, and Steps~$3$--$6$).}
\label{tab:blue-10r256dm-cont}
\scriptsize
\setlength{\tabcolsep}{2.5pt}
\renewcommand{\arraystretch}{1.04}
\begin{tabular}{|>{\raggedleft\arraybackslash}p{1.6em}|>{\raggedright\arraybackslash}p{\dimexpr\textwidth-1.6em-4\tabcolsep-1.2pt\relax}|}
\hline
2b. & \emph{Row $2$ seed and column $0$ states:}
Set $\widehat{\RK}_3[10]{=}\gy{\widehat{V}_2[10]}\xor\gr{X_3[10]}$,
$\RK_5[6]{=}\gr{\RK_5[10]}\xor\widehat{\RK}_3[10]$,
$\RK_8[14]{=}S^{-1}(\gy{\widehat{\RK}_9[14]}\xor\gr{\RK_5[14]}\xor \RK_5[6])$,
$\RK_8[10]{=}\RK_8[14]\xor\gr{\RK_6[14]}$,
$\widehat{\RK}_4[10]{=}\RK_8[10]\xor\widehat{\RK}_8[2]$,
$\widehat{\RK}_4[11]{=}\RK_8[11]\xor\widehat{\RK}_8[3]$,
$\widehat{\RK}_0[10,11]{=}\widehat{\RK}_4[10,11]\xor\widehat{\RK}_4[2,3]$,
$\widehat{\RK}_0[1,3]{=}\gr{\widehat{\RK}_2[1,3]}$,
$\widehat{\RK}_1[1]{=}\gr{\widehat{\RK}_3[1]}$,
$\widehat{\RK}_1[5]{=}\gy{\widehat{\RK}_3[5]}\xor\gr{\widehat{\RK}_3[1]}$,
$\widehat{\RK}_1[14]{=}\RK_3[14]\xor\widehat{\RK}_3[10]$,
$\widehat{X}_0[i]{=}H[i]\xor\widehat{\RK}_{10}[i]\xor\widehat{\RK}_0[i]$ for $i{\in}\{0,3,4,12\}$,
$\widehat{X}_1[0,1,4,5,14,15]$, $\widehat{V}_1[0]$, $\widehat{V}_2[0,5]$, and
$\widehat{V}_6[0]{=}\gy{\widehat{X}_7[0]}\xor\widehat{\RK}_7[0]$.
From $\widehat{V}_3[0]{=}\widehat{\RK}_4[0]$ and $\widehat{Z}_3[0]{=}\widehat{Z}_3[1]{=}0$, obtain
$\bl{\mathbf{X_3[15]}}{=}S^{-1}(\widehat{V}_3[0]\xor Y_3[10])$,
$V_2[15]{=}X_3[15]\xor \RK_3[15]$, and
$\widehat{V}_3[1..3]{=}\MC_{1..3}(0,0,Y_3[10],Y_3[15])$, yielding
$\bl{\mathbf{Y_4[1..3]}}{=}S(\widehat{V}_3[1..3]\xor\widehat{\RK}_4[1..3])$.
Similarly compute
$\bl{\mathbf{Y_5[13]}}{=}S(\gr{V_4[13]}\xor \RK_5[13])$,
$X_6[1..3]{=}\widehat{V}_5[1..3]\xor\widehat{\RK}_6[1..3]$ ($\to Y_6[1..3]$),
$X_6[15]{=}\gr{V_5[15]}\xor \RK_6[15]$ ($\to Y_6[15]$), and record
$\widehat{V}_3[4]{=}\widehat{\RK}_4[4]$, $\widehat{V}_4[0]{=}\RK_5[0]$,
$\widehat{V}_4[4]{=}\RK_5[4]$, $\widehat{V}_4[5]{=}\widehat{\RK}_5[5]$,
$\widehat{V}_4[9]{=}\widehat{\RK}_5[9]$. \\
\hline
\end{tabular}
\end{table}

\paragraph{Red-Phase Recovery and Matching.}
Table~\ref{tab:mr-red-10r256dm} specifies the Red phase.
Out of the $22$ constrained S-box inputs in $U_B$, $16$ are already known directly from $f_{\mathrm{free}} \cup \widehat{\tau}$ (with $\widehat{Z}_2[8] = \widehat{Y}_2[8]$ since row~$0$ is fixed by $\SR$).
The remaining $6$ bytes follow from the $4$ slice constants and six XORs and two field multiplications with $\widehat{\tau}$, requiring zero S-boxes per $\widehat{\tau} \in \F_{2^8}^8$ and zero slice-local tables.
Evaluating $\widetilde{\boldsymbol{\sigma}} = (\widetilde{\sigma}_0, \widetilde{\sigma}_1, \widetilde{\sigma}_2)$ for each $(u_0, u_1, u_2) \in \F_{2^8}^3$ runs through the $34$ S-boxes in $U$, setting all $50$ Red-active S-boxes outside $U$ to zero since they cancel in~\eqref{eq:mr-match-10r256dm}.

\begin{table}[t]
\centering
\caption{Red-phase recovery of the $22$ constrained inputs in $U_B$ and evaluation of the $34$-S-box matching vector $\widetilde{\boldsymbol{\sigma}}$ for $10$-round \AESc{}-\DM{}.}
\label{tab:mr-red-10r256dm}
\footnotesize
\setlength{\tabcolsep}{4pt}
\renewcommand{\arraystretch}{1.15}
\begin{tabular}{|>{\raggedright\arraybackslash}p{2.0cm}|>{\raggedright\arraybackslash}p{\dimexpr\textwidth-2.0cm-4\tabcolsep-1.2pt\relax}|}
\hline
\multicolumn{2}{|>{\raggedright\arraybackslash}p{\dimexpr\textwidth-2\tabcolsep-0.8pt\relax}|}{\textbf{Red-Phase Derivation (bytes in $U_B$ marked in bold where newly derived):}} \\ \hline
Slice const.\ ($3$ S-boxes) & $s_0 = S(\gy{\RK_7[13]})$, $s_1 = S(\gy{\RK_8[15]})$, $y_7 = S\bigl(\gy{V_6[15]} \xor \gy{\widehat{\RK}_9[15]} \xor \gy{\widehat{\RK}_9[11]}\bigr)$, and $\widehat{\RK}_8[0] = \gy{\widehat{V}_5[0]} \xor s_0 \xor \hex{08}$. \\ \hline
From $f_{\mathrm{free}} \cup \widehat{\tau}$ & Directly available ($16$ bytes): $\gy{\widehat{\RK}_8[12]}, \gy{\widehat{\RK}_9[14]}, \gy{\widehat{\RK}_9[15]}, \gy{\widehat{X}_7[0]}, \gy{\widehat{X}_0[7]}, \gy{\widehat{X}_0[8]}, \gy{\widehat{X}_0[13]}, \gy{\widehat{X}_1[9]}$ and $\rd{\widehat{\RK}_9[13]}, \rd{\widehat{Y}_2[8]} (=\widehat{Z}_2[8]), \rd{\widehat{X}_8[0]}, \rd{\widehat{X}_8[8]}, \rd{\widehat{X}_9[1]}, \rd{\widehat{X}_9[3]}, \rd{\widehat{X}_9[8]}, \rd{\widehat{X}_9[10]}$. \\ \hline
Derived $U_B$ ($0$ S-boxes) & $\mathbf{\widehat{X}_0[2]} = H[2] \xor \gy{\widehat{\RK}_{\mathrm{FF}}[2]}$, $\mathbf{\widehat{X}_1[8]} = \gy{\widehat{\RK}_1[8]}$, $\mathbf{\widehat{X}_1[11]} = \gy{\widehat{\RK}_1[11]}$, $\mathbf{\widehat{\RK}_1[15]} = \gy{\widehat{\RK}_9[15]} \xor s_1$, $\mathbf{\widehat{\RK}_9[12]} = \gy{\widehat{X}_1[12]}$, and $\mathbf{\widehat{X}_8[2]} = \hex{02}(\rd{\widehat{X}_8[0]} \xor \widehat{\RK}_8[0] \xor y_7) \xor \hex{03}y_7 \xor \gy{\widehat{\RK}_{\mathrm{FF}}[2]} \xor \gy{\widehat{\RK}_0[2]}$. \\
\hline
\end{tabular}
\end{table}

\subsection{Attack Procedure and Complexity}
\label{sec:mr-10r256dm-comp}

Algorithm~\ref{alg:mr-10r256dm} summarizes the complete pseudo-preimage procedure.
For each outer slice $f_{\mathrm{free}}$, the Red phase iterates over all $\widehat{\tau} \in \F_{2^8}^8$ and $(u_0, u_1, u_2) \in \F_{2^8}^3$.
It fills one table $\mathcal{H}_R$ of $2^{88}$ entries keyed by $(\widehat{\tau}, \widetilde{\boldsymbol{\sigma}})$.
The Blue phase then enumerates $\mathbf{b} \in \F_{2^8}^{12}$ using Tables~\ref{tab:blue-10r256dm}--\ref{tab:blue-10r256dm-cont} and probes $\mathcal{H}_R[\widehat{\tau}, \widehat{\boldsymbol{\sigma}}]$.
Every hit reconstructs $(X_3, Y_4, Y_5)$, checks the $33$-S-box fourth-byte relation~\eqref{eq:mr-ea4-10r256dm}, and runs a full $10$-round \AESc{}-\DM{} verification on survivors.
Since $\widehat{\boldsymbol{\sigma}} \xor \widetilde{\boldsymbol{\sigma}} = 0$ is exact, any valid pseudo-preimage inside the enumerated slice appears as a collision in $\mathcal{H}_R$.

\begin{figure}[t]
\hrule
\vspace{3pt}
\algtitle{alg:mr-10r256dm}{Pseudo-Preimage Attack on 10-Round \AESc{}-\DM{}/\MMO{}}
\vspace{2pt}
\hrule
\vspace{3pt}
\begin{footnotesize}
\noindent\textbf{Input:} $128$-bit target digest $H$.\quad \textbf{Output:} Pseudo-preimage $(P, K)$ with $E_K(P) \xor P = H$.
\begin{enumerate}\setlength{\itemsep}{1.5pt}\setlength{\parskip}{0pt}
  \item For $2^8$ distinct outer slices $f_{\mathrm{free}} \in \F_{2^8}^{24}$ (with $\widehat{X}_6[0] = \widehat{X}_7[5] = 0$):
  \begin{enumerate}\setlength{\itemsep}{1pt}\setlength{\parskip}{0pt}
    \item Precompute the $3$ slice constants in Table~\ref{tab:mr-red-10r256dm} and initialize an empty table $\mathcal{H}_R$.
    \item For each $\widehat{\tau} \in \F_{2^8}^8$, derive the remaining $6$ inputs in $U_B$ via Table~\ref{tab:mr-red-10r256dm}.
    \item For each $(u_0, u_1, u_2) \in \F_{2^8}^3$, evaluate $\widetilde{\boldsymbol{\sigma}} \in \F_{2^8}^3$ on the $34$ S-boxes in $U$ and store $(u_0, u_1, u_2)$ in $\mathcal{H}_R[\widehat{\tau}, \widetilde{\boldsymbol{\sigma}}]$.
    \item Precompute the $7$ slice-invariant S-boxes in Step~$1$ of Table~\ref{tab:blue-10r256dm}.
    \item For each $\mathbf{b} \in \F_{2^8}^{12}$, run Steps~$2$--$6$ of Tables~\ref{tab:blue-10r256dm}--\ref{tab:blue-10r256dm-cont} to compute $(X_3, Y_4, Y_5)$, $\widehat{\tau}$, and $\widehat{\boldsymbol{\sigma}}$.
    \item For each $(u_0, u_1, u_2) \in \mathcal{H}_R[\widehat{\tau}, \widehat{\boldsymbol{\sigma}}]$:
    \begin{enumerate}\setlength{\itemsep}{0.5pt}\setlength{\parskip}{0pt}
      \item Check~\eqref{eq:mr-ea4-10r256dm} using the $33$-S-box secondary filter. Discard on mismatch.
      \item Reconstruct $(P, K)$ from $(X_3, Y_4, Y_5, u_0, u_1, u_2)$ and return $(P, K)$ if $E_K(P) \xor P = H$.
    \end{enumerate}
  \end{enumerate}
\end{enumerate}
\end{footnotesize}
\vspace{1pt}
\hrule
\end{figure}

\paragraph{Degree-of-Freedom Balance.}
The initial structure provides $38 + 3 = 41$ free bytes, minus $2$ zero-Blue conditions and $16$ target bytes, leaving $23$ excess bytes ($2^{184}$ expected pseudo-preimages for a fixed $H$).
One outer slice fixes $24$ bytes and examines $2^{96}$ Blue states paired with $2^{24}$ Red tuples, yielding $2^{120}$ candidate $(P, K)$ pairs and $2^{-8}$ expected pseudo-preimages.
Under standard MITM independence across~\eqref{eq:mr-match-10r256dm} and~\eqref{eq:mr-ea4-10r256dm}, each slice produces $2^{96 + 88 - 88} = 2^{96}$ raw collisions and $2^{88}$ secondary-filter survivors.
Repeating over $2^8$ distinct outer slices yields one expected pseudo-preimage ($1 - e^{-1} \approx 63.2\%$ success), using $2^{104}$ Blue states, $2^{96}$ Red evaluations, $2^{104}$ raw collisions, and $2^{96}$ full checks.
Because $f_{\mathrm{free}}$ varies over $2^{192}$ choices, the outer loop covers the full $2^{256}$ key space and $2^{128}$ digest image on $F_0 = 0$.

\paragraph{Time and Memory Complexity.}
Table~\ref{tab:mr-cost-10r256dm} accounts for every phase under the unified cost model of Sect.~\ref{sec:notation} with $N_S = 196$.
Across all $2^8$ slices, the Red phase performs $2^{96}$ writes ($0.0039 \cdot 2^{104}$ enc.) and the Blue phase performs $2^{104}$ probes ($1.0000 \cdot 2^{104}$ enc.) into $\mathcal{H}_R$, with zero slice-local tables.
Summing all phases yields $T_1 = 1.7075 \cdot 2^{104} \approx 2^{104.8}$ encryptions ($2^{104.772}$), saving $23.2$ bits over generic search.
Applying the standard two-block fixed-IV conversion~\cite{MVO96,EC:BaoDGLSWW21} from Sect.~\ref{sec:notation} yields a \DM{} preimage attack in time
\[
  T_2 \;=\; 2^{1 + (128 + \log_2 T_1)/2} \;=\; 2^{117.386} \;\approx\; 2^{117.4}.
\]
Peak memory is the single table $\mathcal{H}_R$ of $M = 2^{88}$ entries storing $(u_0, u_1, u_2)$ (three bytes per entry), equivalent to $(3/16)\cdot 2^{88} \approx 2^{85.6}$ $128$-bit state blocks.

\begin{table}[t]
\centering
\caption{Complexity accounting for $10$-round \AESc{}-\DM{}/\MMO{} ($N_S = 196$, $2^8$ outer slices).}
\label{tab:mr-cost-10r256dm}
\footnotesize
\setlength{\tabcolsep}{3.0pt}
\renewcommand{\arraystretch}{1.12}
\begin{tabular}{@{}lcccc@{}}
\toprule
Phase & S-Boxes & Unit Cost & Count & Cost / $2^{104}$ \\
\midrule
Full $10$-round \AESc{} enc.         & $196$ & $1.0000$ & \multicolumn{2}{c}{Reference unit} \\
\midrule
Blue slice precomp.\ (Step~1)        & $7$   & $0.0357$ & $2^8$     & $2^{3.19}$$^\ast$ \\
Blue enumeration (Steps~2--6)        & $105$ & $0.5357$ & $2^{104}$ & $0.5357$ \\
Red slice constants                  & $3$   & $0.0153$ & $2^8$     & $2^{1.97}$$^\ast$ \\
Red matching evaluation ($U$)        & $34$  & $0.1735$ & $2^{96}$  & $0.0007$ \\
Large-table writes ($\mathcal{H}_R$) & ---   & $1.0000$ & $2^{96}$  & $0.0039$ \\
Large-table probes ($\mathcal{H}_R$) & ---   & $1.0000$ & $2^{104}$ & $1.0000$ \\
Secondary filter~\eqref{eq:mr-ea4-10r256dm} & $33$ & $0.1684$ & $2^{104}$ & $0.1684$ \\
Full $10$-round verification         & $196$ & $1.0000$ & $2^{96}$  & $0.0039$ \\
\midrule
\textbf{Total ($2^{128}$ pairs)}     & ---   & ---      & ---       & $\mathbf{1.7126}$ \\
\bottomrule
\multicolumn{5}{@{}p{0.97\textwidth}@{}}{\scriptsize $^\ast$Absolute encryptions (each below $0.0001 \cdot 2^{104}$, exact sum $1.712572 \cdot 2^{104}$). Total pseudo-preimage time: $T_1 = 1.7126 \cdot 2^{104} \approx 2^{104.8}$ ($2^{104.776}$). Two-block fixed-IV \DM{} time: $T_2 \approx 2^{117.4}$ ($2^{117.388}$). Peak memory: $M = 2^{88}$ entries (three bytes per entry, $2^{85.585}$ state blocks).}
\end{tabular}
\end{table}

\clearpage
\section{Preimage Attack on 10-Round \AESb{}}
\label{sec:mr-10r192dm}

This section presents a MITM preimage attack on $10$-round \AESb{}-\DM{}/\MMO{} with a two-byte Red neutral vector, two zero-Blue conditions, and simultaneous two-byte feed-forward matching.

\subsection{MITM Characteristic}
\label{sec:mr-10r192dm-trail}

\begin{figure}[p]
\centering
\resizebox{\textwidth}{!}{\includegraphics{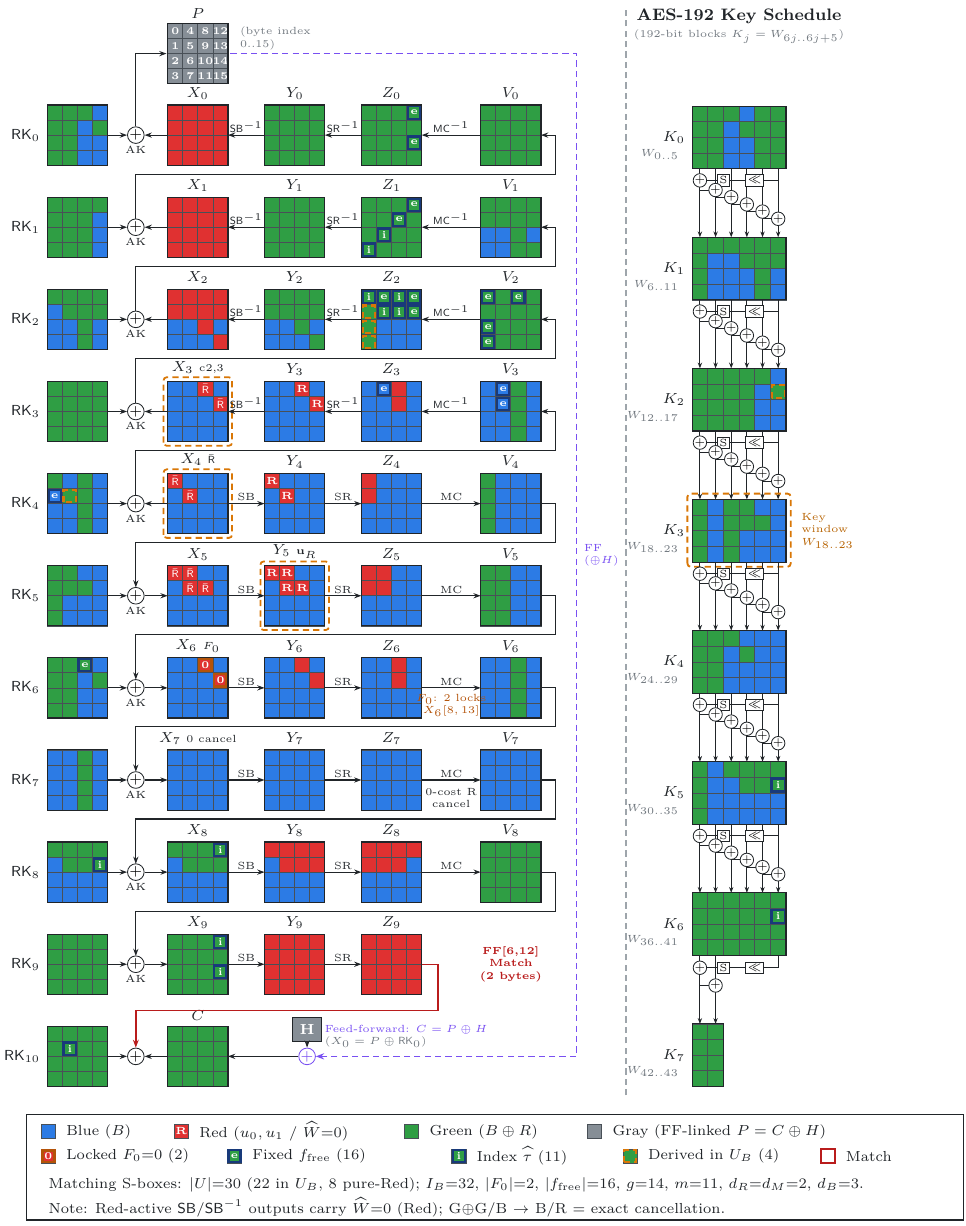}}
\caption{MITM characteristic for $10$-round \AESb{}-\DM{} with the two zero-Blue conditions $F_0$ and direct feed-forward matching on bytes $6$ and $12$.}
\label{fig:mr-trail-10r192dm}
\end{figure}

The initial structure places a $40$-byte starting state across Rounds~$3$--$5$ (Fig.~\ref{fig:mr-trail-10r192dm}).
It comprises the two shifted-column diagonals $X_3[1,2,6,7,8,11,12,13]$ feeding columns~$2$ and~$3$ of $V_3$, the full state $X_4$, and the full state $Y_5$.
The six consecutive round-key columns $\RK_4^{(2,3)}$ and $\RK_5^{(0..3)}$ link these layers via $\RK_4^{(2,3)} = V_3^{(2,3)} \xor X_4^{(2,3)}$ and $\RK_5 = V_4 \xor X_5$, determining $\RK_0..\RK_{10}$ bidirectionally.

Under the additive split~\eqref{eq:hat-split}, two independent Red variables $\mathbf{u}_R = (u_0, u_1) \in \F_{2^8}^2$ occupy eight starting coordinates via
\begin{equation}
  \begin{aligned}
    X_3[8] &= X_4[0] = S^{-1}(u_0), & Y_5[0] &= Y_5[4] = u_0,\\
    X_3[13] &= X_4[5] = S^{-1}(u_1), & Y_5[5] &= Y_5[9] = u_1,
  \end{aligned}
  \label{eq:mr-red-10r192dm}
\end{equation}
while the remaining $32$ starting bytes form the Blue starting vector $\mathbf{x} \in \F_{2^8}^{32}$ ($I_B = 32$).
Applying $\SB$ and $\ISB$ within Rounds~$3$--$5$ gives $Y_3[8] = Y_4[0] = u_0$, $Y_3[13] = Y_4[5] = u_1$, $X_5[0] = X_5[4] = S^{-1}(u_0)$, and $X_5[5] = X_5[9] = S^{-1}(u_1)$ with zero Blue mixing.
Write $\widetilde{x}_0 := S^{-1}(u_0)$, $\widetilde{x}_1 := S^{-1}(u_1)$, and $\mathbf{m} := \MC(u_0, u_1, 0, 0)^T \in \F_{2^8}^4$.
The \AESb{} key schedule then yields multi-round cancellation through Round~$7$:
\begin{itemize}
  \item At the initial window, $\widetilde{\RK}_4^{(2)} = \mathbf{m}$, $\widetilde{\RK}_4^{(3)} = 0$, $\widetilde{\RK}_5^{(0)} = \mathbf{m} \xor (\widetilde{x}_0, 0, 0, 0)^T$, $\widetilde{\RK}_5^{(1)} = (\widetilde{x}_0, \widetilde{x}_1, 0, 0)^T$, $\widetilde{\RK}_5^{(2)} = (0, \widetilde{x}_1, 0, 0)^T$, and $\widetilde{\RK}_5^{(3)} = 0$.
  \item Because $\RK_5^{(3)}$ is pure Blue, forward expansion gives $\widetilde{\RK}_6^{(0)} = \widetilde{\RK}_6^{(1)} = \mathbf{m}$. The $\mathbf{m}$ terms cancel in $\widetilde{\RK}_6^{(2)} = (\widetilde{x}_0, 0, 0, 0)^T$, $\widetilde{x}_0$ cancels in $\widetilde{\RK}_6^{(3)} = (0, \widetilde{x}_1, 0, 0)^T$, and $\widetilde{x}_1$ cancels in $\widetilde{\RK}_7^{(0)} = \widetilde{\RK}_7^{(1)} = 0$.
  \item In Round~$5$, $Z_5[0,1] = Z_5[4,5] = (u_0, u_1)$ produces $\widetilde{V}_5^{(0)} = \widetilde{V}_5^{(1)} = \mathbf{m}$, canceling $\widetilde{\RK}_6^{(0)}$ and $\widetilde{\RK}_6^{(1)}$ across all eight bytes of $X_6^{(0,1)}$.
  \item Setting the two zero-Blue conditions
  \begin{equation}
    F_0 \;=\; \bigl\{\lk{\widehat{X}_6[8]} = 0,\; \lk{\widehat{X}_6[13]} = 0\bigr\}
    \label{eq:mr-f0-10r192dm}
  \end{equation}
  forces $X_6[8] = \widetilde{x}_0$ and $X_6[13] = \widetilde{x}_1$. Applying $\SB$ yields $Y_6[8] = Z_6[8] = u_0$ and $Y_6[13] = Z_6[9] = u_1$, so $\widetilde{V}_6^{(2)} = \mathbf{m}$. Because $\RK_7^{(1)}$ is pure Blue, $\widetilde{\RK}_7^{(2)} = \widetilde{\RK}_6^{(0)} = \mathbf{m}$ cancels all Red dependence in $X_7^{(2)} = V_6^{(2)} \xor \RK_7^{(2)}$.
  \item Since $\RK_7^{(3)}$ is also pure Blue, the entire state $X_7, Y_7, Z_7, V_7$ carries zero Red dependence. Red enters Round~$8$ only through $\RK_8$ ($\widetilde{\RK}_8^{(0)} = (\widetilde{x}_0,0,0,0)^T$, $\widetilde{\RK}_8^{(1)} = \widetilde{\RK}_8^{(2)} = \widetilde{\RK}_8^{(3)} = (\widetilde{x}_0,\widetilde{x}_1,0,0)^T$), keeping nine bytes of $X_8$ pure Blue.
\end{itemize}
In total, $100$ of the $188$ S-boxes are pure Blue, $10$ are pure Red ($8$ boundary bytes from~\eqref{eq:mr-red-10r192dm} plus the $2$ bytes in $F_0$), and $78$ are mixed.
Neither $X_6[8]$ nor $X_6[13]$ propagates any Red term past $V_6$, so both lie outside all feed-forward matching equations.

The two-byte matching relation ($d_M = 2$) tests bytes $6$ and $12$ of the \DM{} feed-forward equation~\eqref{eq:ff-dm}:
\begin{equation}
  \bigl(\widehat{Z}_9[j] \xor \widehat{\RK}_{\mathrm{FF}}[j] \xor \widehat{X}_0[j]\bigr) \;\xor\; H[j]
  \;=\;
  \widetilde{Z}_9[j] \xor \widetilde{\RK}_{\mathrm{FF}}[j] \xor \widetilde{X}_0[j]
  \qquad (j \in \{6, 12\}),
  \label{eq:mr-match-10r192dm}
\end{equation}
where $\RK_{\mathrm{FF}} = \RK_0 \xor \RK_{10}$.
Here $\RK_{\mathrm{FF}}[6]$ cancels its Red part identically while $\RK_{\mathrm{FF}}[12]$ carries a nonzero Red term from $\RK_{10}[12]$.
The vector $\widehat{\boldsymbol{\sigma}} = (\widehat{\sigma}_0, \widehat{\sigma}_1) \in \F_{2^8}^2$ holds the left-hand side of~\eqref{eq:mr-match-10r192dm}, and $\widetilde{\boldsymbol{\sigma}} = (\widetilde{\sigma}_0, \widetilde{\sigma}_1) \in \F_{2^8}^2$ holds the right-hand side.
Notice that $\widetilde{X}_0[6]$ and $\widetilde{X}_0[12]$ each depend on one Round-$0$ S-box ($Z_0[14]$ and $Z_0[12]$), while $\widetilde{Z}_9[6] = \widetilde{Y}_9[14]$ and $\widetilde{Z}_9[12] = \widetilde{Y}_9[12]$ depend on $X_9[14]$ and $X_9[12]$.
Across all rounds, the matching-relevant set $U$ for~\eqref{eq:mr-match-10r192dm} contains $|U| = 30$ S-boxes.
Eight are pure-Red boundary S-boxes from~\eqref{eq:mr-red-10r192dm}, computed from just two inversions $S^{-1}(u_0)$ and $S^{-1}(u_1)$.
The remaining $|U_B| = 22$ are mixed S-boxes ($1$ each in $\RK_4, \RK_8, \RK_{10}, X_8$, plus $2$ in $X_9$, $10$ in $Z_2$, $4$ in $Z_1$, and $2$ in $Z_0$).

\subsection{Guess-and-Determine Enumeration}
\label{sec:mr-10r192dm-solver}

Setting $f = F_0 \cup f_{\mathrm{free}}$ leaves $g = I_B - |f| = 32 - 18 = 14$ free Blue bytes to guess.
We choose $16$ outer fixed bytes
\[
  \begin{aligned}
    f_{\mathrm{free}} = \bigl(
      &\gy{\widehat{Y}_2[12]},\, \gy{V_3[5]},\, \gy{\widehat{Z}_1[9]},\, \gy{\widehat{V}_2[3]},\,
       \gy{\widehat{V}_2[0]},\, \gy{\widehat{Y}_1[12]},\, \gy{\widehat{Y}_0[6]},\, \gy{\widehat{V}_2[2]},\\
      &\gy{\widehat{Y}_2[4]},\, \gy{\widehat{Y}_2[1]},\, \gy{\widehat{Y}_0[12]},\, \gy{V_3[4]},\,
       \gy{Y_3[4]},\, \gy{\widehat{V}_2[8]},\, \gy{\widehat{\RK}_6[8]},\, \gy{\RK_4[1]}
    \bigr),
  \end{aligned}
\]
$14$ guessed Blue bytes
\[
  \begin{aligned}
    \mathbf{b} = \bigl(
      &\gr{V_4[15]},\, \gr{Y_4[8]},\, \gr{\widehat{\RK}_6[3]},\, \gr{\widehat{\RK}_4[9]},\,
       \gr{\RK_7[4]},\, \gr{S(\RK_2[15])},\, \gr{X_4[1]},\\
      &\gr{\RK_4[6]},\, \gr{Y_5[12]},\, \gr{Y_4[11]},\, \gr{X_3[10]},\, \gr{Y_3[3]},\,
       \gr{X_3[7]},\, \gr{V_5[9]}
    \bigr)
  \end{aligned}
\]
indexed as $b_0, \dots, b_{13}$ with $b_{13} = V_5[9]$ innermost, and $m = 11$ bucket-index bytes
\[
  \begin{aligned}
    \widehat{\tau} = \bigl(
      &\rd{\widehat{Y}_2[0]},\, \rd{\widehat{\RK}_8[13]},\, \rd{\widehat{\RK}_{10}[5]},\,
       \rd{\widehat{X}_8[12]},\, \rd{\widehat{X}_9[12]},\, \rd{\widehat{X}_9[14]},\\
      &\rd{\widehat{Y}_2[8]},\, \rd{\widehat{Z}_2[5]},\, \rd{\widehat{Z}_2[9]},\,
       \rd{\widehat{Z}_1[6]},\, \rd{\widehat{Z}_1[3]}
    \bigr).
  \end{aligned}
\]
This leaves $d_B = g - m = 3$ extra Blue bytes beyond $\widehat{\tau}$, matching the dimension count $d_M = 2 \ge d_R = 2$.

\begin{figure}[p]
\centering
\resizebox{\textwidth}{!}{\includegraphics{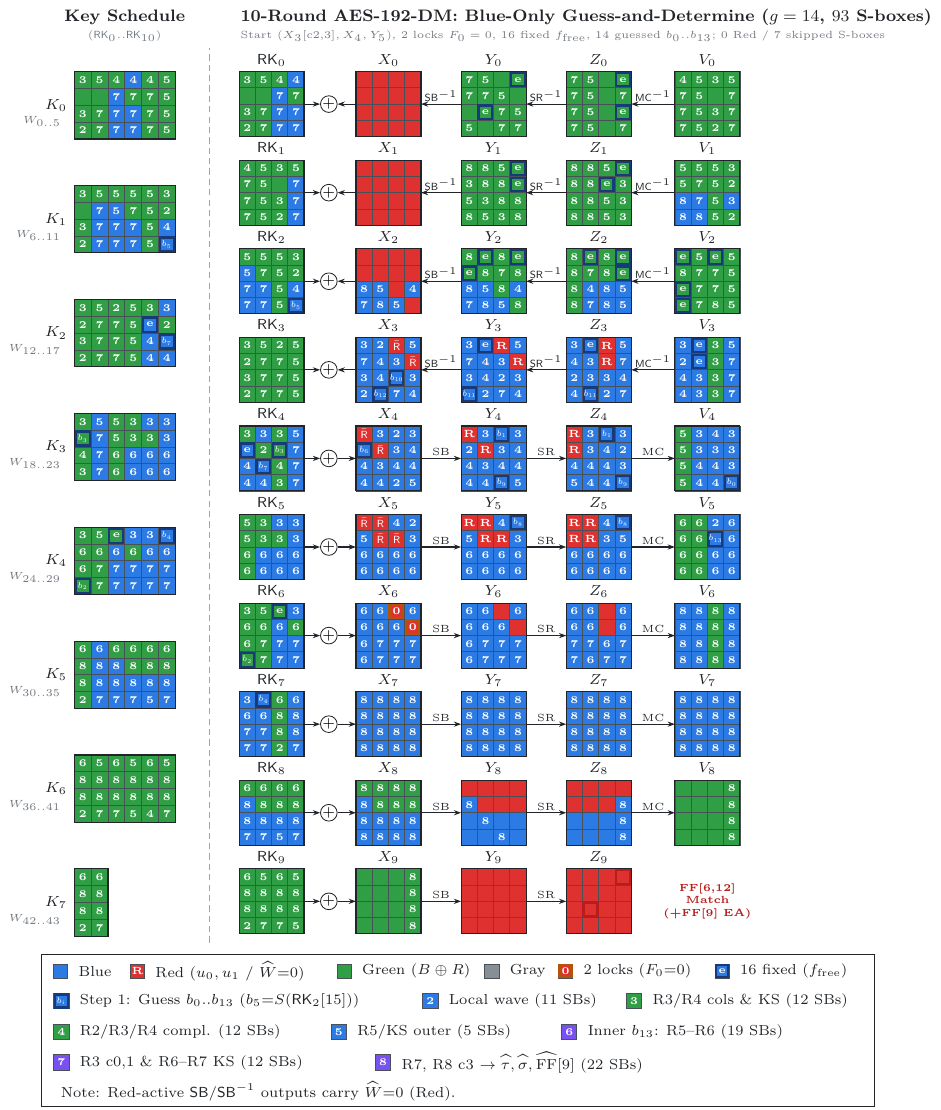}}
\caption{Blue-only guess-and-determine enumeration (Steps~1--8) for $10$-round \AESb{}-\DM{}/\MMO{} (Table~\ref{tab:mr-blue-10r192dm}).}
\label{fig:mr-solver-10r192dm}
\end{figure}

\paragraph{Blue-Only Enumeration.}
Table~\ref{tab:mr-blue-10r192dm} and Fig.~\ref{fig:mr-solver-10r192dm} trace the Blue-only deduction from $(F_0, f_{\mathrm{free}}, \mathbf{b})$ to $(\widehat{\tau}, \widehat{\boldsymbol{\sigma}}, \widehat{\mathrm{FF}}[9])$, where $\widehat{\mathrm{FF}}[9] := \widehat{Z}_9[9] \xor \widehat{\RK}_{\mathrm{FF}}[9] \xor \widehat{X}_0[9]$ supports the secondary filter.
The deduction evaluates zero Red-active S-boxes and skips seven unneeded pure-Blue S-boxes ($\RK_2[14]$ and $X_8[2,3,7,10,14,15]$), totaling $93$ pure-Blue S-boxes.
Holding $b_0, \dots, b_{12}$ in the outer loop executes Steps~2--5 ($40$ S-boxes, $2^{104}$ times), while $b_{13} = V_5[9]$ drives Steps~6--8 ($53$ S-boxes, $2^{112}$ times).
All linear completions use closed-form column and key-schedule equations without online matrix inversion.
No extra Blue S-box is needed beyond these $93$ evaluations to compute $\widehat{\mathrm{FF}}[9]$ or any Blue input entering the secondary filter on byte~$9$.

\begin{table}[t]
\centering
\caption{Blue-only guess-and-determine schedule for $10$-round \AESb{}-\DM{}/\MMO{} ($93$ S-boxes, $7$ skipped).}
\label{tab:mr-blue-10r192dm}
\footnotesize
\setlength{\tabcolsep}{3.0pt}
\renewcommand{\arraystretch}{1.10}
\begin{tabular}{|>{\raggedleft\arraybackslash}p{1.6em}|>{\raggedright\arraybackslash}p{\dimexpr\textwidth-1.6em-4\tabcolsep-1.2pt\relax}|}
\hline
1. & \textbf{Initialization ($0$ S-boxes):} Fix $\lk{\widehat{X}_6[8,13]} = 0$, $16$ bytes of $\gy{f_{\mathrm{free}}}$, and guess $\gr{b_0..b_{13}}$ (with $b_5 = S(\RK_2[15])$, $b_{13} = V_5[9]$). \\ \hline
2. & \textbf{Outer loop ($2^{104}\times$; Steps~2--5: $40$ S-boxes) --- Local peers ($11$ S-boxes):} $Y_3[7], Y_3[10], X_3[3], X_3[4], X_4[8], X_4[11], X_5[12], Y_4[1]$, $\RK_2[15]$ from $b_5$, and key-schedule S-boxes $S(\RK_4[6])$ and $S(\RK_7[4])$; local XORs in $\RK_4..\RK_6^{(0)}$. \\ \hline
3. & \textbf{Round-$3$ and Round-$4$ completions ($12$ S-boxes):} Column completions plus key-schedule XORs yielding $X_3[0,2,9,14], X_4[12], Y_4[4,6,9], Y_5[13]$, $S(\RK_5[12])$, and $S(\RK_4[4]), S(\RK_5[13])$. \\ \hline
4. & \textbf{Remaining outer bytes ($12$ S-boxes):} Complete $X_3[5,15], X_4[3,13,14], Y_4[2,7,10]$, $Y_5[8], Y_3[6], X_2[14]$, and $S(\RK_4[7])$; propagate backward into $\RK_0..\RK_3$ and forward into $\RK_6..\RK_{10}$. \\ \hline
5. & \textbf{Outer completion ($5$ S-boxes):} Derive $X_3[12], Y_4[15], Y_5[1], X_2[6], X_2[11]$ via Round-$2$--$5$ columns and key-schedule relations (skipping $\RK_2[14]$). \\ \hline
6. & \textbf{Inner loop ($2^{112}\times$; Steps~6--8: $53$ S-boxes) --- Reveal $\gr{b_{13} = V_5[9]}$ ($19$ S-boxes):} Round-$5$ Column~$2$ yields $Y_5[2,7], V_5[10,11]$; propagate $X_5[2,3,6,7,10,11,14,15]$, $V_5[0..7,12..15]$, $X_6[0..5,9,12]$, and $S(\RK_5[14,15]), S(\RK_7[5])$. \\ \hline
7. & \textbf{Round-$3$ Column~$3$ and key schedule ($12$ S-boxes):} Yield $Y_3[1,11], V_3[14,15]$; key-schedule chain yields $X_6[6,7,10,11,14,15]$, $S(\RK_7[6,7]), S(\RK_8[15])$, and $X_2[3]$. \\
\hline
\end{tabular}
\end{table}

\paragraph{Red-Phase Derivation.}
Given $(f_{\mathrm{free}}, \widehat{\tau})$, all $22$ constrained Blue inputs $\widehat{a}$ of $U_B$ follow with zero S-boxes (Table~\ref{tab:mr-red-10r192dm}).
Eighteen are copied directly from $f_{\mathrm{free}}$ or $\widehat{\tau}$ via $\SR$ identities, $\widehat{\RK}_4[5] = V_3[5]$ since $\widehat{X}_4[5] = 0$, and $\widehat{Z}_2[1..3]$ follow from one Round-$2$ Column-$0$ $\MC$ completion on $(\widehat{V}_2[0], \widehat{V}_2[2], \widehat{V}_2[3], \widehat{Z}_2[0] = \widehat{Y}_2[0])$.
Partitioning the $22$ S-boxes of $U_B$ by dependence on $(u_0, u_1)$ isolates $4$ S-boxes depending only on $u_0$, $8$ depending only on $u_1$, and $10$ depending on both variables.
Together with $S^{-1}(u_0)$ and $S^{-1}(u_1)$, Part~B of Table~\ref{tab:mr-red-10r192dm} precomputes two small $2^8$-entry slice-local arrays ($5$-byte $u_0$-only and $9$-byte $u_1$-only entries) per $\widehat{\tau}$ bucket ($2^{96}$ total calls).
This leaves only $10$ S-boxes and two small-table reads inside the joint $(u_0, u_1)$ loop (Part~C, $R_2$, $2^{104}$ calls).

\begin{table}[t]
\centering
\caption{Red-phase derivation for $10$-round \AESb{}-\DM{}/\MMO{} from $(f_{\mathrm{free}}, \widehat{\tau})$ to $\widetilde{\boldsymbol{\sigma}}$.}
\label{tab:mr-red-10r192dm}
\footnotesize
\setlength{\tabcolsep}{3.5pt}
\renewcommand{\arraystretch}{1.13}
\begin{tabular}{|>{\raggedright\arraybackslash}p{2.0cm}|>{\raggedright\arraybackslash}p{\dimexpr\textwidth-2.0cm-4\tabcolsep-1.2pt\relax}|}
\hline
\multicolumn{2}{|>{\raggedright\arraybackslash}p{\dimexpr\textwidth-2\tabcolsep-0.8pt\relax}|}{\textbf{Part A --- Red Input Recovery $R_1$ ($0$ S-boxes, $2^{88}$ buckets):}} \\ \hline
Inputs ($\widehat{a}$) & Direct copies ($18$): $\widehat{\RK}_8[13], \widehat{\RK}_{10}[5], \widehat{X}_8[12], \widehat{X}_9[12,14], \widehat{Z}_1[3,6,9], \widehat{Z}_2[5,9]$, $\widehat{Z}_2[0,4,8,12,13] = \widehat{Y}_2[0,4,8,12,1]$, $\widehat{Z}_1[12] = \widehat{Y}_1[12]$, $\widehat{Z}_0[12,14] = \widehat{Y}_0[12,6]$. Key link ($1$): $\widehat{\RK}_4[5] = V_3[5]$. Round-$2$ Column-$0$ $\IMC$ ($3$): solve $\widehat{V}_2[1]$ from $\widehat{Z}_2[0]$ and $\widehat{V}_2[0,2,3]$, then output $\widehat{Z}_2[1,2,3]$. \\ \hline
\multicolumn{2}{|>{\raggedright\arraybackslash}p{\dimexpr\textwidth-2\tabcolsep-0.8pt\relax}|}{\textbf{Part B --- Single-Variable $2^8$-Entry Arrays ($14$ S-boxes, $2^{96}$ calls):}} \\ \hline
$u_0$-only ($5$) & $S^{-1}(u_0)$, $\widehat{X}_8[12]\!\to\!\widetilde{Y}_8[12]$, and $\widehat{Z}_2[4,8,12]\!\to\!\widetilde{X}_2[4,8,12]$. \\
$u_1$-only ($9$) & $S^{-1}(u_1)$, $\widehat{\RK}_4[5]\!\to\!\widetilde{\RK}_4[8]$, $\widehat{\RK}_8[13]\!\to\!\widetilde{\RK}_9[0]$, and $\widehat{Z}_2[1,2,3,5,9,13]\!\to\!\widetilde{X}_2[5,10,15,9,13,1]$. \\ \hline
\multicolumn{2}{|>{\raggedright\arraybackslash}p{\dimexpr\textwidth-2\tabcolsep-0.8pt\relax}|}{\textbf{Part C --- Joint Evaluation $R_2$ ($10$ S-boxes, $2^{104}$ calls):}} \\
\hline
\end{tabular}
\end{table}

\subsection{Attack Procedure and Complexity}
\label{sec:mr-10r192dm-comp}

Algorithm~\ref{alg:mr-10r192dm} combines the Red and Blue phases for a single outer slice ($N_{\mathrm{outer}} = 1$).
The Red phase builds $\mathcal{H}_R$ with $2^{88} \cdot 2^{16} = 2^{104}$ entries indexed by $(\widehat{\tau}, \widetilde{\boldsymbol{\sigma}}) \in \F_{2^8}^{13}$, storing $(u_0, u_1) \in \F_{2^8}^2$ per entry.
The Blue phase enumerates all $2^{112}$ values of $\mathbf{b}$ with $b_{13} = V_5[9]$ innermost and probes $\mathcal{H}_R[\widehat{\tau}, \widehat{\boldsymbol{\sigma}}]$, yielding one expected candidate $(u_0, u_1)$ per Blue iteration.

Rather than verifying all $2^{112}$ candidate pairs with full $10$-round encryption, we check feed-forward byte~$9$ ($\mathrm{FF}[9]$) first.
All Blue inputs entering $\mathrm{FF}[9]$ and its Red-active terms are already produced by the $93$-S-box Blue phase with zero extra Blue S-boxes.
Evaluating $\widetilde{\mathrm{FF}}[9] = \widetilde{Z}_9[9] \xor \widetilde{\RK}_{\mathrm{FF}}[9] \xor \widetilde{X}_0[9]$ requires $19$ mixed S-boxes ($\RK_4[5]$, $\RK_{10}[6]$, $X_8[12]$, $X_9[13]$, $Z_2[0..5,8,9,12,13]$, $Z_1[1,4,11,14]$, and $Z_0[5]$) plus $S^{-1}(u_0)$ and $S^{-1}(u_1)$, totaling $21$ S-boxes per candidate.
Checking $\widehat{\mathrm{FF}}[9] \xor \widetilde{\mathrm{FF}}[9] = H[9]$ imposes an independent $8$-bit condition, discarding a $255/256$ fraction of false pairs and leaving $2^{104}$ candidates for full $10$-round verification.

\begin{figure}[t]
\hrule
\vspace{3pt}
\algtitle{alg:mr-10r192dm}{Pseudo-Preimage Attack on 10-Round \AESb{}-\DM{}/\MMO{}}
\vspace{2pt}
\hrule
\vspace{3pt}
\begin{footnotesize}
\noindent\textbf{Input:} Target digest $H \in \F_{2^8}^{16}$ and a fixed $f_{\mathrm{free}} \in \F_{2^8}^{16}$. \quad \textbf{Output:} Pair $(P, K)$ with $E_K(P) \xor P = H$.
\begin{enumerate}\setlength{\itemsep}{1.5pt}\setlength{\topsep}{2pt}
  \item Fix $F_0 = \{\widehat{X}_6[8] = 0, \widehat{X}_6[13] = 0\}$ and initialize an empty table $\mathcal{H}_R$.
  \item \textbf{for} each $\widehat{\tau} \in \F_{2^8}^{11}$ \textbf{do}
  \item \quad Derive the $22$ base inputs $\widehat{a}$ for $U_B$ via Table~\ref{tab:mr-red-10r192dm} Part~A ($R_1$, $0$ S-boxes).
  \item \quad Precompute the $u_0$-only ($5$ S-boxes) and $u_1$-only ($9$ S-boxes) small $2^8$-entry arrays via Part~B.
  \item \quad \textbf{for} each $(u_0, u_1) \in \F_{2^8}^2$ \textbf{do}
  \item \qquad Compute $\widetilde{\boldsymbol{\sigma}} \in \F_{2^8}^2$ via Part~C ($R_2$, $10$ S-boxes) and store $(u_0, u_1)$ in $\mathcal{H}_R[\widehat{\tau}, \widetilde{\boldsymbol{\sigma}}]$.
  \item \textbf{for} each $(b_0, \dots, b_{12}) \in \F_{2^8}^{13}$ \textbf{do}
  \item \quad Execute Steps~2--5 of Table~\ref{tab:mr-blue-10r192dm} ($40$ S-boxes).
  \item \quad \textbf{for} each $b_{13} = V_5[9] \in \F_{2^8}$ \textbf{do}
  \item \qquad Execute Steps~6--8 ($53$ S-boxes) to obtain $\widehat{\tau} \in \F_{2^8}^{11}$, $\widehat{\boldsymbol{\sigma}} \in \F_{2^8}^2$, and $\widehat{\mathrm{FF}}[9]$.
  \item \qquad \textbf{for} each $(u_0, u_1) \in \mathcal{H}_R[\widehat{\tau}, \widehat{\boldsymbol{\sigma}}]$ \textbf{do}
  \item \qquad\quad Compute $\widetilde{\mathrm{FF}}[9]$ ($21$ S-boxes) and skip unless $\widehat{\mathrm{FF}}[9] \xor \widetilde{\mathrm{FF}}[9] = H[9]$.
  \item \qquad\quad Reconstruct $(P, K)$ and return $(P, K)$ if $E_K(P) \xor P = H$.
\end{enumerate}
\end{footnotesize}
\vspace{1pt}
\hrule
\end{figure}

\paragraph{Degree-of-Freedom Balance and Coverage.}
One outer slice enumerates $2^{112}$ Blue states and $2^{104}$ Red entries filtered by $m = 11$ bucket bytes and $d_M = 2$ matching bytes ($104$ bits), yielding $2^{112}$ candidate pairs.
Under standard MITM independence, each pair satisfies the remaining $14$ feed-forward bytes ($112$ bits) of~\eqref{eq:ff-dm} with probability $2^{-112}$, so $N_{\mathrm{outer}} = 1$ slice succeeds with probability $1 - e^{-1} \approx 63.2\%$.
Note that $f_{\mathrm{free}}$ fixes no pure-Blue byte of the master key $K = \RK_0 \Vert \RK_1^{(0,1)}$.
Even within one slice, the $14$ free Blue bytes and $2$ Red bytes preserve full coverage over all $128$ bits of $H$, all $128$ bits of $P$, and all $192$ bits of $K$.

\paragraph{Time and Memory Complexity.}
Table~\ref{tab:mr-cost-10r192dm} sums every phase under the unified cost model of Sect.~\ref{sec:notation} with $N_S = 188$.
The Red phase executes $2^{104}$ writes ($0.0039 \cdot 2^{112}$ enc.) and the Blue phase executes $2^{112}$ probes ($1.0000 \cdot 2^{112}$ enc.) into $\mathcal{H}_R$.
The two $2^8$-entry Part~B arrays ($5$-byte and $9$-byte records) incur $2 \cdot 2^{96}$ small-table writes and $2 \cdot 2^{104}$ small-table reads at $1/188$ encryption per access, contributing below $0.0001 \cdot 2^{112}$.
The dominant cipher terms are the Blue inner loop over $b_{13} = V_5[9]$ ($0.2819 \cdot 2^{112}$) and the secondary filter on $\mathrm{FF}[9]$ ($0.1117 \cdot 2^{112}$), while full verification contributes $0.0039 \cdot 2^{112}$.
Summing all phases yields $T_1 = 1.4025 \cdot 2^{112} \approx 2^{112.5}$ encryptions ($2^{112.488}$).
Peak memory is $M = 2^{104}$ stored entries in $\mathcal{H}_R$, corresponding to $2^{101}$ state blocks at two bytes $(u_0, u_1)$ per entry.

\begin{table}[t]
\centering
\caption{Complexity accounting for $10$-round \AESb{}-\DM{}/\MMO{} ($N_S = 188$, $N_{\mathrm{outer}} = 1$, $|F_0| = 2$).}
\label{tab:mr-cost-10r192dm}
\footnotesize
\setlength{\tabcolsep}{3.0pt}
\renewcommand{\arraystretch}{1.12}
\begin{tabular}{@{}lcccc@{}}
\toprule
Phase & S-Boxes & Unit Cost & Count & Cost / $2^{112}$ \\
\midrule
Full $10$-round \AESb{} enc.            & $188$ & $1.0000$ & \multicolumn{2}{c}{Reference unit} \\
\midrule
Red base setup (Part~A, $R_1$)          & $0$   & $0.0000$ & $2^{88}$  & $0.0000$ \\
Red single-var.\ arrays (Part~B)        & $14$  & $0.0745$ & $2^{96}$  & $2^{92.25}$$^\ast$ \\
Small-table writes (Part~B, $2^8$)      & ---   & $0.0053$ & $2 \cdot 2^{96}$  & $2^{89.45}$$^\ast$ \\
Small-table reads (Part~C, $2^8$)       & ---   & $0.0053$ & $2 \cdot 2^{104}$ & $2^{97.45}$$^\ast$ \\
Red joint eval.\ (Part~C, $R_2$)        & $10$  & $0.0532$ & $2^{104}$ & $0.0002$ \\
Large-table writes ($\mathcal{H}_R$)    & ---   & $1.0000$ & $2^{104}$ & $0.0039$ \\
Blue outer steps (Steps~2--5)           & $40$  & $0.2128$ & $2^{104}$ & $0.0008$ \\
Blue inner loop $b_{13}$ (Steps~6--8)   & $53$  & $0.2819$ & $2^{112}$ & $0.2819$ \\
Large-table probes ($\mathcal{H}_R$)    & ---   & $1.0000$ & $2^{112}$ & $1.0000$ \\
Secondary filter on $\mathrm{FF}[9]$    & $21$  & $0.1117$ & $2^{112}$ & $0.1117$ \\
Full $10$-round verification            & $188$ & $1.0000$ & $2^{104}$ & $0.0039$ \\
\midrule
\textbf{Total ($2^{128}$ pairs)}        & ---   & ---      & ---       & $\mathbf{1.4025}$ \\
\bottomrule
\multicolumn{5}{@{}p{0.97\textwidth}@{}}{\scriptsize $^\ast$Absolute encryptions (each below $0.0001 \cdot 2^{112}$, exact sum $1.402511 \cdot 2^{112}$). Part~B stores two $2^8$-entry slice-local arrays ($5$-byte $u_0$-only and $9$-byte $u_1$-only records), charged at $1/188$ encryption per access. Total pseudo-preimage time: $T_1 = 1.4025 \cdot 2^{112} \approx 2^{112.5}$ ($2^{112.488}$). Two-block fixed-IV \DM{} time: $T_2 \approx 2^{121.2}$ ($2^{121.244}$). Peak memory: $M = 2^{104}$ entries (two bytes per entry, $2^{101}$ state blocks).}
\end{tabular}
\end{table}

\paragraph{Two-Block Fixed-IV Preimage Conversion.}
Applying the balanced two-block meet-in-the-middle conversion of Sect.~\ref{sec:notation} (with $s = (128 - \log_2 T_1)/2 \approx 7.756$ fresh slices of $f_{\mathrm{free}}$) yields an unpadded fixed-IV \DM{} preimage attack in expected time $T_2 = 2^{1 + (128 + \log_2 T_1)/2} \approx 2^{121.2}$ encryptions ($2^{121.244}$) and peak memory $M = 2^{104}$ entries ($2^{101}$ state blocks).

\clearpage
\section{Key-Recovery Attack on 13-Round \AESc{}}
\label{sec:aes256-13r-skkr}

This section presents a single-key MITM key-recovery attack on $13$-round \AESc{} over all $2^{256}$ keys.
The outer MITM isolates $254$ of the $256$ S-boxes and evaluates the remaining two inverse S-boxes at $Z_2[0,7]$ directly in the Red phase.
Reversing the list orientation to store compact $3$-byte Blue triples in $\mathcal{M}[\widehat{\tau}]$ lets the Red phase read each list once and reuse it across all $256$ values of $u_R$.
Shrinking the matching index $\widehat{\tau}$ to $23$ bytes lowers the table size sharply while keeping total work at $2^{251.7}$ encryptions (CC) or $2^{251.8}$ (KP).

\subsection{MITM Characteristic}
\label{sec:aes256-13r-skkr-trail}

\begin{figure}[p]
\centering
\resizebox{!}{0.76\textheight}{%
\includegraphics{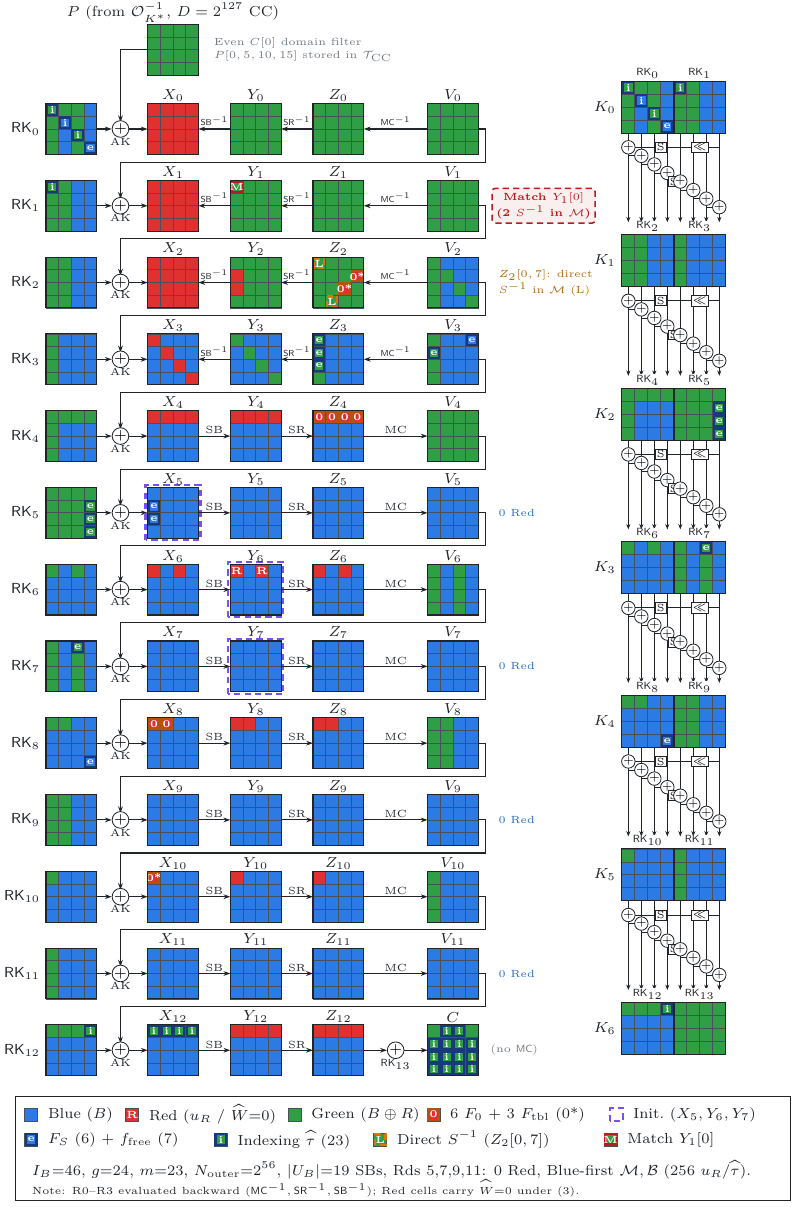}%
}
\caption{Single-key MITM characteristic for $13$-round \AESc{} starting from $(X_5, Y_6, Y_7)$, with the remaining two inverse S-boxes at $Z_2[0,7]$ evaluated in the Red phase and matching at $Y_1[0]$.}
\label{fig:trail13r-skkr}
\end{figure}

Fig.~\ref{fig:trail13r-skkr} depicts the $13$-round single-key MITM characteristic starting from the three-round bijective initial structure $(X_5, Y_6, Y_7) \in \F_{2^8}^{48}$.
Every assignment to $(X_5, Y_6, Y_7)$ bijectively determines a plaintext--key pair $(P, K) \in \F_{2^8}^{48}$.
Computing
\begin{align}
  \RK_6 &= \MC(\SR(\SB(X_5))) \xor \ISB(Y_6), \label{eq:dis3-13r-1t-rk6}\\
  \RK_7 &= \MC(\SR(Y_6)) \xor \ISB(Y_7) \label{eq:dis3-13r-1t-rk7}
\end{align}
yields two consecutive round keys that expand bidirectionally to $\RK_0..\RK_{13}$.
Decrypting $X_5$ backward through Rounds~$4$--$0$ recovers $P = X_0 \xor \RK_0$, while encrypting $Y_7$ forward through Rounds~$7$--$12$ produces $C = Z_{12} \xor \RK_{13}$.

In Round~$6$, two starting bytes follow a single-byte nonlinear Red relation with zero Blue part:
\begin{equation}
  Y_6[0] = Y_6[8] = u_R, \qquad u_R \in \F_{2^8},
  \label{eq:curve13r-1t}
\end{equation}
leaving $I_B = 48 - 2 = 46$ free Blue starting bytes $\mathbf{x} \in \F_{2^8}^{46}$.
Let $v(u_R) := (\hex{02}\,u_R, u_R, u_R, \hex{03}\,u_R)^\top$ and $e_0(u_R) := (S^{-1}(u_R), 0, 0, 0)^\top$.
Under~\eqref{eq:hat-split}, relation~\eqref{eq:curve13r-1t} together with nine zero-Blue state conditions cancels Rounds~$5$, $7$, $9$, and~$11$ completely.
Both key-expansion directions also stay free of Red-active S-boxes across $\RK_6..\RK_{12}$ and back to $\RK_4^{(1)}$:
\begin{enumerate}
  \item \textbf{Cancellation of Rounds~$5$, $7$, $9$, and~$11$.}
  Because $X_5$ and $Y_7$ carry zero Red bytes, Rounds~$5$ and~$7$ are completely Red-inactive.
  By~\eqref{eq:dis3-13r-1t-rk6}--\eqref{eq:dis3-13r-1t-rk7}, $X_6[0,8] = S^{-1}(u_R)$ and $Y_6[0,8] = u_R$ induce $\widetilde{\RK}_6^{(0)} = \widetilde{\RK}_6^{(2)} = e_0(u_R)$ and $\widetilde{\RK}_7^{(0)} = \widetilde{\RK}_7^{(2)} = v(u_R)$.
  Forward expansion bypasses $\SW$ through $\RK_{12}$, yielding $\widetilde{\RK}_8^{(0,1)} = e_0(u_R)$, $\widetilde{\RK}_9^{(0,1)} = v(u_R)$, $\widetilde{\RK}_{10}^{(0)} = e_0(u_R)$, $\widetilde{\RK}_{11}^{(0)} = v(u_R)$, and $\widetilde{\RK}_{12}^{(0..3)} = e_0(u_R)$.
  Fixing $\lk{\widehat{X}_8[0]} = \lk{\widehat{X}_8[4]} = 0$ sets $Y_8[0,4] = u_R$, so $\widetilde{V}_8^{(0,1)} = v(u_R)$ cancels $\widetilde{\RK}_9^{(0,1)}$ and clears Round~$9$.
  Likewise, fixing $\lk{\widehat{X}_{10}[0]} = 0$ sets $Y_{10}[0] = u_R$, so $\widetilde{V}_{10}^{(0)} = v(u_R)$ cancels $\widetilde{\RK}_{11}^{(0)}$ and clears Round~$11$.

  \item \textbf{Forward ciphertext expression.}
  In Round~$12$, only row~$0$ carries Red activity: $\widetilde{X}_{12}[4c] = S^{-1}(u_R)$ for $c \in \{0..3\}$, and $\SR$ leaves row~$0$ fixed.
  Define $w_{12} := S(\rd{\widehat{\RK}_{12}[12]} \xor S^{-1}(u_R))$.
  Then $\widetilde{\RK}_{13}^{(c)} = (\hex{02}\,u_R \xor w_{12}, u_R, u_R, \hex{03}\,u_R)^\top$ for each $c \in \{0..3\}$, so row~$0$ of the ciphertext satisfies
  \begin{equation}
    C[4c] = \widehat{\RK}_{13}[4c] \xor S\bigl(\rd{\widehat{X}_{12}[4c]} \xor S^{-1}(u_R)\bigr) \xor \hex{02}\,u_R \xor w_{12},
    \label{eq:ct-row0-13r-1t}
  \end{equation}
  while $C[4c+1, 4c+2] = \rd{\widehat{C}[4c+1, 4c+2]} \xor (u_R, u_R)$ and $C[4c+3] = \rd{\widehat{C}[4c+3]} \xor \hex{03}\,u_R$.

  \item \textbf{Backward cancellation into Round~$4$.}
  Expanding backward from $\RK_6$ and $\RK_7$ yields $\widetilde{\RK}_5^{(0..3)} = v(u_R)$ and $\widetilde{\RK}_4^{(1..3)} = e_0(u_R)$ without crossing any Red-active key-schedule S-box.
  Fixing $\lk{\widehat{Z}_4[0,4,8,12]} = 0^4$ sets $Z_4[4c] = Y_4[4c] = u_R$ and $X_4[4c] = S^{-1}(u_R)$, canceling $\widetilde{\RK}_4^{(1..3)}$ so Columns~$1$--$3$ of $V_3$ are pure Blue.
  Together,~\eqref{eq:curve13r-1t} and the nine zero-Blue conditions
  \begin{align}
    F_0 &= \bigl\{\lk{\widehat{X}_8[0]},\, \lk{\widehat{X}_8[4]},\, \lk{\widehat{Z}_4[0]},\, \lk{\widehat{Z}_4[4]},\, \lk{\widehat{Z}_4[8]},\, \lk{\widehat{Z}_4[12]}\bigr\} = 0^6, \label{eq:f0-13r-1t}\\
    F_{\mathrm{tbl}} &= \bigl\{\lk{\widehat{X}_{10}[0]},\, \lk{\widehat{Z}_2[13]},\, \lk{\widehat{Z}_2[10]}\bigr\} = 0^3 \label{eq:ftbl-13r-1t}
  \end{align}
  imply $Z_4[0,4,8,12] = Y_6[0,8] = Y_8[0,4] = Y_{10}[0] = u_R$.

  \item \textbf{Backward key expansion and matching at $Y_1[0]$.}
  Define $s_{23} := \SB(\widehat{\RK}_5^{(3)} \xor v(u_R))$ and $s_{19} := S(\widehat{\RK}_4[12] \xor S^{-1}(u_R))$.
  Backward key expansion gives
  \begin{align}
    \widetilde{\RK}_4^{(0)} = \widetilde{\RK}_2^{(0)} = \widetilde{\RK}_0^{(0)} &= \bigl(S^{-1}(u_R) \xor s_{23}[1],\, s_{23}[2],\, s_{23}[3],\, s_{23}[0]\bigr)^\top, \nonumber\\
    \widetilde{\RK}_3^{(0)} = \widetilde{\RK}_1^{(0)} = \widetilde{\RK}_1^{(1)} &= \bigl(\hex{02}\,u_R \xor s_{19},\, u_R,\, u_R,\, \hex{03}\,u_R\bigr)^\top, \label{eq:rk-red-13r-1t}
  \end{align}
  with $\widetilde{\RK}_2^{(1)} = \widetilde{\RK}_0^{(2)} = \widetilde{\RK}_4^{(0)} \xor e_0(u_R)$, $\widetilde{\RK}_0^{(1)} = e_0(u_R)$, and all remaining columns zero.
  Because $\lk{\widehat{Z}_4[0]} = 0$ cancels $S^{-1}(u_R)$ inside $\widetilde{\RK}_4[0]$, we obtain $\widetilde{V}_3^{(0)} = \RW(s_{23})$, which maps through $\IMC$ and $\ISB$ to $\widetilde{X}_3[0,5,10,15]$.
  From $\widetilde{X}_3[0,5,10,15]$ and $\widetilde{\RK}_3^{(0)}$, Round~$2$ yields $\widetilde{Z}_2[0,13,10,7]$ directly.
  Setting $\widetilde{X}_2[1] = S^{-1}(\widetilde{Z}_2[13])$ and $\widetilde{X}_2[2] = S^{-1}(\widetilde{Z}_2[10])$ (since $\lk{\widehat{Z}_2[13]} = \lk{\widehat{Z}_2[10]} = 0$) isolates $Y_1[0] = Z_1[0] = \IMC_0(V_1^{(0)})$ against the oracle-side forward byte $Y_1^{\mathrm{data}}[0] = S(\MC_0(Z_0[0..3]) \xor \RK_1[0])$:
  \begin{align}
    &\hex{0e}\,S^{-1}\bigl(\widehat{Z}_2[0] \xor \widetilde{Z}_2[0]\bigr) \xor \hex{09}\,S^{-1}\bigl(\widehat{Z}_2[7] \xor \widetilde{Z}_2[7]\bigr) \;=\; \widehat{Y}_1[0] \xor Y_1^{\mathrm{data}}[0] \xor \widetilde{Y}_1[0], \nonumber\\
    &\widetilde{Y}_1[0] := \hex{0e}\,\widetilde{\RK}_2[0] \xor \hex{0b}\,\bigl(\widetilde{X}_2[1] \xor \widetilde{\RK}_2[1]\bigr) \nonumber\\
    &\qquad\quad \xor \hex{0d}\,\bigl(\widetilde{X}_2[2] \xor \widetilde{\RK}_2[2]\bigr) \xor \hex{09}\,\widetilde{\RK}_2[3].
    \label{eq:match13r-1t}
  \end{align}
\end{enumerate}

The two inverse S-boxes at $Z_2[0]$ and $Z_2[7]$ do not enter $C$, $\RK_0[0,5,10,15]$, $\RK_1[0]$, or any other matching-relevant byte.
Thus, the Red phase involves only the $19$ S-box positions in $U$ (labeled $U_B$ in Fig.~\ref{fig:trail13r-skkr}), comprising $16$ distinct Red/Green evaluations (since $Y_6[0]$, $Y_6[8]$, and $Z_4[0]$ share $S^{-1}(u_R)$, and $s_{19}$ collapses to $u_R$ below):
\begin{align}
  U = \bigl\{&Y_6[0,8],\, \RK_{12}[12],\, X_{12}[0,4,8,12],\, \RK_5[12..15],\, \RK_4[12], \nonumber\\
             &Z_4[0],\, Z_3[0..3],\, Z_2[13],\, Z_2[10]\bigr\}.
  \label{eq:ub-13r-1t}
\end{align}
The remaining two inverse S-boxes on $Z_2[0]$ and $Z_2[7]$ are evaluated directly via the $S^{-1}$ lookup table while scanning $\mathcal{M}[\widehat{\tau}]$.
Because no Frobenius decomposition is used, identity~\eqref{eq:match13r-1t} holds identically on all $65{,}536$ input pairs, including $\widehat{Z}_2[0] \xor \widetilde{Z}_2[0] = \hex{63}$ and $\widehat{Z}_2[7] \xor \widetilde{Z}_2[7] = \hex{63}$.

\paragraph{Full-Key Coverage.}
Alongside $F_0$ of~\eqref{eq:f0-13r-1t} and $F_{\mathrm{tbl}}$ of~\eqref{eq:ftbl-13r-1t}, the attack globally fixes six additional state bytes:
\begin{equation}
  F_S \;=\; \bigl\{\gy{\widehat{V}_3[12]} = 0,\, \gy{\widehat{Z}_3[1]} = c_{\mathrm{pass}},\, \gy{\widehat{Z}_3[2]} = 0,\, \gy{\widehat{V}_3[1]} = 0,\, \gy{X_5[1]} = 0,\, \gy{X_5[2]} = 0\bigr\},
  \label{eq:fs-13r-1t}
\end{equation}
where $c_{\mathrm{pass}} \in \{0, 1\}$ distinguishes two disjoint passes.
No pure-Blue key-schedule byte appears in $F_0 \cup F_S \cup F_{\mathrm{tbl}}$.
Indeed, every byte of $F_0 \cup F_S \cup F_{\mathrm{tbl}}$ is a state byte, so $\gy{\widehat{V}_3[12]} = 0$ and $\lk{\widehat{Z}_4[12]} = 0$ combine to force $\widehat{\RK}_4[12] = 0$, which determines $u_R = S(\RK_4[12])$ uniquely without restricting $K^*$.
Consequently, $s_{19} = S(S^{-1}(u_R)) = u_R$ collapses to a single wire.
Together, the $15$ conditions in $F_0 \cup F_S \cup F_{\mathrm{tbl}}$ leave $47 - 15 = 32$ degrees of freedom covering all $32$ bytes of $K^* \in \F_{2^8}^{32}$.
Querying only the even-ciphertext half-codebook
\begin{equation}
  \mathcal{C} \;=\; \bigl\{C \in \F_{2^8}^{16} : C[0] \equiv 0 \pmod 2\bigr\}, \qquad |\mathcal{C}| = 2^{127},
  \label{eq:ct-domain-13r-1t}
\end{equation}
retains an expected $\lambda = 0.5$ valid solutions per pass.
Running $r = 2$ disjoint passes ($c_{\mathrm{pass}} \in \{0, 1\}$) over the same dataset $\mathcal{C}$ yields $\lambda = 1.0$ expected solution.
Accounting for the list truncation probability $P(\mathrm{Pois}(256) > 320) \approx 5.06 \times 10^{-5}$, the overall success probability is $1 - e^{-2 \cdot 0.5 \cdot (1 - 5.06 \times 10^{-5})} \approx 63.2\%$.

\subsection{Guess-and-Determine Enumeration}
\label{sec:aes256-13r-skkr-solver}

The $46$-byte Blue basis splits into $12$ globally fixed bytes $F_0 \cup F_S$ from~\eqref{eq:f0-13r-1t} and~\eqref{eq:fs-13r-1t}, $7$ outer bytes $f_{\mathrm{free}}$ ($N_{\mathrm{outer}} = 2^{56}$ slices per pass), and $24$ guessed Blue bytes $\mathbf{b} = (b_0,\dots,b_{23})$ with $b_{23} = \gr{Y_7[6]}$ innermost.
The final $3$ bytes $(x_0, x_1, x_2) = (Y_6[9], Z_4[2], Y_8[5])$ are recovered from the root table enforcing $F_{\mathrm{tbl}}$ of~\eqref{eq:ftbl-13r-1t}.
The $23$ indexing bytes $\widehat{\tau} \in \F_{2^8}^{23}$ supply all remaining Blue inputs needed by $U$ of~\eqref{eq:ub-13r-1t} and the forward oracle step:
\begin{align}
  f_{\mathrm{free}} &= \bigl\{\gy{\widehat{\RK}_5[13..15]},\, \gy{\RK_0[15]},\, \gy{\RK_8[15]},\, \gy{\widehat{\RK}_7[8]},\, \gy{\widehat{Z}_3[0]}\bigr\}, \nonumber\\
  \mathbf{b} &= \bigl(\gr{X_5[3]},\, \gr{\RK_8[7]},\, \gr{X_5[5,8,9]},\, \gr{V_3[8]},\, \gr{X_5[14,15]},\, \gr{Y_6[1,2]},\, \gr{\RK_2[15]}, \nonumber\\
             &\qquad \gr{Y_6[6,12]},\, \gr{V_5[11]},\, \gr{Y_7[0]},\, \gr{S(\RK_8[12])},\, \gr{\RK_8[1]},\, \gr{X_8[1]}, \nonumber\\
             &\qquad \gr{\widehat{\RK}_7[11]},\, \gr{Y_7[11]},\, \gr{Z_4[15]},\, \gr{Y_7[14]},\, \gr{V_5[15]},\, \gr{Y_7[6]}\bigr), \label{eq:13r-1t-seeds}\\
  \widehat{\tau} &= \bigl(\rd{\widehat{C}[1..11,13..15]},\, \rd{\widehat{\RK}_0[0]},\, \rd{\RK_0[5]},\, \rd{\widehat{\RK}_0[10]},\, \rd{\widehat{\RK}_1[0]}, \nonumber\\
                 &\qquad \rd{\widehat{\RK}_{12}[12]},\, \rd{\widehat{X}_{12}[0,4,8,12]}\bigr). \nonumber
\end{align}
Notice that $\widehat{\RK}_5[13..15]$ and $\widehat{\RK}_7[8]$ sit inside $f_{\mathrm{free}}$, while $\widehat{\RK}_4[12] = 0$ directly.
From the outer slice alone, $S(\widehat{\RK}_7[12]) = \gy{\RK_0[15]} \xor \gy{\RK_8[15]}$ determines $\widehat{\RK}_5[12] = \widehat{\RK}_7[12] \xor \gy{\widehat{\RK}_7[8]}$.
Because $S(\RK_{12}[12])$ is the sole Red-active key-schedule S-box between $\RK_5$ and $\RK_{13}$ in the forward expansion from $(\RK_6, \RK_7)$ ($52 \equiv 4 \pmod 8$, no $\RW$), we have $\RK_{13}[12] = \RK_5[12] \xor S(\RK_{12}[12])$ and $\RK_{13}[0] = \RK_7[8] \xor \RK_{13}[4] \xor \RK_{13}[8] \xor S(\RK_{12}[12])$.
Under~\eqref{eq:hat-split} (and $\widehat{Z}_{12}[4c] = 0$), this gives $\widehat{\RK}_{13}[12] = \widehat{C}[12] = \widehat{\RK}_5[12]$ and $\widehat{C}[0] = \gy{\widehat{\RK}_7[8]} \xor \rd{\widehat{C}[4]} \xor \rd{\widehat{C}[8]}$.
Thus the Red phase recovers all $16$ bytes of $\widehat{\RK}_{13}$ and $\widehat{C}$ directly from $f_{\mathrm{free}} \cup \widehat{\tau}$ without needing $\widehat{\RK}_5[12]$ or $\widehat{\RK}_4[12]$ in $\widehat{\tau}$.
Moving these two bytes out of $\widehat{\tau}$ shrinks the index space and table size by a factor of $2^{16}$.

\paragraph{Precomputed 26-Byte Root Table.}
Tracing $(x_0, x_1, x_2) = (Y_6[9], Z_4[2], Y_8[5])$ through the Blue equations up to $F_{\mathrm{tbl}} = (\lk{\widehat{X}_{10}[0]}, \lk{\widehat{Z}_2[13]}, \lk{\widehat{Z}_2[10]}) = 0^3$ crosses exactly $26$ pure-Blue S-boxes:
{\scriptsize
\begin{alignat}{2}
  e_0 &= S^{-1}(x_2) = X_8[5], &\;
  e_1 &= S^{-1}(x_1) = X_4[10], \nonumber\\
  e_2 &= S^{-1}(x_0) = X_6[9], &\;
  e_3 &= S^{-1}(x_1 \xor c_3) = X_4[14], \nonumber\\
  e_4 &= S^{-1}(x_0 \xor c_4) = X_4[13], &\;
  e_5 &= S(e_0 \xor e_2 \xor c_5) = S(\RK_8[13]), \nonumber\\
  e_6 &= S(e_0 \xor c_6) = Y_6[5], &\;
  e_7 &= S^{-1}(x_0 \xor e_6 \xor c_7) = X_4[9], \nonumber\\
  e_8 &= S^{-1}(e_6 \xor c_8) = X_4[5], &\;
  e_{10} &= S^{-1}(x_1 \xor c_{10}) = X_6[10], \nonumber\\
  e_{17} &= S(e_{10} \xor c_{17}) = Y_8[14], &\;
  e_{18} &= S(e_0 \xor e_2 \xor c_{18}) = Y_8[13], \nonumber\\
  e_{19} &= S(e_{10} \xor c_{19}) = Y_8[10], &\;
  e_{20} &= S(e_0 \xor e_2 \xor c_{20}) = Y_8[9], \nonumber\\
  e_{21} &= S(e_{10} \xor c_{21}) = S(\RK_8[14]), &\;
  e_{22} &= S(x_0 \xor x_1 \xor e_6 \xor c_{22}) = Y_9[15], \nonumber
\end{alignat}\vspace{-1.1\baselineskip}
\begin{align}
  e_9 &= S(\hex{02}\,x_0 \xor \hex{03}\,x_1 \xor e_5 \xor \hex{02}\,e_6 \xor c_9) = S(\RK_9[13]), \nonumber\\
  e_{11} &= S^{-1}(\hex{0d}\,e_2 \xor \hex{09}\,e_3 \xor \hex{0d}\,e_4 \xor \hex{09}\,e_{10} \xor c_{11}) = X_3[11], \nonumber\\
  e_{12} &= S^{-1}(\hex{0b}\,e_2 \xor \hex{0d}\,e_3 \xor \hex{0b}\,e_4 \xor \hex{0d}\,e_{10} \xor c_{12}) = X_3[12], \nonumber\\
  e_{13} &= S^{-1}(\hex{0e}\,e_0 \xor \hex{0b}\,e_1 \xor \hex{0e}\,e_2 \xor \hex{0e}\,e_7 \xor \hex{0b}\,e_{10} \xor c_{13}) = X_3[13], \nonumber\\
  e_{14} &= S^{-1}(\hex{0b}\,e_0 \xor \hex{0d}\,e_1 \xor \hex{0b}\,e_2 \xor \hex{0b}\,e_7 \xor \hex{0d}\,e_{10} \xor c_{14}) = X_3[8], \nonumber\\
  e_{15} &= S^{-1}(\hex{09}\,e_0 \xor \hex{09}\,e_8 \xor c_{15}) = X_3[14], \nonumber\\
  e_{16} &= S^{-1}(\hex{0e}\,e_0 \xor \hex{0e}\,e_8 \xor c_{16}) = X_3[9], \nonumber\\
  e_{23} &= S(x_0 \xor \hex{02}\,x_1 \xor e_6 \xor e_{18} \xor e_{21} \xor c_{23}) = Y_9[10], \nonumber\\
  e_{24} &= S(\hex{02}\,x_0 \xor \hex{03}\,x_1 \xor e_5 \xor \hex{02}\,e_6 \xor \hex{03}\,e_{17} \xor \hex{02}\,e_{20} \xor c_{24}) = Y_9[5], \nonumber\\
  e_{25} &= S(x_1 \xor \hex{03}\,x_2 \xor \hex{03}\,e_6 \xor e_{19} \xor c_{25}) = Y_9[0]. \label{eq:13r-1t-26sb-chain}
\end{align}
}
The three conditions in~\eqref{eq:ftbl-13r-1t} reduce identically to
\begin{align}
  \lk{\widehat{X}_{10}[0]} &= e_9 \xor e_{22} \xor e_{23} \xor \hex{03}\,e_{24} \xor \hex{02}\,e_{25} \xor c_{0,0} = 0, \nonumber\\
  \lk{\widehat{Z}_2[13]} &= x_0 \xor \hex{09}\,e_{12} \xor \hex{0e}\,e_{13} \xor \hex{0b}\,e_{15} \xor c_{0,1} = 0, \label{eq:13r-1t-root-sys}\\
  \lk{\widehat{Z}_2[10]} &= x_1 \xor \hex{0b}\,e_{11} \xor \hex{0d}\,e_{14} \xor \hex{09}\,e_{16} \xor c_{0,2} = 0, \nonumber
\end{align}
where the $26$-byte offset vector $\mathbf{c} = (c_3,\dots,c_{25}, c_{0,0}, c_{0,1}, c_{0,2})$ follows from evaluating the linear parts at $(x_0, x_1, x_2) = (0, 0, 0)$ with zero extra S-boxes.
Because $c_{0,0}, c_{0,1}, c_{0,2}$ enter~\eqref{eq:13r-1t-root-sys} linearly, sweeping $(c_3,\dots,c_{25}, x_0, x_1, x_2) \in \F_{2^8}^{26}$ once offline populates an offline table $\mathcal{T}[\mathbf{c}]$ storing all valid triples $(x_0, x_1, x_2)$.
The offline build requires $2^{208}$ evaluations, $(26/256 + 1.000) \cdot 2^{208} \approx 2^{208.1}$ encryptions, and $3 \cdot 2^{208}$ bytes ($2^{205.6}$ state blocks).

\begin{figure}[p]
\centering
\resizebox{!}{0.78\textheight}{%
\includegraphics{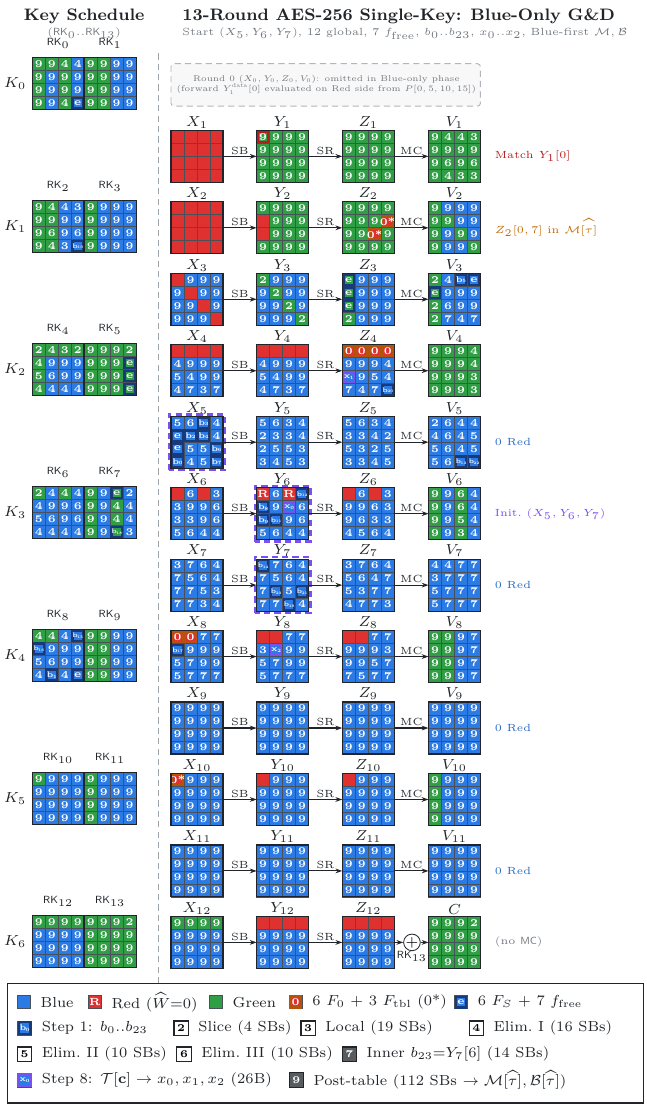}%
}
\caption{Blue-only guess-and-determine enumeration (Steps~1--9) for $13$-round \AESc{} key recovery (Table~\ref{tab:blue-eqs-13r-skkr}).}
\label{fig:solver13r-skkr}
\end{figure}

\paragraph{Blue-First List Storage and Amortized Red Scan.}
Inside each outer slice, the Blue phase runs first across all $\mathbf{b} \in \F_{2^8}^{24}$ ($2^{192}$ candidates per slice).
Fig.~\ref{fig:solver13r-skkr} shows the $9$-step Blue-only deduction, Table~\ref{tab:blue-eqs-13r-skkr} lists Steps~1--9, and Table~\ref{tab:red-eqs-13r-skkr} summarizes the Red evaluation.
Placing $b_{23} = \gr{Y_7[6]}$ innermost moves $55$ pre-table S-boxes (Steps~3--6) outside the $256$-way loop, leaving $14$ S-boxes in Step~7 and $112$ post-table S-boxes in Step~9 (including the $16$ Round~$11$--$12$ S-boxes cleared by $\lk{\widehat{X}_{10}[0]} = 0$).
For each Blue candidate $(\mathbf{b}, \widehat{\tau}, \widehat{Z}_2[0], \widehat{Z}_2[7], \widehat{Y}_1[0])$, the Blue phase appends
\begin{equation}
  \bigl(\widehat{Z}_2[0],\, \widehat{Z}_2[7],\, \widehat{Y}_1[0]\bigr) \;\longrightarrow\; \mathcal{M}[\widehat{\tau}], \qquad
  \mathbf{b} \;\longrightarrow\; \mathcal{B}[\widehat{\tau}]
  \label{eq:blue-tuple-13r-1t}
\end{equation}
into two indexed tables of lists over $\widehat{\tau} \in \F_{2^8}^{23}$, sizing each list to $320$ entries.
Each list receives an expected $2^{192}/2^{184} = 256$ triples ($768$ bytes, equal to $48$ $128$-bit state blocks, in $\mathcal{M}[\widehat{\tau}]$).

In the Red phase, the outer loop iterates over $\widehat{\tau} \in \F_{2^8}^{23}$, reads the expected $256$ triples of $\mathcal{M}[\widehat{\tau}]$ ($48$ state blocks) once, and reuses them across all $256$ values of $u_R$.
The inner loop evaluates $U$ of~\eqref{eq:ub-13r-1t} to reconstruct $C$ and skips odd $C[0]$ before querying $\mathcal{T}_{\mathrm{data}}[C]$.
On each surviving even-$C[0]$ tuple (expected $128$ per $\widehat{\tau}$), the attack computes $Y_1^{\mathrm{data}}[0] \xor \widetilde{Y}_1[0]$ and scans the $\approx 256$ triples of $\mathcal{M}[\widehat{\tau}]$ using $S^{-1}$ lookups to test~\eqref{eq:match13r-1t}.
Reading $\mathcal{M}[\widehat{\tau}]$ once per $\widehat{\tau}$ amortizes its $48$ state-block reads across all $256$ values of $u_R$, yielding $48/256 = 0.1875$ block reads per Red candidate.
When entry $j$ matches, the attack fetches the corresponding $24$-byte Blue seed $\mathbf{b} \leftarrow \mathcal{B}[\widehat{\tau}][j]$, reconstructs $K$ from $(\mathbf{b}, u_R)$, and tests the confirmation pairs.

\begin{table}[p]
\centering
\caption{Blue-only guess-and-determine schedule (Steps~1--9) for $13$-round \AESc{} key recovery (Fig.~\ref{fig:solver13r-skkr}, zero data accesses).}
\label{tab:blue-eqs-13r-skkr}
\footnotesize
\setlength{\tabcolsep}{2.6pt}
\renewcommand{\arraystretch}{1.04}
\begin{tabular}{|>{\raggedleft\arraybackslash}p{1.6em}|>{\raggedright\arraybackslash}p{\dimexpr\textwidth-1.6em-4\tabcolsep-1.2pt\relax}|}
\hline
1. & Fix $F_0$~\eqref{eq:f0-13r-1t}, $F_S$~\eqref{eq:fs-13r-1t}, $f_{\mathrm{free}} \in \F_{2^8}^7$, and guess $\mathbf{b} \in \F_{2^8}^{24}$ of~\eqref{eq:13r-1t-seeds} ($x_0, x_1, x_2$ recovered in Step~8). \\ \hline
2. & \textbf{Outer slice (4 S-boxes):} Evaluate $\gy{X_5[1,2]} \leftrightarrow Y_5[1,2]$, $S(\gy{\RK_8[15]})$, and $S(\widehat{\RK}_7[12]) = \gy{\RK_0[15]} \xor \gy{\RK_8[15]}$. \\
   & Deduce $\widehat{\RK}_4[12] = 0$, $\widehat{\RK}_5[12] = \widehat{\RK}_7[12] \xor \gy{\widehat{\RK}_7[8]}$, $\widehat{C}[12] = \widehat{\RK}_{13}[12] = \widehat{\RK}_5[12]$, $\widehat{V}_3[0,2,3]$, $\widehat{Z}_3[3]$, $\widehat{\RK}_4[0] = \widehat{V}_3[0]$, $\widehat{\RK}_6[0] = \widehat{V}_5[0] = \widehat{\RK}_4[0] \xor \hex{04}$. \\ \hline
3. & \textbf{Outer $\mathbf{b}\!\setminus\!\{b_{23}\}$ --- Local $\SB/\ISB$ and KS (19 S-boxes):} \\
   & Evaluate $\gr{X_5[3,5,8,9,14,15]}$, $\gr{Y_6[1,2,6,12]}$, $\gr{Y_7[0,11,14]}$, $\gr{X_8[1]}$, $\gr{Z_4[15]}$, $S(\gr{\RK_7[15]})$, $S(\gr{\RK_8[12]})$, and $S(\gr{\RK_2[12,15]})$ along with local linear copies in Rounds~$1,4,6,7$ and $\RK_2,\RK_4,\RK_7,\RK_8$. \\ \hline
4. & \textbf{Outer $\mathbf{b}\!\setminus\!\{b_{23}\}$ --- Cross-round elimination~I (16 S-boxes):} \\
   & Linear elimination across Rounds~$4$--$7$ and KS $\to X_5[7,12,13]$, $Y_6[11,15]$, $Y_7[12,13,15]$, $Z_4[7,13,14]$, $S(\RK_7[13,14])$, $S(\RK_6[12,15])$, and $S(\RK_4[15])$. \\ \hline
5. & \textbf{Outer $\mathbf{b}\!\setminus\!\{b_{23}\}$ --- Cross-round elimination~II (10 S-boxes):} \\
\hline
\end{tabular}
\end{table}

\begin{table}[!htbp]
\centering
\caption{Red-side evaluation and direct list scan for $13$-round \AESc{} ($19$ S-box positions in $U$ of~\eqref{eq:ub-13r-1t}, $16$ distinct evaluations, plus $5$ oracle-side S-boxes on surviving even-$C[0]$ tuples).}
\label{tab:red-eqs-13r-skkr}
\footnotesize
\setlength{\tabcolsep}{3.5pt}
\renewcommand{\arraystretch}{1.12}
\begin{tabular}{|>{\raggedright\arraybackslash}p{2.0cm}|>{\raggedright\arraybackslash}p{\dimexpr\textwidth-2.0cm-4\tabcolsep-1.2pt\relax}|}
\hline
\multicolumn{2}{|>{\raggedright\arraybackslash}p{\dimexpr\textwidth-2\tabcolsep-0.8pt\relax}|}{\textbf{Part A --- List Read (once per $\widehat{\tau} \in \F_{2^8}^{23}$):}} \\ \hline
Read $\mathcal{M}[\widehat{\tau}]$ & Read $\mathcal{M}[\widehat{\tau}]$ (expected $256 \times 3 = 768$ bytes, $48$ state blocks) once and reuse across all $256$ values of $u_R$. \\ \hline
\multicolumn{2}{|>{\raggedright\arraybackslash}p{\dimexpr\textwidth-2\tabcolsep-0.8pt\relax}|}{\textbf{Part B --- Ciphertext Reconstruction \& Parity Filter ($19$ positions in $U$, $16$ distinct S-boxes):}} \\ \hline
CT ($6$ SB)     & $r_6 = S^{-1}(u_R)$ ($Y_6[0,8]$ shared), \;$w_{12} = S(\rd{\widehat{\RK}_{12}[12]} \xor r_6)$, \;$y_{12,c} = S(\rd{\widehat{X}_{12}[4c]} \xor r_6)$ ($c = 0..3$). \\
                & With $\widehat{\RK}_{13}[0] = \gy{\widehat{\RK}_7[8]} \xor \rd{\widehat{C}[4]} \xor \rd{\widehat{C}[8]}$ and $\widehat{\RK}_{13}[12] = \widehat{\RK}_5[12]$ from Step~2: \\
                & $C[4c] = \widehat{\RK}_{13}[4c] \xor y_{12,c} \xor \hex{02}\,u_R \xor w_{12}$, \;$C[4c+1,4c+2] = \rd{\widehat{C}[4c+1,4c+2]} \xor (u_R, u_R)$, \\
                & $C[4c+3] = \rd{\widehat{C}[4c+3]} \xor \hex{03}\,u_R$. Skip $u_R$ immediately if $C[0]$ is odd. \\
KS ($4$ SB)     & $s_{23} = \SB\bigl((\widehat{\RK}_5[12], \gy{\widehat{\RK}_5[13]}, \gy{\widehat{\RK}_5[14]}, \gy{\widehat{\RK}_5[15]}) \xor v(u_R)\bigr)$, \;$s_{19} = S(0 \xor r_6) = u_R$ (free). \\
\hline
\end{tabular}
\end{table}

\subsection{Attack Procedure and Complexity}
\label{sec:aes256-13r-skkr-comp}

Algorithm~\ref{alg:13r256-skkr} specifies the complete Blue-first $13$-round \AESc{} key-recovery procedure.
Table~\ref{tab:cost13r-skkr} accounts for every S-box evaluation and memory access across $r = 2$ passes ($N_{\mathrm{outer}} = 2^{56}$ slices per pass, $63.2\%$ success) under the $N_S = 256$ reference unit ($208$ state plus $48$ key-schedule S-boxes).
Following Sect.~\ref{sec:notation}, every random entry access to $\mathcal{T}$, $\mathcal{M}$, $\mathcal{B}$, or $\mathcal{T}_{\mathrm{data}}$ costs $1.0000$ full $13$-round encryption (one write per insertion into $\mathcal{M}[\widehat{\tau}]$ and $\mathcal{B}[\widehat{\tau}]$).
Each local $S^{-1}$ lookup costs $1/256$ encryption.
For each $\widehat{\tau}$, reading the expected $256$ triples of $\mathcal{M}[\widehat{\tau}]$ (equivalent to $48$ $128$-bit state blocks) once and reusing them across all $256$ values of $u_R$ charges $48/256 = 0.1875$ block reads per Red candidate, keeping $T \approx 2^{251.7}$.

\paragraph{Memory Complexity.}
Offline, the universal $26$-byte root table $\mathcal{T}$ stores $2^{208}$ three-byte triples $(x_0, x_1, x_2)$ ($3 \cdot 2^{208}$ bytes, equal to $2^{205.585} \approx 2^{205.6}$ state blocks).
In the data phase, $\mathcal{T}_{\mathrm{data}}$ stores $P[0,5,10,15]$ for all $D = 2^{127}$ even-$C[0]$ ciphertexts ($2^{125.0}$ state blocks).
Online, each slice sizes every list $\mathcal{M}[\widehat{\tau}]$ and $\mathcal{B}[\widehat{\tau}]$ across $\widehat{\tau} \in \F_{2^8}^{23}$ to $320$ entries ($2^{192.322}$ total entries per table), limiting truncation to probability $P(\mathrm{Pois}(256) > 320) \approx 5.06 \times 10^{-5}$:
\begin{align*}
  \mathcal{M} &: 320 \times 3 \times 2^{184} = 3.75 \cdot 2^{192}\text{ bytes } (2^{189.907}\text{ blocks}), \\
  \mathcal{B} &: 320 \times 24 \times 2^{184} = 30.00 \cdot 2^{192}\text{ bytes } (2^{192.907}\text{ blocks}).
\end{align*}
Combined, the online lists occupy $33.75 \cdot 2^{192}$ bytes ($2^{193.077} \approx 2^{193.1}$ state blocks).
Adding $\mathcal{T}$ ($3.00 \cdot 2^{208}$ bytes) yields a simultaneous peak memory of $M = 2^{205.585} \approx 2^{205.6}$ $128$-bit state blocks, dominated by the universal root table.

\paragraph{Time Complexity.}
The offline build of $\mathcal{T}$ takes $(26/256 + 1.0000) \cdot 2^{208} \approx 2^{208.1}$ encryptions, and the data phase takes $2^{127}$ decryptions plus $2^{127}$ table writes ($2^{128.0}$ encryptions).
Step~2 evaluates $4$ S-boxes per outer slice ($2^{51.0}$ encryptions across $r = 2$ passes).
On each of the $2^{248}$ Blue candidates per pass, Table~\ref{tab:cost13r-skkr} charges all $181$ Blue S-boxes of Steps~3--6, 7, and~9 ($181/256 = 0.7070$ encryptions).
It also charges three table accesses: one $\mathcal{T}[\mathbf{c}]$ read, one $\mathcal{M}[\widehat{\tau}]$ write, and one $\mathcal{B}[\widehat{\tau}]$ write ($3.0000$ encryptions).
Factoring Steps~3--6 outside the innermost $b_{23}$ loop reduces those $181$ S-boxes to $126.2$ amortized S-boxes per candidate ($0.4930$ encryptions).

On the Red side, all $2^{248}$ pairs $(\widehat{\tau}, u_R)$ per pass evaluate the $19$ S-box positions of $U$ ($19/256 = 0.0742$ encryptions) and incur $48/256 = 0.1875$ block reads per candidate from reading $\mathcal{M}[\widehat{\tau}]$ once per $256$ values of $u_R$.
Exactly half of all tuples satisfy $C[0] \equiv 0 \pmod 2$ ($2^{247}$ surviving tuples per pass).
Each surviving tuple performs one $\mathcal{T}_{\mathrm{data}}[C]$ read ($0.5000 \cdot 2^{248}$), five oracle-side forward S-boxes for $Y_1^{\mathrm{data}}[0]$ ($0.0098 \cdot 2^{248}$), and $256 \times 2 = 512$ local $S^{-1}$ lookups across $\mathcal{M}[\widehat{\tau}]$ ($1.0000 \cdot 2^{248}$).
Because each list holds an expected $256$ triples, matching the single byte $Y_1[0]$ produces an expected $256/256 = 1.000$ hit per surviving tuple ($2^{247}$ hits per pass).
Each hit triggers one $\mathcal{B}[\widehat{\tau}][j]$ read ($0.5000 \cdot 2^{248}$) and one full $13$-round check against $(P_{\mathrm{chk}}^{(1)}, C_{\mathrm{chk}}^{(1)})$ ($0.5000 \cdot 2^{248}$).
Only $2^{247}/2^{128} = 2^{119}$ false keys per pass survive to $(P_{\mathrm{chk}}^{(2)}, C_{\mathrm{chk}}^{(2)})$ ($2^{120.0}$ encryptions total).
Summing across $r = 2$ disjoint passes ($D = 2^{127}$ CC, $63.2\%$ success) gives
\begin{align*}
  T_{\mathrm{CC}} &\;=\; 2 \times (0.7070 + 3.0000 + 0.0742 + 0.1875 + 0.5000 \\
    &\qquad\quad + 0.0098 + 1.0000 + 0.5000 + 0.5000) \cdot 2^{248} \\
    &\;=\; 12.9570 \cdot 2^{248} \;\approx\; 2^{251.7}.
\end{align*}

\paragraph{Known-Plaintext Trade-Off.}
The same characteristic converts directly to a known-plaintext attack using $D = 2^{127}$ uniformly random known pairs $(P, C)$ (half the codebook, covering both even and odd $C[0]$) with no oracle queries, plus two confirmation pairs $(P_{\mathrm{chk}}^{(1,2)}, C_{\mathrm{chk}}^{(1,2)})$ (or reserving two pairs from the dataset).
Storing $P[0,5,10,15]$ in a direct-indexed table $\mathcal{T}_{\mathrm{data}}[C]$ with a $1$-bit presence flag requires $2^{126.04}$ state blocks (or $2^{127.3}$ blocks if storing the $16$-byte tag $C$ alongside $P[0,5,10,15]$ in a $2^{127}$-entry hash table), remaining negligible beside $\mathcal{T}$ ($M = 2^{205.6}$ blocks unchanged) and taking $2^{127.0}$ writes once.
In the Red phase, we remove the $C[0]$ parity check in Algorithm~\ref{alg:13r256-skkr} and query $\mathcal{T}_{\mathrm{data}}[C]$ on all $2^{248}$ tuples $(\widehat{\tau}, u_R)$ per pass ($1.0000 \cdot 2^{248}$ encryptions instead of $0.5000 \cdot 2^{248}$).
Because $|\mathcal{D}|/2^{128} = 1/2$, each queried tuple still hits $\mathcal{T}_{\mathrm{data}}$ with probability $1/2$. This leaves the same $2^{247}$ surviving hits per pass, the same downstream work ($Y_1^{\mathrm{data}}[0]$, $S^{-1}$ scan, $\mathcal{B}$ reads, and $P_{\mathrm{chk}}^{(1,2)}$ checks), and $r = 2$ disjoint passes ($\lambda = 0.5$ per pass, $1.0$ combined, $63.2\%$ success after truncation).
Across $r = 2$ passes, total known-plaintext time is
\[
  T_{\mathrm{KP}} \;=\; 2 \times (6.4785 + 0.5000) \cdot 2^{248} \;=\; 13.9570 \cdot 2^{248} \;\approx\; 2^{251.8},
\]
with $D = 2^{127}$ known plaintexts and $M = 2^{205.6}$ state blocks.

\begin{figure}[p]
\hrule
\vspace{3pt}
\algtitle{alg:13r256-skkr}{Single-Key Key-Recovery Attack on 13-Round \AESc{}}
\vspace{2pt}
\hrule
\vspace{3pt}
\begin{footnotesize}
\noindent\textbf{Input:} Decryption oracle $\mathcal{O}_{K^*}^{-1}$ under $K^* \in \{0,1\}^{256}$, two confirmation pairs $(P_{\mathrm{chk}}^{(1,2)}, C_{\mathrm{chk}}^{(1,2)})$.\par
\noindent\textbf{Output:} Secret key $K^*$.\par
\noindent\textbf{Offline (once):} Build the $2^{208}$-entry root table $\mathcal{T}[\mathbf{c}]$ solving~\eqref{eq:13r-1t-root-sys} ($2^{208.1}$ enc., $2^{205.6}$ blocks).\par
\noindent\textbf{Data Phase ($D = 2^{127}$ CC):} Query $\mathcal{O}_{K^*}^{-1}$ on all even-$C[0]$ ciphertexts $C \in \mathcal{C}$ of~\eqref{eq:ct-domain-13r-1t} and store $P[0,5,10,15]$ in $\mathcal{T}_{\mathrm{data}}[C]$.\par
\noindent\textbf{Online Key Recovery ($r = 2$ passes, $c_{\mathrm{pass}} \in \{0, 1\}$, $63.2\%$ success):}
\begin{enumerate}
  \item \textbf{for} $c_{\mathrm{pass}} \in \{0, 1\}$ \textbf{and each} outer slice $f_{\mathrm{free}} \in \F_{2^8}^7$ (with~\eqref{eq:f0-13r-1t} and~\eqref{eq:fs-13r-1t} fixed) \textbf{do}
  \item \quad Execute Step~2 of Table~\ref{tab:blue-eqs-13r-skkr} ($4$ S-boxes) and clear $\mathcal{M}$ and $\mathcal{B}$.
  \item \quad \textbf{for each} outer assignment $\mathbf{b} \setminus \{b_{23}\} \in \F_{2^8}^{23}$ \textbf{do}
  \item \qquad Execute Steps~3--6 of Table~\ref{tab:blue-eqs-13r-skkr} ($55$ S-boxes).
  \item \qquad \textbf{for each} $b_{23} = \gr{Y_7[6]} \in \F_{2^8}$ \textbf{do}
  \item \qquad\quad Execute Step~7 ($14$ S-boxes) to obtain $\mathbf{c} \in \F_{2^8}^{26}$ and query $(x_0, x_1, x_2) \in \mathcal{T}[\mathbf{c}]$ (exp.\ $1$ triple).
  \item \qquad\quad Execute Step~9 ($112$ S-boxes) to obtain $(\widehat{\tau}, \widehat{Z}_2[0], \widehat{Z}_2[7], \widehat{Y}_1[0])$.
  \item \qquad\quad Append $(\widehat{Z}_2[0], \widehat{Z}_2[7], \widehat{Y}_1[0])$ to $\mathcal{M}[\widehat{\tau}]$ and $\mathbf{b}$ to $\mathcal{B}[\widehat{\tau}]$ (capped at $320$ entries).
  \item \quad \textbf{for each} index $\widehat{\tau} \in \F_{2^8}^{23}$ \textbf{do}
  \item \qquad Read $\mathcal{M}[\widehat{\tau}]$ (expected $256$ triples, $48$ state blocks) once for reuse across all $u_R$.
  \item \qquad \textbf{for each} $u_R \in \F_{2^8}$ \textbf{do}
  \item \qquad\quad Evaluate $U$ (Table~\ref{tab:red-eqs-13r-skkr} Part~B, $19$ positions) to obtain $C$. \textbf{if} $C[0]$ is even \textbf{then}
  \item \qquad\qquad Read $P[0,5,10,15] \leftarrow \mathcal{T}_{\mathrm{data}}[C]$, compute $y_R = Y_1^{\mathrm{data}}[0] \xor \widetilde{Y}_1[0]$ ($5$ S-boxes), and scan $\mathcal{M}[\widehat{\tau}]$ via $S^{-1}$.
  \item \qquad\qquad On match at entry $j$, read $\mathbf{b} \leftarrow \mathcal{B}[\widehat{\tau}][j]$, recover $K$ from $(\mathbf{b}, u_R)$, and \textbf{return} $K$ if $E_K(P_{\mathrm{chk}}^{(1,2)}) = C_{\mathrm{chk}}^{(1,2)}$.
\end{enumerate}
\end{footnotesize}
\vspace{1pt}
\hrule
\caption{Blue-first single-key MITM key-recovery procedure for $13$-round \AESc{}.}
\end{figure}

\begin{table}[t]
\centering
\caption{S-box and memory-access accounting for Blue-first $13$-round \AESc{} key recovery ($N_S = 256$, $r = 2$ passes, $63.2\%$ success).}
\label{tab:cost13r-skkr}
\scriptsize
\setlength{\tabcolsep}{1.4pt}
\renewcommand{\arraystretch}{1.13}
\begin{tabular*}{\textwidth}{@{\extracolsep{\fill}}lccccr@{}}
\toprule
Phase & SB & Unit Cost & Count / Pass & CC ($r{=}2$) & KP ($r{=}2$) \\
\midrule
Full $13$-round \AESc{} enc. & $256$ & $1.0000$ & Ref.\ unit & \multicolumn{2}{c@{}}{---} \\
\midrule
Offline $\mathcal{T}$ (eval.\ + wr.) & $26$ & $1.1016$ & Once ($2^{208}$) & $2^{208.1}$ & $2^{208.1}$ \\
$\mathcal{T}_{\mathrm{data}}$ (q.+wr.\ / wr.) & $256$/--- & $2.0$/$1.0$ & Once ($2^{127}$) & $2^{128.0}$ & $2^{127.0}$ \\
Outer slice (Step~2) & $4$ & $0.0156$ & $2^{56}$ & $2^{51.0}$ & $2^{51.0}$ \\
Blue (Steps~3--6, 7, 9)$^{\mathrm{a}}$ & $181$ & $0.7070$ & $2^{248}$ & $1.4141{\cdot}2^{248}$ & $1.4141{\cdot}2^{248}$ \\
Blue tbl.\ ($\mathcal{T},\mathcal{M},\mathcal{B}$) & --- & $3.0000$ & $2^{248}$ & $6.0000{\cdot}2^{248}$ & $6.0000{\cdot}2^{248}$ \\
Red $U$ (all $256$ $u_R$) & $19$ & $0.0742$ & $2^{248}$ & $0.1484{\cdot}2^{248}$ & $0.1484{\cdot}2^{248}$ \\
List rd.\ ($\mathcal{M}[\widehat{\tau}]$, 48 blk./$256$) & --- & $0.1875$ & $2^{248}$ & $0.3750{\cdot}2^{248}$ & $0.3750{\cdot}2^{248}$ \\
Data rd.\ ($\mathcal{T}_{\mathrm{data}}[C]$)$^{\mathrm{b}}$ & --- & $1.0000$ & $2^{247}$/$2^{248}$ & $1.0000{\cdot}2^{248}$ & $2.0000{\cdot}2^{248}$ \\
Oracle $Y_1^{\mathrm{data}}[0]$ (hits) & $5$ & $0.0195$ & $2^{247}$ & $0.0195{\cdot}2^{248}$ & $0.0195{\cdot}2^{248}$ \\
In-list $S^{-1}$ ($256{\times}2$ reads) & $512$ & $2.0000$ & $2^{247}$ & $2.0000{\cdot}2^{248}$ & $2.0000{\cdot}2^{248}$ \\
Seed rd.\ ($\mathcal{B}[\widehat{\tau}][j]$) & --- & $1.0000$ & $2^{247}$ & $1.0000{\cdot}2^{248}$ & $1.0000{\cdot}2^{248}$ \\
Check ($P_{\mathrm{chk}}^{(1)}$) & $256$ & $1.0000$ & $2^{247}$ & $1.0000{\cdot}2^{248}$ & $1.0000{\cdot}2^{248}$ \\
Confirm ($P_{\mathrm{chk}}^{(2)}$) & $256$ & $1.0000$ & $2^{119}$ & $2^{120.0}$ & $2^{120.0}$ \\
\midrule
\textbf{Total ($r{=}2$, $63.2\%$)} & --- & --- & --- & $\mathbf{2^{251.7}}$ & $\mathbf{2^{251.8}}$ \\
\bottomrule
\end{tabular*}\par\vspace{2pt}
\noindent\parbox{\textwidth}{
\scriptsize $^{\mathrm{a}}$Without factoring Steps~3--6 outside the innermost $b_{23}$ loop ($0.4930$ if factored). $^{\mathrm{b}}$CC checks even $C[0]$ before reading ($2^{247}$ reads/pass); KP queries all $2^{248}$ tuples/pass ($2^{247}$ expected hits). Per Sect.~\ref{sec:notation}, random entry accesses to $\mathcal{T}, \mathcal{M}, \mathcal{B}, \mathcal{T}_{\mathrm{data}}$ cost $1.0000$ enc., reading $\mathcal{M}[\widehat{\tau}]$ costs $48/256$ block reads, and local $S^{-1}$ lookups cost $1/256$. Totals: $12.9570 \cdot 2^{248} \approx 2^{251.7}$ (CC) and $13.9570 \cdot 2^{248} \approx 2^{251.8}$ (KP). Peak memory: $M = 2^{205.6}$ blocks ($\mathcal{T}$: $2^{205.6}$, online $\mathcal{M},\mathcal{B}$: $2^{193.1}$, $\mathcal{T}_{\mathrm{data}}$: $2^{125.0}$ CC / $2^{126.0}$ KP).}
\end{table}

\clearpage
\section{Key-Recovery Attacks on 12-Round \AESc{}}
\label{sec:aes256-12r-skkr}

This section extends the additive-split MITM framework to single-key key recovery on $12$-round \AESc{}, giving two complementary attacks.
Both attacks share one unified characteristic, one nonlinear Red relation, and one matching byte, trading plaintext-space constraints against the dimension of the universal precomputed root table.

\subsection{MITM Characteristic}
\label{sec:aes256-12r-skkr-trail}

\begin{figure}[p]
\centering
\resizebox{!}{0.76\textheight}{%
\includegraphics{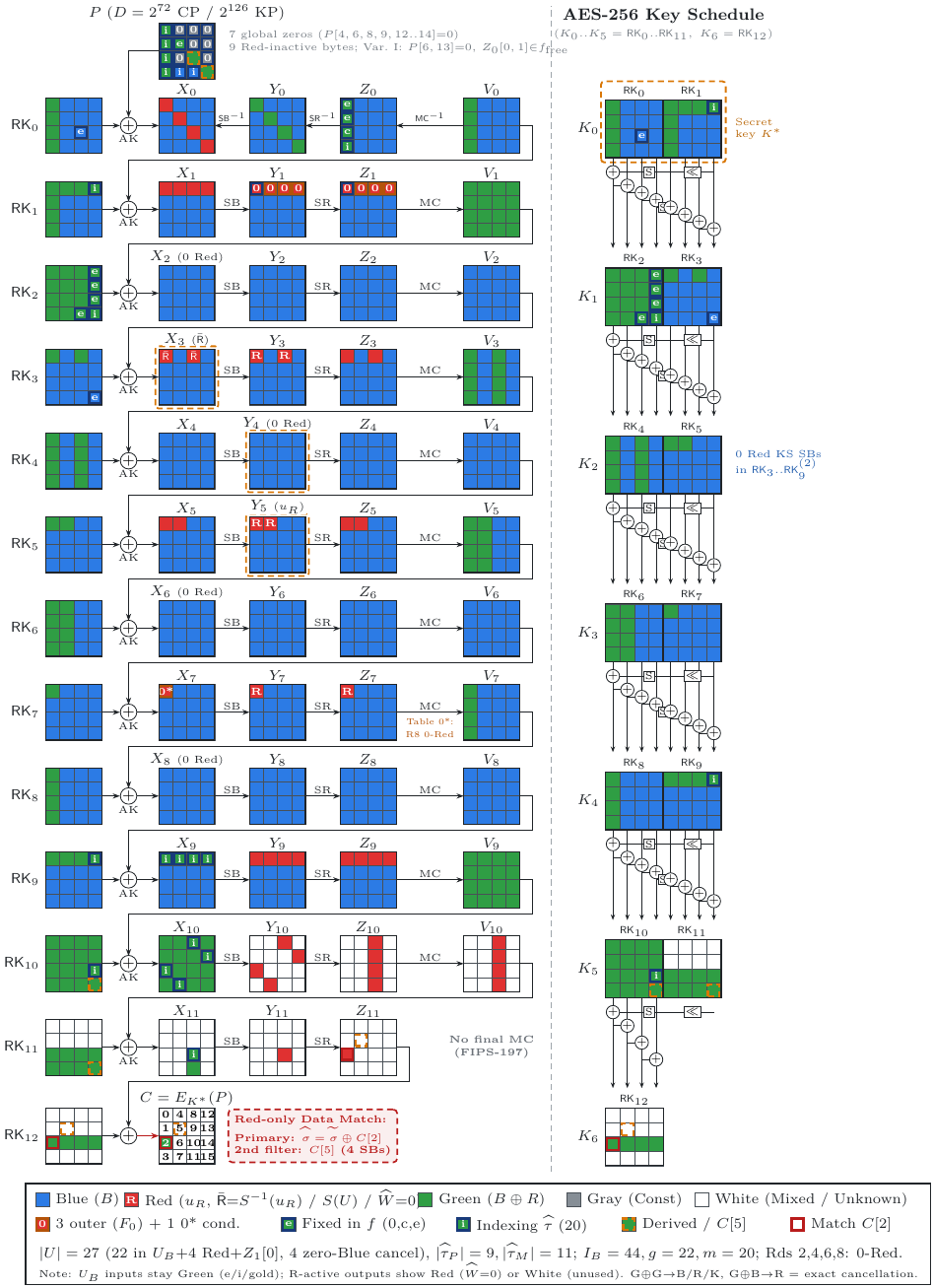}%
}
\caption{Single-key MITM characteristic for $12$-round \AESc{} starting from $(X_3, Y_4, Y_5)$ with Red-inactive plaintext positions, primary matching at $C[2]$, and secondary filter at $C[5]$.}
\label{fig:trail12r-skkr}
\end{figure}

Fig.~\ref{fig:trail12r-skkr} depicts the $12$-round single-key MITM characteristic starting from the three-round bijective initial structure $(X_3, Y_4, Y_5) \in \F_{2^8}^{48}$.
Every assignment to $(X_3, Y_4, Y_5)$ bijectively determines a plaintext--key pair $(P, K) \in \F_{2^8}^{48}$: computing
\begin{align}
  \RK_4 &= \MC(\SR(\SB(X_3))) \xor \ISB(Y_4), \label{eq:dis3-12r-rk4}\\
  \RK_5 &= \MC(\SR(Y_4)) \xor \ISB(Y_5) \label{eq:dis3-12r-rk5}
\end{align}
yields two consecutive round keys that expand bidirectionally to $\RK_0..\RK_{12}$.
Decrypting $X_3$ backward through Rounds~$2$--$0$ recovers $P = X_0 \xor \RK_0$, and encrypting $Y_5$ forward through Rounds~$5$--$11$ produces $C = Z_{11} \xor \RK_{12}$.

Across Rounds~$3$ and~$5$, four starting bytes follow a single-byte nonlinear Red relation with zero Blue part:
\begin{equation}
  X_3[0] = X_3[8] = S^{-1}(u_R), \qquad
  Y_5[0] = Y_5[4] = u_R, \qquad u_R \in \F_{2^8},
  \label{eq:curve12r-skkr}
\end{equation}
leaving $I_B = 48 - 4 = 44$ free Blue starting bytes $\mathbf{x} \in \F_{2^8}^{44}$.
Let $v(u_R) := (\hex{02}\,u_R, u_R, u_R, \hex{03}\,u_R)^\top$ denote the \MC{} image of $(u_R, 0, 0, 0)^\top$, and let $e_0(u_R) := (S^{-1}(u_R), 0, 0, 0)^\top$.
Under~\eqref{eq:hat-split}, relation~\eqref{eq:curve12r-skkr} together with four zero-Blue state conditions cancels four alternating middle rounds ($2$, $4$, $6$, and~$8$) to zero Red activity, leaves nine plaintext bytes Red-inactive, and needs zero key-schedule cancellation conditions:
\begin{enumerate}
  \item \textbf{Complete cancellation of Rounds~$4$, $2$, and~$6$ with a $27$-word S-box-free key channel.}
  Because $Y_4$ carries zero Red bytes, Round~$4$ is completely Red-inactive ($\widetilde{X}_4 = \widetilde{Y}_4 = \widetilde{Z}_4 = \widetilde{V}_4 = 0$).
  By~\eqref{eq:dis3-12r-rk4}--\eqref{eq:dis3-12r-rk5}, $Y_3[0,8] = u_R$ and $X_5[0,4] = S^{-1}(u_R)$ induce $\widetilde{\RK}_4^{(0)} = \widetilde{\RK}_4^{(2)} = v(u_R)$ and $\widetilde{\RK}_5^{(0)} = \widetilde{\RK}_5^{(1)} = e_0(u_R)$, with all other columns zero.
  Backward key expansion bypasses $\SW$ because $\widetilde{\RK}_4^{(3)} = 0$, giving $\widetilde{\RK}_3^{(0)} = \widetilde{\RK}_3^{(2)} = e_0(u_R)$ ($\widetilde{\RK}_3^{(1,3)} = 0$) and $\widetilde{\RK}_2^{(0..3)} = v(u_R)$.
  Hence $\widetilde{\RK}_3$ cancels $\widetilde{X}_3[0,8] = S^{-1}(u_R)$ identically, making Round~$2$ completely Red-inactive ($\widetilde{X}_2 = \widetilde{Y}_2 = \widetilde{Z}_2 = \widetilde{V}_2 = 0$).
  Forward key expansion bypasses $\SW$ because $\widetilde{\RK}_5^{(3)} = 0$, giving $\widetilde{\RK}_6^{(0)} = \widetilde{\RK}_6^{(1)} = v(u_R)$ ($\widetilde{\RK}_6^{(2,3)} = 0$), which cancels $\widetilde{V}_5^{(0,1)} = v(u_R)$ and makes Round~$6$ completely Red-inactive.
  Continuing forward gives $\widetilde{\RK}_7^{(0)} = e_0(u_R)$, $\widetilde{\RK}_8^{(0)} = v(u_R)$, and $\widetilde{\RK}_9^{(0..3)} = e_0(u_R)$, so all $27$ consecutive words from $\RK_3^{(0)}$ through $\RK_9^{(2)}$ cross zero Red-active S-boxes.

  \item \textbf{Three outer zero-Blue conditions isolating Red in Column~$0$ of Round~$0$.}
  Since Round~$2$ is Red-inactive and $\widetilde{\RK}_2^{(0..3)} = v(u_R)$, inverting $\MC$ in Round~$1$ gives $\widetilde{Z}_1[4c] = u_R$ for $c \in \{0..3\}$ and zero elsewhere.
  Fixing the three outer zero-Blue conditions
  \begin{equation}
    F_0 \;=\; \bigl\{\lk{\widehat{Z}_1[4]},\, \lk{\widehat{Z}_1[8]},\, \lk{\widehat{Z}_1[12]}\bigr\} \;=\; 0^3
    \label{eq:f0-12r-skkr}
  \end{equation}
  forces $Z_1[4,8,12] = Y_1[4,8,12] = u_R$ and $X_1[4,8,12] = S^{-1}(u_R)$.
  Backward expansion gives $\widetilde{\RK}_1^{(1..3)} = e_0(u_R)$, canceling $\widetilde{X}_1[4,8,12]$ identically and leaving $\widetilde{V}_0[4..15] = 0$.
  Only Column~$0$ of $V_0$ and $Z_0$ carries Red activity, propagating via $\ISR$ to $X_0[0,5,10,15]$.
  Meanwhile $\widetilde{\RK}_0^{(1..3)} = 0$ and $\widetilde{\RK}_0^{(0)} = (\hex{02}\,u_R, u_R, u_R, \hex{03}\,u_R \xor S(\RK_1[12]))^\top$, so the nine plaintext bytes $P[4,6..9,11..14]$ are Red-inactive ($\widetilde{P}[i] = 0$).

  \item \textbf{Table-enforced fourth condition canceling Round~$8$.}
  From Round~$6$, Red enters Round~$7$ solely at $X_7[0]$ with $\widetilde{X}_7[0] = \widetilde{\RK}_7[0] = S^{-1}(u_R)$.
  Enforcing the fourth zero-Blue condition $F_{\mathrm{tbl}} = \{\lk{\widehat{X}_7[0]}\} = \{0\}$ via a key-independent precomputed root table sets $X_7[0] = S^{-1}(u_R)$ and $Y_7[0] = u_R$, so $\widetilde{V}_7^{(0)} = v(u_R) = \widetilde{\RK}_8^{(0)}$ cancels Round~$8$ completely.
  Round~$9$ therefore enters with only row~$0$ active ($\widetilde{X}_9[0,4,8,12] = S^{-1}(u_R)$).
  Together,~\eqref{eq:curve12r-skkr}, \eqref{eq:f0-12r-skkr}, and $\lk{\widehat{X}_7[0]} = 0$ are equivalent to the eight-byte equality
  \begin{equation}
    Y_1[4] = Y_1[8] = Y_1[12] = Y_3[0] = Y_3[8] = Y_5[0] = Y_5[4] = Y_7[0] = u_R.
    \label{eq:8byte-eq-12r}
  \end{equation}

  \item \textbf{Final-round matching at $C[2]$ and four-S-box filter at $C[5]$.}
  From Round~$9$, the four row-$0$ bytes $X_9[0,4,8,12]$ feed the four Round-$10$ bytes $X_{10}[2,7,8,13]$ of Column~$2$ ($V_{10}[8..11]$), and $V_{10}[10]$ feeds $X_{11}[10] \xrightarrow{\SB} Y_{11}[10] = Z_{11}[2]$.
  Because $Z_{11}[2] = S(X_{11}[10])$ is the output of a Red-active S-box ($\widehat{Z}_{11}[2] = 0$), ciphertext byte $C[2] = Z_{11}[2] \xor \RK_{12}[2]$ separates via~\eqref{eq:hat-split} into
  \begin{equation}
    \widehat{\sigma}_{256}^{\mathrm{KR}} \;=\; \widehat{\RK}_{12}[2], \qquad
    \widetilde{\sigma}_{256}^{\mathrm{KR}} \;=\; \widetilde{Y}_{11}[10] \xor \widetilde{\RK}_{12}[2], \qquad
    \widehat{\sigma}_{256}^{\mathrm{KR}} \;=\; \widetilde{\sigma}_{256}^{\mathrm{KR}} \xor C[2].
    \label{eq:match12r-skkr}
  \end{equation}
  Furthermore, $V_{10}[9]$ shares Round-$10$ Column~$2$ with $V_{10}[10]$, so its Red part $\widetilde{V}_{10}[9]$ comes free during forward matching and enables an exact four-S-box secondary filter on $C[5] = Y_{11}[9] \xor \RK_{12}[5]$ (Tables~\ref{tab:red-eqs-12r-skkr} and~\ref{tab:red-eqs-12r-kp}).
\end{enumerate}

In total, $|U| = 27$ Red-active S-boxes contribute to reconstructing $P$ and evaluating~\eqref{eq:match12r-skkr}.
These comprise $4$ pure-Red starting S-boxes ($X_3[0,8]$, $Y_5[0,4]$, while the four zero-Blue S-boxes $Z_1[4,8,12]$ and $X_7[0]$ cancel analytically), the globally zeroed byte $\gy{\widehat{Z}_1[0]} = 0$ (which also cancels $S^{-1}(u_R)$ analytically), and $22$ evaluated S-boxes in $U_B$:
\begin{align}
  U_B = \bigl\{&\RK_2[12..15],\, \RK_1[12],\, Z_0[0..3],\, \RK_9[12],\, \RK_{10}[14,15], \nonumber\\
               &\RK_{11}[15],\, X_9[0,4,8,12],\, X_{10}[2,7,8,13],\, X_{11}[10]\bigr\}.
  \label{eq:ub-12r-skkr}
\end{align}
Three additional Red-active S-boxes ($\RK_{10}[13]$, $\RK_{11}[14]$, and $X_{11}[9]$, together with $\RK_{10}[14] \in U_B$) are evaluated solely on one-byte hits for the secondary $C[5]$ filter.
No S-box canceled by the zero-Blue conditions feeds into any constrained byte, and the Blue phase never accesses $\mathcal{O}_{K^*}$ or the data table.

\paragraph{Full-Key Coverage and Complementary Bases.}
Both attacks globally fix $F_0$ of~\eqref{eq:f0-12r-skkr}, $\gy{\widehat{Z}_1[0]} = 0$ (canceling $S^{-1}(u_R)$ analytically in $\widetilde{V}_0[0]$), and $F_{\mathrm{tbl}} = \{\lk{\widehat{X}_7[0]}\} = \{0\}$. No key-schedule byte lies inside $F_0 \cup F_P \cup F_S \cup F_{\mathrm{tbl}}$.
In Variant~I (Sect.~\ref{sec:aes256-12r-cp}), fixing seven Red-inactive plaintext bytes $F_P = \{\gy{P[4,6,8,9,12..14]}\} = 0^7$ and pass byte $\gy{\widehat{Z}_0[2]} = c_{\mathrm{pass}}$ leaves $9$ free outer bytes $f_{\mathrm{free}}$ and $22$ guessed Blue bytes with a $26$-byte universal root table $\mathcal{T}$.
Because the $13$ global and table-enforced constraints impose no pure-key relation, the $2^{72}$ slices and $2^{176}$ Blue guesses test $2^{256}$ pairs per pass, achieving $1 - e^{-1} \approx 63.2\%$ success in $r = 1$ pass at $D = 2^{72}$ chosen plaintexts.
In Variant~II (Sect.~\ref{sec:aes256-12r-kp}), relaxing $P[6,13]$ into the indexing vector and instead fixing $\gy{\widehat{Z}_0[0,1]} = 0^2$ alongside $\gy{\widehat{Z}_0[2]} = c_{\mathrm{pass}}$ leaves $8$ free outer bytes $f_{\mathrm{free}}$ and $23$ guessed Blue bytes.
This compresses the universal root table from $26$ bytes down to $22$ bytes ($2^{31.5}\times$ smaller total memory).
Filtering $D = 2^{126}$ known plaintexts to the $2^{88}$-plaintext subspace $P[4,8,9,12,14] = 0^5$ retains $2^{86}$ expected pairs ($p_{\mathrm{KP}} = 1/4$). Running $r = 4$ disjoint passes over $c_{\mathrm{pass}} \in \{0..3\}$ reuses this dataset for $1 - e^{-4 p_{\mathrm{KP}}} \approx 63.2\%$ success.
Querying all $D = 2^{88}$ plaintexts in this subspace directly also gives a single-pass ($r = 1$) chosen-plaintext mode on the same $22$-byte root table.

\subsection{Low-Data Chosen-Plaintext Attack}
\label{sec:aes256-12r-cp}

\paragraph{Guess-and-Determine Enumeration.}
Variant~I globally fixes $12$ bytes alongside $F_{\mathrm{tbl}} = \{\lk{\widehat{X}_7[0]}\} = \{0\}$:
\begin{align}
  F_0 &= \bigl\{\lk{\widehat{Z}_1[4]},\, \lk{\widehat{Z}_1[8]},\, \lk{\widehat{Z}_1[12]}\bigr\} = 0^3, \qquad
  F_S = \bigl\{\gy{\widehat{Z}_0[2]} = c_{\mathrm{pass}},\, \gy{\widehat{Z}_1[0]} = 0\bigr\}, \nonumber\\
  F_P &= \bigl\{\gy{P[4]},\, \gy{P[6]},\, \gy{P[8]},\, \gy{P[9]},\, \gy{P[12]},\, \gy{P[13]},\, \gy{P[14]}\bigr\} = 0^7,
  \label{eq:global-pin-12r}
\end{align}
confining every accessed plaintext across all outer slices, Blue guesses, and $u_R \in \F_{2^8}$ to the $72$-bit subspace
\begin{equation}
  \mathcal{P}_{\mathrm{CP}} \;=\; \bigl\{P \in \F_{2^8}^{16} : P[4,6,8,9,12..14] = 0^7\bigr\},
  \qquad |\mathcal{P}_{\mathrm{CP}}| = 2^{72}.
  \label{eq:pt-subspace-12r}
\end{equation}
The remaining $32$ bytes of the $44$-byte Blue basis partition into $9$ free outer fixed bytes $f_{\mathrm{free}}$, $g = 22$ guessed Blue bytes $\mathbf{b} = (b_0,\dots,b_{21})$ (with $b_{21} = \gr{\widehat{V}_3[0]}$ innermost), and $1$ table-solved Blue byte $x := Y_4[3]$ enforcing $F_{\mathrm{tbl}}$.
The $m = 20$ indexing bytes split cleanly into $\widehat{\tau} = (\widehat{\tau}_P, \widehat{\tau}_M) \in \F_{2^8}^9 \times \F_{2^8}^{11}$:
\begin{align}
  f_{\mathrm{free}} &= \bigl\{\gy{\widehat{P}[5]},\, \gy{\widehat{Z}_0[0,1]},\, \gy{\RK_0[10]},\, \gy{\widehat{\RK}_2[11..14]},\, \gy{\RK_3[15]}\bigr\}, \nonumber\\
  \mathbf{b} &= \bigl(\gr{X_0[1,8,13]},\, \gr{\RK_0[6]},\, \gr{X_1[7,15]},\, \gr{Z_1[7,10]},\, \gr{\widehat{V}_1[0,2,14,15]}, \nonumber\\
             &\qquad \gr{X_2[0,12]},\, \gr{Z_2[1,8,13]},\, \gr{\widehat{\RK}_2[10]},\, \gr{X_3[2,12]},\, \gr{Y_3[11]},\, \gr{\widehat{V}_3[0]}\bigr), \label{eq:12r-skkr-seeds}\\
  \widehat{\tau}_P &= \bigl(\rd{\widehat{P}[0..3]},\, \rd{P[7,11]},\, \rd{\widehat{\RK}_2[15]},\, \rd{\widehat{\RK}_1[12]},\, \rd{\widehat{Z}_0[3]}\bigr), \nonumber\\
  \widehat{\tau}_M &= \bigl(\rd{\widehat{\RK}_9[12]},\, \rd{\widehat{\RK}_{10}[14]},\, \rd{\widehat{X}_9[0,4,8,12]},\, \rd{\widehat{X}_{10}[2,7,8,13]},\, \rd{\widehat{X}_{11}[10]}\bigr). \nonumber
\end{align}
Because $g - |\widehat{\tau}_P| = 22 - 9 = 13$ bytes and $(f, \widehat{\tau}_P, u_R)$ reconstructs all $16$ bytes of $P$ without touching $\widehat{\tau}_M$, the Red phase probes the data table on only $2^{80}$ tuples per slice before expanding $\widehat{\tau}_M$.
Dropping the Red-active S-box outputs $\widehat{S(\RK_9[12])} = 0$ and $\widehat{\SW(\RK_{10}^{(3)})} = 0$ directly supplies the Blue key-schedule shortcuts $\widehat{\RK}_{10}[15] = \rd{\widehat{\RK}_2[15]}$ and $\widehat{\RK}_{11}^{(3)} = \RK_3^{(3)}$, so $\widehat{\RK}_{11}[15] = \gy{\RK_3[15]}$ is already known in the outer slice.
Likewise, $\widehat{X}_0[5,10,15] = 0$ gives $\widehat{P}[10] = \gy{\RK_0[10]}$, $\RK_0[5] = \gy{\widehat{P}[5]}$, and $\widehat{P}[15] = \RK_0[15] = \gy{\widehat{\RK}_2[11]} \xor \rd{\widehat{\RK}_2[15]}$.

\paragraph{Cross-Round Linear Eliminations.}
Step~2 resolves the outer slice ($1$ S-box, $S(\gy{\RK_3[15]})$), and Step~3 closes local propagation and single-column MDS on Rounds~$0$--$2$ ($27$ S-boxes).
Before Step~8, six column-difference identities cancel $\RK_1$, $\RK_3$, and $\RK_5$ directly in the Blue part. They follow from $\widehat{\RK}_3^{(0)} \xor \widehat{\RK}_1^{(0)} = 0$, $\RK_3^{(1)} \xor \widehat{\RK}_3^{(0)} = \widehat{\RK}_1^{(1)}$, $\widehat{\RK}_3^{(2)} \xor \widehat{\RK}_3^{(0)} = \widehat{\RK}_1^{(2)} \xor \widehat{\RK}_1^{(1)}$, $\widehat{\RK}_3^{(2)} \xor \widehat{\RK}_1^{(3)} = \RK_3^{(3)}$, and $\widehat{\RK}_5^{(0)} \xor \widehat{\RK}_3^{(0)} = \SW(\RK_4^{(3)})$:
\begin{align}
  \Delta^{(A)} &:= V_2^{(0)} \xor \widehat{V}_0^{(0)} = \widehat{X}_3^{(0)} \xor \widehat{X}_1^{(0)}, \nonumber\\
  \Delta^{(B)} &:= V_2^{(1)} \xor V_2^{(0)} \xor V_0^{(1)} = X_3^{(1)} \xor \widehat{X}_3^{(0)} \xor X_1^{(1)}, \nonumber\\
  \Delta^{(C)} &:= V_2^{(2)} \xor V_2^{(0)} \xor V_0^{(2)} \xor V_0^{(1)} = \widehat{X}_3^{(2)} \xor \widehat{X}_3^{(0)} \xor X_1^{(2)} \xor X_1^{(1)}, \nonumber\\
  \Delta^{(D)} &:= V_2^{(2)} \xor V_0^{(3)} = \widehat{X}_3^{(2)} \xor X_1^{(3)} \xor \RK_3^{(3)}, \label{eq:dAF-12r}\\
  \Delta^{(E)} &:= V_4^{(0)} \xor V_2^{(0)} = \widehat{X}_5^{(0)} \xor \widehat{X}_3^{(0)} \xor \SW(\RK_4^{(3)}), \nonumber\\
  \Delta^{(F)} &:= V_4^{(1)} \xor V_2^{(1)} \xor V_2^{(0)} = \widehat{X}_5^{(1)} \xor X_3^{(1)} \xor \widehat{X}_3^{(0)} \xor \SW(\RK_4^{(3)}). \nonumber
\end{align}
Write $\zeta^{(J)} := \IMC(\Delta^{(J)})$ for $J \in \{A,\dots,F\}$.
In the outer $\mathbf{b}\setminus\{b_{21}\}$ loop (Steps~4--6), three $4$-of-$8$ MDS inversions resolve $\Delta^{(A)}$, $\Delta^{(C)}$, and $\Delta^{(D)}$ sequentially:
\begin{itemize}
  \item \emph{Step~4 ($\Delta^{(A)}$):} Knowing $\zeta^{(A)}_{0,1}$ and $\Delta^{(A)}_{0,2}$ (with $\Delta^{(A)}_0 = 0$) yields
  \begin{align}
    \Delta^{(A)}_1 &= \hex{0d}\,\zeta^{(A)}_0 \xor \hex{09}\,\zeta^{(A)}_1 \xor \hex{02}\,\Delta^{(A)}_2, \quad
    \zeta^{(A)}_2 = \hex{07}\,\zeta^{(A)}_0 \xor \hex{04}\,\zeta^{(A)}_1 \xor \Delta^{(A)}_2, \nonumber\\
    \Delta^{(A)}_3 &= \hex{0e}\,\zeta^{(A)}_0 \xor \hex{0b}\,\zeta^{(A)}_1 \xor \hex{03}\,\Delta^{(A)}_2, \label{eq:dA-12r}
  \end{align}
  deducing $\bl{\mathbf{X_3[1,3]}}$ and $Z_2[2]$ ($8$ S-boxes with local closure).
  \item \emph{Step~5 ($\Delta^{(C)}$):} Knowing $\zeta^{(C)}_{0,1}$ and $\Delta^{(C)}_{0,3}$ (with $\Delta^{(C)}_0 = 0$) gives
  \begin{align}
    \zeta^{(C)}_2 &= \hex{f4}\,\zeta^{(C)}_0 \xor \hex{f4}\,\zeta^{(C)}_1 \xor \hex{f6}\,\Delta^{(C)}_3, \quad
    \Delta^{(C)}_2 = \hex{f3}\,\zeta^{(C)}_0 \xor \hex{f0}\,\zeta^{(C)}_1 \xor \hex{f6}\,\Delta^{(C)}_3, \nonumber\\
    \Delta^{(C)}_1 &= \hex{03}\,\zeta^{(C)}_0 \xor \zeta^{(C)}_1 \xor \hex{02}\,\zeta^{(C)}_2, \label{eq:dC-12r}
  \end{align}
  deducing $Z_0[10]$ and $\bl{\mathbf{X_3[10]}}$ ($2$ S-boxes).
  \item \emph{Step~6 ($\Delta^{(D)}$):} Knowing $\zeta^{(D)}_{0..2}$ and $\Delta^{(D)}_3 = X_3[11] \xor \gr{X_1[15]} \xor \gy{\RK_3[15]}$ gives
  \begin{align}
    \Delta^{(D)}_0 &= \hex{8e}\,\zeta^{(D)}_0 \xor \hex{8e}\,\zeta^{(D)}_1 \xor \hex{8c}\,\zeta^{(D)}_2 \xor \hex{8d}\,\Delta^{(D)}_3, \nonumber\\
    \Delta^{(D)}_1 &= \hex{03}\,\zeta^{(D)}_0 \xor \zeta^{(D)}_1 \xor \hex{02}\,\zeta^{(D)}_2 \xor \Delta^{(D)}_0, \label{eq:dD-12r}\\
    \Delta^{(D)}_2 &= \hex{07}\,\zeta^{(D)}_0 \xor \hex{04}\,\zeta^{(D)}_1 \xor \zeta^{(D)}_2 \xor \hex{03}\,\Delta^{(D)}_0, \nonumber
  \end{align}
  so $\RK_3[12] = \Delta^{(D)}_0$ unlocks Round-$2$ Column~$3$ and Round-$1$ Column~$1$ ($\bl{\mathbf{X_3[15]}}$ and $X_1[9]$).
  Then $\Delta^{(C)}_1$ yields $\bl{\mathbf{X_3[9]}}$ and $\Delta^{(D)}_{1,2}$ yield $\RK_3[13,14]$ and $\bl{\mathbf{X_3[13,14]}}$ ($13$ S-boxes).
\end{itemize}

Entering the innermost $b_{21} = \gr{\widehat{V}_3[0]}$ loop (Step~7), local propagation on Round~$3$ Column~$0$ gives $Y_3[5] = \hex{f6}\,(Y_3[10] \xor Y_3[15] \xor \gr{\widehat{V}_3[0]})$, $\bl{\mathbf{X_3[5]}}$, and $\bl{\mathbf{Y_4[0..2]}}$ ($4$ S-boxes).
Next, $\Delta^{(B)}$ knows $\zeta^{(B)}_{0..2}$ and $\Delta^{(B)}_1 = X_3[5] \xor X_3[1] \xor X_1[5]$, yielding
\begin{align}
  \Delta^{(B)}_0 &= \hex{03}\,\zeta^{(B)}_0 \xor \zeta^{(B)}_1 \xor \hex{02}\,\zeta^{(B)}_2 \xor \Delta^{(B)}_1, \nonumber\\
  \Delta^{(B)}_2 &= \hex{02}\,\zeta^{(B)}_0 \xor \hex{07}\,\zeta^{(B)}_1 \xor \hex{07}\,\zeta^{(B)}_2 \xor \hex{03}\,\Delta^{(B)}_1, \label{eq:dB-12r}\\
  \Delta^{(B)}_3 &= \zeta^{(B)}_0 \xor \hex{05}\,\zeta^{(B)}_1 \xor \hex{07}\,\zeta^{(B)}_2 \xor \hex{02}\,\Delta^{(B)}_1, \nonumber
\end{align}
which resolves $\bl{\mathbf{X_3[4,6,7]}}$, all of $V_3$, $\bl{\mathbf{Y_4[4..6,8..10,12..14]}}$, and $S(\RK_4[12..14])$ ($12$ S-boxes).
Both $\Delta^{(E)}$ and $\Delta^{(F)}$ know $\zeta^{(J)}_{0..2}$ and $\Delta^{(J)}_0$ (with $\Delta^{(E)}_0 = S(\RK_4[12])$ and $\Delta^{(F)}_0 = X_3[4] \xor S(\RK_4[12])$), so the same $4$-of-$8$ inversion
\begin{align}
  \Delta^{(J)}_1 &= \hex{03}\,\zeta^{(J)}_0 \xor \zeta^{(J)}_1 \xor \hex{02}\,\zeta^{(J)}_2 \xor \Delta^{(J)}_0, \nonumber\\
  \Delta^{(J)}_2 &= \hex{07}\,\zeta^{(J)}_0 \xor \hex{04}\,\zeta^{(J)}_1 \xor \zeta^{(J)}_2 \xor \hex{03}\,\Delta^{(J)}_0, \label{eq:dEF-12r}\\
  \zeta^{(J)}_3 &= \hex{02}\,\zeta^{(J)}_0 \xor \hex{03}\,\zeta^{(J)}_1 \xor \zeta^{(J)}_2 \xor \Delta^{(J)}_0, \nonumber\\
  \Delta^{(J)}_3 &= \hex{03}\,\zeta^{(J)}_0 \xor \zeta^{(J)}_1 \xor \zeta^{(J)}_2 \xor \hex{02}\,\zeta^{(J)}_3 \nonumber
\end{align}
for $J \in \{E, F\}$ yields $\bl{\mathbf{Y_5[1,2,5,6]}}$ ($4$ S-boxes, completing $30/44$ starting bytes) together with $(\zeta^{(E,F)}_3, \Delta^{(E,F)}_3)$ entering the root-table parameters.

\paragraph{Precomputed 26-Byte Root Table.}
Tracing the remaining unknown $x := Y_4[3]$ forward from $(f, \mathbf{b})$ to $\lk{\widehat{X}_7[0]} = V_6[0] \xor \widehat{\RK}_7[0]$ crosses \emph{exactly $27$} pure-Blue S-boxes, setting $u := x \xor e_8$:
{\scriptsize
\begin{alignat}{2}
  e_1 &= S^{-1}(x) = X_4[3], &\;
  e_2 &= S(e_1 \xor c_2) = Z_2[7], \nonumber\\
  e_3 &= S^{-1}(x \xor e_2 \xor c_3) = X_4[15], &\;
  e_4 &= S(e_3 \xor c_4) = S(\RK_4[15]), \nonumber\\
  e_5 &= S^{-1}(x \xor e_2 \xor c_5) = X_2[15], &\;
  e_6 &= S(e_4 \xor c_6) = Y_5[7], \nonumber\\
  e_7 &= S(e_4 \xor c_7) = Y_5[3], &\;
  e_8 &= S(e_1 \xor e_3 \xor e_5 \xor c_8) = Z_2[11], \nonumber\\
  e_9 &= S(e_3 \xor e_5 \xor c_9) = Y_4[11], &\;
  e_{10} &= S(e_3 \xor e_5 \xor c_{10}) = Y_4[7], \nonumber\\
  e_{11} &= S(\hex{02}\,u \xor e_4 \xor c_{11}) = S(\RK_5[15]), &\;
  e_{12} &= S(\hex{02}\,(u \xor e_9) \xor e_4 \xor c_{12}) = Y_5[15], \nonumber\\
  e_{13} &= S(\hex{03}\,u \xor c_{13}) = S(\RK_5[14]), &\;
  e_{14} &= S(\hex{03}\,(u \xor e_9) \xor c_{14}) = Y_5[14], \nonumber\\
  e_{15} &= S(u \xor c_{15}) = S(\RK_5[13]), &\;
  e_{16} &= S(u \xor e_9 \xor c_{16}) = Y_5[13], \nonumber\\
  e_{17} &= S(u \xor c_{17}) = S(\RK_5[12]), &\;
  e_{18} &= S(u \xor e_9 \xor c_{18}) = Y_5[12], \nonumber\\
  e_{19} &= S(\hex{02}\,(u \xor e_{10}) \xor e_4 \xor c_{19}) = Y_5[11], &\;
  e_{20} &= S(\hex{03}\,(u \xor e_{10}) \xor c_{20}) = Y_5[10], \nonumber\\
  e_{21} &= S(u \xor e_{10} \xor c_{21}) = Y_5[9], &\;
  e_{22} &= S(u \xor e_{10} \xor c_{22}) = Y_5[8], \nonumber\\
  e_{26} &= S(e_{12} \xor e_{15} \xor e_{20} \xor c_{26}) = Y_6[0], &\;
  e_{27} &= S(e_{15} \xor c_{27}) = S(\RK_6[12]), \nonumber\\
  e_{23} &= \mathrlap{S(e_1 \xor e_3 \xor e_{17} \xor \hex{03}\,e_{18} \xor \hex{02}\,e_{19} \xor c_{23}) = Y_6[15],} && \nonumber\\
  e_{24} &= \mathrlap{S(\hex{03}\,e_6 \xor e_{11} \xor e_{16} \xor e_{22} \xor c_{24}) = Y_6[10],} && \nonumber\\
  e_{25} &= \mathrlap{S(e_7 \xor e_{13} \xor \hex{03}\,e_{14} \xor \hex{02}\,e_{21} \xor c_{25}) = Y_6[5].} && \label{eq:12r-27sb-chain}
\end{alignat}
}
The fourth zero-Blue condition $\lk{\widehat{X}_7[0]}(x) = 0$ reduces identically to
\begin{equation}
  \widehat{X}_7[0](x) \;=\; c_0 \xor x \xor e_2 \xor e_{23} \xor e_{24} \xor \hex{03}\,e_{25} \xor \hex{02}\,e_{26} \xor e_{27} \;=\; 0.
  \label{eq:12r-26byte-x7}
\end{equation}
Define the $x$-free partial MixColumns vectors
{\footnotesize
\begin{align*}
  V_4^\circ[0] &:= \MC_0(Y_4[0], Y_4[5], Y_4[10], 0)^\top, &
  V_4^\circ[4..7] &:= \MC(Y_4[4], Y_4[9], Y_4[14], 0)^\top, \\
  V_4^\circ[8..11] &:= \MC(Y_4[8], Y_4[13], Y_4[2], 0)^\top, &
  V_4^\circ[12..15] &:= \MC(Y_4[12], Y_4[1], Y_4[6], 0)^\top,
\end{align*}
}%
together with $V_2^\circ[8..11] := \MC(\gr{Z_2[8]}, Z_2[9], Z_2[10], 0)^\top$.
Every offset $c_2,\dots,c_{27}, c_0$ is a direct $x$-free linear combination of pre-table bytes deduced in Steps~2--7 (zero extra S-boxes):
{\scriptsize
\begin{align}
  c_2 &= \widehat{V}_3[3] \xor S(\RK_3[12]) \xor \widehat{V}_1[3], \quad
  c_5 = \zeta^{(F)}_3, \quad
  c_3 = \zeta^{(E)}_3 \xor \zeta^{(F)}_3, \quad
  c_4 = V_3[15], \nonumber\\
  c_6 &= \Delta^{(F)}_3 \xor X_3[7] \xor X_3[3], \quad
  c_7 = \Delta^{(E)}_3 \xor X_3[3], \quad
  c_9 = \widehat{V}_3[11] \xor V_3[15] \xor \gr{\widehat{V}_1[15]}, \nonumber\\
  c_8 &= \widehat{V}_3[3] \xor V_3[15] \xor \gy{\widehat{\RK}_2[11]} \xor \widehat{V}_1[7] \xor \gr{\widehat{V}_1[15]}, \quad
  c_{10} = V_3[7] \xor V_3[15] \xor \gy{\widehat{\RK}_2[11]} \xor \gr{\widehat{V}_1[15]}, \nonumber\\
  c_{11} &= c_6 \xor V_4^\circ[7] \xor V_2^\circ[11] \xor X_3[11] \xor \gy{\RK_3[15]}, \quad
  c_{13} = X_5[6] \xor V_4^\circ[6] \xor V_2^\circ[10] \xor X_3[10] \xor \RK_3[14], \nonumber\\
  c_{15} &= X_5[5] \xor V_4^\circ[5] \xor V_2^\circ[9] \xor X_3[9] \xor \RK_3[13], \quad
  c_{17} = V_4^\circ[4] \xor V_2^\circ[8] \xor \RK_3[12], \label{eq:12r-26params}\\
  c_{12} &= c_{11} \xor V_4^\circ[15], \quad
  c_{14} = c_{13} \xor V_4^\circ[14], \quad
  c_{16} = c_{15} \xor V_4^\circ[13], \quad
  c_{18} = c_{17} \xor V_4^\circ[12], \nonumber\\
  c_{19} &= c_{11} \xor \gy{\RK_3[15]} \xor V_4^\circ[11], \quad
  c_{20} = c_{13} \xor \RK_3[14] \xor V_4^\circ[10], \nonumber\\
  c_{21} &= c_{15} \xor \RK_3[13] \xor V_4^\circ[9], \quad
  c_{22} = c_{17} \xor \RK_3[12] \xor V_4^\circ[8], \nonumber\\
  c_{23} &= \widehat{V}_3[3] \xor V_3[15] \xor Y_5[1] \xor Y_5[6] \xor \gy{\widehat{\RK}_2[11]}, \quad
  c_{24} = \widehat{\RK}_4[2] \xor \RK_4[6] \xor \widehat{\RK}_4[10] \xor \hex{02}\,Y_5[2], \nonumber\\
  c_{25} &= \widehat{\RK}_4[1] \xor \RK_4[5], \quad
  c_{26} = \widehat{\RK}_4[0] \xor \hex{03}\,Y_5[5] \xor \hex{04}, \nonumber\\
  c_{27} &= \widehat{\RK}_4[0] \xor \RK_4[4] \xor \widehat{\RK}_4[8] \xor \RK_4[12] \xor \hex{04}, \quad
  c_0 = c_3 \xor V_4^\circ[0]. \nonumber
\end{align}
}
Because $V_4^\circ[12..15]$ has zero entry in row~$3$ of $\IMC(V_4^\circ[12..15])$, multiplying $\IMC_3(V_4^\circ[12..15]) = \hex{0b}\,V_4^\circ[12] \xor \hex{0d}\,V_4^\circ[13] \xor \hex{09}\,V_4^\circ[14] \xor \hex{0e}\,V_4^\circ[15] = 0$ by $\hex{0b}^{-1}$ yields the exact algebraic invariant
\begin{equation}
  c_{18} \;=\; c_{17} \xor \hex{ec}\,(c_{11} \xor c_{12}) \xor \hex{9a}\,(c_{13} \xor c_{14}) \xor \hex{b7}\,(c_{15} \xor c_{16}).
  \label{eq:c18-inv-12r}
\end{equation}
Consequently,~\eqref{eq:12r-26byte-x7} depends on \emph{exactly $26$} independent byte parameters $\mathbf{c} := (c_2,\dots,c_{17}, c_{19},\dots,c_{27}, c_0) \in \F_{2^8}^{26}$, completely independent of $K^*$, $\mathcal{O}_{K^*}$, and $c_{\mathrm{pass}}$.
Because $c_0$ enters~\eqref{eq:12r-26byte-x7} purely linearly, sweeping $(c_2,\dots,c_{17}, c_{19},\dots,c_{27}, x) \in \F_{2^8}^{26}$ once offline builds a universal lookup table $\mathcal{T}[\mathbf{c}]$ storing all roots $x \in \F_{2^8}$ in $2^{208}$ two-byte entries ($2^{205.0}$ state blocks) and $(27/236 + 1.000) \cdot 2^{208} \approx 2^{208.2}$ encryptions.
Querying $\mathcal{T}[\mathbf{c}]$ returns all roots $x = Y_4[3]$ in one lookup with $\mathrm{Poisson}(1)$ multiplicity (mean $1.00$ root per $\mathbf{b}$).
Every step after Step~8 uses single-column MDS and local propagation ($102$ S-boxes, zero cross-round eliminations).

\begin{figure}[p]
\centering
\resizebox{!}{0.78\textheight}{%
\includegraphics{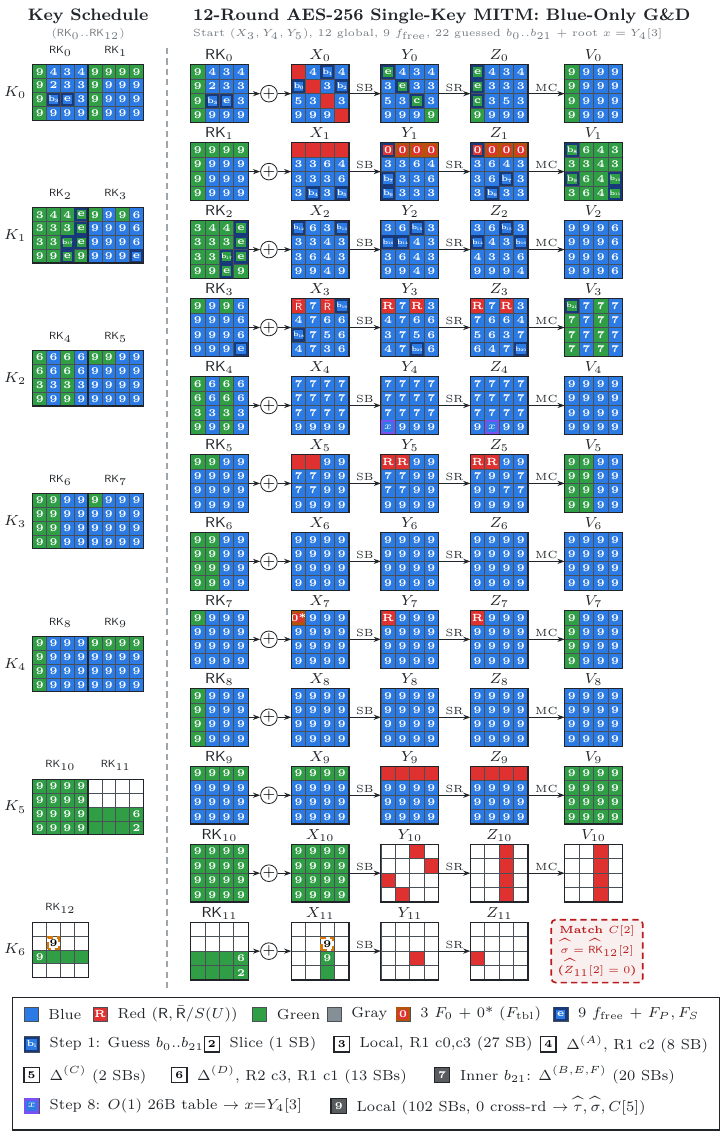}%
}
\caption{Blue-only guess-and-determine enumeration (Steps~1--9) for the low-data chosen-plaintext $12$-round \AESc{} attack (Table~\ref{tab:blue-eqs-12r-skkr}).}
\label{fig:solver12r-skkr}
\end{figure}

\paragraph{Attack Procedure and Complexity.}
Fig.~\ref{fig:solver12r-skkr} depicts the $9$-step Blue-only deduction, Table~\ref{tab:blue-eqs-12r-skkr} lists the Blue equations, Table~\ref{tab:red-eqs-12r-skkr} gives Red-first evaluation and the $C[5]$ filter, and Algorithm~\ref{algnum:12r-skkr} (Fig.~\ref{alg:12r256-skkr}) specifies the procedure.
Table~\ref{tab:cost12r-skkr} details the S-box and memory-access accounting per outer slice ($2^{184}$ tested pairs) and across all $N_{\mathrm{outer}} = 2^{72}$ slices ($r = 1$ pass, $63.2\%$ success) under the $236$-S-box reference unit.
Large-table accesses ($\mathcal{T}$, $\mathcal{H}_R$, $\mathcal{R}_M$, $\mathcal{T}_{\mathrm{data}}$) and small per-slice tables ($\le 2^{24}$ entries) are charged under Sect.~\ref{sec:notation}.

In the data phase, querying $\mathcal{O}_{K^*}$ on all $D = 2^{72}$ plaintexts in $\mathcal{P}_{\mathrm{CP}}$ populates $\mathcal{T}_{\mathrm{data}}$ with $(C[2], C[5])$ ($2^{69.0}$ blocks) in $2^{73.0}$ encryptions (online probes total $2^{152.0}$ encryptions).
In each outer slice, Red Part~B reconstructs $P$ in $9$ S-boxes on small per-slice tables ($\le 2^{24}$ entries, negligible cost).
Red Part~C precomputes $(\widetilde{Y}_{11}[10], \widetilde{V}_{10}[9])$ in a per-slice large table $\mathcal{R}_M$ of $2^{96}$ two-byte entries ($2^{93.0}$ blocks, built across all slices in $2^{168.1}$ encryptions) and $\widetilde{\RK}_{12}[2]$ in a small table $\mathcal{R}_K$ of $2^{24}$ one-byte entries.
Split indexing probes $\mathcal{T}_{\mathrm{data}}$ on $2^{80}$ tuples $(\widehat{\tau}_P, u_R)$ per slice and expands $\widehat{\tau}_M \in \F_{2^8}^{11}$, populating $\mathcal{H}_R$ with $2^{168}$ three-byte entries ($2^{165.6}$ blocks, cleared across slices).
Peak memory is dominated by the offline universal root table $\mathcal{T}$ ($M = 2^{208}$ two-byte entries $= 2^{205.0}$ state blocks).

On the Blue side, moving Steps~3--6 outside the innermost loop on $b_{21} = \gr{\widehat{V}_3[0]}$ amortizes their $50$ S-boxes to $50/256 \approx 0.20$ S-boxes ($0.0008$ encryptions).
Inside the innermost loop ($2^{176}$ iterations/slice), Step~7 takes $20$ S-boxes ($0.0847$ encryptions) and Step~9 takes $102$ S-boxes ($0.4322$ encryptions).
The Part~D $C[5]$ filter on $1.0$ expected hit per probe takes $4$ S-boxes ($0.0169$ encryptions), and full $12$-round checks against $(P_{\mathrm{chk}}^{(1)}, C_{\mathrm{chk}}^{(1)})$ on $2^{168}$ two-byte candidates per slice take $0.0039$ encryptions ($2^{112}$ false keys are rejected against $(P_{\mathrm{chk}}^{(2)}, C_{\mathrm{chk}}^{(2)})$).
Total cipher work across $N_{\mathrm{outer}} = 2^{72}$ slices is $0.5386 \cdot 2^{248}$ encryptions.
Online large-table random accesses comprise $1.0000 \cdot 2^{248}$ $\mathcal{T}$ lookups, $1.0000 \cdot 2^{248}$ $\mathcal{H}_R$ probes, $0.0039 \cdot 2^{248}$ $\mathcal{H}_R$ writes, and $0.0039 \cdot 2^{248}$ $\mathcal{R}_M$ reads ($2.0078 \cdot 2^{248}$ encryptions), while accesses to small per-slice tables ($\mathcal{R}_K$ and Part~B) contribute under $0.0001 \cdot 2^{248}$.
Combining both yields total time complexity ($r = 1$ pass, $63.2\%$ success):
\[
  T_{\mathrm{CP}} \;=\; (0.5386 + 2.0078) \cdot 2^{248} \;=\; 2.5464 \cdot 2^{248} \;\approx\; 2^{249.3}.
\]

\begin{table}[p]
\centering
\caption{Blue-only guess-and-determine equations for Steps~1--9 of Variant~I on $12$-round \AESc{} (Fig.~\ref{fig:solver12r-skkr}, zero data accesses).}
\label{tab:blue-eqs-12r-skkr}
\footnotesize
\setlength{\tabcolsep}{2.3pt}
\renewcommand{\arraystretch}{0.88}
\begin{tabular}{|>{\raggedleft\arraybackslash}p{1.6em}|>{\raggedright\arraybackslash}p{\dimexpr\textwidth-1.6em-4\tabcolsep-1.2pt\relax}|}
\hline
1. & Fix~\eqref{eq:global-pin-12r}, $f_{\mathrm{free}} \in \F_{2^8}^9$, and guess $\mathbf{b} \in \F_{2^8}^{22}$ of~\eqref{eq:12r-skkr-seeds} ($x = Y_4[3]$ deferred to Step~8). \\ \hline
2. & \textbf{Outer slice (1 S-box):} $S(\gy{\RK_3[15]})$, \;$\widehat{\RK}_{11}[15] = \gy{\RK_3[15]}$, \;$\widehat{P}[10] = \gy{\RK_0[10]}$, \;$\RK_0[5] = \gy{\widehat{P}[5]}$, \;$\widehat{V}_{10}[0..15] = 0^{16}$, \;$\widehat{X}_{11}[15] = \gy{\RK_3[15]}$. \\ \hline
3. & \textbf{Outer $\mathbf{b}\!\setminus\!\{b_{21}\}$ --- Local + R1 Column~0 \& Column~3 MDS (27 S-boxes):} \\
   & $\SB/\ISB$ on $\gr{X_0[1,8,13]}$, $\gr{X_1[7,15]}$, $\gr{Z_1[7,10]}$, $\gr{X_2[0,12]}$, $\gr{Z_2[1,8,13]}$, $\gr{X_3[2,12]}$, $\gr{Y_3[11]} \to \bl{\mathbf{X_3[2,11,12]}}, Z_1[3], \widehat{V}_1[12], Z_2[0,9]$ \\
   & Column~0 R1~$\MC$: $\widehat{V}_1[1] = \hex{03}\,Z_1[3] \xor \gr{\widehat{V}_1[0]} \xor \gr{\widehat{V}_1[2]} \to Z_1[1,2], \widehat{V}_1[3], X_1[1..3], X_2[1,2]$ \\
   & Column~3 R1~$\MC$: $\widehat{V}_1[13] = \hex{ec}\,\widehat{V}_1[12] \xor \hex{b7}\,\gr{\widehat{V}_1[14]} \xor \hex{9a}\,\gr{\widehat{V}_1[15]} \to Z_1[13..15], X_1[6,11], \widehat{\RK}_2[9], X_2[13..15]$. \\ \hline
4. & \textbf{Outer $\mathbf{b}\!\setminus\!\{b_{21}\}$ --- $\Delta^{(A)}$~\eqref{eq:dA-12r} \& R1 Column~2 MDS (8 S-boxes):} \\
   & Apply~\eqref{eq:dA-12r} $\to \bl{\mathbf{X_3[1,3]}}, Z_2[2], X_2[10], \widehat{V}_1[10]$ \\
\hline
\end{tabular}
\end{table}

\begin{table}[!htbp]
\centering
\caption{Decoupled Red-first plaintext reconstruction, forward matching, and $C[5]$ secondary filter for Variant~I on $12$-round \AESc{}.}
\label{tab:red-eqs-12r-skkr}
\footnotesize
\setlength{\tabcolsep}{3.5pt}
\renewcommand{\arraystretch}{1.13}
\begin{tabular}{|>{\raggedright\arraybackslash}p{2.0cm}|>{\raggedright\arraybackslash}p{\dimexpr\textwidth-2.0cm-4\tabcolsep-1.2pt\relax}|}
\hline
\multicolumn{2}{|>{\raggedright\arraybackslash}p{\dimexpr\textwidth-2\tabcolsep-0.8pt\relax}|}{\textbf{Part A --- Outer-Slice Red Constants (0 S-boxes):}} \\ \hline
Slice (0 S-box) & $\widehat{\RK}_{11}[15] = \gy{\RK_3[15]}$, \;$\widehat{P}[10] = \gy{\RK_0[10]}$, \;$\gy{\widehat{Z}_0[2]} = c_{\mathrm{pass}}$, \;$\gy{\widehat{Z}_1[0]} = 0$, \;$\gy{P[4,6,8,9,12..14]} = 0^7$. \\ \hline
\multicolumn{2}{|>{\raggedright\arraybackslash}p{\dimexpr\textwidth-2\tabcolsep-0.8pt\relax}|}{\textbf{Part B --- Decoupled Plaintext Reconstruction $P(f, \widehat{\tau}_P, u_R)$ (9 S-boxes on $\le 2^{24}$ tuples/slice, $\widehat{\tau}_M$-free):}} \\ \hline
KS (5 S-box) & $s_0 = S(\gy{\widehat{\RK}_2[12]} \xor \hex{02}\,u_R)$, \;$s_1 = S(\gy{\widehat{\RK}_2[13]} \xor u_R)$, \;$s_2 = S(\gy{\widehat{\RK}_2[14]} \xor u_R)$, \;$s_3 = S(\rd{\widehat{\RK}_2[15]} \xor \hex{03}\,u_R)$ \\
          & $s_4 = S(\rd{\widehat{\RK}_1[12]} \xor S^{-1}(u_R))$ ($S^{-1}(Z_1[0])$ cancels analytically via $\gy{\widehat{Z}_1[0]} = 0$) \\
R0 (4 S-box) & $\widetilde{Z}_0[0..3] = \IMC(s_0, s_1, s_2, s_3)^\top$, \;$\widetilde{X}_0[0,5,10,15] = \ISB(\widehat{Z}_0[0..3] \xor \widetilde{Z}_0[0..3])$ \\
Output    & $P[0] = \rd{\widehat{P}[0]} \xor \widetilde{X}_0[0] \xor \hex{02}\,u_R$, \;$P[1,2] = \rd{\widehat{P}[1,2]} \xor (u_R, u_R)$, \;$P[3] = \rd{\widehat{P}[3]} \xor \hex{03}\,u_R \xor s_4$, \\
          & $P[5,10] = (\gy{\widehat{P}[5]}, \gy{\RK_0[10]}) \xor \widetilde{X}_0[5,10]$, \;$P[15] = \gy{\widehat{\RK}_2[11]} \xor \rd{\widehat{\RK}_2[15]} \xor \widetilde{X}_0[15]$, \;$P[7,11] \in \widehat{\tau}_P$. \\
\hline
\end{tabular}
\end{table}

\begin{figure}[t]
\hrule
\vspace{3pt}
\algtitle{algnum:12r-skkr}{12-Round \AESc{} Single-Key Key-Recovery Attack (CP)}
\vspace{2pt}
\hrule
\vspace{3pt}
\begin{footnotesize}
\noindent\textbf{Input:} Encryption oracle $\mathcal{O}_{K^*}$ on $\mathcal{P}_{\mathrm{CP}}$ ($D = 2^{72}$ CP) and confirmation pairs $(P_{\mathrm{chk}}^{(1,2)}, C_{\mathrm{chk}}^{(1,2)})$. \quad \textbf{Output:} Secret key $K^*$.\par
\noindent\textbf{Offline (once):} Build the $2^{208}$-entry offline root table $\mathcal{T}[\mathbf{c}]$ solving~\eqref{eq:12r-26byte-x7} ($2^{208.2}$ enc., $2^{205.0}$ blocks).\par
\noindent\textbf{Data Phase ($D = 2^{72}$ CP):} Query $\mathcal{O}_{K^*}$ on all $P \in \mathcal{P}_{\mathrm{CP}}$ of~\eqref{eq:pt-subspace-12r}, store $(C[2], C[5])$ in $\mathcal{T}_{\mathrm{data}}[P]$, and reserve two confirmation pairs $(P_{\mathrm{chk}}^{(1,2)}, C_{\mathrm{chk}}^{(1,2)})$.\par
\noindent\textbf{Online Key Recovery ($r = 1$ pass, $c_{\mathrm{pass}} = \widehat{Z}_0[2] = 0$):}
\begin{enumerate}
  \item \textbf{for each} outer slice $f_{\mathrm{free}} \in \F_{2^8}^9$ (with~\eqref{eq:global-pin-12r} fixed) \textbf{do}
  \item \quad Execute Step~2 of Table~\ref{tab:blue-eqs-12r-skkr} ($1$ S-box) to obtain outer-slice constants, and clear $\mathcal{H}_R$.
  \item \quad Precompute Red Part~C of Table~\ref{tab:red-eqs-12r-skkr}: $\mathcal{R}_M[\widehat{\tau}_M, u_R] \leftarrow (\widetilde{Y}_{11}[10], \widetilde{V}_{10}[9])$ ($11$ S-boxes on $2^{96}$ tuples) and small table $\mathcal{R}_K[\widehat{\RK}_9[12], \widehat{\RK}_2[15], u_R] \leftarrow \widetilde{\RK}_{12}[2]$ ($2$ S-boxes on $2^{24}$ tuples).
  \item \quad \textbf{for each} $(\widehat{\tau}_P, u_R) \in \F_{2^8}^{10}$ \textbf{do} reconstruct $P$ via Part~B ($\le 2^{24}$ small table), read $(C[2], C[5]) \leftarrow \mathcal{T}_{\mathrm{data}}[P]$, and \textbf{for each} $\widehat{\tau}_M \in \F_{2^8}^{11}$ \textbf{do} insert $(u_R, \widetilde{V}_{10}[9], C[5])$ into $\mathcal{H}_R[\widehat{\tau}_P, \widehat{\tau}_M, \widetilde{Y}_{11}[10] \xor \widetilde{\RK}_{12}[2] \xor C[2]]$.
  \item \quad \textbf{for each} outer $21$-byte assignment $\mathbf{b} \setminus \{b_{21}\} \in \F_{2^8}^{21}$ \textbf{do}
  \item \qquad Execute Steps~3--6 of Table~\ref{tab:blue-eqs-12r-skkr} ($50$ S-boxes, $\Delta^{(A,C,D)}$).
  \item \qquad \textbf{for each} $b_{21} = \widehat{V}_3[0] \in \F_{2^8}$ \textbf{do}
  \item \qquad\quad Execute Step~7 ($20$ S-boxes, $\Delta^{(B,E,F)}$) and assemble $\mathbf{c}$ via~\eqref{eq:12r-26params}.
  \item \qquad\quad \textbf{for each} root $x = Y_4[3] \in \mathcal{T}[\mathbf{c}]$ (expected $1$ root) \textbf{do}
  \item \qquad\qquad Execute Step~9 ($102$ S-boxes) for $(\mathbf{x}, \widehat{\tau}, \widehat{\sigma}_{256}^{\mathrm{KR}})$ and $C[5]$ Blue inputs.
  \item \qquad\qquad \textbf{for each} $(u_R, \widetilde{V}_{10}[9], C[5]) \in \mathcal{H}_R[\widehat{\tau}, \widehat{\sigma}_{256}^{\mathrm{KR}}]$ \textbf{do}
  \item \qquad\qquad\quad Check $C[5]$ via Table~\ref{tab:red-eqs-12r-skkr} Part~D ($4$ S-boxes) and \textbf{continue} if rejected.
  \item \qquad\qquad\quad Recover $K$ from $(\mathbf{x}, u_R)$ and \textbf{return} $K$ if $E_K(P_{\mathrm{chk}}^{(1,2)}) = C_{\mathrm{chk}}^{(1,2)}$.
\end{enumerate}
\end{footnotesize}
\vspace{1pt}
\hrule
\caption{Low-data chosen-plaintext MITM key-recovery procedure for $12$-round \AESc{}.}
\label{alg:12r256-skkr}
\end{figure}

\begin{table}[t]
\centering
\caption{Complexity accounting for Variant~I on $12$-round \AESc{} ($D{=}2^{72}$ CP, $r{=}1$, $N_{\mathrm{outer}}{=}2^{72}$ slices, $M{=}2^{205.0}$ blocks, $63.2\%$ success).}
\label{tab:cost12r-skkr}
\scriptsize
\setlength{\tabcolsep}{2.2pt}
\renewcommand{\arraystretch}{1.13}
\begin{tabular}{@{}lcccc@{}}
\toprule
Phase & S-Boxes & Unit Cost & Count / Slice & Total ($r{=}1$) \\
\midrule
$12$-round \AESc{} enc. & $236$ & $1.0000$ & Ref.\ unit & --- \\
\midrule
Offline root table $\mathcal{T}$ (eval.\ + wr.) & $27$ & $1.1144$ & Once ($2^{208}$) & $2^{208.2}$ (once) \\
Data table $\mathcal{T}_{\mathrm{data}}$ (query + wr.) & $236$ & $2.0000$ & Once ($2^{72}$) & $2^{73.0}$ (once) \\
$\mathcal{T}_{\mathrm{data}}$ probes + $\mathcal{R}_M$ build & --- / $11$ & $1.0000 / 1.0466$ & $2^{80} / 2^{96}$ & $2^{168.1}$ \\
Outer slice (Step~2) & $1$ & $0.0042$ & $1$ & $2^{64.1}$ \\
Outer $\mathbf{b}\!\setminus\!\{b_{21}\}$ (Steps~3--6) & $50$ & $0.2119$ & $2^{168}$ & $0.0008 \cdot 2^{248}$ \\
Inner $b_{21}$ (Step~7) & $20$ & $0.0847$ & $2^{176}$ & $0.0847 \cdot 2^{248}$ \\
Post-table (Step~9) & $102$ & $0.4322$ & $2^{176}$ (exp.) & $0.4322 \cdot 2^{248}$ \\
$C[5]$ filter (Part~D) & $4$ & $0.0169$ & $2^{176}$ & $0.0169 \cdot 2^{248}$ \\
Full $12$R check ($P_{\mathrm{chk}}^{(1)}$) & $236$ & $1.0000$ & $2^{168}$ & $0.0039 \cdot 2^{248}$ \\
Confirm keys ($P_{\mathrm{chk}}^{(2)}$) & $236$ & $1.0000$ & $2^{40}$ & $2^{112.0}$ \\
Large-table accesses ($\mathcal{T}, \mathcal{H}_R, \mathcal{R}_M$) & --- & $1.0000$ & $2.0078 \cdot 2^{176}$ & $2.0078 \cdot 2^{248}$ \\
Small per-slice tables & --- & $0.0042$ & $0.0039 \cdot 2^{176}$ & $< 0.0001 \cdot 2^{248}$ \\
\midrule
\textbf{Total ($r{=}1$, $63.2\%$ success)} & --- & --- & $\mathbf{2.5464 \cdot 2^{176}}$ & $\mathbf{2.5464 \cdot 2^{248}}$ ($\mathbf{2^{249.3}}$) \\
\bottomrule
\multicolumn{5}{@{}p{0.97\textwidth}@{}}{\scriptsize Unit Cost includes $+1.0000$ per large-table write (and $+1.0000$ per oracle query for $\mathcal{T}_{\mathrm{data}}$). Total sums unrounded terms (rounded rows sum to $2.5463$).}
\end{tabular}
\end{table}

\clearpage
\subsection{Low-Memory Known-Plaintext Attack}
\label{sec:aes256-12r-kp}

\paragraph{Guess-and-Determine Enumeration.}
Variant~II uses the exact same characteristic, nonlinear Red relation~\eqref{eq:curve12r-skkr}, zero-Blue conditions~\eqref{eq:f0-12r-skkr} and $F_{\mathrm{tbl}} = \{\lk{\widehat{X}_7[0]}\} = \{0\}$, and matching relation~\eqref{eq:match12r-skkr}.
Relaxing $P[6]$ and $P[13]$ from $F_P$ into $\widehat{\tau}_P$ and moving $\gy{\widehat{Z}_0[0,1]}$ from $f_{\mathrm{free}}$ into $F_S$ keeps $12$ globally fixed bytes:
\begin{align}
  F_0 &= \bigl\{\lk{\widehat{Z}_1[4]},\, \lk{\widehat{Z}_1[8]},\, \lk{\widehat{Z}_1[12]}\bigr\} = 0^3, \quad
  F_P = \bigl\{\gy{P[4,8,9,12,14]}\bigr\} = 0^5, \nonumber\\
  F_S &= \bigl\{\gy{\widehat{Z}_1[0]} = 0,\, \gy{\widehat{Z}_0[0,1]} = 0^2,\, \gy{\widehat{Z}_0[2]} = c_{\mathrm{pass}}\bigr\}.
  \label{eq:global-pin-12r-kp}
\end{align}
Every accessed plaintext lies in the $88$-bit subspace
\begin{equation}
  \mathcal{P}_{\mathrm{KP}} \;=\; \bigl\{P \in \F_{2^8}^{16} : P[4,8,9,12,14] = 0^5\bigr\},
  \qquad |\mathcal{P}_{\mathrm{KP}}| = 2^{88}.
  \label{eq:pt-subspace-12r-kp}
\end{equation}
The remaining $32$ bytes of the $44$-byte Blue basis partition into $8$ outer bytes $f_{\mathrm{free}}$ ($N_{\mathrm{outer}} = 2^{64}$ slices/pass) and $g = 23$ guessed bytes $\mathbf{b} = (b_0,\dots,b_{22})$ with $b_{22} = \gr{Y_4[3]}$ innermost. One table-solved byte $x := \RK_5[15]$ enforces $\lk{\widehat{X}_7[0]} = 0$.
The $m = 21$ indexing bytes split into $\widehat{\tau} = (\widehat{\tau}_P, \widehat{\tau}_M) \in \F_{2^8}^{10} \times \F_{2^8}^{11}$:
\begin{align}
  f_{\mathrm{free}} &= \bigl\{\gy{\widehat{P}[5]},\, \gy{\RK_0[10]},\, \gy{\widehat{\RK}_2[11,12,14,15]},\, \gy{\widehat{\RK}_3[0]},\, \gy{\RK_3[15]}\bigr\}, \nonumber\\
  \mathbf{b} &= \bigl(\gr{Z_0[8]},\, \gr{X_1[7,15]},\, \gr{Z_1[7,10]},\, \gr{\widehat{V}_1[2,14]},\, \gr{X_2[0,11]},\, \gr{Z_2[1,8,13]}, \nonumber\\
             &\qquad \gr{\RK_3[12]},\, \gr{X_3[2,12]},\, \gr{Y_3[1,9,13]},\, \gr{\widehat{\RK}_4[0,9]},\, \gr{X_4[1]},\, \gr{Y_4[0]},\, \gr{Y_4[3]}\bigr), \label{eq:12r-kp-seeds}\\
  \widehat{\tau}_P &= \bigl(\rd{\widehat{P}[0..3]},\, \rd{P[6,7,11,13]},\, \rd{\widehat{\RK}_2[13]},\, \rd{\widehat{\RK}_1[12]}\bigr), \nonumber\\
  \widehat{\tau}_M &= \bigl(\rd{\widehat{\RK}_9[12]},\, \rd{\widehat{\RK}_{10}[14]},\, \rd{\widehat{X}_9[0,4,8,12]},\, \rd{\widehat{X}_{10}[2,7,8,13]},\, \rd{\widehat{X}_{11}[10]}\bigr). \nonumber
\end{align}
Here $g - |\widehat{\tau}_P| = 23 - 10 = 13$ bytes, so Red plaintext reconstruction runs on only $2^{88}$ tuples $(\widehat{\tau}_P, u_R)$ per slice before expanding $\widehat{\tau}_M$.
Moreover, because $\gy{\widehat{\RK}_3[0]}$ and $\gy{\widehat{Z}_0[0..2]}$ are fixed in the outer slice and $\widehat{\RK}_1[0] = \gy{\widehat{\RK}_3[0]}$ (since $\widehat{S(\RK_2[12])} = 0$), Step~2 immediately solves $\widehat{Z}_0[3] = \gy{\widehat{\RK}_3[0]} \xor \hex{02}\,\gy{\widehat{Z}_0[0]} \xor \hex{03}\,\gy{\widehat{Z}_0[1]} \xor \gy{\widehat{Z}_0[2]}$ once per slice.
Together with $\gy{\widehat{\RK}_2[15]} \in f_{\mathrm{free}}$, this collapses all Red Part~B S-boxes and the Part~C key term $\widetilde{\RK}_{12}[2]$ to at most $2^{16}$ tuples per slice.

\paragraph{Cross-Round Linear Eliminations.}
Step~2 resolves the outer slice ($1$ S-box, $S(\gy{\RK_3[15]})$), and Step~3 closes local propagation and six single-column MDS inversions in Rounds~$1$ and~$2$ ($39$ S-boxes).
Only three column-difference identities are needed, all running in outer Steps~4--6 outside $b_{22} = \gr{Y_4[3]}$. They use $\RK_1^{(1)} \xor \RK_1^{(2)} \xor \RK_1^{(3)} = \widehat{\RK}_3^{(0)} \xor \RK_3^{(3)}$, $\RK_3^{(1)} \xor \RK_1^{(1)} = \widehat{\RK}_3^{(0)}$, and $\widehat{\RK}_3^{(2)} \xor \RK_1^{(2)} \xor \RK_1^{(1)} = \widehat{\RK}_3^{(0)}$:
\begin{align}
  \Delta^{(G)} &:= V_0^{(1)} \xor V_0^{(2)} \xor V_0^{(3)} = X_1^{(1)} \xor X_1^{(2)} \xor X_1^{(3)} \xor \widehat{\RK}_3^{(0)} \xor \RK_3^{(3)}, \nonumber\\
  \Delta^{(B')} &:= V_2^{(1)} \xor V_0^{(1)} = X_3^{(1)} \xor X_1^{(1)} \xor \widehat{\RK}_3^{(0)}, \label{eq:dGBC-12r-kp}\\
  \Delta^{(C')} &:= V_2^{(2)} \xor V_0^{(2)} \xor V_0^{(1)} = \widehat{X}_3^{(2)} \xor X_1^{(2)} \xor X_1^{(1)} \xor \widehat{\RK}_3^{(0)}. \nonumber
\end{align}
Write $\zeta^{(J)} := \IMC(\Delta^{(J)})$ for $J \in \{G, B', C'\}$.
\begin{itemize}
  \item \emph{Step~4 ($\Delta^{(G)}$):} Knowing $\zeta^{(G)}_0 = Z_0[4] \xor \gr{Z_0[8]} \xor Z_0[12]$ and $\Delta^{(G)}_{0,1,3}$ determines $\Delta^{(G)}_2$ from the single linear relation $\IMC_0(\Delta^{(G)}) = \zeta^{(G)}_0$:
  \begin{equation}
    \Delta^{(G)}_2 \;=\; \hex{e1}\,\zeta^{(G)}_0 \xor \hex{39}\,\Delta^{(G)}_0 \xor \hex{71}\,\Delta^{(G)}_1 \xor \hex{a8}\,\Delta^{(G)}_3,
    \label{eq:dG-12r-kp}
  \end{equation}
  giving $\RK_3[14] = \Delta^{(G)}_2 \xor X_1[6] \xor X_1[10] \xor X_1[14] \xor \RK_3[2]$, $\bl{\mathbf{X_3[14]}}$, and Round-$3$ Column~$0$ ($\bl{\mathbf{X_3[5,10]}}$, $6$ S-boxes).
  \item \emph{Step~5 ($\Delta^{(B')}$):} Knowing $\zeta^{(B')}_{0..2}$ and $\Delta^{(B')}_1 = X_3[5] \xor X_1[5] \xor \RK_3[1]$ applies~\eqref{eq:dB-12r} directly to deduce $\bl{\mathbf{X_3[4,6,7]}}$ and $\bl{\mathbf{Y_4[4,5,8,9]}}$ ($7$ S-boxes).
  \item \emph{Step~6 ($\Delta^{(C')}$):} Knowing $\zeta^{(C')}_0 = \gr{Z_2[8]} \xor \gr{Z_0[8]} \xor Z_0[4]$ and $\Delta^{(C')}_{0..2}$ determines $\Delta^{(C')}_3$ from the single linear relation $\IMC_0(\Delta^{(C')}) = \zeta^{(C')}_0$:
  \begin{equation}
    \Delta^{(C')}_3 \;=\; \hex{4f}\,\zeta^{(C')}_0 \xor \hex{f7}\,\Delta^{(C')}_0 \xor \hex{9f}\,\Delta^{(C')}_1 \xor \hex{26}\,\Delta^{(C')}_2,
    \label{eq:dCp-12r-kp}
  \end{equation}
  giving $\bl{\mathbf{X_3[11]}}$ and $\bl{\mathbf{Y_4[12]}}$ ($2$ S-boxes).
\end{itemize}
Inside the innermost $b_{22} = \gr{Y_4[3]}$ loop (Step~7), local propagation and single-column MDS on Round~$2$ Column~$1$ and Round~$4$ Columns~$0, 1, 3$ complete $33/44$ Blue starting bytes in $17$ S-boxes with zero cross-round eliminations.

\paragraph{Precomputed 22-Byte Root Table.}
Tracing the remaining unknown $x := \RK_5[15]$ forward from $(f, \mathbf{b})$ to $\lk{\widehat{X}_7[0]} = V_6[0] \xor \widehat{\RK}_7[0]$ crosses \emph{exactly $22$} pure-Blue S-boxes:
{\scriptsize
\begin{alignat}{2}
  e_1 &= S(x) = S(\RK_5[15]), &\;
  e_2 &= S(x \xor c_2) = Y_5[15], \nonumber\\
  e_3 &= S(\hex{03}\,x \xor c_3) = Y_5[12], &\;
  e_4 &= S(x \xor c_4) = Y_5[14], \nonumber\\
  e_5 &= S(x \xor c_5) = S(\RK_5[14]), &\;
  e_6 &= S(\hex{03}\,x \xor c_6) = S(\RK_5[12]), \nonumber\\
  e_7 &= S^{-1}(x \xor c_7) = X_2[13], &\;
  e_8 &= S(e_7 \xor c_8) = S(\RK_4[13]), \nonumber\\
  e_9 &= S(e_7 \xor c_9) = Y_4[13], &\;
  e_{10} &= S(e_8 \xor c_{10}) = Y_5[1], \nonumber\\
  e_{11} &= S(\hex{03}\,x \xor \hex{03}\,e_9 \xor c_{11}) = Y_5[8], &\;
  e_{12} &= S(x \xor e_9 \xor c_{12}) = Y_5[10], \nonumber\\
  e_{13} &= S(x \xor e_9 \xor c_{13}) = Y_5[11], &\;
  e_{14} &= S(e_8 \xor c_{14}) = Y_5[5], \nonumber\\
  e_{16} &= S(\hex{02}\,x \xor e_8 \xor \hex{02}\,e_9 \xor c_{16}) = Y_5[9], &\;
  e_{17} &= S(\hex{02}\,x \xor e_8 \xor c_{17}) = S(\RK_5[13]), \nonumber\\
  e_{18} &= S(\hex{02}\,x \xor e_8 \xor c_{18}) = Y_5[13], &\;
  e_{19} &= S(e_{17} \xor c_{19}) = S(\RK_6[12]), \nonumber\\
  e_{15} &= \mathrlap{S(\hex{03}\,e_3 \xor e_6 \xor e_{10} \xor \hex{02}\,e_{13} \xor c_{15}) = Y_6[15],} && \nonumber\\
  e_{20} &= \mathrlap{S(e_2 \xor e_{12} \xor \hex{03}\,e_{14} \xor e_{17} \xor c_{20}) = Y_6[0],} && \nonumber\\
  e_{21} &= \mathrlap{S(\hex{03}\,e_4 \xor e_5 \xor \hex{02}\,e_{16} \xor c_{21}) = Y_6[5],} && \nonumber\\
  e_{22} &= \mathrlap{S(e_1 \xor e_{11} \xor e_{18} \xor c_{22}) = Y_6[10].} && \label{eq:12r-22sb-chain}
\end{alignat}
}
The fourth zero-Blue condition $\lk{\widehat{X}_7[0]}(x) = 0$ reduces identically to
\begin{equation}
  \widehat{X}_7[0](x) \;=\; c_0 \xor e_{15} \xor e_{19} \xor \hex{02}\,e_{20} \xor \hex{03}\,e_{21} \xor e_{22} \;=\; 0.
  \label{eq:12r-22byte-x7}
\end{equation}
Setting $c_7 := X_3[11] \xor \RK_5[7] \xor \gy{\RK_3[15]} \xor \hex{03}\,\gr{Z_2[8]} \xor Z_2[10] \xor \hex{02}\,Z_2[11]$ (so $Z_2[9] = x \xor c_7$), define the two $x$-free partial MixColumns vectors
{\footnotesize
\begin{align*}
  V_2^\circ[8..10] &:= \MC_{0..2}(\gr{Z_2[8]}, c_7, Z_2[10], Z_2[11])^\top, &
  V_4^\circ[8..11] &:= \MC(Y_4[8], 0, Y_4[2], Y_4[7])^\top.
\end{align*}
}%
All $22$ parameters $\mathbf{c}' := (c_2,\dots,c_{22}, c_0) \in \F_{2^8}^{22}$ follow directly by XOR from Steps~2--7 (zero extra S-boxes):
{\scriptsize
\begin{align}
  c_2 &= V_4[15], \quad
  c_6 = V_2^\circ[8] \xor \RK_5[4] \xor \gr{\RK_3[12]}, \quad
  c_3 = c_6 \xor V_4[12], \quad
  c_8 = \gr{\widehat{\RK}_4[9]} \xor \widehat{V}_1[13], \nonumber\\
  c_5 &= V_2^\circ[10] \xor X_3[10] \xor \RK_5[6] \xor \RK_3[14], \quad
  c_4 = c_5 \xor V_4[14], \quad
  c_9 = c_8 \xor V_3[13], \nonumber\\
  c_{10} &= V_4[1] \xor \RK_3[1], \quad
  c_{14} = V_4[5] \xor \RK_3[5] \xor \RK_3[1], \quad
  c_{11} = c_6 \xor \gr{\RK_3[12]} \xor V_4^\circ[8], \label{eq:12r-22params}\\
  c_{12} &= c_5 \xor \RK_3[14] \xor V_4^\circ[10], \quad
  c_{13} = V_4^\circ[11] \xor \gy{\RK_3[15]}, \quad
  c_{18} = c_{17} \xor V_4[13], \nonumber\\
  c_{17} &= V_2^\circ[9] \xor X_3[9] \xor \RK_3[13] \xor \RK_3[5] \xor \RK_3[1], \quad
  c_{16} = c_{17} \xor \RK_3[13] \xor V_4^\circ[9], \nonumber\\
  c_{15} &= \widehat{\RK}_4[3] \xor \RK_4[7] \xor \widehat{\RK}_4[11] \xor \RK_4[15] \xor Y_5[6], \quad
  c_{21} = \widehat{\RK}_4[1] \xor \RK_4[5] \xor Y_5[3], \nonumber\\
  c_{19} &= \gr{\widehat{\RK}_4[0]} \xor \RK_4[4] \xor \widehat{\RK}_4[8] \xor \RK_4[12] \xor \hex{04}, \quad
  c_{20} = \gr{\widehat{\RK}_4[0]} \xor \hex{04}, \nonumber\\
  c_{22} &= \widehat{\RK}_4[2] \xor \RK_4[6] \xor \widehat{\RK}_4[10] \xor \hex{02}\,Y_5[2] \xor \hex{03}\,Y_5[7], \quad
  c_0 = \widehat{\RK}_5[0]. \nonumber
\end{align}
}
Because $c_1 = 0$ and $c_0$ enters~\eqref{eq:12r-22byte-x7} linearly, sweeping $(c_2,\dots,c_{22}, x) \in \F_{2^8}^{22}$ offline builds a universal table $\mathcal{T}'[\mathbf{c}']$ of roots $x = \RK_5[15]$. It uses $2^{176}$ two-byte entries ($2^{173.0}$ state blocks) and $(22/236 + 1.000) \cdot 2^{176} \approx 2^{176.1}$ encryptions.
Post-table completion (Step~9) from $x = \RK_5[15]$ uses single-column MDS and local propagation ($101$ S-boxes, zero cross-round eliminations).

\begin{figure}[p]
\centering
\resizebox{!}{0.78\textheight}{%
\includegraphics{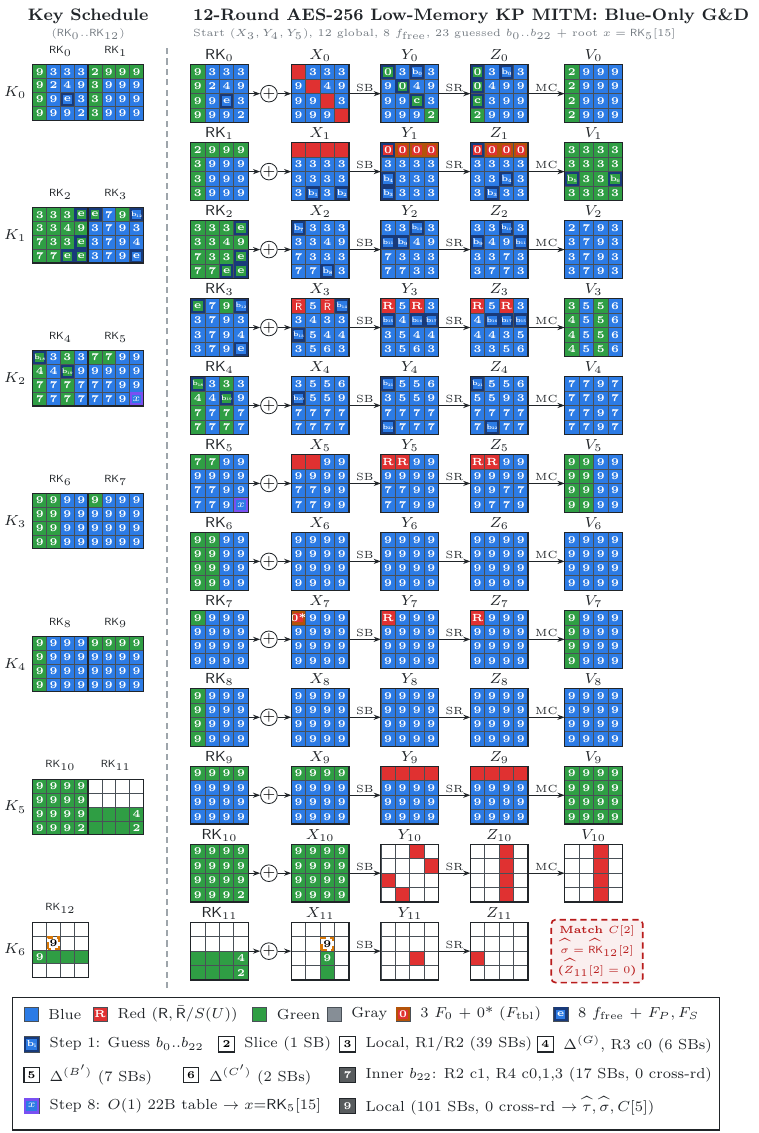}%
}
\caption{Blue-only guess-and-determine enumeration (Steps~1--9) for the low-memory known-plaintext $12$-round \AESc{} attack (Table~\ref{tab:blue-eqs-12r-kp}).}
\label{fig:solver12r-kp}
\end{figure}

\paragraph{Attack Procedure and Complexity.}
Fig.~\ref{fig:solver12r-kp} depicts the $9$-step Blue-only deduction, Table~\ref{tab:blue-eqs-12r-kp} lists the Blue equations, Table~\ref{tab:red-eqs-12r-kp} gives Red-first evaluation and the $C[5]$ filter, and Algorithm~\ref{algnum:12r-kp} (Fig.~\ref{alg:12r256-skkr-kp}) specifies the procedure.
Table~\ref{tab:cost12r-kp-skkr} gives the exact S-box and memory-access accounting per outer slice ($2^{192}$ tested pairs) and across $r = 4$ passes of $N_{\mathrm{outer}} = 2^{64}$ slices ($63.2\%$ success) under the $236$-S-box reference unit and Sect.~\ref{sec:notation}.

In the data phase, filtering $D = 2^{126}$ passive known plaintext--ciphertext pairs to $\mathcal{P}_{\mathrm{KP}}$ retains an expected $2^{86}$ pairs in $\mathcal{T}_{\mathrm{data}}$ ($2^{85.0}$ blocks direct-indexed over $\mathcal{P}_{\mathrm{KP}}$, or $2^{85.7}$ with an $11$-byte tag; negligible beside $\mathcal{T}'$, $p_{\mathrm{KP}} = 1/4$).
In each outer slice, Red Part~B and the Part~C key term $\widetilde{\RK}_{12}[2]$ run on tiny per-slice tables ($\le 2^{16}$ entries), while the per-slice large table $\mathcal{R}_M[\widehat{\tau}_M, u_R]$ stores $(\widetilde{Y}_{11}[10], \widetilde{V}_{10}[9])$ in $2^{96}$ two-byte entries ($2^{93.0}$ blocks).
Probing $\mathcal{T}_{\mathrm{data}}$ on $2^{88}$ tuples $(\widehat{\tau}_P, u_R)$ per slice yields $2^{86}$ hits, which expand over $\widehat{\tau}_M \in \F_{2^8}^{11}$ to insert $2^{174}$ three-byte entries $(u_R, \widetilde{V}_{10}[9], C[5])$ into $\mathcal{H}_R$ ($2^{171.6}$ blocks, cleared across slices).
Combining the offline root table $\mathcal{T}'$ ($2^{173.0}$ blocks) and online $\mathcal{H}_R$ ($2^{171.6}$ blocks) caps peak simultaneous memory at
\[
  M_{\mathrm{tot}} \;=\; 2^{173.0} + 2^{171.6} \;=\; 1.375 \cdot 2^{173.0} \;\approx\; 2^{173.5} \text{ state blocks},
\]
a $2^{31.5}\times$ reduction below Variant~I.

In each outer slice ($2^{184}$ Blue candidates), Steps~3--6 amortize their $54$ S-boxes to $54/256 \approx 0.21$ S-boxes ($0.0009$ encryptions), Step~7 evaluates $17$ S-boxes ($0.0720$ encryptions), and Step~9 evaluates $101$ S-boxes ($0.4280$ encryptions).
Because each $\mathcal{H}_R$ probe returns an expected $2^{174}/2^{176} = 0.25$ one-byte hits, Part~D $C[5]$ filtering costs $0.25 \cdot 4/236 = 0.0042$ encryptions per Blue candidate and full $12$-round checks against $(P_{\mathrm{chk}}^{(1)}, C_{\mathrm{chk}}^{(1)})$ cost $0.0010$ encryptions ($0.5061$ encryptions of cipher work per Blue candidate).
Online large-table accesses per Blue candidate comprise $1.0000$ $\mathcal{T}'$ lookup, $1.0000$ $\mathcal{H}_R$ probe, $0.0010$ $\mathcal{H}_R$ write, and $0.0010$ $\mathcal{R}_M$ read ($2.0020$ encryptions), while accesses to small per-slice tables ($\le 2^{16}$ entries) are negligible.
Each pass over $2^{64}$ slices thus costs $2.5081 \cdot 2^{248} \approx 2^{249.3}$ encryptions ($22.1\%$ success), so $r = 4$ disjoint passes over $c_{\mathrm{pass}} \in \{0..3\}$ achieve $63.2\%$ success at unchanged $D = 2^{126}$ in total time
\[
  T_{\mathrm{KP}} \;=\; 4 \cdot 2.5081 \cdot 2^{248} \;=\; 10.0322 \cdot 2^{248} \;\approx\; 2^{251.3}.
\]
Across all four passes, $2^{240}$ two-byte candidates reach $(P_{\mathrm{chk}}^{(1)}, C_{\mathrm{chk}}^{(1)})$, leaving $2^{112}$ false keys rejected against $(P_{\mathrm{chk}}^{(2)}, C_{\mathrm{chk}}^{(2)})$ in negligible time.
Querying all $D = 2^{88}$ plaintexts in $\mathcal{P}_{\mathrm{KP}}$ gives a single-pass ($r = 1$) CP mode at $T = 2.530 \cdot 2^{248} \approx 2^{249.3}$ encryptions and $63.2\%$ success. Its peak memory is $M = 2^{174.3}$ blocks ($2^{173.0}$ for $\mathcal{T}'$ plus $2^{173.6}$ for $2^{176}$ three-byte entries in $\mathcal{H}_R$).

\begin{table}[p]
\centering
\caption{Blue-only equations (Steps~1--9) for Variant~II on $12$-round \AESc{} (Fig.~\ref{fig:solver12r-kp}).}
\label{tab:blue-eqs-12r-kp}
\scriptsize
\setlength{\tabcolsep}{2.3pt}
\renewcommand{\arraystretch}{0.95}
\begin{tabular}{|>{\raggedleft\arraybackslash}p{1.6em}|>{\raggedright\arraybackslash}p{\dimexpr\textwidth-1.6em-4\tabcolsep-1.2pt\relax}|}
\hline
1. & Fix~\eqref{eq:global-pin-12r-kp}, $f_{\mathrm{free}} \in \F_{2^8}^8$, and guess $\mathbf{b} \in \F_{2^8}^{23}$ of~\eqref{eq:12r-kp-seeds} ($x = \RK_5[15]$ deferred to Step~8). \\ \hline
2. & \textbf{Outer slice (1 S-box):} $S(\gy{\RK_3[15]})$, \;$\widehat{\RK}_1[0] = \widehat{V}_0[0] = \widehat{V}_2[0] = \gy{\widehat{\RK}_3[0]}$, \;$\RK_0[5] = \gy{\widehat{P}[5]}$, \;$\widehat{P}[10] = \gy{\RK_0[10]}$, \;$\widehat{P}[15] = \RK_0[15] = \gy{\widehat{\RK}_2[11]} \xor \gy{\widehat{\RK}_2[15]}$, \;$\widehat{\RK}_{10}[15] = \gy{\widehat{\RK}_2[15]}$, \;$\widehat{\RK}_{11}[15] = \widehat{X}_{11}[15] = \gy{\RK_3[15]}$ \\
   & Column~0 R0~$\MC$: $\widehat{Z}_0[3] = \widehat{V}_0[0] \xor \hex{02}\,\gy{\widehat{Z}_0[0]} \xor \hex{03}\,\gy{\widehat{Z}_0[1]} \xor \gy{\widehat{Z}_0[2]} \to \widehat{V}_0[1..3]$. \\ \hline
3. & \textbf{Outer $\mathbf{b}\!\setminus\!\{b_{22}\}$ --- Local + R2 Column~0,3 \& R1 Column~0..3 MDS (39 S-boxes):} \\
   & Initial $\SB/\ISB$ on $\mathbf{b}\!\setminus\!\{b_{22}\}$ and $X_2[14] = \gr{\widehat{V}_1[14]} \xor \gy{\widehat{\RK}_2[14]} \to \bl{\mathbf{X_3[1,2,9,12,13]}}, \bl{\mathbf{Y_4[0,1]}}, S(\gr{\RK_3[12]}), Z_1[3,11], Z_2[0,6,15]$ ($19$ S-boxes) \\
   & Column~0 R2~$\MC$: $V_2[1] = \hex{07}\,\widehat{V}_2[0] \xor \hex{02}\,V_2[2] \xor \hex{0d}\,Z_2[0] \xor \hex{09}\,\gr{Z_2[1]} \to V_2[3], Z_2[2,3], \bl{\mathbf{X_3[3]}}, Z_1[13], \widehat{V}_1[15]$ ($4$ S-boxes) \\
   & Column~2 R1~$\MC$: $Z_1[9] = \widehat{V}_1[11] \xor \gr{Z_1[10]} \xor \hex{02}\,Z_1[11] \to \widehat{V}_1[8..10], S(\RK_4[12]), Z_0[6,12]$ ($4$ S-boxes) \\
   & Column~3 R1~$\MC$: $\widehat{V}_1[13] = \gr{\widehat{V}_1[14]} \xor \widehat{V}_1[15] \xor \hex{02}\,Z_1[13] \to \widehat{V}_1[12], Z_1[14,15], Z_2[12]$ ($3$ S-boxes) \\
\hline
\end{tabular}
\end{table}

\begin{table}[!htbp]
\centering
\caption{Decoupled Red-first plaintext reconstruction, forward matching, and $C[5]$ secondary filter for Variant~II on $12$-round \AESc{}.}
\label{tab:red-eqs-12r-kp}
\footnotesize
\setlength{\tabcolsep}{3.5pt}
\renewcommand{\arraystretch}{1.13}
\begin{tabular}{|>{\raggedright\arraybackslash}p{2.0cm}|>{\raggedright\arraybackslash}p{\dimexpr\textwidth-2.0cm-4\tabcolsep-1.2pt\relax}|}
\hline
\multicolumn{2}{|>{\raggedright\arraybackslash}p{\dimexpr\textwidth-2\tabcolsep-0.8pt\relax}|}{\textbf{Part A --- Outer-Slice Red Constants (0 S-boxes):}} \\ \hline
Slice (0 S-box) & $\widehat{Z}_0[3] = \gy{\widehat{\RK}_3[0]} \xor \hex{02}\,\gy{\widehat{Z}_0[0]} \xor \hex{03}\,\gy{\widehat{Z}_0[1]} \xor \gy{\widehat{Z}_0[2]}$, \;$\widehat{\RK}_{10}[15] = \gy{\widehat{\RK}_2[15]}$, \;$\widehat{\RK}_{11}[15] = \gy{\RK_3[15]}$, \;$\gy{P[4,8,9,12,14]} = 0^5$. \\ \hline
\multicolumn{2}{|>{\raggedright\arraybackslash}p{\dimexpr\textwidth-2\tabcolsep-0.8pt\relax}|}{\textbf{Part B --- Decoupled Plaintext Reconstruction $P(f, \widehat{\tau}_P, u_R)$ (9 S-boxes on $\le 2^{16}$ tuples/slice, $\widehat{\tau}_M$-free):}} \\ \hline
KS (5 S-box) & $s_0 = S(\gy{\widehat{\RK}_2[12]} \xor \hex{02}\,u_R)$, \;$s_1 = S(\rd{\widehat{\RK}_2[13]} \xor u_R)$, \;$s_2 = S(\gy{\widehat{\RK}_2[14]} \xor u_R)$, \;$s_3 = S(\gy{\widehat{\RK}_2[15]} \xor \hex{03}\,u_R)$ \\
          & $s_4 = S(\rd{\widehat{\RK}_1[12]} \xor S^{-1}(u_R))$ ($S^{-1}(Z_1[0])$ cancels analytically via $\gy{\widehat{Z}_1[0]} = 0$) \\
R0 (4 S-box) & $\widetilde{Z}_0[0..3] = \IMC(s_0, s_1, s_2, s_3)^\top$, \;$\widetilde{X}_0[0,5,10,15] = \ISB(\widehat{Z}_0[0..3] \xor \widetilde{Z}_0[0..3])$ \\
Output    & $P[0] = \rd{\widehat{P}[0]} \xor \widetilde{X}_0[0] \xor \hex{02}\,u_R$, \;$P[1,2] = \rd{\widehat{P}[1,2]} \xor (u_R, u_R)$, \;$P[3] = \rd{\widehat{P}[3]} \xor \hex{03}\,u_R \xor s_4$, \\
          & $P[5,10] = (\gy{\widehat{P}[5]}, \gy{\RK_0[10]}) \xor \widetilde{X}_0[5,10]$, \;$P[15] = \gy{\widehat{\RK}_2[11]} \xor \gy{\widehat{\RK}_2[15]} \xor \widetilde{X}_0[15]$, \;$P[6,7,11,13] \in \widehat{\tau}_P$. \\
\hline
\end{tabular}
\end{table}

\begin{figure}[t]
\hrule
\vspace{3pt}
\algtitle{algnum:12r-kp}{12-Round \AESc{} Single-Key Key-Recovery Attack (KP)}
\vspace{2pt}
\hrule
\vspace{3pt}
\begin{footnotesize}
\noindent\textbf{Input:} $D = 2^{126}$ known pairs $(P, C)$ under $K^* \in \{0,1\}^{256}$ and confirmation pairs $(P_{\mathrm{chk}}^{(1,2)}, C_{\mathrm{chk}}^{(1,2)})$. \quad \textbf{Output:} Secret key $K^*$.\par
\noindent\textbf{Offline (once):} Build the $2^{176}$-entry offline root table $\mathcal{T}'[\mathbf{c}']$ solving~\eqref{eq:12r-22byte-x7} ($2^{176.1}$ enc., $2^{173.0}$ blocks).\par
\noindent\textbf{Data Phase ($D = 2^{126}$ KP):} Filter observed pairs to $P \in \mathcal{P}_{\mathrm{KP}}$ of~\eqref{eq:pt-subspace-12r-kp} ($2^{86}$ expected), store $(C[2], C[5])$ in $\mathcal{T}_{\mathrm{data}}[P]$, and reserve two confirmation pairs $(P_{\mathrm{chk}}^{(1,2)}, C_{\mathrm{chk}}^{(1,2)})$.\par
\noindent\textbf{Online Key Recovery ($r = 4$ passes, $c_{\mathrm{pass}} = \widehat{Z}_0[2] \in \{0..3\}$):}
\begin{enumerate}
  \item \textbf{for} $c_{\mathrm{pass}} = 0, \dots, 3$ \textbf{and each} outer slice $f_{\mathrm{free}} \in \F_{2^8}^8$ (with~\eqref{eq:global-pin-12r-kp} fixed) \textbf{do}
  \item \quad Execute Step~2 of Table~\ref{tab:blue-eqs-12r-kp} ($1$ S-box) to obtain outer-slice constants and $\widehat{Z}_0[3]$, and clear $\mathcal{H}_R$.
  \item \quad Precompute Red Part~C of Table~\ref{tab:red-eqs-12r-kp}: $\mathcal{R}_M[\widehat{\tau}_M, u_R] \leftarrow (\widetilde{Y}_{11}[10], \widetilde{V}_{10}[9])$ ($11$ S-boxes on $2^{96}$ tuples) and small table $\mathcal{R}_K[\widehat{\RK}_9[12], u_R] \leftarrow \widetilde{\RK}_{12}[2]$ ($2$ S-boxes on $2^{16}$ tuples).
  \item \quad \textbf{for each} $(\widehat{\tau}_P, u_R) \in \F_{2^8}^{11}$ \textbf{do} reconstruct $P$ via Part~B ($\le 2^{16}$ small table) and \textbf{if} $P \in \mathcal{T}_{\mathrm{data}}$ ($2^{86}$ expected hits) \textbf{then}
  \item \qquad Read $(C[2], C[5]) \leftarrow \mathcal{T}_{\mathrm{data}}[P]$ and \textbf{for each} $\widehat{\tau}_M \in \F_{2^8}^{11}$ \textbf{do} insert $(u_R, \widetilde{V}_{10}[9], C[5])$ into $\mathcal{H}_R[\widehat{\tau}_P, \widehat{\tau}_M, \widetilde{Y}_{11}[10] \xor \widetilde{\RK}_{12}[2] \xor C[2]]$.
  \item \quad \textbf{for each} outer $22$-byte assignment $\mathbf{b} \setminus \{b_{22}\} \in \F_{2^8}^{22}$ \textbf{do}
  \item \qquad Execute Steps~3--6 of Table~\ref{tab:blue-eqs-12r-kp} ($54$ S-boxes, $\Delta^{(G,B',C')}$).
  \item \qquad \textbf{for each} $b_{22} = Y_4[3] \in \F_{2^8}$ \textbf{do}
  \item \qquad\quad Execute Step~7 ($17$ S-boxes, zero cross-round elim.) and assemble $\mathbf{c}'$ via~\eqref{eq:12r-22params}.
  \item \qquad\quad \textbf{for each} root $x = \RK_5[15] \in \mathcal{T}'[\mathbf{c}']$ (expected $1$ root) \textbf{do}
  \item \qquad\qquad Execute Step~9 ($101$ S-boxes) for $(\mathbf{x}, \widehat{\tau}, \widehat{\sigma}_{256}^{\mathrm{KR}})$ and $C[5]$ Blue inputs.
  \item \qquad\qquad \textbf{for each} $(u_R, \widetilde{V}_{10}[9], C[5]) \in \mathcal{H}_R[\widehat{\tau}, \widehat{\sigma}_{256}^{\mathrm{KR}}]$ ($0.25$ expected hits) \textbf{do}
  \item \qquad\qquad\quad Check $C[5]$ via Table~\ref{tab:red-eqs-12r-kp} Part~D ($4$ S-boxes) and \textbf{continue} if rejected.
  \item \qquad\qquad\quad Recover $K$ from $(\mathbf{x}, u_R)$ and \textbf{return} $K$ if $E_K(P_{\mathrm{chk}}^{(1,2)}) = C_{\mathrm{chk}}^{(1,2)}$.
\end{enumerate}
\end{footnotesize}
\vspace{1pt}
\hrule
\caption{Low-memory known-plaintext MITM key-recovery procedure for $12$-round \AESc{}.}
\label{alg:12r256-skkr-kp}
\end{figure}

\begin{table}[t]
\centering
\caption{Complexity accounting for Variant~II on $12$-round \AESc{} ($D{=}2^{126}$ KP, $r{=}4$, $N_{\mathrm{outer}}{=}2^{64}$ slices/pass, $M_{\mathrm{tot}}{=}2^{173.5}$ blocks, $63.2\%$ success).}
\label{tab:cost12r-kp-skkr}
\scriptsize
\setlength{\tabcolsep}{2.2pt}
\renewcommand{\arraystretch}{1.13}
\begin{tabular}{@{}lcccc@{}}
\toprule
Phase & S-Boxes & Unit Cost & Count / Slice & Total ($r{=}4$) \\
\midrule
$12$-round \AESc{} enc. & $236$ & $1.0000$ & Ref.\ unit & --- \\
\midrule
Offline root table $\mathcal{T}'$ (eval.\ + wr.) & $22$ & $1.0932$ & Once ($2^{176}$) & $2^{176.1}$ (once) \\
KP filter + $\mathcal{T}_{\mathrm{data}}$ wr. & --- & $0.0042 / 1.0000$ & Once ($2^{126} / 2^{86}$) & $2^{118.1}$ (once) \\
$\mathcal{T}_{\mathrm{data}}$ probes + $\mathcal{R}_M$ build & --- / $11$ & $1.0000 / 1.0466$ & $2^{88} / 2^{96}$ & $2^{162.1}$ \\
Outer slice (Step~2) & $1$ & $0.0042$ & $1$ & $2^{58.1}$ \\
Outer $\mathbf{b}\!\setminus\!\{b_{22}\}$ (Steps~3--6) & $54$ & $0.2288$ & $2^{176}$ & $0.0036 \cdot 2^{248}$ \\
Inner $b_{22}$ (Step~7) & $17$ & $0.0720$ & $2^{184}$ & $0.2881 \cdot 2^{248}$ \\
Post-table (Step~9) & $101$ & $0.4280$ & $2^{184}$ (exp.) & $1.7119 \cdot 2^{248}$ \\
$C[5]$ filter (Part~D)$^{\dagger}$ & $4$ & $0.0169$ & $2^{182}$ & $0.0169 \cdot 2^{248}$ \\
Full $12$R check ($P_{\mathrm{chk}}^{(1)}$)$^{\dagger}$ & $236$ & $1.0000$ & $2^{174}$ & $0.0039 \cdot 2^{248}$ \\
Confirm keys ($P_{\mathrm{chk}}^{(2)}$) & $236$ & $1.0000$ & $2^{46}$ & $2^{112.0}$ \\
Large-table accesses ($\mathcal{T}', \mathcal{H}_R, \mathcal{R}_M$) & --- & $1.0000$ & $2.0020 \cdot 2^{184}$ & $8.0078 \cdot 2^{248}$ \\
Small per-slice tables & --- & $0.0042$ & $0.0010 \cdot 2^{184}$ & $< 0.0001 \cdot 2^{248}$ \\
\midrule
\textbf{Total ($r{=}4$, $63.2\%$ success)} & --- & --- & $\mathbf{2.5081 \cdot 2^{184}}$ & $\mathbf{10.0322 \cdot 2^{248}}$ ($\mathbf{2^{251.3}}$) \\
\bottomrule
\multicolumn{5}{@{}p{0.97\textwidth}@{}}{\scriptsize $^{\dagger}$Per-slice count includes $p_{\mathrm{KP}} = 0.25$ (times $r \cdot N_{\mathrm{outer}} = 2^{66}$ for Total). Unit Cost includes $+1.0000$ per large-table write (for $\mathcal{T}'$ and $\mathcal{R}_M$ builds).}
\end{tabular}
\end{table}

\clearpage
\section{Key-Recovery Attacks on 11-Round \AESc{}}
\label{sec:aes256-11r-skkr}

This section presents three complementary single-key attacks on $11$-round \AESc{}, trading data complexity against offline memory.
All three use a three-round bijective initial structure, Blue-only enumeration, and decoupled two-stage Red-first evaluation.

\subsection{Low-Data Chosen-Plaintext Attack}
\label{sec:aes256-11r-cpa56}

\begin{figure}[p]
\centering
\resizebox{!}{0.76\textheight}{%
\includegraphics{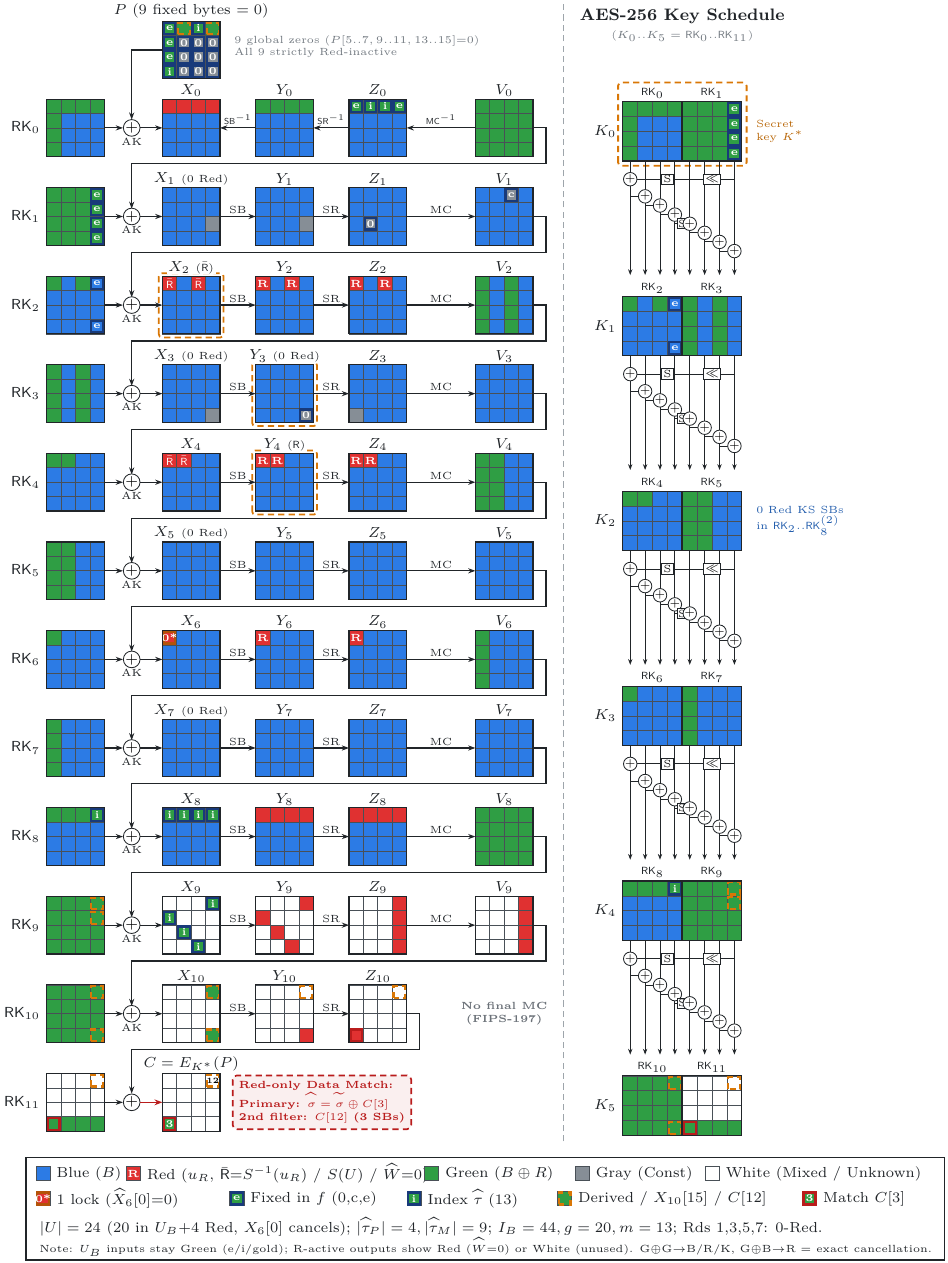}%
}
\caption{Characteristic for the low-data CP $11$-round \AESc{} attack from $(X_2, Y_3, Y_4)$, matching at $C[3]$ with filter at $C[12]$.}
\label{fig:trail11r-cpa56}
\end{figure}

\paragraph{MITM Characteristic.}
Fig.~\ref{fig:trail11r-cpa56} depicts the low-data chosen-plaintext characteristic starting from $(X_2, Y_3, Y_4) \in \F_{2^8}^{48}$.
Every assignment to $(X_2, Y_3, Y_4)$ bijectively determines a plaintext--key pair $(P, K) \in \F_{2^8}^{48}$ via
\begin{align}
  \RK_3 &= \MC(\SR(\SB(X_2))) \xor \ISB(Y_3), \label{eq:dis3-11r-cpa56-rk3}\\
  \RK_4 &= \MC(\SR(Y_3)) \xor \ISB(Y_4), \label{eq:dis3-11r-cpa56-rk4}
\end{align}
expanding bidirectionally to $\RK_0..\RK_{11}$, decrypting $X_2$ through Rounds~$1$--$0$ to $P$, and encrypting $Y_4$ through Rounds~$4$--$10$ to $C = Z_{10} \xor \RK_{11}$.

Across Rounds~$2$ and~$4$, four starting bytes follow a single-byte nonlinear Red relation with zero Blue part:
\begin{equation}
  X_2[0] = X_2[8] = S^{-1}(u_R), \qquad
  Y_4[0] = Y_4[4] = u_R, \qquad u_R \in \F_{2^8},
  \label{eq:curve11r-cpa56}
\end{equation}
leaving $I_B = 48 - 4 = 44$ free Blue starting bytes $\mathbf{x} \in \F_{2^8}^{44}$.
With $v(u_R) := (\hex{02}\,u_R, u_R, u_R, \hex{03}\,u_R)^\top$ and $e_0(u_R) := (S^{-1}(u_R), 0, 0, 0)^\top$, relation~\eqref{eq:curve11r-cpa56} and a single table-enforced zero-Blue state condition cancel four alternating middle rounds ($1$, $3$, $5$, and~$7$) with zero outer conditions ($F_0 = \emptyset$) and zero key-schedule cancellation conditions:
\begin{enumerate}
  \item \textbf{Cancellation of Rounds~$3$, $1$, and~$5$ with a $27$-word S-box-free key channel.}
  Because $Y_3$ carries zero Red bytes, Round~$3$ is completely Red-inactive ($\widetilde{X}_3 = \widetilde{V}_3 = 0$).
  By~\eqref{eq:dis3-11r-cpa56-rk3}--\eqref{eq:dis3-11r-cpa56-rk4}, $Y_2[0,8] = u_R$ and $X_4[0,4] = S^{-1}(u_R)$ induce $\widetilde{\RK}_3^{(0,2)} = v(u_R)$ and $\widetilde{\RK}_4^{(0,1)} = e_0(u_R)$, with all other columns zero.
  Backward expansion bypasses $\SW$ since $\widetilde{\RK}_3^{(3)} = 0$, giving $\widetilde{\RK}_2^{(0,2)} = e_0(u_R)$ ($\widetilde{\RK}_2^{(1,3)} = 0$) and $\widetilde{\RK}_1^{(0..3)} = v(u_R)$.
  Hence $\widetilde{\RK}_2$ cancels $\widetilde{X}_2[0,8]$ identically, leaving Round~$1$ completely Red-inactive ($\widetilde{X}_1 = \widetilde{V}_1 = 0$).
  In Round~$0$, $\widetilde{V}_0^{(0..3)} = v(u_R)$ inverts through $\IMC$ to $\widetilde{Z}_0[0,4,8,12] = u_R$ and zero elsewhere, confining Round-$0$ Red S-boxes to row~$0$ ($X_0[0,4,8,12]$).
  Meanwhile $\widetilde{\RK}_0^{(1..3)} = e_0(u_R)$ and $\widetilde{\RK}_0^{(0)} = e_0(u_R) \xor (s_{1,1}, s_{1,2}, s_{1,3}, s_{1,0})^\top$ for $s_{1,r'}:= S(\widehat{\RK}_1[12+r'] \xor v_{r'}(u_R))$, so the nine plaintext bytes $P[5..7,9..11,13..15]$ are Red-inactive.
  Forward expansion bypasses $\SW$ across $\RK_4^{(3)}..\RK_8^{(2)}$, giving $\widetilde{\RK}_5^{(0,1)} = v(u_R)$ (canceling $\widetilde{V}_4^{(0,1)}$ and making Round~$5$ Red-inactive), $\widetilde{\RK}_6^{(0)} = e_0(u_R)$, $\widetilde{\RK}_7^{(0)} = v(u_R)$, and $\widetilde{\RK}_8^{(0..3)} = e_0(u_R)$.

  \item \textbf{Single table-enforced zero-Blue condition canceling Round~$7$.}
  From Round~$5$, Red enters Round~$6$ solely at $X_6[0]$ with $\widetilde{X}_6[0] = \widetilde{\RK}_6[0] = S^{-1}(u_R)$.
  Enforcing the single zero-Blue condition
  \begin{equation}
    F_{\mathrm{tbl}} \;=\; \bigl\{\lk{\widehat{X}_6[0]}\bigr\} \;=\; \{0\}
    \label{eq:ftbl-11r-cpa56}
  \end{equation}
  via a key-independent precomputed root table sets $X_6[0] = S^{-1}(u_R)$ and $Y_6[0] = u_R$, so $\widetilde{V}_6^{(0)} = v(u_R) = \widetilde{\RK}_7^{(0)}$ cancels Round~$7$ completely ($\widetilde{X}_7 = \widetilde{V}_7 = 0$).
  Round~$8$ therefore enters with only row~$0$ active ($\widetilde{X}_8[0,4,8,12] = S^{-1}(u_R)$).
  Together,~\eqref{eq:curve11r-cpa56} and~\eqref{eq:ftbl-11r-cpa56} are equivalent to $Y_2[0] = Y_2[8] = Y_4[0] = Y_4[4] = Y_6[0] = u_R$.

  \item \textbf{Final-round matching at $C[3]$ and three-S-box filter at $C[12]$.}
  From Round~$8$, the four row-$0$ bytes $X_8[0,4,8,12]$ feed the four Round-$9$ bytes $X_9[12,1,6,11]$ of Column~$3$ ($V_9[12..15]$), and $V_9[15]$ feeds $X_{10}[15] \xrightarrow{\SB} Y_{10}[15] = Z_{10}[3]$.
  Because $\widehat{Z}_{10}[3] = 0$, ciphertext byte $C[3] = Z_{10}[3] \xor \RK_{11}[3]$ separates via~\eqref{eq:hat-split} into
  \begin{equation}
    \widehat{\sigma}_{11}^{\mathrm{CP}} \;=\; \widehat{\RK}_{11}[3], \qquad
    \widetilde{\sigma}_{11}^{\mathrm{CP}} \;=\; \widetilde{Y}_{10}[15] \xor \widetilde{\RK}_{11}[3], \qquad
    \widehat{\sigma}_{11}^{\mathrm{CP}} \;=\; \widetilde{\sigma}_{11}^{\mathrm{CP}} \xor C[3].
    \label{eq:match11r-cpa56}
  \end{equation}
  Because $V_9[12]$ shares Round-$9$ Column~$3$ with $V_9[15]$, its Red part $\widetilde{V}_9[12]$ comes free during $R_2$ and enables an exact three-S-box secondary filter on $C[12] = Y_{10}[12] \xor \RK_{11}[12]$ (Table~\ref{tab:red-eqs-11r-cpa56}), where the four equal row-$0$ columns of $\widetilde{\RK}_9$ cancel identically inside $\widetilde{\RK}_{11}[12] = S(\RK_{10}[12])$.
\end{enumerate}

In total, $|U| = 24$ Red-active S-boxes reconstruct $P$ and evaluate~\eqref{eq:match11r-cpa56}: $4$ pure-Red starting S-boxes ($X_2[0,8], Y_4[0,4]$, while $X_6[0]$ cancels analytically) and $20$ Blue-dependent S-boxes in $U_B$:
\begin{align}
  U_B = \bigl\{&\RK_1[12..15],\, Z_0[0,4,8,12],\, \RK_8[12],\, \RK_9[12], \nonumber\\
               &\RK_{10}[15],\, X_8[0,4,8,12],\, X_9[1,6,11,12],\, X_{10}[15]\bigr\}.
  \label{eq:ub-11r-cpa56}
\end{align}
Three additional Green S-boxes ($\RK_9[13]$, $\RK_{10}[12]$, and $X_{10}[12]$) run solely on one-byte hits for the $C[12]$ filter.
No S-box canceled by~\eqref{eq:ftbl-11r-cpa56} feeds back into $X_6[0]$, and the Blue phase never accesses $\mathcal{O}_{K^*}$ or $\mathcal{T}_{\mathrm{data}}$.

\paragraph{Full-Key Coverage.}
Alongside $F_{\mathrm{tbl}}$ of~\eqref{eq:ftbl-11r-cpa56}, we globally fix $12$ pure-Blue state bytes with zero key-schedule constraints:
\begin{align}
  F_P &= \bigl\{\gy{P[5..7]},\, \gy{P[9..11]},\, \gy{P[13..15]}\bigr\} = 0^9, \nonumber\\
  F_S &= \bigl\{\gy{V_1[8]} = c_{\mathrm{pass}},\, \gy{Y_3[15]} = 0,\, \gy{Z_1[6]} = 0\bigr\},
  \label{eq:global-pin-11r-cpa56}
\end{align}
confining every queried plaintext across all slices, Blue guesses, and $u_R \in \F_{2^8}$ to the $56$-bit subspace
\begin{equation}
  \mathcal{P}_{56} \;=\; \bigl\{P \in \F_{2^8}^{16} : P[5..7,9..11,13..15] = 0^9\bigr\},
  \qquad |\mathcal{P}_{56}| = 2^{56}.
  \label{eq:pt-subspace-11r-cpa56}
\end{equation}
The $13$ global and table-enforced pure-state constraints reduce the $45$-byte constrained parameter space to $2^{256}$ candidate $(P, K)$ pairs per pass ($N_{\mathrm{outer}} = 2^{88}$ slices $\times$ $2^{160}$ Blue guesses $\times$ $2^8$ values of $u_R$).
Because $F_P \cup F_S \cup F_{\mathrm{tbl}}$ imposes no pure-key relation, any secret key $K^* \in \{0,1\}^{256}$ has an expected $1.0$ solution inside $\mathcal{P}_{56}$ at $c_{\mathrm{pass}} = 0$, giving $1 - e^{-1} \approx 63.2\%$ success in $r = 1$ pass at $D = 2^{56}$ chosen plaintexts.

\paragraph{Guess-and-Determine Enumeration.}
The $32$ remaining bytes of the $44$-byte Blue basis partition into $11$ free outer bytes $f_{\mathrm{free}}$, $g = 20$ guessed Blue bytes $\mathbf{b} = (b_0,\dots,b_{19})$ with $b_{19} = \gr{X_3[8]}$ innermost, and $1$ table-solved byte $x := X_4[3]$ enforcing~\eqref{eq:ftbl-11r-cpa56}.
The $m = 13$ indexing bytes split cleanly into $\widehat{\tau} = (\widehat{\tau}_P, \widehat{\tau}_M) \in \F_{2^8}^4 \times \F_{2^8}^9$:
\begin{align}
  f_{\mathrm{free}} &= \bigl\{\gy{\widehat{P}[0..2]},\, \gy{\widehat{Z}_0[0,12]},\, \gy{\widehat{\RK}_1[12..15]},\, \gy{\RK_2[12,15]}\bigr\}, \nonumber\\
  \mathbf{b} &= \bigl(\gr{Z_0[1]},\, \gr{\RK_0[10]},\, \gr{X_1[6,11]},\, \gr{Z_1[0]},\, \gr{V_1[1,4,5]},\, \gr{\RK_2[5,11]}, \nonumber\\
             &\qquad \gr{X_2[14]},\, \gr{Y_2[7,9,10]},\, \gr{\widehat{V}_2[8]},\, \gr{\widehat{\RK}_3[1,2]},\, \gr{Y_3[2]},\, \gr{\widehat{\RK}_{10}[13]},\, \gr{X_3[8]}\bigr), \label{eq:11r-cpa56-seeds}\\
  \widehat{\tau}_P &= \bigl(\rd{\widehat{Z}_0[4,8]},\, \rd{\widehat{P}[3,8]}\bigr), \nonumber\\
  \widehat{\tau}_M &= \bigl(\rd{\widehat{\RK}_8[12]},\, \rd{\widehat{X}_8[0,4,8,12]},\, \rd{\widehat{X}_9[1,6,11,12]}\bigr). \nonumber
\end{align}
Dropping Red-active S-box outputs $\widehat{S(\RK_8[12])} = 0$, $\widehat{S(\RK_9[12..15])} = 0$, and $\widehat{S(\RK_{10}[15])} = 0$ yields the outer-slice shortcuts in Step~2 ($4$ S-boxes). Specifically, $\widehat{\RK}_2[8] = \gy{V_1[8]}$, $\widehat{P}[12] = \gy{\RK_2[12]} \xor \gy{V_1[8]}$, $\widehat{P}[4] = \gy{\widehat{P}[0]} \xor \rd{\widehat{P}[8]} \xor \gy{V_1[8]} \xor \hex{01}$, $\widehat{\RK}_9[12] = \gy{\widehat{\RK}_1[12]}$, $\widehat{\RK}_{10}[12] = \gy{\RK_2[12]} \xor \hex{10}$, and $\widehat{\RK}_{10}[15] = \widehat{X}_{10}[15] = \gy{\RK_2[15]}$.
Steps~3--5 close the outer $\mathbf{b}\setminus\{b_{19}\}$ loop in $46$ S-boxes using only local propagation, four single-column $4$-of-$8$ MDS inversions, and linear key shortcuts $\RK_2[13] = \gr{\widehat{\RK}_{10}[13]}$, $\widehat{\RK}_{10}[14] = \RK_4[10] \xor \RK_4[14]$, and $\widehat{\RK}_{11}[15] = \RK_3[15]$.

Entering the innermost $b_{19} = \gr{X_3[8]}$ loop (Step~6, $13$ S-boxes), only two column-difference identities are needed across the entire $11$-round attack, canceling $\RK_1$ via $\RK_1^{(1)} \xor \RK_1^{(2)} = \widehat{\RK}_3^{(0)} \xor \widehat{\RK}_3^{(2)}$ and $\RK_3^{(1)} \xor \RK_1^{(1)} = \widehat{\RK}_3^{(0)}$:
\begin{align}
  \Delta^{(A)} &:= V_0^{(1)} \xor V_0^{(2)} = X_1^{(1)} \xor X_1^{(2)} \xor \widehat{\RK}_3^{(0)} \xor \widehat{\RK}_3^{(2)}, \nonumber\\
  \Delta^{(B)} &:= V_2^{(1)} \xor V_0^{(1)} = X_3^{(1)} \xor X_1^{(1)} \xor \widehat{\RK}_3^{(0)}. \label{eq:dAB-11r-cpa56}
\end{align}
Write $\zeta^{(J)} := \IMC(\Delta^{(J)})$ for $J \in \{A, B\}$.
In Step~6, knowing $\Delta^{(A)}_{0,3}$ and $\zeta^{(A)}_{1,2}$ resolves $\Delta^{(A)}$ in one $4$-of-$8$ MDS inversion:
\begin{align}
  \Delta^{(A)}_1 &= \hex{d1}\,\Delta^{(A)}_0 \xor \hex{68}\,\Delta^{(A)}_3 \xor \hex{02}\,\zeta^{(A)}_1 \xor \hex{ba}\,\zeta^{(A)}_2, \nonumber\\
  \Delta^{(A)}_2 &= \Delta^{(A)}_0 \xor \Delta^{(A)}_3 \xor \hex{03}\,\zeta^{(A)}_1 \xor \hex{02}\,\zeta^{(A)}_2, \label{eq:dA-11r-cpa56}
\end{align}
deducing $\widehat{\RK}_3[9,10]$, $\RK_3[13,14]$, $\zeta^{(A)}_3 = Z_0[7] \xor Z_0[11]$, and $27/44$ Blue starting bytes (with $\widehat{\RK}_{11}[12] = \RK_3[12]$ already known for the $C[12]$ filter).
Because $\zeta^{(B)}_3 = Y_2[3] \xor Z_0[7] = \zeta^{(A)}_3 \xor Y_2[3] \xor Z_0[11]$, its $x$-free part is $\zeta^{(B)\circ}_3 := \zeta^{(A)}_3$. Setting $\zeta^{(B)\circ}_0 := \Delta^{(B)}_1 \xor \hex{02}\,\zeta^{(B)}_1 \xor \hex{03}\,\zeta^{(B)}_2 \xor \zeta^{(A)}_3$ yields $\Delta^{(B)\circ} := \MC(\zeta^{(B)\circ}_0, \zeta^{(B)}_1, \zeta^{(B)}_2, \zeta^{(A)}_3)^\top$ directly without matrix inversion.

Tracing the remaining unknown $x := X_4[3]$ forward to $\lk{\widehat{X}_6[0]} = V_5[0] \xor \widehat{\RK}_6[0]$ crosses \emph{exactly $25$} pure-Blue S-boxes:
{\scriptsize
\begin{alignat}{2}
  e_1 &= S(x) = Y_4[3], &\;
  e_2 &= S(x \xor c_2) = Y_2[3], \nonumber\\
  e_3 &= S(x \xor c_3) = Z_0[11], &\;
  e_4 &= S(x \xor c_4) = S(\RK_4[15]), \nonumber\\
  e_5 &= S(\hex{03}\,(e_2 \xor e_3) \xor c_5) = Y_3[4], &\;
  e_6 &= S(\hex{02}\,(e_2 \xor e_3) \xor c_6) = Y_3[6], \nonumber\\
  e_7 &= S(e_2 \xor e_3 \xor c_7) = Y_3[7], &\;
  e_8 &= S(\hex{02}\,e_5 \xor c_8) = Y_2[4], \nonumber\\
  e_9 &= S(e_5 \xor c_9) = Y_4[5], &\;
  e_{10} &= S(e_5 \xor c_{10}) = Y_4[6], \nonumber\\
  e_{11} &= S(x \xor \hex{03}\,e_5 \xor c_{11}) = Y_4[7], &\;
  e_{12} &= S(e_7 \xor c_{12}) = Y_4[9], \nonumber\\
  e_{13} &= S(\hex{03}\,e_7 \xor c_{13}) = Y_4[10], &\;
  e_{14} &= S(x \xor \hex{02}\,e_7 \xor c_{14}) = Y_4[11], \nonumber\\
  e_{15} &= S(\hex{03}\,e_6 \xor c_{15}) = Y_4[13], &\;
  e_{16} &= S(\hex{02}\,e_6 \xor c_{16}) = Y_4[14], \nonumber\\
  e_{17} &= S(x \xor e_6 \xor c_{17}) = Y_4[15], &\;
  e_{18} &= S(\hex{02}\,e_5 \xor e_7 \xor c_{18}) = Y_4[8], \nonumber\\
  e_{19} &= S(\hex{02}\,e_5 \xor c_{19}) = S(\RK_4[12]), &\;
  e_{20} &= S(e_2 \xor e_8 \xor c_{20}) = S(\RK_5[13]), \nonumber\\
  e_{22} &= S(\hex{02}\,e_5 \xor e_6 \xor c_{22}) = Y_4[12], &\;
  e_{23} &= S(\hex{03}\,e_9 \xor e_{13} \xor e_{17} \xor e_{19} \xor c_{23}) = Y_5[0], \nonumber\\
  e_{21} &= \mathrlap{S(e_1 \xor e_2 \xor e_8 \xor \hex{02}\,e_{12} \xor \hex{03}\,e_{16} \xor c_{21}) = Y_5[5],} && \nonumber\\
  e_{24} &= \mathrlap{S(e_2 \xor \hex{02}\,e_3 \xor e_8 \xor \hex{03}\,e_{11} \xor e_{15} \xor e_{18} \xor c_{24}) = Y_5[10],} && \nonumber\\
  e_{25} &= \mathrlap{S(\hex{03}\,e_2 \xor e_3 \xor e_4 \xor \hex{03}\,e_8 \xor e_{10} \xor \hex{02}\,e_{14} \xor \hex{03}\,e_{22} \xor c_{25}) = Y_5[15].} && \label{eq:11r-cpa56-25sb}
\end{alignat}
}
The single zero-Blue condition~\eqref{eq:ftbl-11r-cpa56} reduces identically to
\begin{equation}
  \widehat{X}_6[0](x) \;=\; c_0 \xor e_{20} \xor \hex{03}\,e_{21} \xor \hex{02}\,e_{23} \xor e_{24} \xor e_{25} \;=\; 0.
  \label{eq:11r-cpa56-x6}
\end{equation}
Define the $x$-free partial MixColumns vectors
{\footnotesize
\begin{align*}
  V_3^\circ[4..7] &:= \MC(0, Y_3[9], Y_3[14], Y_3[3])^\top, &
  V_3^\circ[8..11] &:= \MC(Y_3[8], Y_3[13], \gr{Y_3[2]}, 0)^\top, \\
  V_3^\circ[12..15] &:= \MC(Y_3[12], Y_3[1], 0, Y_3[11])^\top, &
  V_2^\circ[5..7] &:= \MC_{1..3}(0, \gr{Y_2[9]}, Y_2[14], 0)^\top.
\end{align*}
}%
All $25$ independent byte parameters $\mathbf{c} := (c_2,\dots,c_{25}, c_0) \in \F_{2^8}^{25}$ (with $c_1 \equiv 0$) follow directly by XOR from Step~6 with zero extra S-boxes:
{\scriptsize
\begin{align}
  c_2 &= V_3[3] \xor S(\RK_3[12]) \xor V_1[3], \quad
  c_3 = V_3[3] \xor S(\RK_3[12]) \xor \RK_2[7], \nonumber\\
  c_4 &= V_3[3] \xor \RK_2[7] \xor \gr{\RK_2[11]} \xor \gy{\RK_2[15]}, \quad
  c_5 = \Delta^{(B)\circ}_0 \xor X_1[4] \xor \widehat{\RK}_3[0], \nonumber\\
  c_6 &= \Delta^{(B)\circ}_2 \xor \gr{X_1[6]} \xor \gr{\widehat{\RK}_3[2]}, \quad
  c_7 = \Delta^{(B)\circ}_3 \xor X_1[7] \xor \widehat{\RK}_3[3], \nonumber\\
  c_8 &= \widehat{\RK}_4[0] \xor \gr{V_1[4]} \xor V_3^\circ[4], \quad
  c_9 = \RK_4[5] \xor V_3^\circ[5], \quad
  c_{10} = \RK_4[6] \xor V_3^\circ[6], \nonumber\\
  c_{11} &= \RK_2[7] \xor V_3[3] \xor V_3^\circ[7], \quad
  c_{12} = \RK_4[9] \xor V_3^\circ[9], \quad
  c_{13} = \RK_4[10] \xor V_3^\circ[10], \label{eq:11r-cpa56-25params}\\
  c_{14} &= \gr{\RK_2[11]} \xor \RK_2[7] \xor V_3[3] \xor V_3^\circ[11], \quad
  c_{15} = \RK_4[13] \xor V_3^\circ[13], \quad
  c_{16} = \RK_4[14] \xor V_3^\circ[14], \nonumber\\
  c_{17} &= c_4 \xor V_3^\circ[15], \quad
  c_{18} = \gy{V_1[8]} \xor V_3^\circ[4] \xor V_3^\circ[8], \quad
  c_{19} = \gy{\RK_2[12]} \xor \gy{V_1[8]} \xor V_3^\circ[4], \nonumber\\
  c_{21} &= \widehat{\RK}_5[1] \xor X_3[5] \xor V_2^\circ[5], \quad
  c_{20} = c_{21} \xor \RK_3[13] \xor \widehat{\RK}_3[9], \quad
  c_{22} = c_{19} \xor V_3^\circ[12], \nonumber\\
  c_{23} &= \widehat{\RK}_3[0], \quad
  c_{24} = c_6 \xor \widehat{\RK}_3[10] \xor \widehat{\RK}_5[2] \xor V_2^\circ[6] \xor \hex{02}\,Y_4[2], \nonumber\\
  c_{25} &= c_7 \xor \widehat{\RK}_3[3] \xor \widehat{\RK}_3[11] \xor \RK_3[15] \xor V_2^\circ[7] \xor Y_4[1], \quad
  c_0 = \widehat{\RK}_4[0] \xor \hex{04}. \nonumber
\end{align}
}
Because $c_0$ enters~\eqref{eq:11r-cpa56-x6} linearly, sweeping $(c_2,\dots,c_{25}, x) \in \F_{2^8}^{25}$ once offline constructs a key-independent universal lookup table $\mathcal{T}[\mathbf{c}]$ storing all roots $x = X_4[3]$ in $2^{200}$ two-byte entries ($2^{197.0}$ state blocks) and $(25/216 + 1.000) \cdot 2^{200} \approx 2^{200.2}$ encryptions.
After querying $\mathcal{T}[\mathbf{c}]$ in Step~7 (mean $1.00$ root per $\mathbf{b}$), Step~8 evaluates $e_1..e_4$ and recovers $Z_0[7] = \zeta^{(A)}_3 \xor e_3$ and $\bl{\mathbf{X_3[4,6,7]}} = (c_5, c_6, c_7) \xor (\hex{03}, \hex{02}, \hex{01})(e_2 \xor e_3)$ without matrix inversion. Local propagation then completes all $44$ starting bytes, $\widehat{\tau}$, $\widehat{\sigma}_{11}^{\mathrm{CP}}$, and $\widehat{\RK}_9[13]$ ($95$ S-boxes).

\begin{figure}[p]
\centering
\resizebox{!}{0.78\textheight}{%
\includegraphics{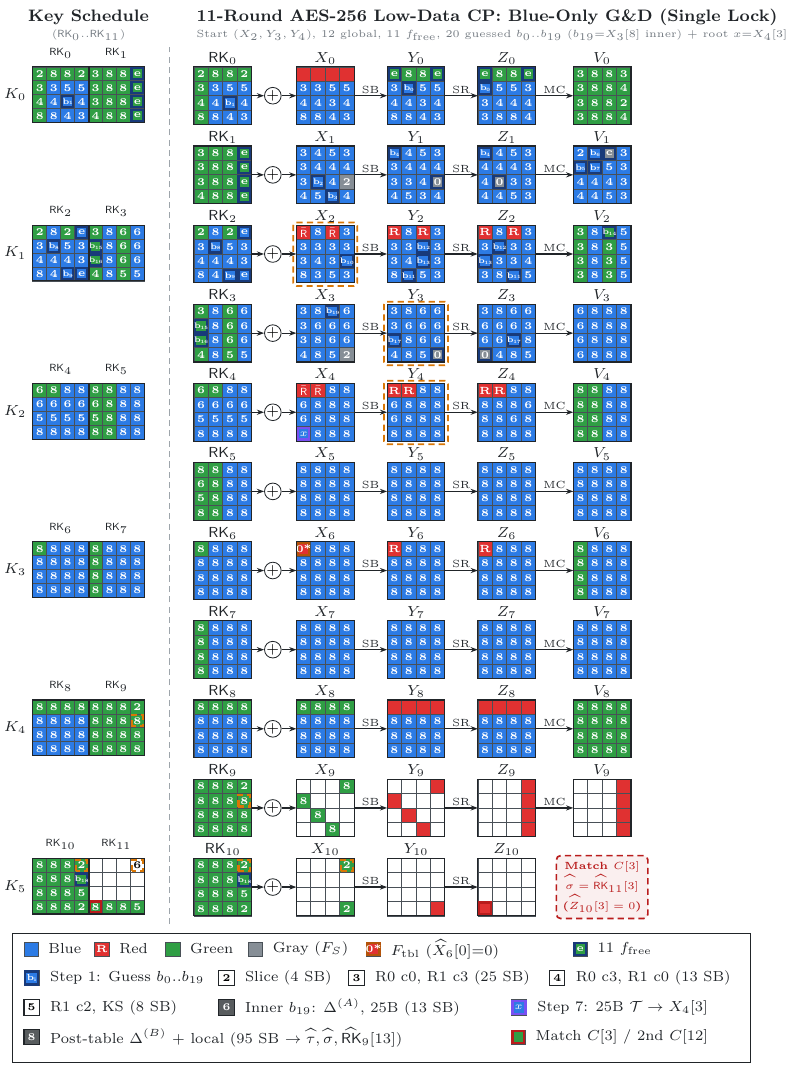}%
}
\caption{Blue-only guess-and-determine enumeration (Steps~1--8) for the single-lock low-data chosen-plaintext $11$-round \AESc{} attack (Table~\ref{tab:blue-eqs-11r-cpa56}).}
\label{fig:solver11r-cpa56}
\end{figure}

\begin{table}[p]
\centering
\caption{Blue-only guess-and-determine equations for Steps~1--8 of the low-data CP $11$-round \AESc{} attack (Fig.~\ref{fig:solver11r-cpa56}, zero data accesses).}
\label{tab:blue-eqs-11r-cpa56}
\footnotesize
\setlength{\tabcolsep}{2.3pt}
\renewcommand{\arraystretch}{0.88}

\end{table}

\begin{table}[!htbp]
\centering
\caption{Decoupled Red-first plaintext reconstruction, forward matching, and $C[12]$ filter for the low-data CP $11$-round \AESc{} attack.}
\label{tab:red-eqs-11r-cpa56}
\footnotesize
\setlength{\tabcolsep}{3.5pt}
\renewcommand{\arraystretch}{1.13}
%
\end{table}

\paragraph{Attack Procedure and Complexity.}
Fig.~\ref{fig:solver11r-cpa56} depicts the $8$-step Blue-only deduction, Table~\ref{tab:blue-eqs-11r-cpa56} lists the explicit Blue equations, Table~\ref{tab:red-eqs-11r-cpa56} gives the decoupled Red-first evaluation and $C[12]$ filter, and Algorithm~\ref{algnum:11r-cpa56} (Fig.~\ref{alg:11r256-cpa56}) specifies the complete attack.
Table~\ref{tab:cost11r-cpa56} details the exact S-box and memory-access accounting across $N_{\mathrm{outer}} = 2^{88}$ slices ($r = 1$ pass, $63.2\%$ success) under the $216$-S-box unit and Sect.~\ref{sec:notation}.

In the data phase, querying $\mathcal{O}_{K^*}$ on all $D = 2^{56}$ plaintexts in $\mathcal{P}_{56}$ stores $(C[3], C[12])$ in $\mathcal{T}_{\mathrm{data}}$ ($2^{53.0}$ blocks) in $2^{57.0}$ encryptions.
In each outer slice, Red Part~B and the Part~C key term $\mathcal{R}_K$ run on tiny per-slice tables ($\le 2^{16}$ entries), while $\mathcal{R}_M[\widehat{\tau}_M, u_R]$ precomputes $(\widetilde{\sigma}_{11}^{\mathrm{CP}}, \widetilde{V}_9[12])$ in $2^{80}$ two-byte entries ($2^{77.0}$ blocks, built across all slices in $2^{168.1}$ encryptions).
Split indexing probes $\mathcal{T}_{\mathrm{data}}$ on $2^{40}$ tuples $(\widehat{\tau}_P, u_R)$ per slice ($2^{128}$ total) and expands $\widehat{\tau}_M \in \F_{2^8}^9$, populating $\mathcal{H}_R$ with $2^{112}$ three-byte entries ($2^{109.6}$ blocks, cleared across slices) in $2^{201.0}$ total encryptions ($2^{-47} \cdot 2^{248}$, negligible).
Peak memory is dominated by the offline universal root table $\mathcal{T}$ ($M = 2^{200}$ two-byte entries $= 2^{197.0}$ state blocks).

On the Blue side ($2^{160}$ candidates/slice), Steps~3--5 amortize their $46$ S-boxes to $0.0008$ encryptions, Step~6 takes $13$ S-boxes ($0.0602$ encryptions), and Step~8 takes $95$ S-boxes ($0.4398$ encryptions).
Each $\mathcal{H}_R$ probe returns an expected $2^{112}/2^{112} = 1.0$ hit, so Part~D $C[12]$ filtering takes $3$ S-boxes ($0.0139$ encryptions) and full $11$-round checks against $(P_{\mathrm{chk}}^{(1)}, C_{\mathrm{chk}}^{(1)})$ on $2^{152}$ survivors per slice take $0.0039$ encryptions ($2^{112}$ false keys are rejected against $(P_{\mathrm{chk}}^{(2)}, C_{\mathrm{chk}}^{(2)})$).
Total cipher work across $2^{88}$ slices is $0.5186 \cdot 2^{248}$ encryptions.
Online large-table accesses comprise $1.0000 \cdot 2^{248}$ $\mathcal{T}$ lookups and $1.0000 \cdot 2^{248}$ $\mathcal{H}_R$ probes ($2.0000 \cdot 2^{248}$ encryptions). Writes to $\mathcal{H}_R$ and reads from $\mathcal{R}_M$ and $\mathcal{T}_{\mathrm{data}}$ contribute $< 2^{-47} \cdot 2^{248}$, and small per-slice tables ($\le 2^{16}$ entries) stay outside the Blue loop.
Summing both gives total time complexity ($r = 1$ pass, $63.2\%$ success):
\[
  T_{\mathrm{CP56}} \;=\; (0.5186 + 2.0000) \cdot 2^{248} \;=\; 2.5186 \cdot 2^{248} \;\approx\; 2^{249.3}.
\]

\begin{figure}[t]
\hrule
\vspace{3pt}
\algtitle{algnum:11r-cpa56}{11-Round \AESc{} Single-Key Key-Recovery Attack (Low-Data CP)}
\vspace{2pt}
\hrule
\vspace{3pt}
\begin{footnotesize}
\noindent\textbf{Input:} Encryption oracle $\mathcal{O}_{K^*}$ on $\mathcal{P}_{56}$ ($D = 2^{56}$ CP) and confirmation pairs $(P_{\mathrm{chk}}^{(1,2)}, C_{\mathrm{chk}}^{(1,2)})$. \quad \textbf{Output:} Secret key $K^*$.\par
\noindent\textbf{Offline (once):} Build the $2^{200}$-entry offline root table $\mathcal{T}[\mathbf{c}]$ solving~\eqref{eq:11r-cpa56-x6} ($2^{200.2}$ enc., $2^{197.0}$ blocks).\par
\noindent\textbf{Data Phase ($D = 2^{56}$ CP):} Query $\mathcal{O}_{K^*}$ on all $P \in \mathcal{P}_{56}$ of~\eqref{eq:pt-subspace-11r-cpa56}, store $(C[3], C[12])$ in $\mathcal{T}_{\mathrm{data}}[P]$, and reserve two confirmation pairs $(P_{\mathrm{chk}}^{(1,2)}, C_{\mathrm{chk}}^{(1,2)})$.\par
\noindent\textbf{Online Key Recovery ($r = 1$ pass, $c_{\mathrm{pass}} = V_1[8] = 0$):}
\begin{enumerate}
  \item \textbf{for each} outer slice $f_{\mathrm{free}} \in \F_{2^8}^{11}$ (with~\eqref{eq:global-pin-11r-cpa56} fixed) \textbf{do}
  \item \quad Execute Step~2 of Table~\ref{tab:blue-eqs-11r-cpa56} ($4$ S-boxes) and clear $\mathcal{H}_R$.
  \item \quad Precompute Red Part~C of Table~\ref{tab:red-eqs-11r-cpa56}: small table $\mathcal{R}_K[\widehat{\RK}_8[12], u_R]$ ($3$ S-boxes on $2^{16}$ tuples) and $\mathcal{R}_M[\widehat{\tau}_M, u_R] \leftarrow (\widetilde{\sigma}_{11}^{\mathrm{CP}}, \widetilde{V}_9[12])$ ($9$ S-boxes on $2^{80}$ tuples).
  \item \quad \textbf{for each} $(\widehat{\tau}_P, u_R) \in \F_{2^8}^5$ \textbf{do} reconstruct $P$ via Part~B ($\le 2^{16}$ small table), read $(C[3], C[12]) \leftarrow \mathcal{T}_{\mathrm{data}}[P]$, and \textbf{for each} $\widehat{\tau}_M \in \F_{2^8}^9$ \textbf{do} insert $(u_R, \widetilde{V}_9[12], C[12])$ into $\mathcal{H}_R[\widehat{\tau}_P, \widehat{\tau}_M, \widetilde{\sigma}_{11}^{\mathrm{CP}} \xor C[3]]$.
  \item \quad \textbf{for each} outer $19$-byte assignment $\mathbf{b} \setminus \{b_{19}\} \in \F_{2^8}^{19}$ \textbf{do}
  \item \qquad Execute Steps~3--5 of Table~\ref{tab:blue-eqs-11r-cpa56} ($46$ S-boxes).
  \item \qquad \textbf{for each} $b_{19} = X_3[8] \in \F_{2^8}$ \textbf{do}
  \item \qquad\quad Execute Step~6 ($13$ S-boxes, $\Delta^{(A)}, \Delta^{(B)\circ}$) and assemble $\mathbf{c} \in \F_{2^8}^{25}$ via~\eqref{eq:11r-cpa56-25params}.
  \item \qquad\quad \textbf{for each} root $x = X_4[3] \in \mathcal{T}[\mathbf{c}]$ (expected $1$ root) \textbf{do}
  \item \qquad\qquad Execute Step~8 ($95$ S-boxes) for $(\mathbf{x}, \widehat{\tau}, \widehat{\sigma}_{11}^{\mathrm{CP}}, \widehat{\RK}_9[13])$.
  \item \qquad\qquad \textbf{for each} $(u_R, \widetilde{V}_9[12], C[12]) \in \mathcal{H}_R[\widehat{\tau}, \widehat{\sigma}_{11}^{\mathrm{CP}}]$ \textbf{do}
  \item \qquad\qquad\quad Check $C[12]$ via Table~\ref{tab:red-eqs-11r-cpa56} Part~D ($3$ S-boxes) and \textbf{continue} if rejected.
  \item \qquad\qquad\quad Recover $K$ from $(\mathbf{x}, u_R)$ and \textbf{return} $K$ if $E_K(P_{\mathrm{chk}}^{(1,2)}) = C_{\mathrm{chk}}^{(1,2)}$.
\end{enumerate}
\end{footnotesize}
\vspace{1pt}
\hrule
\caption{Low-data chosen-plaintext key-recovery procedure for $11$-round \AESc{}.}
\label{alg:11r256-cpa56}
\end{figure}

\begin{table}[t]
\centering
\caption{Complexity accounting for the low-data CP $11$-round \AESc{} attack ($D{=}2^{56}$, $r{=}1$, $N_{\mathrm{outer}}{=}2^{88}$ slices, $M{=}2^{197.0}$ blocks, $63.2\%$ success).}
\label{tab:cost11r-cpa56}
\scriptsize
\setlength{\tabcolsep}{2.2pt}
\renewcommand{\arraystretch}{1.13}
\begin{tabular}{@{}lcccc@{}}
\toprule
Phase & S-Boxes & Unit Cost & Count / Slice & Total ($r{=}1$) \\
\midrule
$11$-round \AESc{} enc. & $216$ & $1.0000$ & Ref.\ unit & --- \\
\midrule
Offline root table $\mathcal{T}$ (eval.\ + wr.) & $25$ & $1.1157$ & Once ($2^{200}$) & $2^{200.2}$ (once) \\
Data table $\mathcal{T}_{\mathrm{data}}$ (query + wr.) & $216$ & $2.0000$ & Once ($2^{56}$) & $2^{57.0}$ (once) \\
Red Parts~B--C + $\mathcal{H}_R$ fill & $9$ & $1.0417 / 2.0000$ & $2^{80} / 2^{112}$ & $2^{201.0}$ \\
Outer slice (Step~2) & $4$ & $0.0185$ & $1$ & $2^{82.2}$ \\
Outer $\mathbf{b}\!\setminus\!\{b_{19}\}$ (Steps~3--5) & $46$ & $0.2130$ & $2^{152}$ & $0.0008 \cdot 2^{248}$ \\
Inner $b_{19}$ (Step~6) & $13$ & $0.0602$ & $2^{160}$ & $0.0602 \cdot 2^{248}$ \\
Post-table (Step~8) & $95$ & $0.4398$ & $2^{160}$ (exp.) & $0.4398 \cdot 2^{248}$ \\
$C[12]$ filter (Part~D) & $3$ & $0.0139$ & $2^{160}$ & $0.0139 \cdot 2^{248}$ \\
Full $11$R check ($P_{\mathrm{chk}}^{(1)}$) & $216$ & $1.0000$ & $2^{152}$ & $0.0039 \cdot 2^{248}$ \\
Confirm keys ($P_{\mathrm{chk}}^{(2)}$) & $216$ & $1.0000$ & $2^{24}$ & $2^{112.0}$ \\
Large-table accesses ($\mathcal{T}, \mathcal{H}_R$) & --- & $1.0000$ & $2.0000 \cdot 2^{160}$ & $2.0000 \cdot 2^{248}$ \\
Small per-slice tables & --- & $0.0046$ & $2^{40}$ & $2^{120.2}$ \\
\midrule
\textbf{Total ($r{=}1$, $63.2\%$ success)} & --- & --- & $\mathbf{2.5186 \cdot 2^{160}}$ & $\mathbf{2.5186 \cdot 2^{248}}$ ($\mathbf{2^{249.3}}$) \\
\bottomrule
\multicolumn{5}{@{}p{0.97\textwidth}@{}}{\scriptsize Unit Cost includes $+1.0000$ per large-table write (and $+1.0000$ per oracle query for $\mathcal{T}_{\mathrm{data}}$).}
\end{tabular}
\end{table}

\clearpage
\subsection{Chosen-Plaintext Attack}
\label{sec:aes256-11r-c0cpa}

\begin{figure}[p]
\centering
\resizebox{!}{0.76\textheight}{%
\includegraphics{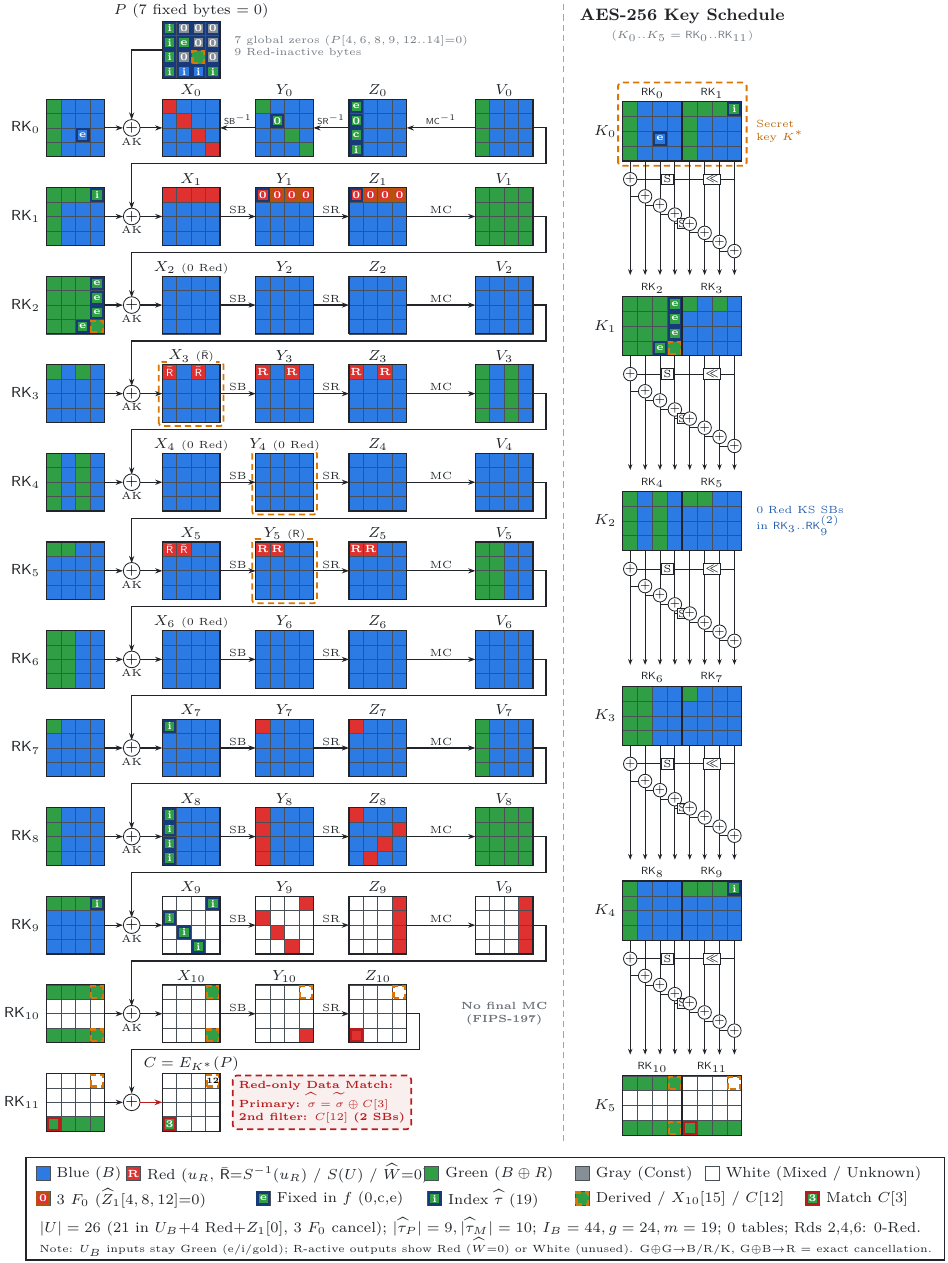}%
}
\caption{Characteristic for the CP $11$-round \AESc{} attack from $(X_3, Y_4, Y_5)$, matching at $C[3]$ with filter at $C[12]$.}
\label{fig:trail11r-c0cpa}
\end{figure}

\paragraph{MITM Characteristic.}
Fig.~\ref{fig:trail11r-c0cpa} depicts the zero-table chosen-plaintext characteristic on $11$-round \AESc{}, reusing the Rounds~$0$--$6$ structure of Sect.~\ref{sec:aes256-12r-skkr-trail} starting from $(X_3, Y_4, Y_5) \in \F_{2^8}^{48}$ under~\eqref{eq:dis3-12r-rk4}--\eqref{eq:dis3-12r-rk5} and~\eqref{eq:curve12r-skkr}, while dropping the fourth condition at $X_7[0]$ completely ($F_{\mathrm{tbl}} = \emptyset$).
Retaining only the three outer zero-Blue conditions $F_0 = \{\lk{\widehat{Z}_1[4,8,12]}\} = 0^3$ of~\eqref{eq:f0-12r-skkr} (Sect.~\ref{sec:aes256-12r-skkr}) cancels Rounds~$2$, $4$, and~$6$ to zero Red activity, keeps the $27$-word S-box-free key channel $\RK_3^{(0)}..\RK_9^{(2)}$, and leaves the nine plaintext bytes $P[4,6..9,11..14]$ Red-inactive.
Without a condition at $X_7[0]$, Red propagates forward from $X_7[0]$ through $Y_7[0]$ into Column~$0$ of Round~$8$ ($X_8[0..3]$), feeding the four Round-$9$ bytes $X_9[12,1,6,11]$ of Column~$3$ ($V_9[12..15]$).
Exactly as in~\eqref{eq:match11r-cpa56}, $V_9[15]$ feeds $X_{10}[15] \xrightarrow{\SB} Y_{10}[15] = Z_{10}[3]$ ($\widehat{Z}_{10}[3] = 0$), separating $C[3] = Z_{10}[3] \xor \RK_{11}[3]$ into
\begin{equation}
  \widehat{\sigma}_{11}^{\mathrm{ZT}} \;=\; \widehat{\RK}_{11}[3], \qquad
  \widetilde{\sigma}_{11}^{\mathrm{ZT}} \;=\; \widetilde{Y}_{10}[15] \xor \widetilde{\RK}_{11}[3], \qquad
  \widehat{\sigma}_{11}^{\mathrm{ZT}} \;=\; \widetilde{\sigma}_{11}^{\mathrm{ZT}} \xor C[3].
  \label{eq:match11r-c0cpa}
\end{equation}
Because $\widetilde{\RK}_9[13] = 0$ ($\RK_9[13]$ is pure Blue) and $\widetilde{\RK}_{10}[12] = \hex{02}\,u_R$, sharing Round-$9$ Column~$3$ provides $\widetilde{V}_9[12]$ for free and yields an exact two-S-box secondary filter on $C[12]$ (Table~\ref{tab:red-eqs-11r-c0cpa}), with the four equal row-$0$ columns of $\widetilde{\RK}_9$ again canceling inside $\widetilde{\RK}_{11}[12] = S(\RK_{10}[12])$.

In total, $|U| = 26$ Red-active S-boxes reconstruct $P$ and evaluate~\eqref{eq:match11r-c0cpa}: $4$ pure-Red starting S-boxes ($X_3[0,8], Y_5[0,4]$, while $Z_1[4,8,12]$ cancel analytically), the globally zeroed byte $\gy{\widehat{Z}_1[0]} = 0$ (which cancels $S^{-1}(u_R)$ analytically), and $21$ evaluated S-boxes in $U_B$:
\begin{align}
  U_B = \bigl\{&\RK_2[12..15],\, \RK_1[12],\, Z_0[0..3],\, \RK_9[12],\, \RK_{10}[15], \nonumber\\
               &X_7[0],\, X_8[0..3],\, X_9[1,6,11,12],\, X_{10}[15]\bigr\}.
  \label{eq:ub-11r-c0cpa}
\end{align}
Two additional Green S-boxes ($\RK_{10}[12]$ and $X_{10}[12]$) run solely on one-byte hits for the $C[12]$ filter.
Eliminating $F_{\mathrm{tbl}}$ removes precomputed root tables completely ($M_{\mathrm{tbl}} = T_{\mathrm{tbl}} = 0$).

\paragraph{Full-Key Coverage.}
Alongside $F_0$ of~\eqref{eq:f0-12r-skkr} (Sect.~\ref{sec:aes256-12r-skkr}), we globally fix $10$ pure-state bytes:
\begin{align}
  F_0 &= \bigl\{\lk{\widehat{Z}_1[4,8,12]}\bigr\} = 0^3, \qquad
  F_P = \bigl\{\gy{P[4,6,8,9,12..14]}\bigr\} = 0^7, \nonumber\\
  F_S &= \bigl\{\gy{\widehat{Z}_0[1]} = 0,\, \gy{\widehat{Z}_0[2]} = c_{\mathrm{pass}},\, \gy{\widehat{Z}_1[0]} = 0\bigr\},
  \label{eq:global-pin-11r-c0cpa}
\end{align}
confining every accessed plaintext to the $72$-bit subspace $\mathcal{P}_{\mathrm{CP}}$ of~\eqref{eq:pt-subspace-12r} (Sect.~\ref{sec:aes256-12r-skkr}).
The $13$ global pure-state constraints reduce the $45$-byte constrained parameter space to $2^{256}$ candidate $(P, K)$ pairs per pass ($N_{\mathrm{outer}} = 2^{56}$ slices $\times$ $2^{192}$ Blue guesses $\times$ $2^8$ values of $u_R$).
For any secret key $K^* \in \{0,1\}^{256}$, setting $c_{\mathrm{pass}} = 0$ yields an expected $1.0$ solution inside $\mathcal{P}_{\mathrm{CP}}$, achieving $63.2\%$ success in $r = 1$ pass at $D = 2^{72}$ chosen plaintexts.

\paragraph{Guess-and-Determine Enumeration.}
With no table-solved bytes, the $31$ remaining bytes of the $44$-byte Blue basis partition into $7$ free outer bytes $f_{\mathrm{free}}$ and $g = 24$ guessed Blue bytes $\mathbf{b} = (b_0,\dots,b_{23})$ with $b_{23} = \gr{Y_4[3]}$ innermost.
The $m = 19$ indexing bytes split cleanly into $\widehat{\tau} = (\widehat{\tau}_P, \widehat{\tau}_M) \in \F_{2^8}^9 \times \F_{2^8}^{10}$:
\begin{align}
  f_{\mathrm{free}} &= \bigl\{\gy{\widehat{P}[5]},\, \gy{\widehat{Z}_0[0]},\, \gy{\RK_0[10]},\, \gy{\widehat{\RK}_2[11..14]}\bigr\}, \nonumber\\
  \mathbf{b} &= \bigl(\gr{X_0[1,8,13]},\, \gr{\RK_0[6]},\, \gr{X_1[7,15]},\, \gr{Z_1[7,10]},\, \gr{\widehat{V}_1[0,2,14,15]},\, \gr{X_2[0,12]}, \nonumber\\
             &\qquad \gr{Z_2[1,8,13]},\, \gr{\widehat{\RK}_2[10]},\, \gr{X_3[2,12]},\, \gr{Y_3[11]},\, \gr{\widehat{V}_3[0]},\, \gr{\RK_3[15]},\, \gr{Y_4[3]}\bigr), \label{eq:11r-c0cpa-seeds}\\
  \widehat{\tau}_P &= \bigl(\rd{\widehat{\RK}_1[12]},\, \rd{\widehat{Z}_0[3]},\, \rd{\widehat{P}[0..3]},\, \rd{P[7,11]},\, \rd{\widehat{P}[15]}\bigr), \nonumber\\
  \widehat{\tau}_M &= \bigl(\rd{\widehat{\RK}_9[12]},\, \rd{\widehat{X}_7[0]},\, \rd{\widehat{X}_8[0..3]},\, \rd{\widehat{X}_9[1,6,11,12]}\bigr). \nonumber
\end{align}
Because $\widehat{X}_0[15] = 0$ gives $\rd{\widehat{P}[15]} = \RK_0[15] = \gy{\widehat{\RK}_2[11]} \xor \widehat{\RK}_2[15]$ and $\widehat{S(\RK_9[12])} = 0$ gives $\widehat{\RK}_{10}[15] = \widehat{\RK}_2[15]$, both $\widehat{\RK}_2[15]$ and $\widehat{\RK}_{10}[15] = \widehat{X}_{10}[15]$ equal $\gy{\widehat{\RK}_2[11]} \xor \rd{\widehat{P}[15]}$.
Because $b_{23} = \gr{Y_4[3]}$ sits innermost while $\gr{\widehat{V}_3[0]}$ moves to the outer loop, all six column-difference identities $\Delta^{(A)}$--$\Delta^{(F)}$ of~\eqref{eq:dAF-12r}--\eqref{eq:dEF-12r} run in outer Steps~4--6. Across Steps~3--6 this takes $71$ S-boxes and resolves $30/44$ Blue starting bytes plus $\widehat{\RK}_{11}[12] = \RK_3[12]$.
Inside Step~7 ($b_{23} = \gr{Y_4[3]}$), local propagation and two forward \MC{} columns (Round-$2$ Columns~$1$ and~$2$) need no cross-round eliminations or root tables. This resolves the remaining $13$ starting bytes, $\widehat{\tau}_P$, $\widehat{\tau}_M$, $\widehat{\sigma}_{11}^{\mathrm{ZT}} = \widehat{\RK}_{11}[3]$, and $\widehat{\RK}_{10}[12]$ in $84$ S-boxes (omitting $S(\RK_9[14,15])$).

\begin{figure}[p]
\centering
\resizebox{!}{0.78\textheight}{%
\includegraphics{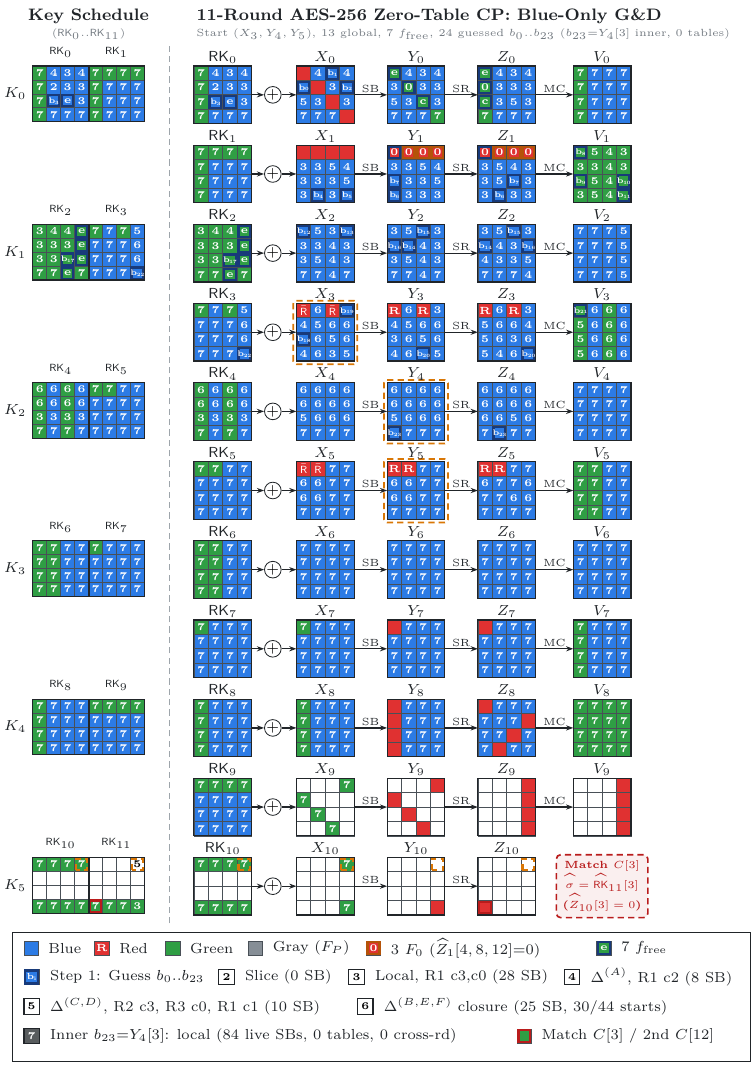}%
}
\caption{Blue-only guess-and-determine enumeration (Steps~1--7) for the CP $11$-round \AESc{} attack (Table~\ref{tab:blue-eqs-11r-c0cpa}).}
\label{fig:solver11r-c0cpa}
\end{figure}

\begin{table}[p]
\centering
\caption{Blue-only guess-and-determine equations for Steps~1--7 of the CP $11$-round \AESc{} attack (Fig.~\ref{fig:solver11r-c0cpa}, zero data accesses).}
\label{tab:blue-eqs-11r-c0cpa}
\footnotesize
\setlength{\tabcolsep}{2.3pt}
\renewcommand{\arraystretch}{0.88}

\end{table}

\begin{table}[!htbp]
\centering
\caption{Decoupled Red-first plaintext reconstruction, forward matching, and $C[12]$ filter for the CP $11$-round \AESc{} attack.}
\label{tab:red-eqs-11r-c0cpa}
\footnotesize
\setlength{\tabcolsep}{3.5pt}
\renewcommand{\arraystretch}{1.13}
%
\end{table}

\paragraph{Attack Procedure and Complexity.}
Fig.~\ref{fig:solver11r-c0cpa} depicts the $7$-step deduction, Table~\ref{tab:blue-eqs-11r-c0cpa} lists the Blue equations, Table~\ref{tab:red-eqs-11r-c0cpa} gives Red-first evaluation and the $C[12]$ filter, and Algorithm~\ref{algnum:11r-c0cpa} (Fig.~\ref{alg:11r256-c0cpa}) specifies the attack.
Table~\ref{tab:cost11r-c0cpa} details the complexity accounting across $N_{\mathrm{outer}} = 2^{56}$ slices ($r = 1$, $63.2\%$ success) under the $216$-S-box unit and Sect.~\ref{sec:notation}.

No offline root table is used ($M_{\mathrm{tbl}} = T_{\mathrm{tbl}} = 0$).
In the data phase, querying $\mathcal{O}_{K^*}$ on all $D = 2^{72}$ plaintexts in $\mathcal{P}_{\mathrm{CP}}$ stores $(C[3], C[12])$ in $\mathcal{T}_{\mathrm{data}}$ ($2^{69.0}$ blocks) in $2^{73.0}$ encryptions.
In each slice, Red Part~B and $\mathcal{R}_K[\widehat{\RK}_9[12], \widehat{P}[15], u_R] \leftarrow (r_{10}, \widetilde{\RK}_{11}[3])$ use small per-slice tables ($\le 2^{24}$ two-byte entries). Meanwhile, $\mathcal{R}_M[\widehat{X}_7[0], \widehat{X}_8[0..3], \widehat{X}_9[1,6,11,12], u_R]$ stores $(\widetilde{V}_9[15], \widetilde{V}_9[12])$ in $2^{80}$ two-byte entries ($2^{77.0}$ blocks, built in $2^{136.1}$ encryptions total).
Split indexing probes $\mathcal{T}_{\mathrm{data}}$ on $2^{80}$ tuples $(\widehat{\tau}_P, u_R)$ per slice ($2^{136}$ total) and expands $\widehat{\tau}_M \in \F_{2^8}^{10}$, computing one S-box $\widetilde{Y}_{10}[15]$ per insertion into $\mathcal{H}_R$ ($2^{160}$ three-byte entries $= 2^{157.6}$ blocks, cleared across slices) in $2^{217.0}$ total encryptions ($2^{-31} \cdot 2^{248}$, negligible).
Peak memory is solely $\mathcal{H}_R$, namely $M = 2^{160}$ three-byte entries $= 2^{157.6}$ state blocks.

On the Blue side ($2^{192}$ candidates/slice), Steps~3--6 amortize their $71$ S-boxes to $0.0013$ encryptions, and Step~7 takes $84$ S-boxes ($0.3889$ encryptions).
Each $\mathcal{H}_R$ probe returns an expected $2^{160}/2^{160} = 1.0$ hit, so Part~D $C[12]$ filtering takes $2$ S-boxes ($0.0093$ encryptions) and full $11$-round checks against $(P_{\mathrm{chk}}^{(1)}, C_{\mathrm{chk}}^{(1)})$ on $2^{184}$ survivors per slice take $0.0039$ encryptions ($2^{112}$ false keys are rejected against $(P_{\mathrm{chk}}^{(2)}, C_{\mathrm{chk}}^{(2)})$).
Total cipher work across $2^{56}$ slices is $0.4033 \cdot 2^{248}$ encryptions.
With no root table, online large-table accesses reduce to one $\mathcal{H}_R$ probe per Blue candidate ($1.0000 \cdot 2^{248}$ encryptions). Writes to $\mathcal{H}_R$ and reads from $\mathcal{R}_M$ and $\mathcal{T}_{\mathrm{data}}$ contribute $< 2^{-30} \cdot 2^{248}$, and small per-slice tables ($\le 2^{24}$ entries) stay outside the Blue loop.
Summing both gives total time complexity ($r = 1$ pass, $63.2\%$ success):
\[
  T_{\mathrm{ZT}} \;=\; (0.4033 + 1.0000) \cdot 2^{248} \;=\; 1.4033 \cdot 2^{248} \;\approx\; 2^{248.5}.
\]
The same basis supports a passive KP mode by filtering $D = 2^{126}$ pairs to $\mathcal{P}_{\mathrm{CP}}$ ($p_{\mathrm{KP}} = 1/4$) and running $r = 4$ passes over $c_{\mathrm{pass}} \in \{0..3\}$. It achieves $63.2\%$ success in $M = 2^{158}$ three-byte entries ($2^{155.6}$ blocks) and $T = 5.574 \cdot 2^{248} \approx 2^{250.5}$.

\begin{figure}[t]
\hrule
\vspace{3pt}
\algtitle{algnum:11r-c0cpa}{11-Round \AESc{} Single-Key Key-Recovery Attack (CP)}
\vspace{2pt}
\hrule
\vspace{3pt}
\begin{footnotesize}
\noindent\textbf{Input:} Encryption oracle $\mathcal{O}_{K^*}$ on $\mathcal{P}_{\mathrm{CP}}$ ($D = 2^{72}$ CP) and confirmation pairs $(P_{\mathrm{chk}}^{(1,2)}, C_{\mathrm{chk}}^{(1,2)})$. \quad \textbf{Output:} Secret key $K^*$.\par
\noindent\textbf{Data Phase ($D = 2^{72}$ CP):} Query $\mathcal{O}_{K^*}$ on all $P \in \mathcal{P}_{\mathrm{CP}}$ of~\eqref{eq:pt-subspace-12r} (Sect.~\ref{sec:aes256-12r-skkr}), store $(C[3], C[12])$ in $\mathcal{T}_{\mathrm{data}}[P]$, and reserve two confirmation pairs $(P_{\mathrm{chk}}^{(1,2)}, C_{\mathrm{chk}}^{(1,2)})$.\par
\noindent\textbf{Online Key Recovery ($r = 1$ pass, $c_{\mathrm{pass}} = \widehat{Z}_0[2] = 0$):}
\begin{enumerate}
  \item \textbf{for each} outer slice $f_{\mathrm{free}} \in \F_{2^8}^7$ (with~\eqref{eq:global-pin-11r-c0cpa} fixed) \textbf{do}
  \item \quad Execute Step~2 of Table~\ref{tab:blue-eqs-11r-c0cpa} ($0$ S-boxes) and clear $\mathcal{H}_R$.
  \item \quad Precompute Red Part~C of Table~\ref{tab:red-eqs-11r-c0cpa}: small table $\mathcal{R}_K$ ($2$ S-boxes on $2^{24}$ tuples) for $(r_{10}, \widetilde{\RK}_{11}[3])$ and $\mathcal{R}_M$ ($9$ S-boxes on $2^{80}$ tuples) for $(\widetilde{V}_9[15], \widetilde{V}_9[12])$.
  \item \quad \textbf{for each} $(\widehat{\tau}_P, u_R) \in \F_{2^8}^{10}$ \textbf{do} reconstruct $P$ via Part~B ($\le 2^{24}$ small table), read $(C[3], C[12]) \leftarrow \mathcal{T}_{\mathrm{data}}[P]$, and \textbf{for each} $\widehat{\tau}_M \in \F_{2^8}^{10}$ \textbf{do} compute $\widetilde{Y}_{10}[15]$ ($1$ S-box) and insert $(u_R, \widetilde{V}_9[12], C[12])$ into $\mathcal{H}_R[\widehat{\tau}_P, \widehat{\tau}_M, \widetilde{\sigma}_{11}^{\mathrm{ZT}} \xor C[3]]$.
  \item \quad \textbf{for each} outer $23$-byte assignment $\mathbf{b} \setminus \{b_{23}\} \in \F_{2^8}^{23}$ \textbf{do}
  \item \qquad Execute Steps~3--6 of Table~\ref{tab:blue-eqs-11r-c0cpa} ($71$ S-boxes, $\Delta^{(A..F)}$), obtaining $\widehat{\RK}_{11}[12] = \RK_3[12]$ in Step~5.
  \item \qquad \textbf{for each} $b_{23} = Y_4[3] \in \F_{2^8}$ \textbf{do}
  \item \qquad\quad Execute Step~7 ($84$ S-boxes, zero root tables) for $(\mathbf{x}, \widehat{\tau}, \widehat{\sigma}_{11}^{\mathrm{ZT}}, \widehat{\RK}_{10}[12])$.
  \item \qquad\quad \textbf{for each} $(u_R, \widetilde{V}_9[12], C[12]) \in \mathcal{H}_R[\widehat{\tau}, \widehat{\sigma}_{11}^{\mathrm{ZT}}]$ \textbf{do}
  \item \qquad\qquad Check $C[12]$ via Table~\ref{tab:red-eqs-11r-c0cpa} Part~D ($2$ S-boxes) and \textbf{continue} if rejected.
  \item \qquad\qquad Recover $K$ from $(\mathbf{x}, u_R)$ and \textbf{return} $K$ if $E_K(P_{\mathrm{chk}}^{(1,2)}) = C_{\mathrm{chk}}^{(1,2)}$.
\end{enumerate}
\end{footnotesize}
\vspace{1pt}
\hrule
\caption{Chosen-plaintext MITM key-recovery procedure for $11$-round \AESc{}.}
\label{alg:11r256-c0cpa}
\end{figure}

\begin{table}[t]
\centering
\caption{Complexity accounting for the CP $11$-round \AESc{} attack ($D{=}2^{72}$, $r{=}1$, $N_{\mathrm{outer}}{=}2^{56}$ slices, $M{=}2^{157.6}$ blocks, $63.2\%$ success).}
\label{tab:cost11r-c0cpa}
\scriptsize
\setlength{\tabcolsep}{2.2pt}
\renewcommand{\arraystretch}{1.13}
\begin{tabular}{@{}lcccc@{}}
\toprule
Phase & S-Boxes & Unit Cost & Count / Slice & Total ($r{=}1$) \\
\midrule
$11$-round \AESc{} enc. & $216$ & $1.0000$ & Ref.\ unit & --- \\
\midrule
Data table $\mathcal{T}_{\mathrm{data}}$ (query + wr.) & $216$ & $2.0000$ & Once ($2^{72}$) & $2^{73.0}$ (once) \\
Red Parts~B--C + $\mathcal{H}_R$ fill & $9 / 1$ & $1.0417 / 2.0046$ & $2^{80} / 2^{160}$ & $2^{217.0}$ \\
Outer slice (Step~2) & $0$ & $0.0000$ & $1$ & --- \\
Outer $\mathbf{b}\!\setminus\!\{b_{23}\}$ (Steps~3--6) & $71$ & $0.3287$ & $2^{184}$ & $0.0013 \cdot 2^{248}$ \\
Inner $b_{23}$ (Step~7) & $84$ & $0.3889$ & $2^{192}$ & $0.3889 \cdot 2^{248}$ \\
$C[12]$ filter (Part~D) & $2$ & $0.0093$ & $2^{192}$ & $0.0093 \cdot 2^{248}$ \\
Full $11$R check ($P_{\mathrm{chk}}^{(1)}$) & $216$ & $1.0000$ & $2^{184}$ & $0.0039 \cdot 2^{248}$ \\
Confirm keys ($P_{\mathrm{chk}}^{(2)}$) & $216$ & $1.0000$ & $2^{56}$ & $2^{112.0}$ \\
Large-table accesses ($\mathcal{H}_R$ probe) & --- & $1.0000$ & $1.0000 \cdot 2^{192}$ & $1.0000 \cdot 2^{248}$ \\
Small per-slice tables & --- & $0.0046$ & $2^{160}$ & $2^{208.2}$ \\
\midrule
\textbf{Total ($r{=}1$, $63.2\%$ success)} & --- & --- & $\mathbf{1.4033 \cdot 2^{192}}$ & $\mathbf{1.4033 \cdot 2^{248}}$ ($\mathbf{2^{248.5}}$) \\
\bottomrule
\multicolumn{5}{@{}p{0.97\textwidth}@{}}{\scriptsize Unit Cost includes $+1.0000$ per large-table write (and $+1.0000$ per oracle query for $\mathcal{T}_{\mathrm{data}}$). Total sums unrounded terms (rounded rows sum to $1.4034$).}
\end{tabular}
\end{table}

\clearpage
\subsection{Known-Plaintext Attack}
\label{sec:aes256-11r-kp}

\begin{figure}[p]
\centering
\resizebox{!}{0.76\textheight}{%
\includegraphics{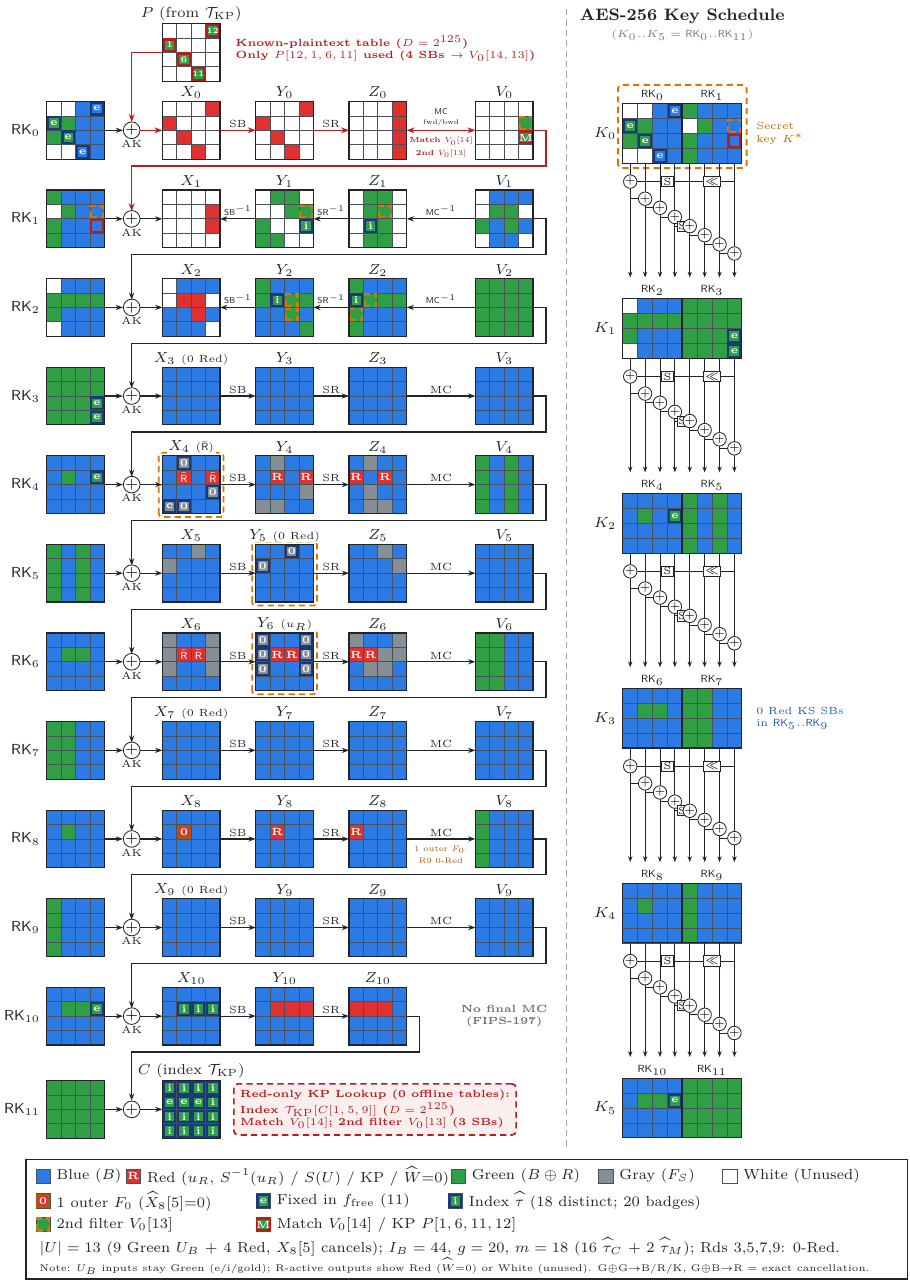}%
}
\caption{Characteristic for the KP $11$-round \AESc{} attack from $(X_4, Y_5, Y_6)$, matching at $V_0[14]$ with filter at $V_0[13]$.}
\label{fig:trail11r-skkr}
\end{figure}

\paragraph{MITM Characteristic.}
Fig.~\ref{fig:trail11r-skkr} depicts the zero-table known-plaintext characteristic starting from $(X_4, Y_5, Y_6) \in \F_{2^8}^{48}$.
Every assignment to $(X_4, Y_5, Y_6)$ bijectively determines a plaintext--key pair $(P, K) \in \F_{2^8}^{48}$: computing
\begin{align}
  \RK_5 &= \MC(\SR(\SB(X_4))) \xor \ISB(Y_5), \label{eq:dis3-11r-rk5}\\
  \RK_6 &= \MC(\SR(Y_5)) \xor \ISB(Y_6) \label{eq:dis3-11r-rk6}
\end{align}
yields two consecutive round keys that expand bidirectionally to $\RK_0..\RK_{11}$.
Decrypting $X_4$ backward through Rounds~$3$--$0$ recovers $P = X_0 \xor \RK_0$, and encrypting $Y_6$ forward through Rounds~$6$--$10$ produces $C = Z_{10} \xor \RK_{11}$.

Across Rounds~$4$ and~$6$, four starting bytes follow a single-byte nonlinear Red relation with zero Blue part:
\begin{equation}
  X_4[5] = X_4[13] = S^{-1}(u_R), \qquad
  Y_6[5] = Y_6[9] = u_R, \qquad u_R \in \F_{2^8},
  \label{eq:curve11r-skkr}
\end{equation}
leaving $I_B = 48 - 4 = 44$ free Blue starting bytes $\mathbf{x} \in \F_{2^8}^{44}$.
Define $e_1(u_R) := (0, S^{-1}(u_R), 0, 0)^\top$ and $v_1(u_R) := \MC(0, u_R, 0, 0)^\top = (\hex{03}\,u_R, \hex{02}\,u_R, u_R, u_R)^\top$.
Under~\eqref{eq:hat-split}, relation~\eqref{eq:curve11r-skkr} and a single outer zero-Blue condition cancel four alternating middle rounds ($3$, $5$, $7$, and~$9$) to zero Red activity with zero key-schedule cancellation conditions:
\begin{enumerate}
  \item \textbf{Cancellation of Rounds~$5$, $3$, and~$7$ with an S-box-free key channel.}
  Because $Y_5$ carries zero Red bytes, Round~$5$ is completely Red-inactive ($\widetilde{X}_5 = \widetilde{Y}_5 = \widetilde{Z}_5 = \widetilde{V}_5 = 0$).
  By~\eqref{eq:dis3-11r-rk5}--\eqref{eq:dis3-11r-rk6}, $Y_4[5,13] = u_R$ and $X_6[5,9] = S^{-1}(u_R)$ induce $\widetilde{\RK}_5^{(0)} = \widetilde{\RK}_5^{(2)} = v_1(u_R)$ and $\widetilde{\RK}_6^{(1)} = \widetilde{\RK}_6^{(2)} = e_1(u_R)$, with all other columns zero.
  Backward expansion bypasses $\SW$ on $\RK_5^{(3)}$ because $\widetilde{\RK}_5^{(3)} = 0$, giving $\widetilde{\RK}_4^{(1)} = \widetilde{\RK}_4^{(3)} = e_1(u_R)$ ($\widetilde{\RK}_4^{(0,2)} = 0$).
  Hence $\widetilde{\RK}_4$ cancels $\widetilde{X}_4[5,13] = S^{-1}(u_R)$ identically, leaving Round~$3$ completely Red-inactive ($\widetilde{X}_3 = \widetilde{Y}_3 = \widetilde{Z}_3 = \widetilde{V}_3 = 0$).
  Forward expansion bypasses $\SW$ across all five consecutive columns $\RK_5^{(3)}..\RK_9^{(3)}$, giving $\widetilde{\RK}_7^{(0,1)} = v_1(u_R)$, $\widetilde{\RK}_8^{(1)} = e_1(u_R)$, $\widetilde{\RK}_9^{(0)} = v_1(u_R)$, and $\widetilde{\RK}_{10}^{(1..3)} = e_1(u_R)$.
  In Round~$6$, $\widetilde{V}_6^{(0,1)} = v_1(u_R)$ cancels $\widetilde{\RK}_7^{(0,1)}$ identically, leaving Round~$7$ completely Red-inactive ($\widetilde{X}_7 = \widetilde{Y}_7 = \widetilde{Z}_7 = \widetilde{V}_7 = 0$).

  \item \textbf{Single outer zero-Blue condition canceling Round~$9$ and isolating Round~$10$.}
  From Round~$7$, Red enters Round~$8$ solely at $X_8[5]$ with $\widetilde{X}_8[5] = \widetilde{\RK}_8[5] = S^{-1}(u_R)$.
  Fixing the single outer zero-Blue condition
  \begin{equation}
    F_0 \;=\; \bigl\{\lk{\widehat{X}_8[5]}\bigr\} \;=\; \{0\}
    \label{eq:f0-11r-skkr}
  \end{equation}
  forces $X_8[5] = S^{-1}(u_R)$ and $Y_8[5] = Z_8[1] = u_R$, so $\widetilde{V}_8^{(0)} = v_1(u_R) = \widetilde{\RK}_9^{(0)}$ cancels Round~$9$ completely ($\widetilde{X}_9 = \widetilde{Y}_9 = \widetilde{Z}_9 = \widetilde{V}_9 = 0$).
  Round~$10$ therefore enters with only three active bytes, $\widetilde{X}_{10}[5,9,13] = S^{-1}(u_R)$, which shift to $Z_{10}[1,5,9]$.
  In the final key expansion, only $\RK_{10}[13]$ crosses a Red-active S-box $s_{10} := S(\widehat{\RK}_{10}[13] \xor S^{-1}(u_R))$, so all four columns of $\widetilde{\RK}_{11}$ equal $(\hex{03}\,u_R, \hex{02}\,u_R \xor s_{10}, u_R, u_R)^\top$.
  Together,~\eqref{eq:curve11r-skkr} and~\eqref{eq:f0-11r-skkr} are equivalent to the five-byte equality $Y_4[5] = Y_4[13] = Y_6[5] = Y_6[9] = Y_8[5] = u_R$.

  \item \textbf{Backward matching at $V_0[14]$ and three-S-box filter at $V_0[13]$.}
  Expanding backward from $(\RK_4, \RK_5)$ with $\widetilde{V}_3 = 0$ gives $\widetilde{\RK}_3^{(1..3)} = v_1(u_R)$ and $\widetilde{\RK}_3^{(0)} = v_1(u_R) \xor (0, s_4, 0, 0)^\top$, where $s_4 := S(\widehat{\RK}_4[13] \xor S^{-1}(u_R))$.
  Inverting $\MC$ on $V_2 = X_3 \xor \RK_3$ yields $\widetilde{Z}_2[5,9,13] = u_R$ and $\widetilde{Z}_2[0..3] = (\hex{0b}\,s_4, u_R \xor \hex{0e}\,s_4, \hex{09}\,s_4, \hex{0d}\,s_4)^\top$, with all nine remaining bytes of $Z_2$ Red-inactive.
  Continuing backward yields $\widetilde{\RK}_2^{(1..3)} = e_1(u_R)$, $\widetilde{\RK}_2[1,2] = (s_{3,2}, s_{3,3})$ for $s_{3,2} := S(\widehat{\RK}_3[14] \xor u_R)$ and $s_{3,3} := S(\widehat{\RK}_3[15] \xor u_R)$, and $\widetilde{\RK}_1^{(2,3)} = 0$.
  Hence $\RK_1[13,14]$ and $\RK_0[11,12]$ are pure Blue, while $\widetilde{\RK}_0[1] = s_{3,2}$ and $\widetilde{\RK}_0[6] = s_{3,3}$.
  Tracing Round~$1$ Column~$1$ backward through $Z_2[1] \to X_2[5]$ gives $\widetilde{V}_1[5] = \widetilde{X}_2[5] \xor S^{-1}(u_R)$ ($\widetilde{V}_1[4,6,7] = 0$), so $\widetilde{Z}_1[6] = \hex{09}\,\widetilde{V}_1[5]$ and $\widetilde{V}_0[14] = \widetilde{X}_1[14] = S^{-1}(\widehat{Z}_1[6] \xor \widetilde{Z}_1[6])$.
  Comparing $V_0[14] = X_1[14] \xor \RK_1[14]$ against the plaintext evaluation $V_0^{\mathrm{KP}}[14] = \MC_2(\SB(P[12,1,6,11] \xor \RK_0[12,1,6,11]))$ separates via~\eqref{eq:hat-split} (since $\widehat{X}_1[14] = 0$ and $\widetilde{\RK}_1[14] = 0$) into
  \begin{equation}
    \widehat{\sigma}_{11} \;=\; \widehat{V}_0[14] \;=\; \RK_1[14], \qquad
    \widetilde{\sigma}_{11} \;=\; V_0^{\mathrm{KP}}[14] \xor \widetilde{X}_1[14], \qquad
    \widehat{\sigma}_{11} \;=\; \widetilde{\sigma}_{11}.
    \label{eq:match11r-skkr}
  \end{equation}
  Evaluating $V_0^{\mathrm{KP}}[14]$ already computes $z_0[12..15] = \SB(P[12,1,6,11] \xor \RK_0[12,1,6,11])$, providing $V_0^{\mathrm{KP}}[13] = \MC_1(z_0[12..15])$ for free.
  Tracing Round~$1$ Column~$2$ backward through $Z_2[5,2]$ and $Z_1[9]$ computes $\widetilde{X}_1[13]$ in $3$ additional S-boxes, yielding an exact secondary filter $\RK_1[13] = V_0^{\mathrm{KP}}[13] \xor \widetilde{X}_1[13]$ on every one-byte match (Table~\ref{tab:red-eqs-11r-skkr}).
\end{enumerate}

In total, $|U| = 13$ Red-active S-boxes inside the characteristic determine $C$, $\RK_0[12,1,6,11]$, and $\widetilde{X}_1[14]$.
These consist of $4$ pure-Red starting S-boxes ($X_4[5,13]$ and $Y_6[5,9]$, while $X_8[5]$ cancels analytically) and $9$ Blue-dependent S-boxes in $U_B$:
\begin{equation}
  U_B \;=\; \bigl\{\RK_{10}[13],\, X_{10}[5,9,13],\, \RK_4[13],\, \RK_3[14,15],\, Z_2[1],\, Z_1[6]\bigr\},
  \label{eq:ub-11r-skkr}
\end{equation}
together with the $4$ Round-$0$ plaintext S-boxes $X_0[12,1,6,11]$ evaluated on known-plaintext hits.
Three additional Green S-boxes ($Z_2[5]$, $Z_2[2]$, and $Z_1[9]$) are evaluated solely on one-byte hits for the secondary $V_0[13]$ filter.
No S-box canceled by~\eqref{eq:f0-11r-skkr} feeds back into $X_8[5]$, and the Blue phase never accesses the known-plaintext table.

\paragraph{Full-Key Coverage.}
Inside the $24$-byte outer basis $f = F_0 \cup F_S \cup f_{\mathrm{free}}$, we globally fix $F_0 = \{\lk{\widehat{X}_8[5]}\} = \{0\}$ alongside $12$ pure-Blue starting bytes
\begin{align}
  F_S \;=\; \bigl\{&\gy{X_4[3]} = c_{\mathrm{pass}},\; \gy{X_4[4,7,14]} = 0^3,\; \gy{Y_5[1,8]} = 0^2, \nonumber\\
                   &\gy{Y_6[0..2,12..14]} = 0^6\bigr\},
  \label{eq:global-pin-11r}
\end{align}
leaving $11$ free outer bytes $f_{\mathrm{free}}$ spanning $N_{\mathrm{outer}} = 2^{88}$ disjoint slices per pass.
Because the $13$ global constraints $F_0 \cup F_S$ are pure state conditions imposing no key-schedule restriction, they reduce the $45$-byte constrained parameter space to $2^{256}$ candidate $(P, K)$ pairs per pass ($2^{88}$ slices $\times$ $2^{160}$ Blue guesses $\times$ $2^8$ values of $u_R$).
For any secret key $K^* \in \{0,1\}^{256}$ and fixed pass index $c_{\mathrm{pass}} \in \F_{2^8}$, an expected $1.0$ plaintext--ciphertext pair satisfies all constraints under standard MITM independence assumptions.
Collecting $D = 2^{125}$ known plaintext--ciphertext pairs into a known-plaintext table $\mathcal{T}_{\mathrm{data}}$ indexed by $(C[1], C[5], C[9])$, each pass hits $\mathcal{T}_{\mathrm{data}}$ with probability $p_{\mathrm{KP}} = D / 2^{128} = 1/8$.
Running $r = 8$ disjoint passes over $c_{\mathrm{pass}} \in \{0..7\}$ reuses the identical dataset $\mathcal{T}_{\mathrm{data}}$ and achieves standard success probability $1 - e^{-8 p_{\mathrm{KP}}} = 1 - e^{-1} \approx 63.2\%$.

\paragraph{Guess-and-Determine Enumeration.}
We partition the $44$-byte Blue basis into the $13$ globally fixed bytes $F_0 \cup F_S$ of~\eqref{eq:f0-11r-skkr} and~\eqref{eq:global-pin-11r}, $11$ free outer bytes $f_{\mathrm{free}}$, and $g = 20$ guessed Blue bytes $\mathbf{b} = (b_0,\dots,b_{19})$ with $b_{19} = \gr{X_4[1]}$ innermost, with no table-solved bytes.
The $m = 18$ indexing bytes split into $\widehat{\tau} = (\widehat{\tau}_C, \widehat{\tau}_M) \in \F_{2^8}^{16} \times \F_{2^8}^2$:
\begin{align}
  f_{\mathrm{free}} &= \bigl\{\gy{\widehat{C}[1,5,9]},\, \gy{\RK_0[12]},\, \gy{\widehat{\RK}_0[1,6]},\, \gy{\RK_0[11]},\, \gy{\widehat{\RK}_3[14,15]},\, \gy{\widehat{\RK}_4[13]},\, \gy{\widehat{\RK}_{10}[13]}\bigr\}, \nonumber\\
  \mathbf{b} &= \bigl(\gr{X_4[0,2,8..10,15]},\, \gr{Y_5[0,2,4,6,10,11,13,15]}, \nonumber\\
             &\qquad \gr{Y_6[6..8,11,15]},\, \gr{X_4[1]}\bigr), \label{eq:11r-skkr-seeds}\\
  \widehat{\tau}_C &= \bigl(\rd{\widehat{X}_{10}[5,9,13]},\, \rd{\widehat{C}[0,2..4,6..8,10..15]}\bigr), \nonumber\\
  \widehat{\tau}_M &= \bigl(\rd{\widehat{Z}_2[1]},\, \rd{\widehat{Z}_1[6]}\bigr). \nonumber
\end{align}
Because no precomputed root table is needed, the entire $8$-step Blue-only deduction resolves all $44$ Blue starting bytes and all indexing and matching bytes using only four linear key-schedule identities and single-column $4$-of-$8$ \MC{}/\IMC{} inversions.
In Step~2 (outer slice), dropping the Red-active S-box outputs $\widehat{Y}_{10}[5,9,13] = 0$, $\widehat{S(\RK_{10}[13])} = 0$, and $\widehat{S(\RK_3[15])} = 0$ immediately gives $\widehat{\RK}_{11}[1,5,9] = \gy{\widehat{C}[1,5,9]}$, $\widehat{\RK}_9[1] = \gy{\widehat{C}[1]}$, and $\RK_4[6] = \gy{\widehat{\RK}_0[6]}$.
The odd-round key recurrence then propagates back to $\RK_9[5,9]$, $\widehat{\RK}_7[5] = \gy{\widehat{C}[5]}$, $\RK_7[9] = \gy{\widehat{C}[1]} \xor \gy{\widehat{C}[9]}$, and $\widehat{\RK}_5[9] = \gy{\widehat{C}[1]} \xor \gy{\widehat{C}[5]} \xor \gy{\widehat{C}[9]}$, while $\widehat{X}_4[13] = 0$ fixes $V_3[13] = \gy{\widehat{\RK}_4[13]}$.
In Step~6, the two-step \AESc{} linear key identity $\RK_r^{(c)} \xor \RK_r^{(c-2)} = \RK_{r-4}^{(c)}$ ($c \in \{2,3\}$) supplies three pure-Blue bridges without S-boxes:
\begin{align}
  \RK_4[4] &= \gy{\RK_0[12]} \xor \RK_4[12], \qquad
  \RK_4[3] = \gy{\RK_0[11]} \xor \RK_4[11], \nonumber\\
  \RK_2[8] &= \RK_6[8] \xor \RK_6[0].
  \label{eq:ks-ids-11r}
\end{align}
Every remaining deduction in Steps~3--8 uses only local S-box/XOR propagation and standard single-column $4$-of-$8$ \MC{}/\IMC{} inversions (six in outer Steps~3--6 and one in inner Step~7 on Round-$4$ Column~$3$), with zero cross-round linear eliminations.
Moreover, the primary Blue matching value $\widehat{\sigma}_{11} = \widehat{V}_0[14] = \RK_1[14] = \gy{\widehat{\RK}_3[14]} \xor \widehat{\RK}_5[10] \xor \RK_5[6]$ is already resolved in outer Step~3, before entering the innermost $b_{19} = \gr{X_4[1]}$ loop.

\begin{figure}[p]
\centering
\resizebox{!}{0.78\textheight}{%
\includegraphics{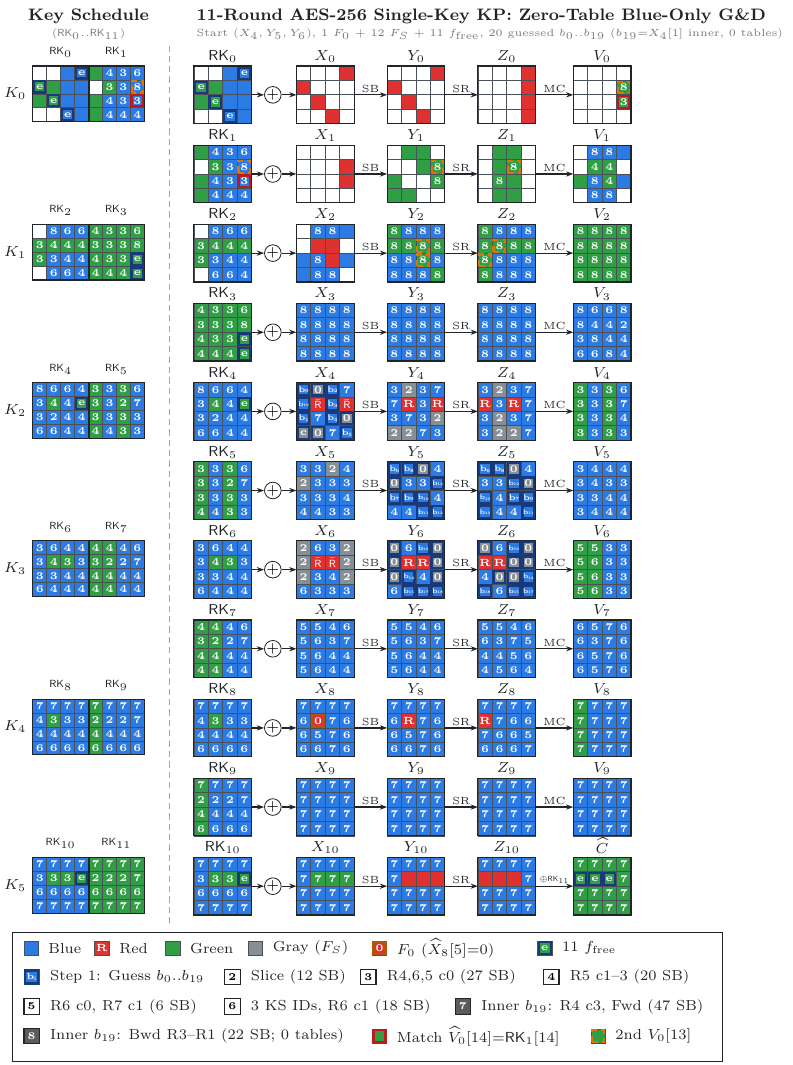}%
}
\caption{Blue-only guess-and-determine enumeration (Steps~1--8) for the KP $11$-round \AESc{} attack (Table~\ref{tab:blue-eqs-11r-skkr}).}
\label{fig:solver11r-skkr}
\end{figure}

Fig.~\ref{fig:solver11r-skkr} depicts the $8$-step Blue-only deduction, Table~\ref{tab:blue-eqs-11r-skkr} lists the explicit Blue equations, and Table~\ref{tab:red-eqs-11r-skkr} gives the complete decoupled Red-first known-plaintext lookup, backward matching evaluation, and three-S-box $V_0[13]$ filter.
Moving Steps~3--6 outside the innermost loop on $b_{19} = \gr{X_4[1]}$ amortizes their $71$ S-boxes to $71/256 \approx 0.28$ S-boxes.
Inside the innermost loop, Step~7 completes all $44$ Blue starting bytes and propagates forward through Rounds~$4$--$10$ to output $\widehat{\tau}_C$ in $47$ S-boxes.
Step~8 then propagates backward through Rounds~$3$--$1$ to output $\widehat{\tau}_M$ and the Blue inputs of $V_0[13]$ in $22$ S-boxes, totaling $69.28 / 216 = 0.321$ encryptions of Blue work per candidate.
On the Red side, $R_1$ (Part~B) uses only $4$ S-boxes on at most $2^{16}$ tuples per slice to compute the $3$-byte lookup index $(C[1], C[5], C[9])$ into $\mathcal{T}_{\mathrm{data}}$ and the linear offset $\widetilde{\RK}_{11}$ recovering all $13$ remaining bytes of $\widehat{\tau}_C$.
$R_2$ (Part~C) evaluates the $4$ Round-$0$ plaintext S-boxes once per retrieved known-plaintext pair ($2^{133}$ pairs/slice) to form both $V_0^{\mathrm{KP}}[14]$ and $V_0^{\mathrm{KP}}[13]$, then expands $\widehat{\tau}_M \in \F_{2^8}^2$ using precomputed $\widetilde{X}_1[14]$ ($5$ S-boxes on $\le 2^{24}$ tuples/slice) to populate $\mathcal{H}_R$.
Per-hit $V_0[13]$ filtering (Part~D) requires only $3$ S-boxes ($3/216 = 0.014$ encryptions) without re-evaluating Round~$0$.

\begin{table}[p]
\centering
\caption{Blue-only guess-and-determine equations for Steps~1--8 of the KP $11$-round \AESc{} attack (Fig.~\ref{fig:solver11r-skkr}, zero data accesses).}
\label{tab:blue-eqs-11r-skkr}
\footnotesize
\setlength{\tabcolsep}{2.3pt}
\renewcommand{\arraystretch}{0.86}

\end{table}

\begin{table}[!htbp]
\centering
\caption{Decoupled Red-first lookup, backward matching, and $V_0[13]$ filter for the KP $11$-round \AESc{} attack.}
\label{tab:red-eqs-11r-skkr}
\footnotesize
\setlength{\tabcolsep}{3.5pt}
\renewcommand{\arraystretch}{1.13}
%
\end{table}

\paragraph{Attack Procedure and Complexity.}
Algorithm~\ref{algnum:11r256-skkr} (Fig.~\ref{alg:11r256-skkr}) specifies the attack on $11$-round \AESc{}.
Table~\ref{tab:cost11r-skkr} gives the exact S-box and memory-access accounting per outer slice ($2^{168}$ tested $(P, K)$ pairs) and across all $r = 8$ passes ($N_{\mathrm{outer}} = 2^{88}$ slices/pass) under the $216$-S-box reference unit and Sect.~\ref{sec:notation}.

No offline root table is used ($0$ entries, $0$ offline time).
In the data collection phase, the adversary observes $D = 2^{125}$ known pairs $(P, C)$ under $K^*$ and indexes them by $(C[1], C[5], C[9])$ in $\mathcal{T}_{\mathrm{data}}$.
Each entry stores only the $13$ remaining ciphertext bytes and the $4$ diagonal plaintext bytes $P[12,1,6,11]$, requiring $17 \cdot 2^{125}$ bytes ($\approx 2^{125.1}$) state blocks.
In each outer slice, precomputing Red Part~B ($4$ S-boxes) and the Part~C key-schedule and Round-$2$/$1$ terms ($5$ S-boxes) uses small per-slice tables of at most $2^{24}$ one-byte entries.
Probing $\mathcal{T}_{\mathrm{data}}[C[1,5,9]]$ on $2^{32}$ tuples $(\rd{\widehat{X}_{10}[5,9,13]}, u_R)$ per slice returns an expected $2^{32} \cdot 2^{125} / 2^{24} = 2^{133}$ pairs.
Expanding each retrieved pair over all $2^{16}$ choices of $\widehat{\tau}_M = (\rd{\widehat{Z}_2[1]}, \rd{\widehat{Z}_1[6]})$ inserts $M_{\mathrm{HT}} = 2^{149}$ two-byte entries $(u_R, V_0^{\mathrm{KP}}[13])$ into $\mathcal{H}_R[\widehat{\tau}_C, \widehat{\tau}_M, \widetilde{\sigma}_{11}]$.
Clearing and reusing $\mathcal{H}_R$ across outer slices caps peak memory at $M = 2^{149}$ two-byte entries, or $2 \cdot 2^{149}$ bytes ($2^{146.0}$) $128$-bit state blocks (dominating $\mathcal{T}_{\mathrm{data}}$).

Across $r = 8$ disjoint passes ($2^{91}$ total slices), building $\mathcal{T}_{\mathrm{data}}$ takes $2^{125.0}$ encryptions, Step~2 takes $2^{86.8}$ encryptions, Red Parts~B--C take $4 \cdot 2^{224}/216 \approx 2^{218.2}$ encryptions, and $\mathcal{T}_{\mathrm{data}}$ reads take $2^{224.0}$ encryptions (all negligible).
In each outer slice, Steps~3--6 evaluate $71$ S-boxes on $2^{152}$ outer assignments ($0.0103 \cdot 2^{248}$ encryptions across $r = 8$ passes).
Inside the innermost $b_{19} = \gr{X_4[1]}$ loop ($2^{160}$ candidates/slice, $8 \cdot 2^{248}$ total), Step~7 evaluates $47$ S-boxes ($1.7407 \cdot 2^{248}$) and Step~8 evaluates $22$ S-boxes ($0.8148 \cdot 2^{248}$).
Each probe to $\mathcal{H}_R[\widehat{\tau}_C, \widehat{\tau}_M, \widehat{\sigma}_{11}]$ returns an expected $2^{149}/2^{152} = 1/8$ one-byte hits ($2^{157}$ hits/slice, $2^{248}$ total).
Filtering each hit on $V_0[13]$ via Part~D costs $3/216 = 0.0139$ encryptions ($0.0139 \cdot 2^{248}$ total) and leaves $2^{240}$ two-byte candidates ($2^{149}$/slice).
Testing these $2^{240}$ candidates against $(P_{\mathrm{chk}}^{(1)}, C_{\mathrm{chk}}^{(1)})$ costs $0.0039 \cdot 2^{248}$ encryptions, leaving $2^{112}$ false keys rejected against $(P_{\mathrm{chk}}^{(2)}, C_{\mathrm{chk}}^{(2)})$ in negligible time ($2.5836 \cdot 2^{248}$ total cipher work).
Online large-table random accesses across $r = 8$ passes comprise $8.0000 \cdot 2^{248}$ $\mathcal{H}_R$ probes and $2^{240} = 0.0039 \cdot 2^{248}$ $\mathcal{H}_R$ writes ($8.0039 \cdot 2^{248}$ encryptions). Reading $(s_4, S^{-1}(u_R))$ from Part~C's small per-slice table during Part~D runs at rate $1$ ($2^{248}$ total hits) and adds $1/216 = 0.0046 \cdot 2^{248}$ encryptions.
Summing all contributions gives total time complexity ($63.2\%$ success):
\[
  T_{\mathrm{KP}} \;=\; (2.5836 + 8.0039 + 0.0046) \cdot 2^{248} \;=\; 10.5922 \cdot 2^{248} \;\approx\; 2^{251.4}.
\]

\begin{figure}[t]
\hrule
\vspace{3pt}
\algtitle{algnum:11r256-skkr}{11-Round \AESc{} Single-Key Key-Recovery Attack (KP)}
\vspace{2pt}
\hrule
\vspace{3pt}
\begin{footnotesize}
\noindent\textbf{Input:} $D = 2^{125}$ known pairs $(P, C)$ under $K^* \in \{0,1\}^{256}$ and confirmation pairs $(P_{\mathrm{chk}}^{(1,2)}, C_{\mathrm{chk}}^{(1,2)})$. \quad \textbf{Output:} Secret key $K^*$.\par
\noindent\textbf{Data Phase ($D = 2^{125}$ KP):} Collect $2^{125}$ known pairs $(P, C)$, storing $(C[0,2..4,6..8,10..15], P[12,1,6,11])$ in $\mathcal{T}_{\mathrm{data}}[C[1,5,9]]$, and reserve two confirmation pairs $(P_{\mathrm{chk}}^{(1,2)}, C_{\mathrm{chk}}^{(1,2)})$.\par
\noindent\textbf{Online Key Recovery ($r = 8$ choices of $c_{\mathrm{pass}} = X_4[3] \in \{0..7\}$):}
\begin{enumerate}
  \item \textbf{for} $c_{\mathrm{pass}} = 0, \dots, 7$ \textbf{and each} outer slice $f_{\mathrm{free}} \in \F_{2^8}^{11}$ (with~\eqref{eq:f0-11r-skkr} and~\eqref{eq:global-pin-11r} fixed) \textbf{do}
  \item \quad Execute Step~2 of Table~\ref{tab:blue-eqs-11r-skkr} ($12$ S-boxes) and clear $\mathcal{H}_R$.
  \item \quad Precompute Red Part~B ($4$ S-boxes on $\le 2^{16}$ tuples) and the KS and Round-$2$/$1$ terms of Part~C ($5$ S-boxes on $\le 2^{24}$ tuples) in Table~\ref{tab:red-eqs-11r-skkr}.
  \item \quad \textbf{for each} $(\widehat{X}_{10}[5,9,13], u_R) \in \F_{2^8}^4$ \textbf{do} form $(C[1], C[5], C[9])$ via Part~B and probe $\mathcal{T}_{\mathrm{data}}[C[1,5,9]]$.
  \item \qquad \textbf{for each} retrieved $(C, P[12,1,6,11])$ ($2^{133}$ expected/slice) \textbf{do} recover $\widehat{\tau}_C$ linearly and compute $(V_0^{\mathrm{KP}}[14], V_0^{\mathrm{KP}}[13])$ via Part~C ($4$ S-boxes).
  \item \qquad\quad \textbf{for each} $\widehat{\tau}_M \in \F_{2^8}^2$ \textbf{do} insert $(u_R, V_0^{\mathrm{KP}}[13])$ into $\mathcal{H}_R[\widehat{\tau}_C, \widehat{\tau}_M, V_0^{\mathrm{KP}}[14] \xor \widetilde{X}_1[14]]$.
  \item \quad \textbf{for each} outer $19$-byte assignment $\mathbf{b} \setminus \{b_{19}\} \in \F_{2^8}^{19}$ \textbf{do}
  \item \qquad Execute Steps~3--6 of Table~\ref{tab:blue-eqs-11r-skkr} ($71$ S-boxes), obtaining $\widehat{\sigma}_{11} = \RK_1[14]$ in Step~3.
  \item \qquad \textbf{for each} $b_{19} = X_4[1] \in \F_{2^8}$ \textbf{do}
  \item \qquad\quad Execute Step~7 ($47$ S-boxes) for $\mathbf{x}$ and $\widehat{\tau}_C$, and Step~8 ($22$ S-boxes) for $\widehat{\tau}_M$ and $V_0[13]$ Blue inputs.
  \item \qquad\quad \textbf{for each} $(u_R, V_0^{\mathrm{KP}}[13]) \in \mathcal{H}_R[\widehat{\tau}_C, \widehat{\tau}_M, \widehat{\sigma}_{11}]$ ($1/8$ expected hits) \textbf{do}
  \item \qquad\qquad Check $V_0[13]$ via Table~\ref{tab:red-eqs-11r-skkr} Part~D ($3$ S-boxes) and \textbf{continue} if rejected.
  \item \qquad\qquad Recover $K$ from $(\mathbf{x}, u_R)$ and \textbf{return} $K$ if $E_K(P_{\mathrm{chk}}^{(1,2)}) = C_{\mathrm{chk}}^{(1,2)}$.
\end{enumerate}
\end{footnotesize}
\vspace{1pt}
\hrule
\caption{Known-plaintext MITM key-recovery procedure for $11$-round \AESc{}.}
\label{alg:11r256-skkr}
\end{figure}

\begin{table}[t]
\centering
\caption{Complexity accounting for the KP $11$-round \AESc{} attack ($D{=}2^{125}$, $r{=}8$, $N_{\mathrm{outer}}{=}2^{88}$ slices/pass, $M{=}2^{146.0}$ blocks, $63.2\%$ success).}
\label{tab:cost11r-skkr}
\scriptsize
\setlength{\tabcolsep}{2.2pt}
\renewcommand{\arraystretch}{1.13}
\begin{tabular}{@{}lcccc@{}}
\toprule
Phase & S-Boxes & Unit Cost & Count / Slice & Total ($r{=}8$) \\
\midrule
$11$-round \AESc{} enc. & $216$ & $1.0000$ & Ref.\ unit & --- \\
\midrule
Known-plaintext table $\mathcal{T}_{\mathrm{data}}$ (wr.) & --- & $1.0000$ & Once ($2^{125}$) & $2^{125.0}$ (once) \\
Outer slice (Step~2) & $12$ & $0.0556$ & $1$ & $2^{86.8}$ \\
Red Parts~B--C + $\mathcal{T}_{\mathrm{data}}$ reads & $4$ & $1.0185$ & $2^{133}$ & $2^{224.0}$ \\
Outer $\mathbf{b}\!\setminus\!\{b_{19}\}$ (Steps~3--6) & $71$ & $0.3287$ & $2^{152}$ & $0.0103 \cdot 2^{248}$ \\
Inner $b_{19}$ forward (Step~7) & $47$ & $0.2176$ & $2^{160}$ & $1.7407 \cdot 2^{248}$ \\
Inner $b_{19}$ backward (Step~8) & $22$ & $0.1019$ & $2^{160}$ & $0.8148 \cdot 2^{248}$ \\
$V_0[13]$ filter (Part~D)$^{\dagger}$ & $3$ & $0.0139$ & $2^{157}$ & $0.0139 \cdot 2^{248}$ \\
Full $11$R check ($P_{\mathrm{chk}}^{(1)}$)$^{\dagger}$ & $216$ & $1.0000$ & $2^{149}$ & $0.0039 \cdot 2^{248}$ \\
Confirm keys ($P_{\mathrm{chk}}^{(2)}$) & $216$ & $1.0000$ & $2^{21}$ & $2^{112.0}$ \\
Large-table accesses ($\mathcal{H}_R$ pr.\ + wr.) & --- & $1.0000$ & $1.0005 \cdot 2^{160}$ & $8.0039 \cdot 2^{248}$ \\
Small-table read (Part~C in Part~D)$^{\dagger}$ & --- & $0.0046$ & $2^{157}$ & $0.0046 \cdot 2^{248}$ \\
\midrule
\textbf{Total ($r{=}8$, $63.2\%$ success)} & --- & --- & $\mathbf{1.3240 \cdot 2^{160}}$ & $\mathbf{10.5922 \cdot 2^{248}}$ ($\mathbf{2^{251.4}}$) \\
\bottomrule
\multicolumn{5}{@{}p{0.97\textwidth}@{}}{\scriptsize $^{\dagger}$Per-slice count includes $p_{\mathrm{KP}} = 0.125$ (times $r \cdot N_{\mathrm{outer}} = 2^{91}$ for Total). Unit Cost charges $+1.0000$ per large-table read/write and $1/216 = 0.0046$ per small per-slice table read ($(s_4, S^{-1}(u_R))$ in Part~D).}
\end{tabular}
\end{table}

\clearpage
\section{Low-Data Key-Recovery Attacks on 10- and 9-Round \AESc{}}
\label{sec:aes256-9r-10r-skkr}

This section presents single-key known-plaintext attacks on $10$-round (Sect.~\ref{sec:aes256-10r-skkr}) and $9$-round \AESc{} (Sect.~\ref{sec:aes256-9r-skkr}).
Both attacks process observed plaintext--ciphertext pairs $(P, C)$ sequentially in a sequential online pass requiring only constant data memory.
For each pair $(P, C)$, both constructions start from the same plaintext-anchored two-round bijective initial structure $(Y_0, Y_1) \in \F_{2^8}^{32}$, which recovers the $256$-bit secret key $K = (\RK_0, \RK_1)$ via
\begin{align}
  \RK_0 &= \ISB(Y_0) \xor P, \label{eq:pdis2-rk0}\\
  \RK_1 &= \MC(\SR(Y_0)) \xor \ISB(Y_1). \label{eq:pdis2-rk1}
\end{align}
Expanding $(\RK_0, \RK_1)$ forward generates $\RK_2..\RK_R$, encrypting $Y_1$ forward yields $Z_{R-2}$, and decrypting $C$ backward through final Round~$R-1$ yields $V_{R-2} = \ISB(\ISR(C \xor \RK_R)) \xor \RK_{R-1}$, enabling linear matching across Round-$(R-2)$ \MC{} on Column~$0$.

\subsection{10-Round \AESc{}}
\label{sec:aes256-10r-skkr}

\begin{figure}[p]
\centering
\resizebox{!}{0.76\textheight}{%
\includegraphics{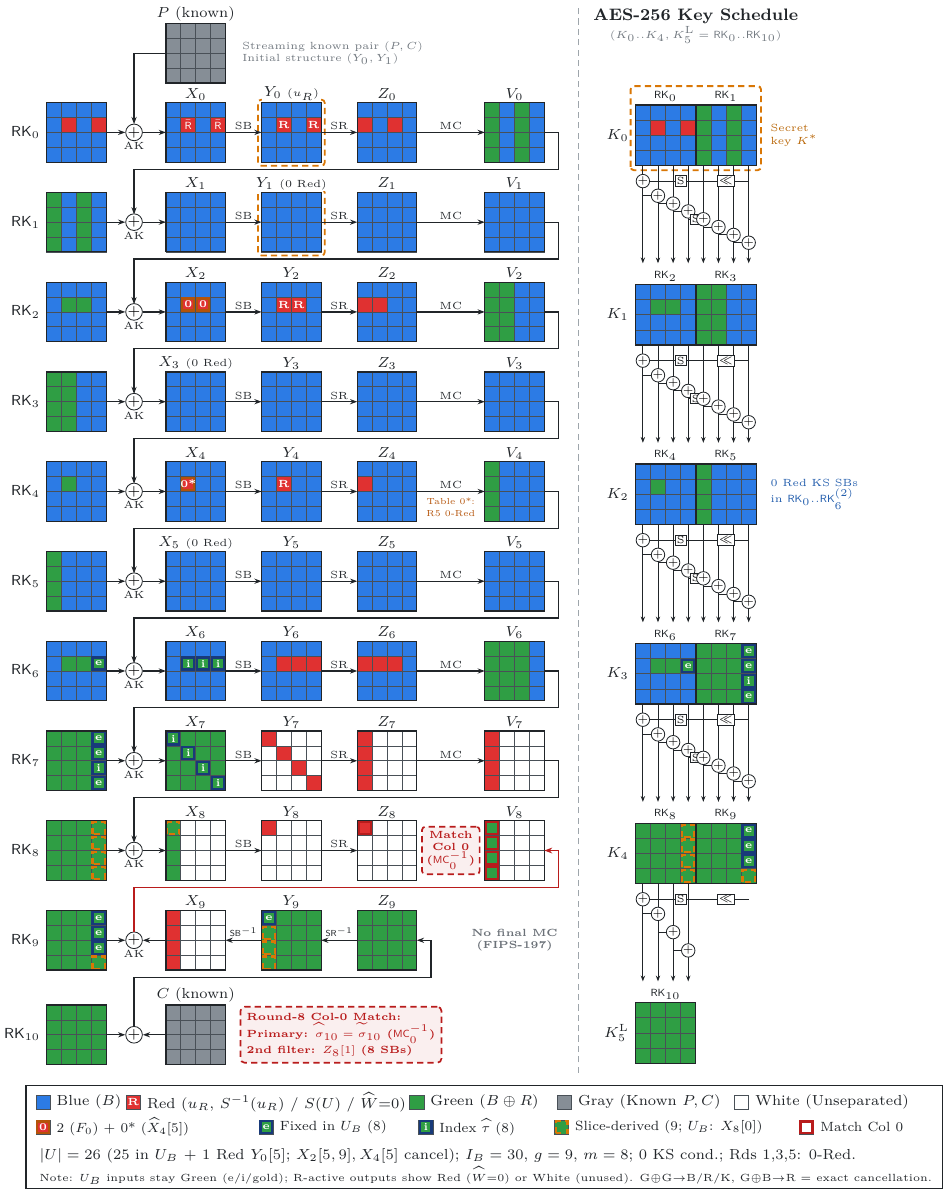}%
}
\caption{Single-key MITM characteristic for $10$-round \AESc{} starting from $(Y_0, Y_1)$ with Round-$8$ Column-$0$ matching.}
\label{fig:trail10r-256-skkr}
\end{figure}

\paragraph{MITM Characteristic.}
Fig.~\ref{fig:trail10r-256-skkr} depicts our $10$-round single-key MITM characteristic anchored at $(Y_0, Y_1)$.
We constrain two starting bytes in $Y_0$ to a single Red neutral byte $u_R \in \F_{2^8}$ while keeping $Y_1$ completely Red-inactive:
\begin{equation}
  Y_0[5] \;=\; Y_0[13] \;=\; u_R, \qquad u_R \in \F_{2^8},
  \label{eq:curve-10r-256}
\end{equation}
leaving $I_B = 30$ free Blue starting bytes $\mathbf{x} \in \F_{2^8}^{30}$.
For brevity, define the two column vectors
\begin{align*}
  e_1(u_R) &\;:=\; \bigl(0,\, S^{-1}(u_R),\, 0,\, 0\bigr)^\top, \\
  v_1(u_R) &\;:=\; \MC(0,\, u_R,\, 0,\, 0)^\top \;=\; (\hex{03}\,u_R,\, \hex{02}\,u_R,\, u_R,\, u_R)^\top.
\end{align*}
Under~\eqref{eq:hat-split}, the relation~\eqref{eq:curve-10r-256} and three zero-Blue state conditions cancel Rounds~$1$, $3$, and~$5$ completely to zero Red activity while imposing zero key-schedule cancellation conditions:
\begin{enumerate}
  \item \textbf{S-box-free key-schedule channel through $\RK_0..\RK_6^{(2)}$.}
  By~\eqref{eq:pdis2-rk0}--\eqref{eq:pdis2-rk1}, $X_0[5,13] = S^{-1}(u_R)$ and $Z_0[1,9] = u_R$ induce $\widetilde{\RK}_0^{(1)} = \widetilde{\RK}_0^{(3)} = e_1(u_R)$ and $\widetilde{\RK}_1^{(0)} = \widetilde{\RK}_1^{(2)} = v_1(u_R)$, with all other columns zero and Round~$1$ Red-inactive.
  Expanding forward, $\widetilde{\RK}_1^{(3)} = 0$ bypasses $\SW$, giving $\widetilde{\RK}_2^{(1)} = \widetilde{\RK}_2^{(2)} = e_1(u_R)$ and canceling $\widetilde{\RK}_2^{(3)} = e_1(u_R) \xor e_1(u_R) = 0$.
  Repeated column cancellation gives $\widetilde{\RK}_3^{(0,1)} = v_1(u_R)$ ($\widetilde{\RK}_3^{(2,3)} = 0$), $\widetilde{\RK}_4^{(1)} = e_1(u_R)$ ($\widetilde{\RK}_4^{(0,2,3)} = 0$), $\widetilde{\RK}_5^{(0)} = v_1(u_R)$ ($\widetilde{\RK}_5^{(1..3)} = 0$), and $\widetilde{\RK}_6^{(1..3)} = e_1(u_R)$ ($\widetilde{\RK}_6^{(0)} = 0$).
  Thus $27$ consecutive key-schedule words ($\RK_0^{(0)}$ through $\RK_6^{(2)}$) cross zero Red-active S-boxes.
  The first Red-active key-schedule S-box is $S(\RK_6[13])$, whose output adds to $\widetilde{\RK}_5[1] = \hex{02}\,u_R$ in $\RK_7[1]$.
  Even setting $\widehat{\RK}_6[13] = 0$ yields $\hex{02}\,u_R \xor u_R = \hex{03}\,u_R \neq 0$, so keeping $\widehat{\RK}_6[13]$ completely free avoids any key-schedule constraint.

  \item \textbf{Three pure-state zero-Blue conditions canceling Rounds~$3$ and~$5$.}
  In Round~$2$, $\widetilde{X}_2 = \widetilde{\RK}_2$ is active only at $X_2[5,9]$ with $\widetilde{X}_2[5] = \widetilde{X}_2[9] = S^{-1}(u_R)$.
  Fixing the two outer zero-Blue conditions
  \begin{equation}
    F_0 \;=\; \bigl\{\lk{\widehat{X}_2[5]},\, \lk{\widehat{X}_2[9]}\bigr\} \;=\; 0^2
    \label{eq:f0-10r-256}
  \end{equation}
  forces $Y_2[5] = Y_2[9] = u_R$ and $\widetilde{V}_2^{(0,1)} = v_1(u_R) = \widetilde{\RK}_3^{(0,1)}$, canceling Round~$3$ completely ($\widetilde{X}_3 = \widetilde{Y}_3 = \widetilde{Z}_3 = \widetilde{V}_3 = 0$).
  Round~$4$ enters with only $\widetilde{X}_4[5] = \widetilde{\RK}_4[5] = S^{-1}(u_R)$.
  Enforcing the third condition $F_{\mathrm{tbl}} = \{\lk{\widehat{X}_4[5]}\} = \{0\}$ via a universal $9$-byte precomputed root table sets $Y_4[5] = u_R$ and $\widetilde{V}_4^{(0)} = v_1(u_R) = \widetilde{\RK}_5^{(0)}$, canceling Round~$5$ completely ($\widetilde{X}_5 = \widetilde{Y}_5 = \widetilde{Z}_5 = \widetilde{V}_5 = 0$).
  Round~$6$ therefore enters with only three active bytes, $\widetilde{X}_6[5,9,13] = S^{-1}(u_R)$.

  \item \textbf{Round-8 Column-0 matching and eight-S-box secondary filter.}
  Forward from $X_6[5,9,13]$, diagonal~$0$ of Round~$7$ ($X_7[0,5,10,15]$) feeds $V_7[0]$ into $X_8[0] \xrightarrow{\SB} Y_8[0] = Z_8[0]$.
  Backward from $C$, the four bytes $Z_9[0,7,10,13] \xrightarrow{\ISR} Y_9[0..3] \xrightarrow{\ISB} X_9[0..3]$ yield $V_8[0..3] = X_9[0..3] \xor \RK_9[0..3]$.
  Matching across Round-$8$ \MC{} on Column~$0$ via row~$0$ of $\IMC$ gives
  \begin{equation}
    \sigma_{10} \;=\; Z_8[0] \xor \hex{0e}\,V_8[0] \xor \hex{0b}\,V_8[1] \xor \hex{0d}\,V_8[2] \xor \hex{09}\,V_8[3] \;=\; 0.
    \label{eq:match-10r-256}
  \end{equation}
  Because $Z_8[0] = S(X_8[0])$ and $X_9[0..3]$ are Red-active S-box outputs ($\widehat{Z}_8[0] = \widehat{X}_9[0..3] = 0$),~\eqref{eq:match-10r-256} separates via~\eqref{eq:hat-split} as $\widehat{\sigma}_{10} = \widetilde{\sigma}_{10}$ with
  \begin{align}
    \widehat{\sigma}_{10} &= \hex{0e}\,\widehat{\RK}_9[0] \xor \hex{0b}\,\widehat{\RK}_9[1] \xor \hex{0d}\,\widehat{\RK}_9[2] \xor \hex{09}\,\widehat{\RK}_9[3], \nonumber\\
    \widetilde{\sigma}_{10} &= \widetilde{Z}_8[0] \xor \hex{0e}\,\widetilde{V}_8[0] \xor \hex{0b}\,\widetilde{V}_8[1] \xor \hex{0d}\,\widetilde{V}_8[2] \xor \hex{09}\,\widetilde{V}_8[3].
    \label{eq:sep-10r-256}
  \end{align}
  Because all four bytes of $V_8^{(0)} = \widehat{\RK}_9^{(0)} \xor \widetilde{V}_8^{(0)}$ are already available on every one-byte match, testing row~$1$ of $\IMC$ on Column~$0$,
  \begin{equation}
    Z_8[1] \;=\; \hex{09}\,V_8[0] \xor \hex{0e}\,V_8[1] \xor \hex{0b}\,V_8[2] \xor \hex{0d}\,V_8[3],
    \label{eq:sec-filter-10r}
  \end{equation}
  computes $Z_8[1] = S(V_7[5] \xor \RK_8[5])$ from $X_6[5,9,13]$, $X_7[3,4,9,14]$, and $X_8[5]$ in only $8$ S-boxes, eliminating $255/256$ of false matches before full encryption.
\end{enumerate}

In total, $|U| = 26$ Red-active S-boxes contribute to~\eqref{eq:sep-10r-256}: $1$ pure-Red starting S-box ($Y_0[5]$, while $X_2[5,9]$ and $X_4[5]$ cancel analytically) and $25$ Blue-dependent S-boxes in $U_B$:
\begin{align}
  U_B = \bigl\{&\RK_6[13],\, \RK_7[12..15],\, \RK_8[12..15],\, \RK_9[12..15], \nonumber\\
               &X_6[5,9,13],\, X_7[0,5,10,15],\, X_8[0],\, Z_9[0,7,10,13]\bigr\}.
  \label{eq:ub-10r-256}
\end{align}
Five additional S-boxes ($X_7[3,4,9,14]$ and $X_8[5]$, reusing $X_6[5,9,13] \in U_B$) are evaluated only on one-byte matches for the secondary filter~\eqref{eq:sec-filter-10r}.

\paragraph{Full-Key Coverage.}
The four constraints $Y_0[5] = Y_0[13]$ and $\lk{\widehat{X}_2[5]} = \lk{\widehat{X}_2[9]} = \lk{\widehat{X}_4[5]} = 0$ are pure state conditions with no key-schedule restrictions.
For an arbitrary secret key $K^*$, a random passive known plaintext--ciphertext pair $(P_t, C_t)$ satisfies all four $8$-bit conditions with probability $2^{-32}$.
Sweeping all $2^{144}$ outer slices, $2^{72}$ inner Blue guesses, and $2^8$ values of $u_R$ tests all $2^{224}$ keys satisfying those four conditions for $(P_t, C_t)$.
Sequentially processing $D = 2^{32}$ passive known pairs (keeping only two confirmation pairs in constant data memory) tests $2^{256}$ candidate $(P_t, K)$ pairs, yielding an expected $1.0$ hitting pair and canonical success probability $1 - e^{-1} \approx 63.2\%$ under standard MITM independence assumptions.

\paragraph{Guess-and-Determine Enumeration.}
We partition the $30$-byte Blue basis into the $2$ outer zero-Blue conditions $F_0$ of~\eqref{eq:f0-10r-256}, $18$ free outer fixed bytes $f_{\mathrm{free}}$, and $g = 9$ guessed Blue bytes $\mathbf{b} = (b_0,\dots,b_8)$ with $b_8 = \gr{Y_1[7]}$ innermost.
The remaining table-solved Blue byte $x := Y_1[0]$ enforces $\lk{\widehat{X}_4[5]} = 0$, while $m = 8$ indexing bytes form $\widehat{\tau} = (\widehat{\tau}_F, \widehat{\tau}_B) \in \F_{2^8}^8$:
\begin{align}
  f_{\mathrm{free}} &= \bigl\{\gy{Y_0[2,3,4,12,14,15]},\, \gy{\RK_1[15]},\, \gy{\widehat{\RK}_2[9]},\, \gy{\RK_6[7]},\, \gy{\widehat{\RK}_6[13]}, \nonumber\\
                    &\qquad \gy{\widehat{\RK}_7[12,13,15]},\, \gy{\widehat{\RK}_9[12..14]},\, \gy{\widehat{\RK}_{10}[14]},\, \gy{\widehat{Z}_9[0]}\bigr\}, \nonumber\\
  \mathbf{b} &= \bigl(\gr{Y_0[7]},\, \gr{Y_1[1]},\, \gr{Y_1[3]},\, \gr{Y_1[5]},\, \gr{Y_1[9]},\, \gr{Y_1[11]},\, \gr{Y_1[13]},\, \gr{Y_1[14]},\, \gr{Y_1[7]}\bigr), \label{eq:10r-256-seeds}\\
  \widehat{\tau}_F &= \bigl(\rd{\widehat{X}_6[5,9,13]},\, \rd{\widehat{X}_7[0,5,10,15]}\bigr), \qquad
  \widehat{\tau}_B = \bigl(\rd{\widehat{\RK}_7[14]}\bigr). \nonumber
\end{align}
Notice that all $17$ bytes in $U_B \setminus \widehat{\tau}$ are determined solely in the outer slice (Step~2 of Table~\ref{tab:blue-eqs-10r-256-skkr}), leaving zero per-bucket recovery operations.
Because every key-schedule S-box in $\RK_7^{(3)}$, $\RK_8^{(3)}$, and $\RK_9^{(3)}$ is Red-active ($\widehat{\SW(\RK_r^{(3)})} = 0$ for $r \in \{7,8,9\}$), Blue-only deduction uses only short $1$--$4$ term linear key-schedule identities and a single Round-$0$ Column-$3$ $4$-of-$8$ MDS inversion (zero cross-round state eliminations).
Steps~2--6 solve all $29$ Blue starting bytes other than $x = Y_1[0]$ before Step~7.

Tracing $x := Y_1[0]$ forward to $\lk{\widehat{X}_4[5]} = 0$ crosses exactly $9$ pure-Blue S-boxes:
{\scriptsize
\begin{alignat}{2}
  e_1 &= S^{-1}(x) = X_1[0], &\;\;
  e_2 &= S(\hex{03}\,x \xor c_1) = Y_2[3], \nonumber\\
  e_3 &= S(x \xor c_2) = Y_2[2], &\;\;
  e_4 &= S(x \xor c_3) = Y_2[1], \nonumber\\
  e_5 &= S(\hex{02}\,x \xor c_4) = Y_2[0], &\;\;
  e_6 &= S(e_4 \xor c_5) = Y_3[14], \nonumber\\
  e_7 &= S(\hex{03}\,e_3 \xor c_6) = Y_3[9], &\;\;
  e_8 &= S(e_1 \xor e_2 \xor c_7) = Y_3[4], \nonumber\\
  e_9 &= S(\hex{03}\,e_5 \xor c_8) = Y_3[3], & & \label{eq:10r-9sb-chain}
\end{alignat}
}
reducing $\lk{\widehat{X}_4[5]}(x) = 0$ identically to the $9$-parameter univariate equation
\begin{equation}
  \widehat{X}_4[5](x) \;=\; \hex{03}\,e_6 \xor \hex{02}\,e_7 \xor e_8 \xor e_9 \xor c_0 \;=\; 0.
  \label{eq:10r-9byte-x4}
\end{equation}
Its nine byte parameters $(c_1,\dots,c_8, c_0) \in \F_{2^8}^9$ depend linearly on pre-table Blue bytes from Steps~2--6 (zero extra S-boxes and completely independent of $P_t, C_t$, and $K^*$):
{\scriptsize
\begin{align}
  c_1 &= \gr{Y_1[5]} \xor Y_1[10] \xor \hex{02}\,Y_1[15] \xor \RK_2[3], &
  c_2 &= \gr{Y_1[5]} \xor \hex{02}\,Y_1[10] \xor \hex{03}\,Y_1[15] \xor \RK_2[2], \nonumber\\
  c_3 &= \hex{02}\,\gr{Y_1[5]} \xor \hex{03}\,Y_1[10] \xor Y_1[15] \xor \RK_2[1], &
  c_4 &= \hex{03}\,\gr{Y_1[5]} \xor Y_1[10] \xor Y_1[15] \xor \RK_2[0], \nonumber\\
  c_5 &= \RK_3[14] \xor \hex{02}\,Y_2[6] \xor \hex{03}\,Y_2[11] \xor Y_2[12], &
  c_6 &= \RK_3[9] \xor Y_2[7] \xor Y_2[8] \xor \hex{02}\,Y_2[13], \label{eq:10r-9params}\\
  c_7 &= \widehat{V}_0[0] \xor \RK_1[4] \xor S(\RK_2[12]) \xor \hex{02}\,Y_2[4] \xor Y_2[14], &
  c_8 &= \widehat{\RK}_3[3] \xor Y_2[10] \xor \hex{02}\,Y_2[15], \nonumber\\
  c_0 &= \widehat{\RK}_4[5]. \nonumber
\end{align}
}
Because $c_0$ enters~\eqref{eq:10r-9byte-x4} linearly, sweeping $(c_1,\dots,c_8, x) \in \F_{2^8}^9$ once offline populates a universal root table $\mathcal{T}[c_1,\dots,c_8, c_0]$ of $2^{72}$ entries in $2^{72.1}$ encryptions ($9 \cdot 2^{72} / 196$ S-box cost plus $2^{72}$ writes to $\mathcal{T}$).
Querying $\mathcal{T}$ returns all roots $x = Y_1[0]$ in one lookup with $\mathrm{Poisson}(1)$ multiplicity (expected $1.0$ root per $\mathbf{b}$), and Step~8 completes $(\widehat{\tau}, \widehat{\sigma}_{10})$ and the filter inputs $(\widehat{X}_7[3,4,9,14], \widehat{\RK}_8[5])$ by pure local forward propagation ($69$ S-boxes).

\begin{figure}[p]
\centering
\resizebox{!}{0.76\textheight}{%
\includegraphics{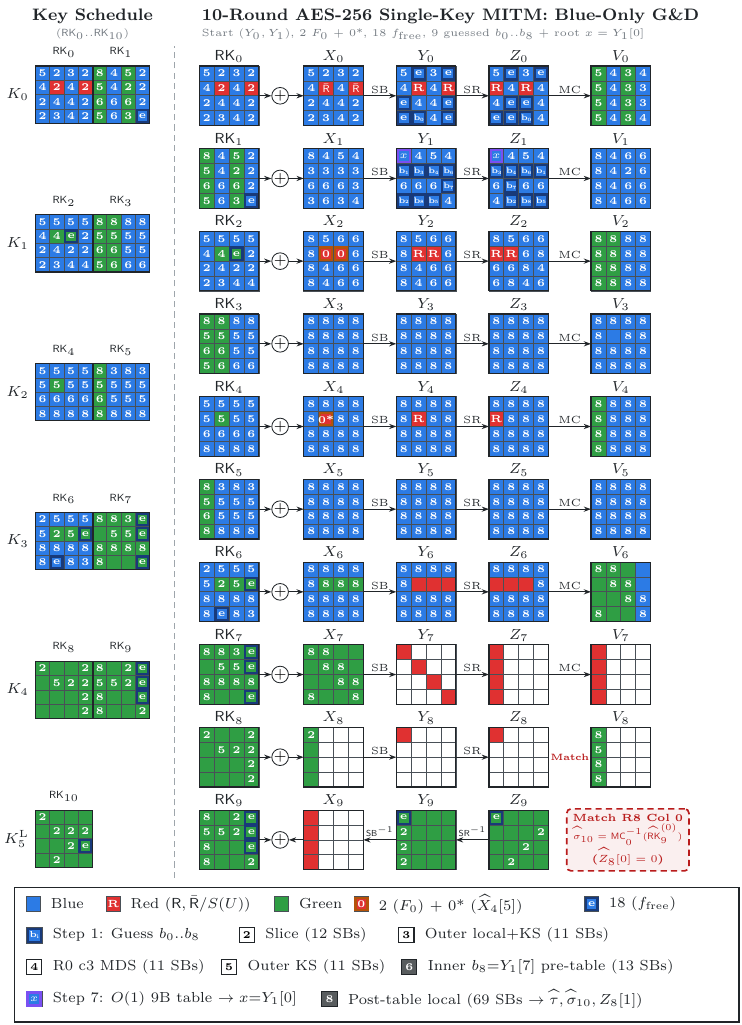}%
}
\caption{Blue-only guess-and-determine enumeration (Steps~1--8) for $10$-round \AESc{} key recovery (Table~\ref{tab:blue-eqs-10r-256-skkr}).}
\label{fig:solver10r-256-skkr}
\end{figure}

In the Red phase (Table~\ref{tab:red-eqs-10r-256-skkr}), forward $\widetilde{Z}_8[0]$ and backward $\widetilde{\beta} := \IMC_0(\widetilde{V}_8^{(0)})$ decouple completely because $\rd{\widehat{\RK}_7[14]}$ enters row~$1$ of $\RK_8$ via $\RW$ rather than row~$0$ ($\RK_8[0]$).
Hence $\widetilde{\beta}$ and $\widetilde{V}_8^{(0)}$ fit in a small per-slice table of $2^{16}$ entries indexed by $(\widehat{\tau}_B, u_R)$, while $\widetilde{Z}_8[0]$ is evaluated sequentially across all $2^{64}$ tuples $(\widehat{\tau}_F, u_R)$ without intermediate storage.
For each evaluated $\widetilde{Z}_8[0]$, sweeping $\widehat{\tau}_B \in \F_{2^8}$ populates the large Red table $\mathcal{H}_R[\widehat{\tau}_F, \widehat{\tau}_B, \widetilde{Z}_8[0] \xor \widetilde{\beta}] \leftarrow u_R$ in one XOR and one large-table write per entry, with negligible Red S-box cost ($2^{233.4}$ total).
Fig.~\ref{fig:solver10r-256-skkr} and Tables~\ref{tab:blue-eqs-10r-256-skkr}--\ref{tab:red-eqs-10r-256-skkr} detail all Blue and Red steps.

\begin{table}[p]
\centering
\caption{Blue-only guess-and-determine equations for Steps~1--8 of $10$-round \AESc{} key recovery (Fig.~\ref{fig:solver10r-256-skkr}).}
\label{tab:blue-eqs-10r-256-skkr}
\footnotesize
\setlength{\tabcolsep}{2.4pt}
\renewcommand{\arraystretch}{0.95}

\end{table}

\begin{table}[!htbp]
\centering
\caption{Red-first evaluation and $Z_8[1]$ secondary filter for $10$-round \AESc{} key recovery.}
\label{tab:red-eqs-10r-256-skkr}
\footnotesize
\setlength{\tabcolsep}{3.4pt}
\renewcommand{\arraystretch}{1.14}
%
\end{table}

\paragraph{Attack Procedure and Complexity.}
Algorithm~\ref{algnum:10r256-skkr} (Fig.~\ref{alg:10r256-skkr}) specifies the sequential online attack on $10$-round \AESc{}, and Table~\ref{tab:cost10r-256-skkr} gives the exact S-box, large-table access, and complexity accounting under the $196$-S-box reference unit ($160$ state plus $36$ key-schedule S-boxes).
Peak online memory is capped by the $2^{72}$-entry Red table $\mathcal{H}_R[\widehat{\tau}, \widetilde{\sigma}_{10}] \leftarrow u_R$ storing one-byte entries ($2^{68.0}$ $128$-bit state blocks), cleared and reused across every outer slice and known pair.
Together with the universal offline root table $\mathcal{T}$ ($2^{72}$ two-byte entries $= 2^{69.0}$ state blocks, built once in $2^{72.1}$ encryptions) and constant data memory, total memory is $2^{72} + 2^{72}$ entries ($2^{69.6}$ state blocks).

In each outer slice ($2^{144}$ slices per pair, $2^{176}$ slices across $D = 2^{32}$ known pairs), moving Steps~3--5 outside the innermost loop on $b_8 = \gr{Y_1[7]}$ amortizes their $33$ S-boxes to $33/256 \approx 0.13$ S-boxes ($0.0007$ encryptions).
Inside the innermost loop ($2^{72}$ iterations/slice, $2^{248}$ total), Step~6 evaluates $13$ S-boxes ($0.0663$ encryptions) and assembles~\eqref{eq:10r-9params}, Step~7 queries $\mathcal{T}$ in one lookup (expected $1.0$ root $x$), and Step~8 completes $(\widehat{\tau}, \widehat{\sigma}_{10})$ and the filter inputs in $69$ S-boxes ($0.3520$ encryptions).
Probing $\mathcal{H}_R[\widehat{\tau}, \widehat{\sigma}_{10}]$ returns an expected $1.0$ one-byte match per probe ($2^{248}$ total hits), which the $8$-S-box secondary filter~\eqref{eq:sec-filter-10r} ($0.0408$ encryptions) reduces to $2^{240}$ two-byte candidates checked against $(P_t, C_t)$ in $0.0039 \cdot 2^{248}$ encryptions.
Of these, $2^{128}$ false keys survive $(P_t, C_t)$ and are eliminated against $(P_{\mathrm{chk}}^{(1,2)}, C_{\mathrm{chk}}^{(1,2)})$ in negligible time $2^{128}$.
Under Sect.~\ref{sec:notation}, each slice performs $2^{72}$ writes to $\mathcal{H}_R$, $2^{72}$ lookups in $\mathcal{T}$, and $2^{72}$ probes in $\mathcal{H}_R$ ($3.0000 \cdot 2^{248}$ encryptions).
Reading Part~B's small $2^{16}$-entry per-slice table at rate $1$ ($2^{72}$ reads/slice, $2^{248}$ total) during Part~C ($\widetilde{\beta}$) and again during Part~D each adds $1/196 = 0.0051$ encryptions ($0.0102 \cdot 2^{248}$ combined), yielding total time
\begin{align*}
  T &= (0.0007 + 0.0663 + 0.3520 + 0.0408 + 0.0039 \nonumber\\
    &\quad + 3.0000 + 0.0051 + 0.0051) \cdot 2^{248} \\
    &= 3.4739 \cdot 2^{248} \;\approx\; 2^{249.8},
\end{align*}
with $D = 2^{32}$ passive known plaintexts and $M = 2^{69.6}$ state blocks ($2^{72}$ online plus $2^{72}$ offline entries).

\begin{figure}[t]
\hrule
\vspace{3pt}
\algtitle{algnum:10r256-skkr}{10-Round \AESc{} Single-Key Key-Recovery Attack}
\vspace{2pt}
\hrule
\vspace{3pt}
\begin{footnotesize}
\noindent\textbf{Offline (once, key- and pair-independent):} Build the $2^{72}$-entry universal root table $\mathcal{T}[c_1,\dots,c_8, c_0]$ solving~\eqref{eq:10r-9byte-x4} ($2^{72.1}$ enc., $2^{69.0}$ blocks).\par
\noindent\textbf{Input:} $D = 2^{32}$ known pairs $(P_t, C_t)$ under $K^* \in \{0,1\}^{256}$ and confirmation pairs $(P_{\mathrm{chk}}^{(1,2)}, C_{\mathrm{chk}}^{(1,2)})$. \quad \textbf{Output:} Secret key $K^*$.\par
\noindent\textbf{Online Key Recovery (sequential pass, $63.2\%$ success):}
\begin{enumerate}
  \item \textbf{for each} observed known pair $(P_t, C_t)$ ($t = 1, \dots, 2^{32}$) \textbf{do}
  \item \quad \textbf{for each} outer slice $f_{\mathrm{free}} \in \F_{2^8}^{18}$ (with $F_0 = 0^2$ of~\eqref{eq:f0-10r-256}) \textbf{do}
  \item \qquad Execute Step~2 of Table~\ref{tab:blue-eqs-10r-256-skkr} ($12$ S-boxes), clear $\mathcal{H}_R$, and precompute the small $2^{16}$-entry per-slice table of Table~\ref{tab:red-eqs-10r-256-skkr} Part~B.
  \item \qquad \textbf{for each} $(\widehat{\tau}_F, u_R) \in \F_{2^8}^8$ \textbf{do} compute $\widetilde{Z}_8[0]$ via Part~C and, \textbf{for each} $\widehat{\tau}_B \in \F_{2^8}$, insert $u_R$ into $\mathcal{H}_R[\widehat{\tau}_F, \widehat{\tau}_B, \widetilde{Z}_8[0] \xor \widetilde{\beta}]$.
  \item \qquad \textbf{for each} outer $8$-byte assignment $\mathbf{b} \setminus \{b_8\} \in \F_{2^8}^8$ \textbf{do}
  \item \qquad\quad Execute Steps~3--5 of Table~\ref{tab:blue-eqs-10r-256-skkr} ($33$ S-boxes).
  \item \qquad\quad \textbf{for each} $b_8 = Y_1[7] \in \F_{2^8}$ \textbf{do}
  \item \qquad\qquad Execute Step~6 ($13$ S-boxes) and assemble $(c_1,\dots,c_8, c_0)$ via~\eqref{eq:10r-9params}.
  \item \qquad\qquad \textbf{for each} root $x = Y_1[0] \in \mathcal{T}[c_1,\dots,c_8, c_0]$ (expected $1$ root) \textbf{do}
  \item \qquad\qquad\quad Execute Step~8 ($69$ S-boxes) to obtain $\widehat{\tau}$, $\widehat{\sigma}_{10}$, $\widehat{X}_7[3,4,9,14]$, and $\widehat{\RK}_8[5]$.
  \item \qquad\qquad\quad \textbf{for each} $u_R \in \mathcal{H}_R[\widehat{\tau}, \widehat{\sigma}_{10}]$ (expected $1$ entry) \textbf{do}
  \item \qquad\qquad\qquad Check $Z_8[1]$ via Table~\ref{tab:red-eqs-10r-256-skkr} Part~D ($8$ S-boxes) and \textbf{continue} if rejected.
  \item \qquad\qquad\qquad Recover $K = (\RK_0, \RK_1)$ via~\eqref{eq:pdis2-rk0}--\eqref{eq:pdis2-rk1}, check $E_K(P_t) = C_t$, and \textbf{return} $K$ if $E_K(P_{\mathrm{chk}}^{(1,2)}) = C_{\mathrm{chk}}^{(1,2)}$.
\end{enumerate}
\end{footnotesize}
\vspace{1pt}
\hrule
\caption{Single-key MITM key-recovery procedure for $10$-round \AESc{}.}
\label{alg:10r256-skkr}
\end{figure}

\begin{table}[t]
\centering
\caption{Complexity accounting for $10$-round \AESc{} KP MITM ($D{=}2^{32}$, $2^{144}$ slices/pair, $M{=}2^{69.6}$ blocks, $63.2\%$ success).}
\label{tab:cost10r-256-skkr}
\scriptsize
\setlength{\tabcolsep}{1.5pt}
\renewcommand{\arraystretch}{1.13}
\begin{tabular}{@{}lcccc@{}}
\toprule
Phase & S-Boxes & Unit Cost & Count / Slice & Total ($D{=}2^{32}$) \\
\midrule
Full $10$-round \AESc{} enc. & $196$ & $1.0000$ & Ref.\ unit & --- \\
\midrule
Offline root table $\mathcal{T}$ (eval.\ + wr.) & $9$ & $1.0459$ & Once ($2^{72}$) & $2^{72.1}$ (once) \\
Outer-slice precomp.\ (Step~2) & $12$ & $0.0612$ & $1$ & $2^{172.0}$ \\
Red Parts~B--C (build + eval.) & $13\,/\,2$ & $0.0663\,/\,0.0102$ & $2^{16}\,/\,2^{64}$ & $2^{233.4}$ \\
Outer $\mathbf{b}\!\setminus\!\{b_8\}$ (Steps~3--5) & $33$ & $0.1684$ & $2^{64}$ & $0.0007 \cdot 2^{248}$ \\
Inner $b_8$ pre-table +~\eqref{eq:10r-9params} & $13$ & $0.0663$ & $2^{72}$ & $0.0663 \cdot 2^{248}$ \\
Inner post-table (Step~8) & $69$ & $0.3520$ & $2^{72}$ (exp.) & $0.3520 \cdot 2^{248}$ \\
Secondary $Z_8[1]$ filter (Part~D) & $8$ & $0.0408$ & $2^{72}$ (exp.) & $0.0408 \cdot 2^{248}$ \\
Full $10$-round check $(P_t, C_t)$ & $196$ & $1.0000$ & $2^{64}$ (exp.) & $0.0039 \cdot 2^{248}$ \\
Confirm $2^{128}$ false keys & $196$ & $1.0000$ & $2^{-48}$ (exp.) & $2^{128.0}$ \\
Table acc.\ ($\mathcal{H}_R$ wr., $\mathcal{T}$ rd., $\mathcal{H}_R$ pr.) & --- & $1.0000$ & $3 \cdot 2^{72}$ & $3.0000 \cdot 2^{248}$ \\
Small-table reads (Part~B in Part~C) & --- & $0.0051$ & $2^{72}$ & $0.0051 \cdot 2^{248}$ \\
Small-table reads (Part~B in Part~D) & --- & $0.0051$ & $2^{72}$ (exp.) & $0.0051 \cdot 2^{248}$ \\
\midrule
\textbf{Total ($63.2\%$ success)} & --- & --- & $\mathbf{3.4739 \cdot 2^{72}}$ & $\mathbf{3.4739 \cdot 2^{248}}$ ($\mathbf{2^{249.8}}$) \\
\bottomrule
\multicolumn{5}{@{}p{0.97\textwidth}@{}}{\scriptsize Unit Cost includes $+1.0000$ per large-table write (for $\mathcal{T}$ build) and $1/196 = 0.0051$ per small per-slice table read.}
\end{tabular}
\end{table}

\clearpage
\subsection{9-Round \AESc{}}
\label{sec:aes256-9r-skkr}

\begin{figure}[p]
\centering
\resizebox{\textwidth}{!}{%
\includegraphics{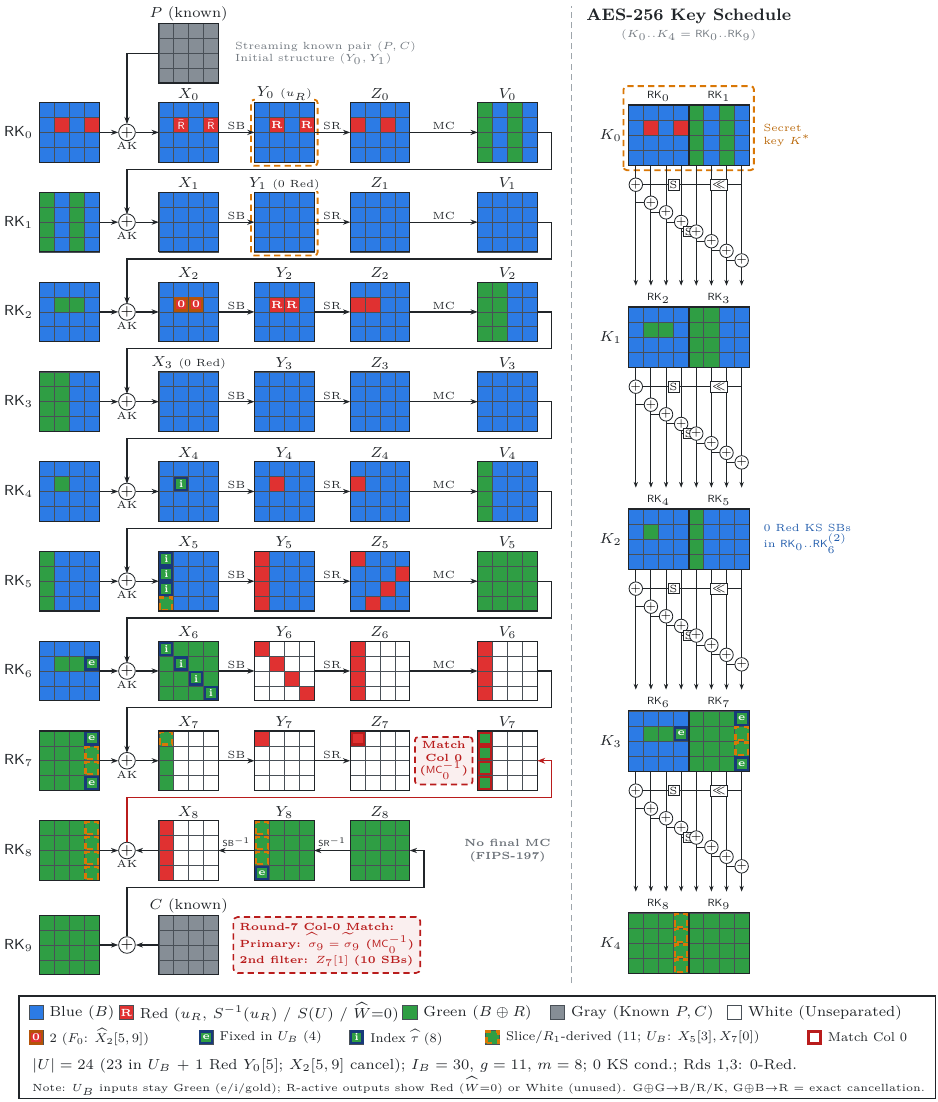}%
}
\caption{Single-key MITM characteristic for $9$-round \AESc{} starting from $(Y_0, Y_1)$ with Round-$7$ Column-$0$ matching.}
\label{fig:trail9r-256-skkr}
\end{figure}

\paragraph{MITM Characteristic.}
Dropping the Round-$4$ zero-Blue condition from the $10$-round trail eliminates the precomputed root table entirely and reduces data complexity by a factor of $256$ on $9$-round \AESc{} (Fig.~\ref{fig:trail9r-256-skkr}).
We start from the same $(Y_0, Y_1)$ structure~\eqref{eq:pdis2-rk0}--\eqref{eq:pdis2-rk1}, the same Red relation $Y_0[5] = Y_0[13] = u_R$ ($I_B = 30$), and only the two outer zero-Blue state conditions $F_0 = \{\lk{\widehat{X}_2[5]}, \lk{\widehat{X}_2[9]}\} = 0^2$ of~\eqref{eq:f0-10r-256}.
The identical S-box-free key channel through $\RK_0..\RK_6^{(2)}$ and Round-$2$ cancellation make Rounds~$1$ and~$3$ completely Red-inactive with zero key-schedule cancellation conditions.

Round~$4$ enters with the single active byte $\widetilde{X}_4[5] = S^{-1}(u_R)$, which we keep unconstrained as an indexing byte in $\widehat{\tau}$.
Across Rounds~$4$--$7$, $X_4[5]$ feeds Column~$0$ of Round~$5$ ($X_5[0..3]$), which diffuses via $\SR$ and $\MC$ into all four diagonals of Round~$6$, where diagonal~$0$ ($X_6[0,5,10,15]$) feeds $V_6[0]$ into $X_7[0] \xrightarrow{\SB} Y_7[0] = Z_7[0]$.
Backward from $C$, the four bytes $Z_8[0,7,10,13] \xrightarrow{\ISR} Y_8[0..3] \xrightarrow{\ISB} X_8[0..3]$ give $V_7[0..3] = X_8[0..3] \xor \RK_8[0..3]$.
Matching across Round-$7$ \MC{} on Column~$0$ via row~$0$ of $\IMC$ gives
\begin{equation}
  \sigma_9 \;=\; Z_7[0] \xor \hex{0e}\,V_7[0] \xor \hex{0b}\,V_7[1] \xor \hex{0d}\,V_7[2] \xor \hex{09}\,V_7[3] \;=\; 0,
  \label{eq:match-9r-256}
\end{equation}
which separates cleanly via~\eqref{eq:hat-split} ($\widehat{Z}_7[0] = \widehat{X}_8[0..3] = 0$) as $\widehat{\sigma}_9 = \widetilde{\sigma}_9$ with
\begin{align}
  \widehat{\sigma}_9 &= \hex{0e}\,\widehat{\RK}_8[0] \xor \hex{0b}\,\widehat{\RK}_8[1] \xor \hex{0d}\,\widehat{\RK}_8[2] \xor \hex{09}\,\widehat{\RK}_8[3], \nonumber\\
  \widetilde{\sigma}_9 &= \widetilde{Z}_7[0] \xor \hex{0e}\,\widetilde{V}_7[0] \xor \hex{0b}\,\widetilde{V}_7[1] \xor \hex{0d}\,\widetilde{V}_7[2] \xor \hex{09}\,\widetilde{V}_7[3].
  \label{eq:sep-9r-256}
\end{align}
On every one-byte match, testing row~$1$ of $\IMC$ on Column~$0$,
\begin{equation}
  Z_7[1] \;=\; \hex{09}\,V_7[0] \xor \hex{0e}\,V_7[1] \xor \hex{0b}\,V_7[2] \xor \hex{0d}\,V_7[3],
  \label{eq:sec-filter-9r}
\end{equation}
evaluates $Z_7[1] = S(V_6[5] \xor \RK_7[5])$ in $10$ S-boxes ($X_4[5]$, $X_5[0..3]$, $X_6[3,4,9,14]$, and $X_7[5]$), rejecting $255/256$ of false hits before full encryption.
In total, $|U| = 24$: $1$ pure-Red starting S-box ($Y_0[5]$, while $X_2[5,9]$ cancel analytically) and $23$ Blue-dependent S-boxes in $U_B$:
\begin{align}
  U_B = \bigl\{&\RK_6[13],\, \RK_7[12..15],\, \RK_8[12..15],\, X_4[5],\, X_5[0..3], \nonumber\\
               &X_6[0,5,10,15],\, X_7[0],\, Z_8[0,7,10,13]\bigr\}.
  \label{eq:ub-9r-256}
\end{align}

\paragraph{Full-Key Coverage.}
Only the three pure-state conditions $Y_0[5] = Y_0[13]$ and $\lk{\widehat{X}_2[5]} = \lk{\widehat{X}_2[9]} = 0$ are imposed, with no key-schedule restrictions.
For any secret key $K^* \in \{0,1\}^{256}$, a random passive known pair $(P_t, C_t)$ satisfies all three $8$-bit conditions with probability $2^{-24}$, and sweeping $2^{136}$ outer slices, $2^{88}$ Blue guesses, and $2^8$ values of $u_R$ tests all $2^{232}$ valid keys per pair.
Sequentially processing $D = 2^{24}$ passive known pairs in constant data memory tests $2^{256}$ candidate $(P_t, K)$ pairs, achieving an expected $1.0$ hitting pair and canonical success probability $1 - e^{-1} \approx 63.2\%$.

\begin{figure}[p]
\centering
\resizebox{!}{0.76\textheight}{%
\includegraphics{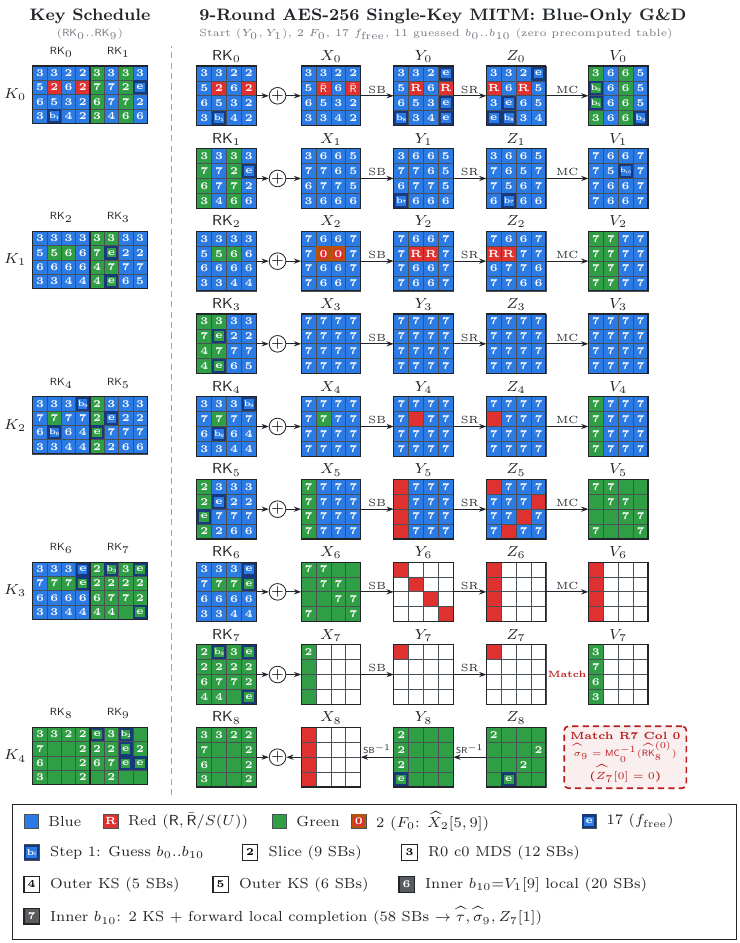}%
}
\caption{Blue-only guess-and-determine enumeration (Steps~1--7) for $9$-round \AESc{} key recovery (Table~\ref{tab:blue-eqs-9r-256-skkr}).}
\label{fig:solver9r-256-skkr}
\end{figure}

\paragraph{Guess-and-Determine Enumeration.}
We partition the $30$-byte Blue basis into $F_0 = 0^2$, $17$ outer bytes $f_{\mathrm{free}}$, and $g = 11$ guessed bytes $\mathbf{b} = (b_0,\dots,b_{10})$ with $b_{10} = \gr{V_1[9]}$ innermost. No byte is table-solved, and $m = 8$ indexing bytes form $\widehat{\tau} \in \F_{2^8}^8$:
\begin{align}
  f_{\mathrm{free}} &= \bigl\{\gy{Y_0[12,14,15]},\, \gy{\RK_1[13]},\, \gy{\widehat{\RK}_3[5,7]},\, \gy{\widehat{\RK}_5[2]},\, \gy{\RK_5[5]},\, \gy{\RK_6[12]}, \nonumber\\
                    &\qquad \gy{\widehat{\RK}_6[13]},\, \gy{\widehat{\RK}_7[12,15]},\, \gy{\widehat{\RK}_9[0,9,10,14]},\, \gy{\widehat{Z}_8[7]}\bigr\}, \nonumber\\
  \mathbf{b} &= \bigl(\gr{\widehat{V}_0[1]},\, \gr{\RK_0[7]},\, \gr{\widehat{\RK}_9[8]},\, \gr{\widehat{\RK}_7[4]},\, \gr{V_0[15]},\, \gr{\widehat{V}_0[2]},\, \gr{\RK_4[6]}, \nonumber\\
             &\qquad \gr{Y_1[3]},\, \gr{Y_0[3]},\, \gr{\RK_4[12]},\, \gr{V_1[9]}\bigr), \label{eq:9r-256-seeds}\\
  \widehat{\tau} &= \bigl(\rd{\widehat{X}_4[5]},\, \rd{\widehat{X}_5[0..2]},\, \rd{\widehat{X}_6[0,5,10,15]}\bigr). \nonumber
\end{align}
All $14$ bytes of $U_B$ outside $\{\widehat{\tau}, \widehat{X}_5[3]\}$ (including every key-schedule and backward Round-$8$ S-box) lie in $\mathrm{cl}(F)$. Thus $\widetilde{V}_7^{(0)}$ depends solely on $u_R \in \F_{2^8}$ ($256$ precomputed entries per slice).
The sole remaining byte $\widehat{X}_5[3] \in U_B$ is recovered per bucket in zero S-boxes from row~$1$ of Round-$4$ Column-$0$ $\IMC$ ($\widehat{Z}_4[1] = \widehat{Y}_4[5] = 0$):
\begin{equation}
  \widehat{X}_5[3] \;=\; \alpha_5 \xor \hex{a8}\,\rd{\widehat{X}_5[0]} \xor \hex{39}\,\rd{\widehat{X}_5[1]} \xor \hex{71}\,\rd{\widehat{X}_5[2]},
  \label{eq:r1-9r-256}
\end{equation}
where $\alpha_5 := \widehat{\RK}_5[3] \xor \hex{a8}\,\widehat{\RK}_5[0] \xor \hex{39}\,\widehat{\RK}_5[1] \xor \hex{71}\,\widehat{\RK}_5[2]$ is constant across the outer slice.
Storing $\mathcal{H}_R[\widehat{\tau}, \widetilde{\sigma}_9] \leftarrow u_R$ ($2^{72}$ one-byte entries/slice) and enumerating $2^{88}$ Blue guesses caps memory at $2^{72}$ entries. Total Red-table work across $2^{160}$ slices ($2^{232}$ entries) is a $2^{-16}$ fraction of Blue work.
Fig.~\ref{fig:solver9r-256-skkr} and Tables~\ref{tab:blue-eqs-9r-256-skkr}--\ref{tab:red-eqs-9r-256-skkr} list all explicit Blue and Red equations.

\begin{table}[p]
\centering
\caption{Blue-only guess-and-determine equations for Steps~1--7 of $9$-round \AESc{} key recovery (Fig.~\ref{fig:solver9r-256-skkr}).}
\label{tab:blue-eqs-9r-256-skkr}
\footnotesize
\setlength{\tabcolsep}{2.4pt}
\renewcommand{\arraystretch}{0.95}

\end{table}

\begin{table}[!htbp]
\centering
\caption{Red-first evaluation and $Z_7[1]$ secondary filter for $9$-round \AESc{} key recovery.}
\label{tab:red-eqs-9r-256-skkr}
\footnotesize
\setlength{\tabcolsep}{3.4pt}
\renewcommand{\arraystretch}{1.14}
%
\end{table}

\paragraph{Attack Procedure and Complexity.}
Algorithm~\ref{algnum:9r256-skkr} (Fig.~\ref{alg:9r256-skkr}) specifies the sequential online attack on $9$-round \AESc{}, and Table~\ref{tab:cost9r-256-skkr} details its exact cost under the $176$-S-box reference unit ($144$ state plus $32$ key-schedule S-boxes).
With zero precomputed tables ($M_{\mathrm{tbl}} = 0$) and constant data memory, total memory consists solely of the $2^{72}$-entry Red table $\mathcal{H}_R[\widehat{\tau}, \widetilde{\sigma}_9] \leftarrow u_R$ storing one-byte entries ($2^{68.0}$ $128$-bit state blocks).

Across $D = 2^{24}$ known pairs ($2^{136}$ slices/pair, $2^{160}$ total slices), Red Part~B fits in a small $2^8$-entry per-slice table, and building the large Red table $\mathcal{H}_R$ covers $2^{232}$ tuples total ($2^{232.0}$ encryptions including $\mathcal{H}_R$ writes, a $2^{-16}$ fraction of Blue work).
In the Blue enumeration phase ($2^{88}$ iterations/slice, $2^{248}$ total), outer Steps~3--5 amortize to $23/256 \approx 0.09$ S-boxes ($0.0005$ encryptions), while innermost Steps~6--7 on $b_{10} = \gr{V_1[9]}$ evaluate $78$ S-boxes ($0.4432$ encryptions).
Probing $\mathcal{H}_R[\widehat{\tau}, \widehat{\sigma}_9]$ returns an expected $1.0$ hit per Blue candidate ($2^{248}$ total hits), which the $10$-S-box secondary filter~\eqref{eq:sec-filter-9r} ($0.0568$ encryptions) reduces to $2^{240}$ two-byte candidates checked against $(P_t, C_t)$ in $0.0039 \cdot 2^{248}$ encryptions.
The $2^{128}$ false keys surviving $(P_t, C_t)$ are rejected against $(P_{\mathrm{chk}}^{(1,2)}, C_{\mathrm{chk}}^{(1,2)})$ in negligible time $2^{128}$.
Under Sect.~\ref{sec:notation}, each $\mathcal{H}_R$ probe costs $1.0000$ encryption. Reading Part~B's $2^8$-entry per-slice table during Part~D runs at rate $1$ ($2^{248}$ total hits) and adds $1/176 = 0.0057 \cdot 2^{248}$ encryptions, while $\mathcal{H}_R$ writes occur at rate $2^{-16}$ (negligible).
Summing all S-box, verification, and table-access costs yields total time
\begin{align*}
  T &= (0.0005 + 0.4432 + 0.0568 + 0.0039 + 1.0000 + 0.0057) \cdot 2^{248} \\
    &= 1.5101 \cdot 2^{248} \;\approx\; 2^{248.6},
\end{align*}
with $D = 2^{24}$ passive known plaintexts and $M = 2^{68.0}$ state blocks ($2^{72}$ entries, zero offline root tables).

\begin{figure}[t]
\hrule
\vspace{3pt}
\algtitle{algnum:9r256-skkr}{9-Round \AESc{} Single-Key Key-Recovery Attack}
\vspace{2pt}
\hrule
\vspace{3pt}
\begin{footnotesize}
\noindent\textbf{Input:} $D = 2^{24}$ known pairs $(P_t, C_t)$ under $K^* \in \{0,1\}^{256}$ and confirmation pairs $(P_{\mathrm{chk}}^{(1,2)}, C_{\mathrm{chk}}^{(1,2)})$. \quad \textbf{Output:} Secret key $K^*$.\par
\noindent\textbf{Online Key Recovery (sequential pass, $63.2\%$ success):}
\begin{enumerate}
  \item \textbf{for each} observed known pair $(P_t, C_t)$ ($t = 1, \dots, 2^{24}$) \textbf{do}
  \item \quad \textbf{for each} outer slice $f_{\mathrm{free}} \in \F_{2^8}^{17}$ (with $F_0 = 0^2$ of~\eqref{eq:f0-10r-256}) \textbf{do}
  \item \qquad Execute Step~2 of Table~\ref{tab:blue-eqs-9r-256-skkr} ($9$ S-boxes), clear $\mathcal{H}_R$, and precompute the small $2^8$-entry per-slice table of Table~\ref{tab:red-eqs-9r-256-skkr} Part~B.
  \item \qquad \textbf{for each} $(\widehat{\tau}, u_R) \in \F_{2^8}^9$ \textbf{do} recover $\widehat{X}_5[3]$ via~\eqref{eq:r1-9r-256}, evaluate $\widetilde{Z}_7[0]$ via Part~C, and insert $u_R$ into $\mathcal{H}_R[\widehat{\tau}, \widetilde{Z}_7[0] \xor \widetilde{\beta}]$.
  \item \qquad \textbf{for each} outer $10$-byte assignment $\mathbf{b} \setminus \{b_{10}\} \in \F_{2^8}^{10}$ \textbf{do}
  \item \qquad\quad Execute Steps~3--5 of Table~\ref{tab:blue-eqs-9r-256-skkr} ($23$ S-boxes).
  \item \qquad\quad \textbf{for each} $b_{10} = V_1[9] \in \F_{2^8}$ \textbf{do}
  \item \qquad\qquad Execute Steps~6--7 ($78$ S-boxes) to obtain $\widehat{\tau}$, $\widehat{\sigma}_9$, $\widehat{X}_6[3,4,9,14]$, $\widehat{\RK}_7[5]$, and $\widehat{X}_5[3]$.
  \item \qquad\qquad \textbf{for each} $u_R \in \mathcal{H}_R[\widehat{\tau}, \widehat{\sigma}_9]$ (expected $1$ entry) \textbf{do}
  \item \qquad\qquad\quad Check $Z_7[1]$ via Table~\ref{tab:red-eqs-9r-256-skkr} Part~D ($10$ S-boxes) and \textbf{continue} if rejected.
  \item \qquad\qquad\quad Recover $K = (\RK_0, \RK_1)$ via~\eqref{eq:pdis2-rk0}--\eqref{eq:pdis2-rk1}, check $E_K(P_t) = C_t$, and \textbf{return} $K$ if $E_K(P_{\mathrm{chk}}^{(1,2)}) = C_{\mathrm{chk}}^{(1,2)}$.
\end{enumerate}
\end{footnotesize}
\vspace{1pt}
\hrule
\caption{Single-key MITM key-recovery procedure for $9$-round \AESc{}.}
\label{alg:9r256-skkr}
\end{figure}

\begin{table}[t]
\centering
\caption{Complexity accounting for $9$-round \AESc{} KP MITM ($D{=}2^{24}$, $2^{136}$ slices/pair, $M{=}2^{68.0}$ blocks, $63.2\%$ success).}
\label{tab:cost9r-256-skkr}
\scriptsize
\setlength{\tabcolsep}{2.2pt}
\renewcommand{\arraystretch}{1.13}
\begin{tabular}{@{}lcccc@{}}
\toprule
Phase & S-Boxes & Unit Cost & Count / Slice & Total ($D{=}2^{24}$) \\
\midrule
Full $9$-round \AESc{} enc. & $176$ & $1.0000$ & Ref.\ unit & --- \\
\midrule
Outer-slice precomp.\ (Step~2) & $9$ & $0.0511$ & $1$ & $2^{155.7}$ \\
Red $\mathcal{H}_R$ build (Part~C + wr.) & $2.01$ & $1.0114$ & $2^{72}$ & $2^{232.0}$ \\
Outer $\mathbf{b}\!\setminus\!\{b_{10}\}$ (Steps~3--5) & $23$ & $0.1307$ & $2^{80}$ & $0.0005 \cdot 2^{248}$ \\
Inner $b_{10}$ (Steps~6--7) & $78$ & $0.4432$ & $2^{88}$ & $0.4432 \cdot 2^{248}$ \\
Secondary $Z_7[1]$ filter (Part~D) & $10$ & $0.0568$ & $2^{88}$ (exp.) & $0.0568 \cdot 2^{248}$ \\
Full $9$-round check $(P_t, C_t)$ & $176$ & $1.0000$ & $2^{80}$ (exp.) & $0.0039 \cdot 2^{248}$ \\
Confirm $2^{128}$ false keys & $176$ & $1.0000$ & $2^{-32}$ (exp.) & $2^{128.0}$ \\
Large-table accesses ($\mathcal{H}_R$ probe) & --- & $1.0000$ & $2^{88}$ & $1.0000 \cdot 2^{248}$ \\
Small-table reads (Part~B in Part~D) & --- & $0.0057$ & $2^{88}$ (exp.) & $0.0057 \cdot 2^{248}$ \\
\midrule
\textbf{Total ($63.2\%$ success)} & --- & --- & $\mathbf{1.5101 \cdot 2^{88}}$ & $\mathbf{1.5101 \cdot 2^{248}}$ ($\mathbf{2^{248.6}}$) \\
\bottomrule
\multicolumn{5}{@{}p{0.97\textwidth}@{}}{\scriptsize Unit Cost includes $+1.0000$ per large-table write (for $\mathcal{H}_R$ build) and $1/176 = 0.0057$ per small per-slice table read.}
\end{tabular}
\end{table}

\clearpage
\section{Key-Recovery Attack on 10-Round \AESc{}}
\label{sec:mr-10r256kr}

This section presents a single-key meet-in-the-middle key-recovery attack on $10$-round \AESc{} using a two-byte Red relation, a two-byte zero-Blue cancellation, and a two-byte internal match.
It uses no precomputed root table and evaluates all steps with byte-level equations.
The primary instantiation operates in the chosen-ciphertext model with one ciphertext byte fixed, while a known-plaintext variant avoids oracle queries at a small time factor.

\subsection{MITM Characteristic}
\label{sec:mr-10r256kr-trail}

\begin{figure}[p]
\centering
\resizebox{!}{0.76\textheight}{%
\includegraphics{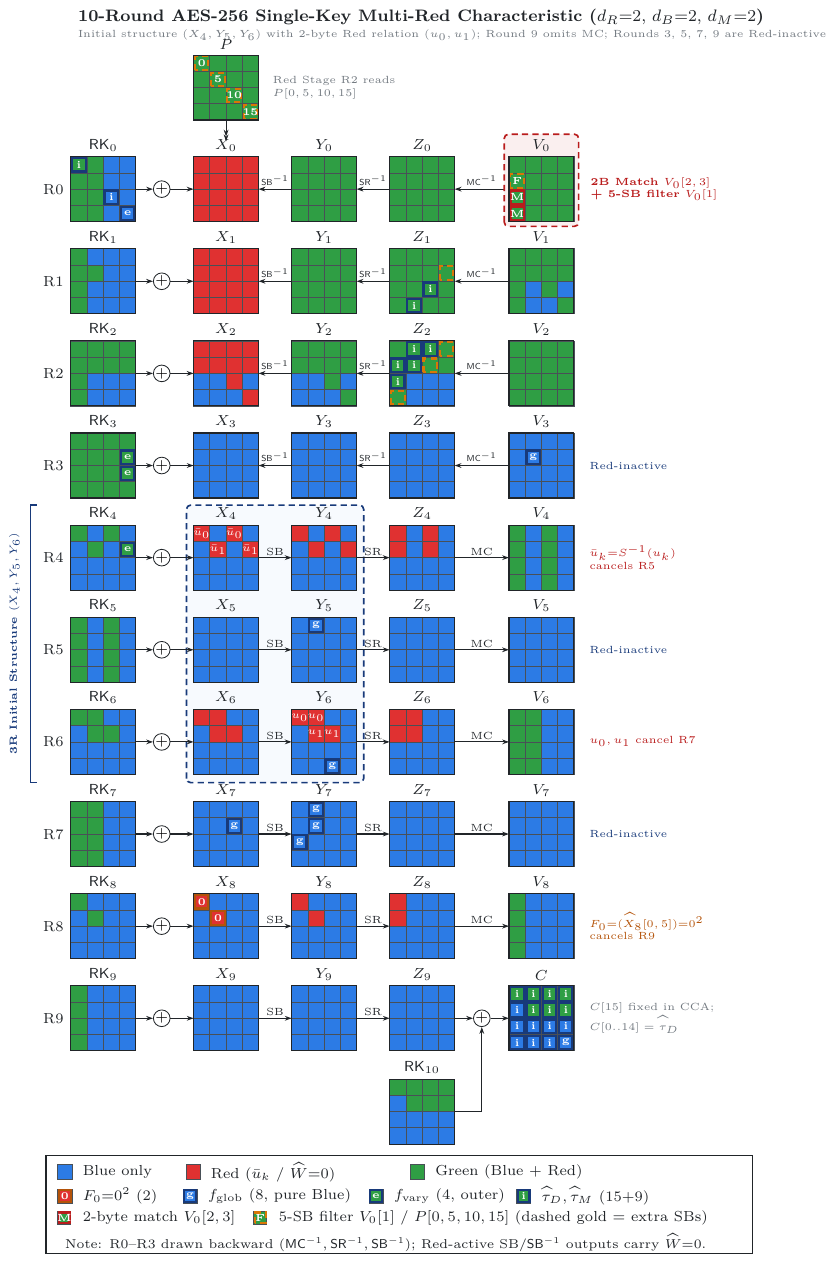}%
}
\caption{MITM characteristic for $10$-round \AESc{} from $(X_4, Y_5, Y_6)$ with Round-$0$ Column-$0$ matching on $V_0[2,3]$.}
\label{fig:mr-trail-10r256kr}
\end{figure}

Fig.~\ref{fig:mr-trail-10r256kr} depicts the $10$-round \AESc{} characteristic.
The attack starts from the three-round bijective initial structure
\begin{equation}
  (X_4,\, Y_5,\, Y_6) \in \F_{2^8}^{48},
  \label{eq:mr-is-10r256kr}
\end{equation}
which spans $48$ bytes ($384$ bits) and bijectively determines every state byte and round key $\RK_0..\RK_{10}$ via $\RK_5 = \MC(\SR(Y_4)) \xor X_5$ and $\RK_6 = \MC(\SR(Y_5)) \xor X_6$.
We constrain eight starting bytes across $X_4$ and $Y_6$ to two independent Red neutral bytes $(u_0, u_1) \in \F_{2^8}^2$:
\begin{align}
  Y_6[0] &= Y_6[4] = u_0, & X_4[0] &= X_4[8] = S^{-1}(u_0), \nonumber\\
  Y_6[5] &= Y_6[9] = u_1, & X_4[5] &= X_4[13] = S^{-1}(u_1),
  \label{eq:mr-q22-10r256kr}
\end{align}
while leaving $Y_5$ completely Red-inactive.
Relation~\eqref{eq:mr-q22-10r256kr} imposes six byte equalities and leaves $40$ independent Blue starting bytes.
Write $a_0 := S^{-1}(u_0)$, $a_1 := S^{-1}(u_1)$, and $v := \MC(u_0, u_1, 0, 0)^\top = (\hex{02}u_0 \xor \hex{03}u_1,\; u_0 \xor \hex{02}u_1,\; u_0 \xor u_1,\; \hex{03}u_0 \xor u_1)^\top$.

Under the additive split~\eqref{eq:hat-split}, relation~\eqref{eq:mr-q22-10r256kr} together with one two-byte zero-Blue condition in Round~$8$ cancels all four odd rounds (Rounds~$3, 5, 7,$ and~$9$) completely to zero Red activity, with zero key-schedule cancellation conditions:
\begin{enumerate}
  \item \textbf{Forward cancellation of Rounds~$5, 7,$ and~$9$.}
  From~\eqref{eq:mr-q22-10r256kr}, $\widetilde{X}_4^{(0)} = \widetilde{X}_4^{(2)} = (a_0, 0, 0, 0)^\top$ and $\widetilde{X}_4^{(1)} = \widetilde{X}_4^{(3)} = (0, a_1, 0, 0)^\top$, while $\widetilde{Y}_4[0,8] = u_0$ and $\widetilde{Y}_4[5,13] = u_1$.
  Applying $\SR$ and $\MC$ gives $\widetilde{V}_4^{(0)} = \widetilde{V}_4^{(2)} = v$ and $\widetilde{V}_4^{(1)} = \widetilde{V}_4^{(3)} = 0$.
  Since $Y_5$ is Red-inactive ($\widetilde{X}_5 = 0$), we obtain $\widetilde{\RK}_5^{(0)} = \widetilde{\RK}_5^{(2)} = v$ and $\widetilde{\RK}_5^{(1)} = \widetilde{\RK}_5^{(3)} = 0$, leaving Round~$5$ entirely Red-inactive.

  In Round~$6$, $\widetilde{X}_6 = \ISB(\widetilde{Y}_6)$ is active only at positions $0,4,5,9$, giving $\widetilde{X}_6^{(0)} = (a_0, 0, 0, 0)^\top$, $\widetilde{X}_6^{(1)} = (a_0, a_1, 0, 0)^\top$, $\widetilde{X}_6^{(2)} = (0, a_1, 0, 0)^\top$, and $\widetilde{X}_6^{(3)} = 0$.
  Hence $\widetilde{\RK}_6 = \widetilde{X}_6$.
  Because $\widetilde{\RK}_6^{(3)} = 0$, expanding forward crosses zero Red-active key-schedule S-boxes and gives $\widetilde{\RK}_7^{(0)} = \widetilde{\RK}_7^{(1)} = v$ and $\widetilde{\RK}_7^{(2)} = \widetilde{\RK}_7^{(3)} = 0$.
  Simultaneously, $\widetilde{Y}_6[0,4] = u_0$ and $\widetilde{Y}_6[5,9] = u_1$ yield $\widetilde{V}_6^{(0)} = \widetilde{V}_6^{(1)} = v$ and $\widetilde{V}_6^{(2)} = \widetilde{V}_6^{(3)} = 0$, canceling Round~$7$ completely ($\widetilde{X}_7 = \widetilde{Y}_7 = \widetilde{Z}_7 = \widetilde{V}_7 = 0$).

  With $\widetilde{\RK}_7^{(3)} = 0$, key expansion again bypasses $\SW$, giving $\widetilde{\RK}_8^{(0)} = (a_0, 0, 0, 0)^\top$, $\widetilde{\RK}_8^{(1)} = (0, a_1, 0, 0)^\top$, and $\widetilde{\RK}_8^{(2)} = \widetilde{\RK}_8^{(3)} = 0$.
  Thus $\widetilde{X}_8 = \widetilde{\RK}_8$ is active only at $X_8[0]$ and $X_8[5]$.
  Fixing the two outer zero-Blue conditions
  \begin{equation}
    F_0 \;=\; \bigl(\lk{\widehat{X}_8[0]},\, \lk{\widehat{X}_8[5]}\bigr) \;=\; 0^2
    \label{eq:mr-f0-10r256kr}
  \end{equation}
  forces $X_8[0] = a_0$ and $X_8[5] = a_1$, hence $\widetilde{Y}_8[0] = u_0$, $\widetilde{Y}_8[5] = u_1$, and $\widetilde{V}_8^{(0)} = v$ with $\widetilde{V}_8^{(1..3)} = 0$.
  Because $\widetilde{\RK}_8^{(3)} = 0$, we obtain $\widetilde{\RK}_9^{(0)} = v$ and $\widetilde{\RK}_9^{(1..3)} = 0$, canceling Round~$9$ completely ($\widetilde{X}_9 = \widetilde{Y}_9 = \widetilde{Z}_9 = 0$).
  Finally, $\widetilde{\RK}_9^{(3)} = 0$ yields the exact ciphertext difference
  \begin{equation}
    \widetilde{C} \;=\; \widetilde{\RK}_{10} \;=\; \bigl(a_0,0,0,0,\; a_0,a_1,0,0,\; a_0,a_1,0,0,\; a_0,a_1,0,0\bigr)^\top.
    \label{eq:mr-dct-10r256kr}
  \end{equation}
  In particular, $C[15]$ is completely Red-inactive ($\widetilde{C}[15] = 0$), and $27$ consecutive key-schedule words ($\RK_4^{(0)}$ through $\RK_{10}^{(3)}$) cross zero Red-active S-boxes forward.

  \item \textbf{Backward cancellation of Round~$3$ and plaintext-side matching.}
  Expanding backward from $\RK_4$ and $\RK_5$ cancels $\widetilde{\RK}_3^{(1..3)} = v$ and $\widetilde{V}_3 = 0$ automatically, leaving Round~$3$ completely Red-inactive ($\widetilde{X}_3 = \widetilde{Y}_3 = \widetilde{Z}_3 = \widetilde{V}_3 = 0$).
  The first Red-active key-schedule S-box backward is $S(\RK_4[13])$, whose Red output $d_4 := S(\widehat{\RK}_4[13] \xor a_1)$ enters $\widetilde{\RK}_3[1] = v_1 \xor d_4$.
  Next, $\widetilde{\RK}_2^{(1..3)} = (a_0, a_1, 0, 0)^\top$ and $\widetilde{\RK}_2^{(0)} = (a_0 \xor d_{3,0},\, d_{3,1},\, d_{3,2},\, d_{3,3})^\top$, where $d_{3,0} := S(\widehat{\RK}_3[13] \xor v_1)$ and $d_{3,1} := S(\widehat{\RK}_3[14] \xor v_2)$.
  Because $\widetilde{\RK}_1^{(3)} = 0$, we get $\widetilde{\RK}_0^{(0)} = \widetilde{\RK}_2^{(0)}$ and $\widetilde{\RK}_0^{(1)} = \widetilde{\RK}_2^{(0)} \xor (a_0, a_1, 0, 0)^\top$, with $\widetilde{\RK}_0^{(2)} = \widetilde{\RK}_0^{(3)} = 0$.
  In particular, $\widetilde{\RK}_0[10] = \widetilde{\RK}_0[15] = 0$, while $\widetilde{\RK}_0[0] = \widetilde{\RK}_2[0]$ and $\widetilde{\RK}_0[5] = d_{3,1} \xor a_1$.

  In Round~$1$, every S-box is Red-active ($\widehat{X}_1 = \widehat{Y}_1 = 0$), so $\widehat{V}_0 = \widehat{\RK}_1$ and $V_0 = \widehat{\RK}_1 \xor \widetilde{V}_0$.
  Comparing rows~$2$ and~$3$ of Round-$0$ Column-$0$ $\MC$ against $\widetilde{V}_0[2,3] = \widetilde{X}_1[2,3] \xor v_{2,3}$ yields the simultaneous two-byte matching relation
  \begin{align}
    \widehat{V}_0[j] \;=\; \MC_j\bigl(&S(P[0]\xor \RK_0[0]),\, S(P[5]\xor \RK_0[5]), \nonumber\\
                                      &S(P[10]\xor \RK_0[10]),\, S(P[15]\xor \RK_0[15])\bigr) \xor \widetilde{V}_0[j]
    \label{eq:mr-match-10r256kr}
  \end{align}
  for $j \in \{2, 3\}$.
  Note that $\widetilde{\RK}_1[2,3] = v_{2,3}$ bypasses $\SW(\RK_2^{(3)})$, so~\eqref{eq:mr-match-10r256kr} uses only three Red-active key-schedule S-boxes ($\RK_4[13]$ and $\RK_3[13,14]$) plus $15$ state S-boxes ($X_4[0,5,8,13]$, $Y_6[0,4,5,9]$, $Z_2[4,1,8,5,2]$, and $Z_1[10,7]$), alongside the four Round-$0$ S-boxes on $P[0,5,10,15]$.
  Whenever~\eqref{eq:mr-match-10r256kr} holds on both bytes, testing row~$1$ of Column~$0$,
  \begin{equation}
    \widehat{V}_0[1] \;=\; V_0[1] \xor \widetilde{X}_1[1] \xor v_1 \xor d_4 \xor S(\widehat{\RK}_2[13] \xor a_1),
    \label{eq:mr-ea3-10r256kr}
  \end{equation}
  evaluates only five additional S-boxes ($\RK_2[13]$, $Z_2[12,9,3]$, and $Z_1[13]$) and discards $255/256$ of false matches before full encryption.
\end{enumerate}

\paragraph{Full-Key Coverage.}
The entire attack imposes $16$ pure-state byte conditions: the six equalities in~\eqref{eq:mr-q22-10r256kr}, the two zero-Blue conditions $F_0$ in~\eqref{eq:mr-f0-10r256kr}, and eight fixed pure-Blue state bytes $f_{\mathrm{glob}}$ defined in~\eqref{eq:mr-seeds-10r256kr} (including $C[15]$).
None of these $16$ bytes depends on the key schedule alone or on $(u_0, u_1)$, so all $2^{256}$ secret keys satisfy them uniformly.
For an arbitrary key $K^* \in \{0,1\}^{256}$, a uniformly random pair $(P, C)$ satisfies all $16$ conditions with probability $2^{-128}$.
In the chosen-ciphertext attack with $C[15]$ fixed to a constant $c_{15}$, querying all $D = 2^{120}$ ciphertexts satisfying $C[15] = c_{15}$ leaves $15$ remaining byte conditions, yielding an expected $2^{120} \cdot 2^{-120} = 1.0$ hitting pair and success probability $1 - e^{-1} \approx 63.2\%$ under standard MITM independence assumptions.

\subsection{Guess-and-Determine Enumeration}
\label{sec:mr-10r256kr-gd}

We partition the $40$ independent Blue bytes into $F_0$ ($2$ bytes), the outer bytes $f_{\mathrm{free}} = (f_{\mathrm{glob}}, f_{\mathrm{vary}})$ consisting of $8$ globally fixed pure-Blue state bytes $f_{\mathrm{glob}}$ and $4$ slice-varying bytes $f_{\mathrm{vary}}$, and $g = 26$ guessed Blue bytes $\mathbf{b} = (b_0,\dots,b_{25})$ with $b_{25} = Y_9[8]$ innermost.
The Red indexing tuple comprises $m_D = 15$ ciphertext bytes $\widehat{\tau}_D$ and $m_M = 9$ state/key bytes $\widehat{\tau}_M$ ($m = 24$ total):
\begin{align}
  f_{\mathrm{glob}} &= \bigl(\gy{C[15]},\, \gy{V_3[5]},\, \gy{X_7[9]},\, \gy{Y_7[2]},\, \gy{Y_7[5]},\, \gy{Y_7[4]},\, \gy{Y_5[4]},\, \gy{Y_6[11]}\bigr), \nonumber\\
  f_{\mathrm{vary}} &= \bigl(\gy{\widehat{\RK}_3[14]},\, \gy{\RK_0[15]},\, \gy{\widehat{\RK}_3[13]},\, \gy{\widehat{\RK}_4[13]}\bigr), \nonumber\\
  \mathbf{b} &= \bigl(\gr{Y_7[14]},\, \gr{X_7[11]},\, \gr{X_7[15]},\, \gr{X_8[11]},\, \gr{Y_8[9]},\, \gr{X_4[9]},\, \gr{X_8[8]},\, \gr{Y_8[7]},\, \gr{X_7[6]}, \nonumber\\
             &\qquad \gr{Y_5[0..2]},\, \gr{Y_7[13]},\, \gr{Y_5[6..9]},\, \gr{X_8[4]},\, \gr{Y_5[11]},\, \gr{Y_7[10]},\, \gr{X_7[7]},\, \gr{X_7[1]}, \nonumber\\
             &\qquad \gr{Y_6[12]},\, \gr{Y_7[8]},\, \gr{X_7[0]},\, \gr{Y_9[8]}\bigr), \label{eq:mr-seeds-10r256kr}\\
  \widehat{\tau}_D &= \bigl(\rd{\widehat{C}[0..14]}\bigr), \qquad
  \widehat{\tau}_M = \bigl(\rd{\widehat{\RK}_0[0]},\, \rd{\RK_0[10]},\, \rd{\widehat{Z}_2[4,1,8,5,2]},\, \rd{\widehat{Z}_1[10,7]}\bigr). \nonumber
\end{align}
All $14$ bytes of $F_0 \cup f_{\mathrm{glob}} \cup f_{\mathrm{vary}}$ impose no key-schedule restriction on $K^*$.
Fixing $F_0 = 0^2$ and $f_{\mathrm{glob}} = 0^8$ globally, we iterate over $N_{\mathrm{outer}} = 2^{32}$ outer slices $f_{\mathrm{vary}} \in \F_{2^8}^4$.
Inside each slice, the Blue phase enumerates $2^{208}$ assignments of $\mathbf{b}$, while the Red phase covers $2^{120}$ values of $\widehat{\tau}_D$, $2^{72}$ values of $\widehat{\tau}_M$, and $2^{16}$ values of $(u_0, u_1)$, totaling $2^{208}$ tuples per slice.
Together with $f_{\mathrm{vary}}$, the attack tests $2^{240} \cdot 2^{16} = 2^{256}$ candidate $(P, K)$ pairs.

Three elementary algebraic cancellations drive the Blue deduction:
\begin{enumerate}
  \item \textbf{Round-$5$/$7$ coupling.}
  Because $\widehat{X}_6[9] = \widehat{X}_8[5] = 0$ and $\widehat{\RK}_6^{(2)} \xor \widehat{\RK}_8^{(2)} = \widehat{\RK}_8^{(1)}$, rows~$1$ and~$3$ of $V_5^{(2)}$ and $V_7^{(1)}$ form a $2\times 2$ system in $(Y_5[13], Y_7[3])$ with determinant $\hex{05} \in \F_{2^8}^\times$, immediately unlocking $V_5^{(2)}$, $V_7^{(1)}$, $\RK_8[4,5,7,13]$, $\RK_6[4,8,9,11,13]$, and $\RK_7[14]$ (Step~4 of Table~\ref{tab:mr-blue-10r256kr}).

  \item \textbf{Two-of-four $\MC$ eliminations.}
  Because $\widehat{Y}_4[0,5,8,13] = 0$ and $\widehat{Y}_6[0,4,5,9] = 0$, every pair of columns linked by $\RK_7^{(c+1)} \xor \RK_7^{(c)} = \RK_5^{(c+1)}$ or $\RK_7^{(0)} = \RK_5^{(0)} \xor \SW(\RK_6^{(3)})$ cancels two unknown Round-$4$ or Round-$6$ bytes at once.
  For any column $w = \MC(x_0, x_1, x_2, x_3)^\top$, the linear combinations $(\hex{91},\hex{38},0,\hex{d9})w = \hex{71}x_0 \xor x_1$, $(\hex{8d},0,\hex{34},\hex{e5})w = x_0 \xor \hex{5d}x_1$, $(\hex{8e},\hex{8d},1,0)w = \hex{8b}x_0 \xor \hex{89}x_1$, and $(\hex{8e},\hex{8c},0,1)w = \hex{88}x_0 \xor \hex{8b}x_1$ eliminate $(x_2, x_3)$ directly, solving Steps~5--8.

  \item \textbf{Simultaneous elimination into Round~$9$.}
  Using $\RK_9^{(2)} = \RK_5^{(2)} \xor \RK_5^{(0)} \xor \SW(\RK_6^{(3)}) \xor \SW(\RK_8^{(3)})$ and $\widehat{Y}_4[0,5,8,13] = 0$, both $\widehat{Y}_4[10] \xor \widehat{Y}_4[2]$ and $Y_8[2]$ vanish in rows $1 \xor \hex{03}\cdot 0$ and $3 \xor 0$ of $\widehat{X}_9^{(2)} = \widehat{V}_8^{(2)} \xor \widehat{\RK}_9^{(2)}$.
  Hence $X_9[9]$ and $X_9[11]$ become affine functions of $X_9[8]$ alone:
  \begin{equation}
    X_9[9] = c_{9,9} \xor \hex{03}\,X_9[8], \qquad
    X_9[11] = c_{9,11} \xor X_9[8],
    \label{eq:mr-r9-cancel-10r256kr}
  \end{equation}
  where $c_{9,9}$ and $c_{9,11}$ are precomputed once per outer assignment $b_0..b_{24}$ in Step~8.
  The innermost guess $b_{25} = \gr{Y_9[8]}$ then starts a $62$-S-box deduction (Step~9) yielding $\widehat{\tau}_D$, $\widehat{\tau}_M$, $\widehat{V}_0[2,3]$, and $\widehat{V}_0[1]$.
\end{enumerate}

\begin{figure}[p]
\centering
\resizebox{!}{0.76\textheight}{%
\includegraphics{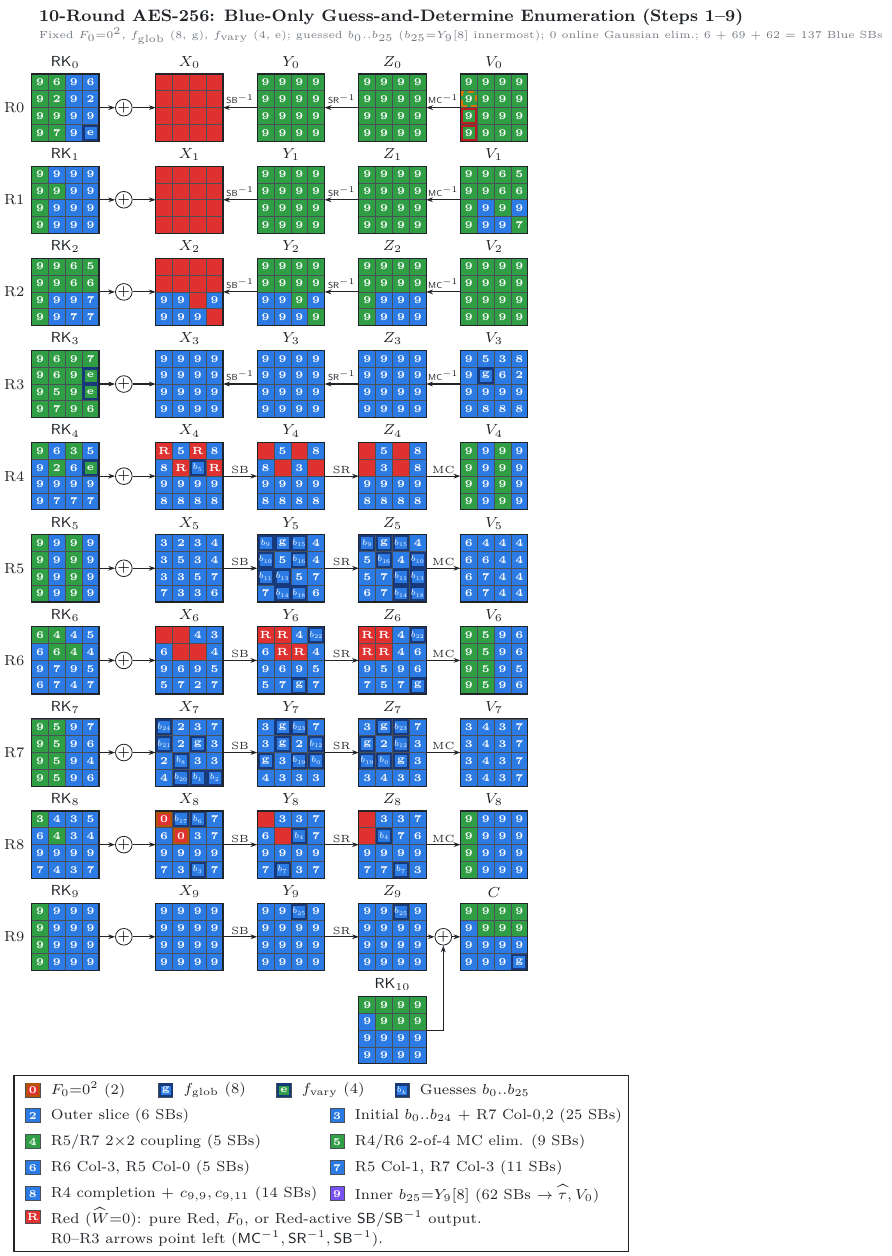}%
}
\caption{Blue-only guess-and-determine enumeration (Steps~1--9) for $10$-round \AESc{} key recovery (Table~\ref{tab:mr-blue-10r256kr}).}
\label{fig:mr-solver-10r256kr}
\end{figure}

The total Blue S-box count is $6 + 69 + 62 = 137$, matching the exact complement of the $59$ non-Blue (Red-active, canceled, or unused) S-boxes among the $196$ total S-boxes of $10$-round \AESc{}.
Fig.~\ref{fig:mr-solver-10r256kr} and Table~\ref{tab:mr-blue-10r256kr} detail Steps~1--9, and Table~\ref{tab:mr-red-10r256kr} specifies the decoupled Red evaluation and five-S-box secondary check.

\begin{table}[p]
\centering
\caption{Blue-only guess-and-determine equations for Steps~1--9 of $10$-round \AESc{} MITM (Fig.~\ref{fig:mr-solver-10r256kr}).}
\label{tab:mr-blue-10r256kr}
\fontsize{6.6}{7.4}\selectfont
\setlength{\tabcolsep}{2.2pt}
\renewcommand{\arraystretch}{0.92}

\end{table}

\begin{table}[!htbp]
\centering
\caption{Red evaluation ($R_1$ and $R_2$) and secondary check on $V_0[1]$ for $10$-round \AESc{} MITM.}
\label{tab:mr-red-10r256kr}
\footnotesize
\setlength{\tabcolsep}{3.4pt}
\renewcommand{\arraystretch}{1.12}
%
\end{table}

\subsection{Attack Procedure and Complexity}
\label{sec:mr-10r256kr-cost}

Algorithm~\ref{alg:mr-10r256kr} specifies the chosen-ciphertext key-recovery attack on $10$-round \AESc{}, and Table~\ref{tab:mr-cost-10r256kr} summarizes its complexity in $196$-S-box units (Sect.~\ref{sec:notation}).
In the data-collection phase, the adversary fixes $C[15] = c_{15}$, queries all $D = 2^{120}$ ciphertexts sharing that byte to populate $\mathcal{T}_{\mathrm{data}}[C] = P$ ($2^{120}$ blocks, $2^{121.0}$ encryptions for queries and writes), and reserves two confirmation pairs $(P_{\mathrm{chk}}^{(1,2)}, C_{\mathrm{chk}}^{(1,2)})$.

Peak memory is dominated by the table $\mathcal{H}_R$ indexed by the $26$-byte key $(\widehat{\tau}_D, \widehat{\tau}_M, \widehat{V}_0[2], \widehat{V}_0[3])$, which holds $2^{208}$ entries per slice and is cleared before each outer slice $f_{\mathrm{vary}}$.
Each entry stores the three bytes $(u_0, u_1, V_0[1])$ so that the secondary filter~\eqref{eq:mr-ea3-10r256kr} requires zero random lookup into $\mathcal{T}_{\mathrm{data}}$.
Thus $\mathcal{H}_R$ occupies $2^{208} \cdot 3 / 16 = 2^{205.6}$ $128$-bit state blocks, dominating the $2^{120}$-block table $\mathcal{T}_{\mathrm{data}}$ and the small $2^{16}$-entry slice-local table of Table~\ref{tab:mr-red-10r256kr} Part~A.

Across the $2^{32}$ outer slices, $R_1$ performs $2^{136}$ lookups into $\mathcal{T}_{\mathrm{data}}$ per slice ($2^{168.0}$ total, negligible), and factoring Round-$0$ and Round-$2$ evaluations in $R_2$ outside the inner loop places them at $2^{152}$ and $2^{192}$ iterations per slice ($2^{218.7}$ encryptions combined, negligible).
The innermost loop on $\widehat{Z}_1[7]$ runs $2^{208}$ times per slice ($2^{240}$ total), evaluating $1 + 1/256 \approx 1.004$ inverse S-boxes ($0.0051 \cdot 2^{240}$ encryptions) and performing one random write to $\mathcal{H}_R$ ($1.0000 \cdot 2^{240}$).
In the Blue phase, outer Steps~3--8 run $2^{200}$ times per slice and amortize to $69 / (196 \cdot 256) = 0.0014 \cdot 2^{240}$.
Innermost Step~9 on $b_{25} = Y_9[8]$ runs $2^{208}$ times per slice ($2^{240}$ total), evaluating $62$ S-boxes ($0.3163 \cdot 2^{240}$) and one random probe to $\mathcal{H}_R$ ($1.0000 \cdot 2^{240}$).
Each probe yields an expected $1.0$ two-byte match ($2^{240}$ total hits).
The secondary check~\eqref{eq:mr-ea3-10r256kr} evaluates five S-boxes plus one read from the small $2^{16}$-entry slice-local Part~A table ($6/196 = 0.0306 \cdot 2^{240}$ encryptions) and leaves $2^{232}$ candidates, each verified directly against $(P_{\mathrm{chk}}^{(1)}, C_{\mathrm{chk}}^{(1)})$ in $2^{-8} = 0.0039 \cdot 2^{240}$ encryptions.
The expected $2^{232} / 2^{128} = 2^{104}$ surviving false keys are rejected against $(P_{\mathrm{chk}}^{(2)}, C_{\mathrm{chk}}^{(2)})$ in negligible time $2^{104.0}$.
Summing all terms gives total chosen-ciphertext time
\begin{align*}
  T_{\mathrm{CC}} &= (0.0051 + 0.0014 + 0.3163 + 0.0306 + 0.0039 + 2.0000) \cdot 2^{240} \\
                  &= 2.3573 \cdot 2^{240} \;\approx\; 2^{241.2},
\end{align*}
with $D = 2^{120}$ chosen ciphertexts (plus two confirmation pairs) and $M = 2^{205.6}$ state blocks ($2^{208}$ three-byte entries).

\paragraph{Known-Plaintext Trade-Off.}
The same characteristic yields a known-plaintext attack with $D = 2^{127}$ distinct pairs (half the codebook) and no oracle queries.
Selecting two values of $C[15]$ covering an expected $2^{120}$ pairs ($\approx 2^{119}$ pairs each) and sweeping $2 \cdot 2^{32} = 2^{33}$ outer slices restores the same $63.2\%$ success probability.
Each slice scans the $2^{119}$ retained pairs for its fixed $C[15]$ value directly without random lookups into $\mathcal{T}_{\mathrm{data}}$ and inserts $2^{207}$ three-byte entries into $\mathcal{H}_R$ ($M = 2^{204.6}$ state blocks, $2^{240}$ total writes).
The Blue phase still probes $2^{208}$ candidates per slice ($2^{241}$ total), yielding an expected $0.5$ hit per probe and the same $2^{240}$ hits, $2^{232}$ full encryptions, and $2^{104}$ false keys.
As summarized in the rightmost column of Table~\ref{tab:mr-cost-10r256kr}, the exact unrounded contributions sum to $3.675044 \cdot 2^{240}$ (the four-decimal addends round up by $0.0001$ to $3.6751$):
\begin{align*}
  T_{\mathrm{KP}} &= (0.0051 + 0.0028 + 0.6327 + 0.0306 + 0.0039 + 3.0000) \cdot 2^{240} \\
                  &= 3.675044 \cdot 2^{240} \text{ (unrounded)} \;\approx\; 2^{241.9},
\end{align*}
with $D = 2^{127}$ known plaintexts and $M = 2^{204.6}$ state blocks ($2^{207}$ three-byte entries in $\mathcal{H}_R$ plus $2^{120}$ retained pairs).

\begin{figure}[t]
\hrule
\vspace{3pt}
\algtitle{alg:mr-10r256kr}{Single-Key Key-Recovery Attack on 10-Round \AESc{}}
\vspace{2pt}
\hrule
\vspace{3pt}
\begin{footnotesize}
\noindent\textbf{Input:} Decryption oracle $\mathcal{O}_{K^*}^{-1}$ under $K^* \in \{0,1\}^{256}$, two confirmation pairs $(P_{\mathrm{chk}}^{(1,2)}, C_{\mathrm{chk}}^{(1,2)})$.\par
\noindent\textbf{Output:} Secret key $K^*$.\par
\noindent\textbf{Data Phase ($D = 2^{120}$ CC):} Fix $F_0 = 0^2$ and $f_{\mathrm{glob}} = 0^8$ (so $C[15] = 0$), and query all $2^{120}$ ciphertexts with $C[15] = 0$ into $\mathcal{T}_{\mathrm{data}}[C] = P$.\par
\noindent\textbf{Online Key Recovery ($N_{\mathrm{outer}} = 2^{32}$ slices, $63.2\%$ success):}
\begin{enumerate}
  \item \textbf{for each} outer slice $f_{\mathrm{vary}} \in \F_{2^8}^4$ \textbf{do}
  \item \quad Execute Step~2 of Table~\ref{tab:mr-blue-10r256kr} ($6$ S-boxes), clear $\mathcal{H}_R$, and precompute the $2^{16}$-entry slice-local table of Table~\ref{tab:mr-red-10r256kr} Part~A.
  \item \quad \textbf{for each} $(u_0, u_1) \in \F_{2^8}^2$ and $\widehat{\tau}_D \in \F_{2^8}^{15}$ \textbf{do}
  \item \qquad Compute $C$ via Part~B and query $P = \mathcal{T}_{\mathrm{data}}[C]$.
  \item \qquad \textbf{for each} $(\widehat{\RK}_0[0], \RK_0[10]) \in \F_{2^8}^2$ \textbf{do} compute $V_0^{(0)}$ via Part~C (Round~$0$, $4$ S-boxes).
  \item \qquad\quad \textbf{for each} $\widehat{Z}_2[4,1,8,5,2] \in \F_{2^8}^5$ \textbf{do} compute $(\widetilde{Z}_1[7], \widetilde{Z}_1[10])$ via Part~C (Round~$2$, $5$ S-boxes).
  \item \qquad\qquad \textbf{for each} $\widehat{Z}_1[10] \in \F_{2^8}$ and $\widehat{Z}_1[7] \in \F_{2^8}$ \textbf{do} compute $(\widetilde{V}_0[2], \widetilde{V}_0[3])$ and insert $(u_0, u_1, V_0[1])$ into $\mathcal{H}_R[\widehat{\tau}_D, \widehat{\tau}_M, V_0[2] \xor \widetilde{V}_0[2], V_0[3] \xor \widetilde{V}_0[3]]$.
  \item \quad \textbf{for each} outer assignment $b_0..b_{24} \in \F_{2^8}^{25}$ \textbf{do}
  \item \qquad Execute Steps~3--8 of Table~\ref{tab:mr-blue-10r256kr} ($69$ S-boxes) to obtain $(c_{9,9}, c_{9,11})$.
  \item \qquad \textbf{for each} $b_{25} = Y_9[8] \in \F_{2^8}$ \textbf{do}
  \item \qquad\quad Execute Step~9 ($62$ S-boxes) to obtain $\widehat{\tau}_D, \widehat{\tau}_M, \widehat{V}_0[1..3]$, and the filter inputs.
  \item \qquad\quad \textbf{for each} $(u_0, u_1, V_0[1]) \in \mathcal{H}_R[\widehat{\tau}_D, \widehat{\tau}_M, \widehat{V}_0[2], \widehat{V}_0[3]]$ (expected $1$ entry) \textbf{do}
  \item \qquad\qquad Check $V_0[1]$ via Part~D ($5$ S-boxes and $1$ Part~A read). \textbf{if} $V_0[1] \xor \widetilde{V}_0[1] = \widehat{V}_0[1]$ \textbf{then}
  \item \qquad\qquad\quad Reconstruct $K = (\RK_0, \RK_1)$ from $(X_4, Y_5, Y_6)$ and $(u_0, u_1)$, and \textbf{return} $K$ if $E_K(P_{\mathrm{chk}}^{(1,2)}) = C_{\mathrm{chk}}^{(1,2)}$.
\end{enumerate}
\end{footnotesize}
\vspace{1pt}
\hrule
\end{figure}

\begin{table}[t]
\centering
\caption{S-box and memory-access accounting for $10$-round \AESc{} key recovery ($196$ S-boxes per encryption, $63.2\%$ success).}
\label{tab:mr-cost-10r256kr}
\scriptsize
\setlength{\tabcolsep}{1.8pt}
\renewcommand{\arraystretch}{1.13}

\end{table}

\clearpage
\section{Key-Recovery Attacks on 9-Round \AESc{}}
\label{sec:mr-9r256kr}

This section presents two single-key key-recovery attacks on $9$-round \AESc{} without precomputed root tables.
The three-dimensional construction (Sect.~\ref{sec:mr-9r256d3}) uses three independent Red neutral bytes ($d_R = 3$) and runs on known plaintexts without oracle queries.
The two-dimensional construction (Sect.~\ref{sec:mr-9r256d2}) lowers memory and data requirements sharply using two Red neutral bytes ($d_R = 2$) in both chosen-plaintext and known-plaintext modes.

\subsection{Three-Byte-Red Key-Recovery Attack}
\label{sec:mr-9r256d3}

\begin{figure}[p]
\centering
\resizebox{\textwidth}{!}{%
\includegraphics{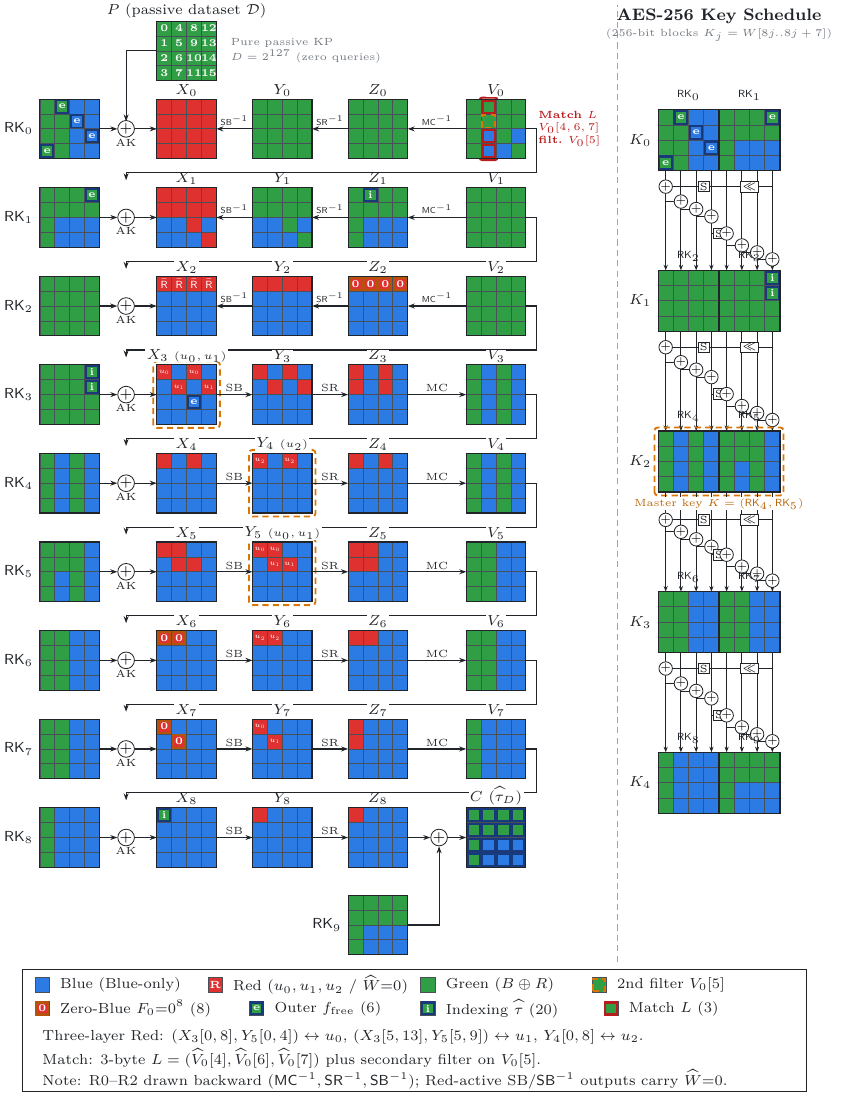}%
}
\caption{MITM characteristic ($d_R = 3$) for $9$-round \AESc{} from $(X_3, Y_4, Y_5)$ with Round-$0$ Column-$1$ matching.}
\label{fig:mr-trail-9r256d3}
\end{figure}

\paragraph{MITM Characteristic.}
Fig.~\ref{fig:mr-trail-9r256d3} depicts the $9$-round characteristic anchored at the three-round bijective initial structure $(X_3, Y_4, Y_5) \in \F_{2^8}^{48}$.
From $(X_3, Y_4, Y_5)$, one evaluates $V_3 = \MC(\SR(\SB(X_3)))$, $X_4 = \ISB(Y_4)$, $V_4 = \MC(\SR(Y_4))$, and $X_5 = \ISB(Y_5)$, recovering the $256$-bit secret key $K = (\RK_4, \RK_5)$ via
\begin{equation}
  \RK_4 \;=\; V_3 \xor X_4, \qquad \RK_5 \;=\; V_4 \xor X_5.
  \label{eq:mr-dis3-9r256d3}
\end{equation}
Expanding $(\RK_4, \RK_5)$ forward and backward yields all round keys $\RK_0..\RK_9$ ($W[0..39]$).
Forward encryption from $Y_5$ through Rounds~$5$--$8$ produces $C$, and backward decryption from $X_3$ through Rounds~$2$--$0$ produces $P$.

We constrain $10$ starting bytes to three independent Red bytes $\mathbf{u} = (u_0, u_1, u_2) \in \F_{2^8}^3$ ($d_R = 3$):
\begin{align}
  X_3[0] = X_3[8] = S^{-1}(u_0), &\qquad Y_5[0] = Y_5[4] = u_0, \nonumber\\
  X_3[5] = X_3[13] = S^{-1}(u_1), &\qquad Y_5[5] = Y_5[9] = u_1, \label{eq:mr-curve-9r256d3}\\
  Y_4[0] = Y_4[8] = u_2, &\qquad \nonumber
\end{align}
which imposes $7$ pure-state equalities and leaves $38$ Blue starting coordinates.
For brevity, write $e_0(u_0) = (S^{-1}(u_0), 0, 0, 0)^\top$, $e_1(u_1) = (0, S^{-1}(u_1), 0, 0)^\top$, $e_2(u_2) = (S^{-1}(u_2), 0, 0, 0)^\top$, $v_0(u_0) = \MC(u_0, 0, 0, 0)^\top$, $v_1(u_1) = \MC(0, u_1, 0, 0)^\top$, and $v_2(u_2) = \MC(u_2, 0, 0, 0)^\top$.
Note that $v_k(u_k)$ equals $(\hex{02}\,u_k, u_k, u_k, \hex{03}\,u_k)^\top$ for $k \in \{0, 2\}$ and $(\hex{03}\,u_1, \hex{02}\,u_1, u_1, u_1)^\top$ for $k = 1$.

Together with $8$ pure-state zero-Blue conditions,
\begin{equation}
  F_0 \;=\; \bigl\{\lk{\widehat{Z}_2[0,4,8,12]},\, \lk{\widehat{X}_6[0,4]},\, \lk{\widehat{X}_7[0]},\, \lk{\widehat{X}_7[5]}\bigr\} \;=\; 0^8,
  \label{eq:mr-f0-9r256d3}
\end{equation}
the relation~\eqref{eq:mr-curve-9r256d3} cancels Red activity symmetrically across the forward and backward directions under the additive split~\eqref{eq:hat-split}:
\begin{enumerate}
  \item \textbf{Forward propagation to $C$ (one Red S-box).}
  By~\eqref{eq:mr-dis3-9r256d3}--\eqref{eq:mr-curve-9r256d3}, the key words $\RK_4^{(0,2)} = v_0(u_0) \xor v_1(u_1) \xor e_2(u_2)$ and $\RK_4^{(1,3)} = 0$ pair with $\RK_5^{(0)} = e_0(u_0) \xor v_2(u_2)$, $\RK_5^{(1)} = e_0(u_0) \xor e_1(u_1)$, $\RK_5^{(2)} = e_1(u_1) \xor v_2(u_2)$, and $\RK_5^{(3)} = 0$ in the Red part.
  Because $\widetilde{\RK}_5^{(3)} = 0$ bypasses $\SW$, forward expansion yields $\widetilde{\RK}_6^{(0,1)} = \widetilde{\RK}_4^{(0,2)}$ and $\widetilde{\RK}_6^{(2,3)} = 0$.
  In Round~$5$, $u_0$ and $u_1$ match $\widetilde{V}_5^{(0,1)} = v_0(u_0) \xor v_1(u_1)$ and cancel completely, leaving $\widetilde{X}_6[0] = \widetilde{X}_6[4] = S^{-1}(u_2)$.
  The conditions $\lk{\widehat{X}_6[0,4]} = 0$ then fix $Y_6[0] = Y_6[4] = u_2$, so $u_2$ cancels against $\widetilde{\RK}_7^{(0,1)} = v_2(u_2)$, leaving $\widetilde{X}_7[0] = S^{-1}(u_0)$ and $\widetilde{X}_7[5] = S^{-1}(u_1)$.
  The conditions $\lk{\widehat{X}_7[0]} = \lk{\widehat{X}_7[5]} = 0$ cancel both $u_0$ and $u_1$ against $\widetilde{\RK}_8^{(0)} = v_0(u_0) \xor v_1(u_1) \xor e_2(u_2)$, leaving only $\widetilde{X}_8[0] = S^{-1}(u_2)$ active before Round~$8$ $\SB$.
  With $\widetilde{\RK}_9^{(0)} = e_0(u_0) \xor v_2(u_2)$ and $\widetilde{\RK}_9^{(1..3)} = e_0(u_0) \xor e_1(u_1)$, the Red difference $\Delta C = C \xor \widehat{C}$ obeys
  \begin{align}
    \Delta C[0..3] &= \bigl(S(\widehat{X}_8[0] \xor S^{-1}(u_2)) \xor S^{-1}(u_0) \xor \hex{02}\,u_2,\; u_2,\; u_2,\; \hex{03}\,u_2\bigr), \nonumber\\
    \Delta C[4c..4c+3] &= \bigl(S^{-1}(u_0),\; S^{-1}(u_1),\; 0,\; 0\bigr) \quad \text{for } c \in \{1, 2, 3\}.
    \label{eq:mr-red-ct-9r256d3}
  \end{align}

  \item \textbf{Backward propagation to Round~$0$ Column~$1$.}
  Stepping backward from $(\RK_4, \RK_5)$ gives $\widetilde{\RK}_3^{(0,2)} = e_0(u_0) \xor v_2(u_2)$ and $\widetilde{\RK}_3^{(1,3)} = e_1(u_1) \xor v_2(u_2)$.
  Hence $u_0$ and $u_1$ cancel directly against $\widetilde{X}_3[0,8]$ and $\widetilde{X}_3[5,13]$, leaving $\widetilde{Z}_2[0,4,8,12] = u_2$.
  The four conditions $\lk{\widehat{Z}_2[0,4,8,12]} = 0$ set $X_2[0,4,8,12] = S^{-1}(u_2)$, which cancels the $e_2(u_2)$ component in $\widetilde{\RK}_2^{(0..3)} = v_0(u_0) \xor v_1(u_1) \xor e_2(u_2) \xor \widetilde{w}$, where $\widetilde{w} := \SW(\RW(\RK_3^{(3)}))$ enters only column~$0$ ($\widetilde{\RK}_2^{(0)}$) and therefore also $\widetilde{\RK}_0^{(1)} = \widetilde{w}$.
  Applying $\IMC$ to Round~$1$ gives $\widetilde{Z}_1[4] = u_0$ and $\widetilde{Z}_1[1] = u_1 \xor \IMC_1(\widetilde{w})$, while $\widetilde{\RK}_1^{(1)} = e_0(u_0) \xor e_1(u_1)$ cancels rows~$2$ and~$3$ of $\widetilde{V}_0^{(1)}$ identically ($\widetilde{V}_0[6] = \widetilde{V}_0[7] = 0$).
  Moreover, $\widetilde{\RK}_0[9] = \widetilde{\RK}_0[14] = 0$, leaving only $\widetilde{\RK}_0[4] = \widetilde{w}_0$ and $\widetilde{\RK}_0[3] = \hex{03}\,u_0 \xor u_1 \xor \widetilde{w}_3 \xor S(\widehat{\RK}_1[12] \xor S^{-1}(u_0))$ active in the Round-$0$ Column-$1$ inputs $P[4,9,14,3] \xor \RK_0[4,9,14,3]$.

  \item \textbf{Three-byte match and one-byte secondary filter.}
  Evaluating $V_0^{(1)} = \MC(\SB(P[4,9,14,3] \xor \RK_0[4,9,14,3]))$ produces a simultaneous $3$-byte match ($d_M = 3$) on $L = (\widehat{V}_0[4], \widehat{V}_0[6], \widehat{V}_0[7])$:
  \begin{equation}
    \bigl(\widehat{V}_0[4],\, \widehat{V}_0[6],\, \widehat{V}_0[7]\bigr)
    \;=\; \bigl(V_0[4] \xor S^{-1}(\widehat{Z}_1[4] \xor u_0) \xor S^{-1}(u_0),\; V_0[6],\; V_0[7]\bigr).
    \label{eq:mr-red-l-9r256d3}
  \end{equation}
  On every $3$-byte match, testing the remaining byte $\widehat{V}_0[5]$,
  \begin{equation}
    \widehat{V}_0[5] \;=\; V_0[5] \xor S^{-1}\bigl(\widehat{Z}_1[1] \xor u_1 \xor \IMC_1(\widetilde{w})\bigr) \xor S^{-1}(u_1),
    \label{eq:mr-red-v05-9r256d3}
  \end{equation}
  evaluates $e_1 = S^{-1}(u_1)$, the $4$ bytes of $\widetilde{w} = \SW(\RW(\RK_3^{(3)}))$, and the inverse S-box on $\widehat{Z}_1[1]$ ($6$ S-boxes total) to discard $255/256$ of false matches before full encryption.
\end{enumerate}

\paragraph{Full-Key Coverage.}
The $15$ constraints---$7$ state equalities in~\eqref{eq:mr-curve-9r256d3} and $8$ zero-Blue conditions in~\eqref{eq:mr-f0-9r256d3}---are pure state conditions imposing zero key-schedule restriction.
Adding one pure-Blue internal state byte $f_{\mathrm{glob}} = \{\widehat{X}_3[10]\}$ fixes $16$ independent byte conditions ($128$ bits) on $(P, C)$, so for any secret key $K^* \in \{0,1\}^{256}$ each choice of $f_{\mathrm{glob}}$ selects an expected $1.0$ pair from the full codebook.
Within each outer slice fixing $(F_0, f_{\mathrm{glob}}, f_{\mathrm{vary}})$ with $|f_{\mathrm{vary}}| = 5$, the remaining $24$ Blue guesses $\mathbf{b}$ and $3$ Red bytes $\mathbf{u}$ span $2^{192} \cdot 2^{24} = 2^{216}$ keys, and sweeping all $2^{40}$ values of $f_{\mathrm{vary}}$ covers all $2^{256}$ keys uniformly.
With $D = 2^{127}$ known plaintexts (half the codebook), each value of $f_{\mathrm{glob}}$ hits a pair in $\mathcal{D}$ with probability $1/2$.
Sweeping two passes $c_{\mathrm{pass}} = f_{\mathrm{glob}} \in \{0, 1\}$ tests $2^{256}$ valid $(P, K)$ tuples and achieves success probability $1 - e^{-1} \approx 63.2\%$ under standard MITM independence assumptions.

\paragraph{Guess-and-Determine Enumeration.}
We partition the $38$ Blue starting coordinates into the $8$ zero-Blue conditions $F_0$ of~\eqref{eq:mr-f0-9r256d3}, the $6$ outer fixed bytes $f_{\mathrm{free}} = (f_{\mathrm{glob}}, f_{\mathrm{vary}})$, and $g = 24$ guessed Blue bytes $\mathbf{b} = (b_0, \dots, b_{23})$ with $b_{23} = \gr{Y_4[10]}$ innermost.
The $m = 20$ indexing bytes split into $\widehat{\tau}_D \in \F_{2^8}^{17}$ and $\widehat{\tau}_M \in \F_{2^8}^{3}$:
\begin{align}
  f_{\mathrm{glob}} &= \bigl\{\gy{\widehat{X}_3[10]}\bigr\}, \qquad
  f_{\mathrm{vary}} = \bigl\{\gy{\widehat{\RK}_0[3,4,9,14]},\, \gy{\widehat{\RK}_1[12]}\bigr\}, \nonumber\\
  \mathbf{b} &= \bigl(\gr{X_3[1,4,9,12,14]},\, \gr{Y_4[1,3..6,9,12..14]},\, \gr{Y_5[1..3,6..8,12,13,15]},\, \gr{Y_4[10]}\bigr), \label{eq:mr-seeds-9r256d3}\\
  \widehat{\tau}_D &= \bigl(\rd{\widehat{X}_8[0]},\, \rd{\widehat{C}[0..15]}\bigr), \qquad
  \widehat{\tau}_M = \bigl(\rd{\widehat{\RK}_3[12,13]},\, \rd{\widehat{Z}_1[4]}\bigr). \nonumber
\end{align}
This yields $d_B = g - m = 4$, enabling online enumeration with $2^{192}$ Blue probes per slice.

\begin{figure}[p]
\centering
\resizebox{\textwidth}{!}{%
\includegraphics{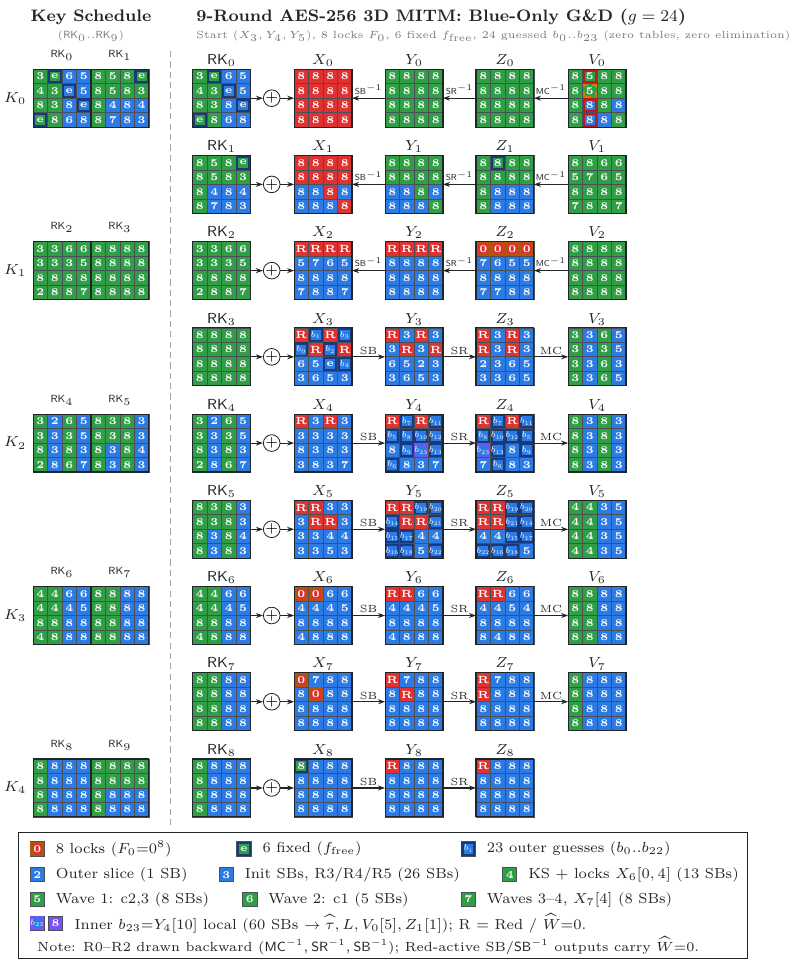}%
}
\caption{Blue-only guess-and-determine enumeration (Steps~1--8) for three-dimensional $9$-round \AESc{} key recovery (Table~\ref{tab:mr-blue-9r256d3}).}
\label{fig:mr-solver-9r256d3}
\end{figure}

All Blue-only steps appear in Fig.~\ref{fig:mr-solver-9r256d3} and Table~\ref{tab:mr-blue-9r256d3}.
Two structural identities drive the outer deduction (Steps~3--7, $60$ S-boxes total) before $b_{23} = \gr{Y_4[10]}$ is chosen:
\begin{enumerate}
  \item \textbf{Blue-only key-schedule shortcuts.}
  Because all four bytes of $\RK_3^{(3)} = W[15]$ are Red-active, $\widehat{\SW(\RW(W[15]))} = 0$, giving $W[8] = W[16] \xor (\hex{02}, 0, 0, 0)^\top$ and $W[1] = W[17] \xor (\hex{02}, 0, 0, 0)^\top$ directly, along with $W[2] = W[18] \xor W[16]$, $W[3] = W[19] \xor W[17]$, $W[5] = W[21] \xor \SW(W[19])$, and $W[7] = W[23] \xor W[21]$.
  In addition, $\widehat{\SW(W[11])} = 0$ leaves $W[12] = W[20] \xor \SW(W[19])$, $W[13] = W[21] \xor W[20]$, $W[14] = W[22] \xor W[21]$, and $W[15] = W[23] \xor W[22]$.

  \item \textbf{Cancellation of unknown Round-$4$ and Round-$6$ bytes.}
  Define the row vector $\alpha := \IMC_1 \xor \hex{26}\,\IMC_0 = (\hex{f6}, \hex{4f}, \hex{9e}, 0)$, which satisfies $\alpha \cdot \MC(z_0, z_1, z_2, z_3) = z_1 \xor \hex{26}\,z_0$ and cancels $(z_2, z_3)$.
  Applying $\alpha$ to $V_4^{(2)}$ and $V_4^{(0)}$ eliminates the unknown bytes $(Y_4[2], Y_4[7], X_5[11])$ and $(Y_4[10], Y_4[15], X_5[3])$, respectively, exposing $\widehat{Z}_2[9,13,5,1]$ via $\widehat{Z}_2[4c] = 0$.
  Applying $\IMC_0$ eliminates $W[22]$ and $V_4^{(0)}$ (since $\widehat{Y}_4[0] = \widehat{Y}_4[8] = 0$), solving $X_3[11]$, $X_5[11]$, $X_3[7]$, and $W[5][3]$ in one linear equation each.
  Finally, $\IMC_3$ eliminates $Y_4[10]$ to recover $\widehat{Z}_2[3,7]$, and combining $V_6[4]$ with $\hex{f6}\,V_6[5]$ ($\hex{f6} = \hex{03}^{-1}$) cancels both $Y_6[14]$ and $Y_4[10]$ to recover $\widehat{X}_7[4]$.
\end{enumerate}
With all $23$ outer guesses resolved, the innermost loop over $b_{23} = \gr{Y_4[10]}$ (Step~8) finishes every remaining byte of Rounds~$0$--$8$ and $\RK_0..\RK_9$ by pure forward and backward propagation in exactly $60$ S-boxes, yielding $\widehat{\tau}$, $L$, $\widehat{V}_0[5]$, $\widehat{Z}_1[1]$, and $\widehat{\RK}_3[14,15]$.

In the Red phase (Table~\ref{tab:mr-red-9r256d3}), notice that the ciphertext shift $\Delta C$ in~\eqref{eq:mr-red-ct-9r256d3} depends only on $(\widehat{X}_8[0], \mathbf{u}) \in \F_{2^8}^4$ and is independent of $C$.
Rather than probing a random-access lookup table for $\mathcal{D}$, each outer slice loops over $(\widehat{X}_8[0], \mathbf{u})$ ($2^{32}$ tuples) and computes $\Delta C$ in $1$ S-box.
It then scans $\mathcal{D}$ ($2^{127}$ pairs $(P_q, C_q)$) in a sequential online pass to form $\widehat{C} = C_q \xor \Delta C$ ($2^{159}$ tuples per slice).
For each such tuple, sweeping $(\widehat{\RK}_3[12], \widehat{\RK}_3[13]) \in \F_{2^8}^2$ evaluates $V_0^{(1)}$ ($6$ S-boxes, reusing $S(\widehat{\RK}_1[12] \xor S^{-1}(u_0))$), and sweeping $\widehat{Z}_1[4] \in \F_{2^8}$ evaluates $1$ inverse S-box to obtain $L$ via~\eqref{eq:mr-red-l-9r256d3} and insert the four-byte tuple $(u_0, u_1, u_2, V_0[5])$ into $\mathcal{H}_R[\widehat{\tau}_D, \widehat{\tau}_M, L]$.
Each slice populates exactly $2^{159} \cdot 2^{24} = 2^{183}$ entries in $\mathcal{H}_R$ across $2^{184}$ index values, giving an expected occupancy of $0.5$ entries per Blue probe.

\begin{table}[p]
\centering
\caption{Blue-only guess-and-determine equations for Steps~1--8 of three-dimensional $9$-round \AESc{} key recovery (Fig.~\ref{fig:mr-solver-9r256d3}).}
\label{tab:mr-blue-9r256d3}
\scriptsize
\setlength{\tabcolsep}{2.0pt}
\renewcommand{\arraystretch}{0.95}

\end{table}

\begin{table}[!htbp]
\centering
\caption{Red-phase evaluation and six-S-box secondary filter for three-dimensional $9$-round \AESc{} key recovery.}
\label{tab:mr-red-9r256d3}
\footnotesize
\setlength{\tabcolsep}{3.4pt}
\renewcommand{\arraystretch}{1.15}
%
\end{table}

\paragraph{Attack Procedure and Complexity.}
Algorithm~\ref{alg:mr-9r256d3} specifies the known-plaintext attack on $9$-round \AESc{}, and Table~\ref{tab:mr-cost-9r256d3} reports its complexity in $176$-S-box units (Sect.~\ref{sec:notation}, $144$ state plus $32$ key-schedule S-boxes).
Peak memory is dominated by the $2^{183}$-entry Red table $\mathcal{H}_R[\widehat{\tau}_D, \widehat{\tau}_M, L] \leftarrow (u_0, u_1, u_2, V_0[5])$, cleared and reused across every outer slice.
Storing four bytes per entry requires $M = 2^{183} \cdot (4/16) = 2^{181.0}$ $128$-bit state blocks, while the dataset $\mathcal{D}$ ($2^{127}$ pairs, $2^{128}$ blocks) is negligible in comparison and no auxiliary tables are needed.

Across the $2^{41}$ outer slices ($c_{\mathrm{pass}} = f_{\mathrm{glob}} \in \{0, 1\}$ and $f_{\mathrm{vary}} \in \F_{2^8}^5$), $R_1$ costs $2^{65.6}$ S-box encryptions.
Scanning $\mathcal{D}$ in a sequential online pass requires $2^{200.0}$ reads (negligible relative to $2^{233}$) and produces $2^{159}$ tuples per slice.
$R_2$ inserts $2^{183}$ entries per slice ($2^{224}$ total) at $1$ inverse S-box plus $1$ table write per entry, costing $0.0020 \cdot 2^{233}$ encryptions.
In the Blue phase ($2^{192}$ probes per slice, $2^{233}$ total), Steps~3--7 ($60$ S-boxes) amortize over $256$ values of $b_{23} = \gr{Y_4[10]}$ to $0.0013 \cdot 2^{233}$, Step~8 ($60$ S-boxes) costs $0.3409 \cdot 2^{233}$, and probing $\mathcal{H}_R$ costs $1.0000 \cdot 2^{233}$.

Because $\mathcal{H}_R$ holds $2^{183}$ entries across $2^{184}$ index values, each probe returns an expected $0.5$ matches ($2^{232}$ hits total).
The $6$-S-box secondary filter on $V_0[5]$ (Table~\ref{tab:mr-red-9r256d3} Part~D) costs $0.5 \cdot (6/176) = 0.0170$ encryptions per probe ($0.0170 \cdot 2^{233}$) and leaves $2^{224}$ candidates.
Testing each remaining candidate against $(P_{\mathrm{chk}}^{(1)}, C_{\mathrm{chk}}^{(1)}) \in \mathcal{D}$ costs $2^{224} = 0.0020 \cdot 2^{233}$ encryptions, leaving $2^{96}$ false keys eliminated against $(P_{\mathrm{chk}}^{(2)}, C_{\mathrm{chk}}^{(2)}) \in \mathcal{D}$ in negligible time.
Summing all terms yields total time
\begin{align*}
  T &= (0.0020 + 0.0013 + 0.3409 + 0.0170 + 0.0020 + 1.0000) \cdot 2^{233} \\
    &= 1.3632 \cdot 2^{233} \;\approx\; 2^{233.4},
\end{align*}
with $D = 2^{127}$ known plaintexts, $M = 2^{181.0}$ state blocks ($2^{183}$ four-byte entries), and $63.2\%$ success probability.

\begin{figure}[t]
\hrule
\vspace{3pt}
\algtitle{alg:mr-9r256d3}{Single-Key Key-Recovery Attack on 9-Round \AESc{} ($d_R = 3$)}
\vspace{2pt}
\hrule
\vspace{3pt}
\begin{footnotesize}
\noindent\textbf{Input:} Known-plaintext dataset $\mathcal{D}$ of $D = 2^{127}$ pairs under $K^* \in \{0,1\}^{256}$, two confirmation pairs $(P_{\mathrm{chk}}^{(1,2)}, C_{\mathrm{chk}}^{(1,2)}) \in \mathcal{D}$.\par
\noindent\textbf{Output:} Secret key $K^*$.\par
\noindent\textbf{Online Key Recovery ($r = 2$ passes, $c_{\mathrm{pass}} = f_{\mathrm{glob}} \in \{0, 1\}$, $2^{41}$ outer slices, $63.2\%$ success):}
\begin{enumerate}
  \item \textbf{for each} $c_{\mathrm{pass}} = \widehat{X}_3[10] \in \{0, 1\}$ and $f_{\mathrm{vary}} \in \F_{2^8}^5$ ($2^{41}$ outer slices) \textbf{do}
  \item \quad Execute Step~2 of Table~\ref{tab:mr-blue-9r256d3} ($1$ S-box) and clear $\mathcal{H}_R$.
  \item \quad \textbf{for each} $(\widehat{X}_8[0], u_0, u_1, u_2) \in \F_{2^8}^4$ \textbf{do} compute $\Delta C$ via Table~\ref{tab:mr-red-9r256d3} Part~B ($1$ S-box).
  \item \qquad \textbf{for each} $(P_q, C_q) \in \mathcal{D}$ (sequential online pass) \textbf{do} set $\widehat{C} = C_q \xor \Delta C$.
  \item \qquad\quad \textbf{for each} $(\widehat{\RK}_3[12], \widehat{\RK}_3[13], \widehat{Z}_1[4]) \in \F_{2^8}^3$ \textbf{do} compute $L$ and $V_0[5]$ via Part~C and insert $(u_0, u_1, u_2, V_0[5])$ into $\mathcal{H}_R[\widehat{\tau}_D, \widehat{\tau}_M, L]$.
  \item \quad \textbf{for each} outer assignment $\mathbf{b} \setminus \{b_{23}\} \in \F_{2^8}^{23}$ \textbf{do}
  \item \qquad Execute Steps~3--7 of Table~\ref{tab:mr-blue-9r256d3} ($60$ S-boxes).
  \item \qquad \textbf{for each} $b_{23} = Y_4[10] \in \F_{2^8}$ \textbf{do}
  \item \qquad\quad Execute Step~8 ($60$ S-boxes) to obtain $\widehat{\tau}$, $L$, $\widehat{V}_0[5]$, $\widehat{Z}_1[1]$, and $\widehat{\RK}_3[14,15]$.
  \item \qquad\quad \textbf{for each} $(u_0, u_1, u_2, V_0[5]) \in \mathcal{H}_R[\widehat{\tau}_D, \widehat{\tau}_M, L]$ (expected $0.5$ entries) \textbf{do}
  \item \qquad\qquad Evaluate~\eqref{eq:mr-red-v05-9r256d3} via Part~D ($6$ S-boxes). \textbf{if} accepted \textbf{then}
  \item \qquad\qquad\quad Recover $K = (\RK_4, \RK_5)$ via~\eqref{eq:mr-dis3-9r256d3} and \textbf{return} $K$ if $E_K(P_{\mathrm{chk}}^{(1,2)}) = C_{\mathrm{chk}}^{(1,2)}$.
\end{enumerate}
\end{footnotesize}
\vspace{1pt}
\hrule
\end{figure}

\begin{table}[t]
\centering
\caption{S-box and memory-access accounting for three-dimensional $9$-round \AESc{} KP MITM ($176$ S-boxes per encryption, $63.2\%$ success).}
\label{tab:mr-cost-9r256d3}
\scriptsize
\setlength{\tabcolsep}{2.8pt}
\renewcommand{\arraystretch}{1.14}
\begin{tabular}{@{}lcccc@{}}
\toprule
Phase & S-Boxes & Unit Cost & Count / Slice & Total ($D = 2^{127}$) \\
\midrule
Full $9$-round \AESc{} enc. & $176$ & $1.0000$ & Ref.\ unit & --- \\
\midrule
Outer-slice precomp.\ (Step~2) & $1$ & $0.0057$ & $1$ & $2^{33.5}$ \\
$R_1$ (Part~B, seq.\ online pass) & $4\,/\,1$ & --- & $2^{24}\,/\,2^{32}$ & $2^{65.6}$ ($2^{200}$ rd.) \\
$R_2$ outer ($\widehat{\RK}_3[12,13]$) & $6$ & $0.0341$ & $2^{175}$ & $2^{211.1}$ \\
$R_2$ inner ($\widehat{Z}_1[4]$ + $\mathcal{H}_R$ wr.) & $1$ & $1.0057$ & $2^{183}$ & $0.0020 \cdot 2^{233}$ \\
Outer $\mathbf{b}\!\setminus\!\{b_{23}\}$ (Steps~3--7) & $60$ & $0.3409$ & $2^{184}$ & $0.0013 \cdot 2^{233}$ \\
Inner $b_{23}$ (Step~8) & $60$ & $0.3409$ & $2^{192}$ & $0.3409 \cdot 2^{233}$ \\
Secondary $V_0[5]$ filter (Part~D) & $6$ & $0.0341$ & $2^{191}$ (exp.) & $0.0170 \cdot 2^{233}$ \\
Full $9$-round check ($P_{\mathrm{chk}}^{(1)}$) & $176$ & $1.0000$ & $2^{183}$ (exp.) & $0.0020 \cdot 2^{233}$ \\
Confirm false keys ($P_{\mathrm{chk}}^{(2)}$) & $176$ & $1.0000$ & $2^{55}$ (exp.) & $2^{96.0}$ \\
Table probes ($\mathcal{H}_R$) & --- & $1.0000$ & $2^{192}$ & $1.0000 \cdot 2^{233}$ \\
\midrule
\textbf{Total ($63.2\%$ success)} & --- & --- & $\mathbf{1.3632 \cdot 2^{192}}$ & $\mathbf{2^{233.4}}$ \\
\bottomrule
\multicolumn{5}{@{}p{0.98\textwidth}@{}}{
\scriptsize Per Sect.~\ref{sec:notation}, random accesses to $\mathcal{H}_R$ cost $1.0000$ enc.\ ($N_S = 176$). Total across $2^{41}$ slices: $1.3632 \cdot 2^{233} \approx 2^{233.4}$. Peak memory: $M = 2^{181.0}$ state blocks ($2^{183}$ four-byte entries in $\mathcal{H}_R$).}
\end{tabular}
\end{table}

\paragraph{Data--Time--Memory Trade-Off.}
Sweeping $2^s$ values of $f_{\mathrm{glob}} = \widehat{X}_3[10]$ for $s \in \{1, \dots, 8\}$ lowers data to $D = 2^{128-s}$ and memory to $M = 2^{184-s}$ four-byte entries ($2^{182-s}$ blocks), while scaling time smoothly as $T \approx 2^{232.4+s}$ and keeping Red writes and verification fixed at $2^{224}$.
For instance, at $s = 6$ ($D = 2^{122}$ known plaintexts), the attack uses $M = 2^{176.0}$ blocks and $T \approx 2^{238.4}$.

\clearpage
\subsection{Two-Byte-Red Key-Recovery Attack}
\label{sec:mr-9r256d2}

\begin{figure}[p]
\centering
\resizebox{\textwidth}{!}{%
\includegraphics{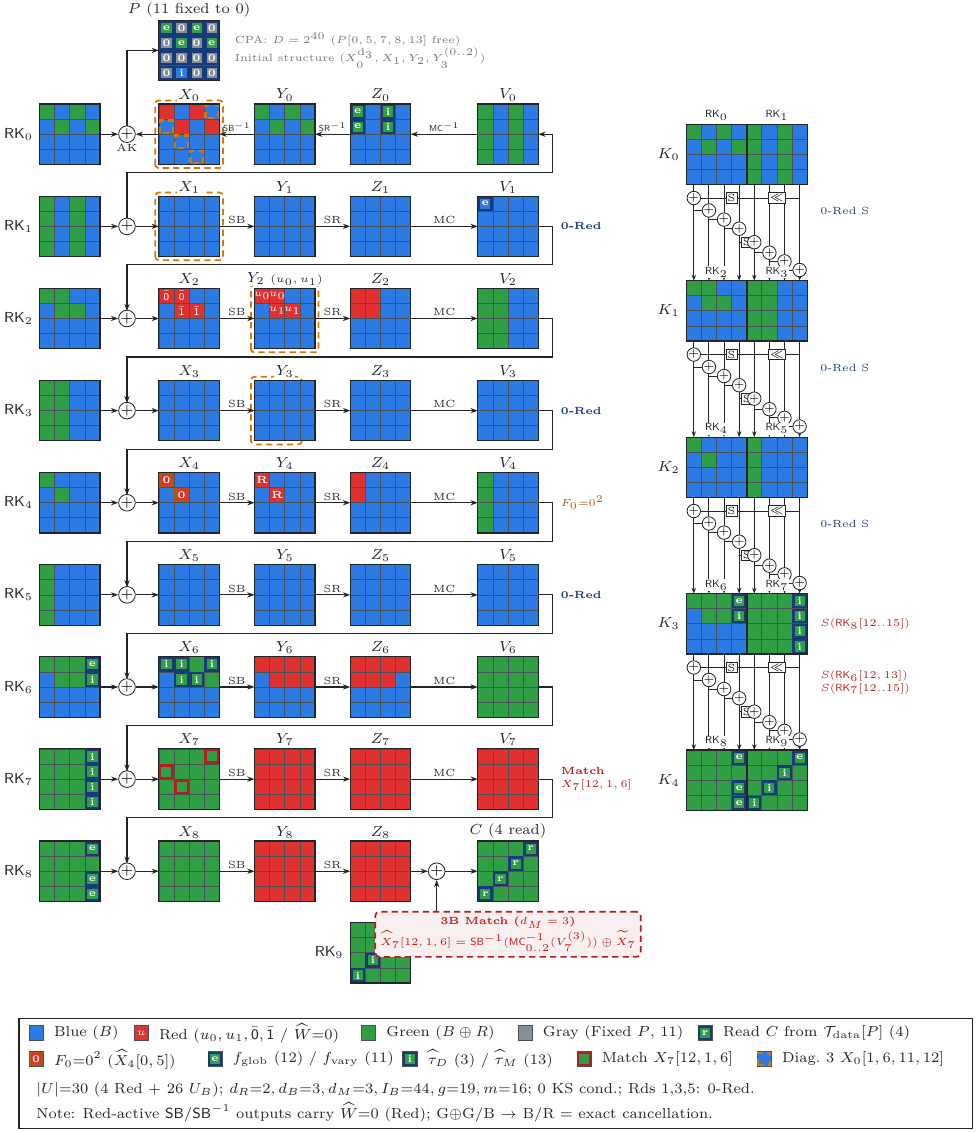}%
}
\caption{MITM characteristic ($d_R = 2$) for $9$-round \AESc{} from $(X_0^{\mathrm{d}_3}, X_1, Y_2, Y_3^{(0..2)})$ with Round-$7$ matching on $(X_7[12], X_7[1], X_7[6])$.}
\label{fig:mr-trail-9r256d2}
\end{figure}

\paragraph{MITM Characteristic.}
Fig.~\ref{fig:mr-trail-9r256d2} depicts the two-dimensional $9$-round single-key MITM characteristic.
Let $X_0^{\mathrm{d}_3} := (X_0[12], X_0[1], X_0[6], X_0[11])$ denote Round-$0$ diagonal~$3$, and let $Y_3^{(0..2)}$ denote Columns~$0$--$2$ of $Y_3$.
Every tuple $(X_0^{\mathrm{d}_3}, X_1, Y_2, Y_3^{(0..2)}) \in \F_{2^8}^{48}$ bijectively fixes the eight round-key columns $(\RK_1^{(3)}, \RK_2, \RK_3^{(0..2)})$ via
\begin{align}
  \RK_1^{(3)} &= \MC\bigl(\SB(X_0^{\mathrm{d}_3})\bigr) \xor X_1^{(3)}, \nonumber\\
  \RK_2 &= \MC(\SR(\SB(X_1))) \xor \ISB(Y_2), \label{eq:mr-is-9r256d2}\\
  \RK_3^{(0..2)} &= \MC(\SR(Y_2))^{(0..2)} \xor \ISB(Y_3^{(0..2)}). \nonumber
\end{align}
Expanding $(\RK_1^{(3)}, \RK_2, \RK_3^{(0..2)})$ bidirectionally recovers $\RK_0..\RK_9$ (hence the full $256$-bit key $K = (\RK_0, \RK_1)$).
Decrypting $X_1^{(0..2)}$ through Round~$0$ yields $P$, and encrypting $Y_3^{(0..2)}$ together with $X_3^{(3)} = V_2^{(3)} \xor \RK_3^{(3)}$ through Rounds~$3$--$8$ yields $C$.

Within $Y_2$, four starting bytes are tied to two independent Red neutral bytes $(u_0, u_1) \in \F_{2^8}^2$:
\begin{equation}
  Y_2[0] = Y_2[4] = u_0, \qquad
  Y_2[5] = Y_2[9] = u_1, \qquad
  (u_0, u_1) \in \F_{2^8}^2,
  \label{eq:mr-curve-9r256d2}
\end{equation}
leaving $I_B = 48 - 4 = 44$ free Blue starting bytes $\mathbf{x} \in \F_{2^8}^{44}$.
For brevity, define the column vectors
\begin{align*}
  e_0(u_0) &:= \bigl(S^{-1}(u_0),\, 0,\, 0,\, 0\bigr)^\top, \qquad
  e_1(u_1) := \bigl(0,\, S^{-1}(u_1),\, 0,\, 0\bigr)^\top, \\
  v(u_0, u_1) &:= \MC(u_0, u_1, 0, 0)^\top \nonumber\\
              &\phantom{:}= \bigl(\hex{02}\,u_0 \xor \hex{03}\,u_1,\; u_0 \xor \hex{02}\,u_1,\; u_0 \xor u_1,\; \hex{03}\,u_0 \xor u_1\bigr)^\top.
\end{align*}
Under the additive split~\eqref{eq:hat-split}, relation~\eqref{eq:mr-curve-9r256d2} and two outer zero-Blue state conditions cancel Rounds~$1$, $3$, and~$5$ completely while leaving all key-schedule transitions constraint-free:
\begin{enumerate}
  \item \textbf{S-box-free key channel through $\RK_0^{(0)}..\RK_6^{(2)}$.}
  By~\eqref{eq:mr-is-9r256d2}, $\widetilde{X}_2[0,4] = S^{-1}(u_0)$ and $\widetilde{X}_2[5,9] = S^{-1}(u_1)$ induce $\widetilde{\RK}_2^{(0)} = e_0$, $\widetilde{\RK}_2^{(1)} = e_0 \xor e_1$, $\widetilde{\RK}_2^{(2)} = e_1$, and $\widetilde{\RK}_2^{(3)} = 0$.
  In Round~$2$, $\widetilde{Z}_2[0,4] = u_0$ and $\widetilde{Z}_2[1,5] = u_1$ yield $\widetilde{V}_2^{(0)} = \widetilde{V}_2^{(1)} = v(u_0, u_1)$ and $\widetilde{V}_2^{(2,3)} = 0$.
  Because $Y_3^{(0..2)}$ is Red-inactive, $\widetilde{\RK}_3^{(0,1)} = v(u_0, u_1)$ and $\widetilde{\RK}_3^{(2)} = 0$.
  Forward expansion bypasses $\SW$ through $\RK_6^{(2)}$, giving $\widetilde{\RK}_3^{(3)} = 0$, $\widetilde{\RK}_4^{(0)} = e_0$, $\widetilde{\RK}_4^{(1)} = e_1$, $\widetilde{\RK}_4^{(2,3)} = 0$, $\widetilde{\RK}_5^{(0)} = v$, $\widetilde{\RK}_5^{(1..3)} = 0$, $\widetilde{\RK}_6^{(0)} = e_0$, and $\widetilde{\RK}_6^{(1..3)} = e_0 \xor e_1$.
  In particular, $\widetilde{X}_3^{(3)} = \widetilde{V}_2^{(3)} \xor \widetilde{\RK}_3^{(3)} = 0$, so Round~$3$ is completely Red-inactive.
  Backward expansion gives $\widetilde{\RK}_1^{(0)} = \widetilde{\RK}_1^{(2)} = v$, $\widetilde{\RK}_1^{(1)} = \widetilde{\RK}_1^{(3)} = 0$, $\widetilde{\RK}_0^{(0,2)} = e_0$, and $\widetilde{\RK}_0^{(1,3)} = e_1$.
  Thus all $27$ key-schedule words from $\RK_0^{(0)}$ through $\RK_6^{(2)}$ cross zero Red-active S-boxes.
  The first Red-active key-schedule S-boxes are $S(\RK_6[12,13])$, followed by $S(\RK_7[12..15])$ and $S(\RK_8[12..15])$.

  \item \textbf{Cancellation of Round~$5$ and plaintext isolation.}
  Round~$4$ enters with only $\widetilde{X}_4[0] = S^{-1}(u_0)$ and $\widetilde{X}_4[5] = S^{-1}(u_1)$.
  Fixing the two outer zero-Blue state conditions
  \begin{equation}
    F_0 \;=\; \bigl\{\lk{\widehat{X}_4[0]},\, \lk{\widehat{X}_4[5]}\bigr\} \;=\; 0^2
    \label{eq:mr-f0-9r256d2}
  \end{equation}
  forces $Y_4[0] = u_0$ and $Y_4[5] = u_1$, yielding $\widetilde{V}_4^{(0)} = v(u_0, u_1) = \widetilde{\RK}_5^{(0)}$ and canceling Round~$5$ completely ($\widetilde{X}_5 = \widetilde{V}_5 = 0$).
  Round~$6$ enters with $\widetilde{X}_6 = \widetilde{\RK}_6$ active at the seven bytes $X_6[0,4,5,8,9,12,13]$.
  Backward in Round~$0$, $\widetilde{V}_0^{(0)} = \widetilde{V}_0^{(2)} = v$ and $\widetilde{V}_0^{(1,3)} = 0$ confine Red-active S-boxes to $X_0[0,5,8,13]$.
  Consequently, the $12$ plaintext bytes $P[1..4,6,7,9..12,14,15]$ are Red-inactive.
Leaving $P[7]$ unfixed outside $F_P = 0^{11}$ leaves $P[0,5,7,8,13]$ varying in the data query.

  \item \textbf{Three-byte backward matching on $(X_7[12], X_7[1], X_7[6])$.}
  From ciphertext Column~$3$ bytes $C[12,9,6,3]$, inverting Rounds~$8$ and~$7$ yields
  \begin{align*}
    V_7^{(3)} &= \ISB\bigl(C[12,9,6,3] \xor \RK_9[12,9,6,3]\bigr) \xor \RK_8^{(3)}, \\
    Z_7[12..14] &= \IMC_{0..2}\bigl(V_7^{(3)}\bigr).
  \end{align*}
  Because $X_7[12,1,6]$ depend on Red-active Round-$6$ bytes only through $X_6[0,4,5,9,12]$ and $S(\RK_6[12,13])$, the three matching equations separate additively via~\eqref{eq:hat-split} as
  \begin{equation}
    \bigl(\widehat{X}_7[12],\, \widehat{X}_7[1],\, \widehat{X}_7[6]\bigr)
    \;=\;
    \ISB\bigl(Z_7[12..14]\bigr) \xor \bigl(\widetilde{X}_7[12],\, \widetilde{X}_7[1],\, \widetilde{X}_7[6]\bigr).
    \label{eq:mr-match-9r256d2}
  \end{equation}
  The left-hand side depends solely on Blue variables, whereas the right-hand side is evaluated on the Red side from $(u_0, u_1)$, the queried bytes $C[12,9,6,3]$, and the indexing bytes $\widehat{\tau}$.
\end{enumerate}

In total, $|U| = 30$ Red-active S-boxes reconstruct the varying plaintext bytes and evaluate~\eqref{eq:mr-match-9r256d2}: $4$ pure-Red starting S-boxes ($Y_2[0,4,5,9]$, while $X_4[0,5]$ cancel analytically) and $26$ Blue-dependent S-boxes in $U_B$:
\begin{align}
  U_B = \bigl\{&Z_0[0,1,8,9],\, \RK_6[12,13],\, \RK_7[12..15],\, \RK_8[12..15], \nonumber\\
               &X_6[0,4,5,9,12],\, Z_8[12,9,6,3],\, Z_7[12,13,14]\bigr\}.
  \label{eq:mr-ub-9r256d2}
\end{align}
Here $Z_8[12,9,6,3]$ denote the backward $\ISB$ inputs $C[12,9,6,3] \xor \RK_9[12,9,6,3]$.
The $176$ S-boxes of $9$-round \AESc{} comprise $117$ pure-Blue S-boxes and $59$ Red-active S-boxes.
The Red-active set consists of $49$ state S-boxes ($4$ in $Y_2$, $4$ in $X_0$, $2$ in $X_4$, $7$ in $X_6$, and $32$ in $X_7, X_8$) and $10$ key-schedule S-boxes ($\RK_6[12,13]$, $\RK_7[12..15]$, and $\RK_8[12..15]$).

\paragraph{Full-Key Coverage.}
Alongside $F_0$ of~\eqref{eq:mr-f0-9r256d2}, we fix $12$ pure-Blue global bytes
\begin{equation}
  F_P = \bigl\{\gy{P[1..4]},\, \gy{P[6]},\, \gy{P[9..12]},\, \gy{P[14,15]}\bigr\} = 0^{11},
  \qquad
  \gy{V_1[0]} = c_{\mathrm{pass}},
  \label{eq:mr-fg-9r256d2}
\end{equation}
restricting every queried plaintext to the $40$-bit subspace
\begin{equation}
  \mathcal{P}_{40} = \bigl\{P \in \F_{2^8}^{16} : P[1..4,6,9..12,14,15] = 0^{11}\bigr\},
  \qquad |\mathcal{P}_{40}| = 2^{40}.
  \label{eq:mr-pt-subspace-9r256d2}
\end{equation}
None of the $14$ fixed bytes in $F_0 \cup F_P \cup \{V_1[0]\}$ belongs to the key schedule, and together with the two equalities in~\eqref{eq:mr-curve-9r256d2} they impose $16$ independent byte conditions ($128$ bits) on $(P, K)$.
For any secret key $K^* \in \{0,1\}^{256}$ and each $c_{\mathrm{pass}} \in \F_{2^8}$, an expected $1.0$ plaintext in $\mathcal{P}_{40}$ satisfies all $16$ conditions.
Sweeping $N_{\mathrm{outer}} = 2^{88}$ slices, $2^{152}$ Blue guesses per slice, and $2^{16}$ values of $(u_0, u_1)$ tests all $2^{256}$ candidate $(P, K)$ pairs, yielding canonical success probability $1 - e^{-1} \approx 63.2\%$ in one pass ($c_{\mathrm{pass}} = 0$) at $D = 2^{40}$ chosen plaintexts.

\paragraph{Guess-and-Determine Enumeration.}
The $44$-byte Blue basis partitions into $2$ outer zero-Blue conditions $F_0$ of~\eqref{eq:mr-f0-9r256d2}, the outer bytes $f_{\mathrm{free}} = (f_{\mathrm{glob}}, f_{\mathrm{vary}})$ with $12$ global bytes $f_{\mathrm{glob}} = F_P \cup \{\gy{V_1[0]}\}$ of~\eqref{eq:mr-fg-9r256d2} and $11$ slice-varying bytes $f_{\mathrm{vary}}$, and $g = 19$ guessed Blue bytes $\mathbf{b} = (b_0,\dots,b_{18})$ with $b_{18} = \gr{Y_3[7]}$ innermost.
The $m = 16$ indexing bytes split into $\widehat{\tau}_D \in \F_{2^8}^3$ for plaintext reconstruction and $\widehat{\tau}_M \in \F_{2^8}^{13}$ for matching:
\begin{align}
  f_{\mathrm{vary}} &= \bigl\{\gy{\widehat{P}[0,5,8,13]},\, \gy{\widehat{Z}_0[0,1]},\, \gy{\widehat{\RK}_6[12]},\, \gy{\widehat{\RK}_8[12,14,15]},\, \gy{\widehat{\RK}_9[12]}\bigr\}, \nonumber\\
  \mathbf{b} &= \bigl(\gr{X_0[1]},\, \gr{X_1[0,5..8,11..14]},\, \gr{Y_2[1,3,8,11..13]},\, \gr{Y_3[5,6,7]}\bigr), \label{eq:mr-seeds-9r256d2}\\
  \widehat{\tau}_D &= \bigl(\rd{\widehat{Z}_0[8,9]},\, \rd{P[7]}\bigr), \nonumber\\
  \widehat{\tau}_M &= \bigl(\rd{\widehat{\RK}_6[13]},\, \rd{\widehat{\RK}_7[12..15]},\, \rd{\widehat{\RK}_9[3,6,9]},\, \rd{\widehat{X}_6[0,4,5,9,12]}\bigr). \nonumber
\end{align}
Every Blue-only step uses only closed-form key-schedule identities, single-column $4$-of-$8$ MDS inversions, and one $2 \times 2$ linear solve.

\begin{figure}[p]
\centering
\resizebox{0.97\textwidth}{!}{%
\includegraphics{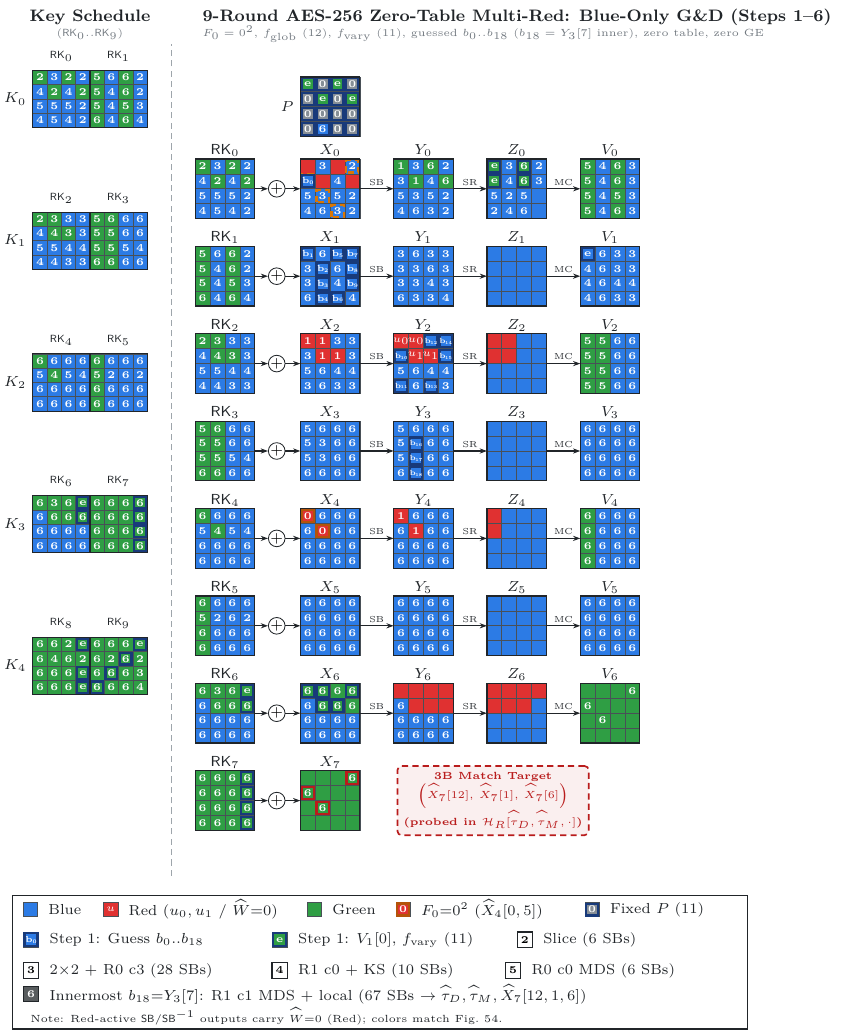}%
}
\caption{Blue-only guess-and-determine enumeration (Steps~1--6) for two-dimensional $9$-round \AESc{} key recovery (Table~\ref{tab:mr-blue-9r256d2}).}
\label{fig:mr-solver-9r256d2}
\end{figure}

Two key observations make the deduction compact.
First, dropping $\widehat{S}(\RK_6[12,13]) = \widehat{S}(\RK_7[12..15]) = \widehat{S}(\RK_8[12..15]) = 0$ collapses Step~2 ($6$ S-boxes) directly to
\begin{align*}
  \RK_0^{(3)} &= \widehat{\RK}_8^{(3)} \xor (\hex{08}, 0, 0, 0)^\top, &
  \widehat{\RK}_9^{(3)} &= \RK_1^{(3)}, \\
  \widehat{\RK}_9[5] &= \widehat{\RK}_5[5], &
  S(\RK_5[13]) &= \RK_0[8] \xor \widehat{\RK}_8[8] \xor \hex{0c}.
\end{align*}
Second, in Step~3, Columns~$2$ and~$3$ of $V_1$ miss only $Y_1[2]$ and $Y_1[1]$, respectively.
Writing $v_{j,0}$ for the known partial sums excluding $Y_1[2]$ and $Y_1[1]$, rows~$0$ and~$1$ of $\widehat{\RK}_2^{(2)} \xor \RK_2^{(3)} = \RK_0^{(3)}$ form a $2 \times 2$ system of determinant $\hex{07}$ ($\hex{07}^{-1} = \hex{d1}$):
\begin{align}
  c_0 &= v_{8,0} \xor X_2[8] \xor v_{12,0} \xor X_2[12] \xor \RK_0[12], \nonumber\\
  c_1 &= v_{9,0} \xor v_{13,0} \xor X_2[13] \xor \RK_0[13], \nonumber\\
  Y_1[2] &= \hex{b9}\,c_0 \xor \hex{68}\,c_1, \qquad
  Y_1[1] = \hex{68}\,c_0 \xor \hex{d1}\,c_1.
  \label{eq:mr-v1-2x2-9r256d2}
\end{align}
In Step~4, combining rows~$1$ and~$2$ of $\RK_1^{(0)} = V_0^{(0)} \xor X_1^{(0)}$ and $\RK_3^{(1)} = V_2^{(1)} \xor X_3^{(1)}$ with weights $(\hex{02}, \hex{03})$ cancels both $Z_0[2]$ and $Y_2[14]$ simultaneously, exposing $S(\RK_2[14])$ directly:
\begin{align}
  S(\RK_2[14]) = \hex{f6}\Bigl(&\hex{02}\,\bigl(X_1[1] \xor X_1[5] \xor X_3[5] \xor S(\RK_2[13]) \xor V_0[5]\bigr) \nonumber\\
                               &\xor \hex{03}\,\bigl(X_1[2] \xor X_1[6] \xor X_3[6] \xor V_0[6]\bigr) \nonumber\\
                               &\xor \hex{07}\,\bigl(\gr{Y_2[3]} \xor \gy{\widehat{Z}_0[1]} \xor Z_0[3]\bigr) \xor \gy{\widehat{Z}_0[0]}\Bigr).
  \label{eq:mr-s112-9r256d2}
\end{align}
In Step~6, the innermost guess $b_{18} = \gr{Y_3[7]}$ resolves $V_1^{(1)}$ via one $4$-of-$8$ MDS inversion.
The two zero-Blue conditions $\lk{\widehat{X}_4[5]} = 0$ and $\lk{\widehat{X}_4[0]} = 0$ then recover $Y_3[9]$ and $Y_3[15]$ directly, unlocking Round-$0$ Column~$2$ ($\rd{\widehat{Z}_0[8,9]}, \rd{P[7]}$) and completing all $117$ Blue S-boxes ($67$ in Step~6) to output $(\widehat{\tau}_D, \widehat{\tau}_M)$ and $(\widehat{X}_7[12], \widehat{X}_7[1], \widehat{X}_7[6])$.
Fig.~\ref{fig:mr-solver-9r256d2} and Tables~\ref{tab:mr-blue-9r256d2}--\ref{tab:mr-blue-9r256d2-b} detail all six Blue steps.

\begin{table}[!htbp]
\centering
\caption{Blue-only guess-and-determine equations for Steps~1--4 of two-dimensional $9$-round \AESc{} key recovery (Fig.~\ref{fig:mr-solver-9r256d2}).}
\label{tab:mr-blue-9r256d2}
\scriptsize
\setlength{\tabcolsep}{2.2pt}
\renewcommand{\arraystretch}{0.95}

\end{table}

\begin{table}[!htbp]
\centering
\caption{Blue-only guess-and-determine equations for Steps~5--6 of two-dimensional $9$-round \AESc{} key recovery (continued from Table~\ref{tab:mr-blue-9r256d2}).}
\label{tab:mr-blue-9r256d2-b}
\scriptsize
\setlength{\tabcolsep}{2.2pt}
\renewcommand{\arraystretch}{0.95}
%
\end{table}

\begin{table}[!htbp]
\centering
\caption{Red-phase plaintext reconstruction and backward matching evaluation for two-dimensional $9$-round \AESc{} key recovery.}
\label{tab:mr-red-9r256d2}
\footnotesize
\setlength{\tabcolsep}{3.5pt}
\renewcommand{\arraystretch}{1.14}
%
\end{table}

\paragraph{Attack Procedure and Complexity.}
Algorithm~\ref{alg:mr-9r256d2} specifies the chosen-plaintext attack on $9$-round \AESc{}, and Table~\ref{tab:mr-cost-9r256d2} details its complexity in $176$-S-box units (Sect.~\ref{sec:notation}).

In the data phase, querying $\mathcal{O}_{K^*}$ on all $D = 2^{40}$ plaintexts in $\mathcal{P}_{40}$ populates $\mathcal{T}_{\mathrm{data}}[P] \leftarrow C[12,9,6,3]$ ($2^{40}$ four-byte entries, $2^{38.0}$ state blocks) in $2^{41.0}$ encryptions.
In each of the $N_{\mathrm{outer}} = 2^{88}$ outer slices ($r = 1$ pass, $c_{\mathrm{pass}} = 0$), the Red phase (Table~\ref{tab:mr-red-9r256d2}) queries $\mathcal{T}_{\mathrm{data}}$ on $2^{40}$ tuples $(u_0, u_1, \widehat{\tau}_D)$ ($2^{128.0}$ total reads, negligible) and evaluates $R_2$ across $2^{104}$ tuples before nesting $\rd{\widehat{X}_6[12,0,5,4,9]}$ with $\rd{\widehat{X}_6[9]}$ innermost.
This inserts $2^{144}$ two-byte entries $(u_0, u_1)$ into the sparse table $\mathcal{H}_R$ per slice ($2^{141.0}$ state blocks, counting stored payload entries directly per Sect.~\ref{sec:notation}) with zero auxiliary tables.
The $2^{232}$ total writes to $\mathcal{H}_R$ cost $0.0039 \cdot 2^{240}$ encryptions, while the nested Red S-boxes cost only $2^{232}/176 = 2^{224.5}$ encryptions ($0.000022 \cdot 2^{240}$).
Combined memory is dominated by $\mathcal{H}_R$ at $M = 2^{144} + 2^{40}$ entries ($2^{141.0}$ state blocks).

On the Blue side ($2^{152}$ candidates per slice, $2^{240}$ total), Steps~3--5 amortize their $44$ S-boxes over $256$ values of $b_{18} = \gr{Y_3[7]}$ to $44 / (256 \cdot 176) = 0.0010$ encryptions per candidate.
Step~6 evaluates $67$ S-boxes ($67 / 176 = 0.3807$ encryptions) and probes $\mathcal{H}_R[\widehat{\tau}_D, \widehat{\tau}_M, (\widehat{X}_7[12], \widehat{X}_7[1], \widehat{X}_7[6])]$ ($1.0000$ encryption per probe).
Because $\mathcal{H}_R$ stores $2^{144}$ entries across $2^{152}$ buckets, each probe returns an expected $2^{-8}$ hits ($2^{232}$ total hits across all slices).
Recovering $K$ via~\eqref{eq:mr-is-9r256d2} and testing $(P_{\mathrm{chk}}^{(1)}, C_{\mathrm{chk}}^{(1)})$ eliminates false keys in $2^{232}$ full encryptions ($0.0039 \cdot 2^{240}$), leaving $2^{104}$ false keys confirmed against $(P_{\mathrm{chk}}^{(2)}, C_{\mathrm{chk}}^{(2)})$ in negligible time $2^{104.0}$.
Summing all contributions yields total chosen-plaintext complexity ($63.2\%$ success):
\begin{align*}
  T_{\mathrm{CP}} &= (0.0010 + 0.3807 + 0.0000 + 0.0039 + 1.0000 + 0.0039) \cdot 2^{240} \\
                  &= 1.3895 \cdot 2^{240} \;\approx\; 2^{240.5},
\end{align*}
with $D = 2^{40}$ chosen plaintexts and $M = 2^{141.0}$ state blocks ($2^{144}$ two-byte entries in $\mathcal{H}_R$ plus $2^{40}$ four-byte entries in $\mathcal{T}_{\mathrm{data}}$).

\paragraph{Known-Plaintext Conversion.}
The same characteristic converts directly to a known-plaintext attack at $D = 2^{127}$ observed pairs (half the codebook).
A sequential online pass over the observed pairs retains only the expected $2^{127}/2^{88} = 2^{39}$ pairs total ($2^{37.0}$ state blocks, or $2^{38.2}$ with a $5$-byte tag) satisfying $F_P = 0^{11}$ in $\mathcal{T}_{\mathrm{data}}$, reusing the same table across $r = 2$ passes with $c_{\mathrm{pass}} = V_1[0] \in \{0, 1\}$.
Each pass observes the target pair inside $\mathcal{P}_{40}$ with probability $1/2$, so two passes yield an expected $1.0$ hit ($1 - e^{-1} \approx 63.2\%$ success) while halving $\mathcal{H}_R$ to $2^{143}$ two-byte entries ($M = 2^{140.0}$ state blocks).
Across $2^{89}$ outer slices, Red writes and match verifications remain $2^{232}$ each ($0.0039 \cdot 2^{240}$ each), while Blue work and $\mathcal{H}_R$ probes double to $2^{241}$ probes, giving total time
\begin{align*}
  T_{\mathrm{KP}} &= (0.0020 + 0.7614 + 0.0000 + 0.0039 + 2.0000 + 0.0039) \cdot 2^{240} \\
                  &= 2.7712 \cdot 2^{240} \;\approx\; 2^{241.5},
\end{align*}
with $D = 2^{127}$ known plaintexts and $M = 2^{140.0}$ state blocks ($2^{143}$ two-byte entries in $\mathcal{H}_R$ plus $2^{39}$ four-byte entries in $\mathcal{T}_{\mathrm{data}}$).

\begin{figure}[t]
\hrule
\vspace{3pt}
\algtitle{alg:mr-9r256d2}{Single-Key Key-Recovery Attack on 9-Round \AESc{} ($d_R = 2$)}
\vspace{2pt}
\hrule
\vspace{3pt}
\begin{footnotesize}
\noindent\textbf{Input:} Encryption oracle $\mathcal{O}_{K^*}$ under $K^* \in \{0,1\}^{256}$, two confirmation pairs $(P_{\mathrm{chk}}^{(1,2)}, C_{\mathrm{chk}}^{(1,2)})$.\par
\noindent\textbf{Output:} Secret key $K^*$.\par
\noindent\textbf{Data Phase ($D = 2^{40}$ CP):} Query $\mathcal{O}_{K^*}$ on all $P \in \mathcal{P}_{40}$ of~\eqref{eq:mr-pt-subspace-9r256d2} and store $C[12,9,6,3]$ in $\mathcal{T}_{\mathrm{data}}[P]$.\par
\noindent\textbf{Online Key Recovery ($r = 1$ pass, $c_{\mathrm{pass}} = V_1[0] = 0$, $N_{\mathrm{outer}} = 2^{88}$ slices, $63.2\%$ success):}
\begin{enumerate}
  \item \textbf{for each} outer slice $f_{\mathrm{vary}} \in \F_{2^8}^{11}$ (with $F_0 = 0^2$ of~\eqref{eq:mr-f0-9r256d2} and $f_{\mathrm{glob}}$ of~\eqref{eq:mr-fg-9r256d2}) \textbf{do}
  \item \quad Execute Step~2 of Table~\ref{tab:mr-blue-9r256d2} ($6$ S-boxes) and clear $\mathcal{H}_R$.
  \item \quad \textbf{for each} $(u_0, u_1, \widehat{\tau}_D) \in \F_{2^8}^5$ \textbf{do} compute $P$ via Table~\ref{tab:mr-red-9r256d2} Part~A and read $C[12,9,6,3] \leftarrow \mathcal{T}_{\mathrm{data}}[P]$.
  \item \qquad \textbf{for each} $(\widehat{\RK}_6[13], \widehat{\RK}_7[12..15], \widehat{\RK}_9[3,6,9]) \in \F_{2^8}^8$ \textbf{do} evaluate $z_{7,0..2}$ via Part~B ($17$ S-boxes).
  \item \qquad\quad \textbf{for each} $\widehat{X}_6[12,0,5,4,9] \in \F_{2^8}^5$ ($\widehat{X}_6[9]$ inner) \textbf{do} insert $(u_0, u_1)$ into $\mathcal{H}_R[\widehat{\tau}_D, \widehat{\tau}_M, (\widehat{X}_7[12], \widehat{X}_7[1], \widehat{X}_7[6])]$ via Part~C.
  \item \quad \textbf{for each} outer $18$-byte assignment $\mathbf{b}\!\setminus\!\{b_{18}\} \in \F_{2^8}^{18}$ \textbf{do}
  \item \qquad Execute Steps~3--5 of Tables~\ref{tab:mr-blue-9r256d2}--\ref{tab:mr-blue-9r256d2-b} ($44$ S-boxes).
  \item \qquad \textbf{for each} $b_{18} = Y_3[7] \in \F_{2^8}$ \textbf{do}
  \item \qquad\quad Execute Step~6 of Table~\ref{tab:mr-blue-9r256d2-b} ($67$ S-boxes) to obtain $\widehat{\tau}_D$, $\widehat{\tau}_M$, and $(\widehat{X}_7[12], \widehat{X}_7[1], \widehat{X}_7[6])$.
  \item \qquad\quad \textbf{for each} $(u_0, u_1) \in \mathcal{H}_R[\widehat{\tau}_D, \widehat{\tau}_M, (\widehat{X}_7[12], \widehat{X}_7[1], \widehat{X}_7[6])]$ (expected $2^{-8}$ hits) \textbf{do}
  \item \qquad\qquad Recover $K$ via~\eqref{eq:mr-is-9r256d2} and \textbf{return} $K$ if $E_K(P_{\mathrm{chk}}^{(1,2)}) = C_{\mathrm{chk}}^{(1,2)}$.
\end{enumerate}
\end{footnotesize}
\vspace{1pt}
\hrule
\end{figure}

\begin{table}[t]
\centering
\caption{S-box and memory-access accounting for $9$-round \AESc{} key recovery ($d_R = 2$) ($176$ S-boxes per encryption, $63.2\%$ success).}
\label{tab:mr-cost-9r256d2}
\scriptsize
\setlength{\tabcolsep}{2.6pt}
\renewcommand{\arraystretch}{1.13}
\begin{tabular}{@{}lcccc@{}}
\toprule
Phase & S-Boxes & Unit Cost & CP ($D{=}2^{40}$) & KP ($D{=}2^{127}$) \\
\midrule
Full $9$-round \AESc{} enc. & $176$ & $1.0000$ & Ref.\ unit & Ref.\ unit \\
\midrule
Data query $\mathcal{T}_{\mathrm{data}}$ (queries + write) & $176$ & $2.0000$ & $2^{41.0}$ (once) & $2^{127.0}$ (scan) \\
Outer-slice precomp.\ (Step~2) & $6$ & $0.0341$ & $2^{83.1}$ & $2^{84.1}$ \\
$R_1$ Part~A ($\mathcal{T}_{\mathrm{data}}$ reads) & --- & $1.0000$ & $2^{128.0}$ & $2^{129.0}$ \\
$R_2$ Parts~B--C (nested S-boxes) & $1$ & $0.0057$ & $2^{224.5}$ & $2^{224.5}$ \\
$R_2$ Part~C ($\mathcal{H}_R$ writes, $2^{232}$) & --- & $1.0000$ & $0.0039 \cdot 2^{240}$ & $0.0039 \cdot 2^{240}$ \\
Outer $\mathbf{b}\!\setminus\!\{b_{18}\}$ (Steps~3--5) & $44$ & $0.2500$ & $0.0010 \cdot 2^{240}$ & $0.0020 \cdot 2^{240}$ \\
Inner $b_{18}$ (Step~6) & $67$ & $0.3807$ & $0.3807 \cdot 2^{240}$ & $0.7614 \cdot 2^{240}$ \\
Blue $\mathcal{H}_R$ probes ($2^{240}/2^{241}$) & --- & $1.0000$ & $1.0000 \cdot 2^{240}$ & $2.0000 \cdot 2^{240}$ \\
Check $3$-byte hits vs.\ $P_{\mathrm{chk}}^{(1)}$ ($2^{232}$) & $176$ & $1.0000$ & $0.0039 \cdot 2^{240}$ & $0.0039 \cdot 2^{240}$ \\
Confirm false keys vs.\ $P_{\mathrm{chk}}^{(2)}$ & $176$ & $1.0000$ & $2^{104.0}$ & $2^{104.0}$ \\
\midrule
\textbf{Total time ($63.2\%$ success)} & --- & --- & $\mathbf{2^{240.5}}$ & $\mathbf{2^{241.5}}$ \\
Memory (entries / $128$-bit blocks) & --- & --- & $2^{144}$ / $2^{141.0}$ & $2^{143}$ / $2^{140.0}$ \\
\bottomrule
\multicolumn{5}{@{}p{0.98\textwidth}@{}}{
\scriptsize Per Sect.~\ref{sec:notation}, random accesses to $\mathcal{H}_R, \mathcal{T}_{\mathrm{data}}$ cost $1.0000$ enc.\ ($N_S = 176$), and sparse table $\mathcal{H}_R$ counts stored two-byte payload entries directly. CP sum: $1.3895 \cdot 2^{240} \approx 2^{240.5}$. KP sum: $2.7712 \cdot 2^{240} \approx 2^{241.5}$.}
\end{tabular}
\end{table}

\clearpage
\section{Key-Recovery Attack on 10-Round \AESb{}}
\label{sec:aes192-10r-skkr}

This section presents a unified dual-mode single-key key-recovery attack on $10$-round \AESb{}.
A single basis supports both a chosen-ciphertext mode and a passive known-plaintext mode while reusing one offline $21$-byte root table.

\subsection{MITM Characteristic}
\label{sec:aes192-10r-skkr-trail}

\begin{figure}[p]
\centering
\resizebox{!}{0.76\textheight}{%
\includegraphics{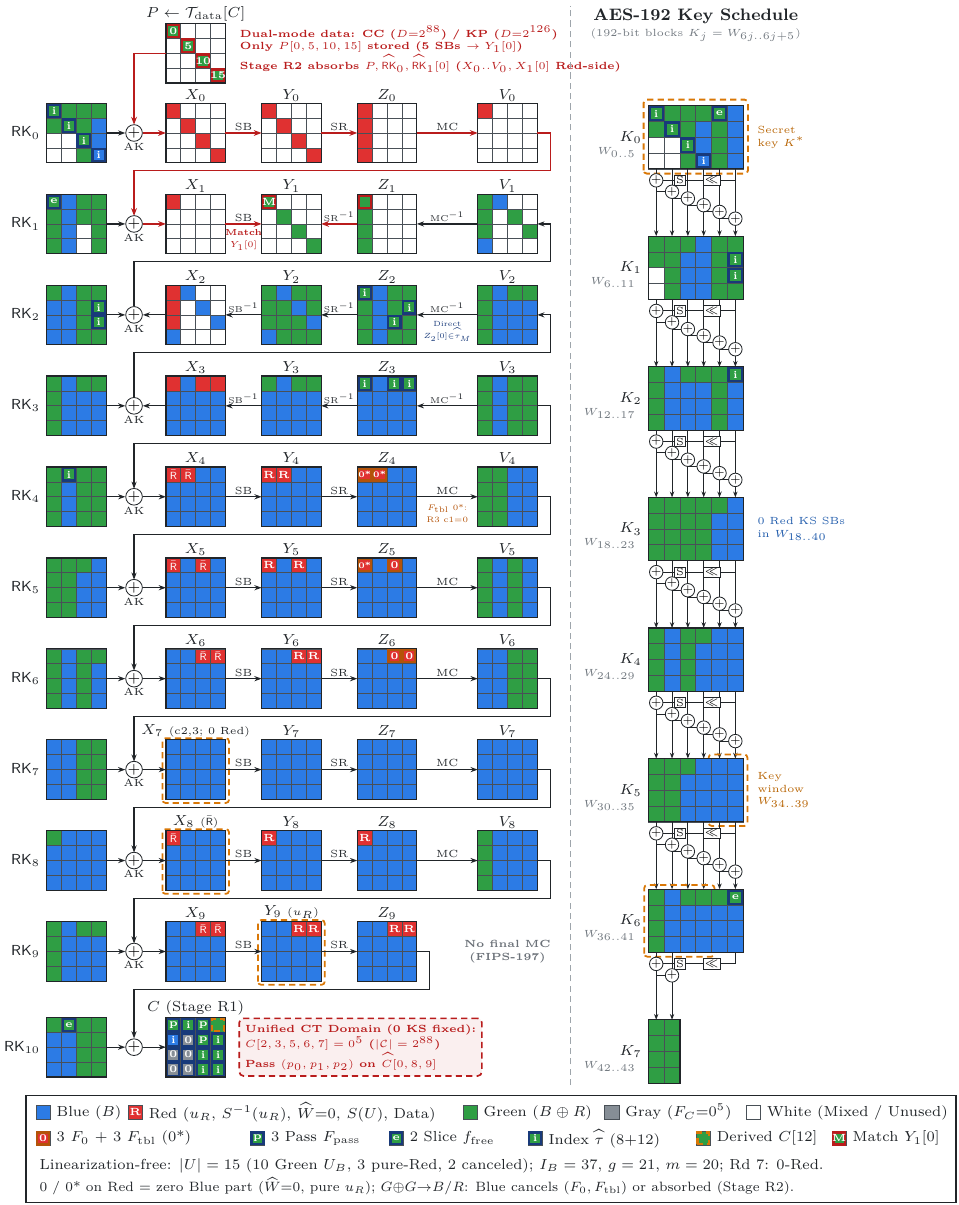}%
}
\caption{Single-key MITM characteristic for $10$-round \AESb{} starting from $(X_7[\text{cols } 2,3\text{ of }\SR], X_8, Y_9)$, matching at $Y_1[0]$.}
\label{fig:trail10r-skkr}
\end{figure}

Fig.~\ref{fig:trail10r-skkr} shows the $10$-round single-key MITM characteristic starting from the $2.5$-round bijective initial structure spanning Rounds~$7$--$9$:
\[
  \bigl(X_7[\text{cols } 2, 3 \text{ of }\SR],\; X_8[0..15],\; Y_9[0..15]\bigr) \;\in\; \F_{2^8}^{40},
\]
where the eight Round-$7$ starting bytes are $X_7[8,13,2,7]$ (Column~$2$ after $\SR$) and $X_7[12,1,6,11]$ (Column~$3$ after $\SR$).
Every assignment to this $40$-byte structure bijectively determines a ciphertext--key pair $(C, K) \in \F_{2^8}^{40}$: evaluating
\begin{align}
  \RK_8[8..15] &= \MC(\SR(\SB(X_7[\text{cols } 2, 3]))) \xor X_8[8..15], \label{eq:dis25-10r-rk8}\\
  \RK_9[0..15] &= \MC(\SR(\SB(X_8))) \xor \ISB(Y_9) \label{eq:dis25-10r-rk9}
\end{align}
yields six consecutive round-key columns $(\RK_8^{(2)}, \RK_8^{(3)}, \RK_9^{(0..3)})$ that expand bidirectionally to $\RK_0..\RK_{10}$ (recovering $K = (\RK_0, \RK_1^{(0)}, \RK_1^{(1)})$).
Encrypting $Y_9$ forward gives $C = \SR(Y_9) \xor \RK_{10}$, and decrypting $X_8$ backward through Rounds~$7$--$0$ recovers $P = X_0 \xor \RK_0$.

Across Rounds~$8$ and~$9$, three starting bytes obey a one-byte nonlinear Red relation with zero Blue part:
\begin{equation}
  X_8[0] = S^{-1}(u_R), \qquad
  Y_9[8] = Y_9[12] = u_R, \qquad u_R \in \F_{2^8},
  \label{eq:curve10r-skkr}
\end{equation}
leaving $I_B = 40 - 3 = 37$ free Blue starting bytes $\mathbf{x} \in \F_{2^8}^{37}$.
Write $v(u_R) := (\hex{02}\,u_R, u_R, u_R, \hex{03}\,u_R)^\top$ and $e_0(u_R) := (S^{-1}(u_R), 0, 0, 0)^\top$.
Under~\eqref{eq:hat-split}, relation~\eqref{eq:curve10r-skkr} together with six zero-Blue state conditions cancels Round~$7$ completely, leaves six ciphertext bytes Red-inactive, and requires zero key-schedule cancellation conditions:
\begin{enumerate}
  \item \textbf{Complete Round-7 cancellation and a $23$-column S-box-free key channel.}
  Because $X_7[\text{cols } 2,3]$ and $X_8[8..15]$ carry zero Red bytes, $\widetilde{\RK}_8^{(2)} = \widetilde{\RK}_8^{(3)} = 0$.
  By~\eqref{eq:dis25-10r-rk9}, $Y_8[0] = u_R$ and $X_9[8,12] = S^{-1}(u_R)$ yield $\widetilde{\RK}_9^{(0)} = v(u_R)$, $\widetilde{\RK}_9^{(1)} = 0$, and $\widetilde{\RK}_9^{(2)} = \widetilde{\RK}_9^{(3)} = e_0(u_R)$.
  Backward expansion bypasses $\SW$ across $\RK_8^{(3)}$, $\RK_7^{(1)}$, and $\RK_5^{(3)}$, giving $\widetilde{\RK}_8^{(0)} = e_0(u_R)$, $\widetilde{\RK}_8^{(1)} = 0$, and $\widetilde{\RK}_7^{(0)} = \widetilde{\RK}_7^{(1)} = 0$.
  Thus $\widetilde{\RK}_8^{(0)}$ cancels $\widetilde{X}_8[0] = S^{-1}(u_R)$ identically, making Round~$7$ completely Red-inactive ($\widetilde{X}_7 = \widetilde{Y}_7 = \widetilde{Z}_7 = \widetilde{V}_7 = 0$).
  All $23$ consecutive key columns from $\RK_4^{(2)}$ through $\RK_{10}^{(0)}$ cross zero Red-active S-boxes.
  Expanding forward to $\RK_{10}$ gives $\widetilde{\RK}_{10}^{(0)} = \widetilde{\RK}_{10}^{(1)} = e_0(u_R)$, while $\RK_{10}[4]$ enters $\SW$ into row~$3$ of $\RK_{10}^{(2,3)}$ with $s_{10}(u_R) := S(\gy{\widehat{\RK}_{10}[4]} \xor S^{-1}(u_R))$.
  Consequently, $\widetilde{\RK}_{10}^{(2)} = \widetilde{\RK}_{10}^{(3)} = (\hex{02}\,u_R, u_R, u_R, \hex{03}\,u_R \xor s_{10}(u_R))^\top$, leaving the six ciphertext bytes $C[1,2,3,5,6,7]$ Red-inactive with zero fixed key bytes.

  \item \textbf{Three outer and three table-enforced zero-Blue state conditions.}
  Backward from Round~$7$, $\widetilde{\RK}_7^{(2)} = \widetilde{\RK}_7^{(3)} = v(u_R)$ collapse under $\IMC$ to $\widetilde{Z}_6[8] = \widetilde{Z}_6[12] = u_R$.
  Fixing the three outer zero-Blue conditions
  \begin{equation}
    F_0 \;=\; \bigl\{\lk{\widehat{Z}_6[8]},\, \lk{\widehat{Z}_6[12]},\, \lk{\widehat{Z}_5[8]}\bigr\} \;=\; 0^3
    \label{eq:f0-10r-skkr}
  \end{equation}
  forces $X_6[8] = X_6[12] = S^{-1}(u_R)$, canceling the $S^{-1}(u_R)$ terms in $\widetilde{\RK}_6[8,12]$ and leaving $\widetilde{V}_5^{(0)} = \widetilde{V}_5^{(2)} = v(u_R)$ ($\widetilde{V}_5^{(1,3)} = 0$).
  In Round~$5$, $\lk{\widehat{Z}_5[8]} = 0$ and the first table-enforced condition $\lk{\widehat{Z}_5[0]} = 0$ force $X_5[0] = X_5[8] = S^{-1}(u_R)$, canceling $\widetilde{\RK}_5[0,8]$ so $\widetilde{V}_4^{(0)} = \widetilde{V}_4^{(1)} = v(u_R)$ ($\widetilde{V}_4^{(2,3)} = 0$).
  Enforcing the remaining two table conditions $\lk{\widehat{Z}_4[0]} = \lk{\widehat{Z}_4[4]} = 0$ sets $X_4[0] = X_4[4] = S^{-1}(u_R)$, canceling $\widetilde{\RK}_4[4] = S^{-1}(u_R)$ in Column~$1$ of $V_3$ ($\widetilde{V}_3^{(1)} = 0$) and leaving only $\widetilde{Z}_3[0] = \widetilde{Z}_3[8] = \widetilde{Z}_3[12] = u_R$ active in Round~$3$.
  Together,~\eqref{eq:curve10r-skkr}, \eqref{eq:f0-10r-skkr}, and $F_{\mathrm{tbl}} = \{\lk{\widehat{Z}_5[0]}, \lk{\widehat{Z}_4[0]}, \lk{\widehat{Z}_4[4]}\} = 0^3$ are equivalent to the nine-byte equality
  {\small
  \begin{equation}
    Y_4[0] = Y_4[4] = Y_5[0] = Y_5[8] = Y_6[8] = Y_6[12] = Y_8[0] = Y_9[8] = Y_9[12] = u_R.
    \label{eq:9byte-eq-10r}
  \end{equation}}

  \item \textbf{Matching at $Y_1[0]$.}
  In Round~$3$, $\widetilde{X}_3[0,8,12] = S^{-1}(\rd{\widehat{Z}_3[0,8,12]} \xor u_R)$ enter $V_2 = X_3 \xor \RK_3$, where $\widetilde{\RK}_3^{(1)} = 0$, $\widetilde{\RK}_3[8,12] = S^{-1}(u_R)$, and $\widetilde{\RK}_3^{(0)} = (\hex{02}\,u_R, u_R, u_R, \hex{03}\,u_R \xor S(\RK_4[4]))^\top$.
  Column~$1$ of $V_2$ is pure Blue, so $Z_2[4..7]$ and $X_2[3,4,9,14]$ remain pure Blue (hence $V_1[3] = X_2[3] \xor \RK_2[3]$ is pure Blue).
  Column~$0$ of $V_1$ receives Red contributions from $X_2[0,1,2]$ via $Z_2[0,13,10]$, all three of which belong directly to $\widehat{\tau}_M$.
  Thus $\widetilde{X}_2[0,1,2]$ are evaluated directly on the Red side.
  This separates $Y_1[0] = Z_1[0] = \IMC_0(V_1^{(0)})$ directly via~\eqref{eq:hat-split} against the forward value $Y_1^{\mathrm{data}}[0] = S(\MC_0(Z_0[0..3]) \xor \RK_1[0])$, where $Z_0[0..3] = \SB(P[0,5,10,15] \xor \RK_0[0,5,10,15])$:
  \begin{align}
    \widehat{\sigma} &= \widehat{Y}_1[0], \qquad
    \widetilde{\sigma} = Y_1^{\mathrm{data}}[0] \xor \widetilde{Y}_1[0], \nonumber\\
    \widetilde{Y}_1[0] &= \hex{0e}\,\bigl(\widetilde{X}_2[0] \xor S^{-1}(u_R)\bigr) \xor \hex{0b}\,\widetilde{X}_2[1] \xor \hex{0d}\,\widetilde{X}_2[2].
    \label{eq:match10r-0lin}
  \end{align}
\end{enumerate}

Counting all Red-active S-boxes contributing to $C$, $\RK_0[0,5,10,15]$, $\RK_1[0]$, and~\eqref{eq:match10r-0lin} gives $|U| = 15$ S-boxes.
These comprise $3$ pure-Red starting S-boxes ($X_8[0], Y_9[8,12]$), $2$ analytically canceled zero-Blue S-boxes ($Z_5[0], Z_4[0]$), and $10$ evaluated Green-input S-boxes $U_B$ (the remaining four zero-Blue S-boxes cancel outside $U$):
\begin{align}
  U_B \;=\; \bigl\{&\RK_{10}[4],\, \RK_4[4],\, \RK_2[13],\, \RK_2[14], \nonumber\\
                   &Z_3[0],\, Z_3[8],\, Z_3[12],\, Z_2[0],\, Z_2[13],\, Z_2[10]\bigr\}.
  \label{eq:ub-10r-skkr}
\end{align}
Here $\gy{\widehat{\RK}_{10}[4]}$ belongs to $f_{\mathrm{free}}$, $\rd{\widehat{\RK}_4[4]}$ belongs to $\widehat{\tau}_C$, and the remaining eight Blue inputs belong directly to $\widehat{\tau}_M$.
No canceled S-box feeds into any constrained byte, and the Blue phase never accesses $\mathcal{O}_{K^*}^{-1}$ or $\mathcal{T}_{\mathrm{data}}$.

\paragraph{Full-Key Coverage.}
All eight globally fixed bytes outside $F_0$ lie on the ciphertext $C$, with zero key-schedule bytes globally fixed:
\begin{align}
  F_C &= \bigl\{\gy{C[2]},\, \gy{C[3]},\, \gy{C[5]},\, \gy{C[6]},\, \gy{C[7]}\bigr\} \;=\; 0^5, \nonumber\\
  F_{\mathrm{pass}} &= \bigl\{\gy{\widehat{C}[0]} = c_{\mathrm{pass}},\, \gy{\widehat{C}[8]} = p_1,\, \gy{\widehat{C}[9]} = p_2\bigr\},
  \label{eq:global-pin-10r}
\end{align}
while the two outer-slice bytes $f_{\mathrm{free}} = \{\gy{\widehat{\RK}_{10}[4]}, \gy{\widehat{\RK}_1[0]}\}$ sweep freely over all $N_{\mathrm{outer}} = 2^{16}$ slices.
The $14$ global and table-enforced conditions ($F_0, F_C, F_{\mathrm{pass}}, F_{\mathrm{tbl}}$) impose no pure-key relation. Each pass $(c_{\mathrm{pass}}, p_1, p_2) \in \F_{2^8}^3$ therefore retains $16$ equations in $16$ state bytes, yielding $1.0$ expected valid ciphertext in the subspace
\begin{equation}
  \mathcal{C} \;=\; \bigl\{C \in \F_{2^8}^{16} : C[2,3,5,6,7] = 0^5\bigr\}, \qquad |\mathcal{C}| = 2^{88}.
  \label{eq:ct-subspace-10r}
\end{equation}
In Mode~I (chosen-ciphertext), querying all $D = 2^{88}$ ciphertexts in $\mathcal{C}$ achieves $1 - e^{-1} \approx 63.2\%$ success in $r = 1$ pass $(c_{\mathrm{pass}}, p_1, p_2) = (0,0,0)$.
In Mode~II (passive known-plaintext), filtering $D = 2^{126}$ pairs to $\mathcal{C}$ retains an expected $2^{86}$ pairs ($p_{\mathrm{KP}} = 1/4$).
Running $r = 4$ disjoint passes $c_{\mathrm{pass}} \in \{0..3\}$ ($p_1 = p_2 = 0$) reuses the same filtered table and root table to achieve $1 - e^{-4 p_{\mathrm{KP}}} \approx 63.2\%$ success.

\subsection{Guess-and-Determine Enumeration}
\label{sec:aes192-10r-skkr-solver}

The $37$-byte Blue basis partitions into $11$ globally fixed bytes $F_0 \cup F_C \cup F_{\mathrm{pass}}$ from~\eqref{eq:f0-10r-skkr} and~\eqref{eq:global-pin-10r}, $2$ outer slice bytes $f_{\mathrm{free}} = \{\gy{\widehat{\RK}_{10}[4]}, \gy{\widehat{\RK}_1[0]}\}$, and $g = 21$ guessed Blue bytes $\mathbf{b} = (b_0,\dots,b_{20})$ with $b_{20} = \gr{X_6[9]}$ innermost.
The remaining $3$ bytes $(x_0, x_1, x_2) := (Z_5[11], X_7[0], Z_5[10])$ are solved via the root table to enforce $F_{\mathrm{tbl}} = (\lk{\widehat{Z}_5[0]}, \lk{\widehat{Z}_4[0]}, \lk{\widehat{Z}_4[4]}) = 0^3$.
The $m = 20$ indexing bytes decouple into $\widehat{\tau} = (\widehat{\tau}_C, \widehat{\tau}_M) \in \F_{2^8}^8 \times \F_{2^8}^{12}$:
\begin{align}
  \mathbf{b} &= \bigl(\gr{Z_6[9]},\, \gr{V_6[4]},\, \gr{\widehat{V}_6[8]},\, \gr{\widehat{V}_6[11]},\, \gr{Y_7[1]},\, \gr{X_7[9]},\, \gr{X_7[11]}, \nonumber\\
             &\qquad \gr{V_7[8]},\, \gr{V_7[9]},\, \gr{V_7[13]},\, \gr{Y_8[15]},\, \gr{\widehat{V}_8[1]},\, \gr{Y_9[14]},\, \gr{\widehat{\RK}_4[3]}, \nonumber\\
             &\qquad \gr{\RK_7[4]},\, \gr{\RK_7[6]},\, \gr{\RK_7[7]},\, \gr{\RK_8[12]},\, \gr{\RK_8[15]},\, \gr{\RK_{10}[1]},\, \gr{X_6[9]}\bigr), \nonumber\\
  \widehat{\tau}_C &= \bigl(\rd{C[1]},\, \rd{\widehat{C}[4,10,11,13,14,15]},\, \rd{\widehat{\RK}_4[4]}\bigr), \label{eq:10r-skkr-seeds}\\
  \widehat{\tau}_M &= \bigl(\rd{\widehat{\RK}_0[0,5,10]},\, \rd{\RK_0[15]},\, \rd{\widehat{\RK}_2[13,14]},\, \rd{\widehat{Z}_3[0,8,12]},\, \rd{\widehat{Z}_2[0,13,10]}\bigr). \nonumber
\end{align}
By the \AESb{} key-schedule identity $\RK_9^{(1)} = \RK_{10}^{(1)} \xor \RK_4^{(1)}$ and $\widehat{Z}_9[8] = \widehat{Z}_9[12] = 0$, the Blue part of $C[12]$ satisfies
\begin{equation}
  \widehat{C}[12] \;=\; \gy{\widehat{C}[8]} \xor \gy{\widehat{\RK}_{10}[4]} \xor \rd{\widehat{\RK}_4[4]}.
  \label{eq:c12-10r}
\end{equation}
Hence $R_1$ reconstructs all $16$ bytes of $C$ from $(F_C, F_{\mathrm{pass}}, \gy{\widehat{\RK}_{10}[4]}, \widehat{\tau}_C, u_R)$ without touching $\widehat{\tau}_M$, leaving $g - |\widehat{\tau}_C| = 13$ free Blue bytes and isolating $\mathcal{T}_{\mathrm{data}}$ lookups to $2^{72}$ tuples per outer slice.

\paragraph{Cross-Round Linear Eliminations.}
Aside from single-column $4$-of-$8$ MDS inversions and elementary \AESb{} key-schedule identities, the entire $10$-round Blue deduction uses only two cross-round column differences:
\begin{enumerate}
  \item \textbf{Outer-loop relation $\Delta^{(A)}$ (Step~6, amortized $1/256$).}
  Define $\Delta^{(A)} := V_8^{(2)} \xor V_7^{(1)}$ and $\zeta^{(A)} := \IMC(\Delta^{(A)}) = Z_8^{(2)} \xor Z_7^{(1)}$.
  Because the \AESb{} key schedule satisfies $\widehat{\RK}_9^{(2)} \xor \RK_8^{(1)} = \widehat{\RK}_9^{(3)}$, we have $\Delta^{(A)} = \widehat{X}_9^{(2)} \xor X_8^{(1)} \xor \widehat{\RK}_9^{(3)}$.
  After Step~5, four of the eight coordinates are known:
  \begin{align}
    \Delta^{(A)}_1 &= X_9[9] \xor X_8[5] \xor \RK_9[13], &
    \Delta^{(A)}_2 &= X_9[10] \xor X_8[6] \xor \RK_9[14], \nonumber\\
    \zeta^{(A)}_0 &= Y_8[8] \xor Z_7[4], &
    \zeta^{(A)}_1 &= Y_8[13] \xor Z_7[5].
    \label{eq:delta-a-10r}
  \end{align}
  Standard $4$-of-$8$ MDS inversion resolves $\Delta^{(A)}_0$, yielding $V_7[4]$ and $\bl{\mathbf{X_8[4]}}$ directly:
  \begin{align}
    V_7[4] &= V_8[8] \xor \hex{d1}\,\Delta^{(A)}_1 \xor \hex{b9}\,\Delta^{(A)}_2 \xor \hex{6a}\,\zeta^{(A)}_0 \xor \hex{03}\,\zeta^{(A)}_1, \nonumber\\
    \bl{\mathbf{X_8[4]}} &= V_7[4] \xor \RK_8[4].
    \label{eq:x84-solve-10r}
  \end{align}

  \item \textbf{Post-table relation $\Delta^{(B)}$ (Step~9).}
  After retrieving $(x_0, x_1, x_2)$ in Step~8 and closing local waves, form $\Delta^{(B)} := V_7^{(0)} \xor \widehat{V}_6^{(3)}$.
  By the \AESb{} key schedule, $\widehat{\RK}_8^{(0)} \xor \widehat{\RK}_7^{(3)} = \widehat{\RK}_9^{(0)} \xor \widehat{\RK}_9^{(2)}$, and since $\widehat{X}_8[0] = 0$, rows~$0$ and~$1$ of $\Delta^{(B)}$ are known:
  \begin{align}
    \Delta^{(B)}_0 &= X_7[12] \xor \widehat{\RK}_9[0] \xor \widehat{\RK}_9[8], \nonumber\\
    \Delta^{(B)}_1 &= X_7[13] \xor X_8[1] \xor \widehat{\RK}_9[1] \xor \RK_9[9].
    \label{eq:delta-b-10r}
  \end{align}
  Applying the elementary $\MC$ identities $V_7[0] \xor V_7[1] = \hex{03}\,Z_7[0] \xor Z_7[1] \xor \hex{02}\,Z_7[2]$ and $\widehat{V}_6[12] \xor \widehat{V}_6[13] \xor \widehat{V}_6[14] = \hex{03}\,Z_6[15]$ (from $\lk{\widehat{Z}_6[12]} = 0$) immediately resolves $\widehat{V}_6[14]$:
  \begin{equation}
    \widehat{V}_6[14] \;=\; \Delta^{(B)}_0 \xor \Delta^{(B)}_1 \xor \hex{03}\,Z_7[0] \xor Z_7[1] \xor \hex{02}\,Z_7[2] \xor \hex{03}\,Z_6[15],
    \label{eq:v614-solve-10r}
  \end{equation}
  after which single-column MDS and local propagation complete every remaining byte down to $\widehat{Y}_1[0]$.
\end{enumerate}

\paragraph{Precomputed 21-Byte Root Table.}
Tracing $(x_0, x_1, x_2) = (Z_5[11], X_7[0], Z_5[10])$ from Steps~2--7 to $F_{\mathrm{tbl}} = (\lk{\widehat{Z}_5[0]}, \lk{\widehat{Z}_4[0]}, \lk{\widehat{Z}_4[4]}) = 0^3$ crosses exactly $21$ pure-Blue S-boxes, setting $u := \hex{7b}\,x_0 \xor \hex{7a}\,x_2$ and $w := e_5 \xor e_7 \xor e_9$:
{\scriptsize
\begin{alignat*}{2}
  e_1 &= S^{-1}(x_2) = X_5[2], &\;
  e_2 &= S(x_1) = Z_7[0], \\
  e_3 &= S^{-1}(x_0) = X_5[7], &\;
  e_4 &= S^{-1}(u \xor c_4) = X_7[3], \\
  e_5 &= S^{-1}(u \xor c_5) = X_7[14], &\;
  e_6 &= S^{-1}(u \xor c_6) = X_8[7], \\
  e_7 &= S^{-1}(u \xor c_7) = X_8[2], &\;
  e_{12} &= S(\hex{79}\,(x_0 \xor x_2) \xor e_6 \xor c_{12}) = Z_6[15], \\
  e_{14} &= S(\hex{8e}\,(x_0 \xor x_2) \xor e_9 \xor c_{14}) = Z_7[2], &\;
  e_{10} &= S^{-1}(\hex{09}\,x_1 \xor \hex{0d}\,(e_4 \xor e_6) \xor c_{10}) = X_6[5], \\
  e_8 &= S^{-1}(u \xor \hex{0b}\,x_1 \xor \hex{0e}\,(e_4 \xor e_6) \xor c_8) = X_6[15], &\;
  e_{11} &= S^{-1}(\hex{0e}\,x_1 \xor \hex{09}\,(e_4 \xor e_6) \xor c_{11}) = X_6[0],
\end{alignat*}\vspace{-1.2\baselineskip}
\begin{align*}
  e_9 &= S^{-1}(u \xor \hex{0d}\,x_1 \xor \hex{0b}\,(e_4 \xor e_6) \xor c_9) = X_6[10], \\
  e_{13} &= S^{-1}(\hex{f6}\,(x_0 \xor x_2) \xor \hex{26}\,e_2 \xor \hex{9e}\,w \xor c_{13}) = X_6[1], \\
  e_{15} &= S^{-1}(\hex{95}\,(x_0 \xor x_2) \xor \hex{0b}\,e_9 \xor \hex{09}\,e_{11} \xor \hex{0e}\,e_{13} \xor c_{15}) = X_5[5], \\
  e_{16} &= S^{-1}(x_2 \xor \hex{9f}\,e_2 \xor \hex{4f}\,w \xor e_{14} \xor c_{16}) = X_6[6], \\
  e_{17} &= S^{-1}(x_0 \xor \hex{f7}\,e_2 \xor \hex{f6}\,w \xor e_{12} \xor c_{17}) = X_7[15], \\
  e_{18} &= S^{-1}(\hex{92}\,(x_0 \xor x_2) \xor \hex{09}\,(e_5 \xor e_9 \xor e_{16}) \xor \hex{0d}\,e_{10} \xor e_{12} \xor \hex{0e}\,e_{17} \xor c_{18}) = X_5[3], \\
  e_{19} &= S^{-1}(\hex{9c}\,(x_0 \xor x_2) \xor \hex{0d}\,(e_5 \xor e_9 \xor e_{16}) \xor \hex{0b}\,e_{10} \xor \hex{09}\,e_{17} \xor c_{19}) = X_5[4], \\
  e_{20} &= S^{-1}(\hex{15}\,x_0 \xor \hex{14}\,x_2 \xor \hex{9f}\,e_2 \xor \hex{41}\,(e_5 \xor e_9) \xor \hex{4f}\,e_7 \xor \hex{0b}\,(e_8 \xor e_{17}) \xor e_{14} \xor c_{20}) = X_5[6], \\
  e_{21} &= S^{-1}(\hex{63}\,(x_0 \xor x_2) \xor \hex{26}\,e_2 \xor \hex{95}\,(e_5 \xor e_9) \xor \hex{9e}\,e_7 \xor \hex{0d}\,(e_8 \xor e_{17}) \xor c_{21}) = X_5[1].
\end{align*}
}
The three conditions $F_{\mathrm{tbl}} = 0^3$ reduce identically to the trivariate system
\begin{align}
  \lk{\widehat{Z}_5[0]} &= \hex{9c}\,(x_0 \xor x_2) \xor \hex{0d}\,e_9 \xor \hex{0e}\,e_{11} \xor \hex{0b}\,e_{13} \xor c_{\mathrm{out},0} = 0, \nonumber\\
  \lk{\widehat{Z}_4[0]} &= \hex{0d}\,(e_1 \xor e_5) \xor \hex{09}\,(e_6 \xor e_{17} \xor e_{18}) \xor \hex{0b}\,e_{21} \xor c_{\mathrm{out},1} = 0, \label{eq:10r-root-sys}\\
  \lk{\widehat{Z}_4[4]} &= \hex{09}\,(e_3 \xor e_6 \xor e_{17}) \xor \hex{0d}\,(e_5 \xor e_{20}) \xor \hex{0b}\,e_{15} \xor \hex{0e}\,e_{19} \xor c_{\mathrm{out},2} = 0, \nonumber
\end{align}
governed by exactly $21$ byte parameters $\mathbf{c} = (c_4,\dots,c_{21}, c_{\mathrm{out},0}, c_{\mathrm{out},1}, c_{\mathrm{out},2}) \in \F_{2^8}^{21}$ with zero extra S-boxes.
Using $\widehat{V}_5[8] = \widehat{\RK}_6[8]$ and the short pre-table auxiliaries from Steps~2--7
{\scriptsize
\begin{align*}
  v_{8,9}^\circ &= \widehat{\RK}_9[1] \xor X_9[9] \xor \gr{X_6[9]} \xor \hex{f7}\,\widehat{\RK}_6[8], \quad
  v_{8,10}^\circ = Y_8[8] \xor Y_8[13] \xor \hex{02}\,c_7 \xor \hex{03}\,c_6, \\
  v_{7,5}^\circ &= v_{8,9}^\circ \xor \Delta^{(A)}_1, \quad
  v_{7,6}^\circ = v_{8,10}^\circ \xor \Delta^{(A)}_2, \quad
  v_{7,7}^\circ = \hex{03}\,Z_7[4] \xor Z_7[5] \xor c_5 \xor \hex{02}\,c_4, \\
  d_0 &= X_7[12] \xor \widehat{\RK}_9[0] \xor \widehat{\RK}_9[8], \quad
  d_1 = X_7[13] \xor X_8[1] \xor \gr{X_6[9]}, \\
  r_2 &= X_9[10] \xor v_{8,10}^\circ \xor S(\gr{\RK_8[15]}) \xor \hex{f6}\,\widehat{\RK}_6[8], \\
  \mathbf{p} &= \bigl(\RK_7[0],\, X_7[1] \xor \RK_8[9] \xor X_8[5] \xor v_{7,5}^\circ,\, \\
             &\qquad X_7[2] \xor \RK_8[10] \xor X_8[6] \xor v_{7,6}^\circ,\, \RK_8[11] \xor v_{7,7}^\circ\bigr)^\top, \\
  \mathbf{s} &= \bigl(\widehat{\RK}_6[0],\, \widehat{\RK}_6[1],\, X_6[2] \xor r_2 \xor S(\gr{\RK_7[7]}),\, \widehat{V}_5[3]\bigr)^\top, \\
  \mathbf{r} &= \bigl(X_6[4] \xor X_7[12] \xor \widehat{\RK}_7[8],\, X_7[13] \xor \widehat{\RK}_7[9],\, r_2,\, X_6[7] \xor \widehat{\RK}_7[11]\bigr)^\top, \\
  \mathbf{q} &= \bigl(d_0 \xor \RK_8[4],\, X_6[13] \xor \widehat{\RK}_9[1] \xor \RK_9[13] \xor X_7[13], \\
             &\qquad X_6[14] \xor r_2 \xor \RK_9[14] \xor S(\gr{\RK_8[15]}),\, \widehat{\RK}_9[3] \xor \RK_9[15]\bigr)^\top,
\end{align*}
}
the $21$ parameters evaluate in closed form as
{\scriptsize
\begin{align}
  c_7 &= \hex{8c}\,Y_8[8] \xor \hex{8d}\,(Y_8[13] \xor V_8[8] \xor v_{8,9}^\circ), \quad
  c_6 = c_7 \xor \hex{02}\,Y_8[8] \xor \hex{03}\,Y_8[13] \xor V_8[8], \nonumber\\
  c_5 &= \hex{8d}\,(V_7[4] \xor v_{7,5}^\circ \xor \hex{03}\,Z_7[4] \xor Z_7[5]), \quad
  c_4 = V_7[4] \xor \hex{02}\,Z_7[4] \xor \hex{03}\,Z_7[5] \xor c_5, \nonumber\\
  (c_{11}, c_{10}, c_9, c_8)^\top &= \IMC(\mathbf{p}), \quad
  c_{12} = \hex{f6}\,\widehat{\RK}_6[8] \xor \widehat{\RK}_9[3] \xor \RK_9[15] \xor v_{7,7}^\circ, \nonumber\\
  c_{13} &= \hex{4f}\,d_1 \xor \hex{f6}\,d_0 \xor Z_7[1], \quad
  c_{14} = \widehat{V}_6[10] \xor r_2, \quad
  (c_{\mathrm{out},0}, c_{15}) = \IMC_{0,1}(\mathbf{s}), \label{eq:10r-21params}\\
  c_{16} &= \hex{27}\,d_1 \xor \hex{f6}\,(d_0 \xor \widehat{\RK}_6[8]), \quad
  c_{17} = \hex{f6}\,(d_1 \xor d_0 \xor \widehat{\RK}_6[8]), \quad
  (c_{19}, c_{18}) = \IMC_{0,3}(\mathbf{r}), \nonumber\\
  c_{21} &= c_{13} \xor \IMC_1(\mathbf{q}), \quad
  c_{20} = c_{16} \xor \IMC_2(\mathbf{q}), \nonumber\\
  c_{\mathrm{out},1} &= Z_7[4] \xor \IMC_0\bigl(X_7[12] \xor \widehat{\RK}_7[8] \xor \widehat{\RK}_6[8] \xor V_7[4], \nonumber\\
                     &\qquad X_7[13] \xor X_8[5] \xor \widehat{\RK}_9[1] \xor \RK_9[13] \xor \widehat{\RK}_7[9], \nonumber\\
                     &\qquad X_8[6] \xor \RK_9[14] \xor S(\gr{\RK_8[15]}),\, \widehat{\RK}_9[3] \xor \RK_9[15] \xor \widehat{\RK}_7[11]\bigr)^\top, \nonumber\\
  c_{\mathrm{out},2} &= Z_7[4] \xor \IMC_0\bigl(d_0 \xor \RK_8[4] \xor \widehat{\RK}_6[8] \xor V_7[4],\, X_7[13] \xor X_8[5], \nonumber\\
                     &\qquad X_8[6],\, \widehat{\RK}_9[3] \xor \RK_9[15] \xor \widehat{\RK}_7[11] \xor \RK_3[15]\bigr)^\top. \nonumber
\end{align}
}
Since the three terms $c_{\mathrm{out},0}, c_{\mathrm{out},1}, c_{\mathrm{out},2}$ enter~\eqref{eq:10r-root-sys} linearly, sweeping $(c_4,\dots,c_{21}, x_0, x_1, x_2) \in \F_{2^8}^{21}$ once offline populates a universal $2^{168}$-entry lookup table $\mathcal{T}[\mathbf{c}]$ storing all valid root triples $(x_0, x_1, x_2)$.
Building $\mathcal{T}$ takes $(21/188 + 1.000) \cdot 2^{168} \approx 2^{168.2}$ encryptions and $2^{168}$ three-byte entries ($2^{165.6}$ state blocks), completely independent of $K^*$, $\mathcal{T}_{\mathrm{data}}$, and all $2^{24}$ passes $(c_{\mathrm{pass}}, p_1, p_2)$.
Querying $\mathcal{T}[\mathbf{c}]$ in Step~8 returns all solutions $(x_0, x_1, x_2)$ with expected multiplicity $1.00$.

\begin{figure}[p]
\centering
\resizebox{\textwidth}{!}{%
\includegraphics{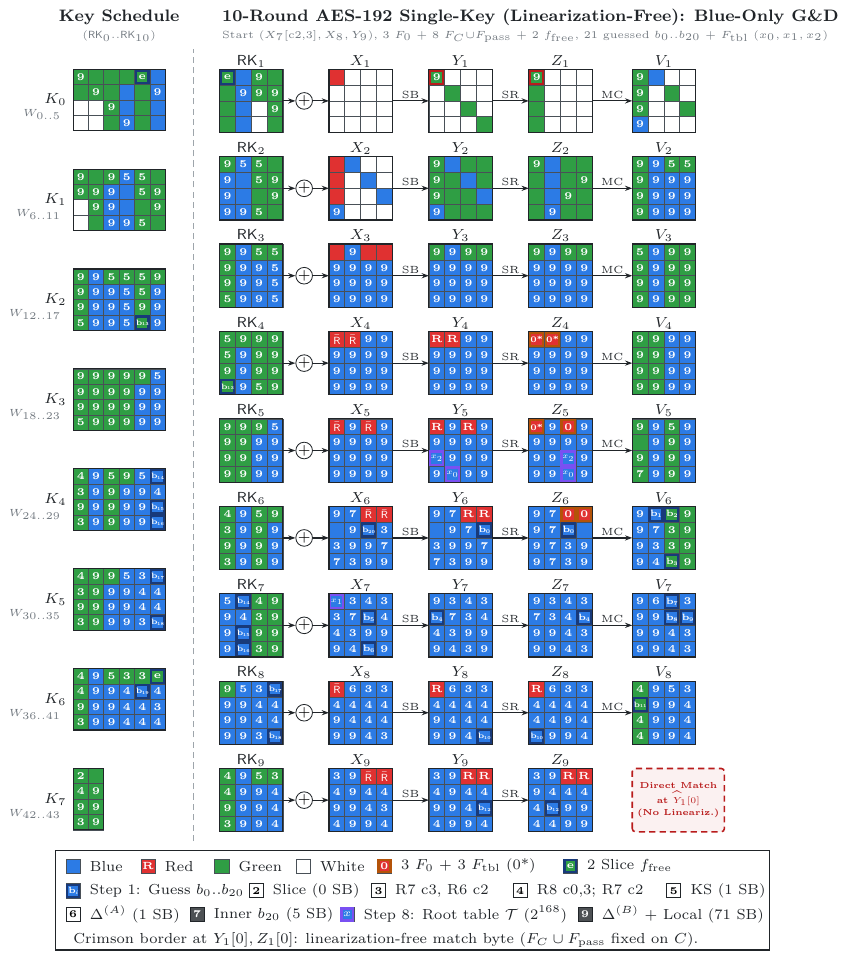}%
}
\caption{Blue-only guess-and-determine enumeration (Steps~1--9) for $10$-round \AESb{} key recovery (Table~\ref{tab:blue-eqs-10r-skkr}).}
\label{fig:solver10r-skkr}
\end{figure}

\paragraph{Decoupled Red-First Evaluation.}
Fig.~\ref{fig:solver10r-skkr} depicts the $9$-step Blue-only deduction, Table~\ref{tab:blue-eqs-10r-skkr} lists its explicit equations, and Table~\ref{tab:red-eqs-10r-skkr} gives $R_1$ ciphertext reconstruction and $R_2$ matching equations.
Placing $b_{20} = \gr{X_6[9]}$ innermost moves Steps~3--6 ($45$ S-boxes, including $\Delta^{(A)}$) outside the $256$-way loop ($45/256 \approx 0.176$ S-boxes amortized).
This leaves only $5$ S-boxes before the root-table lookup (Step~7) and $71$ required S-boxes after the lookup (Step~9, omitting $S(\RK_1[4,6,7])$, $X_6[1]$, $X_2[4..15]$, and Rounds~$0$--$1$), totaling $76.176$ S-boxes ($76.176/188 = 0.405$ encryptions).
On the Red side, $R_1$ uses one $2^8$-entry per-slice table $s_{10}[u_R]$ to reconstruct $C$ on $2^{72}$ tuples $(\widehat{\tau}_C, u_R)$ per slice with zero dependence on $\widehat{\tau}_M$.
Probing $\mathcal{T}_{\mathrm{data}}[C]$ thus requires only $2^{72}$ reads per slice ($2^{88}$ total in Mode~I, $2^{90}$ across four passes in Mode~II).
On each hit, $R_2$ evaluates $Y_1^{\mathrm{data}}[0]$ in $5$ forward S-boxes over the six key bytes $\widehat{\tau}_{M,1}$ (using two $2^{16}$-entry per-slice tables $K_0, K_5$ for $\RK_0[0,5]$) on at most $2^{120}$ tuples per slice ($2^{130.8}$ encryptions total).
Expanding the six state bytes $\widehat{\tau}_{M,2}$ with $\rd{\widehat{Z}_2[10]}$ innermost evaluates only $1$ direct inverse S-box ($\widetilde{X}_2[2]$) per $\mathcal{H}_R$ insertion ($1/188 = 0.005$ encryptions), with zero auxiliary large tables and zero small-table lookups in the innermost loop.

\begin{table}[p]
\centering
\caption{Blue-only guess-and-determine equations for Steps~1--9 of $10$-round \AESb{} key recovery (Fig.~\ref{fig:solver10r-skkr}, zero data accesses).}
\label{tab:blue-eqs-10r-skkr}
\scriptsize
\setlength{\tabcolsep}{2.3pt}
\renewcommand{\arraystretch}{0.96}

\end{table}

\begin{table}[!htbp]
\centering
\caption{Decoupled Red-first ciphertext reconstruction ($R_1$) and matching equations ($R_2$) for $10$-round \AESb{} key recovery.}
\label{tab:red-eqs-10r-skkr}
\footnotesize
\setlength{\tabcolsep}{3.4pt}
\renewcommand{\arraystretch}{1.13}
%
\end{table}

\subsection{Attack Procedure and Complexity}
\label{sec:aes192-10r-skkr-comp}

Algorithm~\ref{algnum:10r192-skkr} (Fig.~\ref{alg:10r192-skkr}) specifies the unified dual-mode procedure on $10$-round \AESb{}.
Table~\ref{tab:cost10r-skkr} gives the exact S-box and memory-access accounting for Mode~I (chosen-ciphertext, $D = 2^{88}$, $r = 1$) and Mode~II (passive known-plaintext, $D = 2^{126}$, $r = 4$) under the $188$-S-box reference unit ($160$ state plus $28$ key-schedule S-boxes).
Large-table accesses ($\mathcal{T}$, $\mathcal{H}_R$, $\mathcal{T}_{\mathrm{data}}$) and small per-slice tables ($\le 2^{17.0}$ entries) follow Sect.~\ref{sec:notation}.

\paragraph{Memory Complexity.}
Offline, the universal $21$-byte root table $\mathcal{T}$ stores $2^{168}$ three-byte triples $(x_0, x_1, x_2)$ ($2^{165.6}$ state blocks).
In the data phase, $\mathcal{T}_{\mathrm{data}}$ stores $P[0,5,10,15]$ (four-byte entries) for $2^{88}$ ciphertexts in Mode~I ($2^{86.0}$ blocks) or $2^{86}$ retained ciphertexts in Mode~II ($2^{84.0}$ blocks).
Online, each outer slice clears and populates $\mathcal{H}_R[\widehat{\tau}_C, \widehat{\tau}_M, \widetilde{\sigma}]$ with one-byte entries $u_R$:
\begin{itemize}
  \item \textbf{Mode~I (CC, $D = 2^{88}$):} $\mathcal{H}_R$ holds $2^{168}$ one-byte entries ($2^{164.0}$ blocks), so peak simultaneous memory ($\mathcal{T} + \mathcal{H}_R$) is $M_{\mathrm{CC}} = (3/16 + 1/16) \cdot 2^{168} = 2^{166.0}$ state blocks ($2^{169.0}$ total entries).
  \item \textbf{Mode~II (KP, $D = 2^{126}$):} $\mathcal{H}_R$ holds $2^{166}$ one-byte entries ($2^{162.0}$ blocks), so peak simultaneous memory ($\mathcal{T} + \mathcal{H}_R$) is $M_{\mathrm{KP}} = (3/16 + 1/64) \cdot 2^{168} = 2^{165.7}$ state blocks ($2^{168.3}$ total entries).
\end{itemize}
All three per-slice tables ($s_{10}, K_0, K_5$) occupy at most $2^8 + 2 \cdot 2^{16}$ one-byte entries combined.

\paragraph{Time Complexity.}
Each outer slice ($N_{\mathrm{outer}} = 2^{16}$, $2^{168}$ Blue states per slice) evaluates $45/256$ S-boxes in Steps~3--6 ($0.0009$ encryptions), $5$ S-boxes in Step~7 ($0.0266$ encryptions), and $71$ S-boxes in Step~9 ($0.3777$ encryptions).
Total Blue cipher work is therefore $76.176$ S-boxes ($0.4052$ encryptions) per Blue state.
On the Red side, $R_1$ probes $\mathcal{T}_{\mathrm{data}}$ only $2^{72}$ times per slice ($2^{88.0}$ encryptions total in Mode~I, $2^{90.0}$ across four passes in Mode~II).
$R_2$ forward $Y_1^{\mathrm{data}}[0]$ takes $2^{130.8}$ encryptions total, while the nested backward expansion over $\rd{\widehat{Z}_2[10]}$ amortizes to $1 + 2/256 + 3/256^2 + 1/256^3 \approx 1.0079$ S-boxes ($0.0054$ encryptions) per $\mathcal{H}_R$ write.
Small per-slice tables ($s_{10}, K_0, K_5$) are read at most $2^{120}$ times per slice ($2^{136}$ total), contributing under $10^{-14} \cdot 2^{184}$.

Each $\mathcal{H}_R[\widehat{\tau}, \widehat{\sigma}]$ probe yields an expected $1.00$ candidate in Mode~I ($0.25$ in Mode~II), giving $2^{184}$ total matches tested against $(P_{\mathrm{chk}}^{(1)}, C_{\mathrm{chk}}^{(1)})$ in $1.000 \cdot 2^{184}$ encryptions.
Reconstructing all round keys $\RK_0..\RK_{10}$ from $(\widehat{\RK}_0..\widehat{\RK}_{10}, u_R)$ uses only $6$ Red key-schedule S-boxes, well below the $28$ key-schedule S-boxes of a fresh encryption.
Only $2^{184} / 2^{128} = 2^{56}$ false keys survive to $(P_{\mathrm{chk}}^{(2)}, C_{\mathrm{chk}}^{(2)})$, rejected in negligible time $2^{56}$.
Under Sect.~\ref{sec:notation}:
\begin{itemize}
  \item \textbf{Mode~I (CC, $D = 2^{88}$, $r = 1$, $63.2\%$ success):} Large-table accesses total $3.0000 \cdot 2^{184}$ ($1.0000$ $\mathcal{H}_R$ write, $1.0000$ $\mathcal{T}$ lookup, and $1.0000$ $\mathcal{H}_R$ probe), and cipher work totals $1.4106 \cdot 2^{184}$, yielding
  \[
    T_{\mathrm{CC}} \;=\; (1.4106 + 3.0000) \cdot 2^{184} \;=\; 4.4106 \cdot 2^{184} \;\approx\; 2^{186.1}.
  \]
  \item \textbf{Mode~II (KP, $D = 2^{126}$, $r = 4$, $63.2\%$ success):} Across $r = 4$ disjoint passes, large-table accesses total $9.0000 \cdot 2^{184}$ ($4 \times 0.25 = 1.0000$ $\mathcal{H}_R$ write, $4.0000$ $\mathcal{T}$ lookups, and $4.0000$ $\mathcal{H}_R$ probes), and cipher work totals $2.6261 \cdot 2^{184}$, yielding
  \[
    T_{\mathrm{KP}} \;=\; (2.6261 + 9.0000) \cdot 2^{184} \;=\; 11.6261 \cdot 2^{184} \;\approx\; 2^{187.5}.
  \]
\end{itemize}

\begin{figure}[t]
\hrule
\vspace{3pt}
\algtitle{algnum:10r192-skkr}{10-Round \AESb{} Single-Key Key-Recovery Attack}
\vspace{2pt}
\hrule
\vspace{3pt}
\begin{footnotesize}
\noindent\textbf{Input:} Decryption oracle $\mathcal{O}_{K^*}^{-1}$ on $\mathcal{C}$ (Mode~I, $D = 2^{88}$ CC) or $D = 2^{126}$ known pairs (Mode~II, KP), plus confirmation pairs $(P_{\mathrm{chk}}^{(1,2)}, C_{\mathrm{chk}}^{(1,2)})$. \quad \textbf{Output:} Secret key $K^*$.\par
\noindent\textbf{Offline (once):} Build the $2^{168}$-entry universal root table $\mathcal{T}[\mathbf{c}]$ solving~\eqref{eq:10r-root-sys} ($2^{168.2}$ enc., $2^{165.6}$ blocks).\par
\noindent\textbf{Data Phase:} Reserve two confirmation pairs $(P_{\mathrm{chk}}^{(1,2)}, C_{\mathrm{chk}}^{(1,2)})$ and populate $\mathcal{T}_{\mathrm{data}}[C] \leftarrow P[0,5,10,15]$ on $\mathcal{C}$ of~\eqref{eq:ct-subspace-10r}.
In Mode~I ($D = 2^{88}$ CC, $r = 1$), query $\mathcal{O}_{K^*}^{-1}$ on all $C \in \mathcal{C}$.
In Mode~II ($D = 2^{126}$ KP, $r = 4$), filter observed pairs to $C \in \mathcal{C}$ ($2^{86}$ expected).\par
\noindent\textbf{Online Key Recovery ($c_{\mathrm{pass}} \in \{0,\dots,r-1\}$, $p_1 = p_2 = 0$):}
\begin{enumerate}
  \item \textbf{for} $c_{\mathrm{pass}} = 0, \dots, r-1$ \textbf{and each} outer slice $f_{\mathrm{free}} = (\gy{\widehat{\RK}_{10}[4]}, \gy{\widehat{\RK}_1[0]}) \in \F_{2^8}^2$ (with~\eqref{eq:f0-10r-skkr} and~\eqref{eq:global-pin-10r} fixed) \textbf{do}
  \item \quad Execute Step~2 of Table~\ref{tab:blue-eqs-10r-skkr} ($0$ S-boxes), precompute small per-slice tables $s_{10}, K_0, K_5$ ($\le 2^{17.0}$ entries), and clear $\mathcal{H}_R$.
  \item \quad \textbf{for each} $(\widehat{\tau}_C, u_R) \in \F_{2^8}^9$ \textbf{do} reconstruct $C \in \mathcal{C}$ via Table~\ref{tab:red-eqs-10r-skkr} Part~B and \textbf{if} $C \in \mathcal{T}_{\mathrm{data}}$ \textbf{then}
  \item \qquad Read $P[0,5,10,15] \leftarrow \mathcal{T}_{\mathrm{data}}[C]$, and \textbf{for each} $\widehat{\tau}_{M,1} \in \F_{2^8}^6$ \textbf{do} compute $Y_1^{\mathrm{data}}[0]$ ($5$ S-boxes) and expand $\widehat{\tau}_{M,2} \in \F_{2^8}^6$ ($\rd{\widehat{Z}_2[10]}$ innermost, $1$ S-box) via Part~C, inserting $u_R$ into $\mathcal{H}_R[\widehat{\tau}_C, \widehat{\tau}_M, \widetilde{\sigma}]$.
  \item \quad \textbf{for each} outer $20$-byte assignment $\mathbf{b} \setminus \{b_{20}\} \in \F_{2^8}^{20}$ \textbf{do}
  \item \qquad Execute Steps~3--6 of Table~\ref{tab:blue-eqs-10r-skkr} ($45$ S-boxes, $\Delta^{(A)}$).
  \item \qquad \textbf{for each} $b_{20} = X_6[9] \in \F_{2^8}$ \textbf{do}
  \item \qquad\quad Execute Step~7 ($5$ S-boxes) and assemble $\mathbf{c} \in \F_{2^8}^{21}$ via~\eqref{eq:10r-21params}.
  \item \qquad\quad \textbf{for each} $(x_0, x_1, x_2) \in \mathcal{T}[\mathbf{c}]$ (expected $1$ triple) \textbf{do}
  \item \qquad\qquad Execute Step~9 ($71$ S-boxes, $\Delta^{(B)}$) to obtain $(\mathbf{x}, \widehat{\tau}, \widehat{\sigma} = \widehat{Y}_1[0])$.
  \item \qquad\qquad \textbf{for each} $u_R \in \mathcal{H}_R[\widehat{\tau}, \widehat{\sigma}]$ \textbf{do} recover $K$ from $(\mathbf{x}, u_R)$ and \textbf{return} $K$ if $E_K(P_{\mathrm{chk}}^{(1,2)}) = C_{\mathrm{chk}}^{(1,2)}$.
\end{enumerate}
\end{footnotesize}
\vspace{1pt}
\hrule
\caption{Unified dual-mode key-recovery procedure for $10$-round \AESb{}.}
\label{alg:10r192-skkr}
\end{figure}

\begin{table}[t]
\centering
\caption{Complexity accounting for $10$-round \AESb{} key recovery ($N_{\mathrm{outer}}{=}2^{16}$ slices, $M_{\mathrm{CC}}{=}2^{166.0}$ and $M_{\mathrm{KP}}{=}2^{165.7}$ blocks, $63.2\%$ success).}
\label{tab:cost10r-skkr}
\scriptsize
\setlength{\tabcolsep}{1.5pt}
\renewcommand{\arraystretch}{1.13}

\end{table}

\clearpage
\section{Key-Recovery Attacks on 9- and 8-Round \AESb{}}
\label{sec:aes192-8r-9r-skkr}

This section presents single-key known-plaintext attacks on $9$-round (Sect.~\ref{sec:aes192-9r-skkr}) and $8$-round (Sect.~\ref{sec:aes192-8r-skkr}) \AESb{} without precomputed root tables.
Both use only single-column MDS inversions and direct key-schedule identities.

\subsection{9-Round \AESb{}}
\label{sec:aes192-9r-skkr}

\begin{figure}[p]
\centering
\resizebox{\textwidth}{!}{%
\includegraphics{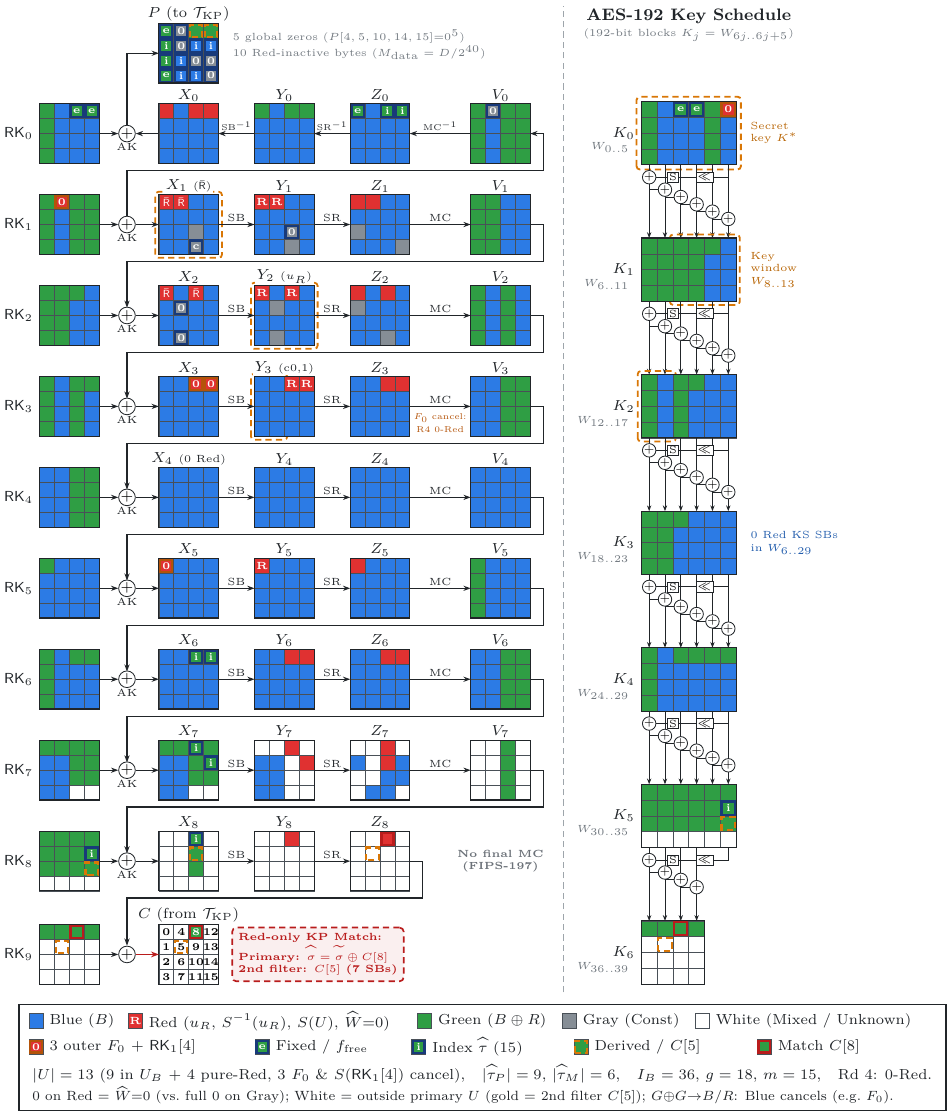}%
}
\caption{Single-key known-plaintext MITM characteristic for $9$-round \AESb{} starting from $(X_1, Y_2, Y_3[0..7])$ with Round-$4$ cancellation, matching at $C[8]$, and secondary filtering at $C[5]$.}
\label{fig:trail9r-192-skkr}
\end{figure}

\paragraph{MITM Characteristic.}
Fig.~\ref{fig:trail9r-192-skkr} shows our $9$-round single-key known-plaintext MITM characteristic starting from the $2.5$-round bijective initial structure spanning Rounds~$1$--$3$:
\[
  \bigl(X_1[0..15],\; Y_2[0..15],\; Y_3[0..7]\bigr) \;\in\; \F_{2^8}^{40}.
\]
Evaluating
\begin{align}
  \RK_2[0..15] &= \MC(\SR(\SB(X_1))) \xor \ISB(Y_2), \label{eq:dis25-9r192-rk2}\\
  \RK_3[0..7]  &= \MC(\SR(Y_2))[0..7] \xor \ISB(Y_3[0..7]) \label{eq:dis25-9r192-rk3}
\end{align}
produces six consecutive key columns $(\RK_2^{(0..3)}, \RK_3^{(0)}, \RK_3^{(1)})$ that expand bidirectionally to $\RK_0..\RK_9$ (recovering $K = (\RK_0, \RK_1^{(0)}, \RK_1^{(1)})$), decrypting $X_1$ backward recovers $P = X_0 \xor \RK_0$, and encrypting $Y_2$ forward through Rounds~$3$--$8$ yields $C = \SR(Y_8) \xor \RK_9$.

Across Rounds~$1$ and~$2$, we restrict four starting bytes to a one-byte nonlinear Red relation with zero Blue part:
\begin{equation}
  X_1[0] = X_1[4] = S^{-1}(u_R), \qquad
  Y_2[0] = Y_2[8] = u_R, \qquad u_R \in \F_{2^8},
  \label{eq:curve9r-192}
\end{equation}
leaving $I_B = 40 - 4 = 36$ free Blue starting bytes $\mathbf{x} \in \F_{2^8}^{36}$.
Write $v(u_R) := (\hex{02}\,u_R, u_R, u_R, \hex{03}\,u_R)^\top$ and $e_0(u_R) := (S^{-1}(u_R), 0, 0, 0)^\top$.
Under~\eqref{eq:hat-split}, relation~\eqref{eq:curve9r-192}, three outer zero-Blue conditions, and one global zero constraint cancel Round~$4$ completely, create a $24$-word S-box-free key channel, and leave ten plaintext bytes Red-inactive:
\begin{enumerate}
  \item \textbf{A $24$-word S-box-free key channel and ten Red-inactive plaintext bytes.}
  By~\eqref{eq:dis25-9r192-rk2}--\eqref{eq:dis25-9r192-rk3}, $Y_1[0,4] = u_R$ and $X_2[0,8] = S^{-1}(u_R)$ yield $\widetilde{\RK}_2^{(0)} = v(u_R) \xor e_0(u_R)$, $\widetilde{\RK}_2^{(1)} = v(u_R)$, $\widetilde{\RK}_2^{(2)} = e_0(u_R)$, $\widetilde{\RK}_2^{(3)} = 0$, $\widetilde{\RK}_3^{(0)} = v(u_R)$, and $\widetilde{\RK}_3^{(1)} = 0$.
  Zero columns at $\widetilde{\RK}_2^{(3)}, \widetilde{\RK}_4^{(1)}, \widetilde{\RK}_5^{(3)}$ bypass $\SW$ at $\RK_3^{(0)}, \RK_4^{(2)}, \RK_6^{(0)}$, so all $24$ consecutive key columns $\RK_1^{(2)}..\RK_7^{(1)}$ cross zero Red-active S-boxes.
  Backward into Round~$1$, $\widetilde{\RK}_1^{(0)} = v(u_R) \xor e_0(u_R)$ and $\widetilde{\RK}_1^{(1)} = e_0(u_R)$ cancel $\widetilde{X}_1[0,4] = S^{-1}(u_R)$ identically, leaving $\widetilde{V}_0^{(0,2,3)} = v(u_R)$ and $\widetilde{V}_0^{(1)} = 0$, hence $\widetilde{Z}_0[0,8,12] = u_R$ only.
  Globally fixing $\gy{V_0[4]} = 0$ forces $\widehat{\RK}_1[4] = 0$, so $\RK_1[4] = S^{-1}(u_R)$ and $S(\RK_1[4]) = u_R$ cancels analytically inside $W_0 = W_6 \xor \SW(\RW(W_5)) \xor (\hex{01},0,0,0)^\top$.
  Consequently, $\widetilde{\RK}_0^{(0)} = (\hex{02}\,u_R, u_R, u_R, \hex{02}\,u_R)^\top$, $\widetilde{\RK}_0^{(1)} = 0$, and $\widetilde{\RK}_0^{(2,3)} = e_0(u_R)$, leaving the ten plaintext bytes $P[4..7,9..11,13..15]$ Red-inactive.

  \item \textbf{Three outer zero-Blue conditions and complete Round-4 cancellation.}
  Forward from Round~$2$, $\widetilde{V}_2^{(0,2)} = v(u_R)$ and $\widetilde{\RK}_3^{(0..3)} = (v(u_R), 0, v(u_R) \xor e_0(u_R), e_0(u_R))$ leave only $\widetilde{X}_3[8,12] = S^{-1}(u_R)$ active in Round~$3$.
  Fixing the three outer zero-Blue conditions
  \begin{equation}
    F_0 \;=\; \bigl\{\lk{\widehat{X}_3[8]},\, \lk{\widehat{X}_3[12]},\, \lk{\widehat{X}_5[0]}\bigr\} \;=\; 0^3
    \label{eq:f0-9r-192}
  \end{equation}
  forces $Y_3[8] = Y_3[12] = u_R$, so $\widetilde{V}_3^{(2,3)} = v(u_R)$ cancels $\widetilde{\RK}_4^{(2,3)} = v(u_R)$ identically and makes Round~$4$ completely Red-inactive ($\widetilde{X}_4 = \widetilde{Y}_4 = \widetilde{Z}_4 = \widetilde{V}_4 = 0$).
  In Round~$5$, only $\widetilde{X}_5[0] = \widetilde{\RK}_5[0] = S^{-1}(u_R)$ enters, so $\lk{\widehat{X}_5[0]} = 0$ forces $Y_5[0] = u_R$, cancels $\widetilde{\RK}_6^{(0)} = v(u_R)$, and isolates Round~$6$ to $\widetilde{X}_6[8,12] = S^{-1}(u_R)$.
  Together,~\eqref{eq:curve9r-192} and~\eqref{eq:f0-9r-192} are equivalent to the seven-byte equality
  \begin{equation}
    Y_1[0] = Y_1[4] = Y_2[0] = Y_2[8] = Y_3[8] = Y_3[12] = Y_5[0] = u_R.
    \label{eq:7byte-eq-9r192}
  \end{equation}
  No precomputed root table is required ($F_{\mathrm{tbl}} = \emptyset$).

  \item \textbf{Primary matching at $C[8]$ and secondary filtering at $C[5]$.}
  At $\RK_7^{(2)}$, the key-schedule S-box $S(\RK_7[4])$ affects only row~$3$ of $\RK_7^{(2)}..\RK_8^{(3)}$ and never enters the match path.
  Forward from $X_6[8,12]$, only $X_7[8,13]$ and $X_8[8]$ feed $Z_8[8] = Y_8[8]$, while $\SW(\RK_8^{(3)})$ feeds row~$0$ of $\RK_9$ solely through $S(\RK_8[13])$.
  Because $\widehat{Y}_8[8] = 0$, the ciphertext byte $C[8] = Y_8[8] \xor \RK_9[8]$ separates directly as
  \begin{equation}
    \widehat{\sigma} \;:=\; \widehat{\RK}_9[8] \;=\; \widetilde{\sigma} \xor C[8], \qquad
    \widetilde{\sigma} \;:=\; \widetilde{Y}_8[8] \xor \widetilde{\RK}_9[8].
    \label{eq:match9r-192}
  \end{equation}
  Whenever~\eqref{eq:match9r-192} holds, we immediately test the adjacent ciphertext byte $C[5] = Y_8[9] \xor \RK_9[5]$, which shares $X_6[8,12]$ and $X_7[8,13]$ and requires only two additional forward S-boxes ($X_8[9]$ and $\RK_8[14]$).
\end{enumerate}

Counting all Red-active S-boxes contributing to $P$ and $C[8]$ yields $|U| = 13$ ($4$ pure-Red starting S-boxes $X_1[0,4], Y_2[0,8]$ while $F_0$ and $S(\RK_1[4])$ cancel analytically) with nine Blue-dependent S-boxes:
\begin{equation}
  U_B \;=\; \bigl\{Z_0[0],\, Z_0[8],\, Z_0[12],\, \RK_8[13],\, X_6[8],\, X_6[12],\, X_7[8],\, X_7[13],\, X_8[8]\bigr\}.
  \label{eq:ub-9r-192}
\end{equation}
All nine Blue inputs of $U_B$ appear directly in $(f_{\mathrm{free}}, \widehat{\tau})$.

\paragraph{Full-Key Coverage.}
Within the $18$-byte outer basis $f$, we globally fix $13$ bytes ($F_0$ together with $F_P$ and $F_S$):
\begin{align}
  F_0 &= \bigl\{\lk{\widehat{X}_3[8]},\, \lk{\widehat{X}_3[12]},\, \lk{\widehat{X}_5[0]}\bigr\} = 0^3, \nonumber\\
  F_P &= \bigl\{\gy{P[4]},\, \gy{P[5]},\, \gy{P[10]},\, \gy{P[14]},\, \gy{P[15]}\bigr\} = 0^5, \label{eq:global-pin-9r192}\\
  F_S &= \bigl\{\gy{V_0[4]} = 0,\, \gy{X_1[11]} = c_{\mathrm{pass}},\, \gy{X_2[5]} = 0,\, \gy{X_2[7]} = 0,\, \gy{Y_1[10]} = 0\bigr\}, \nonumber
\end{align}
leaving the five-byte outer slice $f_{\mathrm{free}} = \{\gy{\widehat{P}[0]}, \gy{\widehat{P}[3]}, \gy{\widehat{\RK}_0[8]}, \gy{\widehat{\RK}_0[12]}, \gy{\widehat{Z}_0[0]}\}$ ($N_{\mathrm{outer}} = 2^{40}$ slices per pass).
Although $\widehat{\RK}_1[4] = \gy{V_0[4]} = 0$ lies in the fixed outer span, $\RK_1[4] = \widehat{\RK}_1[4] \xor S^{-1}(u_R)$ carries active Red dependence, so sweeping $u_R \in \F_{2^8}$ uniquely covers every value of $K^*[20]$.
The $13$ global constraints reduce the $37$-byte parameter space to $2^{192}$ candidate $(P, K)$ pairs per pass ($2^{40}$ slices $\times$ $2^{144}$ Blue states $\times$ $2^8$ values of $u_R$).
For any fixed secret key $K^*$ and pass constant $c_{\mathrm{pass}} \in \F_{2^8}$, $u_R = S(\RK_1[4])$ is uniquely fixed, leaving $16$ state and plaintext equations in the $16$ plaintext bytes and an expected $1.0$ valid plaintext $P^*$ in the full codebook.
With $D = 2^{126}$ passive known plaintexts (covering fraction $1/4$ of the codebook), filtering by $F_P = 0^5$ retains $M_{\mathrm{data}} = D / 2^{40} = 2^{86}$ pairs stored in $\mathcal{T}_{\mathrm{data}}$.
Running $r = 4$ passes over distinct values of $c_{\mathrm{pass}} = X_1[11]$ yields an expected $1.0$ valid plaintext inside $\mathcal{T}_{\mathrm{data}}$ and recovers $K^*$ with probability $1 - e^{-1} \approx 63.2\%$.

\begin{figure}[p]
\centering
\resizebox{\textwidth}{!}{%
\includegraphics{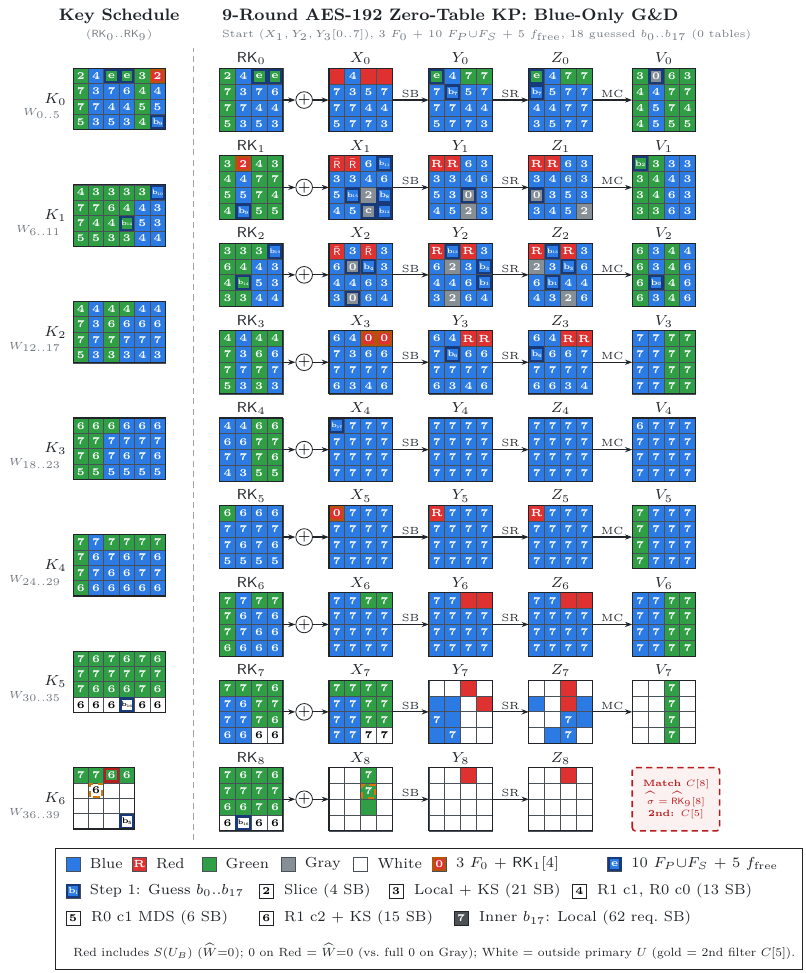}%
}
\caption{Blue-only guess-and-determine enumeration (Steps~1--7) for $9$-round \AESb{} key recovery (Table~\ref{tab:blue-eqs-9r-192-skkr}).}
\label{fig:solver9r-192-skkr}
\end{figure}

\paragraph{Guess-and-Determine Enumeration.}
We partition the $36$-byte Blue basis into the $13$ globally fixed bytes~\eqref{eq:global-pin-9r192}, $5$ outer slice bytes $f_{\mathrm{free}}$, and $g = 18$ guessed Blue bytes $\mathbf{b} = (b_0,\dots,b_{17})$ with $b_{17} = \gr{X_4[0]}$ innermost. The $m = 15$ indexing bytes split into plaintext-side $\widehat{\tau}_P$ ($9$~bytes) and match-side $\widehat{\tau}_M$ ($6$~bytes):
\begin{align}
  f_{\mathrm{free}} &= \bigl\{\gy{\widehat{P}[0]},\, \gy{\widehat{P}[3]},\, \gy{\widehat{\RK}_0[8]},\, \gy{\widehat{\RK}_0[12]},\, \gy{\widehat{Z}_0[0]}\bigr\}, \nonumber\\
  \mathbf{b} &= \bigl(\gr{V_2[6]},\, \gr{Y_2[14]},\, \gr{\widehat{V}_1[0]},\, \gr{Y_2[13]},\, \gr{X_2[9]},\, \gr{\widehat{\RK}_9[15]},\, \gr{Y_3[5]},\, \gr{Z_0[1]},\, \gr{X_1[14]}, \nonumber\\
             &\qquad \gr{\RK_1[7]},\, \gr{\RK_2[12]},\, \gr{X_1[12]},\, \gr{X_1[15]},\, \gr{Y_2[4]},\, \gr{\widehat{\RK}_2[6]},\, \gr{X_1[6]},\, \gr{\widehat{\RK}_8[7]},\, \gr{X_4[0]}\bigr), \label{eq:9r192-skkr-seeds}\\
  \widehat{\tau}_P &= \bigl(\rd{\widehat{P}[1,2]},\, \rd{P[6,7,9,11,13]},\, \rd{\widehat{Z}_0[8,12]}\bigr), \nonumber\\
  \widehat{\tau}_M &= \bigl(\rd{\widehat{\RK}_8[13]},\, \rd{\widehat{X}_6[8,12]},\, \rd{\widehat{X}_7[8,13]},\, \rd{\widehat{X}_8[8]}\bigr). \nonumber
\end{align}
Fig.~\ref{fig:solver9r-192-skkr} depicts the resulting $7$-step Blue-only deduction, Table~\ref{tab:blue-eqs-9r-192-skkr} lists its explicit equations, and Table~\ref{tab:red-eqs-9r-192-skkr} gives the complete Red-first evaluation and secondary filtering equations.
The entire deduction requires zero cross-round linear eliminations and no offline root tables.
Placing $b_{17} = \gr{X_4[0]}$ innermost moves all four MDS inversions and all key-schedule waves (Steps~3--6, totaling $55$ S-boxes) outside the $256$-way loop ($55/256 \approx 0.215$ S-boxes amortized), already completing $\widehat{\sigma} = \widehat{\RK}_9[8]$, $\widehat{\RK}_9[5]$, and $\widehat{\RK}_8[14]$.
Inside the innermost loop, Step~7 reduces to pure local propagation requiring $62$ S-boxes (omitting $12$ unused Round-$7$ and $14$ unused Round-$8$ S-boxes).

On the Red side, $R_1$ reconstructs $P$ from $(f_{\mathrm{free}}, \widehat{\tau}_P, u_R)$ in only $3$ S-boxes (since $S(\RK_1[4]) = u_R$ cancels analytically) across $2^{80}$ tuples per slice and probes $\mathcal{T}_{\mathrm{data}}[P]$, retaining $2^{78}$ known-plaintext hits $(C[8], C[5])$.
$R_2$ evaluates $\widetilde{\sigma}$ from $(\widehat{\tau}_M, u_R)$ in $6$ S-boxes across $2^{56}$ tuples per slice.
Combining the two stages populates a single table $\mathcal{H}_R[\widehat{\tau}_P, \widehat{\tau}_M, \widetilde{\sigma} \xor C[8]]$ with $2^{78} \cdot 2^{48} = 2^{126}$ two-byte entries $(u_R, C[5])$ per slice in negligible S-box time ($2^{116.2}$ encryptions across all four passes).

\begin{table}[p]
\centering
\caption{Blue-only guess-and-determine equations for Steps~1--7 of $9$-round \AESb{} key recovery (Fig.~\ref{fig:solver9r-192-skkr}).}
\label{tab:blue-eqs-9r-192-skkr}
\footnotesize
\setlength{\tabcolsep}{2.4pt}
\renewcommand{\arraystretch}{0.88}

\end{table}

\begin{table}[!htbp]
\centering
\caption{Red-first evaluation, matching at $C[8]$, and $C[5]$ secondary filter for $9$-round \AESb{} key recovery.}
\label{tab:red-eqs-9r-192-skkr}
\footnotesize
\setlength{\tabcolsep}{3.4pt}
\renewcommand{\arraystretch}{1.14}
%
\end{table}

\paragraph{Attack Procedure and Complexity.}
Algorithm~\ref{algnum:9r192-skkr} (Fig.~\ref{alg:9r192-skkr}) specifies the procedure for $9$-round \AESb{}, and Table~\ref{tab:cost9r-192-skkr} details its complexity under the $168$-S-box reference unit ($144$ state plus $24$ key-schedule S-boxes across $\RK_0..\RK_9$).
Because the large table $\mathcal{H}_R$ is cleared and reused across outer slices, peak memory is governed by its $2^{126}$ two-byte entries $(u_R, C[5])$:
\[
  M \;=\; 2^{126} \text{ two-byte entries} \;=\; 2^{123.0} \text{ state blocks},
\]
which dominates the filtered known-plaintext table $\mathcal{T}_{\mathrm{data}}$ ($M_{\mathrm{data}} = 2^{86}$ two-byte entries $= 2^{83.0}$ blocks) and requires no offline root tables.

Across $r = 4$ passes ($4 \cdot 2^{40} = 2^{42}$ outer slices and $4 \cdot 2^{184} = 2^{186}$ Blue states), building $\mathcal{T}_{\mathrm{data}}$ once requires $2^{86.0}$ large-table writes.
In each outer slice, $R_1$ performs $2^{80}$ lookups in $\mathcal{T}_{\mathrm{data}}$ ($2^{122.0}$ total) and $R_2$ stores its outputs in a per-slice auxiliary table of $2^{56}$ bytes ($2^{48}$ per $u_R$). Filling $\mathcal{H}_R$ then performs $2^{126}$ reads from this auxiliary table and $2^{126}$ writes to $\mathcal{H}_R$ ($2^{168.0}$ each, or $2^{169.0}$ combined, still $< 2^{-15}$ and negligible).
In the Blue phase, Steps~3--6 contribute $4 \cdot 55 / (256 \cdot 168) = 0.0051 \cdot 2^{184}$ encryptions, while Step~7 costs $4 \cdot 62 / 168 = 1.4762 \cdot 2^{184}$ encryptions.
Each Blue state performs one probe into the large table $\mathcal{H}_R$, costing $1.000$ full $9$-round encryption per probe ($4.0000 \cdot 2^{184}$ total) under Sect.~\ref{sec:notation} and returning an expected $2^{126} / 2^{128} = 0.250$ primary hits at $C[8]$.
Evaluating the $7$-S-box secondary filter at $C[5]$ on $0.250$ hits per Blue state costs $4 \cdot 0.250 \cdot 7 / 168 = 0.0417 \cdot 2^{184}$ encryptions and leaves $2^{176}$ candidates for full $9$-round verification ($0.0039 \cdot 2^{184}$ encryptions).
Only $2^{176} / 2^{128} = 2^{48}$ false keys survive the first confirmation pair and are eliminated on the second pair in negligible time $2^{48.0}$.
Summing all S-box, verification, and large-table access terms gives total time complexity ($63.2\%$ success probability)
\[
  T \;=\; (0.0051 + 1.4762 + 0.0417 + 0.0039 + 4.0000) \cdot 2^{184}
    \;=\; 5.5269 \cdot 2^{184} \;\approx\; 2^{186.5},
\]
still faster than the $9$-round chosen-plaintext attack~\cite{FSE:LiJiaWan14} ($2^{187.5}$) with $62$ bits lower memory.

\begin{figure}[t]
\hrule
\vspace{3pt}
\algtitle{algnum:9r192-skkr}{9-Round \AESb{} Single-Key Key-Recovery Attack}
\vspace{2pt}
\hrule
\vspace{3pt}
\begin{footnotesize}
\noindent\textbf{Input:} $D = 2^{126}$ known pairs $(P, C)$ under $K^* \in \{0,1\}^{192}$ and confirmation pairs $(P_{\mathrm{chk}}^{(1,2)}, C_{\mathrm{chk}}^{(1,2)})$. \quad \textbf{Output:} Secret key $K^*$.\par
\noindent\textbf{Data Filter (once):} Store $(C[8], C[5])$ in $\mathcal{T}_{\mathrm{data}}[P]$ for all pairs with $P[4,5,10,14,15] = 0^5$ ($2^{86}$ entries).\par
\noindent\textbf{Online Key Recovery ($r = 4$ passes for $63.2\%$ success):}
\begin{enumerate}
  \item \textbf{for} $c_{\mathrm{pass}} = 0, \dots, r-1$ \textbf{do}
  \item \quad \textbf{for each} outer slice $f_{\mathrm{free}} \in \F_{2^8}^5$ (with~\eqref{eq:global-pin-9r192} fixed) \textbf{do}
  \item \quad\quad Execute Step~2 of Table~\ref{tab:blue-eqs-9r-192-skkr} ($4$ S-boxes) and clear $\mathcal{H}_R$.
  \item \quad\quad Evaluate $R_1$ on all $2^{80}$ tuples $(\widehat{\tau}_P, u_R)$ via Table~\ref{tab:red-eqs-9r-192-skkr} Part~B ($2^{78}$ hits in $\mathcal{T}_{\mathrm{data}}$) and $R_2$ on all $2^{56}$ tuples $(\widehat{\tau}_M, u_R)$ via Part~C into a per-slice auxiliary table.
  \item \quad\quad Insert $(u_R, C[5])$ into $\mathcal{H}_R[\widehat{\tau}_P, \widehat{\tau}_M, \widetilde{\sigma} \xor C[8]]$ for all $2^{126}$ matched tuples $(\widehat{\tau}_P, \widehat{\tau}_M, u_R)$.
  \item \quad\quad \textbf{for each} outer $17$-byte assignment $\mathbf{b} \setminus \{b_{17}\} \in \F_{2^8}^{17}$ \textbf{do}
  \item \quad\quad\quad Execute Steps~3--6 of Table~\ref{tab:blue-eqs-9r-192-skkr} ($55$ S-boxes), obtaining $\widehat{\sigma} = \widehat{\RK}_9[8]$, $\widehat{\RK}_9[5]$, and $\widehat{\RK}_8[14]$.
  \item \quad\quad\quad \textbf{for each} $b_{17} = X_4[0] \in \F_{2^8}$ \textbf{do}
  \item \quad\quad\quad\quad Execute Step~7 ($62$ required S-boxes, pure local propagation) to obtain $\widehat{\tau}_P$, $\widehat{\tau}_M$, and $\widehat{X}_8[9]$.
  \item \quad\quad\quad\quad \textbf{for each} $(u_R, C[5]) \in \mathcal{H}_R[\widehat{\tau}_P, \widehat{\tau}_M, \widehat{\sigma}]$ (expected $0.25$ hits) \textbf{do}
  \item \quad\quad\quad\quad\quad Check $C[5]$ via Table~\ref{tab:red-eqs-9r-192-skkr} Part~D ($7$ S-boxes). If matched, recover $K$ from $(\mathbf{x}, u_R)$ and \textbf{return} $K$ if $E_K(P_{\mathrm{chk}}^{(1,2)}) = C_{\mathrm{chk}}^{(1,2)}$.
\end{enumerate}
\end{footnotesize}
\vspace{1pt}
\hrule
\caption{Single-key MITM key-recovery procedure for $9$-round \AESb{}.}
\label{alg:9r192-skkr}
\end{figure}

\begin{table}[t]
\centering
\caption{Complexity accounting for $9$-round \AESb{} KP MITM ($D{=}2^{126}$, $r{=}4$, $2^{42}$ slices, $M{=}2^{123.0}$ blocks, $63.2\%$ success).}
\label{tab:cost9r-192-skkr}
\scriptsize
\setlength{\tabcolsep}{2.2pt}
\renewcommand{\arraystretch}{1.13}
\begin{tabular}{@{}lcccc@{}}
\toprule
Phase & S-Boxes & Unit Cost & Count / Slice & Total ($r{=}4$) \\
\midrule
Full $9$-round \AESb{} enc. & $168$ & $1.0000$ & Ref.\ unit & --- \\
\midrule
Data filter $\mathcal{T}_{\mathrm{data}}$ ($P \in F_P$, wr.) & --- & $1.0000$ & Once ($2^{86}$) & $2^{86.0}$ (once) \\
Red $R_1$/$R_2$ (aux.\ tbl rd.\ + $\mathcal{H}_R$ wr.) & $3\,/\,6$ & $1.0000$ & $2 \cdot 2^{126}$ & $2^{169.0}$ \\
Outer $\mathbf{b}\!\setminus\!\{b_{17}\}$ (Steps~3--6) & $55$ & $0.3274$ & $2^{136}$ & $0.0051 \cdot 2^{184}$ \\
Inner $b_{17}$ local (Step~7) & $62$ & $0.3690$ & $2^{144}$ & $1.4762 \cdot 2^{184}$ \\
Secondary $C[5]$ filter$^{\dagger}$ & $7$ & $0.0417$ & $2^{142}$ (exp.) & $0.0417 \cdot 2^{184}$ \\
Full $9$-round check$^{\dagger}$ & $168$ & $1.0000$ & $2^{134}$ (exp.) & $0.0039 \cdot 2^{184}$ \\
Confirm $2^{48}$ false keys & $168$ & $1.0000$ & $2^{6}$ & $2^{48.0}$ \\
Large-table accesses ($\mathcal{H}_R$ probes) & --- & $1.0000$ & $2^{144}$ & $4.0000 \cdot 2^{184}$ \\
\midrule
\textbf{Total ($r{=}4$, $63.2\%$ success)} & --- & --- & $\mathbf{1.3817 \cdot 2^{144}}$ & $\mathbf{5.5269 \cdot 2^{184}}$ ($\mathbf{2^{186.5}}$) \\
\bottomrule
\multicolumn{5}{@{}p{0.97\textwidth}@{}}{\scriptsize $^{\dagger}$Per-slice count includes $p_{\mathrm{KP}} = 0.25$ (times $r \cdot N_{\mathrm{outer}} = 2^{42}$ for Total). Red $R_1$/$R_2$ combines $2^{168.0}$ auxiliary-table reads and $2^{168.0}$ $\mathcal{H}_R$ writes ($2^{169.0}$ total, $< 2^{-15}$ and negligible). Unit Cost charges $+1.0000$ per large-table read or write.}
\end{tabular}
\end{table}

\clearpage

\subsection{8-Round \AESb{}}
\label{sec:aes192-8r-skkr}

\begin{figure}[p]
\centering
\resizebox{\textwidth}{!}{%
\includegraphics{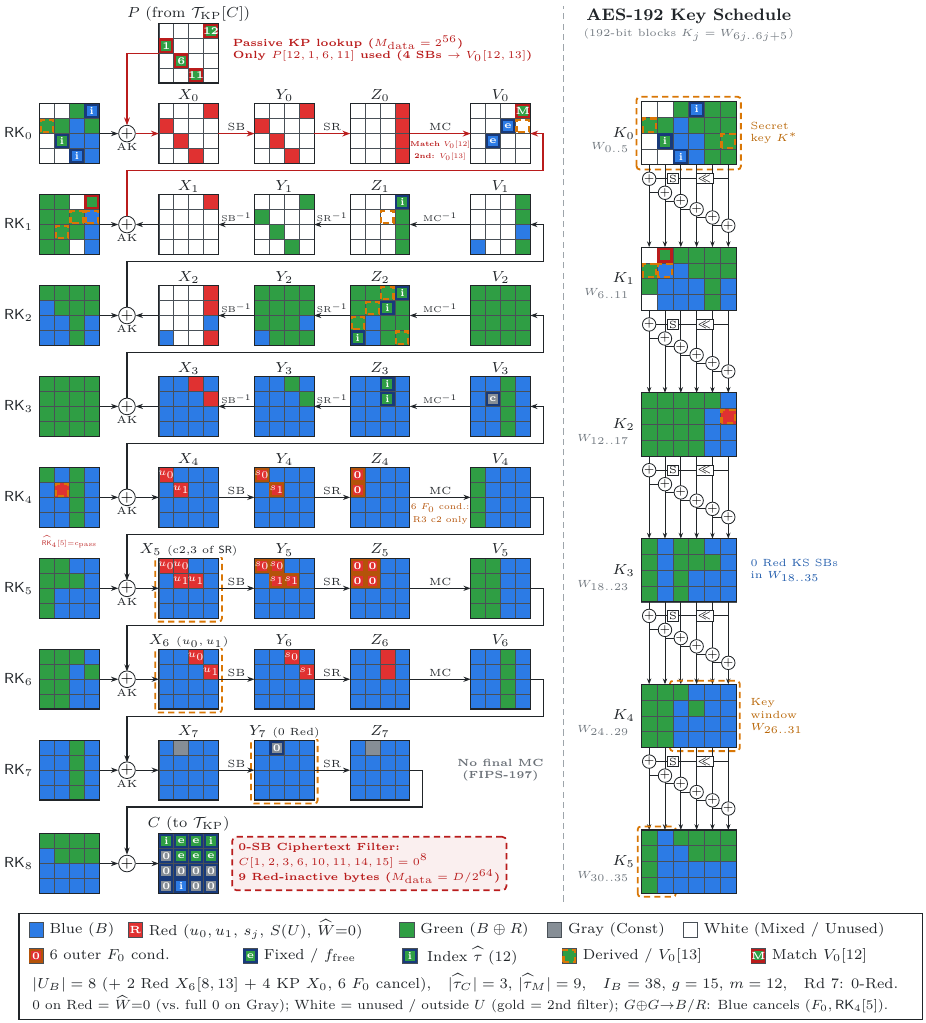}%
}
\caption{Characteristic for $8$-round \AESb{} starting from $(X_5[\text{cols } 2,3\text{ of }\SR], X_6, Y_7)$, matching at $V_0[12]$ with filter at $V_0[13]$.}
\label{fig:trail8r-192-skkr}
\end{figure}

\paragraph{MITM Characteristic.}
Fig.~\ref{fig:trail8r-192-skkr} shows our $8$-round single-key known-plaintext MITM characteristic starting from the $2.5$-round bijective initial structure spanning Rounds~$5$--$7$:
\[
  \bigl(X_5[\text{cols } 2, 3 \text{ of }\SR],\; X_6[0..15],\; Y_7[0..15]\bigr) \;\in\; \F_{2^8}^{40},
\]
where the eight Round-$5$ starting bytes are $X_5[8,13,2,7]$ and $X_5[12,1,6,11]$.
Evaluating
\begin{align}
  \RK_6[8..15] &= \MC(\SR(\SB(X_5[\text{cols } 2, 3]))) \xor X_6[8..15], \label{eq:dis25-8r192-rk6}\\
  \RK_7[0..15] &= \MC(\SR(\SB(X_6))) \xor \ISB(Y_7) \label{eq:dis25-8r192-rk7}
\end{align}
recovers six consecutive key columns $(\RK_6^{(2)}, \RK_6^{(3)}, \RK_7^{(0..3)})$ that expand bidirectionally to $\RK_0..\RK_8$, encrypting $Y_7$ forward yields $C = \SR(Y_7) \xor \RK_8$, and decrypting $X_6$ backward through Rounds~$5$--$0$ recovers $P = X_0 \xor \RK_0$.

Inside Round~$6$, we assign a free two-byte Red subspace with zero Blue part:
\begin{equation}
  X_6[8] = u_0, \qquad X_6[13] = u_1, \qquad (u_0, u_1) \in \F_{2^8}^2,
  \label{eq:subspace8r-192}
\end{equation}
leaving $I_B = 40 - 2 = 38$ free Blue starting bytes $\mathbf{x} \in \F_{2^8}^{38}$.
Write $s_0 := S(u_0)$, $s_1 := S(u_1)$, and $v(s_0, s_1) := \MC(s_0, s_1, 0, 0)^\top = (\hex{02}\,s_0 \xor \hex{03}\,s_1, s_0 \xor \hex{02}\,s_1, s_0 \xor s_1, \hex{03}\,s_0 \xor s_1)^\top$.
Under~\eqref{eq:hat-split}, subspace~\eqref{eq:subspace8r-192} and six outer zero-Blue conditions keep Round~$7$ completely Red-inactive, bypass all key-schedule S-boxes across $\RK_4^{(2)}..\RK_8^{(3)}$, and isolate Round~$3$ to two active bytes:
\begin{enumerate}
  \item \textbf{Zero-S-box forward expansion and nine Red-inactive ciphertext bytes.}
  Because $X_5[\text{cols } 2, 3]$ and $Y_7$ carry zero Red bytes,~\eqref{eq:dis25-8r192-rk6}--\eqref{eq:dis25-8r192-rk7} yield $\widetilde{\RK}_6^{(2)} = (u_0,0,0,0)^\top$, $\widetilde{\RK}_6^{(3)} = (0,u_1,0,0)^\top$, $\widetilde{\RK}_7^{(2)} = v(s_0, s_1)$, and $\widetilde{\RK}_7^{(0,1,3)} = 0$.
  Forward into $\RK_8$, no key word is divisible by $6$, so $\widetilde{\RK}_8^{(0)} = (u_0, 0, 0, 0)^\top$ and $\widetilde{\RK}_8^{(1..3)} = (u_0, u_1, 0, 0)^\top$ cross zero S-boxes.
  Since Round~$7$ is completely Red-inactive, the nine ciphertext bytes $C[1,2,3,6,7,10,11,14,15]$ are Red-inactive.

  \item \textbf{Six outer zero-Blue conditions and an $18$-word S-box-free key channel.}
  Backward from $\RK_6^{(2)}..\RK_7^{(3)}$, zero columns at $\widetilde{\RK}_7^{(1)}$ and $\widetilde{\RK}_5^{(3)}$ bypass $\SW$ at $\RK_6^{(0)}$ and $\RK_4^{(2)}$, so all $18$ consecutive columns $\RK_4^{(2)}..\RK_8^{(3)}$ cross zero Red-active S-boxes.
  In Round~$5$, $\widetilde{V}_5^{(0,1)} = v(s_0, s_1)$ ($\widetilde{V}_5^{(2,3)} = 0$) collapse under $\IMC$ to $\widetilde{Z}_5[0,4] = s_0$ and $\widetilde{Z}_5[1,5] = s_1$.
  Fixing the six outer zero-Blue conditions
  \begin{equation}
    F_0 \;=\; \bigl\{\lk{\widehat{Z}_5[0]},\, \lk{\widehat{Z}_5[1]},\, \lk{\widehat{Z}_5[4]},\, \lk{\widehat{Z}_5[5]},\, \lk{\widehat{Z}_4[0]},\, \lk{\widehat{Z}_4[1]}\bigr\} \;=\; 0^6
    \label{eq:f0-8r-192}
  \end{equation}
  first forces $X_5[0] = X_5[4] = u_0$ and $X_5[5] = X_5[9] = u_1$, canceling $\widetilde{\RK}_5^{(1,2)}$ and the $u_0$ term in $\widetilde{\RK}_5^{(0)}$ so only $\widetilde{V}_4^{(0)} = v(s_0, s_1)$ survives into Round~$4$.
  The remaining two conditions $\lk{\widehat{Z}_4[0,1]} = 0^2$ then force $X_4[0] = u_0$ and $X_4[5] = u_1$, canceling $\widetilde{\RK}_4^{(0,1)}$ identically and isolating Round~$3$ to $\widetilde{Z}_3[8] = s_0$ and $\widetilde{Z}_3[9] = s_1$.
  Again, no precomputed root table is needed ($F_{\mathrm{tbl}} = \emptyset$).

  \item \textbf{Forward known-plaintext matching at $V_0[12]$ and secondary filtering at $V_0[13]$.}
  In the backward key schedule, $\RK_4[5]$ enters $\SW$ at $\RK_3^{(0)}$ via $w_4 := S(\widehat{\RK}_4[5] \xor u_1)$, and $\RK_1[6]$ enters $\SW$ at $\RK_0^{(0)}$ via $w_1 := S(\widehat{\RK}_1[6] \xor s_0 \xor s_1)$. The two active S-boxes of $\SW(\RW(\RK_2^{(3)}))$ affect only rows~$0$ and~$3$ of $\RK_1^{(2)}$ and miss $\RK_0[12,1,6,11]$ (so $Z_0^{(3)}$ and $V_0[12,13]$ carry no dependence on $\SW(\RW(\RK_2^{(3)}))$).
  Indeed, $\RK_0[12]$ and $\RK_0[11]$ are pure Blue, whereas $\widetilde{\RK}_0[1] = s_0 \xor \hex{02}\,s_1 \xor w_1$ and $\widetilde{\RK}_0[6] = s_0 \xor s_1$.
  Forward from $P[12,1,6,11]$, four S-boxes yield $Z_0^{\mathrm{KP}}[12..15] = \SB(P[12,1,6,11] \xor \RK_0[12,1,6,11])$ and $V_0^{\mathrm{KP}}[12,13] = \MC_{0,1}(Z_0^{\mathrm{KP}}[12..15])$.
  Backward from $Z_3[8,9]$, byte $Z_2[6]$ is pure Blue, so only $Z_2[12,9,3]$ and $Z_1[12]$ feed $X_1[12]$ and $V_0[12] = X_1[12] \xor \RK_1[12]$, giving the separated primary match
  \begin{equation}
    \widehat{\sigma} \;:=\; \widehat{\RK}_1[12] \;=\; \widetilde{V}_0[12] \xor V_0^{\mathrm{KP}}[12], \qquad
    \widetilde{V}_0[12] \;=\; \widetilde{X}_1[12] \xor w_4.
    \label{eq:match8r-192}
  \end{equation}
  Storing $V_0^{\mathrm{KP}}[13]$ inside $\mathcal{H}_R$ at zero extra S-box cost allows immediate secondary filtering against $V_0[13] = \RK_1[13] \xor \widetilde{X}_1[13]$ on every primary hit.
\end{enumerate}

Counting all Blue-dependent Red-active S-boxes contributing to $C$, the key bytes $\RK_0[12, 1, 6, 11]$, and $V_0[12]$ yields $|U_B| = 8$ (plus $2$ pure-Red starting S-boxes $X_6[8, 13]$ and $4$ forward plaintext S-boxes $X_0[12, 1, 6, 11]$, while all six $F_0$ S-boxes cancel analytically):
\begin{equation}
  U_B \;=\; \bigl\{\RK_4[5],\, \RK_1[6],\, Z_3[8],\, Z_3[9],\, Z_2[12],\, Z_2[9],\, Z_2[3],\, Z_1[12]\bigr\}.
  \label{eq:ub-8r-192}
\end{equation}

\paragraph{Full-Key Coverage.}
Within the $23$-byte outer basis $f$, we globally fix $16$ bytes ($F_0$, $F_C$, and $F_S$):
\begin{align}
  F_0 &= \bigl\{\lk{\widehat{Z}_5[0,1,4,5]},\, \lk{\widehat{Z}_4[0,1]}\bigr\} = 0^6, \qquad
  F_C = \bigl\{\gy{C[1,2,3,6,10,11,14,15]}\bigr\} = 0^8, \label{eq:global-pin-8r192}\\
  F_S &= \bigl\{\gy{V_3[5]} = c_{\mathrm{pass}},\, \gy{Y_7[4]} = 0\bigr\}, \nonumber
\end{align}
leaving the seven-byte outer slice $f_{\mathrm{free}} = \{\gy{\widehat{V}_0[6]}, \gy{\widehat{V}_0[9]}, \gy{\widehat{C}[4,5,8,9,13]}\}$ ($N_{\mathrm{outer}} = 2^{56}$ slices per pass).
Because $X_4[5] = u_1$ cancels $\widetilde{\RK}_4[5] = u_1$ identically, fixing $\gy{V_3[5]} = c_{\mathrm{pass}}$ forces $\widehat{\RK}_4[5] = c_{\mathrm{pass}}$ and uniquely determines $u_1 = \RK_4[5] \xor c_{\mathrm{pass}}$ for every $K^* \in \{0,1\}^{192}$.
The $16$ global constraints reduce the $40$-byte initial structure to $2^{192}$ candidate $(C, K)$ pairs per pass ($2^{56}$ slices $\times$ $2^{120}$ Blue states $\times$ $2^{16}$ pairs $(u_0, u_1)$).
For any fixed $K^*$ and pass constant $c_{\mathrm{pass}} \in \F_{2^8}$, the $16$ global constraints plus $X_6[8] = u_0$ and $X_6[13] = u_1$ give $18$ equations in $(C, u_0, u_1)$. Each pass thus admits $1.0$ expected valid ciphertext $C^*$ in the codebook.
With $D = 2^{120}$ passive known plaintexts (fraction $2^{-8}$ of the codebook), filtering by $F_C = 0^8$ retains $M_{\mathrm{data}} = D / 2^{64} = 2^{56}$ pairs stored in $\mathcal{T}_{\mathrm{data}}$.
Sweeping all $r = 256$ values of $c_{\mathrm{pass}} = V_3[5] \in \F_{2^8}$ yields an expected $1.0$ valid pair inside $\mathcal{T}_{\mathrm{data}}$ and recovers $K^*$ with probability $1 - e^{-1} \approx 63.2\%$.

\begin{figure}[p]
\centering
\resizebox{\textwidth}{!}{%
\includegraphics{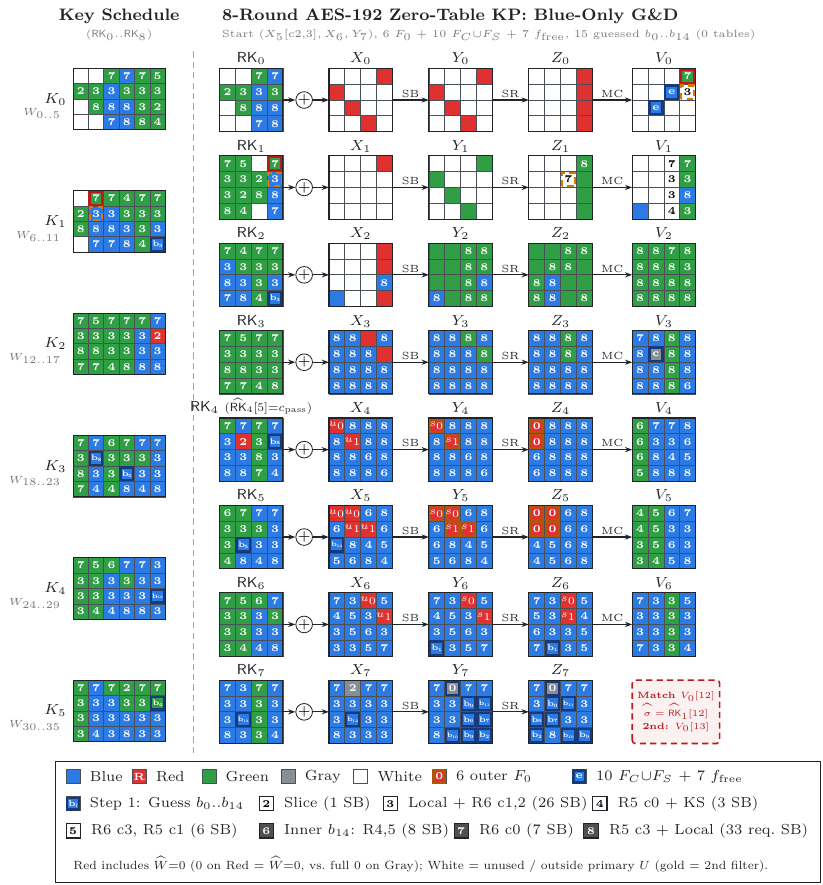}%
}
\caption{Blue-only guess-and-determine enumeration (Steps~1--8) for $8$-round \AESb{} key recovery (Table~\ref{tab:blue-eqs-8r-192-skkr}).}
\label{fig:solver8r-192-skkr}
\end{figure}

\paragraph{Guess-and-Determine Enumeration.}
We partition the $38$-byte Blue basis into the $16$ globally fixed bytes~\eqref{eq:global-pin-8r192}, $7$ outer slice bytes $f_{\mathrm{free}}$, and $g = 15$ guessed Blue bytes $\mathbf{b} = (b_0,\dots,b_{14})$ with $b_{14} = \gr{X_5[2]}$ innermost. The $m = 12$ indexing bytes split into ciphertext-side $\widehat{\tau}_C$ ($3$~bytes) and match-side $\widehat{\tau}_M$ ($9$~bytes):
\begin{align}
  f_{\mathrm{free}} &= \bigl\{\gy{\widehat{V}_0[6]},\, \gy{\widehat{V}_0[9]},\, \gy{\widehat{C}[4,5,8,9,13]}\bigr\}, \nonumber\\
  \mathbf{b} &= \bigl(\gr{Y_7[9]},\, \gr{Y_6[3]},\, \gr{Y_7[15]},\, \gr{\RK_2[15]},\, \gr{\widehat{\RK}_8[13]},\, \gr{\RK_5[6]},\, \gr{Y_7[10]},\, \gr{Y_7[14]}, \nonumber\\
             &\qquad \gr{\RK_4[13]},\, \gr{Y_7[11]},\, \gr{Y_7[7]},\, \gr{Y_7[13]},\, \gr{X_7[6]},\, \gr{\RK_7[6]},\, \gr{X_5[2]}\bigr), \label{eq:8r192-skkr-seeds}\\
  \widehat{\tau}_C &= \bigl(\rd{\widehat{C}[0]},\, \rd{C[7]},\, \rd{\widehat{C}[12]}\bigr), \nonumber\\
  \widehat{\tau}_M &= \bigl(\rd{\RK_0[12]},\, \rd{\widehat{\RK}_0[6]},\, \rd{\RK_0[11]},\, \rd{\widehat{Z}_3[8,9]},\, \rd{\widehat{Z}_2[12,9,3]},\, \rd{\widehat{Z}_1[12]}\bigr). \nonumber
\end{align}
Fig.~\ref{fig:solver8r-192-skkr} shows the $8$-step Blue-only deduction, Table~\ref{tab:blue-eqs-8r-192-skkr} lists its explicit equations, and Table~\ref{tab:red-eqs-8r-192-skkr} gives the complete Red-first evaluation and $V_0[13]$ filtering equations.
Again, no cross-round linear eliminations or precomputed root tables are needed.
Placing $b_{14} = \gr{X_5[2]}$ innermost moves Steps~3--5 ($35$ S-boxes) outside the $256$-way loop ($35/256 \approx 0.137$ S-boxes amortized), leaving $48$ required S-boxes across Steps~6--8 (omitting one unused Round-$2$ S-box $X_2[3]$).

On the Red side, $R_1$ reconstructs $C$ from $(f_{\mathrm{free}}, \widehat{\tau}_C, u_0, u_1)$ in zero S-boxes across $2^{40}$ tuples per slice, probes $\mathcal{T}_{\mathrm{data}}[C]$ for $2^{32}$ hits, and combines with $(\rd{\RK_0[12]}, \rd{\widehat{\RK}_0[6]}, \rd{\RK_0[11]})$ ($2^{56}$ tuples) to compute $(V_0^{\mathrm{KP}}[12], V_0^{\mathrm{KP}}[13])$ in $4$ S-boxes.
$R_2$ evaluates $\widetilde{V}_0[12]$ in $6$ S-boxes across $2^{64}$ tuples per slice (with $s_0, s_1, w_1, w_4$ precomputed in $2^{16}$ operations per slice).
Combining both stages populates $\mathcal{H}_R[\widehat{\tau}_C, \widehat{\tau}_M, \widetilde{V}_0[12] \xor V_0^{\mathrm{KP}}[12]]$ with $2^{56} \cdot 2^{48} = 2^{104}$ three-byte entries $(u_0, u_1, V_0^{\mathrm{KP}}[13])$ per slice in negligible S-box time ($2^{123.4}$ encryptions across all $256$ passes).

\begin{table}[p]
\centering
\caption{Blue-only guess-and-determine equations for Steps~1--8 of $8$-round \AESb{} key recovery (Fig.~\ref{fig:solver8r-192-skkr}).}
\label{tab:blue-eqs-8r-192-skkr}
\footnotesize
\setlength{\tabcolsep}{2.4pt}
\renewcommand{\arraystretch}{0.88}

\end{table}

\begin{table}[!htbp]
\centering
\caption{Red-first evaluation, matching at $V_0[12]$, and $V_0[13]$ secondary filter for $8$-round \AESb{} key recovery.}
\label{tab:red-eqs-8r-192-skkr}
\footnotesize
\setlength{\tabcolsep}{3.4pt}
\renewcommand{\arraystretch}{1.12}
%
\end{table}

\paragraph{Attack Procedure and Complexity.}
Algorithm~\ref{algnum:8r192-skkr} (Fig.~\ref{alg:8r192-skkr}) specifies the procedure for $8$-round \AESb{}, and Table~\ref{tab:cost8r-192-skkr} reports its complexity under the $148$-S-box reference unit ($128$ state plus $20$ key-schedule S-boxes across $\RK_0..\RK_8$).
Because the large table $\mathcal{H}_R$ is cleared and reused across outer slices, peak memory is determined by its $2^{104}$ three-byte entries $(u_0, u_1, V_0^{\mathrm{KP}}[13])$:
\[
  M \;=\; 2^{104} \text{ three-byte entries} \;=\; 2^{101.6} \text{ state blocks},
\]
which dominates the filtered known-plaintext table $\mathcal{T}_{\mathrm{data}}$ ($M_{\mathrm{data}} = 2^{56}$ four-byte entries $= 2^{54.0}$ blocks) and requires no offline root tables.

Across $r = 256$ passes ($2^{64}$ outer slices and $2^{184}$ Blue states), building $\mathcal{T}_{\mathrm{data}}$ once costs $2^{56.0}$ large-table writes.
In each outer slice, Red Part~A fills a small $2^{16}$-entry per-slice table, $R_2$ uses a per-slice auxiliary table of $2^{64}$ entries, and $R_1$ performs $2^{40}$ lookups in $\mathcal{T}_{\mathrm{data}}$ ($2^{104.0}$ total).
Filling $\mathcal{H}_R$ performs $2^{104}$ reads from this auxiliary table and $2^{104}$ writes to $\mathcal{H}_R$ ($2^{168.0}$ each, or $2^{169.0}$ combined, a $2^{-15}$ fraction of Blue probes and negligible).
In the Blue phase, Steps~3--5 contribute $35 / (256 \cdot 148) = 0.0009$ encryptions per Blue state, while Steps~6--8 cost $48 / 148 = 0.3243$ encryptions.
Each Blue state performs one probe into the large table $\mathcal{H}_R$, costing $1.000$ full $8$-round encryption under Sect.~\ref{sec:notation} and yielding an expected $2^{104} / 2^{104} = 1.000$ primary hit at $V_0[12]$.
Applying the $10$-S-box secondary filter at $V_0[13]$ costs $10 / 148 = 0.0676$ encryptions per Blue state and leaves $2^{-8}$ survivors ($2^{176}$ total) for full $8$-round verification ($0.0039$ encryptions per Blue state).
Only $2^{176} / 2^{128} = 2^{48}$ false keys survive the first confirmation pair and are rejected on the second pair in negligible time $2^{48.0}$.
Summing all S-box, verification, and large-table access terms gives total time complexity ($63.2\%$ success probability)
\[
  T \;=\; (0.0009 + 0.3243 + 0.0676 + 0.0039 + 1.0000) \cdot 2^{184}
    \;=\; 1.3967 \cdot 2^{184} \;\approx\; 2^{184.5}.
\]

\begin{figure}[t]
\hrule
\vspace{3pt}
\algtitle{algnum:8r192-skkr}{8-Round \AESb{} Single-Key Key-Recovery Attack}
\vspace{2pt}
\hrule
\vspace{3pt}
\begin{footnotesize}
\noindent\textbf{Input:} $D = 2^{120}$ known pairs $(P, C)$ under $K^* \in \{0,1\}^{192}$ and confirmation pairs $(P_{\mathrm{chk}}^{(1,2)}, C_{\mathrm{chk}}^{(1,2)})$. \quad \textbf{Output:} Secret key $K^*$.\par
\noindent\textbf{Data Filter (once):} Store $(P[12], P[1], P[6], P[11])$ in $\mathcal{T}_{\mathrm{data}}[C]$ for all pairs with $C[1,2,3,6,10,11,14,15] = 0^8$ ($2^{56}$ entries).\par
\noindent\textbf{Online Key Recovery ($r = 256$ passes for $63.2\%$ success):}
\begin{enumerate}
  \item \textbf{for} $c_{\mathrm{pass}} = 0, \dots, 255$ \textbf{do}
  \item \quad \textbf{for each} outer slice $f_{\mathrm{free}} \in \F_{2^8}^7$ (with~\eqref{eq:global-pin-8r192} fixed) \textbf{do}
  \item \quad\quad Execute Step~2 of Table~\ref{tab:blue-eqs-8r-192-skkr} ($1$ S-box), precompute the small $2^{16}$-entry per-slice table of Part~A, and clear $\mathcal{H}_R$.
  \item \quad\quad Evaluate $R_1$ via Table~\ref{tab:red-eqs-8r-192-skkr} Part~B ($2^{32}$ hits in $\mathcal{T}_{\mathrm{data}}$, $2^{56}$ forward tuples) and $R_2$ on all $2^{64}$ tuples via Part~C into a per-slice auxiliary table.
  \item \quad\quad Insert $(u_0, u_1, V_0^{\mathrm{KP}}[13])$ into $\mathcal{H}_R[\widehat{\tau}_C, \widehat{\tau}_M, \widetilde{V}_0[12] \xor V_0^{\mathrm{KP}}[12]]$ for all $2^{104}$ matched tuples.
  \item \quad\quad \textbf{for each} outer $14$-byte assignment $\mathbf{b} \setminus \{b_{14}\} \in \F_{2^8}^{14}$ \textbf{do}
  \item \quad\quad\quad Execute Steps~3--5 of Table~\ref{tab:blue-eqs-8r-192-skkr} ($35$ S-boxes), obtaining $\RK_1[13]$.
  \item \quad\quad\quad \textbf{for each} $b_{14} = X_5[2] \in \F_{2^8}$ \textbf{do}
  \item \quad\quad\quad\quad Execute Steps~6--8 ($48$ required S-boxes) to obtain $\widehat{\tau}_C$, $\widehat{\tau}_M$, $\widehat{\sigma} = \widehat{\RK}_1[12]$, $\widehat{Z}_2[8,5,2,15]$, and $\widehat{Z}_1[9]$.
  \item \quad\quad\quad\quad \textbf{for each} $(u_0, u_1, V_0^{\mathrm{KP}}[13]) \in \mathcal{H}_R[\widehat{\tau}_C, \widehat{\tau}_M, \widehat{\sigma}]$ (expected $1.0$ hit) \textbf{do}
  \item \quad\quad\quad\quad\quad Check $V_0[13]$ via Table~\ref{tab:red-eqs-8r-192-skkr} Part~D ($10$ S-boxes). If matched, recover $K$ from $(\mathbf{x}, u_0, u_1)$ and \textbf{return} $K$ if $E_K(P_{\mathrm{chk}}^{(1,2)}) = C_{\mathrm{chk}}^{(1,2)}$.
\end{enumerate}
\end{footnotesize}
\vspace{1pt}
\hrule
\caption{Single-key MITM key-recovery procedure for $8$-round \AESb{}.}
\label{alg:8r192-skkr}
\end{figure}

\begin{table}[t]
\centering
\caption{Complexity accounting for $8$-round \AESb{} KP MITM ($D{=}2^{120}$, $r{=}256$, $2^{64}$ slices, $M{=}2^{101.6}$ blocks, $63.2\%$ success).}
\label{tab:cost8r-192-skkr}
\scriptsize
\setlength{\tabcolsep}{2.2pt}
\renewcommand{\arraystretch}{1.13}
\begin{tabular}{@{}lcccc@{}}
\toprule
Phase & S-Boxes & Unit Cost & Count / Slice & Total ($r{=}256$) \\
\midrule
Full $8$-round \AESb{} enc. & $148$ & $1.0000$ & Ref.\ unit & --- \\
\midrule
Data filter $\mathcal{T}_{\mathrm{data}}$ ($C \in F_C$, wr.) & --- & $1.0000$ & Once ($2^{56}$) & $2^{56.0}$ (once) \\
Red $R_1$/$R_2$ (aux.\ tbl rd.\ + $\mathcal{H}_R$ wr.) & $4\,/\,6$ & $1.0000$ & $2 \cdot 2^{104}$ & $2^{169.0}$ \\
Outer $\mathbf{b}\!\setminus\!\{b_{14}\}$ (Steps~3--5) & $35$ & $0.2365$ & $2^{112}$ & $0.0009 \cdot 2^{184}$ \\
Inner $b_{14}$ (Steps~6--8) & $48$ & $0.3243$ & $2^{120}$ & $0.3243 \cdot 2^{184}$ \\
Secondary $V_0[13]$ filter & $10$ & $0.0676$ & $2^{120}$ (exp.) & $0.0676 \cdot 2^{184}$ \\
Full $8$-round check & $148$ & $1.0000$ & $2^{112}$ (exp.) & $0.0039 \cdot 2^{184}$ \\
Confirm $2^{48}$ false keys & $148$ & $1.0000$ & $2^{-16}$ & $2^{48.0}$ \\
Large-table accesses ($\mathcal{H}_R$ probes) & --- & $1.0000$ & $2^{120}$ & $1.0000 \cdot 2^{184}$ \\
\midrule
\textbf{Total ($r{=}256$, $63.2\%$ success)} & --- & --- & $\mathbf{1.3967 \cdot 2^{120}}$ & $\mathbf{1.3967 \cdot 2^{184}}$ ($\mathbf{2^{184.5}}$) \\
\bottomrule
\multicolumn{5}{@{}p{0.97\textwidth}@{}}{\scriptsize Red $R_1$/$R_2$ combines $2^{168.0}$ auxiliary-table reads and $2^{168.0}$ $\mathcal{H}_R$ writes ($2^{169.0}$ total, $2^{-15}$ of Blue probes and negligible). Unit Cost charges $+1.0000$ per large-table read or write.}
\end{tabular}
\end{table}

\clearpage
\section{Key-Recovery Attack on 8-Round \AESb{}}
\label{sec:mr-8r192kr}

This section presents a single-key MITM key-recovery attack on $8$-round \AESb{} with a two-byte Red subspace, two residual Blue bytes per bucket, and a two-byte simultaneous match.
It uses no precomputed root tables and operates in both chosen-ciphertext and known-plaintext modes over all $2^{192}$ keys.

\subsection{MITM Characteristic}
\label{sec:mr-8r192kr-trail}

\begin{figure}[p]
\centering
\resizebox{\textwidth}{!}{%
\includegraphics{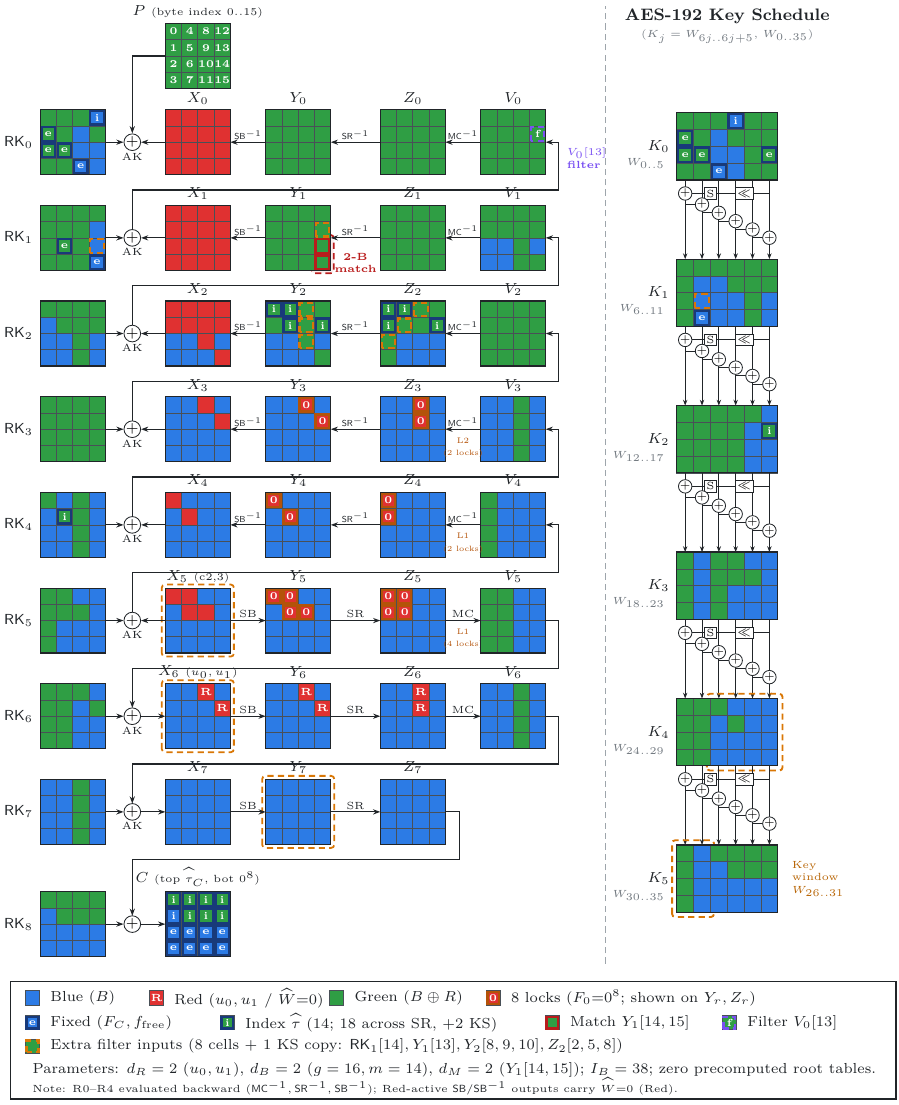}%
}
\caption{MITM characteristic for $8$-round \AESb{} from $(X_5[\text{cols } 2,3\text{ of }\SR], X_6, Y_7)$ with matching at $Y_1[14,15]$.}
\label{fig:mr-trail-8r192kr}
\end{figure}

Fig.~\ref{fig:mr-trail-8r192kr} shows the $8$-round single-key MITM characteristic built from the $2.5$-round bijective initial structure spanning Rounds~$5$--$7$:
\[
  \bigl(X_5[\text{cols } 2, 3 \text{ of }\SR],\; X_6[0..15],\; Y_7[0..15]\bigr) \;\in\; \F_{2^8}^{40},
\]
where the eight Round-$5$ bytes are $X_5[8,13,2,7]$ and $X_5[12,1,6,11]$.
Evaluating
\begin{align}
  \RK_6[8..15] &= \MC(\SR(\SB(X_5[\text{cols } 2, 3]))) \xor X_6[8..15], \label{eq:mr-8r192kr-rk6}\\
  \RK_7[0..15] &= \MC(\SR(\SB(X_6))) \xor \ISB(Y_7) \label{eq:mr-8r192kr-rk7}
\end{align}
determines six consecutive key columns $(\RK_6^{(2)}, \RK_6^{(3)}, \RK_7^{(0..3)}) = W_{26..31}$ that expand bidirectionally to $\RK_0..\RK_8$ (recovering $K = (\RK_0, \RK_1^{(0)}, \RK_1^{(1)})$).
Encrypting $Y_7$ forward gives $C = \SR(Y_7) \xor \RK_8$, while decrypting $X_6$ backward through Rounds~$5$--$0$ recovers $P = X_0 \xor \RK_0$.

Inside Round~$6$, we place a free two-byte Red subspace with zero Blue part:
\begin{equation}
  X_6[8] = u_0, \qquad X_6[13] = u_1, \qquad (u_0, u_1) \in \F_{2^8}^2,
  \label{eq:mr-8r192kr-red}
\end{equation}
leaving $I_B = 40 - 2 = 38$ free Blue starting bytes $\mathbf{x} \in \F_{2^8}^{38}$.
Define $s_0 := S(u_0)$, $s_1 := S(u_1)$, and $v(s_0, s_1) := \MC(s_0, s_1, 0, 0)^\top = (\hex{02}\,s_0 \xor \hex{03}\,s_1,\, s_0 \xor \hex{02}\,s_1,\, s_0 \xor s_1,\, \hex{03}\,s_0 \xor s_1)^\top$.
Under the additive split~\eqref{eq:hat-split}, relation~\eqref{eq:mr-8r192kr-red} and eight outer zero-Blue conditions arranged in two layers establish the following propagation:
\begin{enumerate}
  \item \textbf{S-box-free forward expansion and nine Red-inactive ciphertext bytes.}
  Because $X_5[\text{cols } 2, 3]$ and $Y_7$ carry zero Red bytes,~\eqref{eq:mr-8r192kr-rk6}--\eqref{eq:mr-8r192kr-rk7} give $\widetilde{\RK}_6^{(2)} = (u_0,0,0,0)^\top$, $\widetilde{\RK}_6^{(3)} = (0,u_1,0,0)^\top$, $\widetilde{\RK}_7^{(2)} = v(s_0, s_1)$, and $\widetilde{\RK}_7^{(0,1,3)} = 0$.
  Forward expansion crosses zero key-schedule S-boxes from $\RK_7^{(2)}$ through $\RK_8^{(3)}$ because $\widetilde{\RK}_7^{(1)} = 0$, yielding $\widetilde{\RK}_8^{(0)} = (u_0,0,0,0)^\top$ and $\widetilde{\RK}_8^{(1,2,3)} = (u_0,u_1,0,0)^\top$.
  Round~$7$ remains completely Red-inactive, leaving the nine ciphertext bytes $C[1,2,3,6,7,10,11,14,15]$ Red-inactive.
  The remaining seven ciphertext bytes depend on $(u_0, u_1)$ purely by XOR:
  \begin{equation}
    \widetilde{C}[0,4,8,12] = (u_0, u_0, u_0, u_0), \qquad \widetilde{C}[5,9,13] = (u_1, u_1, u_1).
    \label{eq:mr-8r192kr-ctred}
  \end{equation}

  \item \textbf{Two-layer zero-Blue cancellation and a ten-byte equality.}
  Backward expansion crosses zero key-schedule S-boxes from $\RK_6^{(1)}$ back to $\RK_4^{(2)}$ because $\widetilde{\RK}_5^{(3)} = 0$, producing $\widetilde{\RK}_6^{(0)} = \widetilde{\RK}_6^{(1)} = v(s_0, s_1)$, $\widetilde{\RK}_5^{(0)} = v(s_0, s_1) \xor (u_0,0,0,0)^\top$, $\widetilde{\RK}_5^{(1)} = (u_0,u_1,0,0)^\top$, $\widetilde{\RK}_5^{(2)} = (0,u_1,0,0)^\top$, and $\widetilde{\RK}_5^{(3)} = 0$.
  To cancel these terms across Rounds~$5$, $4$, and~$3$, we impose eight outer zero-Blue conditions $F_0 = F_0^{(1)} \cup F_0^{(2)}$ in two layers:
  \begin{align}
    F_0^{(1)} &= \bigl\{\lk{\widehat{Z}_5[0]},\, \lk{\widehat{Z}_5[1]},\, \lk{\widehat{Z}_5[4]},\, \lk{\widehat{Z}_5[5]},\, \lk{\widehat{Z}_4[0]},\, \lk{\widehat{Z}_4[1]}\bigr\} \;=\; 0^6, \nonumber\\
    F_0^{(2)} &= \bigl\{\lk{\widehat{Z}_3[8]},\, \lk{\widehat{Z}_3[9]}\bigr\} \;=\; 0^2.
    \label{eq:mr-8r192kr-f0}
  \end{align}
  Because $\widetilde{Z}_5[0,4] = s_0$ and $\widetilde{Z}_5[1,5] = s_1$, the first four conditions in $F_0^{(1)}$ force $X_5[0] = X_5[4] = S^{-1}(s_0) = u_0$ and $X_5[5] = X_5[9] = S^{-1}(s_1) = u_1$.
  These cancel $\widetilde{\RK}_5[0,4,5,9]$ identically, reducing Round~$4$ to $\widetilde{V}_4^{(0)} = v(s_0, s_1)$ and $\widetilde{V}_4^{(1..3)} = 0$.
  Since $\widetilde{Z}_4[0,1] = (s_0, s_1)$, the remaining two conditions in $F_0^{(1)}$ force $X_4[0] = u_0$ and $X_4[5] = u_1$.
  They cancel $\widetilde{\RK}_4^{(0)} = (u_0,0,0,0)^\top$ and $\widetilde{\RK}_4^{(1)} = (0,u_1,0,0)^\top$, leaving only $\widetilde{V}_3^{(2)} = v(s_0, s_1)$ active in Round~$3$.
  Layer~$2$ ($F_0^{(2)}$) then forces $X_3[8] = u_0$ and $X_3[13] = u_1$, canceling $\widetilde{\RK}_3[8,13] = (u_0, u_1)$ identically.
  Together,~\eqref{eq:mr-8r192kr-red} and~\eqref{eq:mr-8r192kr-f0} are equivalent to the ten-byte equality
  \begin{align}
    X_3[8] &= X_4[0] = X_5[0] = X_5[4] = X_6[8] = u_0, \nonumber\\
    X_3[13] &= X_4[5] = X_5[5] = X_5[9] = X_6[13] = u_1.
    \label{eq:mr-8r192kr-10eq}
  \end{align}
  Every inverse S-box on these eight locked bytes cancels $S^{-1} \circ S = \mathrm{id}$ directly.

  \item \textbf{Simultaneous two-byte match at $Y_1[14,15]$ and third-byte filter at $V_0[13]$.}
  Across $\RK_3^{(0)}..\RK_4^{(1)}$, the sole Red-active key-schedule S-box is $t_0 := S(\widehat{\RK}_4[5] \xor u_1)$, which enters $\widetilde{\RK}_3[0] = (\hex{02}\,s_0 \xor \hex{03}\,s_1) \xor t_0$ and propagates to $\widetilde{\RK}_1[12] = t_0$ and $\widetilde{\RK}_0[1] = s_0 \xor \hex{02}\,s_1 \xor t_4$ with $t_4 := S(\widehat{\RK}_1[6] \xor s_0 \xor s_1)$.
  In Round~$2$, the six bytes $X_2[2,3,6,7,11,14]$ remain pure Blue, and $Z_2[0,13,4,1]$ carry only Red terms from $s_0, s_1, t_0$ (with the $u_1$ terms canceling via $S^{-1}(s_1) = u_1$ in $Z_2[13]$).
  Forward from $P[1,6,11,12]$ through Column~$3$ of Round~$0$ yields $(Y_1[14], Y_1[15])$ and $V_0[13]$ from $(\widehat{\RK}_0[1,6,11,12], \widehat{\RK}_1[6,14,15], u_0, u_1)$.
  Separating $Y_1[14,15]$ additively via~\eqref{eq:hat-split} gives a simultaneous two-byte match:
  \begin{equation}
    \bigl(\widehat{Y}_1[14],\, \widehat{Y}_1[15]\bigr) \;=\; \bigl(Y_1^{\mathrm{pt}}[14] \xor \widetilde{Y}_1[14],\; Y_1^{\mathrm{pt}}[15] \xor \widetilde{Y}_1[15]\bigr).
    \label{eq:mr-8r192kr-match}
  \end{equation}
  Every collision on~\eqref{eq:mr-8r192kr-match} is immediately filtered on $V_0[13]$ using the value $V_0^{\mathrm{pt}}[13]$ already computed from Column~$3$ of Round~$0$ and stored in the third byte of each table entry.
\end{enumerate}

The eight Round-$0$ and Round-$1$ key-schedule dependencies entering~\eqref{eq:mr-8r192kr-match} and the $V_0[13]$ filter comprise six outer-slice bytes $f_{\mathrm{free}}$ (which also fix $\widehat{\RK}_1[14] = \gy{\widehat{\RK}_0[2]} \xor \gy{\widehat{\RK}_0[6]}$) together with $\widehat{\RK}_0[12]$ and $\widehat{\RK}_4[5]$.
Because $Z_2[0,13,4,1]$ supply the remaining four backward inputs of $\widetilde{Y}_1[14,15]$, every Red evaluation in $R_2$ depends solely on $(f_{\mathrm{free}}, \widehat{\tau}, u_0, u_1)$ and the plaintext bytes $P[1,6,11,12]$.
All $148$ S-boxes of $8$-round \AESb{} partition cleanly into $89$ pure-Blue S-boxes ($42$ outer, $46$ inner, and $1$ unused S-box $X_2[14]$) and $59$ non-Blue S-boxes (Red-active or unused, comprising $52$ state plus $7$ key-schedule S-boxes in $\RK_1^{(2)}, \RK_3^{(0)}, \RK_4^{(2)}$).

\paragraph{Full-Key Coverage.}
The eight globally fixed bytes outside $F_0$ lie on the two bottom rows of the ciphertext:
\begin{align}
  F_C &= \bigl\{\gy{C[2]},\, \gy{C[3]},\, \gy{C[6]},\, \gy{C[7]},\, \gy{C[10]},\, \gy{C[11]},\, \gy{C[14]},\, \gy{C[15]}\bigr\} \;=\; 0^8, \nonumber\\
  f_{\mathrm{free}} &= \bigl\{\gy{\widehat{\RK}_0[1]},\, \gy{\widehat{\RK}_0[2]},\, \gy{\widehat{\RK}_0[6]},\, \gy{\RK_0[11]},\, \gy{\widehat{\RK}_1[6]},\, \gy{\RK_1[15]}\bigr\},
  \label{eq:mr-8r192kr-fc}
\end{align}
where the six outer-slice bytes $f_{\mathrm{free}}$ sweep freely over all $N_{\mathrm{outer}} = 2^{48}$ slices.
Zero key-schedule bytes belong to $F_0 \cup F_C$, so the $16$ global byte conditions impose no pure-key relation on $K^* \in \{0,1\}^{192}$.
Every secret key therefore admits an expected $1.0$ valid ciphertext inside the $2^{64}$-element subspace $\mathcal{C} = \{C \in \F_{2^8}^{16} : C[2,3,6,7,10,11,14,15] = 0^8\}$.
Querying all $D = 2^{64}$ ciphertexts in $\mathcal{C}$ achieves $1 - e^{-1} \approx 63.2\%$ success in $r = 1$ pass, and filtering $D = 2^{127}$ known plaintexts across the two disjoint subspaces $C[2] \in \{0, 1\}$ ($C[3,6,7,10,11,14,15] = 0^7$) yields the same $63.2\%$ success rate in $r = 2$ passes.

\subsection{Guess-and-Determine Enumeration}
\label{sec:mr-8r192kr-solver}

The $38$-byte Blue basis partitions into $16$ globally fixed bytes $F_0 \cup F_C$ from~\eqref{eq:mr-8r192kr-f0} and~\eqref{eq:mr-8r192kr-fc}, $6$ outer-slice bytes $f_{\mathrm{free}}$, and $g = 16$ guessed Blue bytes $\mathbf{b} = (b_0,\dots,b_{15})$ with $b_{15} = \gr{Y_7[13]}$ innermost.
The $m = 14$ indexing bytes split into ciphertext-side $\widehat{\tau}_C$ ($8$ bytes) and match-side $\widehat{\tau}_M$ ($6$ bytes), leaving $d_B = g - m = 2$ free Blue bytes:
\begin{align}
  f_{\mathrm{free}} &= \bigl\{\gy{\widehat{\RK}_0[1]},\, \gy{\widehat{\RK}_0[2]},\, \gy{\widehat{\RK}_0[6]},\, \gy{\RK_0[11]},\, \gy{\widehat{\RK}_1[6]},\, \gy{\RK_1[15]}\bigr\}, \nonumber\\
  \mathbf{b} &= \bigl(\gr{X_5[2]},\, \gr{X_5[7]},\, \gr{X_6[1]},\, \gr{X_6[2]},\, \gr{X_6[3]},\, \gr{X_6[6]},\, \gr{X_6[7]},\, \gr{X_6[9]}, \nonumber\\
             &\qquad \gr{X_6[12]},\, \gr{X_6[14]},\, \gr{Y_7[3]},\, \gr{Y_7[7]},\, \gr{Y_7[11]},\, \gr{Y_7[14]},\, \gr{Y_7[15]},\, \gr{Y_7[13]}\bigr), \label{eq:mr-8r192kr-seeds}\\
  \widehat{\tau}_C &= \bigl(\rd{\widehat{C}[0,1,4,5,8,9,12,13]}\bigr), \qquad
  \widehat{\tau}_M = \bigl(\rd{\RK_0[12]},\, \rd{\widehat{\RK}_4[5]},\, \rd{\widehat{Z}_2[0,13,4,1]}\bigr). \nonumber
\end{align}

\begin{figure}[p]
\centering
\resizebox{\textwidth}{!}{%
\includegraphics{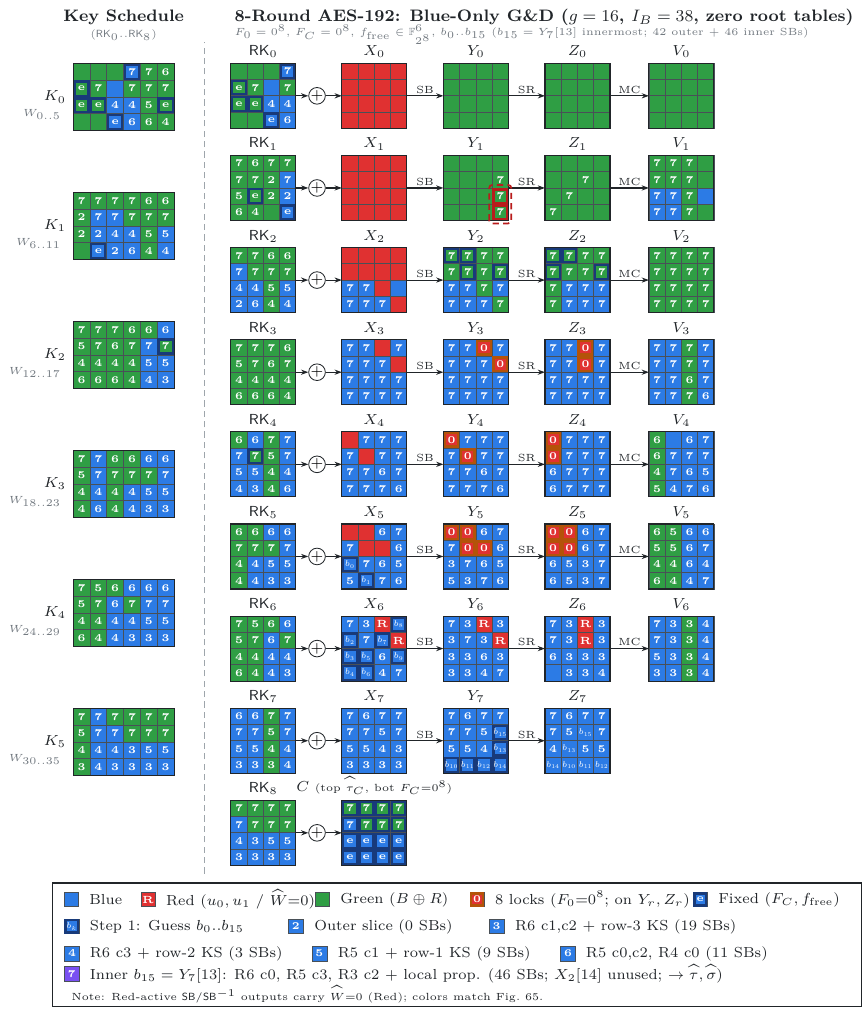}%
}
\caption{Blue-only guess-and-determine enumeration (Steps~1--7) for $8$-round \AESb{} key recovery (Tables~\ref{tab:mr-blue-8r192kr}--\ref{tab:mr-blue-8r192kr-c}).}
\label{fig:mr-solver-8r192kr}
\end{figure}

Fig.~\ref{fig:mr-solver-8r192kr} shows the cell-by-cell Blue-only enumeration across Steps~1--7, and Tables~\ref{tab:mr-blue-8r192kr}--\ref{tab:mr-blue-8r192kr-c} list the equations.
The entire deduction requires zero cross-round linear eliminations, using only elementary \AESb{} key-schedule identities and single-column $4$-of-$8$ MDS inversions.
Placing $b_{15} = \gr{Y_7[13]}$ innermost moves Steps~2--6 ($42$ S-boxes across $R_6$ Columns~$1$--$3$, $R_5$ Columns~$0$--$2$, and $R_4$ Column~$0$) outside the $256$-way loop.
Inside Step~7, pure local propagation and three single-column MDS inversions complete all $14$ bytes of $\widehat{\tau}$, both match bytes $\widehat{Y}_1[14,15]$, and the filter inputs $(\widehat{Y}_1[13], \widehat{Z}_2[8,5,2], \RK_1[13])$ in exactly $46$ S-boxes (omitting the unused S-box $X_2[14]$).

Table~\ref{tab:mr-red-8r192kr} gives the Red-first evaluation.
By~\eqref{eq:mr-8r192kr-ctred}, $R_1$ converts each stored pair $(C, P[1,6,11,12])$ and $(u_0, u_1) \in \F_{2^8}^2$ directly into $\widehat{\tau}_C$ in zero S-boxes, avoiding any random lookups into $\mathcal{T}_{\mathrm{data}}$.
Nesting the six loops over $\widehat{\tau}_M = (\rd{\RK_0[12]}, \rd{\widehat{\RK}_4[5]}, \rd{\widehat{Z}_2[0,13,4,1]})$ inside $(u_0, u_1, C, P)$ computes only one S-box ($t_{18}$) at the innermost level, averaging $1.004$ S-boxes per insertion into $\mathcal{H}_R$ with zero auxiliary memory.
Storing the precomputed byte $V_0^{\mathrm{pt}}[13]$ alongside $(u_0, u_1)$ as a three-byte entry in $\mathcal{H}_R$ eliminates both the four plaintext S-boxes and any $\mathcal{T}_{\mathrm{data}}$ lookup during the third-byte secondary filter in Part~D.

\begin{table}[p]
\centering
\caption{Blue-only guess-and-determine equations for Steps~1--4 of $8$-round \AESb{} key recovery (Fig.~\ref{fig:mr-solver-8r192kr}).}
\label{tab:mr-blue-8r192kr}
\scriptsize
\setlength{\tabcolsep}{2.2pt}
\renewcommand{\arraystretch}{0.96}

\end{table}

\begin{table}[p]
\centering
\caption{Blue-only guess-and-determine equations for Steps~5--6 of $8$-round \AESb{} key recovery (continued from Table~\ref{tab:mr-blue-8r192kr}).}
\label{tab:mr-blue-8r192kr-b}
\scriptsize
\setlength{\tabcolsep}{2.2pt}
\renewcommand{\arraystretch}{0.96}
%
\end{table}

\begin{table}[p]
\centering
\caption{Blue-only guess-and-determine equations for Step~7 of $8$-round \AESb{} key recovery (continued from Table~\ref{tab:mr-blue-8r192kr-b}).}
\label{tab:mr-blue-8r192kr-c}
\scriptsize
\setlength{\tabcolsep}{2.2pt}
\renewcommand{\arraystretch}{0.96}
%
\end{table}

\begin{table}[!htbp]
\centering
\caption{Red-first evaluation, match at $Y_1[14,15]$, and secondary filter at $V_0[13]$ for $8$-round \AESb{} key recovery.}
\label{tab:mr-red-8r192kr}
\footnotesize
\setlength{\tabcolsep}{3.4pt}
\renewcommand{\arraystretch}{1.14}
%
\end{table}

\subsection{Attack Procedure and Complexity}
\label{sec:mr-8r192kr-proc}

Algorithm~\ref{alg:mr-8r192kr} specifies the primary chosen-ciphertext key-recovery procedure on $8$-round \AESb{} ($D = 2^{64}$, $r = 1$ pass), and Table~\ref{tab:mr-cost-8r192kr} lists its exact complexity in $148$-S-box encryption equivalents ($128$ state plus $20$ key-schedule S-boxes across $\RK_1^{(2)}, \RK_3^{(0)}, \RK_4^{(2)}, \RK_6^{(0)}, \RK_7^{(2)}$).
Because $\mathcal{H}_R$ is cleared and reused across all $N_{\mathrm{outer}} = 2^{48}$ outer slices, peak memory is governed by its $2^{128}$ three-byte entries $(u_0, u_1, v_{0,13}^{\mathrm{pt}})$:
\[
  M \;=\; 2^{128} \text{ three-byte entries} \;=\; 2^{125.6} \text{ state blocks},
\]
which dominates the $2^{64}$-entry $\mathcal{T}_{\mathrm{data}}$ ($2^{62.0}$ blocks storing $P[1,6,11,12]$).

Querying $\mathcal{O}_{K^*}^{-1}(C)$ across all $2^{64}$ ciphertexts $C \in \mathcal{C}$ and writing $\mathcal{T}_{\mathrm{data}}$ takes $2^{65.0}$ encryptions once.
Within each outer slice, scanning $\mathcal{T}_{\mathrm{data}}$ sequentially across $(u_0, u_1) \in \F_{2^8}^2$ performs $2^{80}$ reads ($2^{128.0}$ total across all $2^{48}$ slices, negligible) and evaluates Part~A ($3 \cdot 2^{16}$ S-boxes per slice) and Part~B ($3 \cdot 2^{80}$ S-boxes per slice, $2^{128.0}$ tuples total, negligible).
In $R_2$ (Part~C), the nested loops over $\widehat{\tau}_M$ evaluate $(1 + 2^{-8} + 2^{-16} + 2^{-24} + 2^{-32} + 3 \cdot 2^{-40} + 3 \cdot 2^{-48}) \cdot 2^{128} = 1.0039 \cdot 2^{128}$ S-boxes per slice ($0.0068 \cdot 2^{176}$ encryptions total).
They also perform $2^{128}$ random writes to $\mathcal{H}_R$ per slice ($1.0000 \cdot 2^{176}$ encryptions across all $2^{48}$ slices under Sect.~\ref{sec:notation}).
In the Blue phase, Steps~3--6 cost $42/(256 \cdot 148) = 0.0011 \cdot 2^{176}$ encryptions and Step~7 costs $46/148 = 0.3108 \cdot 2^{176}$ encryptions.
Each of the $2^{176}$ Blue states performs one random probe to $\mathcal{H}_R$ ($1.0000 \cdot 2^{176}$ encryptions) with an expected $2^{128}/2^{128} = 1.0$ hit.
Evaluating Part~D ($7$ S-boxes) costs $7/148 = 0.0473 \cdot 2^{176}$ encryptions and leaves $2^{168}$ survivors for one full $8$-round confirmation encryption ($0.0039 \cdot 2^{176}$ encryptions).
Only $2^{168}/2^{128} = 2^{40}$ false keys survive the first confirmation pair and are eliminated on the second pair in $2^{40.0}$ encryptions.
Summing all terms yields total chosen-ciphertext time complexity ($63.2\%$ success probability)
\begin{align*}
  T_{\mathrm{CC}} &\;=\; (0.0068 + 1.0000 + 0.0011 + 0.3108 + 1.0000 + 0.0473 + 0.0039) \cdot 2^{176} \\
                  &\;=\; 2.3699 \cdot 2^{176} \;\approx\; 2^{177.2}.
\end{align*}

\paragraph{Known-Plaintext Mode.}
The same characteristic works in known-plaintext mode with $D = 2^{127}$ pairs by running $r = 2$ disjoint passes with $C[2] = c_{\mathrm{pass}} \in \{0, 1\}$ and $C[3,6,7,10,11,14,15] = 0^7$.
One initial scan over the $2^{127}$ pairs populates two filtered tables $\mathcal{T}_{\mathrm{data}}^{(0,1)}$, each storing an expected $2^{63}$ four-byte entries $P[1,6,11,12]$ ($2^{62.0}$ blocks combined).
In each pass, $R_2$ writes $2^{127}$ three-byte entries into $\mathcal{H}_R$ ($M = 2^{127}$ entries $= 2^{124.6}$ blocks, reused across passes and slices), yielding $0.5$ expected hits per Blue state.
Across both passes ($2^{49}$ slices), costs in units of $2^{176}$ are $1.0000$ ($\mathcal{H}_R$ writes), $0.0068$ ($R_2$ S-boxes), $0.0022$ (outer Blue), $0.6216$ (inner Blue), $2.0000$ ($\mathcal{H}_R$ probes), $0.0473$ ($V_0[13]$ filter), and $0.0039$ (full checks).
These sum to $T_{\mathrm{KP}} = 3.6818 \cdot 2^{176} \approx 2^{177.9}$ encryptions at $1 - e^{-1} \approx 63.2\%$ success.

\begin{figure}[t]
\hrule
\vspace{3pt}
\algtitle{alg:mr-8r192kr}{Single-Key Key-Recovery Attack on 8-Round \AESb{}}
\vspace{2pt}
\hrule
\vspace{3pt}
\begin{footnotesize}
\noindent\textbf{Input:} Decryption oracle $\mathcal{O}_{K^*}^{-1}$ under $K^* \in \{0,1\}^{192}$, two confirmation pairs $(P_{\mathrm{chk}}^{(1,2)}, C_{\mathrm{chk}}^{(1,2)})$.\par
\noindent\textbf{Output:} Secret key $K^*$.\par
\noindent\textbf{Data Collection (once):} Query $P = \mathcal{O}_{K^*}^{-1}(C)$ for all $2^{64}$ ciphertexts $C \in \mathcal{C}$ ($C[2,3,6,7,10,11,14,15] = 0^8$) and store $P[1,6,11,12]$ in $\mathcal{T}_{\mathrm{data}}[C]$ ($2^{64}$ four-byte entries).\par
\noindent\textbf{Online Key Recovery ($N_{\mathrm{outer}} = 2^{48}$ slices, $63.2\%$ success):}
\begin{enumerate}
  \item \textbf{for each} outer slice $f_{\mathrm{free}} \in \F_{2^8}^6$ (with $F_0 = 0^8, F_C = 0^8$) \textbf{do}
  \item \quad Execute Step~2 of Table~\ref{tab:mr-blue-8r192kr} ($0$ S-boxes) and clear $\mathcal{H}_R$.
  \item \quad \textbf{for each} $(u_0, u_1) \in \F_{2^8}^2$ \textbf{do}
  \item \quad\quad Compute Part~A of Table~\ref{tab:mr-red-8r192kr} ($3$ S-boxes).
  \item \quad\quad \textbf{for each} $(C, P[1,6,11,12]) \in \mathcal{T}_{\mathrm{data}}$ ($2^{64}$ sequential reads) \textbf{do}
  \item \quad\quad\quad Compute $\widehat{\tau}_C$ and $z_{0,13..15}$ (Part~B, $3$ S-boxes), then sweep $\widehat{\tau}_M = (\RK_0[12], \widehat{\RK}_4[5], \widehat{Z}_2[0,13,4,1]) \in \F_{2^8}^6$ in nested loops (Part~C, $1.004$ S-boxes/write) and store $(u_0, u_1, v_{0,13}^{\mathrm{pt}})$ in $\mathcal{H}_R[\widehat{\tau}_C, \widehat{\tau}_M, Y_1^{\mathrm{pt}}[14] \xor \widetilde{Y}_1[14], Y_1^{\mathrm{pt}}[15] \xor \widetilde{Y}_1[15]]$.
  \item \quad \textbf{for each} outer $15$-byte assignment $\mathbf{b} \setminus \{b_{15}\} \in \F_{2^8}^{15}$ \textbf{do}
  \item \quad\quad Execute Steps~3--6 of Tables~\ref{tab:mr-blue-8r192kr}--\ref{tab:mr-blue-8r192kr-b} ($42$ S-boxes).
  \item \quad\quad \textbf{for each} $b_{15} = Y_7[13] \in \F_{2^8}$ \textbf{do}
  \item \quad\quad\quad Execute Step~7 of Table~\ref{tab:mr-blue-8r192kr-c} ($46$ S-boxes) to obtain $\widehat{\tau}_C, \widehat{\tau}_M, \widehat{Y}_1[14,15], \widehat{Y}_1[13], \widehat{Z}_2[8,5,2]$, and $\RK_1[13]$.
  \item \quad\quad\quad \textbf{for each} $(u_0, u_1, v_{0,13}^{\mathrm{pt}}) \in \mathcal{H}_R[\widehat{\tau}_C, \widehat{\tau}_M, \widehat{Y}_1[14], \widehat{Y}_1[15]]$ (expected $1.0$ hit) \textbf{do}
  \item \quad\quad\quad\quad Check $t_{38} \xor \RK_1[13] = v_{0,13}^{\mathrm{pt}}$ via Table~\ref{tab:mr-red-8r192kr} Part~D ($7$ S-boxes). If matched, recover $K$ from $(X_5[\text{cols } 2,3], X_6, Y_7)$ using~\eqref{eq:mr-8r192kr-10eq} and \textbf{return} $K$ if $E_K(P_{\mathrm{chk}}^{(1,2)}) = C_{\mathrm{chk}}^{(1,2)}$.
\end{enumerate}
\end{footnotesize}
\vspace{1pt}
\hrule
\end{figure}

\begin{table}[t]
\centering
\caption{S-box and memory-access accounting for $8$-round \AESb{} key recovery ($148$ S-boxes per encryption, $63.2\%$ success).}
\label{tab:mr-cost-8r192kr}
\scriptsize
\setlength{\tabcolsep}{2.6pt}
\renewcommand{\arraystretch}{1.14}
\begin{tabular}{@{}lcccc@{}}
\toprule
Phase & S-Boxes & Unit Cost & CC ($D{=}2^{64}$) & KP ($D{=}2^{127}$) \\
\midrule
Full $8$-round \AESb{} enc. & $148$ & $1.0000$ & Ref.\ unit & Ref.\ unit \\
\midrule
Data queries + $\mathcal{T}_{\mathrm{data}}$ (write) & $148$ & $2.0000$ & $2^{65.0}$ (once) & $2^{127.0}$ (scan) \\
Red Parts~A--B ($\mathcal{T}_{\mathrm{data}}$ seq.\ rd.) & $3\,/\,3$ & --- & $2^{128.0}$ (negl.) & $2^{128.0}$ (negl.) \\
$R_2$ nested S-boxes (Part~C) & $1.004$ & $0.0068$ & $0.0068 \cdot 2^{176}$ & $0.0068 \cdot 2^{176}$ \\
Table writes ($\mathcal{H}_R$, $2^{176}$) & --- & $1.0000$ & $1.0000 \cdot 2^{176}$ & $1.0000 \cdot 2^{176}$ \\
Outer $\mathbf{b}\!\setminus\!\{b_{15}\}$ (Steps~3--6) & $42$ & $0.2838$ & $0.0011 \cdot 2^{176}$ & $0.0022 \cdot 2^{176}$ \\
Inner $b_{15}$ (Step~7, excl.\ $X_2[14]$) & $46$ & $0.3108$ & $0.3108 \cdot 2^{176}$ & $0.6216 \cdot 2^{176}$ \\
Table probes ($\mathcal{H}_R$, $2^{176}/2^{177}$) & --- & $1.0000$ & $1.0000 \cdot 2^{176}$ & $2.0000 \cdot 2^{176}$ \\
Secondary $V_0[13]$ filter (Part~D) & $7$ & $0.0473$ & $0.0473 \cdot 2^{176}$ & $0.0473 \cdot 2^{176}$ \\
Full $8$-round check ($2^{168}$) & $148$ & $1.0000$ & $0.0039 \cdot 2^{176}$ & $0.0039 \cdot 2^{176}$ \\
Confirm $2^{40}$ false keys & $148$ & $1.0000$ & $2^{40.0}$ (once) & $2^{40.0}$ (once) \\
\midrule
\textbf{Total time ($63.2\%$ success)} & --- & --- & $\mathbf{2^{177.2}}$ & $\mathbf{2^{177.9}}$ \\
Memory (entries / $128$-bit blocks) & --- & --- & $2^{128}$ / $2^{125.6}$ & $2^{127}$ / $2^{124.6}$ \\
\bottomrule
\multicolumn{5}{@{}p{0.98\textwidth}@{}}{
\scriptsize Per Sect.~\ref{sec:notation}, random accesses to $\mathcal{H}_R, \mathcal{T}_{\mathrm{data}}$ cost $1.0000$ enc.\ ($N_S = 148$), and sequential scans of $\mathcal{T}_{\mathrm{data}}$ are negligible. CC sum: $2.3699 \cdot 2^{176} \approx 2^{177.2}$. KP sum: $3.6818 \cdot 2^{176} \approx 2^{177.9}$.}
\end{tabular}
\end{table}

\clearpage
\section{Low-Data Known-Plaintext Key-Recovery Attacks on \AES{}}
\label{sec:aes-2kp-skkr}

This section presents zero-table single-key attacks on $7$-round \AESb{} (Sect.~\ref{sec:aes192-7r-2kp}, two known pairs) and $5$-round \AESa{} (Sect.~\ref{sec:aes128-5r-2kp}, one known pair, with an optional second pair to reject the expected single false key matching $(P_0, C_0)$).
Fixing $(P_0, C_0)$ bijectively parameterizes all $2^{|K|}$ keys. With one $1$-byte entry per index slot in $\mathcal{H}_R$, each attack succeeds with probability $1 - e^{-1} \approx 63.2\%$ (or $100\%$ if storing collision lists).
In both attacks, storing the smaller $(m+1)$-byte Red table $\mathcal{H}_R$ while enumerating the $g$-byte Blue space sequentially caps online memory at $2^{8(m+1)}$ one-byte entries with zero offline root tables.

\subsection{7-Round \AESb{}}
\label{sec:aes192-7r-2kp}

\begin{figure}[p]
\centering
\resizebox{!}{0.76\textheight}{%
\includegraphics{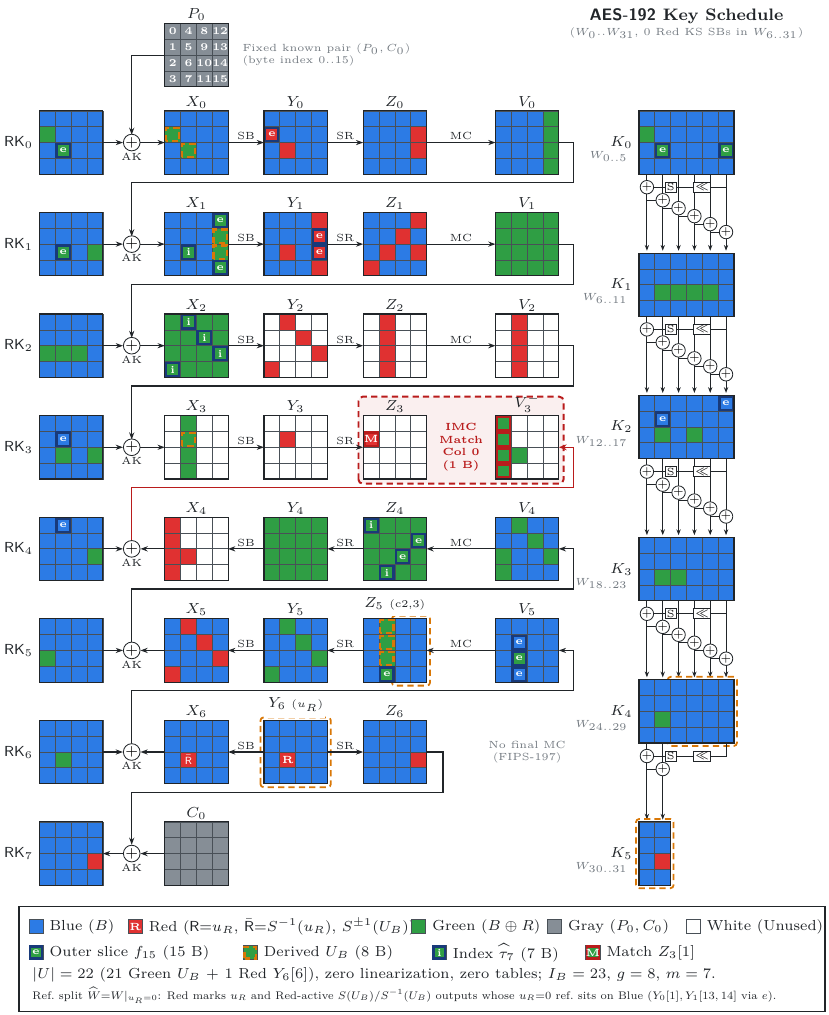}%
}
\caption{Single-key MITM characteristic for $7$-round \AESb{} starting from $(Y_6, X_5[\text{cols }2,3])$ without S-box linearization and matching at Round~$3$ Column~$0$.}
\label{fig:trail7r-192-2kp}
\end{figure}

\paragraph{MITM Characteristic and Reference-Point Splitting.}
The attack starts from the $24$-byte bijective initial structure $(Y_6[0..15], X_5[8,13,2,7,12,1,6,11]) \in \F_{2^8}^{24}$ at fixed $(P_0, C_0)$.
Six consecutive key columns follow directly from
\[\RK_7 = \SR(Y_6) \xor C_0, \qquad \RK_6^{(2,3)} = \MC(\SR(\SB(X_5[\text{cols }2,3]))) \xor \ISB(Y_6)^{(2,3)}.\]
Expanding $(\RK_6^{(2,3)}, \RK_7)$ backward recovers $\RK_0..\RK_6$ and determines $K = (\RK_0, \RK_1^{(0,1)})$ bijectively.
Fig.~\ref{fig:trail7r-192-2kp} shows the resulting $7$-round characteristic.
We choose the single-byte Red neutral variable
\begin{equation}
  Y_6[6] \;=\; u_R, \qquad u_R \in \F_{2^8},
  \label{eq:curve7r-192-2kp}
\end{equation}
leaving all $I_B = 23$ remaining starting bytes independent of $u_R$.
Then $\widetilde{\RK}_7[14] = u_R$ propagates linearly across $26$ consecutive key-schedule columns $\RK_7^{(3)}$ down to $\RK_1^{(2)}$ without crossing a single Red-active key-schedule S-box:
\begin{align*}
  \widetilde{\RK}_7[14] &= \widetilde{\RK}_6[6] = \widetilde{\RK}_5[2] = \widetilde{\RK}_4[14] = \widetilde{\RK}_3[6,14] \\
                        &= \widetilde{\RK}_2[2,6,10] = \widetilde{\RK}_1[6,14] = \widetilde{\RK}_0[6] = u_R,
\end{align*}
crossing only one key-schedule S-box $S(\RK_1[6])$ to induce $\widetilde{\RK}_0[1]$.
Backward from $Y_6[6]$, the single active byte $\widetilde{V}_5[6] = \widetilde{X}_6[6] \xor u_R$ activates Column~$1$ of $Z_5$, four bytes $Z_4[0,7,10,13]$, and Column~$0$ of $V_3^- = X_4 \xor \RK_4$.
Forward from $P_0$, the two active bytes of $\RK_0[1,6]$ activate Column~$3$ and byte $6$ of $X_1$, four bytes $X_2[3,4,9,14]$, and $X_3[5] \to Y_3[5] = Z_3[1]$, yielding the single-byte Round-$3$ Column-$0$ matching condition
\begin{equation}
  \sigma \;:=\; Y_3[5] \;\xor\; \hex{09}\,V_3^-[0] \;\xor\; \hex{0e}\,V_3^-[1] \;\xor\; \hex{0b}\,V_3^-[2] \;\xor\; \hex{0d}\,V_3^-[3] \;=\; 0.
  \label{eq:match7r-192-2kp}
\end{equation}
Exactly $|U| = 22$ Red-active S-boxes feed into~\eqref{eq:match7r-192-2kp}: the pure-Red starting S-box $S^{-1}(Y_6[6]) = X_6[6]$ and $21$ Green S-boxes $U_B$:
\begin{align}
  U_B \;=\; \bigl\{&\RK_1[6],\, Z_5[4..7],\, X_0[1,6],\, X_1[6,12..15], \nonumber\\
                   &X_2[3,4,9,14],\, X_3[5],\, Z_4[0,7,10,13]\bigr\}.
  \label{eq:ub-7r-192-2kp}
\end{align}

To keep both Blue and Red deduction acyclic, we split every wire $W$ at the reference point $u_R = 0$:
\begin{equation}
  \widehat{W} \;:=\; W\big|_{u_R = 0}, \qquad
  \widetilde{W}(u_R) \;:=\; W(u_R) \;\xor\; W\big|_{u_R = 0}.
  \label{eq:ref-split-7r}
\end{equation}
Under~\eqref{eq:ref-split-7r}, the Blue solver evaluates every S-box directly at $Y_6[6] = 0$ ($X_6[6] = S^{-1}(0) = \hex{52}$), while each Red-active S-box contributes the exact difference $\widetilde{y} = S(\widehat{x} \xor \widetilde{x}) \xor S(\widehat{x})$ (or $S^{-1}$).
Condition~\eqref{eq:match7r-192-2kp} separates identically as $\widehat{\sigma} = \widetilde{\sigma}$, where
\begin{align}
  \widehat{\sigma} &\;:=\; \widehat{Y}_3[5] \;\xor\; \hex{09}\,\widehat{V}_3^-[0] \;\xor\; \hex{0e}\,\widehat{V}_3^-[1] \;\xor\; \hex{0b}\,\widehat{V}_3^-[2] \;\xor\; \hex{0d}\,\widehat{V}_3^-[3], \nonumber\\
  \widetilde{\sigma} &\;:=\; \widetilde{Y}_3[5] \;\xor\; \hex{09}\,\widetilde{X}_4[0] \;\xor\; \hex{0e}\,\widetilde{X}_4[1] \;\xor\; \hex{0b}\,\widetilde{X}_4[2] \;\xor\; \hex{0d}\,\widetilde{X}_4[3].
  \label{eq:match7r-sep}
\end{align}

\paragraph{Full-Key Coverage.}
Because $(f_{15}, \mathbf{b}, u_R)$ maps bijectively onto the $24$-byte initial structure at fixed $(P_0, C_0)$ with no key-schedule restrictions, enumerating all $2^{120}$ outer slices, $2^{64}$ Blue tuples $\mathbf{b}$, and $2^8$ values of $u_R$ tests every key $K \in \{0,1\}^{192}$ exactly once.
When $\mathcal{H}_R$ stores a single $1$-byte entry $u_R$ per index slot $(\widehat{\tau}_7, \widetilde{\sigma})$, the target key survives index collisions with probability $1 - e^{-1} \approx 63.2\%$ under standard $\mathrm{Poisson}(1)$ assumptions (matching Table~\ref{tab:sota-skkr}), or $100\%$ if full collision lists are stored at the same expected entry count and time.

\begin{figure}[p]
\centering
\resizebox{\textwidth}{!}{%
\includegraphics{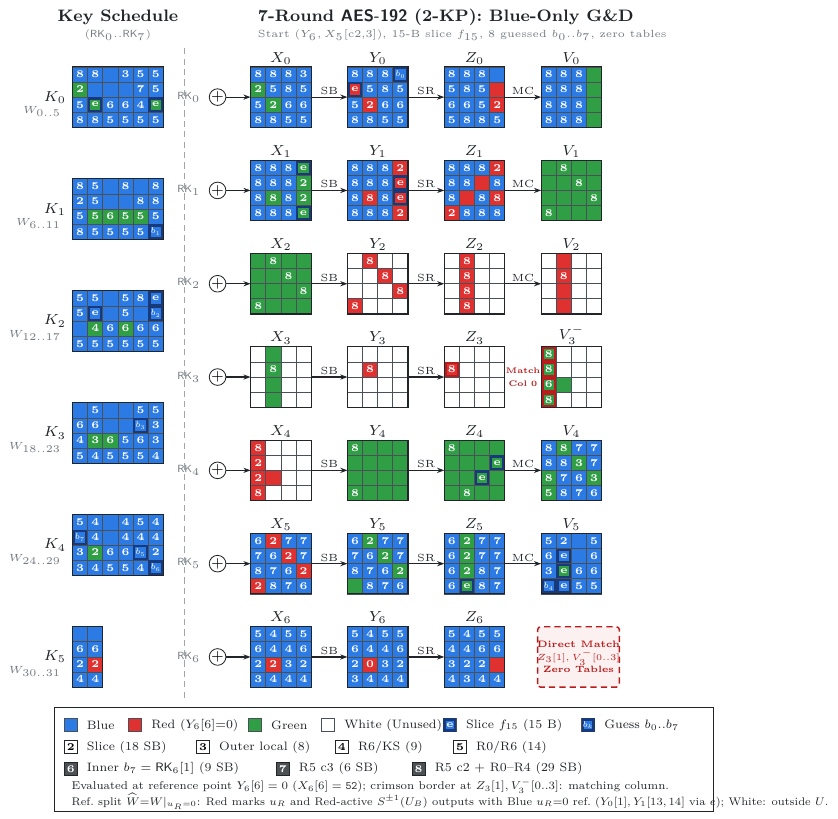}%
}
\caption{Blue-only guess-and-determine enumeration (Steps~1--8) for $7$-round \AESb{} two-KP key recovery (Table~\ref{tab:blue-eqs-7r-192-2kp}).}
\label{fig:solver7r-192-2kp}
\end{figure}

\paragraph{Guess-and-Determine Enumeration.}
We partition the $23$-byte Blue space into a $15$-byte outer slice $f_{15} = f_{14} \cup \{\gy{\RK_4[4]}\} \in \F_{2^8}^{15}$ spanning $2^{120}$ slices and $g = 8$ guessed inner bytes $\mathbf{b} = (b_0,\dots,b_7) \in \F_{2^8}^8$ with $b_7 = \gr{\RK_6[1]}$ innermost:
\begin{align}
  f_{14} &= \bigl(\gy{\widehat{Y}_0[1]},\, \gy{\widehat{\RK}_0[6]},\, \gy{\widehat{\RK}_1[6]},\, \gy{\widehat{X}_1[12,15]},\, \gy{\widehat{Y}_1[13,14]},\, \gy{\RK_3[5]}, \nonumber\\
         &\qquad \gy{\widehat{Z}_4[10,13]},\, \gy{V_5[5,7]},\, \gy{\widehat{V}_5[6]},\, \gy{\widehat{Z}_5[7]}\bigr), \nonumber\\
  \mathbf{b} &= \bigl(\gr{Y_0[12]},\, \gr{\RK_2[15]},\, \gr{\RK_4[5]},\, \gr{\RK_5[9]},\, \gr{V_5[3]},\, \gr{\RK_7[2,7]},\, \gr{\RK_6[1]}\bigr), \label{eq:7r-192-seeds}\\
  \widehat{\tau}_7 &= \bigl(\rd{\widehat{X}_1[6]},\, \rd{\widehat{X}_2[3,4,9,14]},\, \rd{\widehat{Z}_4[0,7]}\bigr). \nonumber
\end{align}
Fixing $f_{14}$ determines $13$ of the $21$ Green S-boxes in $U_B$, while $\widehat{\tau}_7$ and $\gy{\RK_3[5]}$ determine the remaining eight S-boxes (including $\widehat{X}_3[5]$).
Moving the single key byte $\gy{\RK_4[4]}$ into the outer slice ensures that the $8$-byte inner Blue loop matches the $8$-byte Red table size $2^{8(m+1)} = 2^{64}$ with zero offline root tables.
Steps~2--8 recover all $23$ Blue starting bytes, the full $192$-bit key $(\widehat{\RK}_0, \widehat{\RK}_1^{(0,1)})$, $\widehat{\tau}_7$, and $\widehat{\sigma}$ purely acyclically ($17$ slice S-boxes, $31$ outer S-boxes in Steps~3--5, and $44$ inner S-boxes in Steps~6--8).
Fig.~\ref{fig:solver7r-192-2kp} illustrates Steps~1--8, Table~\ref{tab:blue-eqs-7r-192-2kp} lists the explicit Blue equations, and Table~\ref{tab:red-eqs-7r-192-2kp} lists the Red evaluation.

\begin{table}[p]
\centering
\caption{Blue-only guess-and-determine equations for Steps~1--8 of $7$-round \AESb{} two-KP MITM at $Y_6[6] = 0$ (Fig.~\ref{fig:solver7r-192-2kp}).}
\label{tab:blue-eqs-7r-192-2kp}
\footnotesize
\setlength{\tabcolsep}{2.3pt}
\renewcommand{\arraystretch}{0.84}

\end{table}

\begin{table}[!htbp]
\centering
\caption{Red evaluation at the $u_R = 0$ reference split~\eqref{eq:ref-split-7r} for $7$-round \AESb{} two-KP MITM.}
\label{tab:red-eqs-7r-192-2kp}
\footnotesize
\setlength{\tabcolsep}{3.2pt}
\renewcommand{\arraystretch}{1.12}
%
\end{table}

\paragraph{Attack Procedure and Complexity.}
Algorithm~\ref{algnum:7r192-2kp} (Fig.~\ref{alg:7r192-2kp}) specifies the complete attack, and Table~\ref{tab:cost7r-192-2kp} gives the exact accounting under the $N_S = 132$ S-box unit ($112$ state plus $20$ key-schedule S-boxes).
Clearing and reusing the large table $\mathcal{H}_R[\widehat{\tau}_7, \widetilde{\sigma}]$ across all $2^{120}$ outer slices caps peak memory at $M = 2^{64}$ one-byte entries ($2^{60.0}$ state blocks) with zero offline root tables.
In each slice, Red Part~A fills a small $2^8$-entry per-slice table ($2^{124.8}$ encryptions total).
Red Part~B then evaluates $8$ reference S-boxes per $\widehat{\tau}_7$ ($2^{56}$ times) plus $8$ dynamic S-boxes and $1$ write to the large table $\mathcal{H}_R$ per $(\widehat{\tau}_7, u_R)$ ($2^{64}$ times), totaling $8.031 / 132 = 0.0608$ encryptions in S-box work per Red tuple.
Enumerating the $2^{64}$ Blue tuples $\mathbf{b}$ amortizes Steps~3--5 to $31/256 = 0.121$ S-boxes ($0.0009$ encryptions) and evaluates $44$ S-boxes in Steps~6--8 ($0.3333$ encryptions), followed by $1$ probe in $\mathcal{H}_R$.
Each probe returns an expected $1.0$ match, yielding $1.0000 \cdot 2^{184}$ full $7$-round \AESb{} encryptions against $(P_0, C_0)$.
Across all $2^{192}$ keys, an expected $2^{192}/2^{128} = 2^{64}$ false keys satisfy $E_K(P_0) = C_0$ (all of which necessarily satisfy $\sigma = 0$) and are discarded against $(P_1, C_1)$ in negligible time.
Under Sect.~\ref{sec:notation}, the $2$ $\mathcal{H}_R$ accesses per iteration ($1$ write plus $1$ probe) add $2.0000 \cdot 2^{184}$ encryptions, yielding total time
\[
  T \;=\; (0.0608 + 0.0009 + 0.3333 + 1.0000 + 2.0000) \cdot 2^{184} \;=\; 3.3951 \cdot 2^{184} \;\approx\; 2^{185.8}.
\]

\begin{figure}[t]
\hrule
\vspace{3pt}
\algtitle{algnum:7r192-2kp}{7-Round \AESb{} Single-Key Key-Recovery Attack}
\vspace{2pt}
\hrule
\vspace{3pt}
\begin{footnotesize}
\noindent\textbf{Input:} Two known pairs $(P_0, C_0)$ and $(P_1, C_1)$ under $K^* \in \{0,1\}^{192}$. \quad \textbf{Output:} Secret key $K^*$.\par
\noindent\textbf{Online Key Recovery (zero offline root tables, $\approx 63.2\%$ success with $1$-byte slots):}
\begin{enumerate}
  \item \textbf{for each} outer slice $f_{15} = (f_{14}, \RK_4[4]) \in \F_{2^8}^{15}$ \textbf{do}
  \item \quad Execute Step~2 of Table~\ref{tab:blue-eqs-7r-192-2kp} ($17$ S-boxes), clear $\mathcal{H}_R$, and precompute the small $2^8$-entry per-slice table of Table~\ref{tab:red-eqs-7r-192-2kp} Part~A ($14$ S-boxes $\times 256$ $u_R$).
  \item \quad \textbf{for each} $\widehat{\tau}_7 \in \F_{2^8}^7$ \textbf{do} compute the $8$ bucket reference S-boxes of Red Part~B, and \textbf{for each} $u_R \in \F_{2^8}$ \textbf{do}
  \item \qquad Evaluate the $8$ dynamic Red S-boxes, compute $\widetilde{\sigma}$ via~\eqref{eq:match7r-sep}, and insert $u_R$ into $\mathcal{H}_R[\widehat{\tau}_7, \widetilde{\sigma}]$.
  \item \quad \textbf{for each} outer assignment $\mathbf{b} \setminus \{b_7\} \in \F_{2^8}^7$ \textbf{do}
  \item \qquad Execute Steps~3--5 of Table~\ref{tab:blue-eqs-7r-192-2kp} ($31$ S-boxes).
  \item \qquad \textbf{for each} $b_7 = \RK_6[1] \in \F_{2^8}$ \textbf{do}
  \item \qquad\quad Execute Steps~6--8 ($44$ S-boxes) to obtain $(\widehat{\RK}_0, \widehat{\RK}_1^{(0,1)})$, $\widehat{\tau}_7$, and $\widehat{\sigma}$.
  \item \qquad\quad \textbf{for each} $u_R \in \mathcal{H}_R[\widehat{\tau}_7, \widehat{\sigma}]$ \textbf{do}
  \item \qquad\qquad Reconstruct $K = (\RK_0, \RK_1^{(0,1)})$ using $u_R$ and \textbf{return} $K$ if $E_K(P_0) = C_0$ and $E_K(P_1) = C_1$.
\end{enumerate}
\end{footnotesize}
\vspace{1pt}
\hrule
\caption{Single-key MITM key-recovery procedure for $7$-round \AESb{}.}
\label{alg:7r192-2kp}
\end{figure}

\begin{table}[t]
\centering
\caption{Complexity accounting for $7$-round \AESb{} two-KP MITM ($D{=}2$ KP, $2^{120}$ slices, $M{=}2^{60.0}$ blocks, $\approx 63.2\%$ success).}
\label{tab:cost7r-192-2kp}
\scriptsize
\setlength{\tabcolsep}{2.2pt}
\renewcommand{\arraystretch}{1.13}
\begin{tabular}{@{}lcccc@{}}
\toprule
Phase & S-Boxes & Unit Cost & Count / Slice & Total \\
\midrule
Full $7$-round \AESb{} enc. & $132$ & $1.0000$ & Ref.\ unit & --- \\
\midrule
Outer-slice precomp.\ (Step~2) & $17$ & $0.1288$ & $1$ & $2^{117.0}$ \\
Red Part~A (per-slice table) & $14$ & $0.1061$ & $2^8$ & $2^{124.8}$ \\
Red Part~B (bucket ref.\ + dyn.) & $8.03$ & $0.0608$ & $2^{64}$ & $0.0608 \cdot 2^{184}$ \\
Outer $\mathbf{b}\!\setminus\!\{b_7\}$ (Steps~3--5) & $31$ & $0.2348$ & $2^{56}$ & $0.0009 \cdot 2^{184}$ \\
Inner $b_7$ (Steps~6--8) & $44$ & $0.3333$ & $2^{64}$ & $0.3333 \cdot 2^{184}$ \\
Full $7$-round verification & $132$ & $1.0000$ & $2^{64}$ (exp.) & $1.0000 \cdot 2^{184}$ \\
Large-table acc.\ ($\mathcal{H}_R$ wr.\ + pr.) & --- & $1.0000$ & $2 \cdot 2^{64}$ & $2.0000 \cdot 2^{184}$ \\
\midrule
\textbf{Total ($\approx 63.2\%$ success)} & --- & --- & $\mathbf{3.3951 \cdot 2^{64}}$ & $\mathbf{3.3951 \cdot 2^{184}}$ ($\mathbf{2^{185.8}}$) \\
\bottomrule
\multicolumn{5}{@{}p{0.97\textwidth}@{}}{\scriptsize Single $1$-byte entries per slot in $\mathcal{H}_R$ give $1 - e^{-1} \approx 63.2\%$ success (or $100\%$ with collision lists at the same expected cost). Total sums unrounded terms (rounded rows sum to $3.3950$).}
\end{tabular}
\end{table}

\clearpage
\subsection{5-Round \AESa{}}
\label{sec:aes128-5r-2kp}

\begin{figure}[p]
\centering
\resizebox{\textwidth}{!}{%
\includegraphics{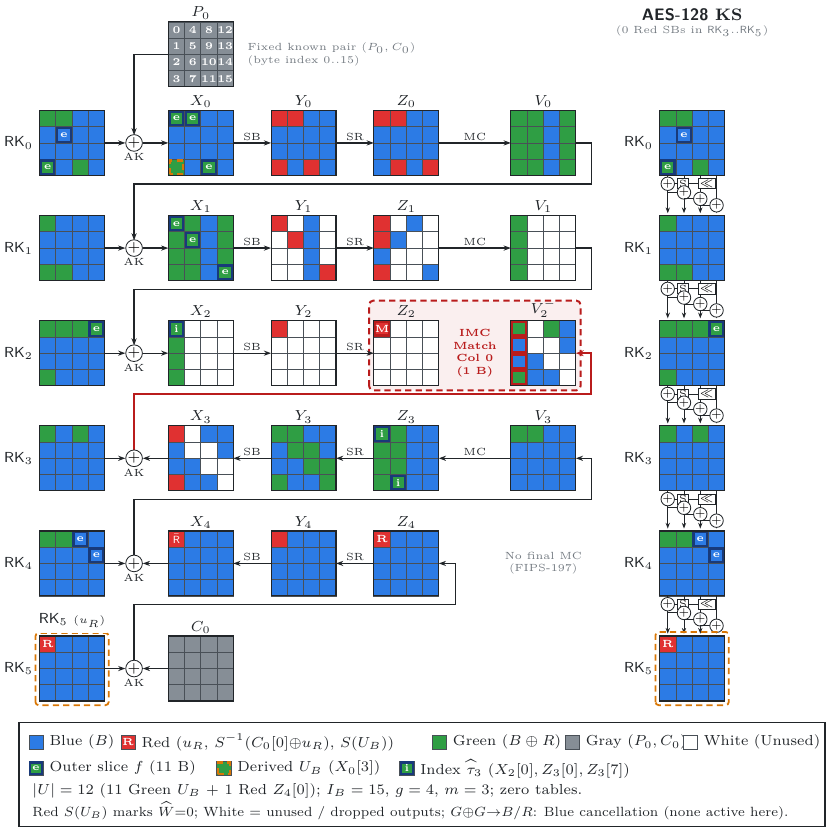}%
}
\caption{Single-key MITM characteristic for $5$-round \AESa{} starting from $\RK_5$ without S-box linearization and matching at Round~$2$ Column~$0$.}
\label{fig:trail5r-128-2kp}
\end{figure}

\paragraph{MITM Characteristic.}
Starting directly from the final round key $\RK_5 \in \F_{2^8}^{16}$ at fixed $(P_0, C_0)$, expanding backward determines $\RK_0..\RK_4$ bijectively across all $2^{128}$ keys.
Fig.~\ref{fig:trail5r-128-2kp} shows the resulting $5$-round characteristic.
We choose the single-byte Red neutral variable
\begin{equation}
  \RK_5[0] \;=\; u_R, \qquad u_R \in \F_{2^8},
  \label{eq:curve5r-128-2kp}
\end{equation}
leaving all $I_B = 15$ bytes $\RK_5[1..15]$ independent of $u_R$.
In the \AESa{} key schedule, $\RK_5[0] = u_R$ propagates linearly backward through $\widetilde{\RK}_4[0,4] = u_R$, $\widetilde{\RK}_3[0,8] = u_R$, and $\widetilde{\RK}_2[0,4,8,12] = u_R$ with zero Red key-schedule S-boxes in Rounds~$3$--$5$.
It crosses only a single key-schedule S-box $S(\RK_2[12])$ to produce $\widetilde{\RK}_1[0,3,7]$ and $\widetilde{\RK}_0[0,3,4,11]$.
Backward from $C_0$, only $Z_4[0] = C_0[0] \xor u_R$ is active (a pure-Red S-box giving $X_4[0] = S^{-1}(C_0[0] \xor u_R)$), which enters Column~$0$ of $V_3$ alongside $\widetilde{V}_3[4] = u_R$ and activates only two Round-$3$ bytes $Z_3[0]$ and $Z_3[7]$ feeding into $V_2^-[0,3]$ (leaving $V_2^-[1,2]$ completely Red-free).
Forward from $P_0$, the four active bytes of $\RK_0[0,3,4,11]$ activate three Round-$1$ bytes $X_1[0,5,15]$ and reach $X_2[0] \to Y_2[0]$, yielding the single-byte Round-$2$ Column-$0$ matching condition
\begin{equation}
  \sigma \;:=\; Y_2[0] \;\xor\; \hex{0e}\,V_2^-[0] \;\xor\; \hex{0b}\,V_2^-[1] \;\xor\; \hex{0d}\,V_2^-[2] \;\xor\; \hex{09}\,V_2^-[3] \;=\; 0.
  \label{eq:match5r-128-2kp}
\end{equation}
Only $|U| = 12$ Red-active S-boxes feed into~\eqref{eq:match5r-128-2kp}: the pure-Red S-box $S^{-1}(Z_4[0])$ and $11$ Green S-boxes $U_B$:
\begin{equation}
  U_B \;=\; \bigl\{\RK_2[12],\, X_0[0,3,4,11],\, X_1[0,5,15],\, X_2[0],\, Z_3[0],\, Z_3[7]\bigr\}.
  \label{eq:ub-5r-128-2kp}
\end{equation}
All three matching-boundary S-boxes $S(X_2[0])$, $S^{-1}(Z_3[0])$, and $S^{-1}(Z_3[7])$ are pure leaves that feed no other S-box.
Because their outputs are Red-active ($\widehat{Y}_2[0] = \widehat{X}_3[0] = \widehat{X}_3[3] = 0$), under~\eqref{eq:hat-split} condition~\eqref{eq:match5r-128-2kp} separates directly without S-box linearization into $\widehat{\sigma} = \widetilde{\sigma}$:
\begin{align}
  \widehat{\sigma} &\;:=\; \IMC_0\!\bigl(\widehat{V}_2^-[0],\, V_2^-[1],\, V_2^-[2],\, \widehat{V}_2^-[3]\bigr), \nonumber\\
  \widetilde{\sigma} &\;:=\; S\!\bigl(\rd{\widehat{X}_2[0]} \xor \widetilde{X}_2[0]\bigr)
    \xor \hex{0e}\,\Bigl(S^{-1}\!\bigl(\rd{\widehat{Z}_3[0]} \xor \widetilde{Z}_3[0]\bigr) \xor u_R\Bigr)
    \xor \hex{09}\,S^{-1}\!\bigl(\rd{\widehat{Z}_3[7]} \xor \widetilde{Z}_3[7]\bigr),
  \label{eq:match5r-sep}
\end{align}
where $\widehat{V}_2^-[0] = \widehat{\RK}_3[0]$ and $\widehat{V}_2^-[3] = \RK_3[3]$.
Indexing directly by the three leaf inputs $\widehat{\tau}_3 = (\rd{\widehat{X}_2[0]}, \rd{\widehat{Z}_3[0]}, \rd{\widehat{Z}_3[7]})$ keeps all three Red inputs $\widetilde{X}_2[0](u_R)$, $\widetilde{Z}_3[0](u_R)$, and $\widetilde{Z}_3[7](u_R)$ dependent solely on the outer slice $f$ and $u_R$, so each entry of $\mathcal{H}_R[\widehat{\tau}_3, \widetilde{\sigma}]$ stores only the single byte $u_R$.

\paragraph{Full-Key Coverage.}
Because $(f, \mathbf{b}, u_R)$ parameterizes $\RK_5 \in \F_{2^8}^{16}$ bijectively at fixed $(P_0, C_0)$ with no key-schedule restrictions, enumerating all $2^{88}$ outer slices, $2^{32}$ Blue tuples $\mathbf{b}$, and $2^8$ values of $u_R$ tests every key $K \in \{0,1\}^{128}$ exactly once.
When $\mathcal{H}_R$ stores a single $1$-byte entry $u_R$ per index slot $(\widehat{\tau}_3, \widetilde{\sigma})$, the target key survives index collisions with probability $1 - e^{-1} \approx 63.2\%$ under standard $\mathrm{Poisson}(1)$ assumptions (matching Table~\ref{tab:sota-skkr}), or $100\%$ if full collision lists are stored at the same expected entry count and time.

\begin{figure}[p]
\centering
\resizebox{0.96\textwidth}{!}{%
\includegraphics{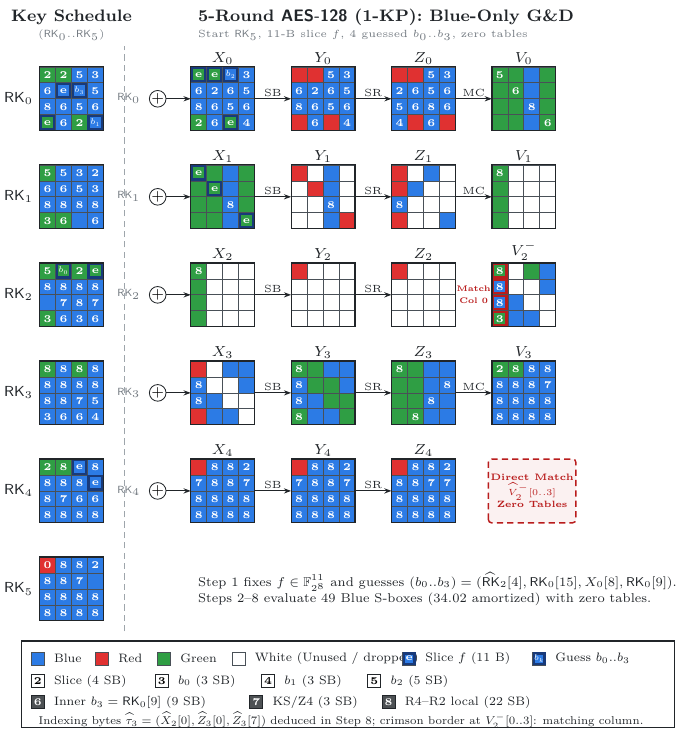}%
}
\caption{Blue-only guess-and-determine enumeration (Steps~1--8) for $5$-round \AESa{} $1$-KP key recovery (Table~\ref{tab:blue-eqs-5r-128-2kp}).}
\label{fig:solver5r-128-2kp}
\end{figure}

\paragraph{Guess-and-Determine Enumeration.}
We partition the $15$-byte Blue space into an $11$-byte outer slice $f \in \F_{2^8}^{11}$ spanning $2^{88}$ slices and $g = 4$ guessed inner bytes $\mathbf{b} = (b_0, b_1, b_2, b_3) \in \F_{2^8}^4$ ordered with $b_3 = \gr{\RK_0[9]}$ innermost, alongside $m = 3$ indexing bytes $\widehat{\tau}_3$:
\begin{align}
  f &= \bigl(\gy{\widehat{\RK}_0[3]},\, \gy{\RK_0[5]},\, \gy{\widehat{X}_0[0,4,11]},\, \gy{\widehat{X}_1[0,5,15]},\, \gy{\widehat{\RK}_2[12]},\, \gy{\RK_4[8,13]}\bigr), \nonumber\\
  \mathbf{b} &= \bigl(\gr{\widehat{\RK}_2[4]},\, \gr{\RK_0[15]},\, \gr{X_0[8]},\, \gr{\RK_0[9]}\bigr), \qquad
  \widehat{\tau}_3 = \bigl(\rd{\widehat{X}_2[0]},\, \rd{\widehat{Z}_3[0]},\, \rd{\widehat{Z}_3[7]}\bigr).
  \label{eq:5r-128-seeds}
\end{align}
Every outer slice $f$ fixes all eight non-leaf inputs of $U_B$ (seven directly in $f$ plus $\widehat{X}_0[3] = P_0[3] \xor \gy{\widehat{\RK}_0[3]}$).
Steps~2--8 recover the full $128$-bit key $\widehat{\RK}_0$, $\widehat{\tau}_3$, $\widehat{V}_2^-[0..3]$, and $\widehat{\sigma}$ purely acyclically with zero offline root tables ($4$ slice S-boxes, $3+3+5 = 11$ outer S-boxes across $b_0, b_1, b_2$, and $9+3+22 = 34$ S-boxes inside the innermost $b_3$ loop).
Fig.~\ref{fig:solver5r-128-2kp} illustrates Steps~1--8, Table~\ref{tab:blue-eqs-5r-128-2kp} gives the explicit Blue equations, and Table~\ref{tab:red-eqs-5r-128-2kp} gives the decoupled Red evaluation.

\begin{table}[p]
\centering
\caption{Blue-only guess-and-determine equations for Steps~1--8 of $5$-round \AESa{} $1$-KP MITM (Fig.~\ref{fig:solver5r-128-2kp}).}
\label{tab:blue-eqs-5r-128-2kp}
\footnotesize
\setlength{\tabcolsep}{2.3pt}
\renewcommand{\arraystretch}{0.90}

\end{table}

\begin{table}[!htbp]
\centering
\caption{Decoupled Red evaluation and matching for $5$-round \AESa{} $1$-KP MITM.}
\label{tab:red-eqs-5r-128-2kp}
\footnotesize
\setlength{\tabcolsep}{3.2pt}
\renewcommand{\arraystretch}{1.12}
%
\end{table}

\paragraph{Attack Procedure and Complexity.}
Algorithm~\ref{algnum:5r128-2kp} (Fig.~\ref{alg:5r128-2kp}) specifies the complete attack, and Table~\ref{tab:cost5r-128-2kp} gives the exact accounting under the $N_S = 100$ S-box unit ($80$ state plus $20$ key-schedule S-boxes).
Clearing and reusing $\mathcal{H}_R[\widehat{\tau}_3, \widetilde{\sigma}]$ across all $2^{88}$ outer slices caps memory at $M = 2^{32}$ one-byte entries ($2^{28.0}$ state blocks). With zero offline root tables, this reduces stored entries by $256\times$ relative to~\cite{AC:ChenGLSZ25,C:ZhaHouQinDon25} ($2^{32}$ versus $2^{40}$ entries). A similar result is also given at \url{https://crypto.sg/aes}.
In each slice, Red Part~A precomputes the three leaf Red inputs into a small $2^8$-entry per-slice table ($2^{92.5}$ encryptions total).
Nesting $(u_R, \rd{\widehat{X}_2[0]}, \rd{\widehat{Z}_3[0]}, \rd{\widehat{Z}_3[7]})$ in Red Part~B evaluates only $1 + 2^{-8} + 2^{-16} = 1.004$ amortized S-boxes ($0.0100$ encryptions) plus $1$ write to the large table $\mathcal{H}_R$ per tuple across $2^{32}$ tuples.
Enumerating all $2^{32}$ Blue tuples $\mathbf{b}$ per slice amortizes Step~5 ($b_2$) to $5/256 = 0.020$ S-boxes ($0.0002$ encryptions) and evaluates $34$ S-boxes in Steps~6--8 ($0.3400$ encryptions), followed by $1$ probe in $\mathcal{H}_R$.
Each probe returns an expected $1.0$ match, yielding $1.0000 \cdot 2^{120}$ full $5$-round \AESa{} checks against $(P_0, C_0)$.
Across all $2^{128}$ keys, an expected $2^{128}/2^{128} = 1$ random false key also satisfies $E_K(P_0) = C_0$ (all such keys necessarily satisfy $\sigma = 0$). The $1$-KP attack returns all keys matching $(P_0, C_0)$, and an optional second pair $(P_1, C_1)$ discards the false key in negligible time.
Under Sect.~\ref{sec:notation}, the $2$ $\mathcal{H}_R$ accesses per iteration ($1$ write plus $1$ probe) add $2.0000 \cdot 2^{120}$ encryptions, yielding total time
\[
  T \;=\; (0.0100 + 0.0002 + 0.3400 + 1.0000 + 2.0000) \cdot 2^{120} \;=\; 3.3502 \cdot 2^{120} \;\approx\; 2^{121.7}.
\]

\begin{figure}[t]
\hrule
\vspace{3pt}
\algtitle{algnum:5r128-2kp}{5-Round \AESa{} Single-Key Key-Recovery Attack}
\vspace{2pt}
\hrule
\vspace{3pt}
\begin{footnotesize}
\noindent\textbf{Input:} One known pair $(P_0, C_0)$ under $K^* \in \{0,1\}^{128}$ (and optionally a second pair $(P_1, C_1)$ to isolate $K^*$). \quad \textbf{Output:} Candidate key(s) matching $(P_0, C_0)$ (or $K^*$).\par
\noindent\textbf{Online Key Recovery (zero offline root tables, $\approx 63.2\%$ success with $1$-byte slots):}
\begin{enumerate}
  \item \textbf{for each} outer slice $f \in \F_{2^8}^{11}$ \textbf{do}
  \item \quad Execute Step~2 of Table~\ref{tab:blue-eqs-5r-128-2kp} ($4$ S-boxes), clear $\mathcal{H}_R$, and precompute the small $2^8$-entry per-slice table of Table~\ref{tab:red-eqs-5r-128-2kp} Part~A ($9$ S-boxes $\times 256$ $u_R$).
  \item \quad \textbf{for each} $(u_R, \widehat{X}_2[0], \widehat{Z}_3[0]) \in \F_{2^8}^3$ \textbf{do} compute $t_1, t_2$ via Red Part~B, and \textbf{for each} $\widehat{Z}_3[7] \in \F_{2^8}$ \textbf{do} compute $\widetilde{\sigma}$ ($1$ S-box) and insert $u_R$ into $\mathcal{H}_R[\widehat{\tau}_3, \widetilde{\sigma}]$.
  \item \quad \textbf{for each} $(b_0, b_1, b_2) \in \F_{2^8}^3$ \textbf{do} execute Steps~3--5 of Table~\ref{tab:blue-eqs-5r-128-2kp} ($3, 3, 5$ S-boxes per level) and
  \item \qquad \textbf{for each} $b_3 = \RK_0[9] \in \F_{2^8}$ \textbf{do}
  \item \qquad\quad Execute Steps~6--8 ($34$ S-boxes) to obtain $\widehat{\RK}_0$, $\widehat{\tau}_3 = (\widehat{X}_2[0], \widehat{Z}_3[0], \widehat{Z}_3[7])$, and $\widehat{\sigma}$.
  \item \qquad\quad \textbf{for each} $u_R \in \mathcal{H}_R[\widehat{\tau}_3, \widehat{\sigma}]$ (expected $1$ hit) \textbf{do}
  \item \qquad\qquad Reconstruct $K = \RK_0$ using $u_R$ and \textbf{output} $K$ if $E_K(P_0) = C_0$ (checking $E_K(P_1) = C_1$ if provided).
\end{enumerate}
\end{footnotesize}
\vspace{1pt}
\hrule
\caption{Single-key MITM key-recovery procedure for $5$-round \AESa{}.}
\label{alg:5r128-2kp}
\end{figure}

\begin{table}[t]
\centering
\caption{Complexity accounting for $5$-round \AESa{} $1$-KP MITM ($D{=}1$ KP, $2^{88}$ slices, $M{=}2^{28.0}$ blocks, $\approx 63.2\%$ success).}
\label{tab:cost5r-128-2kp}
\scriptsize
\setlength{\tabcolsep}{2.2pt}
\renewcommand{\arraystretch}{1.13}
\begin{tabular}{@{}lcccc@{}}
\toprule
Phase & S-Boxes & Unit Cost & Count / Slice & Total \\
\midrule
Full $5$-round \AESa{} enc. & $100$ & $1.0000$ & Ref.\ unit & --- \\
\midrule
Outer-slice precomp.\ (Step~2) & $4$ & $0.0400$ & $1$ & $2^{83.4}$ \\
Red Part~A (per-slice table) & $9$ & $0.0900$ & $2^8$ & $2^{92.5}$ \\
Red Part~B (nested leaf) & $1.00$ & $0.0100$ & $2^{32}$ & $0.0100 \cdot 2^{120}$ \\
Outer $(b_0, b_1)$ (Steps~3--4) & $3\,/\,3$ & $0.0300$ & $2^8\,/\,2^{16}$ & $2^{99.0}$ \\
Outer $b_2$ (Step~5) & $5$ & $0.0500$ & $2^{24}$ & $0.0002 \cdot 2^{120}$ \\
Inner $b_3$ (Steps~6--8) & $34$ & $0.3400$ & $2^{32}$ & $0.3400 \cdot 2^{120}$ \\
Full $5$-round verification & $100$ & $1.0000$ & $2^{32}$ (exp.) & $1.0000 \cdot 2^{120}$ \\
Large-table acc.\ ($\mathcal{H}_R$ wr.\ + pr.) & --- & $1.0000$ & $2 \cdot 2^{32}$ & $2.0000 \cdot 2^{120}$ \\
\midrule
\textbf{Total ($\approx 63.2\%$ success)} & --- & --- & $\mathbf{3.3502 \cdot 2^{32}}$ & $\mathbf{3.3502 \cdot 2^{120}}$ ($\mathbf{2^{121.7}}$) \\
\bottomrule
\multicolumn{5}{@{}p{0.97\textwidth}@{}}{\scriptsize Single $1$-byte entries per slot in $\mathcal{H}_R$ give $1 - e^{-1} \approx 63.2\%$ success (or $100\%$ with collision lists at the same expected cost).}
\end{tabular}
\end{table}

\clearpage
\section{Preimage Attacks on \textsf{Rijndael-256-256}}
\label{sec:r256-preimage}

This section applies the additive-split MITM framework to round-reduced \textsf{Rijndael-256-256} hashing in \DM{}, \MMO{}, and \MP{} modes.
The $11$-round attacks use a single-byte nonlinear Red relation, one equal-input cancellation, and direct feed-forward matching at low memory.
The $10$-round attacks use a two-byte nonlinear Red relation, one inverse equal-input cancellation, and simultaneous two-byte matching.
All \textsf{Rijndael-256-256} indexing, $N_S$ constants, large-table-access accounting, and two-block fixed-IV conversions follow Sect.~\ref{sec:notation}.

\subsection{11-Round \textsf{Rijndael-256-256} Preimage Attacks}
\label{sec:r256-11r}

\paragraph{MITM Characteristic.}
\label{sec:r256-11r-trail}

\begin{figure}[p]
\centering
\resizebox{!}{0.82\textheight}{%
\includegraphics{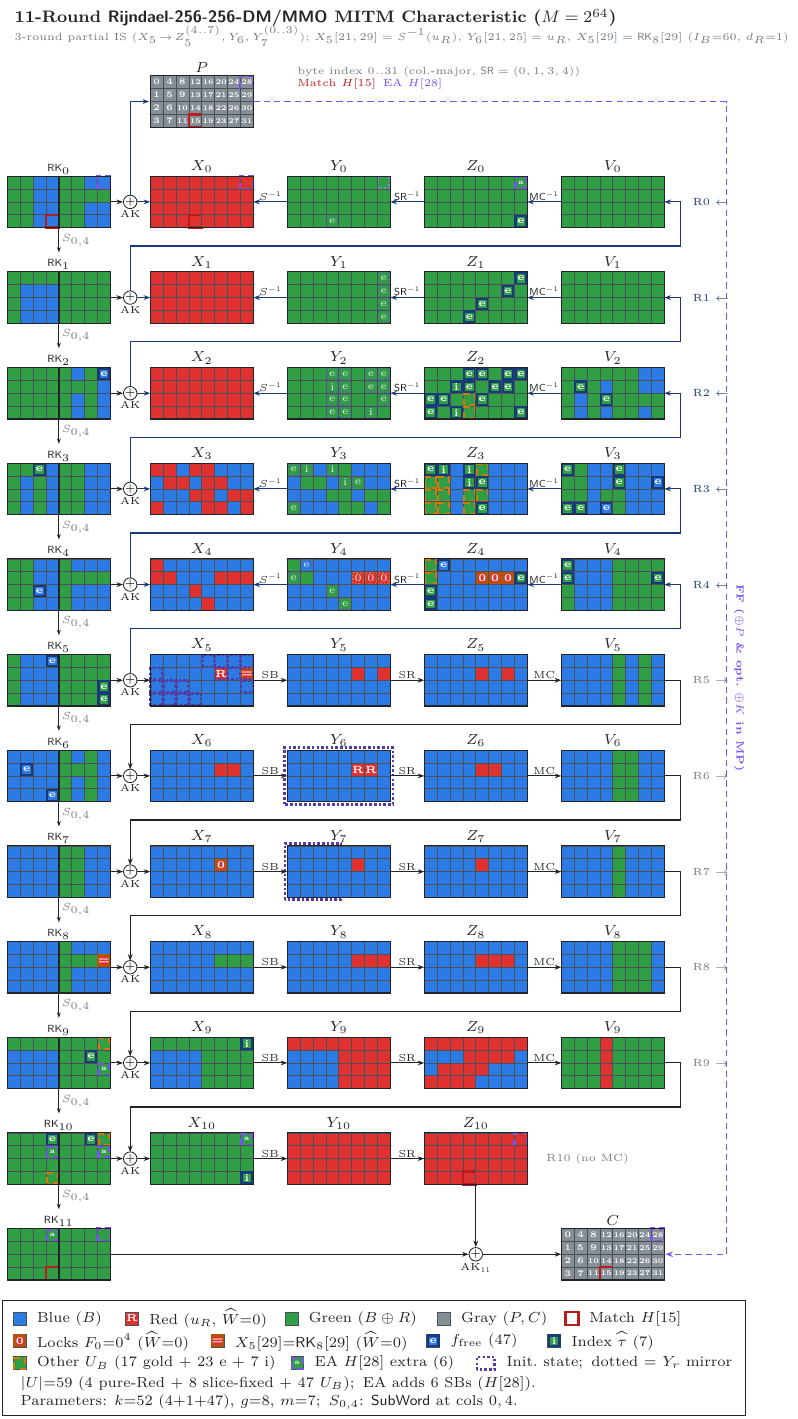}%
}
\caption{MITM characteristic for $11$-round \textsf{Rijndael-256-256}-\DM{}/\MMO{} with equal-input cancellation $X_5[29] = \RK_8[29]$, matching at $H[15]$, and secondary filter byte $H[28]$.}
\label{fig:r256-11r-trail}
\end{figure}

Fig.~\ref{fig:r256-11r-trail} illustrates the $11$-round characteristic built on a three-round partial bijective initial structure spanning Rounds~$5$, $6$, and~$7$.
Its $64$-byte starting vector consists of all $32$ bytes of $Y_6[0..31]$, Columns~$0$--$3$ of $Y_7$ ($Y_7[0..15]$), and the $16$ bytes of $X_5$ mapped by $\SR \circ \SB$ to Columns~$4$--$7$ of $Z_5$ (grouped by row):
\[
  X_5[16,20,24,28,\,21,25,29,1,\,30,2,6,10,\,3,7,11,15], \quad Y_6[0..31], \quad Y_7[0..15].
\]
Evaluating $V_5^{(4..7)} = \MC(\SR(\SB(X_5))^{(4..7)})$ and $X_6 = \ISB(Y_6)$ yields $\RK_6^{(4..7)}$.
Similarly, evaluating $V_6 = \MC(\SR(Y_6))$ and $X_7^{(0..3)} = \ISB(Y_7^{(0..3)})$ yields $\RK_7^{(0..3)}$.
Together, these eight consecutive round-key columns expand bidirectionally to all round keys $\RK_0..\RK_{11}$, including $K = \RK_0$.
Completing the remaining columns of $X_5$ and $Y_7$, then decrypting backward to $P = X_0 \xor \RK_0$ and encrypting forward to $C = Z_{10} \xor \RK_{11}$, establishes a global bijection on $\F_{2^8}^{64}$ independent of $H$.

Four starting bytes obey a one-byte nonlinear Red relation with zero Blue part:
\begin{equation}
  X_5[21] = X_5[29] = S^{-1}(u_R), \qquad
  Y_6[21] = Y_6[25] = u_R, \qquad u_R \in \F_{2^8},
  \label{eq:r256-11r-curve}
\end{equation}
leaving $I_B = 64 - 4 = 60$ free Blue starting bytes $\mathbf{x} \in \F_{2^8}^{60}$.
Write $v_1(u_R) := \MC(0, u_R, 0, 0)^\top = (\hex{03}\,u_R, \hex{02}\,u_R, u_R, u_R)^\top$ and $e_1(u_R) := (0, S^{-1}(u_R), 0, 0)^\top$.
Under the additive split~\eqref{eq:hat-split} (using reference-point splitting $\widehat{S(a)} = S(\widehat{a})$ and $\widetilde{S(a)} = S(\widehat{a} \xor \widetilde{a}) \xor S(\widehat{a})$ on the $11$ Red-active key-schedule S-boxes $\RK_5[28,30,31]$, $\RK_8[29]$, $\RK_9[12,28..30]$, and $\RK_{10}[12,15,28]$), relation~\eqref{eq:r256-11r-curve} combined with four zero-Blue locks and one equal-input cancellation produces four exact reductions:
\begin{enumerate}
  \item \textbf{Forward Round-7 cancellation.}
  Since $\SR$ shifts row~$1$ left by one column, $Y_5[21,29]$ move to $Z_5[17,25]$, giving $\widetilde{V}_5^{(4)} = \widetilde{V}_5^{(6)} = v_1(u_R)$.
  Meanwhile $\widetilde{X}_6^{(5)} = \widetilde{X}_6^{(6)} = e_1(u_R)$, so $\widetilde{\RK}_6^{(0..3)} = \widetilde{\RK}_6^{(7)} = 0$, $\widetilde{\RK}_6^{(4)} = v_1(u_R)$, $\widetilde{\RK}_6^{(5)} = e_1(u_R)$, and $\widetilde{\RK}_6^{(6)} = v_1(u_R) \xor e_1(u_R)$.
  Forward expansion into $\RK_7$ bypasses both $\SW$ calls because $\widetilde{\RK}_6^{(7)} = \widetilde{\RK}_7^{(3)} = 0$, yielding $\widetilde{\RK}_7^{(0..3)} = 0$, $\widetilde{\RK}_7^{(4)} = v_1(u_R)$, $\widetilde{\RK}_7^{(5)} = v_1(u_R) \xor e_1(u_R)$, and $\widetilde{\RK}_7^{(6..7)} = 0$.
  In Round~$6$, $\SR$ moves $Y_6[21,25]$ to $Z_6[17,21]$, so $\widetilde{V}_6^{(4)} = \widetilde{V}_6^{(5)} = v_1(u_R)$.
  Adding $\widetilde{\RK}_7$ cancels Column~$4$ completely and leaves only $\widetilde{X}_7[21] = S^{-1}(u_R)$ active.

  \item \textbf{Backward Round-4 $\IMC$ collapse.}
  Backward expansion into $\RK_5$ yields $\widetilde{\RK}_5^{(1..3)} = 0$, $\widetilde{\RK}_5^{(4)} = \widetilde{\RK}_5^{(6)} = v_1(u_R)$, and $\widetilde{\RK}_5^{(5)} = \widetilde{\RK}_5^{(7)} = v_1(u_R) \xor e_1(u_R)$, with only $\widetilde{\RK}_5^{(0)}$ carrying the $\SW(\RW(\widetilde{\RK}_5^{(7)}))$ output.
  Adding $\widetilde{X}_5[21,29] = S^{-1}(u_R)$ removes the $e_1(u_R)$ terms in Columns~$5$ and~$7$, giving $\widetilde{V}_4^{(4..7)} = v_1(u_R)$ and $\widetilde{V}_4^{(1..3)} = 0$.
  Applying $\IMC$ collapses Columns~$4$--$7$ to four single bytes $\widetilde{Z}_4[17,21,25,29] = u_R$ (alongside $\widetilde{Z}_4[0..3]$ from $\widetilde{\RK}_5^{(0)}$).

  \item \textbf{Four zero-Blue locks.}
  The four Blue parts
  \begin{equation}
    F_0 \;=\; \bigl\{\lk{\widehat{X}_7[21]},\, \lk{\widehat{Z}_4[25]},\, \lk{\widehat{Z}_4[21]},\, \lk{\widehat{Z}_4[17]}\bigr\} \;=\; 0^4
    \label{eq:r256-11r-f0}
  \end{equation}
  are fixed to zero.
  Forward, $\lk{\widehat{X}_7[21]} = 0$ gives $Y_7[21] = u_R$, so $\widetilde{V}_7^{(4)} = v_1(u_R)$ cancels $\widetilde{\RK}_8^{(4)} = v_1(u_R)$ in Round~$8$, leaving only $\widetilde{X}_8[21,25,29] = S^{-1}(u_R)$ active.
  Backward, $\lk{\widehat{Z}_4[17,21,25]} = 0$ forces $X_4[21,25,29] = S^{-1}(u_R)$, canceling $e_1(u_R)$ in $\widetilde{\RK}_4^{(5..7)}$ and leaving only Columns~$0,1,3,4$ ($Z_3[0..7,12..19]$) active in Round~$3$.

  \item \textbf{Equal-input cancellation in $\RK_8$.}
  In the key schedule, $\widetilde{\RK}_8^{(5..7)} = e_1(u_R)$ gives $\widetilde{\RK}_8[29] = S^{-1}(u_R) = \widetilde{X}_5[29]$.
  Enforcing the single linear Blue condition $\widehat{\RK}_8[29] = 0$ aligns the full byte $\RK_8[29] = X_5[29]$ across Rounds~$5$ and~$8$.
  Consequently, both S-boxes share the identical output $S(\RK_8[29]) = S(X_5[29]) = u_R$ (with reference value $S(\widehat{\RK}_8[29]) = S(0) = \hex{63}$ canceling between $\widehat{\RK}_9[12]$ and $\widetilde{\RK}_9[12]$), keeping $\widetilde{\RK}_9[0,4,8,12] = u_R \xor \hex{63}$ purely Red-dependent without any Blue dependency.
  Across all $440$ S-boxes, $227$ remain pure-Blue and $213$ are Red-active (with zero pure-Blue key-schedule locks).
\end{enumerate}

Matching uses the direct feed-forward relation at byte $c = 15$:
\begin{equation}
  Z_{10}[c] \xor \RK_{\mathrm{FF}}[c] \xor X_0[c] \;=\; H[c],
  \label{eq:r256-11r-ff}
\end{equation}
where $\RK_{\mathrm{FF}} := \RK_0 \xor \RK_{11}$ for \DM{}/\MMO{} and $\RK_{\mathrm{FF}} := \RK_{11}$ for \MP{}.
At $c = 15$, both $Z_{10}[15] = S(X_{10}[31])$ and $X_0[15] = S^{-1}(Z_0[31])$ are outputs of Red-active S-boxes ($\widehat{Z}_{10}[15] = \widehat{X}_0[15] = 0$).
Equation~\eqref{eq:r256-11r-ff} therefore splits cleanly into $\widehat{\sigma}_{15} = \widehat{\RK}_{\mathrm{FF}}[15]$ and $\widetilde{\sigma}_{15} = \widetilde{Z}_{10}[15] \xor \widetilde{\RK}_{\mathrm{FF}}[15] \xor \widetilde{X}_0[15]$, matching $\widehat{\sigma}_{15} = \widetilde{\sigma}_{15} \xor H[15]$.
The secondary feed-forward byte $c = 28$ likewise has $\widehat{Z}_{10}[28] = \widehat{X}_0[28] = 0$ and serves as a $6$-S-box secondary filter at $H[28]$.

Collecting all Red-active S-boxes affecting~\eqref{eq:r256-11r-ff} at $c = 15$ yields $|U| = 59$ S-boxes.
Four are pure-Red ($X_5[21,29]$ and $Y_6[21,25]$), eight are fixed within each outer slice by $f_{\mathrm{free}}$ ($\RK_4[29]$, $\RK_5[28..31]$, $\RK_9[12,29]$, and $Z_4[29]$), and $47$ vary with $\mathbf{b}$ inside each slice ($U_B$):
\begin{align*}
  U_B = \bigl\{&\widehat{\RK}_9[28],\, \widehat{\RK}_{10}[12,15,28],\, \widehat{X}_9[28],\, \widehat{X}_{10}[31],\, \widehat{Z}_4[0..3],\, \widehat{Z}_3[0..7,12..19], \\
               &\widehat{Z}_2[2,3,6,9,11..16,18,21,24,25,28,31],\, \widehat{Z}_1[15,18,25,28],\, \widehat{Z}_0[31]\bigr\}.
\end{align*}
The secondary filter at $H[28]$ adds only six Blue-dependent S-boxes ($\widehat{\RK}_9[30]$, $\widehat{\RK}_{10}[13,29]$, $\widehat{\RK}_{11}[12]$, $\widehat{X}_{10}[28]$, $\widehat{Z}_0[28]$) and zero pure-Red S-boxes.

\paragraph{Guess-and-Determine Enumeration.}
\label{sec:r256-11r-solver}

The $60$-byte Blue basis partitions into $k = 52$ outer conditions ($4$ locks in $F_0$, $1$ condition $\widehat{\RK}_8[29] = 0$, and $47$ free outer bytes $f_{\mathrm{free}}$) and $g = 8$ guessed Blue bytes $\mathbf{b} \in \F_{2^8}^8$, with $m = 7$ indexing bytes $\widehat{\tau} \in \F_{2^8}^7$.
For \DM{}/\MMO{}:
\begin{align}
  f_{\mathrm{free}} = \bigl\{&\gy{\RK_2[28]},\, \gy{\RK_3[8]},\, \gy{\RK_4[10]},\, \gy{\RK_5[12,30,31]}, \nonumber\\
                             &\gy{\RK_6[5,15]},\, \gy{\RK_9[25]},\, \gy{\RK_{10}[12,24]}, \nonumber\\
                             &\gy{\widehat{Z}_4[2..4,29]},\, \gy{\widehat{V}_4[0,1,29]},\, \gy{\widehat{Z}_3[0,17,19]},\, \gy{\widehat{V}_3[0,3,7,15..17,29]}, \nonumber\\
                             &\gy{\widehat{Z}_2[2,3,6,12,13,16,18,21,24,25,28,31]}, \nonumber\\
                             &\gy{\widehat{V}_2[5,14]},\, \gy{\widehat{Z}_1[15,18,25,28]},\, \gy{\widehat{Z}_0[31]}\bigr\}, \nonumber\\
  \mathbf{b} = \bigl(&\gr{\RK_5[27]},\, \gr{\RK_7[26]},\, \gr{\RK_{10}[0]},\, \gr{\RK_5[5]},\, \gr{\RK_6[13]},\, \gr{\widehat{V}_1[9]},\, \gr{\RK_9[6]},\, \gr{X_3[20]}\bigr), \label{eq:r256-11r-seeds}\\
  \widehat{\tau} = \bigl(&\rd{\widehat{X}_9[28]},\, \rd{\widehat{X}_{10}[31]},\, \rd{\widehat{Z}_3[4,12,13]},\, \rd{\widehat{Z}_2[9,11]}\bigr). \nonumber
\end{align}
For \MP{}, the same $F_0$ and $\widehat{\RK}_8[29] = 0$ apply with $k = 52$, $g = 8$, and $m = 7$:
\begin{align}
  f_{\mathrm{free}}^{\MP} = \bigl\{&\gy{\RK_2[12]},\, \gy{\RK_5[29..31]},\, \gy{\RK_6[8,24]},\, \gy{\RK_9[9,13]},\, \gy{\widehat{Z}_4[1,2,4,29]},\, \gy{\widehat{V}_4[2]}, \nonumber\\
                                   &\gy{\widehat{Z}_3[0,1,4,15,17]},\, \gy{\widehat{V}_3[2,5..7,14..18]}, \nonumber\\
                                   &\gy{\widehat{Z}_2[2,3,9,11,12,14..16,18,21,28,31]}, \nonumber\\
                                   &\gy{\widehat{V}_2[14]},\, \gy{\widehat{Z}_1[15,18,25,28]},\, \gy{\widehat{V}_1[15]},\, \gy{\widehat{Z}_0[31]},\, \gy{\widehat{V}_0[28]}\bigr\}, \nonumber\\
  \mathbf{b}^{\MP} = \bigl(&\gr{\RK_3[24]},\, \gr{\RK_1[24]},\, \gr{\RK_6[1]},\, \gr{\widehat{V}_0[29]},\, \gr{\widehat{V}_0[11]},\, \gr{\widehat{V}_0[27]},\, \gr{\RK_3[17]},\, \gr{\widehat{V}_3[23]}\bigr), \label{eq:r256-11r-seeds-mp}\\
  \widehat{\tau}^{\MP} = \bigl(&\rd{\widehat{Z}_4[3]},\, \rd{\widehat{X}_{10}[31]},\, \rd{\widehat{Z}_2[6,24,25]},\, \rd{\widehat{Z}_3[12]},\, \rd{\widehat{X}_9[28]}\bigr). \nonumber
\end{align}
Both variants place all five outer conditions directly into the linear basis with zero auxiliary root tables and zero rejection sampling.
With $47$ free outer bytes ($2^{376}$ disjoint slices, far above the $2^{184}$ required), every target $H$, plaintext $P$, and key $K$ retains full $256$-bit coverage.

\begin{figure}[p]
\centering
\resizebox{!}{0.83\textheight}{%
\includegraphics{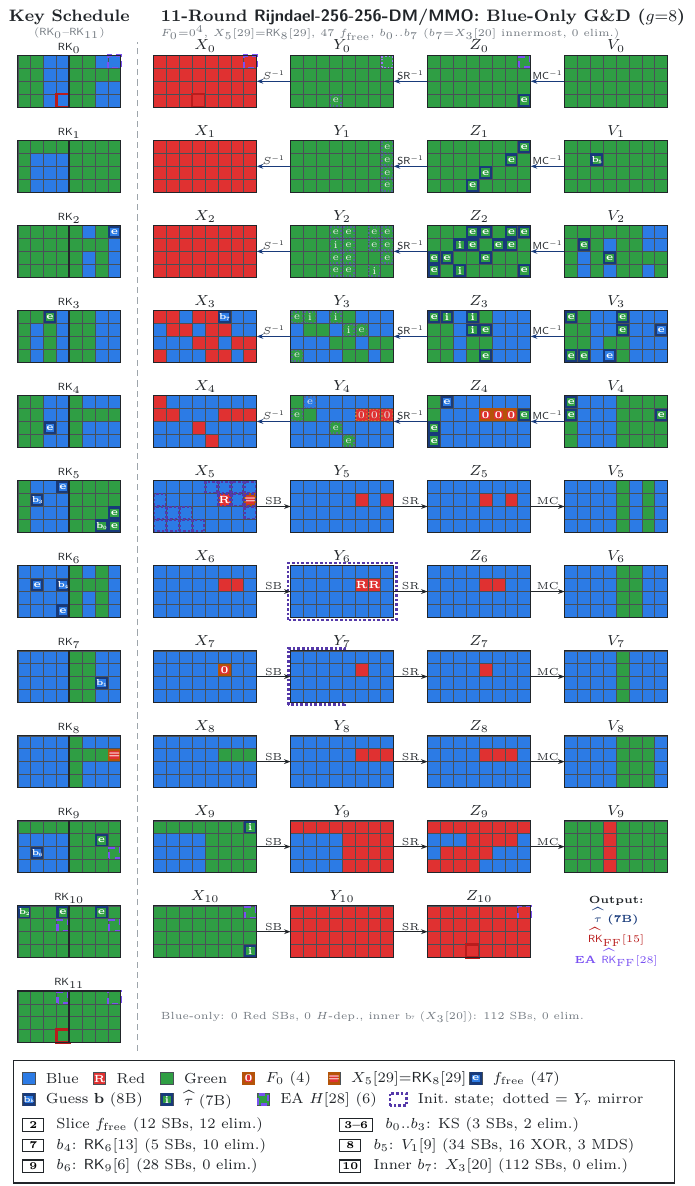}%
}
\caption{Blue-only guess-and-determine enumeration (Steps~1--10) for $11$-round \textsf{Rijndael-256-256}-\DM{}/\MMO{} (Tables~\ref{tab:r256-11r-blue-a}--\ref{tab:r256-11r-blue-b}).}
\label{fig:r256-11r-solver}
\end{figure}

\paragraph{Blue-Only Deduction.}
Fig.~\ref{fig:r256-11r-solver} depicts the $10$-step Blue-only deduction for \DM{}/\MMO{}.
Tables~\ref{tab:r256-11r-blue-a}--\ref{tab:r256-11r-blue-b} list every explicit elimination equation for \DM{}/\MMO{}, and Table~\ref{tab:r256-11r-mp-blue} gives the corresponding \MP{} eliminations.
No Red-active S-box is evaluated, and $H$ never enters the Blue phase.
All cross-round eliminations run in the outer slice and outer loop.
For \DM{}/\MMO{}, Step~2 evaluates $12$ pure-Blue S-boxes and $12$ key-schedule eliminations once per slice.
Steps~3--9 sweep $\mathbf{b} \setminus \{b_7\}$, evaluating $70$ S-boxes and $31$ eliminations ($28$ XOR and $3$ single-column MDS), amortized to $0.110$ S-boxes per Blue state under nested loop ordering (dominated by Step~9's $28/256$).
Step~10 sweeps the innermost byte $\gr{b_7 = X_3[20]} \in \F_{2^8}$ with purely local $\SB/\ISB$, XOR, and $4$-of-$8$ MDS steps ($112$ S-boxes, $115$ XORs, $41$ MDS operations, and zero eliminations).
For \MP{}, Step~2 uses $11$ S-boxes ($12$ eliminations), and Steps~3--9 use $67$ S-boxes ($28$ XOR and $4$ MDS eliminations, amortized to $0.203$ S-boxes per state under nested loop ordering via Step~9's $52/256$).
The innermost byte $\gr{b_7 = \widehat{V}_3[23]}$ uses $116$ S-boxes ($119$ XORs, $41$ MDS operations, and zero eliminations).
Both modes evaluate $194$ pruned Blue S-boxes in total and output the $60$-byte Blue vector, $\widehat{\tau}$, $\widehat{\RK}_{\mathrm{FF}}[15]$, $\widehat{\RK}_{\mathrm{FF}}[28]$, and the six extra Blue inputs for the $H[28]$ check.

\paragraph{Red-Phase Evaluation.}
Table~\ref{tab:r256-11r-red} details the Red phase for \DM{}/\MMO{}.
In \DM{}/\MMO{}, $43$ of the $55$ Blue-dependent wires in $U$ follow directly from Step~2 ($f_{\mathrm{free}}$ alone), and the remaining $12$ consist of the $7$ index bytes $\widehat{\tau}$ plus five bytes recovered locally in two single-column MDS steps (zero elimination).
Thirty of the $59$ Red-active S-boxes in $U$ depend only on $(f_{\mathrm{free}}, u_R)$ and populate a $256$-entry slice-local table $\mathcal{R}_u$ once per slice.
Online evaluation of $\widetilde{\sigma}_{15}(\widehat{\tau}, u_R)$ per bucket and $u_R$ therefore executes $29$ S-boxes ($2$ forward and $27$ backward) plus one read of $\mathcal{R}_u$.
For \MP{}, $45$ of the $55$ wires follow from $f_{\mathrm{free}}^{\MP}$ alone, and the remaining $3$ bytes ($\widehat{Z}_4[0]$, $\widehat{Z}_3[13,14]$) follow from $\widehat{\tau}^{\MP}$ via two local MDS steps.
Its slice-local table $\mathcal{R}_u$ stores $25$ S-boxes $\times 256$ entries (covering $Z_4[1,2,29]$, $Z_3[4..7,15]$, and $Z_2[9,11]$), and online evaluation executes $34$ S-boxes ($2$ forward and $32$ backward).
In both modes, each $u_R$ performs a single entry read of $\mathcal{R}_u$ (charged at $1/440$ encryption per bucket rather than per precomputed byte).
In both modes, checking the secondary byte $H[28]$ on each $1$-byte hit adds only $6$ S-boxes using the six Blue inputs and $\widehat{\RK}_{\mathrm{FF}}[28]$ stored in $\mathcal{L}$, rejecting $255/256$ false hits.

\begin{table}[!htbp]
\centering
\caption{Blue-only equations for Steps~1--7 of $11$-round \textsf{Rijndael-256-256}-\DM{}/\MMO{} (Fig.~\ref{fig:r256-11r-solver}).}
\label{tab:r256-11r-blue-a}
\footnotesize
\setlength{\tabcolsep}{3.0pt}
\renewcommand{\arraystretch}{1.08}

\end{table}

\begin{table}[!htbp]
\centering
\caption{Explicit Blue-only guess-and-determine equations for Steps~8--10 of $11$-round \textsf{Rijndael-256-256}-\DM{}/\MMO{} (continued from Table~\ref{tab:r256-11r-blue-a}).}
\label{tab:r256-11r-blue-b}
\footnotesize
\setlength{\tabcolsep}{3.0pt}
\renewcommand{\arraystretch}{1.08}
%
\end{table}

\begin{table}[!htbp]
\centering
\caption{Outer Blue-only eliminations for $11$-round \textsf{Rijndael-256-256}-\MP{} (seeds in~\eqref{eq:r256-11r-seeds-mp}); innermost $b_7 = \widehat{V}_3[23]$ uses $116$ S-boxes.}
\label{tab:r256-11r-mp-blue}
\footnotesize
\setlength{\tabcolsep}{3.0pt}
\renewcommand{\arraystretch}{1.08}
%
\end{table}

\begin{table}[!htbp]
\centering
\caption{Red-phase evaluation for $11$-round \textsf{Rijndael-256-256}-\DM{}/\MMO{} ($H[15]$ match, $H[28]$ secondary filter).}
\label{tab:r256-11r-red}
\footnotesize
\setlength{\tabcolsep}{3.5pt}
\renewcommand{\arraystretch}{1.12}
%
\end{table}

\paragraph{Attack Procedure and Complexity.}
\label{sec:r256-11r-comp}

Algorithm~\ref{alg:r256-11r} summarizes the $11$-round pseudo-preimage attack, and Table~\ref{tab:r256-11r-cost} lists every cost term per $2^{248}$ Blue states under the unified model of Sect.~\ref{sec:notation} ($N_S = 440$).
Each outer slice ($g = 8$, $m = 7$, $M = 2^{64}$ entries) generates $2^{64}$ Blue states ($2^{64}$ writes to $\mathcal{L}$) and performs $2^{56} \cdot 2^8 = 2^{64}$ Red probes ($2^{64}$ expected $1$-byte hits), testing $2^{72}$ distinct $(P, K)$ inputs.
Each entry in $\mathcal{L}$ stores the $60$-byte Blue state $\mathbf{x}$ plus the six extra Blue inputs and $\widehat{\RK}_{\mathrm{FF}}[28]$ ($67$ bytes total) so the secondary filter needs zero Blue re-computation.
Each random write or probe counts as one entry access ($1.0000$ enc.) per Sect.~\ref{sec:notation}.
Repeating over $2^{184}$ outer assignments of $f_{\mathrm{free}}$ tests $2^{256}$ inputs in expected time $T_1 = 2.3405 \cdot 2^{248} \approx 2^{249.2}$ for \DM{}/\MMO{} and $2.3612 \cdot 2^{248} \approx 2^{249.2}$ for \MP{}.
Two-block fixed-IV conversion gives $T_2 \approx 2^{253.6}$ with memory $M = 2^{64}$ entries in all three modes (\DM{}, \MMO{}, and \MP{}).

\begin{figure}[t]
\hrule
\vspace{3pt}
\algtitle{alg:r256-11r}{11-Round \textsf{Rijndael-256-256} Pseudo-Preimage Attack}
\vspace{2pt}
\hrule
\vspace{3pt}
\begin{footnotesize}
\noindent\textbf{Input:} Target digest $H \in \F_{2^8}^{32}$. \quad \textbf{Output:} Pair $(P, K)$ matching $H$ in \DM{}, \MMO{}, or \MP{}.
\begin{enumerate}
  \item \textbf{for} $2^{184}$ distinct outer assignments $f_{\mathrm{free}}$ (with $F_0 = 0^4$ and $\widehat{\RK}_8[29] = 0$) \textbf{do}
  \item \quad Execute Step~2 of Table~\ref{tab:r256-11r-blue-a} (or~\ref{tab:r256-11r-mp-blue}), precompute $\mathcal{R}_u$ (Table~\ref{tab:r256-11r-red}, Part~A), and clear $\mathcal{L}$.
  \item \quad \textbf{for each} outer assignment $\mathbf{b} \setminus \{b_7\} \in \F_{2^8}^7$ \textbf{do}
  \item \quad\quad Execute Steps~3--9 of Tables~\ref{tab:r256-11r-blue-a}--\ref{tab:r256-11r-blue-b} (or Table~\ref{tab:r256-11r-mp-blue}).
  \item \quad\quad \textbf{for each} innermost byte $b_7 \in \F_{2^8}$ \textbf{do}
  \item \quad\quad\quad Execute Step~10 ($112$ S-boxes for \DM{}/\MMO{}, $116$ S-boxes for \MP{}) to compute $(\mathbf{x}, \widehat{\tau}, \widehat{\sigma}_{15})$, $\widehat{\RK}_{\mathrm{FF}}[28]$, and the six filter inputs, and insert into $\mathcal{L}[\widehat{\tau}, \widehat{\sigma}_{15}]$.
  \item \quad \textbf{for each} nonempty bucket $\widehat{\tau}$ in $\mathcal{L}$ \textbf{and each} $u_R \in \F_{2^8}$ \textbf{do}
  \item \quad\quad Recover the missing $U_B$ bytes via Table~\ref{tab:r256-11r-red}, Part~B, and evaluate $\widetilde{\sigma}_{15}(\widehat{\tau}, u_R)$ ($1$ read of $\mathcal{R}_u$, $29$ S-boxes for \DM{}/\MMO{} or $34$ S-boxes for \MP{}).
  \item \quad\quad \textbf{for each} entry in $\mathcal{L}[\widehat{\tau}, \widetilde{\sigma}_{15} \xor H[15]]$ \textbf{do}
  \item \quad\quad\quad Apply the $6$-S-box secondary filter at $H[28]$ (Table~\ref{tab:r256-11r-red}, Part~C) and \textbf{continue} if rejected.
  \item \quad\quad\quad Set~\eqref{eq:r256-11r-curve}, expand the starting state to $(P, C, K)$, and \textbf{return} $(P, K)$ if the full $256$-bit digest equals $H$.
\end{enumerate}
\end{footnotesize}
\vspace{1pt}
\hrule
\caption{Pseudo-preimage attack procedure for $11$-round \textsf{Rijndael-256-256}.}
\label{fig:alg-r256-11r}
\end{figure}

\begin{table}[t]
\centering
\caption{Complexity accounting across $2^{184}$ slices ($N_S = 440$, $M = 2^{64}$ entries) for $11$-round \textsf{Rijndael-256-256} pseudo-preimages.}
\label{tab:r256-11r-cost}
\footnotesize
\setlength{\tabcolsep}{3.0pt}
\renewcommand{\arraystretch}{1.12}
\begin{tabular}{@{}lccccc@{}}
\toprule
Phase & S-Boxes & Unit Cost & Count & \DM{}/\MMO{} & \MP{} \\
\midrule
Full $11$-round enc.                    & $440$         & $1.0000$            & \multicolumn{3}{c@{}}{Reference unit} \\
\midrule
Outer Blue loop (Steps~3--9)$^\dagger$  & $28$ / $52$   & $0.0636$ / $0.1182$ & $2^{240}$ & $0.0002$ & $0.0005$ \\
Inner Blue loop ($b_7$)                 & $112$ / $116$ & $0.2545$ / $0.2636$ & $2^{248}$ & $0.2545$ & $0.2636$ \\
Large-table writes ($\mathcal{L}$)      & ---           & $1.0000$            & $2^{248}$ & $1.0000$ & $1.0000$ \\
Large-table probes ($\mathcal{L}$)      & ---           & $1.0000$            & $2^{248}$ & $1.0000$ & $1.0000$ \\
Table $\mathcal{R}_u$ reads             & ---           & $0.0023$            & $2^{248}$ & $0.0023$ & $0.0023$ \\
Online Red eval.\ ($R_2$)               & $29$ / $34$   & $0.0659$ / $0.0773$ & $2^{248}$ & $0.0659$ & $0.0773$ \\
Secondary filter ($H[28]$)              & $6$           & $0.0136$            & $2^{248}$ & $0.0136$ & $0.0136$ \\
Full $11$-round verification            & $440$         & $1.0000$            & $2^{240}$ & $0.0039$ & $0.0039$ \\
\midrule
\textbf{Total ($T_1 / 2^{248}$)}        & ---           & ---                 & ---       & $\mathbf{2.3405}$ & $\mathbf{2.3612}$ \\
\bottomrule
\multicolumn{6}{@{}p{0.97\textwidth}@{}}{\scriptsize Costs in the last two columns are normalized by $2^{248}$ encryptions. $^\dagger$Step~9 dominates ($28$ S-boxes for \DM{}/\MMO{}, $52$ for \MP{}); Steps~3--8 contribute below $0.0001 \cdot 2^{248}$. Slash-separated entries list \DM{}/\MMO{} then \MP{}. Parameters: $(k,g,m) = (52,8,7)$, $M = 2^{64}$ entries, match byte $H[15]$. Exact totals: $2.340520 \cdot 2^{248} \approx 2^{249.2}$ (\DM{}/\MMO{}, $T_2 \approx 2^{253.6}$) and $2.361186 \cdot 2^{248} \approx 2^{249.2}$ (\MP{}, $T_2 \approx 2^{253.6}$).}
\end{tabular}
\end{table}

\begin{remark}[Higher-Memory Trade-Off]
An alternative $1$-byte characteristic without the equal-input cancellation supports simultaneous $2$-byte feed-forward matching ($H[15], H[28]$) at higher memory ($M = 2^{144}$ entries for \DM{}/\MMO{} and $M = 2^{160}$ entries for \MP{}).
That trade-off reduces Red probes and candidate verifications by $2^{-8}$ relative to table construction, reaching $T_1 \approx 2^{248.3}$ ($T_2 \approx 2^{253.2}$ for \DM{}/\MMO{} and $T_2 \approx 2^{253.1}$ for \MP{}).
Because omitting the equal-input condition leaves more Blue bytes influencing $U_B$, it pays a $2^{80}$--$2^{96}\times$ memory increase to gain $0.9$ bits of $T_1$ ($0.4$--$0.5$ bits of $T_2$).
Its full trail and derivation table are omitted, and we adopt the low-memory $M = 2^{64}$ construction as our primary $11$-round attack.
\end{remark}

\clearpage
\subsection{10-Round \textsf{Rijndael-256-256} Preimage Attacks}
\label{sec:r256-10r}

\paragraph{MITM Characteristic.}
\label{sec:r256-10r-trail}

\begin{figure}[p]
\centering
\resizebox{!}{0.83\textheight}{%
\includegraphics{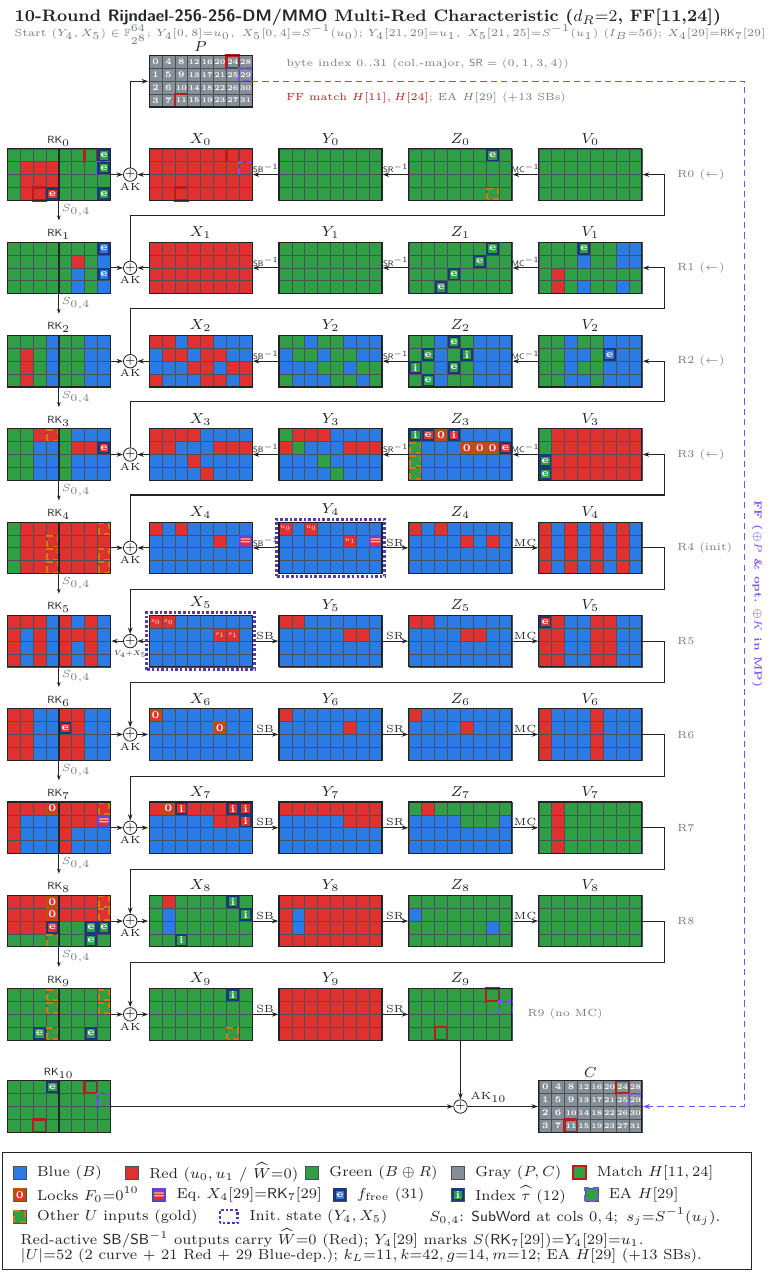}%
}
\caption{MITM characteristic for $10$-round \textsf{Rijndael-256-256}-\DM{}/\MMO{} with $X_4[29]=\RK_7[29]$, $H[11,24]$ match, and $H[29]$ secondary filter.}
\label{fig:r256-10r-trail}
\end{figure}

Fig.~\ref{fig:r256-10r-trail} shows the $10$-round characteristic starting from the two-state bijective initial structure spanning Rounds~$4$ and~$5$:
\[
  (Y_4[0..31],\; X_5[0..31]) \;\in\; \F_{2^8}^{64},
\]
which determines $\RK_5 = V_4 \xor X_5$ and maps bijectively onto $(P, K) \in \F_{2^8}^{64}$.
Two independent Red neutral bytes $(u_0, u_1) \in \F_{2^8}^2$ ($d_R = 2$) sit on opposite halves of the $N_k = 8$ word boundary so that their forward effects stay disjoint through Round~$6$:
\begin{equation}
\begin{aligned}
  Y_4[0] = Y_4[8] = u_0, &\quad X_5[0] = X_5[4] = S^{-1}(u_0), \\
  Y_4[21] = Y_4[29] = u_1, &\quad X_5[21] = X_5[25] = S^{-1}(u_1),
\end{aligned}
  \label{eq:r256-10r-curve}
\end{equation}
leaving $I_B = 64 - 8 = 56$ free Blue starting bytes $\mathbf{x} \in \F_{2^8}^{56}$.
Write $s_j := S^{-1}(u_j)$, $v_0(u_0) := \MC(u_0, 0, 0, 0)^\top$, $v_1(u_1) := \MC(0, u_1, 0, 0)^\top$, $e_0 := (s_0, 0, 0, 0)^\top$, and $e_1 := (0, s_1, 0, 0)^\top$.
Relation~\eqref{eq:r256-10r-curve} induces four structural reductions across the middle rounds:
\begin{enumerate}
  \item \textbf{Round-5 and Round-6 cancellations.}
  In Round~$5$, $\widetilde{V}_4^{(0,2)} = v_0(u_0)$, $\widetilde{X}_5^{(0,1)} = e_0$, $\widetilde{V}_4^{(4,6)} = v_1(u_1)$, and $\widetilde{X}_5^{(5,6)} = e_1$ leave $\RK_5^{(3)}$ and $\RK_5^{(7)}$ inactive, triggering zero $\SW$ calls in Round~$6$.
  Hence $\widetilde{\RK}_6^{(0)} = v_0(u_0) \xor e_0$, $\widetilde{\RK}_6^{(1)} = v_0(u_0)$, $\widetilde{\RK}_6^{(4)} = v_1(u_1)$, $\widetilde{\RK}_6^{(5)} = v_1(u_1) \xor e_1$, and $\widetilde{\RK}_6^{(2,3,6,7)} = 0$.
  Only two bytes of $X_6$ become Red-active: $\widetilde{X}_6[0] = s_0$ and $\widetilde{X}_6[21] = s_1$.

  \item \textbf{Inverse equal-input cancellation.}
  Forward expansion into Round~$7$ yields $\widetilde{\RK}_7^{(0)} = v_0(u_0) \xor e_0$, $\widetilde{\RK}_7^{(1..3)} = e_0$, $\widetilde{\RK}_7^{(4)} = v_1(u_1) \xor (u_0, 0, 0, 0)^\top$ (once $\lk{\widehat{\RK}_7[12]} = 0$), and $\widetilde{\RK}_7^{(5..7)} = (u_0, s_1, 0, 0)^\top$.
  On the data side, $X_4[29] = S^{-1}(Y_4[29]) = s_1$ leaves the inverse S-box at Round~$4$.
  On the key-schedule side, $\RK_7[29]$ enters the forward S-box producing $\RK_8[0]$.
  Enforcing
  \begin{equation}
    X_4[29] \;=\; \RK_7[29]
    \qquad\Longleftrightarrow\qquad
    S(\RK_7[29]) \;=\; Y_4[29] \;=\; u_1
    \label{eq:r256-10r-inveq}
  \end{equation}
  imposes the single Blue condition $\widehat{\RK}_7[29] = 0$ and couples $S(\RK_7[29])$ directly to $u_1$.
  Its Blue output drops ($\widehat{S}(\RK_7[29]) = 0$), and $\widetilde{\RK}_8[0] = 2u_0 \xor s_0 \xor u_1$ becomes pure-Red with no extra S-box evaluation.

  \item \textbf{Backward Round-3 collapse.}
  Stepping backward from $\RK_5$ leaves $\widetilde{V}_3^{(1..3)} = v_0(u_0)$ and $\widetilde{V}_3^{(4..7)} = v_1(u_1)$.
  Applying $\IMC$ collapses those $28$ active bytes to seven pure-Red bytes, $\widetilde{Z}_3[4,8,12] = u_0$ and $\widetilde{Z}_3[17,21,25,29] = u_1$, alongside the mixed column $\widetilde{Z}_3^{(0)}$.

  \item \textbf{Ten zero-Blue locks.}
  Together with~\eqref{eq:r256-10r-inveq}, ten Blue parts are fixed to zero in every outer slice ($k_L = 11$ total conditions):
  \begin{equation}
  \begin{aligned}
    F_0 = \bigl\{&\lk{\widehat{Z}_3[8,17,21,25]},\; \lk{\widehat{X}_6[0,21]}, \\
                 &\lk{\widehat{X}_7[4]},\; \lk{\widehat{\RK}_7[12]},\; \lk{\widehat{\RK}_8[12,13]}\bigr\} = 0^{10}.
  \end{aligned}
    \label{eq:r256-10r-f0}
  \end{equation}
  All ten locks absorb linearly into the Blue basis with zero auxiliary table and zero rejection sampling.
  Notice that $\lk{\widehat{Z}_3[8,17,21,25]} = 0$ leaves $\widetilde{X}_3[8] = s_0$ and $\widetilde{X}_3[21,25,29] = s_1$, canceling $\RK_3[8,21,25,29]$ in $V_2$ so columns~$2, 5, 6, 7$ of $V_2$ carry zero Red activity.
  Similarly, $\lk{\widehat{\RK}_8[12]} = 0$ implies $\widehat{\RK}_4[12] = \hex{80}$ ($rc_8$), $\widehat{\RK}_0[12] = \hex{88}$ ($rc_8 \xor rc_4$), and $\widehat{\RK}_8[8] = \hex{00}$.
  No pure-Blue key-schedule byte appears in $F_0$ or in~\eqref{eq:r256-10r-inveq}.
  Across all $400$ S-boxes, $185$ stay pure-Blue, $10$ belong to $F_0$, $1$ is the coupled key-schedule S-box $S(\RK_7[29])$, $36$ are pure-Red, and $168$ are Blue-dependent (zero pure-Gray constant S-boxes).
\end{enumerate}

Matching enforces two simultaneous direct feed-forward equations at $c \in \{11, 24\}$:
\begin{equation}
  Z_9[c] \xor \RK_{\mathrm{FF}}[c] \xor X_0[c] \;=\; H[c], \qquad c \in \{11, 24\},
  \label{eq:r256-10r-ff}
\end{equation}
with $\RK_{\mathrm{FF}} := \RK_0 \xor \RK_{10}$ for \DM{}/\MMO{} and $\RK_{\mathrm{FF}} := \RK_{10}$ for \MP{}.
All four endpoints $Z_9[11] = S(X_9[27])$, $Z_9[24] = S(X_9[24])$, $X_0[11] = S^{-1}(Z_0[27])$, and $X_0[24] = S^{-1}(Z_0[24])$ leave Red-active S-boxes.
Relation~\eqref{eq:r256-10r-ff} therefore splits cleanly into $\widehat{\sigma}_{10} = (\widehat{\RK}_{\mathrm{FF}}[11], \widehat{\RK}_{\mathrm{FF}}[24])$ and
$\widetilde{\sigma}_{10} = (\widetilde{Z}_9[11] \xor \widetilde{\RK}_{\mathrm{FF}}[11] \xor \widetilde{X}_0[11],\; \widetilde{Z}_9[24] \xor \widetilde{\RK}_{\mathrm{FF}}[24] \xor \widetilde{X}_0[24])$.
Collecting all Red-active S-boxes contributing to~\eqref{eq:r256-10r-ff} gives $|U| = 52$ for \DM{}/\MMO{} ($2$ curve, $21$ pure-Red, and $29$ Blue-dependent) and $|U| = 51$ for \MP{} ($2$ curve, $20$ pure-Red, and $29$ Blue-dependent, dropping $\RK_3[12]$).

\paragraph{Guess-and-Determine Enumeration.}
\label{sec:r256-10r-solver}

For $10$-round \DM{}/\MMO{} ($k = 42$, $g = 14$, $m = 12$), the $56$-byte Blue basis partitions into the $11$ conditions from~\eqref{eq:r256-10r-inveq}--\eqref{eq:r256-10r-f0}, $31$ free outer bytes $f_{\mathrm{free}}$, and $14$ guessed bytes $\mathbf{b} \in \F_{2^8}^{14}$:
\begin{align}
  f_{\mathrm{free}} = \bigl\{&\gy{\widehat{Z}_2[5,7,12,14]},\, \gy{\widehat{V}_3[2,3]},\, \gy{\widehat{\RK}_8[14,26,27,30]},\, \gy{\widehat{\RK}_0[15,28,29,31]}, \nonumber\\
                             &\gy{\widehat{Z}_1[11,14,21,24]},\, \gy{\widehat{V}_1[12]},\, \gy{\widehat{\RK}_6[17]},\, \gy{\widehat{\RK}_9[11,27]},\, \gy{\widehat{Z}_3[4,29]},\, \gy{\widehat{Z}_0[24]}, \nonumber\\
                             &\gy{V_2[21]},\, \gy{\RK_1[28,30]},\, \gy{\widehat{\RK}_3[29]},\, \gy{\widehat{V}_5[0]},\, \gy{\widehat{\RK}_{10}[12]}\bigr\}, \nonumber\\
  \mathbf{b} = \bigl(&\gr{\widehat{\RK}_4[6]},\, \gr{Y_4[4,20]},\, \gr{\widehat{V}_4[2]},\, \gr{\RK_2[25]},\, \gr{Z_2[10]},\, \gr{\widehat{\RK}_{10}[26]},\, \gr{Y_4[2]}, \nonumber\\
                     &\gr{\widehat{\RK}_6[1]},\, \gr{\widehat{\RK}_{10}[19]},\, \gr{\widehat{\RK}_1[7]},\, \gr{\widehat{\RK}_2[16]},\, \gr{\RK_6[11]},\, \gr{\widehat{V}_1[7]}\bigr), \label{eq:r256-10r-seeds}\\
  \widehat{\tau} = \bigl(&\rd{\widehat{X}_7[8,24,28,29]},\, \rd{\widehat{X}_8[11,24,29]},\, \rd{\widehat{X}_9[24]},\, \rd{\widehat{Z}_3[0,12]},\, \rd{\widehat{Z}_2[2,17]}\bigr). \nonumber
\end{align}
For $10$-round \MP{}, the same $F_0$,~\eqref{eq:r256-10r-inveq}, and parameters $(k, g, m) = (42, 14, 12)$ apply with
\begin{align*}
  f_{\mathrm{free}}^{\mathrm{MP}} = \bigl\{&\gy{\widehat{Z}_2[2,5,7,12,14]},\, \gy{\widehat{Z}_1[11,14,21]},\, \gy{\widehat{\RK}_5[9,25]},\, \gy{\RK_5[15]},\, \gy{\widehat{V}_3[2]},\, \gy{\widehat{Z}_3[4,12,29]}, \\
                                           &\gy{\widehat{\RK}_4[8,14,15,29,31]},\, \gy{\widehat{\RK}_9[23]},\, \gy{\widehat{\RK}_7[20,28]},\, \gy{V_2[21]},\, \gy{\widehat{\RK}_1[25]},\, \gy{\widehat{\RK}_8[26]}, \\
                                           &\gy{\widehat{Z}_0[24,25]},\, \gy{\widehat{V}_5[0]},\, \gy{\RK_6[12]},\, \gy{\widehat{V}_0[27]}\bigr\}, \\
  \mathbf{b}^{\mathrm{MP}} = \bigl(&\gr{Y_4[18]},\, \gr{Y_6[20]},\, \gr{Y_4[23]},\, \gr{\widehat{\RK}_0[19,21]},\, \gr{X_5[20]},\, \gr{\RK_7[9]},\, \gr{\widehat{\RK}_9[6]}, \\
                                   &\gr{Y_6[22]},\, \gr{\widehat{\RK}_4[11]},\, \gr{X_4[27]},\, \gr{\RK_3[10]},\, \gr{\widehat{\RK}_9[18]},\, \gr{\RK_6[15]}\bigr), \\
  \widehat{\tau}_{\mathrm{MP}} = \bigl(&\rd{\widehat{X}_7[8,24,28,29]},\, \rd{\widehat{X}_8[11,24,29]},\, \rd{\widehat{X}_9[24]},\, \rd{\widehat{Z}_3[0,1]},\, \rd{\widehat{Z}_2[17]},\, \rd{\widehat{Z}_1[24]}\bigr).
\end{align*}
In both modes, $f_{\mathrm{free}}$ and $\mathbf{b}$ supply $45$ free Blue bytes ($47$ including $(u_0, u_1)$), exceeding the $32$-byte block size by $15$ spare bytes.
No pure-Blue key-schedule byte enters $F_0$ or~\eqref{eq:r256-10r-inveq}, leaving full $256$-bit coverage of $K$, $P$, and $H$ intact.

\begin{figure}[p]
\centering
\resizebox{!}{0.80\textheight}{%
\includegraphics{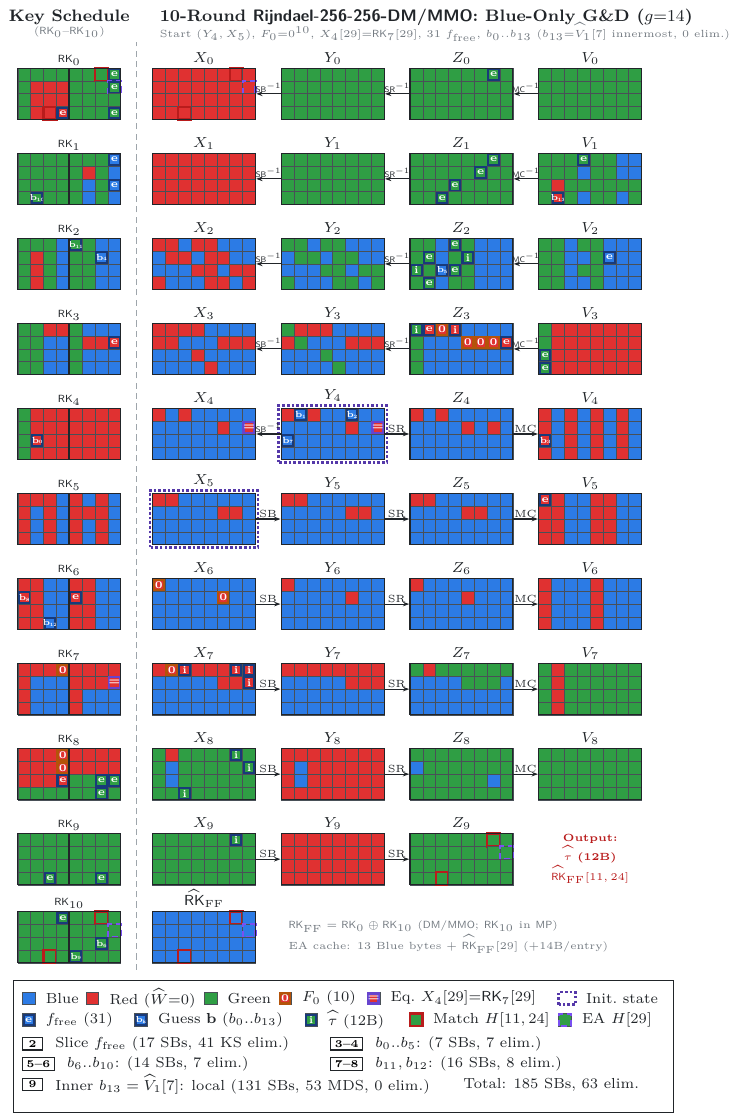}%
}
\caption{Blue-only guess-and-determine enumeration (Steps~1--9) for $10$-round \textsf{Rijndael-256-256}-\DM{}/\MMO{} (Tables~\ref{tab:r256-10r-blue-a}--\ref{tab:r256-10r-blue-b}).}
\label{fig:r256-10r-solver}
\end{figure}

\paragraph{Blue-Only Deduction.}
Fig.~\ref{fig:r256-10r-solver} illustrates the $9$-step Blue-only deduction for $10$-round \DM{}/\MMO{}, and Tables~\ref{tab:r256-10r-blue-a}--\ref{tab:r256-10r-blue-b} list all $63$ cross-round key-schedule elimination equations explicitly.
Step~2 evaluates $17$ pure-Blue S-boxes, $116$ XORs, $8$ local MDS steps, and $41$ key-schedule eliminations once per outer slice.
Steps~3--8 sweep $\mathbf{b} \setminus \{b_{13}\}$, evaluating $37$ S-boxes and the remaining $22$ eliminations (amortized to $37 / (400 \cdot 256) \approx 0.0004$ encryption per Blue state).
Step~9 sweeps the innermost byte $\gr{b_{13} = \widehat{V}_1[7]} \in \F_{2^8}$ using purely local propagation ($131$ S-boxes, $179$ XORs, $53$ local $4$-of-$8$ MDS inversions, and zero cross-round eliminations).
In \MP{} mode, Step~2 evaluates $17$ S-boxes, $122$ XORs, $8$ MDS steps, and $29$ eliminations.
Steps~3--8 evaluate $27$ S-boxes and $22$ eliminations, while the innermost loop on $\gr{b_{13} = \RK_6[15]}$ runs locally with $141$ S-boxes, $278$ XORs, $59$ MDS steps, and zero cross-round eliminations ($185$ pure-Blue S-boxes and $51$ eliminations total).

\paragraph{Red-Phase Evaluation.}
Table~\ref{tab:r256-10r-red} details the causal Red-phase evaluation for $10$-round \DM{}/\MMO{}.
All non-$\widehat{\tau}$ inputs needed for $\mathcal{R}_u$ and $R_2$ come directly from Step~2 ($f_{\mathrm{free}}$ only), except four linear recoveries inside $R_2$:
$\widehat{X}_9[27] = \widehat{X}_9[24] \xor \widehat{\RK}_9[24] \xor \widehat{\RK}_9[27]$, and $\widehat{Z}_3[1,2,3]$ via one local Round-$3$ Column-$0$ MDS solve from $\rd{\widehat{Z}_3[0]}$ and $\widehat{V}_3[0,2,3]$.
For every $(u_0, u_1) \in \F_{2^8}^2$, a slice-local $2^{16}$-entry table $\mathcal{R}_u$ precomputes the $28$ S-boxes that depend solely on $(f_{\mathrm{free}}, u_0, u_1)$: $2$ unique curve inverse S-boxes ($s_0, s_1$), $2$ locked key-schedule S-boxes ($\RK_8[12,13]$), and $24$ S-boxes from $U$.
The amortized build cost of $\mathcal{R}_u$ is $28 \cdot 2^{16} / (400 \cdot 2^{112}) < 2^{-99}$ encryptions per Blue state.
Online evaluation $R_2(\widehat{\tau}, u_0, u_1)$ then reads $\mathcal{R}_u$ once and executes $26$ S-boxes ($9$ forward and $17$ backward) to produce $\widetilde{\sigma}_{10}$.
In \MP{} mode, $\RK_3[12]$ drops out while $\widetilde{Z}_3[12]$ moves into $\mathcal{R}_u$, so $\mathcal{R}_u$ still evaluates $28$ S-boxes and online $R_2$ executes $25$ S-boxes ($9$ forward and $16$ backward, recovering $\widehat{Z}_3[2,3]$ from $\rd{\widehat{Z}_3[0,1]}$ and $\widehat{V}_3[0,2]$).
Whenever a Blue state hits $\mathcal{H}_R$, it executes the secondary filter at $H[29]$ using $13$ extra S-boxes ($4$ pure-Red and $9$ Blue-dependent) in both modes.
Because $\mathcal{H}_R$ is built first (Algorithm~\ref{alg:r256-10r}), the Blue phase retains those $13$ Blue inputs and $\widehat{\RK}_{\mathrm{FF}}[29]$ on the fly rather than storing them in $\mathcal{H}_R$.
The byte check rejects non-matching pairs with probability $1 - 2^{-8}$ before expanding $(Y_4, X_5)$ to verify the full $256$-bit digest.

\begin{table}[!htbp]
\centering
\caption{Blue-only equations for Steps~1--4 of $10$-round \textsf{Rijndael-256-256}-\DM{}/\MMO{} (Fig.~\ref{fig:r256-10r-solver}).}
\label{tab:r256-10r-blue-a}
\footnotesize
\setlength{\tabcolsep}{3.0pt}
\renewcommand{\arraystretch}{1.07}

\end{table}

\begin{table}[!htbp]
\centering
\caption{Blue-only equations for Steps~5--9 of $10$-round \textsf{Rijndael-256-256}-\DM{}/\MMO{} (continued).}
\label{tab:r256-10r-blue-b}
\footnotesize
\setlength{\tabcolsep}{3.0pt}
\renewcommand{\arraystretch}{1.07}
%
\end{table}

\begin{table}[!htbp]
\centering
\caption{Red-phase evaluation for $10$-round \textsf{Rijndael-256-256}-\DM{}/\MMO{} ($H[11,24]$ match, $H[29]$ secondary filter).}
\label{tab:r256-10r-red}
\footnotesize
\setlength{\tabcolsep}{3.5pt}
\renewcommand{\arraystretch}{1.12}
%
\end{table}

\paragraph{Attack Procedure and Complexity.}
\label{sec:r256-10r-comp}

Algorithm~\ref{alg:r256-10r} constructs the Red table $\mathcal{H}_R$ first so each Blue probe retains all Blue values needed for the secondary filter on the fly.
Table~\ref{tab:r256-10r-cost} lists the exact cost across all $2^{128}$ slices under the unified cost model of Sect.~\ref{sec:notation} ($N_S = 400$).
Because $g = m + 2 = 14$, each slice performs $2^{112}$ inserts into $\mathcal{H}_R$ and $2^{112}$ Blue probes, testing $2^{128}$ distinct $(P, K)$ pairs in $M = 2^{112}$ stored entries.
Every Blue probe expects $1$ two-byte collision on $(\widehat{\tau}, H[11,24])$, triggering $13/400$ encryptions for the secondary filter at $H[29]$ and $1/256$ encryption for full verification on surviving candidates ($0.0364$ combined).
Repeating over $2^{128}$ slices tests all $2^{256}$ candidate pairs.
For \DM{}/\MMO{}, total pseudo-preimage time is $T_1 = 2.4318 \cdot 2^{240} \approx 2^{241.3}$, converting to $T_2 \approx 2^{249.6}$ for unpadded two-block fixed-IV preimages.
For \MP{}, total time is $T_1 = 2.4542 \cdot 2^{240} \approx 2^{241.3}$, converting to $T_2 \approx 2^{249.6}$.

\begin{figure}[t]
\hrule
\vspace{3pt}
\algtitle{alg:r256-10r}{10-Round \textsf{Rijndael-256-256} Pseudo-Preimage Attack}
\vspace{2pt}
\hrule
\vspace{3pt}
\begin{footnotesize}
\noindent\textbf{Input:} Target digest $H \in \F_{2^8}^{32}$. \quad \textbf{Output:} Pair $(P, K)$ matching $H$ in \DM{}, \MMO{}, or \MP{}.
\begin{enumerate}
  \item \textbf{for} $2^{128}$ distinct outer assignments $f_{\mathrm{free}}$ (with $F_0 = 0^{10}$ and $X_4[29] = \RK_7[29]$) \textbf{do}
  \item \quad Execute Step~2 of Table~\ref{tab:r256-10r-blue-a} ($17$ S-boxes), build the $2^{16}$-entry table $\mathcal{R}_u$ (Table~\ref{tab:r256-10r-red}, Part~A), and clear $\mathcal{H}_R$.
  \item \quad \textbf{for each} $(\widehat{\tau}, u_0, u_1) \in \F_{2^8}^{14}$ \textbf{do}
  \item \quad\quad Compute $\widetilde{\sigma}_{10}$ via Table~\ref{tab:r256-10r-red}, Part~B ($26$ S-boxes in \DM{}/\MMO{}, $25$ in \MP{}) and insert $(u_0, u_1)$ into $\mathcal{H}_R[\widehat{\tau}, \widetilde{\sigma}_{10} \xor H[11,24]]$.
  \item \quad \textbf{for each} outer assignment $\mathbf{b} \setminus \{b_{13}\} \in \F_{2^8}^{13}$ \textbf{do}
  \item \quad\quad Execute Steps~3--8 of Tables~\ref{tab:r256-10r-blue-a}--\ref{tab:r256-10r-blue-b} ($37$ S-boxes in \DM{}/\MMO{}, $27$ in \MP{}).
  \item \quad\quad \textbf{for each} innermost byte $b_{13} \in \F_{2^8}$ \textbf{do}
  \item \quad\quad\quad Execute Step~9 ($131$ S-boxes in \DM{}/\MMO{}, $141$ in \MP{}) for $(\mathbf{x}, \widehat{\tau}, \widehat{\sigma}_{10})$.
  \item \quad\quad\quad \textbf{for each} $(u_0, u_1) \in \mathcal{H}_R[\widehat{\tau}, \widehat{\sigma}_{10}]$ \textbf{do}
  \item \quad\quad\quad\quad Apply the secondary filter at $H[29]$ ($13$ extra S-boxes) and \textbf{continue} if rejected.
  \item \quad\quad\quad\quad Set~\eqref{eq:r256-10r-curve}, expand $(Y_4, X_5)$ to $(P, C, K)$, and \textbf{return} $(P, K)$ if the full $256$-bit digest equals $H$.
\end{enumerate}
\end{footnotesize}
\vspace{1pt}
\hrule
\caption{Pseudo-preimage attack procedure for $10$-round \textsf{Rijndael-256-256}.}
\label{fig:alg-r256-10r}
\end{figure}

\begin{table}[t]
\centering
\caption{Complexity accounting across $2^{128}$ outer slices ($N_S = 400$, $M = 2^{112}$ entries) for $10$-round \textsf{Rijndael-256-256} pseudo-preimages.}
\label{tab:r256-10r-cost}
\footnotesize
\setlength{\tabcolsep}{3.0pt}
\renewcommand{\arraystretch}{1.12}
\begin{tabular}{@{}lccccc@{}}
\toprule
Phase & S-Boxes & Unit Cost & Count & \DM{}/\MMO{} & \MP{} \\
\midrule
Full $10$-round enc.                    & $400$         & $1.0000$            & \multicolumn{3}{c@{}}{Reference unit} \\
\midrule
Outer Blue loop (Steps~3--8)$^\dagger$  & $37$ / $27$   & $0.0925$ / $0.0675$ & $2^{232}$ & $0.0004$ & $0.0003$ \\
Inner Blue loop ($b_{13}$)              & $131$ / $141$ & $0.3275$ / $0.3525$ & $2^{240}$ & $0.3275$ & $0.3525$ \\
Online Red eval.\ ($R_2$)               & $26$ / $25$   & $0.0650$ / $0.0625$ & $2^{240}$ & $0.0650$ & $0.0625$ \\
Table $\mathcal{R}_u$ reads             & ---           & $0.0025$            & $2^{240}$ & $0.0025$ & $0.0025$ \\
Large-table writes ($\mathcal{H}_R$)    & ---           & $1.0000$            & $2^{240}$ & $1.0000$ & $1.0000$ \\
Large-table probes ($\mathcal{H}_R$)    & ---           & $1.0000$            & $2^{240}$ & $1.0000$ & $1.0000$ \\
Secondary filter ($H[29]$)              & $13$          & $0.0325$            & $2^{240}$ & $0.0325$ & $0.0325$ \\
Full $10$-round verification            & $400$         & $1.0000$            & $2^{232}$ & $0.0039$ & $0.0039$ \\
\midrule
\textbf{Total ($T_1 / 2^{240}$)}        & ---           & ---                 & ---       & $\mathbf{2.4318}$ & $\mathbf{2.4542}$ \\
\bottomrule
\multicolumn{6}{@{}p{0.97\textwidth}@{}}{\scriptsize Costs in the last two columns are normalized by $2^{240}$ encryptions. $^\dagger$Conservative upper bound charging all Steps~3--8 S-boxes at $2^{232}$ calls. Slash-separated entries list \DM{}/\MMO{} then \MP{}. Parameters: $(k_L, k, g, m) = (11, 42, 14, 12)$, $M = 2^{112}$ entries, match bytes $H[11,24]$. Totals: $T_1 = 2.4318 \cdot 2^{240} \approx 2^{241.3}$ (\DM{}/\MMO{}, $T_2 \approx 2^{249.6}$) and $T_1 = 2.4542 \cdot 2^{240} \approx 2^{241.3}$ (\MP{}, $T_2 \approx 2^{249.6}$).}
\end{tabular}
\end{table}

\clearpage
\section{Conclusion}
\label{sec:conclusion}

Additive-split meet-in-the-middle constructions combining multi-round bijective initial structures, nonlinear Red relations, zero-Blue or equal-input cancellations, and explicit guess-and-determine enumerations advance both \AES{} and \textsf{Rijndael-256-256} cryptanalysis.
In \PGV{} hashing, these techniques reach full $12$-round \AESb{} and full $14$-round \AESc{} in \DM{}/\MMO{}, $9$-round \AESa{} in \DM{}/\MMO{}/\MP{}, lower-complexity attacks on $11$- and $10$-round \AESc{} and $10$-round \AESb{}, and $11$- and $10$-round \textsf{Rijndael-256-256} across \DM{}, \MMO{}, and \MP{}.
In single-key recovery, Red-isolated indexing reaches $12$-round \AESc{} and $10$-round \AESb{}, Blue-first list evaluation reaches $13$-round \AESc{} (CC and KP), and additional trade-offs cover lower rounds down to a single known plaintext.
Open directions include closing the final round on $10$-round \AESa{} hashing, extending single-key MITM to $13$-round \AESc{} and $11$-round \AESb{} with smaller tables, and pushing \textsf{Rijndael-256-256} preimage attacks beyond $11$ rounds.

\bibliographystyle{splncs04}
\bibliography{refs}

\end{document}